\documentclass[11pt,a4paper]{amsart}
\usepackage{amssymb}
\usepackage{times}
\usepackage{fullpage}
\usepackage{array}
\usepackage{longtable}
\usepackage[hidelinks]{hyperref}
\usepackage[nameinlink,capitalize]{cleveref}
\allowdisplaybreaks
\makeatletter
\def\section{\@startsection{section}{1}\z@{-0.7\linespacing\@plus-\linespacing}{0.5\linespacing}{\normalfont\scshape\centering}}
\makeatother
\renewcommand{\Pr}{\operatorname*{\mathbf{Pr}}}

\newtheorem{theorem}{Theorem}[section]
\newtheorem{proposition}[theorem]{Proposition}
\newtheorem{lemma}[theorem]{Lemma}
\newtheorem{corollary}[theorem]{Corollary}
\theoremstyle{definition}
\newtheorem{definition}[theorem]{Definition}
\newtheorem{hypothesis}[theorem]{Hypothesis}

\AddToHook{env/proposition/begin}{\crefalias{theorem}{proposition}}
\AddToHook{env/lemma/begin}{\crefalias{theorem}{lemma}}
\AddToHook{env/corollary/begin}{\crefalias{theorem}{corollary}}
\AddToHook{env/definition/begin}{\crefalias{theorem}{definition}}
\AddToHook{env/hypothesis/begin}{\crefalias{theorem}{hypothesis}}
\AddToHook{env/remark/begin}{\crefalias{theorem}{remark}}
\AddToHook{env/example/begin}{\crefalias{theorem}{example}}
\crefname{hypothesis}{hypothesis}{hypotheses}
\Crefname{hypothesis}{Hypothesis}{Hypotheses}
\newtheorem{openproblem}{Open Problem}

\crefname{openproblem}{open problem}{open problems}
\Crefname{openproblem}{Open Problem}{Open Problems}

\newcommand{\R}{\mathbb{R}}
\newcommand{\Z}{\mathbb{Z}}
\newcommand{\relu}[1]{\left[#1\right]_{+}}
\newcommand{\ERM}{\mathrm{ERM}}
\newcommand{\NP}{\mathsf{NP}}
\newcommand{\Wone}{\mathsf{W}[1]}

\title{\textbf{The Complexity of Exactly Training Constant-Size ReLU Networks}}

\author[Dimitrios Myrisiotis]{Dimitrios Myrisiotis\\
Great Bay University\\
China}
\hypersetup{pdfauthor={Dimitrios Myrisiotis},pdftitle={The Complexity of Exactly Training Constant-Size ReLU Networks}}

\begin{document}


\begin{abstract}
We decide exact squared-error feasibility in deterministic bit time that is polynomial in sample size and bit length, for any fixed finite simple directed acyclic ReLU network $G$ with $d\ge 1$ inputs, positive neuron fan-in, arbitrary hidden out-degree, and one biased ReLU output.
Given $m\ge 1$ examples $(x_1,y_1),\dots,(x_m,y_m)\in\mathbb{Q}^d\times\mathbb{Q}$ and cutoff $\gamma\in\mathbb{Q}$ of total bit length $\tau$, we test whether real weights and biases attain sum of squared errors at most $\gamma$.
The bit-length exponent is absolute, and the sample exponent is strictly below the weight-and-bias count, hence polynomial in $d$ and neuron count.
Prior exact algorithms require hidden out-degree one: Arora, Basu, Mianjy, and Mukherjee (ICLR 2018) treat depth two with linear output; Boob, Dey, and Lan (Discrete Optimization, 2022) and Brand, Ganian, and Rocton (NeurIPS 2023) allow ReLU output with sample exponent exponential in neuron count.
Let $h$ be the number of incoming edges of hidden neurons with a path to the output, and let $t$ be the output fan-in.
By ReLU nonnegativity, the $m_{\le 0}$ examples with $y_i\le 0$ each cost at least $y_i^2$, leaving budget $B=\gamma-\sum_{y_i\le 0}y_i^2$.
If $B<0$, feasibility fails and we reject in $\tau^{O(1)}$ bit time.
For $B\ge 0$, predicting $0$ on an example with $y_i>0$ costs $y_i^2$, so any feasible fit makes at most $k$ such zero predictions, where $k$ is the maximum number of examples with $y_i>0$ whose squared labels sum to at most $B$.
In this case, our algorithm decides feasibility in $K_G m^h\min\{m,1+k+m_{\le 0}\}^t\tau^{O(1)}$ bit time, where the constant $K_G>0$ depends only on $G$.
The sample exponent is at most $h+t$, omitting biases and other edges, and drops to $h$ at $m_{\le 0}=k=0$, when $y_i>0$ and $0\le\gamma<y_i^2$ for all $i$.
\end{abstract}

\maketitle

\setcounter{tocdepth}{2}

\begingroup
\linespread{0.88}\selectfont
\makeatletter
\def\@pnumwidth{2.5em}
\def\@tocrmarg{3.5em}
\def\@dotsep{4.5}
\def\l@section#1#2{%
\@dottedtocline{1}{0pt}{2.8em}{\bfseries\numberline{}#1}{#2}}
\def\l@subsection#1#2{%
\@dottedtocline{2}{2.8em}{3.3em}{\numberline{}#1}{#2}}
\renewcommand{\tocsection}[3]{%
\@ifnotempty{#2}{\llap{\hb@xt@\@tempdima{#2.\hfil}}}#3}
\let\tocsubsection\tocsection
\makeatother
\tableofcontents
\endgroup


\section{Introduction}
\label{sec:introduction}

For an integer $d\ge 1$, a rectified linear unit (ReLU) maps an input $x\in\R^d$ to $\max\{0,z\}$, where $z=w\cdot x+b$ is the affine preactivation given by real weights $w\in\R^d$ and a real bias $b\in\R$.
Suppose we are given $m\ge 1$ (possibly repeated) rational inputs $x_1,\dots,x_m\in\mathbb{Q}^d$, rational labels $y_1,\dots,y_m\in\mathbb{Q}$, and a rational cutoff, encoded together in total binary length $\tau$.
We ask whether unrestricted real parameters $(w,b)\in\R^d\times\R$ achieve a sum of squared errors at most the cutoff.
After analyzing this single-neuron decision problem, we turn to arbitrary fixed finite simple directed acyclic networks with $d\ge 1$ inputs and one biased ReLU output.
Hidden neurons may be ReLU or identity units of arbitrary out-degree; every neuron has fan-in at least one, and all weights and biases are independent real numbers.

\paragraph{\emph{The Miss Budget.}}
To see what governs the difficulty of exact ReLU training, consider binary labels $y_i\in\{0,1\}$ and a cutoff strictly below $1$.
Predicting $0$ on any positive example $x_i$ ($y_i=1$) already incurs squared error $1$, exceeding the cutoff.
Every feasible fit must therefore keep $z_i=w\cdot x_i+b\ge 0$ on every positive example, where it pays $(z_i-1)^2$.
On each zero-label example we introduce an auxiliary variable $u_i$ with constraints $u_i\ge 0$ and $u_i\ge z_i$ and charge $u_i^2$; because $u_i^2$ increases on $[0,\infty)$, the minimum over $u_i$ equals $\max\{0,z_i\}^2$.
Since $(w,b)=(0,0)$ with all $u_i=0$ is feasible for the program constraints and the objective is nonnegative, we compare the exact minimum of this single convex quadratic program against the cutoff.
This decides feasibility in deterministic polynomial bit-tape time with an absolute exponent independent of $d$ (on a fixed-tape deterministic Turing machine, \Cref{sec:preliminaries}; exact convex QP, \Cref{thm:exact-qp}).
At cutoff $1$, however, convexity can fail because different feasible fits may miss different positive examples (for instance, on $(0,1),(1,0),(2,1)$ in dimension $d=1$, $(w,b)=(1,-1)$ and $(-1,1)$ each have loss $1$, whereas their midpoint $(0,0)$ has loss $2>1$).

For general rational labels, every row with a nonpositive label $y_i\le 0$ (counted with multiplicity) incurs squared error at least $y_i^2$ because ReLU outputs are nonnegative.
Subtracting $\sum_{y_i\le 0} y_i^2$ from the cutoff leaves a remaining squared-error budget $B$; if $B<0$, no feasible fit exists and we reject immediately.
On a positive label $y_i>0$, a \emph{miss} means predicting $0$ and costs $y_i^2$.
Missing $s$ positive rows therefore costs at least the sum of the $s$ smallest positive label squares (counted with multiplicity).
When $B\ge 0$, let $k$ be the largest integer $s\ge 0$ (at most the number of positive rows, with empty sum $0$ at $s=0$) for which this sum is at most $B$.
Every feasible fit misses at most $k$ positive rows.

\paragraph{\emph{From Naive Search to Candidate Localization.}}
When $d$ varies, exact squared-loss training of one ReLU over real parameters is $\NP$-hard.
Dey, Wang, and Xie~\cite[preprint, Theorem~1]{DeyWX20} proved this with a free bias, while Manurangsi and Reichman~\cite[Theorems~2 and~4 and Appendix~A.3]{ManurangsiR18} independently proved $\NP$-hardness even of approximation, both with and without bias (see also Goel, Klivans, Manurangsi, and Reichman~\cite[full version, Theorems~9 and~11]{GoelKMR21} in the bias-free setting).
Froese, Hertrich, and Niedermeier~\cite[Theorem~1 and Corollary~2]{FroeseHN22} proved $\Wone$-hardness in $d$ even on binary labels.
Their reduction rules out uniform $f(d)\tau^{O(1)}$ time for any computable $f$ unless $\mathsf{FPT}=\Wone$, and---under the Exponential Time Hypothesis (ETH), whose reported refutation is noted in \Cref{subsec:related}---rules out uniform $f(d)m^{o(d)}\tau^{O(1)}$ time for any computable $f$.

For general rational labels, fixing any candidate subset $S$ of positive rows to miss reduces feasibility to one convex quadratic program.
We require $z_i\le 0$ (charging $y_i^2$) on $S$, require $z_i\ge 0$ (charging $(z_i-y_i)^2$) on all other positive rows, and keep $u_i\ge 0$, $u_i\ge z_i$ with charge $(u_i-y_i)^2$ on nonpositive rows.
Enumerating all subsets $S$ of size at most $k$ therefore takes $O(m^k)$ convex quadratic programs.
Alternatively, the at most $m$ distinct central hyperplanes $w\cdot x_i+b=0$ in $\R^{d+1}$ (after merging duplicate inputs) realize only $O(m^d)$ strict sign patterns, yielding $O(m^d)$ final convex quadratic programs (enumerable via $O(m^{d+1})$ prefix tests).
In a related approximation setting, Dey, Wang, and Xie~\cite[preprint, Algorithm~1 and Section~5.4]{DeyWX20} sort positive rows by label and, for an integer parameter $r\ge 1$, solve $O(m^r)$ convex programs over candidate missed sets consisting of a prefix of the sorted positive rows (possibly empty) plus at most $r-1$ additional missed rows; setting $r=s+1$ recovers any $s$ exact misses in $O(m^{s+1})$ convex programs, still searching over all positive indices.

Can we instead localize all possible misses to a short candidate list computed upfront, whose size depends only on $d$ and $k$ and not on $m$?
For one biased ReLU with $d\ge 1$ and $B\ge 0$, we compute in deterministic polynomial bit-tape time (with an absolute exponent independent of $d$) a list of $n=O((d+1)k)$ row indices covering every miss of every feasible fit.
Branching only on strictly realizable sign prefixes of this list with at most $k$ minus signs replaces the bases $m$ of the $O(m^k)$ and $O(m^d)$ naive searches by $C(d+1)$ and $C(k+1)$, respectively (for an absolute constant $C$), while keeping the bit-length exponent absolute.
The same list yields a convex cover of the feasible parameter set, bounding its connected components by $(C(k+1))^d$, and for each fixed $d$ and integer $K\ge 0$ we match the order $(1+K)^d$ (up to a factor depending only on $d$) for the maximum component count over instances with $B\ge 0$ and $k\le K$.
When $d$ varies on binary labels, the bound $(C(d+1))^k\tau^{O(1)}$ still has exponent $k$ on $d+1$, raising the question of whether single-ReLU training is fixed-parameter tractable in the affordable miss count $k$ (which, on binary labels, equals any nonnegative integer cutoff below the positive-row count).

\paragraph{\emph{Why Hidden Neurons Change the Picture.}}
Adding even one hidden ReLU destroys any global short miss list.
For a length-two chain of biased ReLUs without a skip connection, we construct $m$ integer points on the parabola $(j,j^2)$ labeled $1$ at cutoff $1$ ($k=1$) such that every single point can be the sole miss of a feasible fit (\Cref{subsec:mixed}).
Multi-neuron networks therefore require a different strategy.

Fixing the network architecture is also essential.
When width varies, exact training of two-layer linear-readout ReLU networks is $\NP$-hard even in fixed dimension $d=2$~\cite[Theorem~1]{FroeseH26}.
With multiple outputs and growing width, exact real-parameter training is complete for the existential theory of the reals ($\exists\mathbb{R}$) already at depth two.
This holds both for sparse three-output linear networks~\cite[Theorem~2]{AbrahamsenKM21} and for fully connected two-output ReLU networks in dimension $d=2$~\cite[Theorem~3.1]{BertschingerHJMW26}; in the latter setting, optimal weights can require arbitrarily high algebraic degree~\cite[Theorem~3.2]{BertschingerHJMW26}.

For fixed architectures over unrestricted real parameters, prior exact algorithms fall into three restricted regimes.
Arora, Basu, Mianjy, and Mukherjee~\cite[Theorem~4.1]{AroraBMM18} handle depth two of hidden width $r$ with a linear readout in time $O(2^r m^{dr}\operatorname{poly}(m,d,r))$, without tracking bit length $\tau$.
Boob, Dey, and Lan~\cite[preprint, Theorem~3.3]{BoobDL22} handle one hidden layer of width $r$ feeding a ReLU output in time $O(2^{r+1}m^{d(r+2^r-1)}\operatorname{poly}(m,d,r))$, whose sample exponent is exponential in $r$.
For deeper fixed graphs, Brand, Ganian, and Rocton~\cite[Theorem~5 and Corollary~6]{BrandGR23} achieve $m^{O(dq2^q)}\operatorname{poly}(\tau)$ time for $q$ neurons when every hidden neuron has out-degree one, leaving shared hidden neurons open~\cite[Section~7, question~2]{BrandGR23}.
Complementary polynomial-in-$m$ algorithms operate in distinct regimes---using $\ell_2$ regularization above width thresholds for fixed data rank (and fixed hidden widths/depth for parallel networks)~\cite{PilanciE20,ErgenP21}, or bounded-parameter grid discretizations with additive error $2\varepsilon$ on sample-averaged risk for fixed architecture and accuracy parameters~\cite[preprint]{BienstockMP23}.
Separately, complementary hardness and fixed-parameter studies analyze finite-precision rational parameters~\cite{DoronAradM26} and bounded integer or binary quantized data and weights~\cite{GanianSS26} (detailed in \Cref{subsec:related}).

\paragraph{\emph{Our Model and Central Question.}}
We fix an arbitrary finite simple directed acyclic network graph $G$ with $d\ge 1$ inputs, hidden ReLU or identity neurons of arbitrary out-degree, and one biased ReLU output.
Every neuron has fan-in at least one, and all weights and biases are independent unrestricted real numbers.
We study exact weak squared-loss \emph{decision}---asking whether some real parameter vector achieves sum of squared errors at most (rather than strictly below) the cutoff---in deterministic bit-tape time.
Choosing one biased ReLU output rather than a linear readout keeps the single-ReLU miss-budget structure active at the output layer, while avoiding the coupled multi-output miss sets and the cited $\exists\mathbb{R}$-hardness of growing-width multi-output architectures.
Keeping parameters unrestricted reals avoids bit-truncation artifacts, and requiring an \emph{absolute} exponent on the bit length $\tau$ (independent of $G$) prevents a graph-dependent bit exponent from hiding the sample-size exponent (since $m\le\tau$).

Direct cylindrical algebraic decomposition (CAD) across all realizable preactivation sign patterns (via \Cref{lem:sign-cells}) already decides feasibility in deterministic bit time $O_G(m^{O_G(1)}\tau^{O(1)})$ with an absolute $\tau$-exponent (\Cref{subsec:techniques}), resolving the shared-hidden-neuron question of~\cite{BrandGR23} for single biased-ReLU-output decision, but with a crude sample exponent.
Our central question is whether the sample exponent can be lowered to at most linear in the parameter count, with an absolute $\tau$-exponent, while separating the hidden and output contributions when $k$ (and the nonpositive-label count $m_{\le 0}$) are small.
We also ask how sharp these exponents are.
Because we allow a separate deterministic bit algorithm per fixed graph $G$ (unlike uniform lower bounds such as~\cite{FroeseHN22}) and avoid ETH, we test tightness using non-ETH fine-grained hypotheses.

\subsection{Our Results}
\label{subsec:results}

Write $\relu{z}=\max\{0,z\}$.
For each label $y\le 0$, subtract the unavoidable minimum loss $y^2$ from both the row's loss and the cutoff, and reject immediately if the remaining budget $B$ is negative.
When $B\ge 0$, let $k$ be the largest number of positive labels (counted with multiplicity) whose squares sum to at most $B$.
Write $\tau$ for the total input bit length and $P$ for the total number of weights and biases.

\paragraph{\emph{One Neuron.}}
A \emph{miss} means a zero prediction on a positive label.
Even when different feasible fits miss disjoint sets of examples, a single short list covers all of them simultaneously.

\begin{theorem}[Informal, restated in \Cref{thm:affordable}]
\label{ithm:affordable}
For one biased ReLU on any rational instance with $d\ge 1$ inputs and remaining budget $B\ge 0$ (after rejecting $B<0$ upfront in deterministic polynomial bit time with an absolute exponent), a deterministic polynomial bit-time algorithm with an absolute exponent independent of $d$ identifies $O((d+1)k)$ row indices containing every miss of every feasible fit.
This order is sharp: for all integers $d\ge 1$ and $k\ge 1$, some rational instance in dimension $d$ with $B\ge 0$ and affordable miss count $k$ forces every set of row indices covering all misses of all feasible fits to have size at least $(d+1)k$.
For an absolute constant $C$, exact weak squared-loss decision takes deterministic bit time
\[
\min\left\{(C(k+1))^d,(C(d+1))^k\right\}\tau^{O(1)},
\]
with an absolute bit-length exponent, even when $d$ is part of the input.
\end{theorem}

Thus allowing one miss leaves only $O(d+1)$ candidates regardless of $m$.
A single search yields both bounds: counting subsets of at most $k$ candidates gives exponent $k$, while counting strict realizable sign patterns gives exponent $d$.
The same sign-pattern cover also bounds the geometry of the feasible parameter set, and the next proposition shows that the resulting component-count order is sharp for each fixed $d$.

\begin{proposition}[Informal, restated in \Cref{prop:relu-loss-components}]
\label{iprop:components}
For one biased ReLU in a fixed positive input dimension $d$ and an integer $K\ge 0$, the maximum number of connected components of the weak squared-loss feasible parameter set over rational samples with $B\ge 0$ and $k\le K$ has order $(1+K)^d$ up to a factor depending on $d$.
\end{proposition}

\Cref{iprop:components} describes the geometry of the feasible set and does not by itself imply a decision lower bound.
When $d$ varies on binary labels, however, the problem becomes fixed-parameter intractable in the cutoff unless $\mathsf{FPT}=\mathsf{W[P]}$ (where $\mathsf{W[P]}$ is the parameterized class of problems reducing to weighted circuit satisfiability, which asks whether a Boolean circuit accepts an input with exactly $k$ ones).

\begin{theorem}[Informal, restated in \Cref{thm:relu-budget-circuit}]
\label{ithm:circuit}
For one biased ReLU on rational inputs with varying $d$, binary labels, and a nonnegative integer cutoff $k$, exact weak squared-loss decision runs in deterministic bit time $(m+1)^k\tau^{O(1)}$ (with an absolute bit exponent) and is $\mathsf{W[P]}$-complete parameterized by $k$, even on distinct binary inputs with at most three ones per row.
\end{theorem}

On binary labels, the nonnegative integer cutoff equals the affordable miss count of \Cref{def:miss-budget} until all positive rows are affordable (at which point the zero predictor accepts in polynomial time).
\Cref{ithm:circuit} therefore rules out uniform deterministic $f(k)\tau^{O(1)}$ time for any computable $f$ unless $\mathsf{FPT}=\mathsf{W[P]}$.
Rescaling the free-bias construction of Manurangsi and Reichman~\cite[Theorem~4, Proposition~5, and Appendix~A.3]{ManurangsiR18} (after the same constant-propagation, trivial-case, and monotonicity preprocessing used in \Cref{thm:relu-budget-circuit}) already yields $\mathsf{W[P]}$-hardness in the cutoff via weighted monotone circuit satisfiability (\Cref{thm:weighted-monotone}).
That rescaled construction uses inputs with entries in $\{-1,0,1,2\}$ and non-binary labels in $\{0,1,c,2c\}$, where $c=(10s)^{\ell+1}$ for a circuit of depth $\ell>0$ and $s$ wires (\Cref{prop:mr-rescaled} in \Cref{subsec:weighted}).
By contrast, Froese, Hertrich, and Niedermeier~\cite[Corollary~2 and Section~5]{FroeseHN22} proved $\Wone$-hardness in $d$ for binary labels and inputs with at most four nonzero entries, and asked whether at most three nonzero entries per input makes training fixed-parameter tractable in $d$.
Our support-three hardness is parameterized by the cutoff and leaves their $d$-parameterized question open.

\paragraph{\emph{Hidden and Output Weights.}}
For inputs $(j,j^2)$ ($j=1,\dots,m$), a hidden ReLU can compute $\relu{1-(j-i)^2}$ for any chosen $i\in[m]$, because $1-(j-i)^2$ is affine in $(j,j^2)$.
Subtracting this value from $1$ at the output ReLU and labeling all points $1$ at cutoff $1$ ($k=1$) misses only row $i$ with total loss $1$, so every example can be missed.
Instead, we localize misses separately across regions of hidden-parameter space, which yields the following bound.

\begin{theorem}[Informal, restated in \Cref{thm:mixed}]
\label{ithm:mixed}
Fix a finite simple acyclic ReLU network $G$ with $d\ge 1$ inputs, neurons of fan-in at least one, independent real weights and biases, arbitrary hidden out-degree, and one biased ReLU output of fan-in $t$.
Let $h$ count incoming edges at hidden neurons that can reach the output, and let $K_G>0$ depend only on $G$.
For rational instances with positive labels and remaining budget $B\ge 0$ (after rejecting $B<0$ upfront in deterministic polynomial bit time with an absolute exponent), exact weak squared-loss decision takes deterministic bit time
\[
K_G m^h\min\{m,1+k\}^{t}\tau^{O(1)} ,
\]
with an absolute bit-length exponent.
\end{theorem}

In the full statement, each hidden identity neuron reaching the output contributes its fan-in minus one to $h$, and for instances with $B\ge 0$ and $m_{\le 0}$ nonpositive labels, $1+k$ is replaced by $1+k+m_{\le 0}$.
Brand, Ganian, and Rocton~\cite[Theorem~5 and Corollary~6]{BrandGR23} also handle linear neurons and multiple outputs when every hidden neuron has out-degree one in time $m^{O(dq2^q)}\operatorname{poly}(\tau)$ (whose sample exponent is exponential in the neuron count $q$).
When hidden neurons are shared, they duplicate them into a tree-like expansion to obtain a lower bound on the optimal loss rather than an exact test~\cite[Propositions~8 and~9 and Theorem~10]{BrandGR23}.
By contrast, our test allows arbitrary hidden sharing on the original graph and keeps the sample exponent $h+t<P$ linear in $P$ with an absolute $\tau$-exponent independent of $G$.
For positive labels and $k\le m^\alpha$ ($0\le\alpha\le 1$), \Cref{ithm:mixed} gives sample exponent at most $h+\alpha t$.
Can one also reduce the hidden-weight exponent $h$?

\paragraph{\emph{Conditional Lower Bounds.}}
The leading sample coefficient $c^*$ (\Cref{def:coefficient}) is the infimum of real $c$ allowing deterministic bit time
\[
K_G m^{cP+o(P)}\tau^{O(1)}
\]
across a family of fixed architectures as $P$ grows.
Both the algorithm and $K_G$ may depend on $G$, whereas the $o(P)$ term and the bit exponent are common to the family.

Our first hardness assumption is a bounded-integer word-RAM variant of the affine-degeneracy conjecture (\Cref{hyp:affine-degeneracy}; see \Cref{subsec:related} for predecessors).
It assumes that for every $d_0\ge 1$, there exist an integer $d\ge d_0$ and a constant $C_d>0$ with the following property.
For every $\varepsilon>0$, no deterministic word-RAM algorithm with $O_d(\log(N+1))$-bit words decides in time $O(N^{d-\varepsilon})$ whether $N\ge d+1$ integer points in $[-N^{C_d},N^{C_d}]^d$ contain $d+1$ distinct indices whose points are affinely dependent.

\begin{theorem}[Informal, restated in \Cref{thm:affine-degeneracy,cor:affordable,thm:stable-chain}]
\label{ithm:jump}
Under \Cref{hyp:affine-degeneracy}, the leading sample coefficient $c^*$ for exact weak squared-loss decision satisfies:
\begin{enumerate}
\item For one biased ReLU (as $d\ge 1$ varies) on arbitrary rational instances (allowing negative, zero, and positive labels) with $B\ge 0$ and $k\le m^\alpha$ (for a fixed $0\le\alpha\le 1$), $c^*=\alpha$. The upper bound $\alpha$ and equality at $\alpha=0$ are unconditional, and $\alpha=1$ matches \Cref{thm:affine-degeneracy} in value (after upfront $B<0$ rejection).
\item For chains of any fixed length $L\ge 2$ of freely biased ReLUs without skip connections (only the first neuron reads the $d$ raw inputs as $d\ge 1$ varies, and each subsequent neuron reads only its predecessor), $c^*=1$ even on strictly positive integer inputs in affine general position with positive labels, $B\ge 0$, and $k=0$ (and likewise with binary labels and unrestricted $k$ after upfront $B<0$ rejection).
\end{enumerate}
\end{theorem}

The positive-label chain construction uses labels in $\{m,m+1\}$ at a positive cutoff below $m^2$ (so $k=0$).
With either label set, every real perturbation of magnitude at most $1$ in each input coordinate preserves both affine general position and mathematical feasibility (while the time lower bounds apply to the unperturbed rational instances, which have integer inputs and labels with a rational cutoff).

Our second assumption is a deterministic even-arity partitioned sum hypothesis (\Cref{hyp:partitioned-ksum}; see \Cref{subsec:related}).
It assumes that for arbitrarily large even integers $\ell\ge 4$ and every $\varepsilon>0$, no deterministic word-RAM algorithm with $O_\ell(\log(n+1))$-bit words decides in time $O(n^{\ell/2-\varepsilon})$ whether $\ell$ lists of at most $n\ge 1$ integers in $[-n^\ell,n^\ell]$ admit one choice per list summing to zero.

\begin{theorem}[Informal, restated in \Cref{cor:root-ksum-degeneracy,cor:affordable,thm:positive-sum,thm:stable-chain,thm:both-layers}]
\label{ithm:positive-sum}
Under \Cref{hyp:partitioned-ksum}, the leading sample coefficient $c^*$ satisfies:
\begin{enumerate}
\item For one biased ReLU (as $d\ge 1$ varies) on arbitrary rational labels with $B\ge 0$ and $k\le m^\alpha$ (for a fixed $0\le\alpha\le 1$), $c^*\ge\alpha/2$ (\Cref{cor:affordable}, matching \Cref{cor:root-ksum-degeneracy} in value at $\alpha=1$ after upfront $B<0$ rejection).
\item For the chains of \Cref{ithm:jump}, $c^*\ge 1/2$ on strictly positive integer inputs in affine general position, both for binary labels (unrestricted $k$ after upfront $B<0$ rejection) and for positive labels with $B\ge 0$ and $k=0$ (\Cref{thm:stable-chain}).
\item For one biased ReLU (as $d\ge 1$ varies) with unrestricted $k$ (and $B\ge 0$), strictly positive integer labels, and distinct strictly positive integer inputs (without requiring affine general position), $c^*\ge 1/2$ (\Cref{thm:positive-sum}).
\item Fix $0<\theta<1$ and $0\le\alpha\le 1$. For each integer $L\ge 1$, let $G_L$ have one freely biased hidden ReLU reading $\lfloor\theta L\rfloor+1$ raw inputs and one freely biased output ReLU reading that neuron plus $L-\lfloor\theta L\rfloor+1$ other raw inputs (hidden parameter fraction $\to\theta$). On positive labels with $B\ge 0$ and $k\le m^\alpha$,
\[
\tfrac12\left(\theta+\alpha(1-\theta)\right)\le c^*\le\theta+\alpha(1-\theta)
\]
(\Cref{thm:both-layers}; the upper bound is unconditional).
\end{enumerate}
\end{theorem}

Every upper bound in \Cref{ithm:jump,ithm:positive-sum} is unconditional.
In the two-block family, for $\alpha>0$ the lower-bound reduction uses both input blocks simultaneously, whereas at $\alpha=0$ setting the output's direct inputs to zero embeds the length-two chain and yields exact equality $c^*=\theta$ under \Cref{hyp:affine-degeneracy} even at $k=0$.

\subsection{Our Techniques}
\label{subsec:techniques}

Our algorithms rest on a two-level localization idea.
For one ReLU, deterministic hashing and leverage scores isolate all possible misses across all feasible fits in one list of size $O((d+1)k)$.
For multi-neuron networks, we first subdivide the hidden parameter space so that each region can invoke single-ReLU localization on its resolved positive rows.
Our conditional lower bounds then construct loss gadgets that turn affine degeneracy and partitioned sums into ReLU bends and discrete list-choice penalties while tracking exact bit lengths.

\paragraph{\emph{Finding Every Possible Miss (\Cref{subsec:affordable}).}}
On a missed row with $y_i>0$, the affine residual $w\cdot x_i+b-y_i$ is at most $-y_i$ and can diverge to $-\infty$ while the ReLU loss stays $y_i^2$.
In \Cref{thm:affordable}, we compute an $O((d+1)k)$ list of candidate misses deterministically for exact ReLU training as follows.
After clearing denominators upfront (\Cref{lem:clear-denominators}), when $1\le k$ is below the positive-row count, let $\lambda$ be the $(k+1)$st smallest positive label square.
We immediately keep the at most $k$ light rows with $y_i^2<\lambda$ and screen the remaining positive rows.
We index rows $0,\dots,m-1$ and use the universal modular hash family $h_{a,b}(i)=((ai+b)\bmod p)\bmod s$, with a prime $p\in(m,2m]$, $a\in\{1,\dots,p-1\}$, $b\in\{0,\dots,p-1\}$, and $s=2(k+1)$ buckets.
Any two distinct rows collide on at most a $1/s$ fraction of pairs $(a,b)$.
Fix any feasible fit and any missed screened row $i$.
Because the other screened rows have total loss at most $B<(k+1)\lambda$, the $1/s$ collision bound gives
\[
\text{mean total loss of the other screened rows in }i\text{'s bucket}
\le \frac{B}{s} < \frac{(k+1)\lambda}{s} = \frac{\lambda}{2}.
\]
Hence by Markov's inequality, on more than half the maps, the total loss of the other screened rows in $i$'s bucket is below $\lambda$ (so every such row has loss below $\lambda$; since every screened row has $y_j^2\ge\lambda$, it cannot be missed and is therefore active, so its affine residual equals its ReLU residual).

On each such map, row $i$'s squared affine residual (at least $\lambda$) exceeds half the squared norm of the bucket's affine residual vector.
Every affine residual vector lies in the column space of the matrix with rows $(x_j^\top,1,-y_j)$ restricted to the bucket (dimension at most $d+2$).
Let $\Pi$ be the orthogonal projector onto that subspace (\Cref{thm:linear-facts}), with row $i$'s leverage score $\Pi_{ii}$ indexed by its position within the bucket.
Since row $i$'s squared affine residual exceeds half the bucket's squared affine residual norm, we have $\Pi_{ii}>1/2$.
We can therefore mark rows with $\Pi_{ii}>1/2$ without knowing the fit.
Each bucket's leverage scores sum to at most $d+2$, so each map marks at most $2s(d+2)$ rows; keeping rows marked on a strict majority of maps adds at most $4s(d+2)=O((d+1)k)$ candidates.
We test $\Pi_{ii}>1/2$ exactly via unconstrained convex quadratic programming (\Cref{thm:exact-qp}) in deterministic polynomial bit time with an absolute exponent.
For sharpness (for $k\ge 1$), placing $k$ copies of the origin and of each coordinate unit vector (all labeled $1$, cutoff $k$) forces all $(d+1)k$ indices into any covering list.

The same bucket-and-leverage idea also yields a non-constructive count linear in the outlier-count parameter in the general subspace setting of approximate Tukey regression.
Over an $r$-dimensional subspace $V\subseteq\R^m$, for an outlier-count parameter $b_0\ge 2$ and failure probability $\delta\in(0,1)$, Clarkson, Wang, and Woodruff~\cite[full version, Theorems~4.1 and~4.3]{ClarksonWW19} identify large coordinates via a deterministic $O(rb_0^2)$ list and a randomized $\widetilde O(rb_0\log(1/\delta))$ list.
For $r=\dim(V)\ge 1$, threshold $T>0$, and integer $b_0\ge 2$, call a coordinate $i\in[m]$ \emph{admissible} if some $v\in V$ satisfies $|v_i|\ge T$, has at most $b_0$ coordinates of magnitude at least $T$, and has squared norm at most $b_0T^2$ on the remaining coordinates with $|v_j|<T$.
Suppose we assign $[m]$ independently and uniformly to $b_0$ buckets, restrict $V$ to each bucket's coordinates, and mark every coordinate whose diagonal entry in the orthogonal projector onto this restricted subspace is at least $1/6$ (analogous to the $1/2$ leverage-threshold rule above).
Combining the random-bucketing isolation estimate in the proof of~\cite[full version, Theorem~4.3]{ClarksonWW19} with this leverage marking and linearity of expectation (cf.\ Li, Woodruff, and Wu~\cite[Section~7.3, proof of Lemma~7.16]{WoodruffEtAl26}) yields a non-constructive $60rb_0$ upper bound on the number of admissible coordinates (\Cref{prop:isolation-miss-count}).
For heavy ReLU misses (with $k\ge 1$ and at least $k+1$ positive labels), taking $V$ to be the positive-row affine-residual subspace with $r\le d+2$, $T=\sqrt{\lambda}$, and $b_0=3k$ makes every missed heavy row admissible, while the at most $k$ light rows are counted separately.

\paragraph{\emph{Two Counts for One Search (\Cref{subsec:affordable}).}}
Branching on the sign of each candidate's preactivation combines the affine-order branching of Queiroz, Humes Jr., and J\'udice~\cite[Sections~2.1 and~4]{QueirozHJ04} and Arora, Basu, Mianjy, and Mukherjee~\cite[Theorem~4.1]{AroraBMM18} with the miss-subset search of Dey, Wang, and Xie~\cite[preprint, Proposition~1 and Algorithm~1]{DeyWX20}.
We run one depth-first search over strictly realizable sign prefixes of the $n\le 49(d+1)k$ candidates containing at most $k$ minus signs.
Every feasible fit is captured: decreasing the bias slightly makes all nonpositive candidate preactivations strictly negative while keeping all positive ones positive, and every minus sign corresponds to a miss (at most $k$ in total).

At each complete pattern, we relax strict signs to weak signs, enforce $z_i\ge 0$ on unlisted positive rows, and fold all nonpositive rows into auxiliary variables $u_i\ge 0$ and $u_i\ge z_i$.
We then solve one exact convex quadratic program in deterministic polynomial bit time with an absolute exponent via Kozlov, Tarasov, and Khachiyan~\cite{KozlovTK80} (also Del Pia~\cite[Section~4, Theorem~3]{DelPia23}; \Cref{thm:exact-qp}).
When $n=0$, there is only the empty pattern; for $n>0$, at every prefix length (including zero), the number of retained patterns is bounded simultaneously by
\[
\min\left\{2\sum_{j=0}^d\binom{n-1}{j},\quad \sum_{j=0}^k\binom{n}{j}\right\},
\]
where the first term counts strict sign patterns of central hyperplanes after merging duplicate inputs~\cite[Lemmas~2.1 and~2.2(4)]{BaldiV19} and the second counts choices of at most $k$ minus positions.
Applying the subset-counting bound (\Cref{lem:subsets}) to $n\le 49(d+1)k$ cancels $d$ up to a factor of two in the first bound and cancels $k$ in the second, yielding both $(C(k+1))^d\tau^{O(1)}$ and $(C(d+1))^k\tau^{O(1)}$ from one traversal.

\paragraph{\emph{Counting Components (\Cref{subsec:components}).}}
When $B\ge 0$, projecting each final convex test (with its loss constraint) onto $(w,b)$ covers the feasible set by at most $(C(k+1))^d$ convex subsets, immediately bounding its connected components (\Cref{lem:component-upper}).
For the matching $\Omega_d((1+K)^d)$ lower bound (\Cref{prop:relu-loss-components}), we adapt the coordinate construction of Auer, Herbster, and Warmuth~\cite[Theorem~3.4]{AuerHW95} and Safran and Shamir~\cite[supplement, Appendix~C, Theorem~6]{SafranS16} to create $n\ge 2$ separated minima per axis that survive a shared free bias.
We first build a one-dimensional ReLU loss $\widehat\phi(v)=\sum_{i=1}^n(\relu{x_i-v}-\widehat Y_i)^2$ on $n$ dyadic knots $x_1<\dots<x_n$ with $x_0=0$ and positive dyadic targets $\widehat Y_i$.
On each interval $[x_{i-1},x_i]$, completing the square gives a strict minimum value in $[\widehat C,\widehat C+1/(64d))$ (for a baseline $\widehat C$) attained at the midpoint, whereas every knot and every point outside $(0,x_n)$ incurs loss at least $\widehat C+1$.
We then place axis inputs $(1+x_i\varepsilon)^{-1}e_j$ with scaled targets $\varepsilon\widehat Y_i$ along each coordinate axis $e_j$ (the $j$th standard basis vector) at scale $\varepsilon=1/(10^6 X^4)$ for $X=2dn^2$, and add an origin row labeled $1$ to pin the shared bias $b$ within $3\varepsilon X$ of $1$.
Write $v_j=(-w_j/b-1)/\varepsilon$ and $r_{ij}=b(1+x_i\varepsilon)^{-1}\relu{x_i-v_j}-\widehat Y_i$ for $i\in[n]$ and $j\in[d]$.
Whenever $b>0$, $|b-1|\le 3\varepsilon X$, and every scaled axis residual satisfies $|r_{ij}|\le 3X$ (in particular, at all feasible points and all $n^d$ midpoint witnesses), the $\varepsilon^{-2}$-rescaled loss on the axis rows (excluding the origin row), $\sum_{j,i}r_{ij}^2$, differs from $\sum_j\widehat\phi(v_j)$ by less than $1/64$; this separates the $n^d$ midpoint witnesses from every knot boundary and yields exactly $n^d$ pairwise disjoint convex connected components.

\paragraph{\emph{Encoding a Circuit (\Cref{subsec:weighted}).}}
For \Cref{thm:relu-budget-circuit}, letting $m_+$ denote the number of positive rows, membership in $\mathsf{W[P]}$ follows for $k<m_+$ by guessing at most $k$ missed positive rows (padded with $k$ dummy bits to exact weight $k$) and simulating the polynomial-time convex QP verifier by uniform circuits~\cite[Theorem~6.13]{AroraB09} (while $k\ge m_+$ uses a trivial weight-$1$ yes-circuit).
For hardness, we reduce weighted monotone circuit satisfiability~\cite[author version, Corollary~3.6]{AbrahamsonDF95}, adapting the false-wire induction of Manurangsi and Reichman~\cite[Theorem~4 and Appendix~A.3]{ManurangsiR18} and Goel, Klivans, Manurangsi, and Reichman~\cite[full version, Theorem~11]{GoelKMR21} so that all rows are distinct binary vectors with at most three ones and binary labels.
Each circuit input has one positive charge row (missed at cost $1$ to set the input true).
We replicate the gate and calibration gadgets $4096(k+1)$ times using disjoint private coordinates for the gate, auxiliary, and calibration wires, while gate-test rows still read the shared input coordinates for circuit-input predecessors (and the group's private coordinates for internal-gate predecessors).
Any fit of loss below $k+1$ therefore achieves error below $1/64$ on every row of at least one group.

Within that low-error group, three calibration rows give $|b-1|\le 3/64$ (in particular $b\ge 61/64$).
Each circuit input $i$ has a shared weight $u_i$ on its label-$1$ charge row and is decoded as true when $b+u_i\le 0$.
Each gate or auxiliary wire $j$ has paired weights $(v_j,u_j)$ on a label-$1$ wire-pair row (preactivation $b+v_j+u_j$), yielding $|b+v_j+u_j-1|\le 1/64$ and hence (together with $|b-1|\le 3/64$) $|v_j+u_j|\le 4/64$.
Induction over false wires (starting from $b+u_i>0$, hence $-u_i\le b$, on false inputs) then proves $-u_g\le 10/64<b$ on every false gate $g$; if the output gate $o$ were false, this would contradict a zero-label output row on $o$ that forces $-u_o\ge b-1/64\ge 60/64$.

Conversely, for an accepting assignment of weight at most $k$ (with wire values $z_j\in\{0,1\}$), define inductive offsets $E_i=0$ on inputs and $E_g=E_a+E_d+2$ on a gate with predecessors $a,d$, and let $H_{\mathrm{circ}}=E_o+3$.
Setting $b=1$, $u_j=E_j-H_{\mathrm{circ}}z_j$ on every circuit wire $j$, $v_g=-u_g$ on each gate $g$, and $v_p=-u_a-1$, $u_p=u_a+1$ on each OR gate's auxiliary wire $p$ (for first predecessor $a$) gives zero squared error on all gate, wire-pair, output, calibration, and label-balancing rows (extra private-coordinate rows equalizing positive and zero-label counts), while incurring squared loss exactly $1$ per true input.

\paragraph{\emph{Localizing After a Hidden Layer (\Cref{sec:algorithm}).}}
We first normalize hidden vertices in topological order (\Cref{subsec:searches}).
Following the positive-rescaling invariance of Neyshabur, Salakhutdinov, and Srebro~\cite[Section~2]{NeyshaburSS15}, we fix one nonzero incoming parameter of each hidden ReLU $v$ of fan-in $d_v$ to $\pm 1$, leaving $d_v$ free coordinates (or $0$ if all vanish).
Unlike the outgoing single-child normalizations of Arora, Basu, Mianjy, and Mukherjee~\cite[Appendix~C, (C.1)]{AroraBMM18}, Boob, Dey, and Lan~\cite[preprint, Observation~1]{BoobDL22}, and Brand, Ganian, and Rocton~\cite[Lemma~1]{BrandGR23}, incoming normalization allows arbitrary fan-out.
(In \Cref{lem:both-layers-reduction}, where the hidden ReLU has one child, we use that outgoing normalization to fix the readout weight to $\pm 1$ and absorb its magnitude into the incoming weights and bias.)
Following Abrahamsen, Kleist, and Miltzow~\cite[Observation~4 and Section~3.2.3]{AbrahamsenKM21}, transferring the bias of each hidden identity neuron $v$ of fan-in $d_v$ to its children and scaling by a nonzero incoming weight leaves $d_v-1$ free coordinates (or $0$ if all incoming weights vanish).
Across finitely many \emph{charts} (each fixing a normalized pivot or all-zero case at every hidden neuron on the output-reaching subgraph), depending only on $G$, this leaves at most $h$ hidden coordinates.

Before subdividing, note that our fixed-degree sign-cell enumeration (\Cref{lem:sign-cells}, built on Collins's cylindrical algebraic decomposition~\cite[Sections~2--3]{Collins75}) already yields an $O_G(m^{O_G(1)}\tau^{O(1)})$ baseline test with an absolute $\tau$-exponent.
After clearing denominators (\Cref{lem:clear-denominators}), fix one normalized chart.
For each choice of a linear piece ($0$ or the identity) at every earlier hidden ReLU---called a \emph{mask}---each neuron's preactivation on each row is a polynomial in the free chart parameters; \Cref{lem:sign-cells} enumerates all realized sign vectors of these $O_G(m)$ masked hidden and output preactivation polynomials.
Treating zero-sign preactivations consistently (say as inactive, since $\relu{0}=0$ matches both pieces) associates each realized sign vector with a single loss-minus-cutoff polynomial of degree $O_G(1)$ and $O_G(\tau)$-bit coefficients, constructible in $O_G(m\tau^{O(1)})$ bit time by the arithmetic of \Cref{subsec:searches}.
Rerunning \Cref{lem:sign-cells} on the preactivation polynomials together with this loss-minus-cutoff polynomial checks whether any realized cell satisfies both that sign vector's signs and loss at most the cutoff.

To achieve the sharper $m^h\min\{m,1+k+m_{\le 0}\}^t$ bound of \Cref{thm:mixed}, we build a deterministic polynomial-partitioning subdivision (\Cref{loc:subdivision} in \Cref{subsec:partition}) taking a list of input polynomial tests in a graph-dependent dimension $r$.
For a sufficiently large graph-dependent integer $R\ge 2$, the subdivision covers $\R^r$ by at most $R^{r+1}$ closed semialgebraic regions such that on each region at most a $1/R$ fraction of the input tests conflict (take both strict signs on the region); for each region, it retains those conflicting tests and assigns a valid weak sign to all others.
Existence follows from Guth's partitioning theorem~\cite[Theorem~0.3]{Guth15} and the Solymosi--Tao component bound~\cite[Appendix~A, Theorem~A.1]{SolymosiT12} (\Cref{thm:partition-import}).
Fix any shift bound $\varepsilon>0$.
To count repeated tests separately, we process the nonconstant tests in order and maintain the nonempty real zero sets of the complex irreducible factors of the shifted tests seen so far, picking one representative point from each set.
For the current test $f$, we pick a constant $\eta\in(0,\varepsilon)$ outside the finitely many values that $f$ takes at those representative points and replace $f$ by $f-\eta$.
Factoring $f-\eta$ over $\mathbb{C}$ then ensures that every nonempty real zero set among its irreducible factors is distinct from all earlier ones.
Letting $\varepsilon\to 0$, we normalize the resulting partition polynomials to unit coefficient norm, pass to a convergent subsequence by compactness, and take the closures of the complementary components (which adds no new strict-sign conflicts by continuity).

To find such a cover deterministically, we adapt the sampling-and-elimination method of Agarwal, Aronov, Ezra, and Zahl~\cite[full version, Theorem~3.3 and Lemma~3.4]{AgarwalAEZ21}.
We introduce a parameterized degree-$\le D$ partition polynomial (for graph-dependent $D$), retain the sign-vector cells on which it is nonzero, and consider every assignment of those cells to at most $R^{r+1}$ labeled groups (whose spatial closures cover $\R^r$ whenever the partition polynomial is nonzero).
Using fixed-shape quantifier elimination (\Cref{lem:fixed-qe-eval}) and fixed-degree sign-cell enumeration (\Cref{lem:sign-cells}, built on Collins~\cite{Collins75}, Wilson~\cite{Wilson14}, and Thom's lemma~\cite{CosteR88}), we enumerate all conflict subsets that a short sample realizes simultaneously across these groups as the nonzero partition coefficients vary.
We select a coefficient vector whose sample conflict fraction is at most $1/(3R)$ on every group and encode it by a bounded-size defining formula so coefficient bit lengths remain $O_G(\tau)$ across levels of the subdivision tree.
To keep the sample short deterministically (length $O_G((\log(2m))^4)$), we merge samples in a binary tree as in Bagchi, Chaudhary, Eppstein, and Goodrich~\cite[author manuscript, Observations~3.1 and~3.2]{BagchiCEG07}, derandomizing each merge over degree-$<2q_0$ polynomials modulo a prime of size $O_G((\log(2m))^5)$ (whose evaluations are $2q_0$-wise independent) via a $2q_0$-th central moment bound for a graph-dependent integer $q_0$.

Putting $s=\min\{m,1+k+m_{\le 0}\}$, we run the hidden subdivision tree (\Cref{lem:subdivision-tree}) until at most $s$ hidden tests remain unresolved (or use a single leaf directly when $h=0$).
On each hidden leaf, every resolved positive row has a fixed polynomial output preactivation whose coefficients form a lifted input vector for a single biased ReLU of $G$-bounded dimension.
Invoking \Cref{thm:affordable} returns $O_G(k)$ candidate misses among those resolved positive rows (empty if none exist); as in Dey, Wang, and Xie~\cite[preprint, Section~5.3]{DeyWX20}, we fold all other resolved positive rows into one unrectified squared-residual sum polynomial (tight on every feasible fit in that hidden leaf).
A second subdivision tree in the joint $(h+t+1)$-dimensional space then resolves the $O_G(s)$ remaining rows (candidates, unresolved rows, and nonpositive rows).
Each leaf is tested via \Cref{lem:sign-cells} by conjoining its $O_G(1+\log(2m))$ inherited region-constraint formulas (each a Boolean combination of $O_G(1)$ comparisons of $O_G(\tau)$-bit polynomials) with the loss-cutoff comparison, yielding a Boolean combination of $O_G(1+\log(2m))$ comparisons.
Multiplying the two tree-size bounds $O_G((m/s)^{h+1})$ and $O_G(s^{h+t+2})$ across the graph-dependent number of charts gives $O_G(m^h s^t\cdot ms)$ total nodes via
\[
(m/s)^{h+1}s^{h+t+2}=m^h s^t\cdot ms;
\]
multiplying by the per-node cost $O_G((1+\log(2m))^{O_G(1)}\tau^{O(1)})$ and absorbing $ms\cdot m\le\tau^3$ (after converting polylogarithmic factors via \Cref{lem:log-power}) into $\tau^{O(1)}$ yields \Cref{thm:mixed}.

\paragraph{\emph{Detecting Affine Dependence and Transferring the Exponent (\Cref{subsec:affine-degeneracy,subsec:affine-training,subsec:ksum-transfer,subsec:budget-tuning}).}}
To prove \Cref{thm:affine-degeneracy}, we adapt the shifted-copy idea of Munteanu, Omlor, and Phillips~\cite[proofs of Theorems~6 and~8]{MunteanuOP26} from halfspace discrepancy to squared loss.
Cofactor expansion (\Cref{lem:minor-kernel,lem:shift-direction}) ensures every affinely dependent $(d+1)$-tuple of integer points in $[-U,U]^d$ (for an integer $U\ge 1$) lies on a hyperplane $n\cdot x+b_0=0$ with nonzero integer normal $n$ and integer bias $b_0$ satisfying $\|(n,b_0)\|_\infty\le H=d!U^d$.
Taking $v=(1,J,\dots,J^{d-1})$ with $J=2H+1$ guarantees $|n\cdot v|\ge 1$ for every such $n$, letting us normalize any such witness to $(w,b)=(n,b_0)/(n\cdot v)$ with $w\cdot v=1$, $\|w\|_\infty\le H$, and $|b|\le H$.

At each of the $N$ input points $x_i$, we place three rows $x_i-\rho v,x_i,x_i+\rho v$ with labels $A,-2A,A$, and we add two calibration rows at $Mv$ and $2Mv$ with labels $M$ and $2M$ (for a large positive integer $M$).
Here we set $\rho=1/(2\|v\|_1(d+1)d!U^d)$ (so $0<\rho\le 1/2$) and $R=dUH$, which bounds $|w\cdot x_i|$ and $|b|$ for any normalized witness (and thus $2R+1$ bounds its preactivations on the shifted rows).
We then set $Q=3N(2R+1)^2+2R^2$ (dominating the sum of squared predictions on all $3N$ triple rows plus the squared residuals on both calibration rows) and $A=2Q/\rho$.
For any parameters $(w,b)\in\R^d\times\R$, expanding the squared loss subtracts $2A$ times the second difference $\relu{z_i-\rho\eta}-2\relu{z_i}+\relu{z_i+\rho\eta}=\relu{\rho|\eta|-|z_i|}$, where $z_i=w\cdot x_i+b$ and $\eta=w\cdot v$.
The two calibration rows pin $\eta\approx 1$, so each point near the hyperplane saves at most $\approx 2A\rho$.
Setting the cutoff to require slightly fewer than $d+1$ savings forces at least $d+1$ distinct indices with $|w\cdot x_i+b|<\rho\eta$, which cofactor bounds (\Cref{lem:near-vanishing}) force to be affinely dependent.

To reduce partitioned $\ell$-SUM (\Cref{hyp:partitioned-ksum}) to affine degeneracy in dimension $\ell-1$, we first encode each entry's list index as a base-$(\ell+1)$ digit following Randolph~\cite[Appendix~A.1]{Randolph24} so that $\ell$ distinct tagged integers sum to zero exactly when they come one from each list with original sum zero.
We then map each tagged integer $u$ along Erickson's skipped moment curve $u\mapsto(u,u^2,\dots,u^{\ell-2},u^\ell)$~\cite[author version, Lemma~2.1]{Erickson99}, where $\ell$ distinct points are affinely dependent exactly when their parameters sum to zero (\Cref{lem:ksum-to-ad,cor:root-ksum-degeneracy}).

Our general exponent-transfer lemma (\Cref{loc:transfer}) and dual-source wrapper (\Cref{lem:ad-transfer}) simulate any deterministic bit-tape solver on a word RAM (\Cref{lem:tm-to-word-ram}).
Suppose a source problem with parameter $j$, size $n$, and conditional word-RAM time lower-bound exponent $\beta j$ reduces to a graph of $P_j$ parameters with sample size $m=O_j(n^s)$ and construction time $\widetilde O_j(n^s)$, where $s\ge 1$ is independent of $j$ (distinct from $s$ in the subdivision overview above) and $\lambda_0=\lim_{j\to\infty} P_j/j>0$.
Then $c^*\ge\beta/(s\lambda_0)$.

For $\alpha>0$, we tune the miss budget to $k\le m^\alpha$ (\Cref{cor:affordable}) using the integer version of \Cref{thm:affine-degeneracy}: multiplying all inputs by $D_\rho=1/\rho$ clears denominators, scales the witness to $(\rho w,b)$, and with $M>R$ lets us pad the $m_0=3N+2$ rows with zero-label copies of $-D_\rho Mv$, on which $(\rho w)\cdot(-D_\rho Mv)+b=-M+b<0$ so the witness predicts $0$.
For any rational $0<r\le\alpha$, choosing a power-of-two sample size $m\in[m_0^{1/r},2m_0^{1/r})$ adds only label-$0$ rows and thus forces $k\le m_0\le m^r\le m^\alpha$ with sample blowup $m=O_{d,r}(N^{1/r})$; applying this transfer bound with $s=1/r$ and $\lambda_0=1$ (and $\beta=1$ under \Cref{hyp:affine-degeneracy}, or $\beta=1/2$ under \Cref{hyp:partitioned-ksum}) yields $c^*\ge r$ (or $r/2$), and letting $r\uparrow\alpha$ yields $c^*\ge\alpha$ (or $\alpha/2$).

\paragraph{\emph{Calibrating a Chain with Binary and Positive Labels (\Cref{subsec:stable-chain}).}}
Keeping the affine-degeneracy reductions grouped together before turning to the scalar-list-loss reductions of \Cref{subsec:positive-labels,subsec:both-layers}, we next sketch \Cref{thm:stable-chain}.
For binary labels, we replace each signed triple by two rows labeled $0$ at $x_i$ and one row labeled $1$ at each shift $x_i\pm\rho v$; expanding around $1/2$ again subtracts the second difference.
Clipping predictions to $[0,1]$ never increases loss, and any ReLU chain clipped to $[0,1]$ is either constant or an affine ramp between two plateaus (\Cref{lem:clipped-chain}).

To calibrate the ramp slope using only binary labels and inputs in stable affine general position, we perturb the rows along a finite moment curve following Emiris and Canny~\cite[author version, Section~4, (1)]{EmirisC95} (\Cref{lem:chain-perturbation}) so that every ordered $(d+1)\times(d+1)$ augmented determinant sign survives arbitrary $\ell_\infty$ perturbations of magnitude at most $1$.
We then place long blocks of $K$ nearby rows (with $16\mid K$) whose binary labels $y_i\in\{0,1\}$ repeat period-$16$ patterns of prescribed means $p$ around $d+4$ calibration sites.
Write $F_i$ for the clipped chain prediction on row $i$ of such a block (with nonconstant form $F(x)=l+\relu{w\cdot x+b}-\relu{w\cdot x+b-(u-l)}$ for plateau values $0\le l<u\le 1$).
By the Schoenberg--Whitney crossing bound~\cite[corollary to Theorem~1]{SchoenbergW51} (with Gantmakher--Krein alternating minors~\cite[pp.~465--466]{GantmakherK37} for ties), for every real threshold $t$, the strict superlevel set $\{i\in[K]:F_i>t\}$ switches membership at most $d$ times along the block's index order.
When $F$ is nonconstant and $l\le t<u$, this set consists of the indices $i\in[K]$ whose inputs lie in the open halfspace $\{x\in\R^d:w\cdot x+b>t-l\}$.

Since $16\mid K$, we have $\sum_{i=1}^K(y_i-p)=0$ and $\sum_{i=1}^K(y_i-p)^2=Kp(1-p)$, giving $\sum_{i=1}^K(F_i-y_i)^2=\sum_{i=1}^K(F_i-p)^2+Kp(1-p)-2\sum_{i=1}^K F_i(y_i-p)$.
Each strict superlevel set is a union of at most $d+1$ contiguous index intervals $I$.
On every complete period-$16$ subblock of such an interval $I$, the centered labels $y_i-p$ sum to $0$, leaving at most $15$ terms with $|y_i-p|\le 1$ and hence $|\sum_{i\in I}(y_i-p)|\le 16$.
Writing each $F_i\in[0,1]$ as a sum of positive level increments (empty if $F_i=0$) therefore bounds $|\sum_{i=1}^K F_i(y_i-p)|\le 16(d+1)$, so the cross-term saving $2\sum_{i=1}^K F_i(y_i-p)$ is at most $32(d+1)=O(d)$ independently of $K$.

Choosing $K=O_d(N)$ forces a representative row in each block to have clipped prediction $F_i$ close to that block's label mean $p$, bounding $\|w\|_1$ and pinning the directional slope $\eta=w\cdot v$ tightly enough that the second-difference cutoff separates degenerate from non-degenerate instances.
Shifting all labels (and, in the completeness witness, the second neuron's bias) upward by $m$ produces labels in $\{m,m+1\}$ with a positive cutoff below $m^2$ (hence $k=0$), yielding $c^*=1$ under \Cref{hyp:affine-degeneracy} and $c^*\ge 1/2$ under \Cref{hyp:partitioned-ksum} via \Cref{lem:ad-transfer} (together with \Cref{thm:mixed} for $c^*\le 1$).

\paragraph{\emph{Encoding Lists by Positive Labels and Combining Two Input Blocks (\Cref{subsec:positive-labels,subsec:both-layers}).}}
To prove \Cref{thm:positive-sum} (one biased ReLU, strictly positive integer data), we construct a scalar one-list loss $F(x)=\sum_{(h,y)}(\relu{x-h}-y)^2$ with positive integer labels (\Cref{loc:one-list}, extending the two-minima gadget of Dey, Wang, and Xie~\cite[preprint, Section~5.2, Fig.~4]{DeyWX20}).
Its minima are exactly the distinct entries (with smallest entry $a_1$) of a given nonempty sorted list of integer multiples of a positive integer $g_0$ divisible by $16$.
Starting from the initial knot-label pair $(h,y)=(a_1-H_0,H_0)$ with an integer offset $H_0\ge 1$, each gap $[a,a']$ between consecutive distinct entries $a<a'$ of length $\Delta=a'-a$ adds two terms with integer knots $a+3\Delta/8$ and $a+5\Delta/8$.
Their positive integer labels are chosen so that completing squares raises the baseline, creates a gap barrier of at least $\Delta^2/8$ on the middle subinterval $[a+3\Delta/8,a+5\Delta/8]$, and shifts the rightmost quadratic minimum from $a$ to $a'$ while preserving all earlier minima.
Embedding $\ell$ signed lists on the zero-sum hyperplane (using the bias as one coordinate and one calibration weight $\eta\approx 1$ scaling all knots) and translating into the positive orthant gives $P=\ell$ and $c^*\ge 1/2$ under \Cref{hyp:partitioned-ksum}.

Finally, for the two-input-block trade-off (\Cref{thm:both-layers}), at $\alpha=0$ we pad the length-two positive-label chain of \Cref{thm:stable-chain} with zero direct inputs (\Cref{lem:both-layers-alpha0}), giving $c^*\ge\theta$ (hence $c^*=\theta$ together with \Cref{thm:mixed}) under \Cref{hyp:affine-degeneracy} and $c^*\ge\theta/2$ under \Cref{hyp:partitioned-ksum}.
For $\alpha>0$, fix positive integers $p,q$ with $q/p<\alpha$ and take $\ell$ source lists of at most $n$ integers each (as in \Cref{hyp:partitioned-ksum}).
For the graph $G_L$ of \Cref{ithm:positive-sum} with $L$ chosen from $\ell,p,q,\theta$, \Cref{lem:both-layers-reduction} partitions these lists into $D\approx\theta L$ hidden groups of up to $p$ lists (each group list of sums having size $\le n^p$) and $R\approx(1-\theta)L$ direct output groups of up to $q$ lists (each group list having size $\le n^q$).
Direct groups use the positive-label scalar list loss of \Cref{loc:one-list}.
Hidden groups use shifted triples raised by a large offset $J_0$ so that all labels stay positive.

Absorbing the magnitude of the hidden readout weight $v$ into the hidden bias and weights replaces $v\relu{t}$ by $\sigma_{\mathrm{out}}\relu{|v|t}$ with readout sign $\sigma_{\mathrm{out}}\in\{-1,+1\}$ (setting all hidden parameters to $0$ and $\sigma_{\mathrm{out}}=+1$ when $v=0$).
Write $b$ for the normalized hidden bias, $w_i$ for the weight on hidden group $i$'s indicator coordinate $x_i$, $\eta$ for the weight on the hidden offset coordinate $x_0$, and $\zeta$ for the weight on the direct-output offset coordinate $z_0$.
Each direct-group knot-label pair $(h,y)$ sets its group indicator coordinate $z_j=1$ and $z_0=-h$ with label $y$, while each triple at entry $a$ of hidden group list $i$ sets $x_i=1$ and $x_0=\varepsilon(-a+\nu\rho)$ ($\nu\in\{-1,0,1\}$) with labels $J_0+A,J_0-2A,J_0+A$, where $\varepsilon,\rho>0$ are the construction's scale and shift and $A=1/(2\varepsilon\rho)$.
Writing $X_i=(b+w_i)/\varepsilon$ makes the hidden preactivation on the triple equal $\varepsilon(X_i-\eta a+\nu\rho\eta)$; since $2A\varepsilon=\rho^{-1}$, on any fit of loss at most the cutoff $\gamma$ (where $J_0$ keeps the output ReLU active on every triple), each triple contributes a signed second-difference saving $\sigma_{\mathrm{out}}\rho^{-1}\relu{\rho|\eta|-|X_i-\eta a|}$.

Only the direct-list rows fit the miss budget: when all source lists are nonempty and the longest original list length $n_*$ satisfies $n_*\ge\lfloor(2R)^{1/(p\alpha-q)}\rfloor+1$ (smaller inputs are decided directly), padding to $m\ge n_*^p$ keeps $k\le 2Rn_*^q<n_*^{p\alpha}\le m^\alpha$.
The cutoff (via the hidden-group triples and direct-group lower bounds) forces $\sigma_{\mathrm{out}}=+1$; four calibration rows on the two scalar offset coordinates alone bound both the knot scale $\zeta$ and the shift scale $\eta$ close to $1$; and one sum-check row enforces that the recovered integer entries sum to zero.
Applying \Cref{loc:transfer} under \Cref{hyp:partitioned-ksum} with sample-blowup parameter $s=p$, $\beta=1/2$, and $P/\ell\to 1/(p\theta+q(1-\theta))$ gives
\[
c^*\ge\frac{p\theta+q(1-\theta)}{2p}=\frac12\left(\theta+\frac{q}{p}(1-\theta)\right);
\]
letting $q/p$ approach $\alpha$ from below yields $c^*\ge\frac12(\theta+\alpha(1-\theta))$, matching \Cref{thm:mixed} up to a factor of two.

\subsection{Other Related Work}
\label{subsec:related}

Our upper bounds connect ReLU regression to the cost of missed positive examples, while our lower bounds relate to loss rescaling, convex reformulations, real-algebraic complexity, and fine-grained hypotheses.

\paragraph{\emph{Large Residuals and Missed Examples.}}
In approximate Tukey regression over an $r$-dimensional subspace $V\subseteq\R^m$ ($r\ge 1$) with threshold $T>0$ and integer outlier-count parameter $b\ge 2$ (written $b_0$ in \Cref{subsec:techniques}), combining the random-bucketing isolation estimate in Clarkson, Wang, and Woodruff~\cite[full version, Theorem~4.3]{ClarksonWW19} with leverage marking and linearity of expectation bounds the number of admissible coordinates (defined in \Cref{subsec:techniques}) non-constructively by $60rb$.
In \Cref{prop:isolation-miss-count} (\Cref{subsec:affordable}), for $d\ge 1$, $B\ge 0$, $k\ge 1$, and at least $k+1$ positive labels, we verify that this $60rb$ bound with $r\le d+2$, $T=\sqrt{\lambda}$ (where $\lambda$ is the $(k+1)$st smallest positive label square), and $b=3k$ (plus at most $k$ light misses) recovers the non-constructive $O((d+1)k)$ order on possible ReLU misses.
By contrast, \Cref{thm:affordable} computes such a list deterministically while relating affine residuals to post-ReLU loss.

In the robust-coreset literature (writing $m$ for the outlier count rather than the sample size), In, Li, Woodruff, and Wu~\cite[Definition~4.2, Algorithms~1 and~3, and Theorem~4.1]{InLWW25} use repeated uniform sampling to construct an $(\varepsilon,m)$-robust coreset---a weighted subset approximating the objective within factor $1\pm\varepsilon$ after trimming $m$ outliers---with probability at least $0.99$.
Its size is $O((Sm/\varepsilon)\log(Sm/\varepsilon))+Q$, where $S$ is the total sensitivity (the sum of maximum per-point relative contributions), $\varepsilon\in(0,1/2)$ is the accuracy, and $Q$ is the non-robust (vanilla) coreset size.
Li, Woodruff, and Wu~\cite[Section~7.3, proof of Lemma~7.16, Algorithm~4, and Theorem~7.19]{WoodruffEtAl26} bound the number of contributing terms (points that can exceed the outlier-trimmed error threshold) by $20Sm/\varepsilon$ via expected marks and apply frequency thresholding across $\Theta(m\log(Sm/\varepsilon))$ rounds to remove the log factor and reach coreset size $O(Sm/\varepsilon)+Q$.

A related short-list idea appears in geometric optimization.
For covering distinct sites in $\R^3$ by a closed unit ball with $q$ optimal misses, Petru\v{c}e\c{n}a~\cite[Lemma~3.2 and Theorem~3.3]{Petrucena26} finds a reference ball missing at most $4q$ sites without knowing $q$; if that reference ball is suboptimal, one of its misses lies on the boundary of some optimal ball (giving candidate boundary sites for a deterministic real-RAM search).
By contrast, our list must contain every miss of every feasible fit.

\paragraph{\emph{The Scale of the Loss.}}
Froese, Hertrich, and Niedermeier~\cite[discussion after Corollary~2]{FroeseHN22} observe that multiplying all parameters and labels of a single ReLU by $c>0$ scales residuals by $c$ and the loss by $c^2$, making the target loss arbitrarily small.
Scaling the cutoff by $c^2$ multiplies both the remaining budget $B$ and every label square by $c^2$, leaving the affordable miss count $k$ invariant.

Rescaling the circuit reduction of Manurangsi and Reichman~\cite[Theorem~4, Proposition~5, and Appendix~A.3]{ManurangsiR18} by $c=(10s)^{\ell+1}$ (for a monotone circuit of depth $\ell>0$, $s$ wires, $n$ inputs, and nonempty gate fan-in) already realizes the minimum accepting weight with a free bias.
It achieves $k=r$ for integer cutoffs $0\le r\le n$, using inputs with entries in $\{-1,0,1,2\}$ and labels in $\{0,1,c,2c\}$ (\Cref{prop:mr-rescaled} in \Cref{subsec:weighted}).
Its bias-free core also appears in Goel, Klivans, Manurangsi, and Reichman~\cite[full version, (6)--(10) in the proof of Theorem~11]{GoelKMR21}; although that source states binary inputs, the rows in (7), (9), and (10) contain $-1$.
Our separate construction in \Cref{cor:min-accepting-weight} (\Cref{subsec:weighted}) achieves the same minimum-accepting-weight realization for any satisfiable constant-free monotone circuit (with $k=r$ for integer cutoffs $0\le r\le n$, since the construction has at least $n$ positive rows) using binary labels and distinct binary inputs of support at most three.

\paragraph{\emph{Convex Formulations, Discretizations, and Alternative Activations.}}
Several complementary lines of work obtain polynomial-in-$m$ algorithms (or strong duality characterizations) in fixed dimension and architecture/accuracy parameters under regularization, parameter bounds, or alternative activations.
For two-layer ReLU networks (bias-free, or with a regularized hidden bias in Section~6) with an unbiased linear readout, squared loss, and squared $\ell_2$ regularization ($\beta>0$), Pilanci and Ergen~\cite[Theorem~1 and Remark~3.2]{PilanciE20} derive an exact convex program above a data-dependent width threshold $w^*\le m+1$.
Their program is solvable to numerical accuracy in $O(d^3r^3(m/r)^{3r})$ time for data rank $r$, without tracking $\tau$.
Ergen and Pilanci~\cite[Theorem~1, Remark~5, and Corollary~1]{ErgenP21} extend this to bias-free three-layer parallel ReLU sub-networks (penultimate width $m_2=1$, unit Frobenius-norm first layer, regularized last two layers, branch count $K\ge K^*\le m+1$).
For $L$-layer parallel architectures with per-subnetwork hidden widths $m_1,\dots,m_{L-2}$, they give an interior-point bound with sample exponent $3r(1+\sum_{l=1}^{L-2}\prod_{j=1}^l m_j)$ (polynomial in $m$ for fixed rank and hidden widths, exponential in $L$ for $m_j\ge 2$, without tracking $\tau$), leaving explicit convex programs for $L>3$ open.

Wang, Ergen, and Pilanci~\cite[Theorems~1, 3, 5, and~6]{WangEP23} prove strong duality for minimum-norm exact interpolation ($f(X)=Y$, for data matrix $X$ and $o$-output target matrix $Y$) on bias-free $L$-layer ($L\ge 3$) parallel ReLU networks with width one at the penultimate hidden layer.
Their strong duality holds under $L$-th-power Frobenius norm for $K\ge om+1$ branches and under squared Frobenius norm for standard three-layer scalar-output networks on rank-one data.
By contrast, standard vector-output deep linear networks ($L\ge 3$) exhibit a positive duality gap whenever nonzero singular values of $X^\dagger Y$ (with Moore--Penrose pseudoinverse $X^\dagger$) differ.

For fixed deep ReLU networks with $o$ outputs, $E$ edges, bounded data and parameters in $[-1,1]$, and composite loss-and-network Lipschitz constant $L_{\mathrm{lip}}$, Bienstock, Mu\~noz, and Pokutta~\cite[preprint, Main Theorem~3.1 and Corollary~4.2]{BienstockMP23} discretize on a $\Theta(\varepsilon/L_{\mathrm{lip}})$-grid (for accuracy $\varepsilon>0$) to build an LP of size $O((2L_{\mathrm{lip}}/\varepsilon)^{d+o+E}m)$ achieving additive $2\varepsilon$-optimality on sample-averaged risk.
They also obtain polynomial time in $m$, $1/\varepsilon$, and maximum in-degree $\Delta$ for fixed normalized ResNets with $1$-Lipschitz activations vanishing at zero~\cite[preprint, Lemma~4.5 and Corollary~4.6]{BienstockMP23}.
Matching fixed additive error on unnormalized sum of squared errors requires $\varepsilon=\Theta(1/m)$, raising the LP-size exponent to $d+o+E+1$ (without tracking $\tau$).

For fixed layered linear-threshold networks with $\ell_h$ hidden layers of widths $w_1,\dots,w_{\ell_h}$ and an unbiased linear readout, Khalife, Cheng, and Basu~\cite[preprint, Theorem~3 and Section~5.2]{KhalifeCB24} achieve time $O(m^{w_1 d}\cdot 2^{\sum_{i=1}^{\ell_h-1} w_i^2 w_{i+1}}\operatorname{poly}(m,w_1,\dots,w_{\ell_h},\log(1/\varepsilon)))$ without tracking $\tau$.
Their algorithm is exact for absolute loss and achieves additive accuracy $\varepsilon>0$ for convex losses; only the first hidden layer enters the sample exponent because threshold outputs are binary.
For $d\ge 2$ and inputs in general position, He, Miao, and Little~\cite[Theorems~3, 4, and~6]{HeML26} minimize $0$--$1$ classification loss for one rank-$w$ maxout neuron (the pointwise maximum of $w$ affine functions) in time $O(wm2^{w-1}\binom{\binom{m}{d}}{w}+md^3\binom{m}{d})$ ($O(m^{dw+1})$ for fixed $d,w$, without tracking $\tau$).
Although~\cite{HeML26} also studies $0$--$1$ classification for two-layer ReLU networks, they do not analyze continuous output-weight magnitudes for two-layer ReLU regression.
By contrast, our setting fixes an arbitrary acyclic ReLU-and-identity graph with arbitrary hidden sharing and one biased ReLU output, studying unregularized exact real-parameter decision over unbounded parameters in deterministic bit-tape time without width thresholds or discretization.

\paragraph{\emph{Real Parameters vs.\ Finite-Precision Models and $\exists\mathbb{R}$-Completeness.}}
When network width varies, exact real-parameter training is $\exists\mathbb{R}$-complete already at depth two for sparse three-output linear networks~\cite[Theorem~2]{AbrahamsenKM21} and for fully connected two-output ReLU networks in dimension $d=2$~\cite[Theorem~3.1]{BertschingerHJMW26}.
In the latter setting, optimal weights can require arbitrarily high algebraic degree~\cite[Theorem~3.2]{BertschingerHJMW26}, whereas a single linear output stays in $\NP$ via~\cite[Theorem~4.1]{AroraBMM18} and convex QP~\cite{KozlovTK80} (as noted in~\cite[Sections~1 and~5.1]{BertschingerHJMW26}).
On fixed graphs, fixed-shape quantifier elimination (\Cref{thm:integer-qe,lem:fixed-qe-eval}) and fixed-degree sign cells (\Cref{lem:sign-cells}) handle unrestricted real parameters with an absolute bit exponent, while a single biased ReLU output enables the hidden/output exponent separation of \Cref{thm:mixed}.

In a complementary bounded-precision model ($\mathrm{ERM}_{\mathrm{bit}}$) where parameters are rationals of polynomially bounded bit length, Doron-Arad and Mossel~\cite[Theorems~1.1, 1.4, E.1, and~E.2]{DoronAradM26} prove $\NP$-completeness for deep piecewise-linear (including ReLU) networks without a promise gap, and $\#\mathsf{P}$-hardness (under polynomial-time Turing reductions) for growing deep networks with nonlinear rational polynomial activations under a $\{0,1\}$-valued bit-extraction loss.
In a finite-domain quantized setting where both data and weights lie in bounded integer or binary domains, Ganian, Sommer, and Sorge~\cite{GanianSS26} establish parameterized hardness under depth and width alone.
They also give fixed-parameter tractable algorithms in input dimension plus width (or treewidth) and output dimension or error bound, contrasting with our unrestricted real-parameter fixed-graph model and varying-$d$ $\mathsf{W[P]}$-completeness.

\paragraph{\emph{Comparing Exponents and Fine-Grained Hypotheses.}}
Earlier sample-exponent lower bounds concern uniform algorithms taking $d$ as input under ETH.
For one biased ReLU, Froese, Hertrich, and Niedermeier~\cite[Theorem~1 and Corollary~2]{FroeseHN22} proved $\Wone$-hardness in $d$ and ruled out $f(d)m^{o(d)}\tau^{O(1)}$ time for any computable $f$ under ETH (via Multicolored Clique with two dimensions per color), even on binary labels with at most four nonzero entries per input.
For two hidden ReLUs feeding a ReLU output on binary labels at zero error ($\gamma=0$, so $k=0$), Boob, Dey, and Lan~\cite[preprint, Section~4.1]{BoobDL22} reduced from two-hyperplane separation; Froese, Hertrich, and Niedermeier~\cite[Section~5]{FroeseHN22} and Froese and Hertrich~\cite[Related Work and proof of Theorem~7]{FroeseH26} note that this yields $\Wone$-hardness in $d$ and rules out $f(d)m^{o(d)}\tau^{O(1)}$ time for any computable $f$ under ETH.
For four hidden ReLUs and a linear readout on binary labels at zero error ($\gamma=0$), Froese and Hertrich~\cite[Theorem~7]{FroeseH26} proved $\Wone$-hardness in $d$ and excluded $f(d)m^{o(d)}\tau^{O(1)}$ time for any computable $f$ under ETH.

In \Cref{prop:froese-hertrich-positive} (\Cref{subsec:zero-error-comparison}), we verify that this zero-error separation reduction---from the restricted two-hyperplane separation promise problem of~\cite[Theorem~7]{FroeseH26} on disjoint finite sets $A,B\subset\mathbb{Q}^d$ with $M=|A|+|B|$---extends to strictly positive labels with a biased ReLU output (without requiring affine general position).
Specifically, on each segment $[p,q]$ ($p\in A$, $q\in B$, with $p$ labeled $1$ and $q$ labeled $0$ before shifting), we place two interior points (labeled $1$ and $0$ before shifting) within Euclidean distance $M^{-3}/4$ of $p$ and $q$, respectively, and shift all labels from $\{0,1\}$ to $\{1,2\}$.
By contrast, when all $w$ readout weights are constrained to $+1$ (a convex two-layer ReLU network of width $w$) and the cutoff is $\gamma=0$, Froese and Hertrich~\cite[Theorem~11]{FroeseH26} achieve deterministic time $2^{O(w^2 d)}\operatorname{poly}(w,\tau)$, which is fixed-parameter tractable in $d+w$ with sample exponent independent of $d$ and $w$.

We note ETH bounds for historical context given its reported refutation (see Mazor and Pass~\cite[Corollary~12]{MazorP26}).
Our lower bounds allow a separate deterministic bit algorithm per fixed architecture and avoid ETH.
For $k$-SUM, K\"unnemann and Nusser~\cite[Hypothesis~2.1]{KunnemannN22} conjectured no $O(n^{\lceil k/2\rceil-\varepsilon})$ algorithm for any $k\ge 3$ and any $\varepsilon>0$.
However, Alman and Vassilevska Williams~\cite[Theorems~2 and~22]{AlmanVW26} refuted the deterministic word-RAM $3$-SUM case by solving $3$-SUM on polynomially bounded integers in $O(n^{1.9992})$ time (on a word RAM with $O(\log n)$-bit words), and Chan, Itakura, Ma, and Yu~\cite[Corollary~3.6]{ChanIMY26} refuted the randomized odd-arity case by solving fixed odd-arity $\ell$-SUM ($\ell=2j+1\ge 3$) on polynomially bounded integers in Monte Carlo time $O(n^{j+1-\varepsilon_j})$ for some $\varepsilon_j>0$.
We therefore state our deterministic even-arity partitioned sum assumption (\Cref{hyp:partitioned-ksum}) on $[-n^\ell,n^\ell]$ separately from affine degeneracy.

In the sidedness-query decision-tree model, Erickson and Seidel~\cite{EricksonS95} initiated and Erickson~\cite{Erickson99} (correcting the general perturbation proof of~\cite{EricksonS95}) proved an unconditional $\Omega(N^d)$ lower bound for affine degeneracy in every fixed dimension $d$.
Motivated by this bound, Erickson, Har-Peled, and Mount~\cite[Conjecture~1.1 and Theorem~5.3]{EricksonHM06} conjectured an $\Omega(N^d)$ lower bound (including integer grids), and Munteanu, Omlor, and Phillips~\cite[Conjecture~2]{MunteanuOP26} formulated a real-RAM conjecture ruling out $O(N^{d-c})$ time for every $c>0$.
Our \Cref{hyp:affine-degeneracy} specifies polynomially bounded integer coordinates $[-N^{C_d},N^{C_d}]^d$, quantifies over arbitrarily large fixed dimensions $d$, and fixes a deterministic word RAM.
For unit-ball coverage, Petru\v{c}e\c{n}a~\cite[Section~5.2]{Petrucena26} likewise derives a stronger bound from integer affine degeneracy and a weaker one from an even number of summands, while our framework uses separate lists and tracks bit lengths for the word RAM.

\paragraph{\emph{From Incidences to Loss and Perturbing Inputs.}}
Shifted copies have been used to detect hyperplane incidences in slab fitting~\cite[proof of Theorem~5.3]{EricksonHM06}, trimmed absolute loss~\cite[proof of Lemma~8]{MountNPSW14}, halfspace discrepancy~\cite[proofs of Theorems~6 and~8]{MunteanuOP26}, and distance-to-halfspace estimation~\cite[preprint, Section~4.1]{PintoPR26}.
We keep the center point as well so that the second difference isolates the ReLU bend at a calibrated scale.
Using powers of a large integer to avoid all bounded-coefficient hyperplanes also appears in Petru\v{c}e\c{n}a~\cite[Theorem~5.1 and Appendix~C]{Petrucena26}, where it produces an outside point rather than a non-orthogonal shift direction.
Finally, moment-curve perturbations appear in slab fitting~\cite[pp.~605--606]{EricksonHM06} and random linear-general-position perturbations in bias-free ReLU training~\cite[supplement, Section~E.3]{MatenaR22}; our deterministic perturbation (\Cref{lem:chain-perturbation}) enforces affine general position for biased ReLUs while keeping ordered block determinant signs stable under unit perturbations.

\subsection{Discussion}
\label{subsec:discussion}

With positive labels and $k=0$, every feasible fit keeps the output ReLU strictly active ($z_i>0$) on every row.
For one biased ReLU this reduces training to a single convex quadratic program (\Cref{lem:sign-pattern-qp,thm:affordable}).
A hidden ReLU, however, can still exhibit many feasible activation patterns.
On the parabola points $(j,j^2)$ of \Cref{subsec:mixed} with all labels $1$ and cutoff $1/4$ (so $k=0$, as any miss costs $1$), subtracting half the hidden indicator $\relu{1-(j-i)^2}$ from $1$ predicts $1/2$ on row $i$ and $1$ elsewhere, producing $m$ distinct feasible hidden patterns of loss $1/4$.
Yet at cutoff $1/4$, the constant predictor $1$ already achieves zero loss without enumerating those patterns.
Similarly, any convex cover of the single-ReLU feasible set requires at least one set per connected component (\Cref{cor:convex-cover-lower}), whereas a decision algorithm need not construct such a cover.

Because geometric lower bounds do not settle decision complexity, our running-time lower bounds come from reductions.
For fixed architectures, \Cref{def:coefficient} compares the sample exponent with the parameter count $P$ as the graphs grow, allowing a separate deterministic bit algorithm and constant $K_G$ per graph while keeping the bit exponent and $o(P)$ remainder common to the family.
Separately, when $d$ varies on one biased ReLU with binary labels and a nonnegative integer cutoff $k$, \Cref{thm:relu-budget-circuit} proves $\mathsf{W[P]}$-completeness in $k$, excluding uniform $f(k)\tau^{O(1)}$ time unless $\mathsf{FPT}=\mathsf{W[P]}$ (while leaving $d$-parameterized tractability at support $\le 3$ open).

\paragraph{\emph{Tightness and Residual Gaps.}}
Returning to $k$ as the affordable miss count, fix $0\le\alpha\le 1$ and impose $B\ge 0$ and $k\le m^\alpha$.
For one biased ReLU on arbitrary rational labels, \Cref{hyp:affine-degeneracy} gives exact equality $c^*=\alpha$ (\Cref{cor:affordable}), with the upper bound $\alpha$ and equality at $\alpha=0$ both unconditional.
For strictly positive labels on one biased ReLU, $c^*=0$ still holds unconditionally at $\alpha=0$, and $c^*\ge 0$ holds unconditionally for all $0\le\alpha\le 1$.
The lower bound $c^*\ge 0$ follows by the same one-step argument as in \Cref{cor:affordable}: any deterministic algorithm must take at least one step to distinguish the yes-instance of $m$ copies of $(0,1)$ from the two-row no-instance $(0,1),(0,3)$ (both at cutoff $0$, with $k=0$ and constant field length), whereas any $c<0$ would force the runtime bound below $1$ for sufficiently large $P$ and $m$.
For $0<\alpha\le 1$ under \Cref{hyp:affine-degeneracy}, or $0<\alpha<1$ under \Cref{hyp:partitioned-ksum}, we prove no positive lower bound for strictly positive labels on one ReLU; at unrestricted $k$ ($\alpha=1$), \Cref{thm:affordable,thm:positive-sum} leave the factor-of-two gap $1/2\le c^*\le 1$ under \Cref{hyp:partitioned-ksum}.
For fixed-length ReLU chains ($L\ge 2$) without skip connections, \Cref{hyp:affine-degeneracy} already forces $c^*=1$ even on positive labels with $k=0$ (\Cref{thm:stable-chain}).

The two-input-block family of \Cref{thm:both-layers} shows how parameter placement governs the exponent.
Let $\theta\in(0,1)$ be the limiting hidden parameter fraction and set $\mu=\theta+\alpha(1-\theta)$.
On positive labels with $k\le m^\alpha$, \Cref{thm:mixed} gives the unconditional upper bound $c^*\le\mu$.
Embedding the length-two chain with $k=0$ (\Cref{lem:both-layers-alpha0}) yields $c^*\ge\theta$ for all $0\le\alpha\le 1$ under \Cref{hyp:affine-degeneracy} (exact equality at $\alpha=0$).
For $\alpha>0$, \Cref{lem:both-layers-reduction,thm:both-layers} give $c^*\ge\mu/2$ under \Cref{hyp:partitioned-ksum}, where the factor $1/2$ stems from the $\ell/2$ source exponent of \Cref{hyp:partitioned-ksum}.
Combining both hypotheses yields
\[
\max\{\theta,\mu/2\}\le c^*\le\mu ,
\]
leaving an upper-to-lower ratio of $\min\{2,1+\alpha(1-\theta)/\theta\}\in(1,2]$ for every $0<\alpha\le 1$ (with $\mu/2>\theta$ if and only if $\alpha(1-\theta)>\theta$).
\Cref{op:joint} asks whether \Cref{hyp:affine-degeneracy} alone closes the interior $0<\alpha<1$.

\paragraph{\emph{Limitations of \Cref{thm:mixed} and Scope.}}
Two structural limitations of \Cref{thm:mixed} remain open.
First, $m_{\le 0}$ nonpositive labels replace $1+k$ by $1+k+m_{\le 0}$, so $m_{\le 0}=\Theta(m)$ erases the output-weight saving even at $k=0$ (unlike one biased ReLU in \Cref{thm:affordable}, which folds all nonpositive labels into convex QPs); we do not know whether this $m_{\le 0}$-dependence is necessary for multi-neuron networks.
Second, our multi-neuron tightness results match \Cref{thm:mixed} only for chains (\Cref{thm:stable-chain}) and the two-block endpoint $\alpha=0$.
Indeed, contracting any out-degree-one hidden identity neuron $v$ of fan-in $d_v\ge 2$ feeding the output ReLU preserves the realized function class while reducing the sample exponent of \Cref{thm:mixed} on positive labels ($k\le m^\alpha$) by at least $(1-\alpha)(d_v-1)$.
For example, one out-degree-one hidden identity neuron of fan-in $d$ feeding one biased ReLU output ($h=d-1,t=1,P=d+3$) gives upper bound $c^*\le 1$ as $d$ grows under \Cref{thm:mixed}, whereas contracting it to one biased ReLU gives $c^*\le\alpha$ via \Cref{thm:affordable} (and $c^*=0$ at $\alpha=0$, combining the upper bound of \Cref{cor:affordable} with the positive-label lower bound above).
Tightness of $h$ for general shared hidden ReLUs and out-degree-$\ge 2$ identity neurons remains open.

Finally, all our running-time bounds address exact real-parameter \emph{decision} for a single biased ReLU output (without returning feasible or optimal weights), and our conditional lower bounds apply only to deterministic bit-tape algorithms (not randomized or real-RAM algorithms).
Because $K_G$, the $o(P)$ term, $\tau^{O(1)}$, and the existential dimension/arity witnesses in \Cref{hyp:affine-degeneracy,hyp:partitioned-ksum} are unspecified for any single graph, $c^*$ does not predict concrete runtime at a fixed graph and sample size, nor do these bounds address gradient-descent convergence or generalization.

\subsection{Open Problems}
\label{subsec:open}

Alongside the unresolved questions noted in \Cref{subsec:discussion} (strictly positive labels on one ReLU for $\alpha>0$, the $\alpha=1$ endpoint of the two-block family, nonpositive-label $m_{\le 0}$-dependence, tightness of $h$ on general networks, and the support-three $d$-parameterized question of~\cite[Section~5]{FroeseHN22}), we highlight one central conditional problem posed by \Cref{thm:both-layers}.

\paragraph{\emph{The Cost of Both Layers.}}
In the two-input-block family $\{G_L\}_{L\ge 1}$ of \Cref{thm:both-layers} (with limiting hidden fraction $\theta\in(0,1)$, positive labels, and $k\le m^\alpha$), \Cref{thm:mixed} charges hidden incoming weights at rate $1$ and output incoming weights at rate $\alpha$, giving the unconditional upper bound $\mu=\theta+\alpha(1-\theta)$.
While \Cref{hyp:affine-degeneracy} gives exact equality $c^*=\theta$ at $\alpha=0$ (\Cref{lem:both-layers-alpha0,thm:mixed}), for every $0<\alpha<1$ combining both hypotheses still leaves the gap $\max\{\theta,\mu/2\}\le c^*\le\mu$.
Settling the interior $0<\alpha<1$ tests whether the joint $h+\alpha t$ exponent of \Cref{thm:mixed} is conditionally sharp when hidden and output weights contribute at distinct positive rates $1$ and $\alpha$.

\begin{openproblem}
\label{op:joint}
For each fixed $\theta\in(0,1)$ and $\alpha\in(0,1)$, let $\{G_L\}_{L\ge 1}$ be the two-input-block family of \Cref{thm:both-layers}: one freely biased hidden ReLU reads $\lfloor\theta L\rfloor+1$ raw inputs and one freely biased output ReLU reads that neuron plus $L-\lfloor\theta L\rfloor+1$ other raw inputs (raw dimension $L+2$, parameter count $P=L+5$).
Consider exact weak squared-loss decision $\ERM_{G_L}$ (\Cref{def:training}) on arbitrary sample sizes $m\ge 1$ and explicitly listed binary-encoded rows $(x_i,y_i)\in\mathbb{Q}^{L+2}\times\mathbb{Q}$ (allowing repeated rows) with strictly positive labels $y_i>0$, rational cutoff $\gamma\ge 0$ (so $B=\gamma\ge 0$), and affordable miss count $k\le m^\alpha$ (\Cref{def:miss-budget,def:bit-cost}).
Let $c^*$ be the leading sample coefficient (\Cref{def:coefficient}) for deterministic bit-tape algorithms (allowing a separate algorithm and $K_{G_L}$ per graph, with a common bit exponent $a\ge 0$ and common $o(P)$ remainder independent of $L$ and instance data).
Does \Cref{hyp:affine-degeneracy} imply $c^*=\theta+\alpha(1-\theta)$ (equivalently, $c^*\ge\theta+\alpha(1-\theta)$) for every fixed $\theta,\alpha\in(0,1)$?
\end{openproblem}

Proving $c^*\ge\theta+\alpha(1-\theta)$ from \Cref{hyp:affine-degeneracy} for all $\theta,\alpha\in(0,1)$ (already on positive integer labels) would resolve \Cref{op:joint} positively; exhibiting an admissible coefficient $c<\theta+\alpha(1-\theta)$ over all promised rational instances for some $\theta,\alpha\in(0,1)$ would resolve it negatively (assuming \Cref{hyp:affine-degeneracy}).

Three concrete obstacles block our current reductions from settling \Cref{op:joint}.
First, neither zero-label row padding (\Cref{cor:affordable}) nor zero-coordinate input padding (\Cref{lem:both-layers-alpha0}) forces simultaneous choices at two distinct domain scales (size $m$ on hidden coordinates and size $m^\alpha$ on direct output coordinates).
Moreover, \Cref{hyp:affine-degeneracy} itself governs a single uniform sequence of $N$ points in $[-N^{C_d},N^{C_d}]^d$ rather than an asymmetric two-scale problem.
Second, \Cref{thm:affine-degeneracy,cor:affordable} rely on signed labels (including label-$0$ padding), whereas \Cref{op:joint} requires strictly positive labels---where even a single biased ReLU has no proved positive lower bound from \Cref{hyp:affine-degeneracy} for $0<\alpha\le 1$.

Third, although the grouped-list reduction of \Cref{lem:both-layers-reduction} puts both blocks to work simultaneously on positive integer labels, it inherits a factor-of-two gap from \Cref{hyp:partitioned-ksum}.
That gap comes directly from the $\ell/2$ source exponent of \Cref{hyp:partitioned-ksum}, which matches the $O_\ell(n^{\ell/2}\log(n+1))$ deterministic word-RAM meet-in-the-middle upper bound for even-arity partitioned $\ell$-SUM (merge-sorting the $\le n^{\ell/2}$ sums of each half) and therefore cannot be raised above $\ell/2$.
On the reduction side, the grouped-list construction fixes positive integers $p,q$ with $q/p<\alpha$ and uses an even count $R\ge 2$ of direct output groups; when all source lists are nonempty, let $n_*$ be the longest original list length.
Hidden groups have size at most $n_*^p$ and direct groups have size at most $n_*^q$, and only direct-list rows fit the miss budget, with each direct group with $s\le n_*^q$ distinct sums contributing $2s-1\le 2n_*^q-1$ rows.
Staying within $k\le m^\alpha$ forces the sample size $m$ to grow at least as $n_*^p$ (which in turn governs the compression analysis in the next paragraph), and padding to $m\ge n_*^p$ gives $k\le 2Rn_*^q<n_*^{p\alpha}\le m^\alpha$ for $n_*\ge n_0:=\lfloor(2R)^{1/(p\alpha-q)}\rfloor+1$.

Proving $c^*>\mu/2$ via a deterministic reduction from \Cref{hyp:partitioned-ksum} querying $\{G_L\}$ (with $P(\ell)\to\infty$ along the hard even $\ell$ supplied by \Cref{hyp:partitioned-ksum}) would require compressing partitioned $\ell$-SUM into queries whose sample-time factor at exponent $\mu/2$ satisfies $m^{(\mu/2)P}=O_\ell(n^{(1-\eta)\ell/2})$ for some $\eta>0$ independent of $\ell$; otherwise a different hardness assumption is needed.
This condition is equivalent to $m^{\mu P}=O_\ell(n^{(1-\eta)\ell})$ and to $m^P=O_\ell(n^{(1-\eta)\ell/\mu})$.
In the current grouped-list construction, \Cref{lem:both-layers-reduction} produces $m=O_{\ell,p,q}(n^p)$ (with $m\ge n^p$ whenever some source list has length $n_*=n$), so the corresponding factors $m^P$ and $m^{\mu P}$ scale as $n^{pP}$ and $n^{\mu pP}$.
Dividing these exponents by $\ell$ leaves both $pP/\ell$ and $\mu pP/\ell$ strictly above the corresponding thresholds $1/\mu$ and $1$ (for $n^{\ell/\mu}$ and $n^\ell$) for every valid $(p,q,\ell)$ with $q/p<\alpha<1$, reaching those thresholds only in the double limit $q/p\to\alpha^-$ and $\ell/p\to\infty$.
Specifically, writing $B_1=p\theta+q(1-\theta)$ for the approximate list capacity per unit of $L$ (so $p\theta<B_1<p\mu$ since $1\le q<p\alpha$ and $\theta<1$), \Cref{lem:both-layers-reduction} sets $P=\lceil(\ell+2(p+q))/B_1\rceil+5$, giving $5\le P-\ell/B_1<2(p+q)/B_1+6<4/\theta+6$.
With transfer ratio $\lambda_0=1/B_1$ (so $p\lambda_0=1/(\theta+(q/p)(1-\theta))>1/\mu$), it follows that $pP/\ell=p\lambda_0+\Theta_\theta(p/\ell)$ and $\mu pP/\ell=\mu p\lambda_0+\Theta_\theta(\mu p/\ell)$ converge to $1/\mu$ and $1$, respectively, from above if and only if both $q/p\to\alpha^-$ and $\ell/p\to\infty$.

\begingroup\makeatletter
\let\DisclosureContents\addcontentsline
\let\addcontentsline\@gobblethree
\makeatother
\subsection*{AI Usage Disclosure}

\leavevmode\let\addcontentsline\DisclosureContents\phantomsection\addcontentsline{toc}{subsection}{AI Usage Disclosure}%
This work was developed with substantial assistance from large language models by OpenAI (ChatGPT), Google (Gemini), and Anthropic (Claude).
These tools were used to discover the proofs appearing in this work, locate relevant papers from the literature, and prepare this manuscript.
The author posed the problem, guided the development, and is responsible for any errors.

\endgroup

\subsection{Paper Organization}
\label{subsec:organization}

\Cref{sec:preliminaries} sets up the shared definitions and tools used throughout the paper.
It covers architectures, exact weak squared-loss training, and the miss budget (\Cref{subsec:exact-training}); linear-algebraic, convexity, and topological prerequisites (\Cref{subsec:geometry}); the bit-tape and word-RAM models, the leading sample coefficient, and the Turing-machine-to-word-RAM simulation (\Cref{subsec:rates}); and exact arithmetic, sorting, subset-counting, finite-probability, logarithmic-growth, denominator-clearing, and ReLU perturbation tools (\Cref{subsec:tools}).

\Cref{sec:one} develops the single-neuron upper bounds, feasible-component count, and cutoff-parameterized complexity.
\Cref{subsec:affordable} isolates the reusable convex quadratic miss-pattern test (\Cref{lem:sign-pattern-qp}), proves deterministic miss-list localization, its sharpness, and the single-ReLU decision bound (\Cref{thm:affordable}), and records the non-constructive random-bucketing isolation count (\Cref{prop:isolation-miss-count}).
Reusing \Cref{lem:sign-pattern-qp,thm:affordable}, \Cref{subsec:components} pairs a convex-cover component upper bound (\Cref{lem:component-upper}) with a matching-order lower-bound construction (\Cref{prop:relu-loss-components}) and deduces the convex-cover lower bound (\Cref{cor:convex-cover-lower}).
Reusing \Cref{lem:sign-pattern-qp}, \Cref{subsec:weighted} establishes, for binary labels, the deterministic bit-time $(m+1)^k\tau^{O(1)}$ algorithm and $\mathsf{W[P]}$-completeness in the cutoff (where $k$ is the nonnegative integer cutoff; \Cref{thm:relu-budget-circuit}) and the minimum-accepting-weight corollary (\Cref{cor:min-accepting-weight}), together with the rescaled Manurangsi--Reichman comparison (\Cref{prop:mr-rescaled}, with labels in $\{0,1,c,2c\}$).

\Cref{sec:algorithm} turns to fixed acyclic ReLU-and-identity networks with one biased ReLU output.
\Cref{subsec:mixed} gives the two-neuron example where global short miss lists fail even with one affordable miss ($k=1$, returning to $k$ as the affordable miss count) and states \Cref{thm:mixed}.
\Cref{subsec:sign-cells} develops fixed-shape quantifier elimination and cylindrical sign-cell enumeration (\Cref{lem:fixed-qe-eval,lem:sign-cells}, depending only on \Cref{sec:preliminaries}), and \Cref{subsec:partition} builds the deterministic polynomial-partitioning subdivision (\Cref{loc:subdivision}, building on \Cref{sec:preliminaries,subsec:sign-cells}).
\Cref{subsec:searches} packages the subdivision tree (\Cref{lem:subdivision-tree}), normalizes hidden vertices, and proves \Cref{thm:mixed} via a two-stage search that calls \Cref{thm:affordable} from \Cref{sec:one} to localize misses among the resolved positive rows on each hidden leaf.

\Cref{sec:lower-bounds-one} states the two conditional hypotheses and derives the single-ReLU sample-exponent lower bounds together with the corresponding upper bounds.
For arbitrary rational labels, these bounds match unconditionally at $\alpha=0$, match under \Cref{hyp:affine-degeneracy} at $\alpha>0$, and leave factor-of-two gaps under \Cref{hyp:partitioned-ksum} for $\alpha>0$; for strictly positive labels, they leave a factor-of-two gap at $\alpha=1$ under \Cref{hyp:partitioned-ksum}.
\Cref{subsec:affine-degeneracy} introduces \Cref{hyp:affine-degeneracy} and the general exponent-transfer lemma (\Cref{loc:transfer}).
\Cref{subsec:affine-training} reduces affine degeneracy to one biased ReLU and combines this with \Cref{loc:transfer,thm:affordable} to prove \Cref{thm:affine-degeneracy}.
\Cref{subsec:ksum-transfer} states \Cref{hyp:partitioned-ksum}, reduces partitioned $k$-SUM (where $k$ counts the lists, distinct from the miss budget) to affine degeneracy (\Cref{lem:ksum-to-ad}) and to one biased ReLU (\Cref{cor:root-ksum-degeneracy}), and packages dual-source transfer (\Cref{lem:ad-transfer}).
\Cref{subsec:budget-tuning} pads \Cref{thm:affine-degeneracy} and combines \Cref{lem:ad-transfer,thm:affordable} (with an unconditional $c^*\ge 0$ bound) to tune the budget (returning to $k$ as the miss budget; \Cref{cor:affordable}).
\Cref{subsec:positive-labels} gives the positive-label single-ReLU lower bound (where $k$ again counts the lists; \Cref{thm:positive-sum}).
Readers interested only in the single-ReLU lower-bound reductions with unrestricted miss count $k$ may jump from \Cref{sec:preliminaries} directly to \Cref{sec:lower-bounds-one} (skipping \Cref{subsec:budget-tuning} and deferring the upper-bound step of \Cref{thm:affine-degeneracy}).

Finally, \Cref{sec:lower-bounds-networks} derives the conditional lower bounds and matching upper bounds for multi-neuron networks (matching under \Cref{hyp:affine-degeneracy} for chains and the two-block endpoint $\alpha=0$, and leaving gaps otherwise).
\Cref{subsec:stable-chain} proves the chain theorem (\Cref{thm:stable-chain}, using \Cref{thm:mixed} for the upper bound).
\Cref{subsec:both-layers} proves the two-input-block trade-off (\Cref{thm:both-layers}) by combining the $\alpha=0$ padded-chain lemma (\Cref{lem:both-layers-alpha0}), the $\alpha>0$ grouped-list reduction (\Cref{lem:both-layers-reduction}), and \Cref{thm:mixed}.
\Cref{subsec:zero-error-comparison} closes with the positive-label extension of the Froese--Hertrich zero-error separation reduction (\Cref{prop:froese-hertrich-positive}).

\section{Preliminaries}
\label{sec:preliminaries}

This section fixes the network and exact-training definitions (\Cref{subsec:exact-training}), the linear and topological facts used in our geometric arguments (\Cref{subsec:geometry}), the bit-tape and word-RAM complexity models (\Cref{subsec:rates}), and the reusable arithmetic, sorting, and growth tools (\Cref{subsec:tools}).

\subsection{Exact Training}
\label{subsec:exact-training}

For a single neuron the fit depends on a dot product and a bias.
We fix the vector notation used in that calculation and in the error estimates below.

\begin{definition}[Coordinates]
\leavevmode\phantomsection\label{def:coordinates}%
For a positive integer $n$, write $[n]=\{1,\ldots,n\}$.
We also take $[0]$ to be empty and a vector with no coordinates to be the empty tuple.
Write $\Z$, $\mathbb Q$ and $\R$ for the integers, rationals and reals.
A vector $x\in\R^n$ has coordinates $x_j$ for $j\in[n]$.
Vectors are columns, and we add them and multiply them by real scalars coordinate by coordinate.

A matrix $A$ is a rectangular array with entry $A_{ij}$ in row $i$ and column $j$.
We add matrices of the same size and multiply matrices by scalars entry by entry.
The diagonal consists of entries $A_{ii}$ for $1\le i\le\min\{r,c\}$ when $A$ has $r$ rows and $c$ columns.
Its transpose $A^\top$ exchanges rows and columns: if $A$ has $r$ rows and $c$ columns, then $A^\top$ has $c$ rows and $r$ columns with entries $(A^\top)_{ji}=A_{ij}$ for all $i\in[r]$ and $j\in[c]$.
For matrices $A,B$ with the number of columns of $A$ equal to the number of rows of $B$, the product has entries $(AB)_{ij}=\sum_\ell A_{i\ell}B_{\ell j}$ over this common range.
For $w,x\in\R^n$, let $w\cdot x=w^\top x=\sum_{j=1}^n w_jx_j$.
Two vectors are perpendicular, or orthogonal, when their dot product is zero.
The vector $e_j$ has a one in position $j$ and zeros elsewhere, and $\mathbf 1$ has all entries one.

For $n\ge1$ we use the lengths $\|x\|_1=\sum_j|x_j|$, $\|x\|_2=(\sum_j x_j^2)^{1/2}$ and $\|x\|_\infty=\max_j|x_j|$, summing or maximizing over the coordinate range.
An affine function on $\R^n$ has the form $x\mapsto w\cdot x+b$ for fixed $w\in\R^n$ and $b\in\R$.
A linear inequality compares an affine function with zero: $w\cdot x+b\le 0$, $w\cdot x+b<0$, $w\cdot x+b\ge 0$, or $w\cdot x+b>0$.
\end{definition}

In a single neuron the weighted sum and bias give an affine function.
A network feeds the values of earlier neurons into later ones.

\begin{definition}[Architecture and prediction]
\leavevmode\phantomsection\label{def:networks}%
An architecture $G$ is a finite simple directed graph (at most one directed edge from any vertex $u$ to any vertex $v$) with no directed cycle, $d\ge1$ raw input vertices and one designated output neuron.
The input vertices have no incoming edges and supply the respective coordinates of $x\in\R^d$.
An edge from $u$ to $v$ makes $u$ a parent of $v$ and $v$ a child of $u$.
Every vertex $v$ other than an input is a neuron with $d_v\ge1$ incoming edges and a type fixed by $G$, either identity or rectified linear unit (ReLU).
The counts of incoming and outgoing edges are the fan-in and fan-out, respectively.
A topological order places each parent before all its children.
Every finite directed graph without a directed cycle has such an order~\cite[Theorem~9.5.4]{LehmanLM15}.
In that order compute the affine preactivation
\[
z_v=b_v+\sum_{u\to v} w_{uv}a_u,
\]
where the sum is over incoming edges, $a_u$ is the value at $u$, $w_{uv}$ is the weight on that edge and $b_v$ is the bias.
An identity neuron returns $a_v=z_v$ and a ReLU returns $a_v=\relu{z_v}=\max\{z_v,0\}$.
A ReLU is active when $z_v>0$ and inactive otherwise.
The output is a ReLU.
The other neurons are hidden.
All weights and biases are independent real parameters.
Their vector is $\beta\in\R^P$, where $P=\sum_v(d_v+1)$ sums over neurons, and the output value is $f_\beta(x)$.
For a single ReLU reading all $d$ inputs write $C_d^+$ for the architecture and $f_{w,b}(x)=\relu{w\cdot x+b}$ for $w\in\R^d$ and $b\in\R$.
\end{definition}

Each edge has a unique child, which is a neuron since inputs have no incoming edges.
Counting its weight at that child counts it once.
Thus each neuron contributes $d_v$ distinct weights and one bias to $P$.
For $C_d^+$ input $j$ supplies $x_j$ and its edge has weight $w_j$.
Substituting in the preactivation gives $b+\sum_{j=1}^d w_jx_j=w\cdot x+b$ by the dot product formula and commutativity of addition.
The output applies the maximum with zero.

Since $G$ is finite and acyclic, it admits at least one topological order; we verify that $f_\beta(x)$ does not depend on which order is chosen (and that either ReLU piece may be used when $z_v=0$).
Fix the input and parameters and compare two topological orders.
Proceed by induction along the first order.
The input values agree in both evaluations.
At each neuron the parent values already agree by induction, so both orders give the same weighted sum, bias and activation.
Indeed, the weights are fixed, so the summands agree term by term, and changing their order leaves the sum unchanged by associativity and commutativity.
At $z_v=0$ the two affine pieces of the ReLU both return zero.
Thus we may use $a_v=z_v$ for $z_v\ge0$ and $a_v=0$ for $z_v\le0$, by the maximum formula.
Choosing either piece at zero preserves all later values by the same induction.

\begin{definition}[Exact training]
\leavevmode\phantomsection\label{def:training}%
An instance of the empirical risk minimization problem $\ERM_G$ specifies an integer $m\ge1$, rows $(x_i,y_i)\in\mathbb Q^d\times\mathbb Q$ for $i\in[m]$ and a rational cutoff $\gamma$.
Rows are listed explicitly and may repeat unless specified otherwise.
A binary entry is zero or one, and a binary vector has binary entries.
A row is positive when its label $y_i$ is positive.
The residual on row $i$ is $f_\beta(x_i)-y_i$.
Weak squared-loss decision asks whether some $\beta\in\R^P$ is feasible, meaning
\[
\mathcal L(\beta)=\sum_{i=1}^m(f_\beta(x_i)-y_i)^2\le\gamma .
\]
\end{definition}

Feasibility requires a parameter vector attaining the cutoff or doing better.
A limiting sequence alone does not supply one.
The output ReLU gives a prediction $a\ge0$.
For $y_i\le0$ we have $a^2\ge0$ and $ay_i\le0$, so $-2ay_i\ge0$.
Distributing gives $(a-y_i)(a-y_i)=a^2-ay_i-y_i a+y_i^2$.
Since $y_i a=ay_i$, combining the two cross terms and putting $y_i^2$ first gives
\[
(a-y_i)^2=y_i^2+a^2-2ay_i\ge y_i^2 .
\]
Split the sum according to the sign of the label to get
\[
\mathcal L(\beta)=\sum_{i:y_i\le0}(f_\beta(x_i)-y_i)^2+\sum_{i:y_i>0}(f_\beta(x_i)-y_i)^2.
\]
Applying the bound to the first sum and dropping the nonnegative second sum gives
$\mathcal L(\beta)\ge\sum_{i:y_i\le0} y_i^2$.
If this baseline exceeds $\gamma$, feasibility would give $\gamma\ge\mathcal L(\beta)\ge\sum_{i:y_i\le0}y_i^2>\gamma$, a contradiction.
Otherwise the difference limits the number of positive rows a fit can miss.

\begin{definition}[Miss budget]
\leavevmode\phantomsection\label{def:miss-budget}%
A \emph{miss} is a zero prediction on a positive row.
Put $B=\gamma-\sum_{i:y_i\le0} y_i^2$, with row indices in $[m]$.
Reject immediately if $B<0$.
For $B\ge0$ the number of affordable misses is
\[
k=\max\left\{|I|: I\subseteq\{i\in[m]:y_i>0\}, \sum_{i\in I}y_i^2\le B\right\}.
\]
Here $|I|$ counts indices, so repetitions are charged separately.
The empty sum is zero.
For a fixed real $0\le\alpha\le1$, a promise $k\le m^\alpha$ includes $B\ge0$.
\end{definition}

Suppose $B\ge0$.
The empty set is affordable since its cost is $0\le B$.
The sample has only finitely many subsets, so the maximum exists.
Sort the squares of the positive labels as $s_1\le\cdots\le s_q$, where $q$ counts the positive rows.
Break ties by row index.
A choice of $t$ such rows occupies positions $j_1<\cdots<j_t$ in this order.
Since the first $j_\ell$ positions contain at least $\ell$ chosen rows, $j_\ell\ge\ell$.
The sorted order gives $s_{j_\ell}\ge s_\ell$, so summing gives
\[
\sum_{\ell=1}^t s_{j_\ell}\ge\sum_{\ell=1}^t s_\ell .
\]
If the chosen rows are affordable, then $\sum_{\ell=1}^t s_{j_\ell}\le B$.
Combining the inequalities gives $\sum_{\ell=1}^t s_\ell\le B$, so the prefix is affordable.
Conversely an affordable prefix is itself such a choice.
This includes $t=0$, since both sums are then zero.
Hence the longest affordable prefix has length $k$, even if $q=0$.

Let $I$ be the set of misses of a feasible vector.
Each miss contributes $(0-y_i)^2=y_i^2$.

For $y_i\le0$ drop the excess $(a-y_i)^2-y_i^2=a^2-2ay_i\ge0$ by the expansion above with $a=f_\beta(x_i)$.
For $i\notin I$ with $y_i>0$ discard the nonnegative squared residual.
This leaves
\[
\sum_{i:y_i\le0}y_i^2+\sum_{i\in I}y_i^2\le\mathcal L(\beta).
\]
Subtracting the baseline preserves the order, giving
\[
\sum_{i\in I}y_i^2
\le \mathcal L(\beta)-\sum_{i:y_i\le0}y_i^2
\le \gamma-\sum_{i:y_i\le0}y_i^2=B .
\]
For the second inequality subtract the same baseline from $\mathcal L(\beta)\le\gamma$, which holds by feasibility.
Thus $I$ is one of the sets in the maximum defining $k$, so $|I|\le k$.
The count alone cannot certify a proposed fit.
Take a single ReLU on one input and a single row with $x=0$, label one and cutoff zero.
Since $1>0$, no index satisfies $y_i\le0$, so the baseline is the empty sum.
The baseline is zero, so $B=0-0=0$ and $k=0$ since the only positive square is $1^2=1>B$.
With weight $w=0$ and bias $b=2$ the prediction is $\relu{0\cdot0+2}=\max\{2,0\}=2$.
It is positive, hence misses no row, but costs $(2-1)^2=1>0$.

\subsection{Geometry of Feasible Sets}
\label{subsec:geometry}

Two kinds of geometry will matter.
We use linear spaces to locate possible misses and convex sets to describe the fits realizing a given pattern.

\begin{definition}[Linear and affine data]
\leavevmode\phantomsection\label{def:linear-affine}%
A linear combination of vectors $v_1,\ldots,v_k$ is a sum $\sum_{j=1}^k a_j v_j$ of real scalar multiples ($a_j\in\R$), one per vector.
The span of a finite list consists of all its real linear combinations.
A linear subspace contains zero and is closed under linear combinations.
A map $T$ from such a subspace to real numbers or real vectors of a fixed size is linear if it preserves linear combinations.
Explicitly, $T(ax+by)=aT(x)+bT(y)$ for all domain vectors $x,y$ and real $a,b$.
Every linear map sends zero to zero~\cite[3.10]{Axler24}.
In particular, an affine preactivation $x\mapsto w\cdot x+b$ with $w\in\R^d$ and $b\ne0$ is not linear in the input: setting every input coordinate to zero gives $w\cdot0=\sum_{j=1}^d w_j\cdot0=\sum_{j=1}^d0=0$ by the dot product formula (since each product vanishes and a sum of zeros is zero), and therefore $w\cdot0+b=b\ne0$.
A vector is perpendicular, or orthogonal, to a subspace if its dot product with every vector there is zero.
A list $v_1,\ldots,v_k$ is independent if for real $a_1,\ldots,a_k$, $\sum_{j=1}^k a_j v_j=0$ implies $a_1=\cdots=a_k=0$ (the empty list is vacuously independent).
A basis is an independent list spanning the subspace.
All bases of a finite-dimensional space have the same size, its dimension~\cite[2.34--2.35]{Axler24}.
The coordinates of a vector are the unique coefficients expressing it in the chosen basis~\cite[2.28]{Axler24}.
An empty basis spans just the zero vector, with the empty sum equal to zero.

To represent a linear map between two such spaces, choose ordered bases in both.
Column $j$ of its matrix $A$ gives the target coordinates of the image of the $j$th domain basis vector~\cite[3.31]{Axler24}.
For a column $x$ of input coordinates the output coordinates are $Ax$, the combination of the columns of $A$ with coefficients $x_j$~\cite[3.50 and~3.76]{Axler24}.
The column space of an $m\times n$ matrix $A$ is the span of its columns, its rank is the dimension of this space and its kernel is $\{x\in\R^n: Ax=0\}$.
The dimension of the kernel is its nullity.

For a square matrix $A$ of size $n\ge1$, its determinant is
\[
\det A=\sum_{\pi}(-1)^{s(\pi)}\prod_{j=1}^n A_{\pi(j),j} ,
\]
where $\pi$ runs over bijections of $[n]$ and $s(\pi)$ counts inversions, pairs $i<j$ with $\pi(i)>\pi(j)$~\cite[9.32 and~9.46]{Axler24}.
The identity matrix $I$ fixes every vector ($Ix=x$, with $I_{ii}=1$ and $I_{ij}=0$ for $i\ne j$), and a square matrix $A$ is invertible, or nonsingular, if it has an inverse $A^{-1}$ satisfying $AA^{-1}=A^{-1}A=I$.
Otherwise it is singular.
A minor is the determinant of a square submatrix, with the empty determinant taken as one.
Writing $A_{-i,-j}$ for the submatrix obtained by deleting row $i$ and column $j$ of $A$, the cofactor is $C_{ij}=(-1)^{i+j}\det A_{-i,-j}$.
An augmented input row is $(x^\top,1)$.
The augmented input rank is the rank of the matrix of these rows, and inputs are affinely independent if their augmented rows are independent.
\end{definition}

In the determinant formula for size $n$, choose the images of $1,\ldots,n$ in order.
Each unused value is available, with $n$ choices at the first position.
After $n$ choices the $n$ distinct images exhaust $[n]$, so the list defines a bijection.
Conversely, each bijection gives just one list by reading its images in order.
Every choice leaves one fewer unused value, so the number of choices multiplies to $n(n-1)\cdots 1=n!$, one product in the determinant per bijection.

For parameters $\beta=(w_1,\ldots,w_d,b)^\top$, the augmented row gives
\[
(x^\top,1)\beta=\sum_{j=1}^d x_j w_j+b=w\cdot x+b .
\]
The first equality uses the last coordinate product $1\cdot b=b$.
The last equality uses $x_jw_j=w_jx_j$ by commutativity and the definition of the dot product.
In particular, fixing $x$ makes the row $R=(x^\top,1)$ constant.
For parameter vectors $\beta,\beta'$ and $1\le j\le d+1$, write $R_j,\beta_j,\beta'_j$ for the respective entries of $R,\beta,\beta'$ in position $j$.
For real $s,t$, distributivity and commutativity give $R_j(s\beta_j+t\beta'_j)=sR_j\beta_j+tR_j\beta'_j$ for each $j$.
By the row product formula, summing these equalities and collecting $s$ and $t$ gives
\[
\begin{aligned}
R(s\beta+t\beta')
&=\sum_{j=1}^{d+1}R_j(s\beta_j+t\beta'_j)\\
&=s\sum_{j=1}^{d+1}R_j\beta_j+t\sum_{j=1}^{d+1}R_j\beta'_j\\
&=sR\beta+tR\beta'.
\end{aligned}
\]
Thus the preactivation is linear in the parameters.
We will use the following facts to compare such expressions and their errors.

\begin{theorem}[Rank, determinants and projections]
\label{thm:linear-facts}
For $n\ge1$ the space $\R^n$ has dimension $n$ and each of its subspaces has a finite basis~\cite[2.25, 2.31 and~2.36]{Axler24}.
From a finite spanning list one can obtain a basis by discarding each vector in the span of its predecessors, including a zero first vector~\cite[proof of~2.30]{Axler24}.

For a real matrix $A$ with $n\ge1$ columns and at least one row, the dimensions of the row and column spans coincide and $\operatorname{rank}(A)+\operatorname{nullity}(A)=n$~\cite[3.21 and~3.57]{Axler24}.
For real matrices $A,B$ with $AB$ defined, $(AB)^\top=B^\top A^\top$~\cite[Section~4.1, p.~200]{MargalitR19}.
A real square matrix of positive size is invertible exactly when its columns are independent, equivalently when its determinant is nonzero~\cite[3.65, 9.45--9.46 and~9.50]{Axler24}.

For a real square matrix $A$ of size $n\ge1$, transposition preserves the determinant ($\det(A^\top)=\det A$).
The determinant is linear in each row or column separately ($\det(\ldots,au+bv,\ldots)=a\det(\ldots,u,\ldots)+b\det(\ldots,v,\ldots)$ for real $a,b$ and vectors $u,v$), vanishes ($\det A=0$) whenever two rows or two columns coincide, and changes sign ($\det A'=-\det A$) when $A'$ is obtained from $A$ by swapping two rows or two columns~\cite[Section~4.1]{MargalitR19}.
For any row $i$ and column $j$ the cofactor expansions are
\[
\det A=\sum_{\ell=1}^n A_{i\ell}C_{i\ell}
=\sum_{\ell=1}^n A_{\ell j}C_{\ell j}
\]
as in~\cite[Section~4.2, pp.~207--208]{MargalitR19}.

For $n>1$ and real $u_1,\ldots,u_n$, the Vandermonde matrix has entry $u_i^{j-1}$ in position $(i,j)$, with $u_i^0=1$.
Its determinant is $\prod_{1\le i<j\le n}(u_j-u_i)$~\cite[9.67]{Axler24}.
For real vectors $x,y$ of the same positive dimension the Cauchy--Schwarz and triangle inequalities give
\[
|x\cdot y|\le\|x\|_2\|y\|_2,\qquad
\|x+y\|_2\le\|x\|_2+\|y\|_2
\]
respectively~\cite[6.14 and~6.17]{Axler24}.

Let $V$ be a real matrix with $n\ge1$ rows and $q\ge1$ independent columns.
The orthogonal projector $\Pi$ onto its column space sends each $y\in\R^n$ to the unique vector in that space whose difference from $y$ is perpendicular to the space.
Then $V^\top V$ is invertible and
\[
\Pi=V(V^\top V)^{-1}V^\top
\]
by~\cite[Section~6.3, pp.~358 and~367]{MargalitR19}.
The diagonal entries $\Pi_{ii}$ ($i\in[n]$), called leverage scores, satisfy $\Pi_{ii}\ge0$, and their sum, the trace of $\Pi$, satisfies $\sum_{i=1}^n \Pi_{ii}=q$.
For every nonzero $r$ in the column space of $V$ and every coordinate index $i\in[n]$, one has
\[
\Pi_{ii}\ge
\frac{r_i^2}{\|r\|_2^2}
\]
by~\cite[Section~2, (2.1) and p.~5]{PadmanabhanWZ23}.
\end{theorem}

For $r\ne0$ we have $\|r\|_2^2=(\sqrt{\sum_j r_j^2})^2=\sum_j r_j^2>0$ by the length formula, since all squares are nonnegative and at least one is positive.
For every nonzero $r$ in the column space and every $i\in[n]$, the share of squared length in coordinate $i$ is $r_i^2/\|r\|_2^2$, bounded above by $\Pi_{ii}$ in the theorem.
We also need to distinguish different groups of parameters that meet a single loss threshold.

\begin{definition}[Regions and loss]
\leavevmode\phantomsection\label{def:regions-loss}%
A coordinate projection retains a specified subset of coordinates and discards the rest: for indices $1\le j_1<\cdots<j_r\le n$ ($0\le r\le n$), it is the map $(x_1,\ldots,x_n)\mapsto(x_{j_1},\ldots,x_{j_r})$ (returning the empty tuple when $r=0$).
In $\R^n$, a hyperplane is the zero set $\{x\in\R^n: w\cdot x+b=0\}$ of an affine function $x\mapsto w\cdot x+b$ with normal $w\ne0$.
A strict or weak linear inequality with $w\ne0$ defines a halfspace $\{x\in\R^n: w\cdot x+b<0\}$, $\{x\in\R^n: w\cdot x+b\le0\}$, $\{x\in\R^n: w\cdot x+b>0\}$, or $\{x\in\R^n: w\cdot x+b\ge0\}$.
A set is convex if it contains the segment $(1-t)x+ty$ for all its points $x,y$ and all $0\le t\le1$.
A convex cover of a set $F\subseteq\R^n$ of size $M$ is a finite family of convex subsets $C_1,\ldots,C_M\subseteq\R^n$ with $F=\bigcup_{j=1}^M C_j$.
On a convex set a real function $f$ is convex if $f((1-t)x+ty)\le(1-t)f(x)+tf(y)$ for all $x,y$ in the set and all $0\le t\le 1$, and strictly convex if the inequality is strict for $x\ne y$ and $0<t<1$.
A sublevel set of $f$ at a real $a$ is $\{x: f(x)\le a\}$ (over the domain of $f$).
A point $x$ is a strict local minimum if some real $r>0$ satisfies $f(x)<f(y)$ at every domain point $y$ with $0<\|x-y\|_2<r$.
\end{definition}

The number of separate pieces in a sublevel set can matter even when all its points meet the same cutoff.

\begin{definition}[Components and closure]
\leavevmode\phantomsection\label{def:components-closure}%
Distance is Euclidean, $\|x-y\|_2$, unless specified otherwise.
A ball of radius $r>0$ about $x\in\R^n$ is $B(x,r)=\{y\in\R^n:\|y-x\|_2<r\}$.
A set $U\subseteq\R^n$ is open if for every $x\in U$ there exists $r>0$ with $B(x,r)\subseteq U$, and a set $F\subseteq\R^n$ is closed if its complement $\R^n\setminus F$ is open.
A subset $A\subseteq S$ is relatively open in $S$ if $A=S\cap U$ for some open set $U\subseteq\R^n$.
The closure of $S\subseteq\R^n$ is $\{x\in\R^n: B(x,r)\cap S\ne\emptyset\text{ for every }r>0\}$.
A relatively closed set has relatively open complement in the ambient set under consideration.
A sequence $(x_t)_{t\ge1}$ converges to a point $x$ if for every $r>0$ there exists $t_0$ such that $\|x_t-x\|_2<r$ for all $t\ge t_0$.
A subsequence has the form $(x_{t_j})_{j\ge1}$ for integers $1\le t_1<t_2<\cdots$.
A set $S\subseteq\R^n$ is dense in $\R^n$ if its closure equals $\R^n$, that is, $\{x\in\R^n:B(x,r)\cap S\ne\emptyset\text{ for every }r>0\}=\R^n$.

A set $S$ is connected if there do not exist nonempty relatively open subsets $A,B\subseteq S$ with $A\cap B=\emptyset$ and $A\cup B=S$.
Its connected components are its maximal nonempty connected subsets.
A set $S\subseteq\R^n$ is bounded if $S\subseteq B(x,r)$ for some $x\in\R^n$ and $r>0$.
In finite-dimensional Euclidean space a compact set is a closed bounded set.

A function $f$ is continuous if for every point $x$ of its domain and every $\varepsilon>0$ there exists $\delta>0$ such that $\|f(y)-f(x)\|_2<\varepsilon$ whenever $y$ in the domain satisfies $\|y-x\|_2<\delta$.
An arc in $\R^n$ is the image $\gamma([a,b])$ of a closed bounded interval $[a,b]$ ($a\le b$) under a continuous map $\gamma\colon[a,b]\to\R^n$.
A function $f$ is $L$-Lipschitz for $L\ge0$ if $\|f(x)-f(y)\|_2\le L\|x-y\|_2$ for all $x,y$ in its domain.
\end{definition}

Here $[a,b]=\{t\in\R:a\le t\le b\}$, including the singleton $[a,a]=\{a\}$.
We allow a one-point arc.
The infimum of a set of real numbers is its greatest lower bound and the supremum is its least upper bound, when these bounds exist.

For a fixed sample, continuity controls how the loss changes with the parameters.
Connectedness lets us count separate groups of feasible parameters.
A nonempty closed bounded group is compact, so the next theorem guarantees that any continuous loss attains a minimum on it.

\begin{theorem}[Continuity, connectedness and compactness]
\leavevmode\phantomsection\label{thm:compact-facts}%
Consider subsets of finite-dimensional real Euclidean spaces with their usual distances.
A map into $\R^n$ for $n\ge1$ is continuous exactly when all its coordinate functions are continuous~\cite[Proposition~2.25 and p.~105, finite products]{Knapp16}.
Compositions of continuous maps are continuous.
For continuous real functions on the same set, sums, differences, products, absolute values and pairwise maxima are continuous~\cite[Corollaries~2.14 and~2.29]{Knapp16}.

For $A\subseteq E$, $A$ is relatively open in $E$ exactly when each point of $A$ has a ball meeting $E$ only in $A$.
Arbitrary unions of relatively open subsets of $E$ are relatively open in $E$~\cite[7.2.4, 7.2.6 and~7.2.11]{Lebl26}.
For a continuous map $f$ and a closed subset $F$ of its target, the set of points $x$ with $f(x)\in F$ is relatively closed in the domain~\cite[Proposition~2.15]{Knapp16}.
A finite union of closed sets is closed.
The closure of a set is the smallest closed set containing it~\cite[Propositions~2.8 and~2.10]{Knapp16}.

Every nonempty bounded subset of $\R$ has a finite infimum and supremum~\cite[1.1.3, 1.1.11 and~1.2.1]{Lebl26}.
Closed bounded intervals are compact~\cite[7.4.12]{Lebl26}.
The connected subsets of $\R$ are exactly the intervals, and a continuous image of a connected set is connected~\cite[Propositions~2.48--2.49]{Knapp16}.
A nonempty family of connected sets sharing a point has connected union.
Each point lies in a unique component, the union of all connected subsets containing that point~\cite[Proposition~2.51 and the following paragraph]{Knapp16}.
Every convex set is connected.
In a connected open set any two distinct points lie on an arc contained in that set~\cite[Section~4.10, Corollary~3 and Theorem~4]{Zakon21}.
Every component of an open subset of $\R^n$ is open in $\R^n$~\cite[Theorem~3.5]{Shapiro99}.

The union of two compact subsets is compact~\cite[p.~502]{Knapp16}.
In a compact subset of a finite-dimensional Euclidean space, every sequence has a subsequence converging to a point of the set.
A continuous map from such a set to another Euclidean space has compact image.
A continuous real function on a nonempty such set attains its minimum and maximum~\cite[7.4.11, 7.4.14 and~7.5.5--7.5.6]{Lebl26}.
\end{theorem}

We will restrict relatively open sets to smaller spaces when testing connectedness.
Let $S\subseteq E$ and let $A$ be relatively open in $E$.
Write $A=E\cap U$ with $U$ open.
Then $S\cap A=S\cap(E\cap U)=S\cap U$ since $S\subseteq E$, so $S\cap A$ is relatively open in $S$.

To illustrate the continuity rules of \Cref{thm:compact-facts} on a single-ReLU loss, note that the parameters of one neuron enter $w\cdot x+b$ through coordinate functions.
The identity map preserves distances, so for each $\varepsilon>0$ we can take $\delta=\varepsilon$ in the continuity definition.
Indeed, if $\|y-x\|_2<\delta$, then $\|\mathrm{id}(y)-\mathrm{id}(x)\|_2=\|y-x\|_2<\delta=\varepsilon$.
Its coordinate functions are therefore continuous by \Cref{thm:compact-facts}.
With $x$ fixed, the inputs are constants, whose changes are zero for any $\delta>0$.
Indeed, for a constant value $c$ and tolerance $\varepsilon>0$ the change is $|c-c|=0<\varepsilon$ regardless of the distance between parameter vectors.
Each product $w_jx_j$ is continuous by \Cref{thm:compact-facts}.
Starting with the bias, add these $d$ products one at a time.
Each addition preserves continuity by that theorem, so the preactivation is continuous.
Taking its maximum with zero gives a continuous prediction.
Subtract each fixed label and multiply the difference by itself.
These operations preserve continuity, and adding the $m$ resulting squares one at a time gives a continuous loss.

\subsection{Complexity Models and Leading Coefficients}
\label{subsec:rates}

The input length accounts for the precision of the data as well as the number of rows.

\begin{definition}[Bit cost and asymptotic notation]
\leavevmode\phantomsection\label{def:bit-cost}%
We use $\log$ for base two, $\ln$ for the natural logarithm and $\exp$ for its inverse; for a real number $x$, the ceiling $\lceil x\rceil$ is the least integer at least $x$, and the floor $\lfloor x\rfloor$ is the greatest integer at most $x$.
Write $\tau$ for the total binary input length, including the graph when it varies.
We encode integers in signed-magnitude binary: one sign bit plus binary magnitude bits, with $0$ using one magnitude bit and treated as nonnegative.
Canonical inputs omit leading zeros in nonzero magnitudes (though lemmas below note where leading zeros are allowed), and rationals are encoded by a signed numerator and an explicit positive binary denominator (an integer-only cutoff, as in \Cref{subsec:weighted}, is viewed as having implicit denominator $1$).
Fields are separated by fixed delimiters over a fixed finite symbol alphabet of $q\ge2$ symbols (digits, signs, fraction slash, and separators), represented by distinct fixed-length binary codes of $b_q=\lceil\log q\rceil$ bits.
Each of the $m$ explicitly listed rows uses at least one bit even for its label alone, so $m\le\tau$.
Since $m\ge1$ and the first row lists $d$ input coordinates each using at least one bit, we also have $d\le\tau$.

Bit time counts steps on a deterministic Turing machine with a fixed number of tapes.
Each tape holds symbols from a finite alphabet.
In one step the current state and the symbols at the tape heads determine the next state, the symbols written and the motion of each head by at most one position.

For real functions $f,g$ (with $g\ge0$), we write $f(n)=O_s(g(n))$ if there exist constants $C_s>0$ and $n_s$ (allowed to depend on $s$) such that $|f(n)|\le C_s g(n)$ for all $n\ge n_s$.
A subscript on a constant likewise indicates allowed dependence.
We write $f(n)=\Theta_s(g(n))$ if there exist constants $0<c_s\le C_s$ and $n_s$ such that $c_s g(n)\le f(n)\le C_s g(n)$ for all $n\ge n_s$, and $f(n)=\widetilde O_s(g(n))$ if there exist $C_s>0$, $a_s\ge0$, and $n_s$ such that $|f(n)|\le C_s g(n)(\log(n+1))^{a_s}$ for all $n\ge n_s$ (with the analogous definition for any growing argument $N\ge1$).
We write $\operatorname{poly}_s(x_1,\ldots,x_r)$ for a bound of the form $C_s(1+x_1+\cdots+x_r)^{a_s}$ with constants $C_s>0$ and $a_s\ge0$ depending only on $s$, and $f(n)=o(1)$ for $\lim_{n\to\infty}f(n)=0$ (with a subscript when needed to specify the growing variable).
An absolute exponent is independent of the graph and all instance parameters.
\end{definition}

We record four elementary binary-representation and limit facts used throughout the paper.

\begin{lemma}[Elementary binary-length and limit bounds]
\leavevmode\phantomsection\label{lem:binary-bounds}%
\begin{enumerate}
\item For every integer $m\ge0$, we have $m<2^m$ (and hence $m+1\le 2^m$ for every integer $m\ge1$).
\item For every integer $r_0\ge0$, $\sum_{i=0}^{r_0-1}2^i=2^{r_0}-1$ (empty sum $0$ when $r_0=0$).
\item Every nonzero integer $z$ has unpadded (without leading zeros) unsigned binary magnitude length $\lfloor\log|z|\rfloor+1\le\log|z|+1$ bits (and $0$ uses one bit); in particular, every integer $z$ has signed binary length at most $\log(|z|+1)+2$ bits, and for every integer $b\ge1$ one has $|z|<2^b$ if and only if the unpadded magnitude of $z$ uses at most $b$ bits.
\item For every fixed real $b\ge0$, $\lim_{P\to\infty} b/P=0$.
\end{enumerate}
\end{lemma}

\begin{proof}
Item~1 follows by induction: $0<1=2^0$, and if $m<2^m$ then $m+1\le 2^m<2^m+2^m=2^{m+1}$ (using $2^m\ge1$).
Item~2 is a telescoping sum: $\sum_{i=0}^{r_0-1}2^i=\sum_{i=0}^{r_0-1}(2^{i+1}-2^i)=2^{r_0}-1$.
For item~3, if $z\ne0$ has highest occupied binary position $r_0\ge0$, then item~2 gives $2^{r_0}\le|z|\le 2^{r_0}+(2^{r_0}-1)<2^{r_0+1}$.
Since $\log$ is strictly increasing, applying $\log$ gives $r_0\le\log|z|<r_0+1$, so $r_0=\lfloor\log|z|\rfloor$ by integrality of $r_0$, and the unpadded magnitude uses $r_0+1\le\log|z|+1\le\log(|z|+1)+1$ bits (and $z=0$ uses $1\le\log(0+1)+1$ bit); adding a sign bit gives at most $\log(|z|+1)+2$ bits.
Moreover, for $b\ge1$, $z=0$ satisfies $|z|<2^b$ and uses $1\le b$ bit, while for $z\ne0$ we have: if $|z|<2^b$, then $2^{r_0}\le|z|<2^b$ gives $r_0<b$ and hence $r_0\le b-1$ (so $r_0+1\le b$) by integrality; conversely, if $r_0+1\le b$, then $|z|<2^{r_0+1}\le 2^b$.
For item~4, given $\varepsilon>0$, any $P>b/\varepsilon$ satisfies $0\le b/P<\varepsilon$.
\end{proof}

For a fixed architecture, any exponent $b\ge0$ depending only on that architecture is constant.
Since $m\ge1$, raising $m$ to a larger exponent cannot decrease the result.
In particular, $m^{\lceil b\rceil}=m^b m^{\lceil b\rceil-b}$ by addition of exponents, and $m^{\lceil b\rceil-b}\ge m^0=1$ since $\lceil b\rceil-b\ge0$.
Thus $b\le\lceil b\rceil$ gives $m^b\le m^{\lceil b\rceil}$, a polynomial bound since $\lceil b\rceil$ is a fixed nonnegative integer.
To compare architectures we ask how the exponent grows with the number of parameters.

\begin{definition}[Leading sample coefficient]
\label{def:coefficient}
Fix a family of architectures with unbounded parameter count $P$ and specified input promises.
A real $c$ is admissible if there are an absolute $a\ge0$ and a common real function $h$ of positive integers with $h(P)=o(P)$, meaning $h(P)/P\to0$ as $P\to\infty$, such that the following holds.
For each fixed $G$ in the family one can choose a constant $K_G>0$ and a deterministic bit algorithm that decides all promised instances within time
\[
K_G m^{cP+h(P)}\tau^a .
\]
The leading sample coefficient $c^*$ is the infimum, or greatest lower bound, of admissible $c$ for this family, allowing infinite values.
If there is no admissible $c<r$ for a real $r$, then $r$ is a lower bound on all admissible coefficients.
Thus their greatest lower bound satisfies $c^*\ge r$.
We take $c^*=+\infty$ if no coefficient is admissible.
\end{definition}

We study decision, with no time guarantee for finding optimal weights, and we distinguish the remainder $h(P)$ from the hidden-coordinate count $h$ (written without an argument in \Cref{sec:algorithm}).
Allowing a separate choice of algorithm for each graph makes a lower bound stronger than one ruling out only a single uniform algorithm, since fixing the graph in a uniform algorithm gives an allowed choice.
A factor $m^b$ with the same fixed $b\ge0$ for every graph can move into the bit factor.
Raise $m\le\tau$ to the nonnegative power $b$ to get $m^b\le\tau^b$.
Multiplying by $\tau^a>0$ and adding exponents gives
$m^b\tau^a\le\tau^b\tau^a=\tau^{a+b}$.

We can also include the factor in the common remainder.
Since $m>0$, the product rule for powers gives
$m^b m^{cP+h(P)}=m^{cP+(h(P)+b)}$.
By item~4 of \Cref{lem:binary-bounds}, $b/P\to0$.
The new remainder is common to all graphs since $b$ is fixed, and
$(h(P)+b)/P=h(P)/P+b/P\to0$ since both summands tend to zero.
Indeed, for $\varepsilon>0$ take $P$ beyond the larger of the two thresholds for tolerance $\varepsilon/2$.
Then the triangle inequality gives
$|(h(P)+b)/P|\le |h(P)/P|+|b/P|<\varepsilon/2+\varepsilon/2=\varepsilon$.

To see why a fixed bit exponent $a$ cannot similarly absorb a sample exponent proportional to unbounded $P$, fix a graph and bound the bit lengths of features, labels and cutoff by a constant.
For this comparison, use the unsigned binary expansion of $m$ without leading zeros, and no extra padding outside the fields.
Let $b_*$ bound the bits per rational field, including its delimiters.
Such a bound exists since bounded field lengths allow only finitely many binary strings and we use fixed delimiters.
Each row contains $d+1$ fields, so its length is at most $(d+1)b_*$ bits, a constant for this graph and field bound.
The cutoff has bounded length too.
For the row count $m\ge1$, item~1 of \Cref{lem:binary-bounds} gives $m<2^m$, hence $\log m<m$ and by integrality $\lfloor\log m\rfloor\le m-1$, so item~3 of \Cref{lem:binary-bounds} gives $\lfloor\log m\rfloor+1\le m$ digits, and hence at most $b_q(\lfloor\log m\rfloor+1)\le b_q m$ encoded bits for the row count under the $b_q$-bit symbol codes of \Cref{def:bit-cost} (with any sign symbol or delimiter absorbed into $c_0$ below).
Let $c_0\ge0$ bound the cutoff length together with any fixed encoding overhead.
Since $m\ge1$ and $c_0\ge0$, we have $c_0\le mc_0$.
Hence
\[
\begin{aligned}
\tau&\le m(d+1)b_*+c_0+b_q m\\
&\le m(d+1)b_*+mc_0+b_q m\\
&=((d+1)b_*+c_0+b_q)m=C_G m,
\end{aligned}
\]
where $C_G=(d+1)b_*+c_0+b_q$ is constant for the fixed graph and field bound.
In the last line we factored out $m$ by distributivity.
Since $a\ge0$, we have
$\tau^a\le(C_G m)^a=C_G^a m^a$.

The exponent $a$ is absolute, so $a/P\to0$.
Indeed, take $b=a$ in item~4 of \Cref{lem:binary-bounds} since $a\ge0$ is fixed.
Suppose that for graphs with arbitrarily large $P$ the promise allows arbitrarily large $m$ with the field lengths bounded by a constant for each such graph.
For any fixed $\lambda>0$, choose one of these graphs with $P>a/\lambda$, possible since their parameter counts are unbounded.
On this graph we can therefore choose a promised sample above any given size threshold while keeping $C_G$ fixed.
Multiplying $P>a/\lambda$ by $\lambda>0$ gives $\lambda P>a$, so subtracting $a$ gives $\lambda P-a>0$.
Taking reciprocals in the positive bit bound and multiplying by $m^{\lambda P}>0$ gives the inequality below, where the equality uses $1/C_G^a=C_G^{-a}$ and the quotient rule for powers of $m$:
\[
\frac{m^{\lambda P}}{\tau^a}\ge
\frac{m^{\lambda P}}{C_G^a m^a}=C_G^{-a}m^{\lambda P-a}.
\]

Since $C_G^{-a}$ is fixed and positive, for any $M>0$ take $m>(M C_G^a)^{1/(\lambda P-a)}$.
Raising to the positive power $\lambda P-a$ gives
\[
m^{\lambda P-a}>(M C_G^a)^{(\lambda P-a)/(\lambda P-a)}=M C_G^a
\]
by multiplying the exponents and canceling the nonzero denominator.
Also $C_G^{-a}C_G^a=C_G^0=1$ by adding exponents.
Multiplication by $C_G^{-a}>0$ gives $C_G^{-a}m^{\lambda P-a}>M$, so the right side grows without bound.
In particular, taking $M$ equal to any proposed positive multiplier for this fixed graph makes the ratio exceed that multiplier.
Thus a fixed bit exponent cannot absorb a sample exponent proportional to unbounded $P$.

The lower bounds start from problems on bounded integers.
We compare their cost with bit time after fixing the source dimension or list count.

\begin{definition}[Word cost]
\leavevmode\phantomsection\label{def:word-cost}%
For source size $n\ge1$, a word random access machine (word RAM) stores integers and addresses in words of $O(\log(n+1))$ bits, with the constant allowed to depend on the fixed dimension or list count.
We count word operations, including a read or write at a specified address, a comparison and arithmetic on words.
The reductions use addition, subtraction and multiplication on integers fitting in words, increasing the word length by a constant factor when needed.
\end{definition}

We next record two reusable bounds linking polynomial bit-tape computations to word-RAM simulation: first a uniform power bound for polynomials in $n$, and then the simulation itself.

\begin{lemma}[Bounding polynomials by a single power]
\leavevmode\phantomsection\label{lem:poly-power}%
For any fixed real polynomials $p_1,\dots,p_r$ ($r\ge1$) in $n$, there exist fixed constants $A\ge1$ and integers $j,b\ge0$ such that for every integer $n\ge1$ and every $t\in[r]$,
\[
|p_t(n)|\le A(n+1)^j\le(n+1)^b.
\]
Moreover, every integer $z$ with $|z|\le(n+1)^b$ has signed binary length at most $b\log(n+1)+2\le(b+2)\log(n+1)$.
\end{lemma}

\begin{proof}
Take $j=\max(\{0\}\cup\{\deg p_t : p_t\not\equiv 0\})$.
For $0\le i\le j$ we have $n^i\le(n+1)^i\le(n+1)^j$, first increasing the positive base and then the exponent since $n+1\ge1$.
Writing any $p_t(n)$ as $\sum_{i=0}^j a_i n^i$ with zero coefficients for absent powers, we get by the triangle inequality and the power bounds
\[
\left|\sum_{i=0}^j a_i n^i\right|\le\sum_{i=0}^j |a_i|n^i\le\left(\sum_{i=0}^j |a_i|\right)(n+1)^j .
\]
To see the first inequality, use dimension one, where $\|(x)\|_2=\sqrt{x^2}=|x|$.
The triangle inequality for two real entries then gives $|x+y|\le |x|+|y|$.
For real $z_0,\ldots,z_j$ put $S_u=\sum_{i=0}^u z_i$.
Initially $|S_0|=|z_0|$.
For $1\le u\le j$, apply the two-term bound and then the induction hypothesis to obtain
\[
|S_u|=|S_{u-1}+z_u|\le |S_{u-1}|+|z_u|
\le\sum_{i=0}^{u-1}|z_i|+|z_u|=\sum_{i=0}^u|z_i| .
\]
In the polynomial estimate take $z_i=a_i n^i$, so $|z_i|=|a_i|n^i$ since $n^i\ge0$.
For the second inequality in the polynomial estimate, multiply $n^i\le(n+1)^j$ by $|a_i|\ge0$ and sum to get
\[
\sum_{i=0}^j|a_i|n^i\le\sum_{i=0}^j|a_i|(n+1)^j=\left(\sum_{i=0}^j|a_i|\right)(n+1)^j,
\]
where the last equality factors out the power independent of $i$.
Taking $A=1+\sum_{s=1}^r\sum_{i=0}^j|a_{s,i}|$ (where $a_{s,i}$ is the coefficient of $n^i$ in $p_s$) gives $A\ge1$; by nonnegativity of absolute values, $\sum_{i=0}^j|a_{t,i}|\le\sum_{s=1}^r\sum_{i=0}^j|a_{s,i}|<A$ for every $t\in[r]$, and multiplying by $(n+1)^j>0$ yields $|p_t(n)|\le A(n+1)^j$ (including $0\le A(n+1)^j$ when $p_t\equiv0$).
Since $A\ge1$, we have $0\le\log A\le\lceil\log A\rceil$.
Raising two to these exponents and then increasing the base to $n+1\ge2$ gives
$A=2^{\log A}\le 2^{\lceil\log A\rceil}\le(n+1)^{\lceil\log A\rceil}$.
Multiplying by $(n+1)^j>0$ and adding exponents gives $A(n+1)^j\le(n+1)^b$ for $b=j+\lceil\log A\rceil$.

For the binary-length bound, fix $b\ge0$.
For any nonzero integer $z$ with $|z|\le(n+1)^b$, item~3 of \Cref{lem:binary-bounds} gives magnitude length
\[
\lfloor\log |z|\rfloor+1
\le\log |z|+1
\le\log((n+1)^b)+1
=b\log(n+1)+1 .
\]
Zero needs just one magnitude bit, also within this bound since $b\ge0$ and $n\ge1$.
Adding a sign bit gives at most $b\log(n+1)+2$ bits in either case.
Since $\log(n+1)\ge1$, multiplying by two gives $2\le2\log(n+1)$, so $b\log(n+1)+2\le(b+2)\log(n+1)$.
\end{proof}

We now show that any polynomial-time multi-tape Turing machine can be simulated on a word RAM with $O(\log(n+1))$-bit words with only a constant-factor overhead.

\begin{lemma}[Simulating a bit-tape Turing machine on a word RAM]
\leavevmode\phantomsection\label{lem:tm-to-word-ram}%
Fix the dimension or list count and a deterministic Turing machine with a fixed number $s\ge1$ of tapes and a fixed finite alphabet of $q\ge1$ symbols (including the blank).
Suppose that on inputs of length $I$ bounded by a fixed polynomial in $n\ge1$, the machine halts in $T$ steps bounded by a fixed polynomial in $n$.
Then a word RAM with words of $O(\log(n+1))$ bits simulates the machine in $O(1+I+T)$ word operations (hence $O(I+T)$ when $I+T\ge1$).
\end{lemma}

\begin{proof}
Number the starting cell of each tape zero and store the input from cell zero onwards on the input tape.
For a given head let $i_t$ be its position after $t$ steps.
Initially $|i_0|=0$.
Each move has length at most one, so if $t<T$ and $|i_t|\le t$ the triangle inequality gives
\[
|i_{t+1}|=|i_t+(i_{t+1}-i_t)|\le |i_t|+|i_{t+1}-i_t|\le t+1.
\]
Thus $|i_t|\le t\le T$ throughout the computation by induction.
The visited positions lie in $[-T,T]$.
For $I>0$ the input occupies positions $0$ through $I-1$, with $I-1\le I+T$ since $T\ge0$.
For $I=0$ there are no input positions.
The input and all visited cells thus lie between $-T$ and $I+T$.
Counting both endpoints gives $(I+T)-(-T)+1=I+2T+1$ positions per tape.
On a fixed number $s$ of tapes this interval occupies at most $s(I+2T+1)$ cells.
Applying \Cref{lem:poly-power} to the polynomial upper bounds on $I$ and $T$ gives fixed $A\ge1$ and $j\ge0$ with $I,T\le A(n+1)^j$.
Since $1\le A(n+1)^j$, we have $s(I+2T+1)\le s(1+2+1)A(n+1)^j=C(n+1)^j$ with $C=4sA\ge1$ fixed.
By \Cref{lem:poly-power} (applied to the fixed polynomial $C(n+1)^j$), there is a fixed integer $b\ge0$ with $s(I+2T+1)\le(n+1)^b$, so the cell count has signed binary length at most $(b+2)\log(n+1)$.

Number the nonnegative and negative sides of the $s$ tapes separately with distinct codes $c$ from $0$ to $2s-1$.
For cell $i$ use address $2s|i|+c$.
For magnitude $|i|$ these addresses lie between $2s|i|$ and $2s|i|+2s-1$ since $0\le c\le2s-1$.
For $|i|<|i'|$, integrality gives $|i|+1\le|i'|$.
Multiplying by $2s>0$ and comparing consecutive integers gives $2s|i|+2s-1<2s(|i|+1)\le2s|i'|$, so the two address blocks are disjoint.
Within a block the code gives the tape and the side, so together with $|i|$ it determines $i$ on that tape.
Zero belongs only to the nonnegative side.

For each input or visited position $i$ we have $-(I+T)=-I-T\le -T\le i\le I+T$, using $I\ge0$ and the interval above.
These two outer bounds give $|i|\le I+T$.
Since $|i|\le I+T$ and $c\le2s-1$, multiplication by $2s>0$ and addition give
\[
2s|i|+c\le2s(I+T)+(2s-1)=2s(I+T+1)-1<2s(I+T+1).
\]
As $T\ge0$, we also have $2s(I+T+1)\le2s(I+2T+1)$.
This doubles the preceding upper bound on the cell count.
If the original bound uses $u$ magnitude bits, it is below $2^u$.
Twice that bound is below $2\cdot 2^u=2^{u+1}$, so one extra bit suffices.
Store one code for each tape and side in a table of $2s$ entries in fixed reserved words separate from the tape-cell addresses $2s|i|+c$.
Since $s$ is fixed, even scanning this table for the given tape and sign takes constant time.
A sign test, negation if needed, multiplication and addition suffice.

To encode the fixed alphabet of $q$ tape symbols (including the blank) as binary strings, put $b_q=\lceil\log q\rceil$.
Two choices at each of $b_q$ positions give $2^{b_q}$ strings.
For $q=1$ the length is $\lceil\log 1\rceil=0$, giving just the empty string since $2^0=1$.
Since $2^x$ increases, $2^{b_q}\ge2^{\log q}=q$, so the binary strings of length $b_q$ suffice to distinguish $q$ objects.
For the fixed alphabet this length is constant, so one word suffices for a symbol.
Indeed $n\ge1$ gives $\log(n+1)\ge1$, so $b_q\le b_q\log(n+1)$ by multiplication by $b_q\ge0$.

For $q$ symbols including the blank, reserve the all-zero string as the code for the blank, using the empty string when $q=1$.
Subtracting one from $2^{b_q}\ge q$ leaves $2^{b_q}-1\ge q-1$ codes for the other $q-1$ symbols.
Store both endpoints of the initialized interval on each tape.
After copying $I>0$ input symbols, the input tape has endpoints $0$ and $I-1$.
On every tape without input, including the input tape if $I=0$, write a blank at zero and set both endpoints to zero.

After each move compare the head position with both endpoints.
A unit move outside the interval reaches the next cell, so write a blank there and move that endpoint to the new cell.
Initially every cell between the endpoints is initialized.
A move inside the interval changes neither endpoint.
A move outside adds exactly the adjacent cell just initialized, so induction preserves the property.
Thus every endpoint is an input position or a visited position, since zero is the starting head position and only a head move can extend the interval.

Each head position or endpoint $i$ satisfies $|i|\le 2s|i|+c$ since $s\ge1$ and $c\ge0$, so the address bound plus one sign bit suffices.
The finitely many states need only a fixed number of bits, which fits by increasing the constant in the word length since $\log(n+1)\ge1$.
Store the state, endpoints and head positions in separate fixed reserved words.
Each transition reads and writes at most one symbol per tape, updates the state by a fixed finite table and adds $-1$, $0$ or $1$ to each head position.
Since $s$ is fixed, this costs a constant number of word operations.
Initializing the state and the fixed number of tapes takes constant work apart from copying $I$ symbols.
Take $C_0$ to be the largest of the constant bounds for setup, copying one symbol and one transition.
The total is at most $C_0+IC_0+TC_0=C_0(1+I+T)$ by counting the copies and transitions and factoring.
With $T$ transitions, adding setup, copying and transition costs gives $O(1)+I\cdot O(1)+T\cdot O(1)=O(1+I+T)$ word operations, including when $I=T=0$.
For $I+T\ge1$ we have $1+I+T\le2(I+T)$, giving $O(I+T)$.
\end{proof}

\subsection{Arithmetic, Combinatorial, and Growth Tools}
\label{subsec:tools}

For our screening tests and reductions we need exact rational arithmetic, bit-length-aware sorting, subset counting, finite probability spaces, logarithmic-below-linear growth bounds, rational denominator clearing, and elementary ReLU perturbation inequalities.

\begin{theorem}[Exact arithmetic and sorting]
\leavevmode\phantomsection\label{thm:rational}%
Given rational fractions represented by signed binary numerators and positive binary denominators $(p_1,q_1),(p_2,q_2)\in\Z\times\Z_{>0}$ of total binary length $L\ge1$, one can compute in deterministic polynomial bit time in $L$ (with an absolute exponent):
(i) reduced lowest-terms $(p',q')\in\Z\times\Z_{>0}$ with $p'q_1=p_1q'$ and greatest common divisor $\gcd(|p'|,q')=1$;
(ii) the exact order relation between $p_1/q_1$ and $p_2/q_2$ (equivalently between $p_1q_2$ and $p_2q_1$, by multiplying both sides by $q_1q_2>0$); and
(iii) representations $(p',q')\in\Z\times\Z_{>0}$ of $p_1/q_1+p_2/q_2$, $p_1/q_1-p_2/q_2$, $(p_1/q_1)(p_2/q_2)$, and (when $p_2\ne0$) $(p_1/q_1)/(p_2/q_2)$~\cite[Section~2.3 and Theorem~5.1]{Schrijver86}.

In~(i), the reduced pair is uniquely given by $p'=p_1/g$ and $q'=q_1/g$, where $g=\gcd(|p_1|,q_1)\ge1$ ($1$ divides both $|p_1|$ and $q_1>0$ and no divisor exceeds $q_1$).
Indeed, setting $p_0=p_1/g$ and $q_0=q_1/g$, any positive common divisor $d$ of $|p_0|,q_0$ makes $dg$ divide $|p_1|,q_1$, forcing $dg\le g$, hence $d\le1$ on dividing by $g>0$ and $d=1$, so $\gcd(|p_0|,q_0)=1$.
Dividing $p'q_1=p_1q'$ by $g>0$ yields $p'q_0=p_0q'$, so Euclid's lemma (since $\gcd(|p'|,q')=\gcd(|p_0|,q_0)=1$) forces $q'\mid q_0$ and $q_0\mid q'$, whence $q'\le q_0\le q'$ (by positivity), $q'=q_0$, and canceling $q_0>0$ gives $p'=p_0$.
Because $g\ge1$, we obtain $|p'|\le|p_1|$ and $1\le q'\le q_1$; when $p_1=0$ or $q_1\mid p_1$, the positive integer $q_1$ divides both $|p_1|$ and $q_1$ and no divisor exceeds $q_1$, so $g=q_1$ and $q'=1$.

For integers $s\ge2$ and $b\ge1$, a deterministic Turing machine with a fixed number of tapes can sort $s$ nonnegative integers given in binary with $b$ bits each in $O(sb\log s)$ steps~\cite[Lemma~20]{SalamonW23}.
\end{theorem}

We next record the elementary linear and quadratic bit-step bounds for signed-integer comparison, addition, subtraction, and multiplication on a deterministic multi-tape Turing machine, which we use in \Cref{sec:one,sec:algorithm,sec:lower-bounds-one,sec:lower-bounds-networks}.

\begin{lemma}[Signed-integer arithmetic in bit time]
\leavevmode\phantomsection\label{lem:signed-tm-arith}%
On a deterministic multi-tape Turing machine with a fixed number of tapes, comparing, adding, or subtracting two signed integers of at most $L\ge1$ bits takes $O(L)$ bit operations, and multiplying them takes $O(L^2)$ bit operations.
\end{lemma}

\begin{proof}
For integers of at most $L$ bits, compare signs first, treating zero as nonnegative.
For equal signs compare magnitudes, reversing the order for negative integers.
After padding both magnitudes with leading zeros to $L$ bits, write them as $u=\sum_{i=0}^{L-1}u_i 2^i$ and $v=\sum_{i=0}^{L-1}v_i 2^i$ ($u_i,v_i\in\{0,1\}$).
If no bit differs, then $u=v$.
Otherwise let $j$ be the largest index with $u_j\ne v_j$; if $u_j=1$ and $v_j=0$, then since $u_i-v_i\ge -1$ for $i<j$, item~2 of \Cref{lem:binary-bounds} gives
\[
u-v=2^j+\sum_{i=0}^{j-1}(u_i-v_i)2^i\ge 2^j-\sum_{i=0}^{j-1}2^i=2^j-(2^j-1)=1>0
\]
(including $j=0$, where the empty sum is $0$), and exchanging $u$ and $v$ gives $v-u\ge1>0$ (hence $u<v$) when $u_j=0$ and $v_j=1$, so the first differing bit from the left decides the order.

Subtraction $a-b$ reduces to addition $a+(-b)$ by flipping the sign bit of $b$ (leaving zero unchanged).
To add numbers of equal sign, add magnitudes $u=\sum_{i=0}^{L-1}u_i2^i$ and $v=\sum_{i=0}^{L-1}v_i2^i$ from low to high bits with initial carry $c_0=0$: at position $i$, $u_i+v_i+c_i\in\{0,1,2,3\}$ is written as $r_i+2c_{i+1}$ with output bit $r_i\in\{0,1\}$ and next carry $c_{i+1}\in\{0,1\}$.
Multiplying $u_i+v_i+c_i=r_i+2c_{i+1}$ by $2^i$ and summing over $i=0,\ldots,L-1$ telescopes the carry terms $\sum_{i=0}^{L-1}(c_i2^i-c_{i+1}2^{i+1})=c_0-2^Lc_L=-2^Lc_L$, giving $u+v=\sum_{i=0}^{L-1}r_i2^i+2^Lc_L$; keeping $c_L$ as bit $L$ yields $u+v$, and we keep the common sign.
For opposite signs use commutativity to order the inputs as $a$ and $-b$ with $a,b\ge0$.
Their sum is $a-b$, which is zero for $a=b$, positive for $a>b$ and equal to $-(b-a)$ for $a<b$ by reversing the subtraction.
Thus first compare the two magnitudes in $O(L)$ bit operations by the comparison routine above, then subtract the smaller magnitude from the larger (adding $O(L)$ bit operations) and use the sign of the larger, returning zero for a tie.

To subtract $v\le u$, at each position $i=0,\ldots,L-1$ from low to high with initial borrow $\beta_0=0$, form $u_i-v_i-\beta_i\in\{-2,-1,0,1\}$; set outgoing borrow $\beta_{i+1}=1$ and $r_i=u_i-v_i-\beta_i+2\in\{0,1\}$ if this is negative, and $\beta_{i+1}=0$, $r_i=u_i-v_i-\beta_i\in\{0,1\}$ otherwise.
In every case $u_i-v_i-\beta_i+2\beta_{i+1}=r_i$.
Multiplying by $2^i$ and summing over $i=0,\ldots,L-1$ telescopes $\sum_{i=0}^{L-1}(-\beta_i2^i+\beta_{i+1}2^{i+1})=-\beta_0+2^L\beta_L=2^L\beta_L$, yielding $u-v=R-2^L\beta_L$, where $R=\sum_{i=0}^{L-1}r_i2^i$ satisfies $0\le R\le\sum_{i=0}^{L-1}2^i=2^L-1$ by item~2 of \Cref{lem:binary-bounds}.
If $\beta_L=1$, then $u-v=R-2^L\le(2^L-1)-2^L=-1$, contradicting $u\ge v$.
Thus $\beta_L=0$ and $u-v=R$.
Each position uses two input bits and a carry or borrow bit, with two choices each, so a fixed table of $2^3=8$ cases suffices.
Thus comparison, addition, and subtraction each take constant work per input bit and at most one extra write (plus a bounded number of linear padding/reversal passes), or $O(L)$ bit operations.

For multiplication return zero if either magnitude vanishes.
Otherwise the product is positive for equal signs and negative for opposite signs.
Pad both nonzero magnitudes with leading zeros to $L$ bits, writing $u=\sum_{r=0}^{L-1}u_r2^r$ and $v=\sum_{i=0}^{L-1}v_i2^i$, and multiply them as follows.
By distributivity, $uv=\sum_{i=0}^{L-1}v_i(u\cdot 2^i)$, where $u\cdot 2^i=\sum_{r=0}^{L-1}u_r2^{r+i}$ is $u$ shifted left by $i$ places.
Thus each bit $v_i=1$ ($0\le i<L$) contributes one shifted copy of $u$, giving at most $L$ copies.
By item~2 of \Cref{lem:binary-bounds}, $0<u,v\le 2^L-1<2^L$, so $uv<2^L2^L=2^{2L}$.
Each partial sum adds a subset of the nonnegative terms $v_iu2^i$, hence lies in $[0,uv]\subset[0,2^{2L})$ and fits in $2L$ magnitude bits by item~3 of \Cref{lem:binary-bounds}.
Add each shifted copy into the running $2L$-bit partial sum using the carry rule above over positions $0,\ldots,2L-1$, writing $R'=\sum_{i=0}^{2L-1}r_i2^i\ge0$ for the $2L$-bit output: if the final carry $c_{2L}$ were $1$, the telescoping identity would give partial sum $R'+2^{2L}c_{2L}\ge 2^{2L}$, contradicting that every partial sum is strictly below $2^{2L}$, so $c_{2L}=0$ and no carry occurs beyond the $2L$ positions.
For position $i$, write the shifted copy in low-to-high order by writing $i$ zeros followed by at most $L$ bits ($i+L<2L$ writes), tracking $i$ in unary on a separate tape; a fixed number of scans of at most $2L$ positions per tape suffices to align, add, and rewind.
At most $L$ shifts and additions therefore cost $O(L\cdot 2L)=O(L^2)$ bit operations.
\end{proof}

The lower-bound reductions in \Cref{sec:lower-bounds-one,sec:lower-bounds-networks} sort signed integers of bounded magnitude length.
Translating by a power of two reduces signed sorting to the nonnegative routine of \Cref{thm:rational}.

\begin{lemma}[Sorting signed integers in bit time]
\leavevmode\phantomsection\label{lem:signed-sort}%
Given a list of $s\ge0$ signed integers whose binary magnitudes have at most $b\ge1$ bits (counting one bit for zero), a deterministic Turing machine with a fixed number of tapes sorts the list in nondecreasing order in $O(1+s(b+1)\log(s+2)+s\operatorname{poly}(b))$ bit steps (hence $O(s(b+1)\log(s+2)+s\operatorname{poly}(b))$ when $s\ge1$).
\end{lemma}

\begin{proof}
An empty list ($s=0$) or a singleton ($s=1$) is already sorted in $O(1+s(b+1))$ bit steps.
For $s\ge2$ entries, let $b_0$ be the largest binary magnitude length present in the list (so $b_0$ is an integer with $1\le b_0\le b$), counting one bit for zero.
Scan the entries, keeping the largest magnitude length seen so far, initially zero.
For each entry start a counter at zero and increment it once per magnitude bit.
Compare the final count with the saved maximum and replace the maximum if the count is larger.
This keeps the larger of the previous maximum and the new length, so after the scan the maximum is $b_0\le b$.
Each count $c$ satisfies $0\le c\le b_0<2^{b_0}$ by item~1 of \Cref{lem:binary-bounds}, hence fits in $b_0$ magnitude bits by item~3 of \Cref{lem:binary-bounds} (since $b_0\ge1$).
At most $b_0$ increments, one comparison and at most one copy per entry take $O((b_0+2)b_0)$ bit steps by scanning and rewinding at most $b_0$ positions per counter per operation.

By item~3 of \Cref{lem:binary-bounds}, each entry $x$ (having magnitude length at most $b_0$) satisfies $|x|<2^{b_0}$, hence $-2^{b_0}<x<2^{b_0}$.
Adding $2^{b_0}$ throughout gives $0<x+2^{b_0}<2^{b_0}+2^{b_0}=2^{b_0+1}$.
For entries $x,x'$ the difference $(x+2^{b_0})-(x'+2^{b_0})=x-x'$ by cancellation.
Its sign, including zero, is unchanged, so the translation preserves order and equality.
Pad the translated integers with leading zeros to $b_0+1$ bits.
They are nonnegative and have this common width, so \Cref{thm:rational} sorts them in $O(s(b_0+1)\log s)$ bit steps.

The offset $2^{b_0}$ uses one followed by $b_0$ zeros in binary (constructed in $O(b_0^2)$ bit steps once $b_0$ is known by decrementing a $b_0$-bit copy of $b_0$ down to zero, writing one zero per decrement).
Subtracting it gives $(x+2^{b_0})-2^{b_0}=x$ by cancellation, recovering the signed entries in order.
In particular $x<0$ exactly when $x+2^{b_0}<2^{b_0}$, by adding $2^{b_0}$ to both sides.
If $x+2^{b_0}<2^{b_0}$, the magnitude is $|x|=-x=2^{b_0}-(x+2^{b_0})$ by negating the difference.
Otherwise $x\ge0$ and $|x|=x=(x+2^{b_0})-2^{b_0}$, including zero when the translated value equals $2^{b_0}$.
After subtraction, store the recovered sign and magnitude separately in the same $b_0+1$ positions, since $|x|<2^{b_0}$ leaves at most $b_0$ magnitude bits.
Reserving $b_0$ positions for the magnitude leaves $(b_0+1)-b_0=1$ for the sign by cancellation.
By \Cref{lem:signed-tm-arith}, each forward or backward translation by $2^{b_0}$ (an integer of $b_0+2$ signed bits) takes $O(b_0+2)$ bit steps per entry, and padding takes $O(b_0+1)$ bit steps per entry; combining with the initial $O(s(b_0+2)b_0)$ scan bound gives $O(s\operatorname{poly}(b_0))$ bit steps for the scan, padding, and both translations.
Since $b_0\le b$ and $\log s\le\log(s+2)$, the total time is $O(1+s(b+1)\log(s+2)+s\operatorname{poly}(b))$ bit steps (and $1$ is absorbed when $s\ge1$).
\end{proof}

Two of our running time bounds count subsets by their size.
For nonnegative integers $u,v$ write $\binom uv$ for the number of $v$-element subsets of a set of $u$ elements, zero for $v>u$.

\begin{lemma}[Counting subsets]
\leavevmode\phantomsection\label{lem:subsets}%
A set of $n\ge0$ elements has $2^n$ subsets~\cite[Theorem~4.5.5]{LehmanLM15}.
For $0\le j\le n$ we have $\binom nj=n!/(j!(n-j)!)$, with $0!=1$~\cite[Rule~14.5.1]{LehmanLM15}.
For integers $1\le r\le n$,
\[
\sum_{j=0}^r\binom nj\le(en/r)^r
\]
by~\cite[Lemma~A.1]{BaldiV19}, where $e=\exp(1)=2.718\ldots<3$~\cite[p.~256]{LehmanLM15}.
\end{lemma}

Two probabilistic counting arguments in \Cref{sec:one,sec:algorithm} (\Cref{prop:isolation-miss-count,loc:subdivision}) use finite probability spaces.
We record the definitions and linearity of expectation once here.

\begin{definition}[Finite probability spaces and expectation]
\leavevmode\phantomsection\label{def:finite-probability}%
A \emph{finite probability space} is a nonempty finite set $\Omega$ with a nonnegative real probability $p(\omega)$ for every $\omega\in\Omega$ satisfying $\sum_{\omega\in\Omega} p(\omega)=1$.
An \emph{event} is a subset $A\subseteq\Omega$, with probability $\Pr[A]=\sum_{\omega\in A} p(\omega)$.
A \emph{real random variable} is a function $X\colon\Omega\rightarrow\R$, with \emph{expectation} (or \emph{mean}) $\mathbb{E}[X]=\sum_{\omega\in\Omega} p(\omega)X(\omega)$.
For any finite family of real random variables $X_1,\ldots,X_n$ on $\Omega$, linearity of finite sums gives $\mathbb{E}\left[\sum_{i=1}^n X_i\right]=\sum_{i=1}^n\mathbb{E}[X_i]$.
\end{definition}

We will also use the following elementary bound to absorb polylogarithmic factors into a linear factor of $m$.

\begin{lemma}[Logarithmic powers below linear growth]
\leavevmode\phantomsection\label{lem:log-power}%
For every integer $l\ge1$, with $C_l=2(2l)^l 2^l\ge1$ we have $(1+\log(2m))^l\le C_l m$ for every integer $m\ge1$.
\end{lemma}

\begin{proof}
Set $j=\lceil\log(2m)/l\rceil$.
Since $m\ge1$, we have $\log(2m)\ge1$, so $j$ is a positive integer.
The ceiling satisfies $\log(2m)/l\le j<\log(2m)/l+1$.
Multiplying by $l>0$ gives
\[
\log(2m)\le lj<\log(2m)+l .
\]
By item~1 of \Cref{lem:binary-bounds}, $j<2^j$.
Thus $1+\log(2m)\le2\log(2m)\le2lj<2l\cdot2^j$, using $\log(2m)\ge1$ and $2l>0$.
Raising to the positive integer power $l$ gives
\[
(1+\log(2m))^l<(2l\cdot2^j)^l=(2l)^l 2^{lj}
<(2l)^l 2^l\cdot 2m .
\]
The equality uses the product rule for powers and $(2^j)^l=2^{lj}$.
For the second inequality, $lj<\log(2m)+l$ gives $2^{lj}<2^{\log(2m)+l}$ by monotonicity.
The exponent sum rule and inversion of the logarithm give $2^{\log(2m)+l}=2^{\log(2m)}2^l=2m\cdot2^l$.
Multiplying the strict comparison by $(2l)^l>0$ and reordering gives $(1+\log(2m))^l\le C_l m$ with $C_l=2(2l)^l 2^l\ge1$.
\end{proof}

The upper-bound algorithms in \Cref{sec:one,sec:algorithm} begin by clearing all rational denominators of a training sample into a single integer instance.
We record this reduction once here.

\begin{lemma}[Clearing rational denominators in training instances]
\leavevmode\phantomsection\label{lem:clear-denominators}%
Given a rational training sample $(x_1,y_1),\dots,(x_m,y_m)\in\mathbb{Q}^d\times\mathbb{Q}$ and rational cutoff $\gamma\in\mathbb{Q}$ of total binary length $\tau$ for any network architecture $G$ with ReLU and identity activations, let $D\in\Z_{>0}$ be the product of the positive denominators of all input coordinates, labels, and $\gamma$, and let $m_{\le 0}:=|\{i\in[m]:y_i\le0\}|$ be the number of nonpositive labels.
Then $1\le D<2^\tau$, and the scaled integer instance $\tilde x_i=Dx_i\in\Z^d$, $\tilde y_i=Dy_i\in\Z$ ($i\in[m]$), $\tilde\gamma=D^2\gamma\in\Z$, and $\tilde B=\tilde\gamma-\sum_{i:\tilde y_i\le0}\tilde y_i^2=D^2B\in\Z$ satisfies:
\begin{enumerate}
\item $|\tilde x_{ij}|,|\tilde y_i|<2^{2\tau}$, $0\le\tilde y_i^2<2^{4\tau}$, $|\tilde\gamma|<2^{3\tau}$, and $|\tilde B|<2^{5\tau}$ (so every scaled coordinate and label fits in $2\tau+1$ signed bits, every squared label in $4\tau+1$ signed bits, $\tilde\gamma$ in $3\tau+1$ signed bits, and $\tilde B$ and all prefix sums of $\tilde y_i^2$ in $5\tau+1$ signed bits).
\item Under the invertible linear map $\beta=(w_{uv},b_v)\mapsto\beta'=(w_{uv},Db_v)$ (keeping all edge weights unchanged and multiplying every bias by $D>0$), every vertex activation scales by $D$ ($a_v(\beta',Dx_i)=Da_v(\beta,x_i)$) and every squared residual scales by $D^2$.
Consequently, feasibility against $\tilde\gamma$, the signs of all $y_i$ and of $B$, the nonpositive count $m_{\le 0}$, the affordable miss count $k$ (when $B\ge0$), and the miss set of each predictor are unchanged, while convex covers (with their sizes) and connected components (with their count) of the feasible parameter set are preserved bijectively.
\item Computing $D$, $(\tilde x_i,\tilde y_i,\tilde\gamma)$, $\tilde y_i^2$, $m_{\le 0}$, $\tilde B$, and (when $B\ge0$) the affordable count $k$ takes deterministic polynomial bit time in $\tau$ with an absolute exponent (independent of $d$ and $G$).
\end{enumerate}
\end{lemma}

\begin{proof}
Index the positive denominators of all input coordinates, labels, and $\gamma$ by $i$, writing $q_i$ for each denominator and $\ell_i$ for its bit length ($\ell_i=0$ for an implicit denominator $q_i=1$), and put $b_0=\sum_i\ell_i\le\tau$.
Each explicit denominator has magnitude length $\ell_i\ge1$, so item~3 of \Cref{lem:binary-bounds} gives $0<q_i<2^{\ell_i}$, while any implicit denominator $q_i=1$ satisfies $q_i=1\le 2^0$.
If at least one denominator is explicit, then
\[
D=\prod_i q_i<\prod_i 2^{\ell_i}=2^{\sum_i\ell_i}=2^{b_0}\le 2^\tau,\qquad D^2<2^{2b_0};
\]
otherwise every $q_i=1$, so $D=1<2^\tau$ directly since $\tau\ge1$ (and $D^2=1<2^{2\tau}$).
In either case $D<2^\tau$.
For each input fraction $p/q$, the numerator $p$ has magnitude length at most $\tau$, so item~3 of \Cref{lem:binary-bounds} gives $|p|<2^\tau$, and since $q$ is one of the positive integer factors in the product defining $D$, $q$ divides $D$ and hence $1\le D/q\le D<2^\tau$.
Multiplying these bounds gives
\[
|\tilde x_{ij}|,|\tilde y_i|<2^{2\tau},\qquad
0\le \tilde y_i^2<2^{4\tau},\qquad
|\tilde\gamma|=|p|D(D/q)<2^{3\tau}.
\]
For any integer $u\ge1$, a sum of at most $m$ integers of magnitude below $2^u$ has magnitude below $m2^u<2^{u+\lceil\log(m+1)\rceil}\le 2^{u+m}\le 2^{u+\tau}$ (since $m+1\le 2^m$ by item~1 of \Cref{lem:binary-bounds} gives $\lceil\log(m+1)\rceil\le m\le\tau$).
In particular, since $|\tilde\gamma|<2^{3\tau}<2^{4\tau}$ (as $\tau\ge1$), $\sum_{i:\tilde y_i\le 0}\tilde y_i^2<m2^{4\tau}$ (including $0<m2^{4\tau}$ when no label is nonpositive), and $m+1\le 2^m\le 2^\tau$ (by item~1 of \Cref{lem:binary-bounds} and $m\le\tau$), the triangle inequality gives
\[
|\tilde B|=|D^2 B|\le|\tilde\gamma|+\sum_{i:\tilde y_i\le 0}\tilde y_i^2<2^{4\tau}+m2^{4\tau}=(m+1)2^{4\tau}\le 2^{5\tau},
\]
and every partial sum of $\tilde y_i^2$ is nonnegative and strictly below $m2^{4\tau}<(m+1)2^{4\tau}\le 2^{5\tau}$.
Applying item~3 of \Cref{lem:binary-bounds} to the strict bounds $2^{2\tau},2^{4\tau},2^{3\tau},2^{5\tau}$ (adding one sign bit) yields the signed bit-length bounds $2\tau+1,4\tau+1,3\tau+1,5\tau+1$, proving item~1.

For item~2, by topological induction on $G$, raw inputs scale by $D$, each preactivation satisfies $z_v(\beta',Dx_i)=Db_v+\sum_{u\to v}w_{uv}(Da_u(\beta,x_i))=Dz_v(\beta,x_i)$, an identity neuron returns $Dz_v$, and a ReLU returns $\relu{Dz_v}=D\relu{z_v}$ since $D>0$.
Hence every squared residual satisfies $(f_{\beta'}(Dx_i)-\tilde y_i)^2=(Df_\beta(x_i)-Dy_i)^2=D^2(f_\beta(x_i)-y_i)^2$, so the total loss scales by $D^2>0$ ($\mathcal L'(\beta')=D^2\mathcal L(\beta)$) and feasibility is preserved ($\mathcal L'(\beta')\le\tilde\gamma=D^2\gamma\Leftrightarrow\mathcal L(\beta)\le\gamma$).

Dividing every bias by $D$ gives the inverse linear map $\beta'=(w_{uv},b'_v)\mapsto\beta=(w_{uv},D^{-1}b'_v)$.
Each coordinate function of both maps is either a coordinate projection itself or a constant multiple ($D$ or $D^{-1}$) of a coordinate projection, hence continuous by \Cref{thm:compact-facts}, so both maps are continuous bijections.
Because both maps are linear bijections, they preserve line segments $(1-t)\beta_1+t\beta_2$ in both directions, mapping convex subsets to convex subsets and therefore mapping any convex cover $F=\bigcup_{j=1}^M C_j$ of the feasible set bijectively to a convex cover $F'=\bigcup_{j=1}^M C'_j$ of the same size.
By \Cref{thm:compact-facts}, continuous maps preserve connected sets, so both maps preserve connected subsets of the feasible sets; if $C$ is a connected component of $F$, its image $C'$ is connected in $F'$, and any connected $K'\subseteq F'$ containing $C'$ has connected preimage $K\subseteq F$ containing $C$, forcing $K=C$ by maximality and hence $K'=C'$, while bijectivity keeps distinct components disjoint.
Thus connected components are preserved in bijection.
Since $D>0$, we have $y_i\le 0\Leftrightarrow \tilde y_i=Dy_i\le 0$ (preserving $m_{\le 0}$ and the positive-row index set), $0<y_i\le y_j\Leftrightarrow 0<D^2y_i^2\le D^2y_j^2$ (preserving the sorted order of positive label squares), $\tilde B=D^2B$ has the same sign as $B$, $f_{\beta'}(Dx_i)=Df_\beta(x_i)=0\Leftrightarrow f_\beta(x_i)=0$ (preserving miss sets), and for every prefix $I$ of the sorted positive rows, $\sum_{i\in I}y_i^2\le B\Leftrightarrow\sum_{i\in I}\tilde y_i^2\le\tilde B$ (preserving $k$).

For item~3, since each explicit denominator has $\ell_i\ge1$, there are at most $\sum_i\ell_i=b_0\le\tau$ explicit denominators, so forming $D$ one factor at a time uses at most $b_0\le\tau$ multiplications (skipping implicit denominators $q_i=1$; every partial product is at most $D$).
We then scale all $m(d+1)+1\le\tau(\tau+1)+1$ entries: for each entry with denominator $q$, we reduce the $O(\tau)$-bit fraction $(D,q)$ directly by \Cref{thm:rational}(i) to $(D/q,1)$ (since $q\mid D$), multiply by the numerator, and multiply once more by $D$ for $\tilde\gamma=D^2\gamma$.
Next we count $m_{\le 0}$ in one scan of the $m\le\tau$ labels, and compute the $m$ squares $\tilde y_i^2$ and $\tilde B$ using $m$ multiplications, at most $m$ additions, and one subtraction.
We then sort the positive $\tilde y_i^2$ by selection sort, keeping the positive squares on a tape with one selection flag per square.
Each selection uses four passes---scan forward for the minimum unmarked square, rewind, scan forward to mark and copy its first unmarked occurrence, and rewind---requiring at most $4m$ record visits per selection, and across all selections at most $2m^2\le2\tau^2$ comparisons and at most $4m^2\le4\tau^2$ visits in all.
Finally, when $\tilde B\ge0$, we scan at most $m$ prefix sums to find $k$ (with $k=0$ if there are no positive rows).
Summing these counts gives $O(\tau^2)$ integer operations on $O(\tau)$-bit integers (by item~1, treated as fractions with denominator $1$ when invoking \Cref{thm:rational}), plus at most $4\tau^2$ selection-sort record visits of $O(\tau)$ bits each ($O(\tau^3)$ tape-traversal bit steps), taking deterministic polynomial bit time in $\tau$ with an absolute exponent by \Cref{thm:rational}.
\end{proof}

Finally, to bound the effect of small parameter perturbations on single-row squared residuals across the lower bounds in \Cref{sec:lower-bounds-one,sec:lower-bounds-networks}, we isolate two elementary inequalities for ReLU and squared differences.

\begin{lemma}[ReLU Lipschitz and single-row square bounds]
\leavevmode\phantomsection\label{lem:relu-lipschitz}%
For all real numbers $u,v$, we have $|\relu{v}-\relu{u}|\le|v-u|$.
Moreover, for any real $T_*\ge0$ and real numbers $u,u'$ with $|u|\le T_*$ and $|u'-u|\le T_*$,
\[
(u')^2-u^2\le 3T_*|u'-u|.
\]
\end{lemma}

\begin{proof}
For real $u\le v$, we have $0\le\relu{v}-\relu{u}\le v-u$.
If $v\le0$ both outputs vanish, and if $u\ge0$ the difference is $v-u$.
These cases agree when $u=v=0$.
Otherwise $u<0<v$ and the difference is $v-0=v>0$, at most $v-u$ since $-u>0$.
For $u\le v$ both differences are nonnegative, so $|\relu{v}-\relu{u}|=\relu{v}-\relu{u}$ and $|v-u|=v-u$.
Interchanging the arguments negates both differences and leaves their absolute values unchanged, giving $|\relu{v}-\relu{u}|\le|v-u|$ in either order.

For the second inequality, the triangle inequality in dimension one from \Cref{thm:linear-facts} gives
\[
|u'+u|=|(u'-u)+2u|\le |u'-u|+2|u|\le T_*+2T_*=3T_* .
\]
Factoring the difference of squares and bounding it by its absolute value gives
\[
(u')^2-u^2\le |(u'-u)(u'+u)|=|u'-u|\cdot|u'+u|\le 3T_*|u'-u|.
\]
\end{proof}

\section{One ReLU}
\label{sec:one}

This section settles the single-neuron picture for a freely trainable biased ReLU: \Cref{subsec:affordable} locates all possible misses in deterministic polynomial bit time and proves the budget-sensitive decision bound (\Cref{thm:affordable}), \Cref{subsec:components} bounds the number of connected components and minimum convex-cover size of the feasible parameter set (\Cref{prop:relu-loss-components,cor:convex-cover-lower}), and \Cref{subsec:weighted} lets the input dimension vary on binary labels to establish $\mathsf{W[P]}$-completeness in the nonnegative integer cutoff (\Cref{thm:relu-budget-circuit}).

\subsection{Localizing Misses and Deciding Feasibility}
\label{subsec:affordable}

To compare the two ReLU pieces on a positive row with label $y>0$, note that a nonpositive preactivation gives prediction zero and loss $(0-y)^2=y^2$, whereas raising a nonnegative preactivation toward $y$ strictly lowers the loss.
Specifically, for $0\le u<v\le y$, increasing the preactivation from $u$ to $v$ decreases the loss.
Both scores are nonnegative, so $\relu{u}=u$ and $\relu{v}=v$.
For $z=u$ and for $z=v$, we have $z-y=-(y-z)$ and hence $(z-y)^2=(-1)^2(y-z)^2=(y-z)^2$.
Thus the losses are $(y-u)^2$ and $(y-v)^2$.
For real $A,B$, distributing gives $(A-B)(A+B)=A^2+AB-BA-B^2=A^2-B^2$ since $AB=BA$.
Applying this identity with $A=y-u$ and $B=y-v$ gives
\[
(y-u)^2-(y-v)^2
=\left((y-u)-(y-v)\right)\left((y-u)+(y-v)\right)
=(v-u)(2y-u-v)>0 ,
\]
since $2y-u-v=(v-u)+2(y-v)\ge v-u>0$.
In the first factor the $y$ terms cancel, giving $(y-u)-(y-v)=-u+v=v-u$.
In the second, collecting the two copies of $y$ gives $(y-u)+(y-v)=2y-u-v$.
Distributing the factor $2$ gives $(v-u)+2(y-v)=v-u+2y-2v=2y-u-v$ since $v-2v=-v$.
Here $2(y-v)\ge0$ by $v\le y$, and $v-u>0$ by $u<v$.

Whereas the active piece moves smoothly toward zero loss on $[0,y]$, using the constant piece on a positive row fixes its loss at $y^2$ and means missing the row.
After the nonpositive baseline, the budget in \Cref{sec:preliminaries} permits at most $k$ misses for any one feasible vector.
We bound the size of their union over \emph{all} feasible vectors.
A positive row outside any list containing this union cannot have prediction zero at a feasible fit.
Otherwise that row would be a miss of this fit and hence belong to the list.
Thus its preactivation is positive by the maximum formula, and the ReLU returns the affine piece.
Thus only positive rows on the list require a branch choice.
For the nonpositive labels we will use one auxiliary variable per row, handling them all in a single quadratic objective with linear inequalities.

A real square matrix $H$ is symmetric if $H^\top=H$ and, when symmetric, is positive semidefinite if $x^\top Hx\ge0$ for every real column $x$ of its dimension.
A convex quadratic program minimizes a quadratic function with such a matrix subject to linear inequalities.
Vector inequalities compare corresponding entries.
Our decision procedure compares minima with a rational cutoff, including equality.
For this we use the exact algorithm of Kozlov, Tarasov, and Khachiyan~\cite{KozlovTK80}.

\begin{theorem}[Exact convex quadratic programming]
\leavevmode\phantomsection\label{thm:exact-qp}%
Let $H$ be a rational symmetric positive semidefinite $n\times n$ matrix for an integer $n\ge1$.
For an integer $r\ge0$, $c\in\mathbb Q^n$, $A\in\mathbb Q^{r\times n}$ and $b\in\mathbb Q^r$, consider minimizing $x^\top Hx+c^\top x$ over $x\in\R^n$ satisfying $Ax\le b$.
A deterministic algorithm running in polynomial bit time in the total binary encoding length of $(H,c,A,b)$ (with an absolute exponent, independent of $n$ and $r$) reports infeasibility, reports unboundedness below, or returns the exact minimum (a rational number $p_1/q_1\in\mathbb Q$ with $p_1\in\Z$ and $q_1\in\Z_{>0}$) and a rational minimizer $x^*\in\mathbb Q^n$.
This is the case of zero integer variables in Del Pia~\cite[Section~4, Theorem~3]{DelPia23}.
\end{theorem}

To count the tests we need an upper bound on the number of strict sign patterns.
A strict sign is $+$ for a positive value and $-$ for a negative value.
We count only vectors of signs with no zero evaluation.

\begin{lemma}[Strict sign patterns]
\leavevmode\phantomsection\label{lem:sign-count}%
Let $p\ge u\ge1$ be integers and let $z_1,\ldots,z_p$ be nonzero vectors in $\R^u$ defining distinct hyperplanes $z_i\cdot v=0$.
As $v$ ranges over $\R^u$ off these hyperplanes, the list of signs of $z_1\cdot v,\ldots,z_p\cdot v$ takes at most
\[
2\sum_{j=0}^{u-1}\binom{p-1}{j}
\]
distinct values~\cite[Lemmas~2.1 and~2.2(4)]{BaldiV19}.
\end{lemma}

With the miss convention of \Cref{sec:preliminaries}, a single ReLU misses row $i$ exactly when $y_i>0$ and $w\cdot x_i+b\le0$.
Indeed $\max\{w\cdot x_i+b,0\}$ is zero in this range and strictly positive when $w\cdot x_i+b>0$.
As in the miss budget definition, we reject instances with $B<0$ before applying the bounds involving $k$.
Before stating \Cref{thm:affordable}, we isolate the convex quadratic program that tests a fixed subset of candidate misses on an integer single-ReLU instance; it is reused in \Cref{subsec:components,subsec:weighted}.

\begin{lemma}[Convex quadratic test for a fixed miss pattern]
\leavevmode\phantomsection\label{lem:sign-pattern-qp}%
Consider a single freely trainable biased ReLU in dimension $d\ge1$ on an integer training sample $(x_1,y_1),\dots,(x_m,y_m)\in\Z^d\times\Z$ and integer cutoff $\gamma\in\Z$ arising from \Cref{lem:clear-denominators} with original bit length $\tau\ge\max\{m,d\}$ (so $|x_{ij}|,|y_i|<2^{2\tau}$ and $|\gamma|<2^{3\tau}$).
For any subset $S\subseteq\{i\in[m]:y_i>0\}$ of positive rows, write $t_i=w\cdot x_i+b$ and define the linear-inequality and quadratic-charge test requiring $t_i\le0$ for $i\in S$ (charging $y_i^2$), $t_i\ge0$ for positive rows $i\notin S$ (charging $(t_i-y_i)^2$), and an auxiliary variable $u_i$ with $u_i\ge0$, $u_i\ge t_i$ (charging $(u_i-y_i)^2$) for each row with $y_i\le0$, with total-charge condition
\[
\sum_{i\in S}y_i^2
+\sum_{\substack{i\in[m]:\\y_i>0,\ i\notin S}}(t_i-y_i)^2
+\sum_{\substack{i\in[m]:\\y_i\le0}}(u_i-y_i)^2
\le\gamma.
\]
Then:
\begin{enumerate}
\item Every feasible predictor $(w,b)$ with $t_i\le0$ on $S$ and $t_i\ge0$ on positive rows outside $S$ extends (via $u_i=\relu{t_i}$) to a solution of the test with total charge equal to its squared loss (at most $\gamma$); conversely, every solution of the test with total charge at most $\gamma$ projects onto a feasible predictor $(w,b)$.
\item Deciding whether the test has a solution of total charge at most $\gamma$ reduces to one exact convex quadratic program via \Cref{thm:exact-qp} and runs in deterministic polynomial bit time in $\tau$ with an absolute exponent (independent of $d$).
\end{enumerate}
\end{lemma}

\begin{proof}
We first verify the equivalence in item~1, then encode the test as a convex quadratic program for \Cref{thm:exact-qp}, and finally bound its bit length and construction time to establish item~2.

Impose $t_i\le0$ for $i\in S$ and $t_i\ge0$ for every other positive row $i\notin S$.
On each $i\in S$ charge $y_i^2$ since $t_i\le0$ gives prediction zero.
On every other positive row charge $(t_i-y_i)^2$ since $t_i\ge0$ gives prediction $t_i$.
At $t_i=0$ the latter charge is $(0-y_i)^2=(-y_i)^2=y_i^2$ since squaring removes the sign.
Thus the two charges agree at zero.

At each $y_i\le0$ introduce a variable $u_i$ with $u_i\ge0$ and $u_i\ge t_i$, and charge $(u_i-y_i)^2$.
The true prediction $a_i=\max\{0,t_i\}$ is one of $0,t_i$, and $u_i$ is at least both, so $u_i\ge a_i$; moreover, $a_i=\max\{0,t_i\}\ge0\ge y_i$ since $y_i\le0$, giving $u_i\ge a_i\ge y_i$.
Subtracting $y_i$ throughout $u_i\ge a_i\ge y_i$ gives $u_i-y_i\ge a_i-y_i\ge y_i-y_i=0$ by cancellation.
In the difference of squares the first factor is $(u_i-y_i)-(a_i-y_i)=u_i-a_i$ since the labels cancel.
Thus
\[
(u_i-y_i)^2-(a_i-y_i)^2
=(u_i-a_i)\left((u_i-y_i)+(a_i-y_i)\right)\ge0
\]
since $u_i-a_i\ge0$ and the second factor is a sum of two nonnegative residuals.
Equality is attained at $u_i=a_i$.
Thus any feasible predictor whose positive-row signs agree with $S$ (i.e., $t_i\le0$ on $S$ and $t_i\ge0$ on positive rows outside $S$) extends to a passing solution of the test with total charge equal to its true loss (at most $\gamma$) by taking $u_i=a_i$.
Conversely, sum the row comparisons for a passing test.
The true loss equals the charge on each positive row and is at most the charge on each remaining row, so the total loss is at most the total charge and hence at most $\gamma$.

For item~2, to express this test as a convex quadratic program, collect the weights, bias and auxiliary variables into a vector $v$.
There are $d+1$ original variables and at most $m$ auxiliary ones.
Every positive row gives one weak sign constraint and every other row gives two weak constraints.
Thus each of the $m$ rows contributes at most two rational linear inequalities, giving at most $2\cdot m=2m$ in total.
Negating both sides if needed puts each inequality in the form with $\le$.
For instance, multiplying $u_i\ge t_i$ by $-1$ reverses the comparison and gives $-u_i\le-t_i$.
Alternatively, subtracting $u_i$ from $u_i\ge t_i$ gives $0\ge t_i-u_i$.
Reading the same comparison from right to left gives $t_i-u_i\le0$.
Substituting $t_i=w\cdot x_i+b$ gives $w\cdot x_i+b-u_i\le0$.

Let $C_-=\sum_{i\in S}y_i^2$ denote the sum of the fixed charges on $S$ (empty sum $0$ when $S=\emptyset$).
The remaining charges are squares of rational affine forms.
If there is at least one, collect their coefficient rows in a matrix $M$ and the negatives of their constant terms in a vector $r$.
Suppose the form in position $i$ is $a_i^\top v+c_i$.
Then row $i$ of $M$ is $a_i^\top$ and $r_i=-c_i$.
Thus $(Mv-r)_i=a_i^\top v-(-c_i)=a_i^\top v+c_i$ by row multiplication and cancellation of the two minus signs.
The vector of forms is therefore $Mv-r$.
Write the squared length as a dot product, transpose the difference entry by entry and distribute over both differences.
This gives
\[
\begin{aligned}
\|Mv-r\|_2^2
&=(Mv-r)^\top(Mv-r)\\
&=\left((Mv)^\top-r^\top\right)(Mv-r)\\
&=(Mv)^\top Mv-(Mv)^\top r-r^\top Mv+r^\top r\\
&=v^\top M^\top Mv-2r^\top Mv+\|r\|_2^2 .
\end{aligned}
\]
The product rule for transposes in \Cref{thm:linear-facts} applies since $Mv$ and $r$ have the same length.
Transposing $(Mv)^\top r$ gives $r^\top Mv$.
The two products agree because transposition leaves the sole entry of a one-by-one matrix in place.

For the quadratic term let $i$ range over the rows of $M$ and $j,j'$ independently over its columns.
The dot product and the row formula for matrix multiplication give
\[
(Mv)^\top Mv=\sum_i\left(\sum_j M_{ij}v_j\right)\left(\sum_{j'}M_{ij'}v_{j'}\right).
\]
Distributing each product and regrouping the finite sums gives
\[
(Mv)^\top Mv
=\sum_i\sum_{j,j'} M_{ij}v_j M_{ij'}v_{j'}
=\sum_{j,j'}v_j\left(\sum_i M_{ij}M_{ij'}\right)v_{j'}
=v^\top(M^\top M)v .
\]
The inner sum is entry $(j,j')$ of $M^\top M$ by matrix multiplication.
For $A=M^\top M$, row multiplication gives $(v^\top A)_{j'}=\sum_j v_j A_{jj'}$.
Multiplying by the column $v$ then gives $v^\top A v=\sum_{j'}(v^\top A)_{j'}v_{j'}=\sum_{j,j'}v_j A_{jj'}v_{j'}$ by substitution and distribution.
Here $r_i$ is entry $i$ of $r$.
The constant term is $r^\top r=\sum_i r_i^2=\|r\|_2^2$ by the definitions of dot product and length.

Transposing twice restores each entry, since swapping the two indices twice restores their order.
The product rule therefore gives $(M^\top M)^\top=M^\top(M^\top)^\top=M^\top M$.
The matrix $M$ has one row per form and one column per entry of $v$.
These columns become the rows of $M^\top$, so $M^\top M$ has one row and one column per variable.
Each entry $\sum_i M_{ij}M_{ij'}$ is rational since sums and products of rationals are rational.
Thus the quadratic matrix is symmetric, rational and square of the size of $v$.
It is positive semidefinite since
$v^\top M^\top Mv=(Mv)^\top Mv=\|Mv\|_2^2\ge0$.

Use linear coefficient $-2M^\top r$.
Transposition moves each entry with its factor $-2$, so the same product rule gives
$(-2M^\top r)^\top v=-2r^\top(M^\top)^\top v=-2r^\top Mv$.
Indeed the two groupings agree since
\[
(r^\top M)v=\sum_j\left(\sum_i r_i M_{ij}\right)v_j
=\sum_i r_i\left(\sum_j M_{ij}v_j\right)=r^\top(Mv).
\]
The outer equalities use matrix multiplication, and the middle one distributes the products and exchanges the finite sums.
The constant to add to this objective is $C_-+\|r\|_2^2$.
If there are no affine forms, use the zero objective with constant $C_-$.
Here the zero matrix has one row and column for each coordinate of $v$.
Its transpose is again zero and $v^\top 0v=0\ge0$ for every $v$, so it is symmetric and positive semidefinite.

In either case write $C_0$ for the constant and $Q(v)$ for the variable objective.
The sum of squares $Q(v)+C_0$ is nonnegative.
Subtracting $C_0$ gives $Q(v)\ge-C_0$.
A test passes exactly when some feasible $v$ satisfies $Q(v)+C_0\le\gamma$, or equivalently $Q(v)\le\gamma-C_0$ after subtracting $C_0$.
The constraint and variable counts and the matrix calculation above meet the hypotheses of \Cref{thm:exact-qp}.
Unboundedness below is excluded, so the algorithm either reports infeasibility or returns an attained minimum.

Infeasibility rules out a passing point.
Otherwise let $v_*$ be the returned minimizer.
A passing $v$ gives $Q(v_*)\le Q(v)\le\gamma-C_0$ by minimality and the test.
Conversely, if $Q(v_*)\le\gamma-C_0$, the feasible point $v_*$ itself passes.
We accept $S$ when the minimum is at most $\gamma-C_0$, including equality.

It remains to bound the encoding length and construction time.
Each row contributes either a fixed charge $y_i^2$ (for $i\in S$) or one squared affine form $(t_i-y_i)^2$ or $(u_i-y_i)^2$, so $C_0=C_-+\|r\|_2^2=\sum_{i=1}^m y_i^2$ independently of the pattern.
By the integer magnitude bounds ($|x_{ij}|,|y_i|<2^{2\tau}$, $|\gamma|<2^{3\tau}$), all entries of $M$ and $r$ are integers of magnitude below $2^{2\tau}$ (including $0$ and $1$).
Since $m\le\tau<2^\tau$ by \Cref{def:bit-cost} and item~1 of \Cref{lem:binary-bounds}, every entry of $M^\top M$ and $C_0$ sums at most $m$ products of two integers of magnitude below $2^{2\tau}$ and hence has magnitude below $m2^{4\tau}\le 2^{5\tau}$ (at most $5\tau+1$ signed bits).
Each entry of $M^\top r$ also sums at most $m$ products of two integers of magnitude below $2^{2\tau}$ and therefore has magnitude below $m2^{4\tau}\le 2^{5\tau}$, so multiplying by $-2$ gives magnitude below $2^{5\tau+1}$ (at most $5\tau+2$ signed bits) for every entry of $-2M^\top r$.
Since $\tau\ge1$ gives $2^{3\tau}<2^{5\tau}$, the triangle inequality yields $|\gamma-C_0|\le|\gamma|+C_0<2^{3\tau}+2^{5\tau}<2^{5\tau+1}$ (at most $5\tau+2$ signed bits).

Since $d\le\tau$ and $m\le\tau$ by \Cref{def:bit-cost}, put $n_v=d+1+m\le 2\tau+1$, an upper bound on the number of variables.
The quadratic matrix, linear term, at most $2m\le2\tau$ constraints, and constant use at most
\[
n_v^2+n_v+2m(n_v+1)+1
\le (2\tau+1)^2+(2\tau+1)+2\tau(2\tau+2)+1
\]
integer entries of $O(\tau)$ bits each, giving polynomial program length in $\tau$.
Forming the entries of $M^\top M$ takes at most $n_v^2$ sums of at most $m$ products ($O(\tau^3)$ integer operations), forming $-2M^\top r$ takes at most $2n_v m=O(\tau^2)$ operations, forming $C_0$ and $\gamma-C_0$ takes $O(\tau)$ operations, and copying the at most $2m$ constraint rows takes $O(\tau^2)$ operations, all on $O(\tau)$-bit integers; hence constructing the QP takes deterministic polynomial bit time in $\tau$ with an absolute exponent by \Cref{lem:signed-tm-arith} (or \Cref{thm:rational}).
The returned rational minimum $p_1/q_1$ ($q_1>0$) has polynomial bit length because \Cref{thm:exact-qp} runs in polynomial bit time (and a Turing machine writes at most one symbol per step, so its output bit length cannot exceed its running time).
Multiplying both sides of $p_1/q_1\le p_2$ by $q_1>0$ shows that comparing $p_1/q_1$ with the integer $p_2=\gamma-C_0$ is equivalent to the exact integer comparison $p_1\le p_2 q_1$, which takes polynomial bit time by \Cref{thm:rational}.
\end{proof}

Combining \Cref{lem:clear-denominators,lem:sign-pattern-qp} with deterministic hashing and hyperplane arrangement enumeration now yields our single-ReLU localization and decision theorem.

\begin{theorem}[Localizing misses, formal statement of \Cref{ithm:affordable}]
\leavevmode\phantomsection\label{thm:affordable}%
For any rational instance in dimension $d\ge1$ with $B\ge0$ (after rejecting $B<0$ upfront in deterministic polynomial bit time with an absolute exponent, independent of $d$) and affordable miss count $k\ge0$, one can find in deterministic polynomial bit time (with an absolute exponent, independent of $d$) a set of $O((d+1)k)$ rows containing every miss of every feasible biased ReLU.
This order is best possible: for all integers $d\ge1$ and $k\ge1$, there exists a rational instance in dimension $d$ with $B\ge0$ and affordable miss count $k$ for which every set of rows containing every miss of every feasible biased ReLU has size at least $(d+1)k$.
When $B\ge0$, for an absolute constant $C$ (one may take $C=588$), weak squared-loss decision takes deterministic bit time
\[
\min\left\{(C(k+1))^d, (C(d+1))^k\right\}\tau^{O(1)}
\]
with an absolute bit exponent, even when $d$ is part of the input.
\end{theorem}

\begin{proof}
We establish the three claims of the theorem in four stages.
First, we clear rational denominators and handle the trivial regimes ($B<0$ and all positive rows affordable).
Second, we construct the deterministic modular-hash leverage screen, compute its marks via unconstrained calls to \Cref{thm:exact-qp} with a direct linear-scan tape simulation, and prove that the resulting set of $O((d+1)k)$ rows covers every miss of every feasible fit.
Third, we give an explicit $(d+1)k$ sharpness instance, and finally we run one sign-prefix depth-first search over the marked rows whose branch count is bounded simultaneously in $d$ and $k$.

Apply \Cref{lem:clear-denominators} in deterministic polynomial bit time (with an absolute exponent) to clear all rational denominators into an equivalent integer instance $(\tilde x_i,\tilde y_i,\tilde\gamma,\tilde B)$ with $|\tilde x_{ij}|,|\tilde y_i|<2^{2\tau}$, $|\tilde\gamma|<2^{3\tau}$, $|\tilde B|<2^{5\tau}$, and (when $B\ge0$) affordable miss count $k$.
If $B<0$ (equivalently $\tilde B<0$), the baseline exceeds the cutoff, so there is no feasible fit; return the empty set for localization and reject for decision.
We now work exclusively on the scaled integer instance $(\tilde x_i,\tilde y_i,\tilde\gamma)$ (dropping tildes in the algorithm below once the integer bit bounds $2\tau+1$ for $\tilde x_{ij},\tilde y_i$ and $3\tau+1$ for $\tilde\gamma$ are noted).

If all positive rows are affordable, the longest affordable prefix is the entire sorted list of positive rows.
By the prefix calculation in the preliminaries its length is $k$, so return those $k$ rows and accept.
With $w=0$ and $b=0$, each product in the dot product is zero.
Thus for every input $x$ the prediction is $\relu{0\cdot x+0}=\max\{0,0\}=0$.
Each row costs $(0-y_i)^2=(-y_i)^2=y_i^2$ since squaring removes the sign.
Splitting the loss by label sign gives
\[
\sum_{i:y_i\le0}y_i^2+\sum_{i:y_i>0}y_i^2
\le \sum_{i:y_i\le0}y_i^2+B=\gamma
\]
by affordability and the definition of $B$.
Indeed, substituting for $B$ gives $\sum_{i:y_i\le0}y_i^2+(\gamma-\sum_{i:y_i\le0}y_i^2)=\gamma$ by cancellation.
This includes the empty positive list.
Otherwise, if $k=0$, no positive square can be at most $B$, since its singleton would then be affordable.
No feasible vector can miss a positive row, so skip screening and use the empty candidate set.

It remains to consider $k>0$ when the full positive list is unaffordable.
Its longest affordable prefix has length $k$, so the list has at least $k+1$ rows.
All are among the $m$ sample rows, so $k+1\le m$.
Write their squares in increasing order, breaking ties by index, and let $\lambda>0$ be the square in position $k+1$.
The first $k+1$ squares are unaffordable and each is at most $\lambda$.
With the sorted squares $s_j$ of the preliminaries, unaffordability gives the strict inequality below.
Adding $s_j\le\lambda$ for $j=1,\ldots,k+1$ and counting the copies of $\lambda$ gives
\[
B<\sum_{j=1}^{k+1}s_j\le\sum_{j=1}^{k+1}\lambda=(k+1)\lambda .
\]
Keep every positive row with square below $\lambda$ as a candidate.
Each occurs before position $k+1$, so at most $k$ rows qualify.
Call all remaining positive rows \emph{heavy}, including every row tied at $\lambda$.

\emph{Screening by projections.}
We adapt the random partition method for large coordinates in Tukey regression
\cite[full version, Figure~6 and Theorem~4.3]{ClarksonWW19}.
Here a majority over a small family gives a deterministic test.
For the grouping we use linear modular hash maps.
Reaching screening means $k\ge1$ and $k+1\le m$, so $m\ge2$.
Set $s=2(k+1)$, so $4\le s\le2m$, and number the rows from $0$ to $m-1$ for grouping only.
By Bertrand's postulate~\cite[Chapter~2]{AignerZ18}, there exists a prime $p$ with $m<p\le2m$; find the least such prime $p$ by testing each integer $n_0\in\{m+1,\ldots,2m\}$ for divisibility by $2,\ldots,n_0-1$.

Define the indexed family $\mathcal{F}=(h_{a,b})_{a\in\{1,\ldots,p-1\},b\in\{0,\ldots,p-1\}}$ of $F=p(p-1)$ maps from $\{0,\ldots,m-1\}$ to $\{0,\ldots,s-1\}$ (counted with multiplicity by their index pairs $(a,b)$) by
\[
h_{a,b}(i)=\left((ai+b)\bmod p\right)\bmod s,
\]
where $x\bmod r$ denotes the unique remainder in $\{0,\ldots,r-1\}$ upon dividing integer $x$ by integer $r>0$.
Since $m\ge2$ gives $p\ge3$, we have $6\le F=p(p-1)<p^2\le4m^2$.

Two rows collide under $h\in\mathcal{F}$ if $h(i)=h(j)$.
We show that any two distinct indices $i,j\in\{0,\ldots,m-1\}$ collide on at most $F/s$ maps in $\mathcal{F}$, even if their examples coincide.
Since $0<|i-j|<m<p$, the prime $p$ does not divide $i-j$.
Consider the map $\phi(a,b)=((ai+b)\bmod p,(aj+b)\bmod p)$ on $\{1,\ldots,p-1\}\times\{0,\ldots,p-1\}$.
If $(ai+b)\equiv(aj+b)\pmod p$, then $p\mid a(i-j)$, contradicting $1\le a\le p-1$ and $p\nmid(i-j)$ by Euclid's lemma (primality of $p$); hence $\phi$ takes values in $\{(u,v)\in\{0,\ldots,p-1\}^2:u\ne v\}$.
Moreover $\phi$ is injective: if $\phi(a,b)=\phi(a',b')$, subtracting the two congruences gives $p\mid(a-a')(i-j)$, so $p\mid(a-a')$ by primality of $p$, and hence $a=a'$ (since $a,a'\in\{1,\ldots,p-1\}$ implies $|a-a'|<p$).
Substituting $a=a'$ into $ai+b\equiv a'i+b'\pmod p$ then gives $p\mid(b-b')$ and hence $b=b'$ (since $b,b'\in\{0,\ldots,p-1\}$ implies $|b-b'|<p$).
For any fixed $u\in\{0,\ldots,p-1\}$, write $p=q_s s+r_s$ with integers $q_s\ge0$ and $0\le r_s<s$.
Partition $\{0,\ldots,p-1\}$ into the $q_s$ full blocks $\{qs,\ldots,qs+s-1\}$ ($0\le q<q_s$), each containing one representative of every residue modulo $s$, and the partial block $\{q_s s,\ldots,q_s s+r_s-1\}$, which contains one representative of each residue in $\{0,\ldots,r_s-1\}$ and none of $\{r_s,\ldots,s-1\}$.
Thus the congruence class of $u$ modulo $s$ in $\{0,\ldots,p-1\}$ has size $q_s+1$ if $(u\bmod s)<r_s$ and size $q_s$ otherwise; excluding $v=u$ leaves at most $q_s=(p-r_s)/s\le(p-1)/s$ choices for $v$ when $r_s\ge1$, and $q_s-1=(p-s)/s\le(p-1)/s$ choices when $r_s=0$.
Summing over all $p$ values of $u$ gives at most $p(p-1)/s=F/s$ distinct pairs $(u,v)$ with $u\ne v$ and $u\equiv v\pmod s$.
By injectivity of $\phi$, at most $F/s$ index pairs $(a,b)$ (hence at most $F/s$ maps in $\mathcal{F}$) satisfy $h_{a,b}(i)=h_{a,b}(j)$.

For each map, group the heavy rows by output.
In each nonempty bucket form the matrix with rows $(x_i^\top,1,-y_i)$.
Process the columns in order, discarding a column if it lies in the span of all preceding original columns.
These columns originally span the column space, so the retained columns form a basis by \Cref{thm:linear-facts}.
Let $V$ consist of the $q$ retained columns.
If $q=0$, the retained columns span only zero by the empty sum convention.
This contradicts their spanning the nonzero column of ones in the nonempty bucket.
Thus $q\ge1$, and $q\le d+2$ since there are only $d+2$ columns.

The diagonal of the orthogonal projector tells us which rows can carry a large fraction of the squared error.
Here $V$ is real with at least one row and $q$ independent columns.
Thus $G_V=V^\top V$ is invertible by \Cref{thm:linear-facts}, and
\[
\Pi=(VG_V^{-1})V^\top
\]
is the projector onto the bucket's column space.
Mark row $i$ for this map if $\Pi_{ii}>1/2$, indexing within the bucket.
By the same theorem the diagonal entries are nonnegative and sum to $q$.

If a bucket has $p_0$ marks then the marked terms contribute at least $p_0/2$ and the others contribute at least zero.
Hence $p_0/2\le q\le d+2$, so $p_0\le2(d+2)$.
The last bound follows by multiplying the outer inequality by two.
Each heavy row belongs to exactly one bucket for this map, so summing over at most $s$ nonempty buckets gives at most $s\cdot 2(d+2)=2s(d+2)$ marks per map.

Add to the candidates every heavy row marked on more than half the maps.
Let $n_*$ count these rows and $F=p(p-1)$ count the maps.
Counting pairs of a row and a map marking it gives
\[
n_*F/2\le \text{total number of marks}\le 2s(d+2)F .
\]
Here each of the $n_*$ rows contributes more than $F/2$ pairs, and the weak bound includes $n_*=0$.
Divide by $F/2>0$, multiplying by $2/F$ and cancelling $F$ on each side, to get
\[
n_*=\frac{n_*F}{2}\frac{2}{F}\le 2s(d+2)F\frac{2}{F}=4s(d+2).
\]

\emph{Exact computation of the marks.}
On the scaled integer instance, let $M\in\Z^{u\times(d+2)}$ be the bucket matrix for a nonempty bucket ($1\le u\le m\le\tau$), with rows $(x_i^\top,1,-y_i)$ of integer entries of magnitude below $2^{2\tau}$.
Since the retained columns of $V$ form a basis of the column space of $M$, the column spaces of $V$ and $M$ coincide.
Form the integer matrix $H=M^\top M\in\Z^{(d+2)\times(d+2)}$.
Each entry of $H$ sums $u\le m$ products of two integers of magnitude below $2^{2\tau}$, so every partial sum and every entry of $H$ is an integer of magnitude below $m2^{4\tau}\le 2^{5\tau}$ (at most $5\tau+1$ signed bits).
By the transpose product rule in \Cref{thm:linear-facts}, $H^\top=M^\top(M^\top)^\top=H$, and for every $\theta\in\R^{d+2}$ we have $\theta^\top H\theta=(M\theta)^\top(M\theta)=\|M\theta\|_2^2\ge0$, so $H$ is symmetric and positive semidefinite.

For each row $i\in[u]$ of the bucket, let $e_i\in\R^u$ be the $i$th standard basis vector and set $g=-2M^\top e_i\in\Z^{d+2}$ (so $g_j=-2M_{ij}$, with $|g_j|<2^{2\tau+1}$).
Expanding the squared Euclidean norm (using $(M\theta)^\top(M\theta)=\theta^\top(M^\top M)\theta=\theta^\top H\theta$, $e_i^\top e_i=1$, and $(M\theta)^\top e_i=e_i^\top M\theta=(M^\top e_i)^\top\theta$) gives
\[
\begin{aligned}
\|M\theta-e_i\|_2^2-1
&=(M\theta-e_i)^\top(M\theta-e_i)-1\\
&=(M\theta)^\top(M\theta)-(M\theta)^\top e_i-e_i^\top M\theta+e_i^\top e_i-1\\
&=\theta^\top H\theta-2(M^\top e_i)^\top\theta+1-1
=\theta^\top H\theta+g^\top\theta.
\end{aligned}
\]
For any $\theta\in\R^{d+2}$, write $\xi=M\theta-\Pi e_i$ and $\eta=\Pi e_i-e_i$.
Because $\xi$ lies in the column space of $M$ (which equals the column space of $V$) and $e_i-\Pi e_i$ is perpendicular to that column space by \Cref{thm:linear-facts}, we have $\xi\cdot\eta=\xi\cdot(-(e_i-\Pi e_i))=-(\xi\cdot(e_i-\Pi e_i))=0$ and $\Pi e_i\cdot(e_i-\Pi e_i)=0$.
We simplify $\|M\theta-e_i\|_2^2=\|\xi+\eta\|_2^2$ in three steps.
First, expanding $(\xi+\eta)\cdot(\xi+\eta)$ and using $\xi\cdot\eta=0$ gives $\|\xi+\eta\|_2^2=\|\xi\|_2^2+2(\xi\cdot\eta)+\|\eta\|_2^2=\|\xi\|_2^2+\|\eta\|_2^2$.
Second, since $\eta=-(e_i-\Pi e_i)$ and $\Pi e_i\cdot(e_i-\Pi e_i)=0$, we have $\|\eta\|_2^2=(-(e_i-\Pi e_i))\cdot(-(e_i-\Pi e_i))=(e_i-\Pi e_i)\cdot(e_i-\Pi e_i)=e_i\cdot(e_i-\Pi e_i)-\Pi e_i\cdot(e_i-\Pi e_i)=e_i\cdot(e_i-\Pi e_i)$.
Third, distributing gives $e_i\cdot(e_i-\Pi e_i)=e_i\cdot e_i-e_i\cdot(\Pi e_i)$, where $e_i\cdot e_i=1$ and $e_i\cdot(\Pi e_i)=\Pi_{ii}$ (entry $i$ of column $i$ of $\Pi$).
Combining these equalities (and dropping $\|\xi\|_2^2\ge 0$) gives
\[
\begin{aligned}
\|M\theta-e_i\|_2^2
&=\|\xi+\eta\|_2^2=\|\xi\|_2^2+\|\eta\|_2^2\ge\|\eta\|_2^2\\
&=(e_i-\Pi e_i)\cdot(e_i-\Pi e_i)
=e_i\cdot(e_i-\Pi e_i)
=e_i\cdot e_i-e_i\cdot(\Pi e_i)
=1-\Pi_{ii}.
\end{aligned}
\]
Equality holds at any $\theta_*\in\R^{d+2}$ with $M\theta_*=\Pi e_i$ (which exists because $\Pi e_i$ lies in the column space of $V$, hence of $M$).
Subtracting $1$ and noting $\|M\theta-e_i\|_2^2-1\ge-1$ gives
\[
\min_{\theta\in\R^{d+2}}(\theta^\top H\theta+g^\top\theta)=-\Pi_{ii}\ge-1.
\]

Invoke \Cref{thm:exact-qp} with dimension $d+2\ge3$, zero linear constraints ($r=0$), quadratic matrix $H$, and linear vector $g$.
Because the feasible set $\R^{d+2}$ is nonempty and the objective is bounded below by $-1$, \Cref{thm:exact-qp} returns the exact rational minimum $\nu/\delta=-\Pi_{ii}$ ($\delta>0$), with $\nu,\delta$ of polynomial bit length in $\tau$.
Multiplying $-\Pi_{ii}<-1/2$ by $2\delta>0$ shows that $\Pi_{ii}>1/2$ holds exactly when $2\nu<-\delta$.
Since $u\le m\le\tau$ and $d\le\tau$, forming $H$ and all $u$ vectors $g$ uses $O(u(d+2)^2)=O(\tau^3)$ integer operations on $O(\tau)$-bit integers (\Cref{thm:rational}), each of the $u$ calls to \Cref{thm:exact-qp} has $(d+2)^2+(d+2)\le(\tau+2)^2+(\tau+2)$ integer entries of $O(\tau)$ bits, and each comparison $2\nu<-\delta$ takes polynomial bit time by \Cref{thm:rational}, so each bucket takes polynomial bit time in $\tau$ with an absolute exponent.

There are $F=p(p-1)<4m^2$ maps and at most $s\le2m$ buckets per map.
All integers in prime-finding and hash evaluation ($n_0,p,s,a,b,i,ai+b$) are nonnegative and strictly below $p^2\le4m^2\le4\tau^2$, hence fit in $O(\log(\tau+1))$ bits.
Finding $p$ by trial division tests $m$ candidates $n_0\in\{m+1,\ldots,2m\}$ against at most $n_0-2<2m$ divisors $d_0\in\{2,\ldots,n_0-1\}$, giving at most $2m^2$ remainder tests; each remainder test uses at most $\lfloor n_0/d_0\rfloor\le 2m/2=m\le 2m$ subtractions on $O(\log(\tau+1))$-bit integers.
For each map $h_{a,b}\in\mathcal{F}$ and each heavy row $i\in\{0,\ldots,m-1\}$, computing $ai+b$ uses one multiplication and one addition (\Cref{thm:rational}), reducing modulo $p$ uses at most $m-1$ subtractions of $p$ (since $0\le ai+b\le(p-1)(m-1)+(p-1)=(p-1)m<mp$), and reducing $u=(ai+b)\bmod p$ modulo $s$ uses at most $\lfloor u/s\rfloor<p/s\le 2m/4=m/2$ subtractions of $s$ (since $u<p\le2m$ and $s\ge4$).
Over all $F<4m^2$ maps and at most $m$ heavy rows, each pair uses $2+(m-1)+m/2=O(m)$ elementary arithmetic operations, so computing and storing all outputs uses $F\cdot m\cdot O(m)=O(m^4)$ elementary arithmetic operations on $O(\log(\tau+1))$-bit integers, polynomial in $\tau$ with an absolute exponent.

For each map, group rows by bucket index $r\in\{0,\ldots,s-1\}$ via one scan of the stored outputs per bucket, using at most $sm\le2m^2$ comparisons of $O(\log(\tau+1))$-bit integers per map and at most $2m^2 F<8m^4$ comparisons in total.
Each nonempty bucket forms $H=M^\top M$ once and runs at most $m$ unconstrained calls to \Cref{thm:exact-qp}, each followed by the exact integer comparison $2\nu<-\delta$.
For a row marked on $c$ maps, multiplying $c/F>1/2$ by $2F>0$ gives the exact integer comparison $2c>F$.
Let $p_1(\tau)$ be a polynomial bounding the bit operations per bucket as above.
There are at most $sF<8m^3\le8\tau^3$ buckets across all maps, costing at most $8\tau^3 p_1(\tau)$ bit operations.
Maintaining a mark counter $c\le F<4m^2$ ($O(\log(\tau+1))$ bits) for each heavy row across all $mF<4m^3$ pairs adds $O(m^3\log(\tau+1))$ bit operations and writes, and computing $2c=c+c$ and testing $2c>F$ for the at most $m$ heavy rows adds $O(m\log(\tau+1))$ bit operations by \Cref{lem:signed-tm-arith} (absorbed into $O(m^3\log(\tau+1))$).
Adding these bounds gives a polynomial $p_0(\tau)$ with absolute degree bounding the total number of bit operations, table accesses, and table bit writes performed by the screening routine.

To simulate the random-access bucket-grouping and mark-counter tables on a deterministic multi-tape Turing machine, let $w\le p_0(\tau)$ be the total number of bit writes to the simulated tables.
Each stored entry uses at least one bit.
Starting with the $\tau$ input bits, $w$ bit writes can add at most $w$ stored bits, one per write.
Thus both the number of entries and the length of any one entry are at most $\tau+w\le\tau+p_0(\tau)$, including temporary data.

Choose one polynomial $p_2(\tau)\ge1$ of absolute degree bounding the number of table accesses (at most $p_0(\tau)$), the number of stored entries, and the bit length of each entry, for instance $p_2(\tau)=\tau+p_0(\tau)+1$.
Number the entries from one and store each index and its entry in order, with distinct separator and end symbols outside the binary alphabet.
These two markers per record add constant space and make both boundaries recognizable during a scan.
An index $i\le p_2(\tau)$ takes at most $i\le p_2(\tau)$ bits by the row-count argument in \Cref{sec:preliminaries} with $m=i$.

Compare the indices bit by bit, accepting a match only if all bits agree and the indices end together.
Rewind the requested index after each comparison.
To replace an entry, copy the list to a second tape, substituting the new entry at the matching index.
Reading the old entry and writing its replacement visit at most $p_2(\tau)+p_2(\tau)=2p_2(\tau)$ entry bits in all, even if their lengths differ.

For a new entry, copy all existing records and append the next index and the entry with both record markers.
Use index one for an empty list.
Otherwise, if the last index is $i$, form $i+1$ by changing its trailing ones to zeros and the preceding zero to one, using a leading zero if needed.
For $t$ trailing ones in the binary index, clearing them removes $\sum_{j=0}^{t-1}2^j=2^t-1$ by the binary sum in \Cref{sec:preliminaries}, also zero when $t=0$.
Setting bit $t$ adds its place value $2^t$, so the new index is $i-(2^t-1)+2^t=i+1$ by cancellation.

Both indices have at most $p_2(\tau)$ bits by the index bound, so a carry scan and rewind take $O(p_2(\tau))$ bit operations.
The appended record has at most $p_2(\tau)+p_2(\tau)+2=2p_2(\tau)+2$ symbols by the index and entry bounds and the two markers.
In either case, mark the end of the new list, rewind both tapes and exchange their roles.

Each scan or rewind crosses at most two markers and $p_2(\tau)$ bits per field, so the comparisons, reads and updates cost $O(p_2(\tau))$ bit operations per record.
Scanning at most $p_2(\tau)$ entries thus costs $O(p_2(\tau)\cdot p_2(\tau))=O(p_2(\tau)^2)$ per access.
For all accesses this gives $O(p_2(\tau)\cdot p_2(\tau)^2)=O(p_2(\tau)^3)$, still polynomial with absolute exponent since $p_2$ has absolute degree.
Thus screening takes deterministic polynomial bit time.

\emph{Why every miss is listed.}
Fix any feasible vector and any heavy miss $i$.
For each other heavy row $j$ let $L_j$ denote its true squared loss.
For a map $h\in\mathcal{F}$, let $S_h$ consist of the other heavy rows in the bucket of $i$.
The pair of distinct indices $i,j$ collides on at most $F/s$ of the $F$ maps.
Interchanging finite sums and using $L_j\ge0$ therefore gives
\[
\frac1F\sum_{h\in\mathcal{F}}\sum_{j\in S_h}L_j
\le\frac1F\sum_{\substack{j\ne i\\j\text{ heavy}}} L_j \frac Fs
=\frac1s\sum_{\substack{j\ne i\\j\text{ heavy}}}L_j .
\]
For each $j$ the inner sum after interchange is over the maps with $j\in S_h$, so it adds at most $F/s$ copies of $L_j\ge0$.
Pulling $F/s$ out of the sum gives $(1/F)(F/s)=1/s$ since $F>0$.
If $S_h$ is empty its sum is zero.

Write $\beta$ for the fixed feasible vector.
The heavy rows have positive labels, so we can keep their losses for $j\ne i$, drop the other nonnegative losses on positive rows and use the baseline on the nonpositive rows.
Subtract that baseline and apply feasibility to obtain
\[
\sum_{\substack{j\ne i\\j\text{ heavy}}}L_j\le\mathcal L(\beta)-\sum_{r:y_r\le0}y_r^2\le\gamma-\sum_{r:y_r\le0}y_r^2=B.
\]
By the prefix bound and $s\ge2(k+1)$, the average is at most
\[
B/s<(k+1)\lambda/s\le (k+1)\lambda/(2(k+1))=\lambda/2 .
\]
We divided the strict prefix bound by $s>0$, then used $1/s\le1/(2(k+1))$ with positive numerator $(k+1)\lambda$.
Canceling $k+1>0$ gives the last equality.
If at least half the maps had $\sum_{j\in S_h}L_j\ge\lambda$, those maps alone would contribute at least $(F/2)\lambda/F=\lambda/2$ to the average.
The other terms are nonnegative.
This would contradict the strict average bound, so the number $b_0$ of maps with sum at least $\lambda$ satisfies $b_0<F/2$.
Subtracting from $F$ leaves $F-b_0>F-F/2=F/2$ maps with sum below $\lambda$.

Fix one of these maps.
For each $j\in S_h$, nonnegativity of the other losses gives $L_j\le\sum_{j'\in S_h}L_{j'}<\lambda$.
A miss would cost $y_j^2\ge\lambda$ by heaviness, so every such $j$ has positive preactivation.
In the bucket of $i$ consider the vector $r$ of affine residuals, with entries $r_j=w\cdot x_j+b-y_j$.
By the dot product formula, row $j$ of the bucket matrix gives
\[
(x_j^\top,1,-y_j)(w_1,\ldots,w_d,b,1)^\top
=x_j^\top w+1\cdot b+(-y_j)\cdot1=w\cdot x_j+b-y_j=r_j .
\]
This holds for every row of the bucket, including $i$, so $r$ is the bucket matrix times $(w_1,\ldots,w_d,b,1)^\top$.
This product is a combination of the original columns.
The columns of $V$ form a basis for their span, so $r$ lies in the column space of $V$.

For $j\in S_h$ the ReLU preserves the positive preactivation, so $L_j=(\relu{w\cdot x_j+b}-y_j)^2=(w\cdot x_j+b-y_j)^2=r_j^2$.
At $i$, subtracting $y_i$ from the nonpositive preactivation gives $r_i\le0-y_i=-y_i$.
Negation reverses this inequality, so $-r_i\ge y_i>0$.
Squaring gives $r_i^2\ge y_i^2\ge\lambda$.
Separating that coordinate now gives
\[
\lambda\le r_i^2\le\|r\|_2^2
=r_i^2+\sum_{j\in S_h}L_j
<r_i^2+\lambda\le2r_i^2 .
\]
The other squared entries are nonnegative, their sum is below $\lambda$ by the choice of map, and adding $r_i^2$ to $\lambda\le r_i^2$ gives the last bound.

Here $\|r\|_2^2\ge\lambda>0$, so $r$ is nonzero.
The leverage bound in \Cref{thm:linear-facts} applies to this $r$ and the basis matrix $V$ of the bucket.
Since $\|r\|_2^2<2r_i^2$ gives $r_i^2>\|r\|_2^2/2$, division by the positive squared length gives
\[
\Pi_{ii}\ge\frac{r_i^2}{\|r\|_2^2}>
\frac{\|r\|_2^2/2}{\|r\|_2^2}=\frac12 .
\]
Thus $i$ is marked on a strict majority of maps.
The markings depend only on the sample and the maps.
The argument applies to any heavy miss of any feasible vector, so the same set contains all of them.
We included all positive rows with square below $\lambda$ before examining the maps.

For sharpness take $k\ge1$ copies of each of $d+1$ sites, the origin and $e_1,\ldots,e_d$, all labeled one, with cutoff $k$.
There is no nonpositive charge, so $B=k$.
Any $k$ copies cost $k\cdot1^2=k$ to miss and $k+1$ cost $k+1>k$.
The affordable count is therefore exactly $k$.

To miss the copies at the origin, take $w=\mathbf 1$ and $b=0$.
At the origin the preactivation is $\mathbf 1\cdot 0+0=0$ since each coordinate of the input is zero.
At every other site the preactivation is $\mathbf 1\cdot e_i+0=1$.
Indeed $\mathbf 1\cdot e_i=\sum_{j=1}^d(e_i)_j=1$ because only entry $i$ is one and all others are zero.
To miss the copies at $e_j$, take $w=-e_j$ and $b=1$.
At the origin the preactivation is $0+1=1$.
At $e_j$ it is $-1+1=0$ since the only nonzero product in $e_j\cdot e_j$ is $1$.
For $i\ne j$ the nonzero coordinates of $e_i$ and $e_j$ are disjoint, so $-e_j\cdot e_i+1=0+1=1$.

Thus in either case the preactivation is zero at the chosen site and one at all others.
Both values are nonnegative, so the ReLU preserves them.
Each chosen copy costs $(0-1)^2=1$ and all other rows cost $(1-1)^2=0$.
The chosen site has $k$ copies and the other $d$ sites have $dk$ copies altogether, so the loss is $k\cdot1+dk\cdot0=k$, meeting the cutoff.
As the chosen site varies, every copy is missed by some feasible predictor.
A list valid for all of them must therefore contain all $(d+1)k$ rows.

\emph{Searching the candidates.}
We combine the inactive-set search of Dey, Wang, and Xie~\cite[preprint, Proposition~1 and Algorithm~1]{DeyWX20} with the activation patterns of Arora, Basu, Mianjy, and Mukherjee~\cite[Appendix~C, (C.2)]{AroraBMM18}.
We use sign branching and convex relaxation as in hinge fitting~\cite[Sections~4.1 and~4.4]{QueirozHJ04}, but only the candidates need signs here.
Let $n$ be their number and write $t_i=w\cdot x_i+b$ for the preactivation at row $i$.
Each candidate is a distinct row index in $[m]$, even if several rows have the same input, so $n\le m$.
Use $\sigma_i=1$ for a plus sign and $\sigma_i=-1$ for a minus sign.
A strict sign requires $\sigma_i t_i>0$.
A weak sign allows equality, so it requires $\sigma_i t_i\ge0$.

Starting with the empty prefix, try both signs at each next candidate.
Discard a prefix if it has more than $k$ minus signs or if its strict inequalities are infeasible.
Neither defect can disappear on extension, since the signs and constraints already imposed remain in force.
Conversely every strictly realizable pattern with at most $k$ minus signs survives, since the same parameters realize all its prefixes and none has more minus signs than the full pattern.

For a nonempty strictly feasible prefix let $\mu$ be the smallest signed preactivation in a strict solution.
This minimum of finitely many positive numbers is positive.
Dividing the weights and bias by $\mu$ gives, on each row of the prefix,
\[
\sigma_i\left((w/\mu)\cdot x_i+b/\mu\right)
=\frac{\sigma_i t_i}{\mu}\ge\frac{\mu}{\mu}=1 .
\]
The first equality uses linearity in the parameters from \Cref{sec:preliminaries}.
The inequality uses $\sigma_i t_i\ge\mu$ by minimality and division by $\mu>0$.
Conversely a signed preactivation at least one is strictly positive.
Multiplication by $-1$ reverses the margin inequality $\sigma_i t_i\ge1$, giving $-\sigma_i(w\cdot x_i+b)\le-1$.
Distributing $-\sigma_i$ gives the coefficient row $(-\sigma_i x_i^\top,-\sigma_i)$ on $(w,b)$, rational since $x_i$ is rational and $\sigma_i\in\{-1,1\}$.
These are weak rational linear constraints in $d+1\ge1$ variables.

Use \Cref{thm:exact-qp} with one constraint per prefix row and zero quadratic and linear parts.
Transposing the zero matrix exchanges zero entries, so the matrix is symmetric.
For every real vector $v$ of length $d+1$, each term $v_i\cdot0\cdot v_j$ in the quadratic form is zero, so the sum is zero and hence nonnegative.
The objective is identically zero, so it cannot be unbounded below.
The algorithm therefore reports infeasibility or returns a minimizer, which is itself a feasible point.

Each of at most $m$ constraint rows has $d+1$ coefficients and one right side.
With the $(d+1)\times(d+1)$ zero matrix and the zero vector of length $d+1$, this gives at most
\[
m(d+2)+(d+1)^2+(d+1)
\le \tau(\tau+2)+(\tau+1)^2+(\tau+1)
\]
entries, since $m,d\le\tau$ and all factors are nonnegative.
Each entry is an input coordinate up to sign or one of $0,1,-1$, so it takes $O(\tau+1)$ bits including separators.
Multiplying this length by the polynomial entry bound gives a program of polynomial length in $\tau$.
Running \Cref{thm:exact-qp}---which either reports infeasibility or returns a feasible minimizer---therefore decides prefix feasibility in polynomial bit time.

Now fix a feasible predictor.
Assign a minus sign at each candidate with $t_i\le0$ and a plus sign at each with $t_i>0$.
Every minus is a miss since the candidates are positive rows, so there are at most $k$ by the budget bound.
If $n=0$ the empty pattern is already listed.
Otherwise take $\delta$ to be half the smallest positive candidate score, or one if no candidate score is positive.
In the first case the minimum of finitely many positive scores is positive, so $\delta>0$ in both cases.

Decreasing $b$ by $\delta$ gives $w\cdot x_i+(b-\delta)=(w\cdot x_i+b)-\delta=t_i-\delta$ by associativity and the definition of $t_i$.
For $t_i\le0$ this gives $t_i-\delta\le-\delta<0$.
For $t_i>0$ the minimum is at most $t_i$, so $\delta\le t_i/2$ and $t_i-\delta\ge t_i/2>0$.
Indeed negating $\delta\le t_i/2$ and adding $t_i$ gives $t_i-\delta\ge t_i-t_i/2=(2t_i-t_i)/2=t_i/2$.
For a minus sign, multiplying the negative score by $-1$ gives $\sigma_i(t_i-\delta)=-(t_i-\delta)>0$.
For a plus sign, multiplication by one gives $\sigma_i(t_i-\delta)=t_i-\delta>0$.
This gives a strict realization, so the assigned pattern is listed.
We use the perturbed bias only for this listing argument.

For $t_i\le0$ the original signed score is $\sigma_i t_i=(-1)t_i=-t_i\ge0$ by negation, and for $t_i>0$ it is $1\cdot t_i=t_i>0$.
Thus the original predictor satisfies all the weak signs.

For each listed pattern on the candidate set, let $S$ be the set of candidate rows assigned a minus sign.
Every positive row outside the candidate set has $t_i>0$ at every feasible predictor (since otherwise it would be a miss outside the common list), so applying \Cref{lem:sign-pattern-qp} to $S$ on the scaled integer instance decides in deterministic polynomial bit time in $\tau$ (with an absolute exponent) whether there exists a feasible predictor consistent with $S$ (accepting if any listed pattern passes).

We now count prefixes using the subset notation of \Cref{lem:subsets}.
For $n>0$ the number of retained patterns at any fixed prefix length is at most
\[
\min\left\{2\sum_{j=0}^d\binom{n-1}{j},\
\sum_{j=0}^{k}\binom nj\right\}.
\]
Use one order of the candidates for the whole search and fix a prefix length between one and $n$.
Every assignment at this depth refers to the same prefix of candidate positions.
Let $p$ be the number of distinct inputs among its candidates, so $1\le p\le n$.
Copies of the same input have the same preactivation $w\cdot x_i+b$ and therefore the same strict sign.
Hence the strict signs at one representative of each input determine the whole prefix.

For a representative $x_i$, the augmented vector $z_i=(x_i^\top,1)^\top$ in $\R^{d+1}$ is nonzero and has dot product $w\cdot x_i+b$ with $(w^\top,b)^\top$.
Its last coordinate is one.
Its hyperplane contains the parameter origin since setting $w=0$ and $b=0$ gives $0\cdot x_i+0=0$.
Distinct inputs give distinct hyperplanes.
Write $x_{i,j}$ for coordinate $j$ of $x_i$.
If $x_i,x_{i'}$ differ in coordinate $j$, take $w=e_j$ and $b=-x_{i,j}$.
For $r\in\{i,i'\}$, only coordinate $j$ of $e_j$ is nonzero, so $e_j\cdot x_r=\sum_{\ell=1}^d(e_j)_\ell x_{r,\ell}=1\cdot x_{r,j}=x_{r,j}$.
The two preactivations are $x_{i,j}-x_{i,j}=0$ and $x_{i',j}-x_{i,j}\ne0$, so only the first hyperplane contains this parameter vector.

If $p\ge d+1$, each retained prefix has a strict realization, so \Cref{lem:sign-count} with $u=d+1$ bounds the count by
$2\sum_{j=0}^d\binom{p-1}{j}$ since $u-1=d$.
If $p<d+1$, there are at most $2^p$ patterns since each representative has two sign choices.
Now $p-1\le d$, so the sum through size $d$ counts all subsets of a $(p-1)$-element set, including when $p=1$.
By \Cref{lem:subsets} the same expression is then $2\cdot 2^{p-1}=2^p$.
Indeed the exponents add to $1+(p-1)=p$.
In both cases increasing $p-1$ to $n-1$ retains every subset counted, giving the first bound.

For the second bound the set of minus positions determines the pattern once the prefix length is fixed.
Indeed, at length $t$ with minus set $J$, assign a minus to every position in $J$ and a plus to every position in $[t]\setminus J$.
These are the only two signs.
For $j$ minus signs, $J\subseteq[t]\subseteq[n]$ gives $\binom tj\le\binom nj$ choices.
Summing over $0\le j\le k$ gives the second expression.
Both bounds include the single empty prefix since their terms at $j=0$ are at least one.

If $n=0$, there is only the empty pattern and its single convex test.
Suppose $n>0$, so $k\ge1$ because the case $k=0$ uses no candidates.
When screening is necessary, the light rows number at most $k$ and the majority rule adds at most $4s(d+2)$ rows.
Adding $k$ to $1\le k$ gives $k+1\le k+k=2k$.
Multiplying $s=2(k+1)<4(k+1)$ by four gives $4s<16(k+1)\le16\cdot2k=32k$.
Distributing and collecting terms gives
\[
3(d+1)-2(d+2)=3d+3-2d-4=d-1\ge0
\]
since $d\ge1$, so $2(d+2)\le3(d+1)$.
Multiplying this inequality by $16k>0$ gives $32k(d+2)\le48k(d+1)$, so
\[
\begin{aligned}
n&\le k+4s(d+2)\le k+32k(d+2)\\
&\le k+48k(d+1)\le49(d+1)k .
\end{aligned}
\]
Here $32\cdot3/2=48$ and $k\le(d+1)k$.
If every positive row is affordable, the returned list has size $k$, also within this bound.

We can apply the same subset estimate to both counts, even if $d$ or $k$ exceeds $n$.
Put $N=49(d+1)k$.
Increasing the ground set sizes $n-1$ and $n$ to $N$ retains every subset counted since $n\le N$.
Since $k\ge1$, we have $49k\ge49\ge1$, so $N=(d+1)(49k)\ge d+1$ by multiplication by $d+1>0$.
Also $49(d+1)\ge1$ gives $N=49(d+1)k\ge k$ since $k>0$.
Hence $1\le d\le N$ and $1\le k\le N$.
Thus for $r=d$ and $r=k$, \Cref{lem:subsets} gives
\[
\sum_{j=0}^r\binom Nj\le(eN/r)^r\le(3N/r)^r
\]
since $e<3$ and $N/r>0$.

For the first count, $N/d=49(1+1/d)k\le98k$ since $1/d\le1$.
Using $3\cdot98=294$ and $2=2^1\le2^d$ for $d\ge1$, we get
\[
2(3N/d)^d\le2(294k)^d\le2^d(294k)^d
=(588k)^d\le(588(k+1))^d ,
\]
where we combined the two $d$th powers and used $k\le k+1$.
For the second count, $N/k=49(d+1)$ gives
$(3N/k)^k=(147(d+1))^k$ since $3\cdot49=147$.

Both estimates bound the same traversal.
Since $d+1>0$ and $k\ge0$, we have $147(d+1)\le588(d+1)$ and hence $(147(d+1))^k\le(588(d+1))^k$.
Let $W$ be the smaller of the two bounds after increasing $147$ to $588$.
Both bases are at least one and both exponents are nonnegative, so $W\ge1$ also when $n=0$.
In particular, for $k=0$ the second bound is $(588(d+1))^0=1$.
There are $n+1$ prefix lengths, so at most $(n+1)W$ retained prefixes.
Each tries at most two extensions, including failures, and at most $W$ complete patterns require a final test.
Multiplying the prefix bound by two gives at most $2(n+1)W$ extension tests, hence at most $2(n+1)W+W$ tests in total by addition.

Traverse depth first, trying plus before minus and reusing the workspace of one test.
The current prefix records the last edge taken at each level.
On returning along a plus edge try minus, and on returning along a minus edge go up again.
A failed test returns immediately.
Before descending from a prefix, test the proposed extension immediately.
Keep the proposed sign in one bit during this test and append it only on success.
A failed plus test therefore leaves the prefix intact for the minus test, and a failed minus test exhausts that prefix.
Between any two consecutive tests (as well as before the first test and after the last test), each return along a traversed edge reads and removes the last sign of the current prefix without adding a sign.
At the start of each such interval the prefix holds at most $n$ signs, so at most $n$ removals occur during that interval.

For $T$ tests, count one interval before the first and one after each, including the last return, giving $T+1$ intervals in all.
Thus backtracking scans or removes at most $n(T+1)$ signs by summing the per-interval bound.
Since $n\le m\le\tau$, the bound $2(n+1)W+W=(2n+3)W$ on tests contributes only a polynomial factor beyond $W$.
For the returns, use $1\le W$ and multiply by $n\ge0$ to obtain
\[
n(T+1)\le n((2n+3)W+W)=n(2n+4)W .
\]
The equality factors out $W$ and adds one to $2n+3$.

Each test and each prefix update takes polynomial bit time with absolute exponent.
For an update, append or remove the final sign and recount the minus signs in at most $n\le\tau$ positions.
The count never exceeds $n$, so it fits in $\tau$ bits since $n\le\tau<2^\tau$ by the binary bound above.
At most $\tau$ increments scanning at most $\tau$ bits each therefore cost $O(\tau^2)$ bit steps including rewinds.
Charge each append to the successful test that causes it.
Adding the bounds for tests and removals gives at most
\[
(2n+3)W+n(2n+4)W=(2n^2+6n+3)W\le(2\tau^2+6\tau+3)W
\]
operations of these two kinds.
Here we distributed $n$, combined $2n+4n=6n$ and used $0\le n\le\tau$ in each nonnegative term.
Multiplying by a common polynomial bound for the bit cost per operation gives $W\tau^{O(1)}$ since multiplying by the quadratic increases the absolute degree bound by two.
Also $W\ge1$, so the same bound absorbs screening, any early return and the single test when there are no candidates.
This proves the claimed time with $C=588$.
\end{proof}

To place the deterministic $O((d+1)k)$ bound of \Cref{thm:affordable} in context alongside the randomized Tukey-regression isolation estimate of Clarkson, Wang, and Woodruff~\cite{ClarksonWW19} and the outlier-trimmed sensitivity frameworks of In, Li, Woodruff, and Wu~\cite{InLWW25} and Li, Woodruff, and Wu~\cite[Section~7.3]{WoodruffEtAl26}, we also record how the isolation estimate non-constructively recovers the same order.

\begin{proposition}[Non-constructive miss count via random-bucketing isolation]
\leavevmode\phantomsection\label{prop:isolation-miss-count}%
Let $V\subseteq\R^m$ be a linear subspace of dimension $r\ge1$, let $T>0$, and let $b\ge2$ be an integer.
Call a coordinate $i\in[m]$ \emph{admissible} if some $v\in V$ satisfies $|v_i|\ge T$, $|\{j\in[m]:|v_j|\ge T\}|\le b$, and $\sum_{j\in[m]:|v_j|<T}v_j^2\le bT^2$.
Then at most $60rb$ coordinates are admissible.
Consequently, for a single freely trainable biased ReLU in dimension $d\ge1$ with $B\ge0$ and $k\ge1$ affordable misses (and at least $k+1$ positive labels), the union of all missed positive rows over all feasible predictors satisfies
\[
\left|\bigcup_{\beta\text{ feasible}}\{i\in[m]:y_i>0,\ f_\beta(x_i)=0\}\right|\le 180(d+2)k+k.
\]
\end{proposition}

\begin{proof}
For each admissible coordinate $i$, fix a witnessing vector $v^{(i)}\in V$ with $|v^{(i)}_i|\ge T$, at most $b$ coordinates satisfying $|v^{(i)}_j|\ge T$, and $\sum_{j:|v^{(i)}_j|<T}(v^{(i)}_j)^2\le bT^2$.
Assign the indices $[m]$ independently and uniformly to $b$ buckets $B_1,\ldots,B_b$, writing $B(i)$ for the bucket containing $i$ and $v|_{B_t}\in\R^{|B_t|}$ for the restriction of a vector $v\in\R^m$ to the coordinates in $B_t$.
We invoke the isolation estimate in the proof of Clarkson, Wang, and Woodruff~\cite[full version, Theorem~4.3]{ClarksonWW19}.
Fix any vector $v\in\R^m$, real $T>0$, and coordinate $i\in[m]$ such that $|v_i|\ge T$, at most $b$ coordinates $j\in[m]$ satisfy $|v_j|\ge T$ (so at most $b-1$ such coordinates other than $i$), and $\sum_{j:|v_j|<T}v_j^2\le bT^2$.
If $[m]$ is assigned independently and uniformly to $b\ge2$ buckets, then with probability strictly greater than $1/10$, no other coordinate $j\ne i$ with $|v_j|\ge T$ lands in $B(i)$ and the remaining coordinates in $B(i)\setminus\{i\}$ satisfy $\sum_{j\in B(i)\setminus\{i\}}v_j^2\le 5T^2$.
Applying this to $v^{(i)}$ (which satisfies $|v^{(i)}_i|\ge T$ and all other hypotheses by admissibility) shows that with probability greater than $1/10$, the event $\mathcal{E}_i$ that $\sum_{j\in B(i)\setminus\{i\}}(v^{(i)}_j)^2\le 5T^2$ holds.
On $\mathcal{E}_i$, since $(v^{(i)}_i)^2\ge T^2>0$, we have $\sum_{j\in B(i)\setminus\{i\}}(v^{(i)}_j)^2\le 5T^2\le 5(v^{(i)}_i)^2$, and adding $(v^{(i)}_i)^2$ gives
\[
\sum_{j\in B(i)}(v^{(i)}_j)^2
=(v^{(i)}_i)^2+\sum_{j\in B(i)\setminus\{i\}}(v^{(i)}_j)^2
\le 6(v^{(i)}_i)^2,
\qquad\text{hence}\qquad
\frac{(v^{(i)}_i)^2}{\|v^{(i)}|_{B(i)}\|_2^2}\ge\frac16.
\]

For each bucket $B_t$, let $V|_{B_t}\subseteq\R^{|B_t|}$ be the restriction of $V$ to the coordinates in $B_t$.
Let $b_1,\ldots,b_r$ be a basis of $V$; because coordinate restriction is linear, every $v=\sum_{s=1}^r c_s b_s\in V$ restricts to $v|_{B_t}=\sum_{s=1}^r c_s(b_s|_{B_t})$, so $b_1|_{B_t},\ldots,b_r|_{B_t}$ is a spanning list of $V|_{B_t}$ of size $r$.
Discarding redundant vectors by \Cref{thm:linear-facts} yields a basis of $V|_{B_t}$ of size at most $r$, so $q_t:=\dim(V|_{B_t})\le r$ by \Cref{def:linear-affine}.
If $q_t=0$, then $V|_{B_t}=\{0\}$ contains no nonzero vector and hence no admissible coordinate $i$ can satisfy $v^{(i)}|_{B_t}\ne0$ (mark no coordinates in such buckets).
When $q_t\ge1$, choose a basis matrix for $V|_{B_t}$ with $q_t\ge1$ independent columns, form the orthogonal projector $\Pi^{(t)}$ onto $V|_{B_t}$ as in \Cref{thm:linear-facts}, and mark every $i\in B_t$ with $\Pi^{(t)}_{ii}\ge 1/6$.
On $\mathcal{E}_i$, $v^{(i)}|_{B(i)}\in V|_{B(i)}$ is nonzero (since $|v^{(i)}_i|\ge T>0$), so $q_t\ge1$ for $B_t=B(i)$ and \Cref{thm:linear-facts} gives $\Pi^{(t)}_{ii}\ge (v^{(i)}_i)^2/\|v^{(i)}|_{B(i)}\|_2^2\ge 1/6$, meaning $i$ is marked.
In any bucket with $q_t\ge1$, let $m_t$ be the number of marked coordinates; since $\Pi^{(t)}_{ii}\ge0$ for all $i\in B_t$ and $\sum_{i\in B_t}\Pi^{(t)}_{ii}=q_t\le r$ by \Cref{thm:linear-facts}, summing over marked coordinates gives $m_t/6\le\sum_{i\in B_t}\Pi^{(t)}_{ii}\le r$, so $m_t\le 6r$.
Summing over all $b$ buckets gives at most $6rb$ marks in every outcome.

Let $N$ be the number of admissible coordinates and $X_i\in\{0,1\}$ the indicator that $i$ is marked.
Then $\mathbb{E}[X_i]=\Pr[i\text{ is marked}]\ge\Pr[\mathcal{E}_i]>1/10$ for each admissible $i$, so by linearity of expectation (\Cref{def:finite-probability}, as in the counting argument of Li, Woodruff, and Wu~\cite[Section~7.3, proof of Lemma~7.16]{WoodruffEtAl26}),
\[
\frac{N}{10}
\le\sum_{i\text{ admissible}}\mathbb{E}[X_i]
=\mathbb{E}\left[\sum_{i\text{ admissible}}X_i\right]
\le 6rb,
\]
and multiplying by $10$ gives $N\le 60rb$.

Now apply this bound to the $q\ge k+1$ positive rows of a single biased ReLU sample with $B\ge0$ and $k\ge1$ (writing $b_0$ for the neuron bias to avoid colliding with the bucket count $b$).
Let $\lambda$ be the $(k+1)$st smallest positive label square.
Fix any feasible parameter vector $(w,b_0)$ and let $I$ be its set of missed positive rows, so $|I|\le k$ by \Cref{def:miss-budget}.
On every positive row $i\notin I$, the neuron is active so $w\cdot x_i+b_0=\relu{w\cdot x_i+b_0}$, hence the squared affine residual $(w\cdot x_i+b_0-y_i)^2$ equals the squared prediction residual.
Dropping the $k$ largest squared affine residuals on the positive rows leaves a sum $S$ that is at most the sum over any subset of $q-k$ positive rows: sorting the $q$ squared affine residuals as $a_1\le\cdots\le a_q$, any choice of $q-k$ rows occupies indices $j_1<\cdots<j_{q-k}$ with $j_\ell\ge\ell$, so $S=\sum_{\ell=1}^{q-k}a_\ell\le\sum_{\ell=1}^{q-k}a_{j_\ell}$ (the same prefix argument as in \Cref{def:miss-budget}).
Since $|I|\le k$ and $q\ge k+1$, the complement $\{i:y_i>0\}\setminus I$ has size $q-|I|\ge q-k\ge1$, so we may choose a subset of $q-k$ positive rows disjoint from $I$, giving
\[
S\le\sum_{i:y_i>0,i\notin I}(\relu{w\cdot x_i+b_0}-y_i)^2
\le\mathcal{L}(w,b_0)-\sum_{i:y_i\le 0}y_i^2
\le\gamma-\sum_{i:y_i\le 0}y_i^2=B.
\]
By \Cref{def:miss-budget}, the $k+1$ smallest positive label squares (each at most $\lambda$) sum to strictly more than $B$, so since $k\ge1$ implies $k+1\le 2k$, we obtain $S\le B<(k+1)\lambda\le 2k\lambda$.

For any missed positive row $i\in I$ with $y_i^2\ge\lambda$, inactivity gives $w\cdot x_i+b_0\le 0<y_i$, hence $|w\cdot x_i+b_0-y_i|=y_i-(w\cdot x_i+b_0)\ge y_i$ and therefore $(w\cdot x_i+b_0-y_i)^2\ge y_i^2\ge\lambda>S/(2k)\ge S/(4k)$.
This mirrors the contributing-function condition of In, Li, Woodruff, and Wu~\cite[Definition~4.2]{InLWW25} (which writes $m$ for the outlier count and $L^{(m)}(\mathcal{A};x)$ for the trimmed loss): setting outlier count $k$, trimmed loss $S$, and $\varepsilon=1/4$ yields threshold $\varepsilon S/k=S/(4k)$, which this squared residual strictly exceeds even when trimming removes row $i$ or leaves $S=0$.

Let $t_0$ be the number of retained (untrimmed) positive rows with squared affine residual at least $\lambda$; then $t_0\lambda\le S<2k\lambda$, so dividing by $\lambda>0$ gives $t_0<2k$.
Including the $k$ discarded rows yields fewer than $2k+k=3k$ positive rows with squared affine residual at least $\lambda$.
On the remaining positive rows (those with squared affine residual strictly below $\lambda$), every retained row contributes to $S$ and each of the at most $k$ discarded rows with residual below $\lambda$ contributes less than $\lambda$, so their squared residuals sum to at most $S+k\lambda<2k\lambda+k\lambda=3k\lambda$.
On the $q\ge k+1\ge2$ positive rows, the vector of affine residuals $(w\cdot x_i+b_0-y_i)_{y_i>0}$ lies in the column space $V\subseteq\R^q$ of the matrix with rows $(x_i^\top,1,-y_i)$, which has $d+2$ columns so $r=\dim(V)\le d+2$, and $r\ge1$ because multiplying this matrix by $(0^\top,1,0)^\top\in\R^{d+2}$ (taking its $(d+1)$st column) produces the nonzero all-ones vector in $V$.
Thus every missed positive row with $y_i^2\ge\lambda$ is admissible for $V$, $T=\sqrt{\lambda}>0$, and $b=3k\ge3$.
Applying the $60rb$ bound with $r\le d+2$ and $b=3k$ shows that at most $60(d+2)\cdot 3k=180(d+2)k$ positive rows with $y_i^2\ge\lambda$ can be missed across all feasible fits; adding the at most $k$ positive rows with $y_i^2<\lambda$ gives at most $180(d+2)k+k$ possible misses.
\end{proof}

\subsection{The Number of Feasible Components}
\label{subsec:components}

We first observe that the convex tests in \Cref{thm:affordable} already yield an upper bound on the number of connected components of the feasible parameter set.

\begin{lemma}[Convex cover and component upper bound]
\leavevmode\phantomsection\label{lem:component-upper}%
For a single freely trainable biased ReLU in dimension $d\ge1$ and any rational training sample with adjusted budget $B$, the feasible parameter set has zero connected components when $B<0$.
When $B\ge0$ and the affordable miss count is $k$, the feasible parameter set is covered by at most $(C(k+1))^d$ convex subsets, where $C=588$ is the constant of \Cref{thm:affordable}, and therefore has at most $(C(k+1))^d$ connected components.
\end{lemma}

\begin{proof}
If $B<0$ the feasible set is empty by \Cref{sec:preliminaries}, hence has zero connected components.
For $B\ge0$, clear denominators by \Cref{lem:clear-denominators} (which preserves convex covers and connected components via $(w,b)\mapsto(w,Db)$).
We run the search of \Cref{thm:affordable} on the scaled integer instance, invoking \Cref{lem:sign-pattern-qp} once per retained complete sign pattern; when all positive rows are affordable, we continue the search with all $k$ of them as candidates instead of stopping early at the zero predictor (every miss is still a candidate, and the list still satisfies $k\le49(d+1)k$).
By the first bound on the number of complete sign patterns in the proof of \Cref{thm:affordable}, this runs at most $(C(k+1))^d$ tests (and when there are no candidates, the empty pattern gives a single test).
For each test, take the projection of its solution set onto the weights and bias, dropping the auxiliary variables; we show below that these projections are convex and cover the entire feasible set.

Consider the solutions of one test, including the auxiliary variables and the loss cutoff.
For an affine form $f(v)=a\cdot v+b$ and $0\le t\le1$, expand the dot product and split the finite sum over the coordinates $j$ to get
\[
a\cdot((1-t)v+tv')=\sum_j a_j((1-t)v_j+tv'_j)=(1-t)a\cdot v+t a\cdot v'.
\]
Adding the constant gives
\[
f((1-t)v+tv')=(1-t)a\cdot v+ta\cdot v'+b=(1-t)f(v)+tf(v')
\]
since $(1-t)b+tb=b$.
If $f(v),f(v')\ge0$, then $(1-t)f(v)\ge0$ and $tf(v')\ge0$ since $1-t,t\ge0$.
Their sum is nonnegative, so $f$ stays nonnegative along the segment.
This preserves every weak linear inequality, by moving its terms to one side.

For a residual with endpoint values $u,u'$ the same formula gives $(1-t)u+tu'$ on the segment.
The square of this sum is
\[
\left((1-t)u+tu'\right)^2=(1-t)^2u^2+2t(1-t)uu'+t^2(u')^2
\]
by distributivity.
Subtracting its square from the interpolated squares gives
\[
\begin{aligned}
&(1-t)u^2+t(u')^2-\left((1-t)u+tu'\right)^2\\
&\quad=\left((1-t)-(1-t)^2\right)u^2+(t-t^2)(u')^2-2t(1-t)uu'\\
&\quad=t(1-t)(u^2-2uu'+(u')^2)=t(1-t)(u-u')^2\ge0 .
\end{aligned}
\]
For the first square the coefficient is $(1-t)-(1-t)^2=(1-t)(1-(1-t))=t(1-t)$.
For the second it is $t-t^2=t(1-t)$.
After removing the common factor, the remaining trinomial is the square of the difference.
Both weights and the square are nonnegative.
Write $\mathcal C(v)$ for the total charge in this test.
For each constant charge $c$, we have $(1-t)c+tc=(1-t+t)c=c$ by distributivity.
Summing over the residuals and including these charges gives
\[
\mathcal C((1-t)v+tv')\le(1-t)\mathcal C(v)+t\mathcal C(v')\le(1-t)\gamma+t\gamma=\gamma .
\]
The second inequality uses $\mathcal C(v),\mathcal C(v')\le\gamma$ at the two solutions and $1-t,t\ge0$.
The last equality uses $(1-t)+t=1$.
Thus the solutions of this test form a convex set.

For any two points in the projection onto weights and bias, choose auxiliary values witnessing each point in that test.
The segment between these lifted points consists of solutions.
Dropping the auxiliary coordinates preserves the segment, since every retained coordinate is still the same weighted average of its endpoint values.
Hence the projection is convex.
By item~1 of \Cref{lem:sign-pattern-qp}, each projection consists of feasible predictors, and every feasible predictor lies in one of the projections.

Each nonempty projection is convex, hence connected by \Cref{thm:compact-facts}.
If it meets a component at a point, the component contains every connected subset of the feasible set through that point.
It therefore contains the whole projection.
For each component choose the first projection meeting it in traversal order, which exists by the cover.
By \Cref{thm:compact-facts} each feasible point belongs to a unique component.
Two different components cannot receive the same projection since they are disjoint.
Thus the number of components is at most the number of tests, at most $(C(k+1))^d$.
\end{proof}

We now construct matching families of samples showing that, over instances with $B\ge 0$ and $k\le K$ (for an integer $K\ge 0$), this $(1+K)^d$ growth is best possible up to a factor depending only on $d$.

\begin{proposition}[Connected components of feasible sets, formal statement of \Cref{iprop:components}]
\leavevmode\phantomsection\label[proposition]{prop:relu-loss-components}%
For integers $d\ge1$ and $n\ge2$, there is a dataset of $dn+1$ distinct inputs in $\mathbb Q^d$, with strictly positive rational labels and augmented input rank $d+1$, and a rational squared-loss threshold $\gamma$ such that
\[
\left\{(w,b)\in\R^{d+1}: \sum_{i=1}^{dn+1}(\relu{w^\top x_i+b}-y_i)^2\le\gamma\right\}
\]
is compact with exactly $n^d$ connected components.
Each component is convex and contains a strict local minimum.
We can construct the dataset and $\gamma$ in time polynomial in $dn$ with $O(\log(dn))$ bits per rational entry.
For fixed $d$ and integers $K\ge0$, the maximum number of components over all rational samples with $B\ge0$ and $k\le K$ is $\Theta_d((1+K)^d)$.
\end{proposition}

\begin{proof}
We first construct a scalar loss with $n$ low minima separated by a fixed barrier at moving knots $0=x_0<x_1<\cdots<x_n$, then put a scaled version on each coordinate axis together with a row at the origin to keep the bias near one, show that no feasible point can lie on a separating boundary, and finally combine this lower bound with \Cref{lem:component-upper} to obtain the $\Theta_d((1+K)^d)$ budget bound.
This adapts the coordinate construction of Auer, Herbster, and Warmuth~\cite[Theorem~3.4]{AuerHW95} (for a single logistic neuron); Safran and Shamir~\cite[supplement, Appendix~C, Theorem~6]{SafranS16} use the same principle for a bias-free ReLU, with two minima per coordinate.
At a scalar position $t\in\R$ on the $j$th axis, all coordinates of $t e_j$ outside position $j$ vanish.
Since $(e_j)_j=1$, the dot product is $w\cdot(t e_j)=\sum_{r=1}^d w_rt(e_j)_r=w_jt$.
Commuting the factors and adding the bias gives preactivation $t w_j+b$, so each axis has its own weight while all share the same bias.

Set $s_i=n-i+1$ for $i\in[n]$, so $s_1=n$, $s_n=1$, and $s_{i+1}=s_i-1$ for $i<n$.
Pick the smallest integer $p\ge0$ with $2^p\ge128dn$.
Since $d\ge1$ and $n\ge2$, we have $128dn\ge256>1$, so doubling from one reaches the threshold at $p\ge1$ (by $2^N>N$ from \Cref{sec:preliminaries}).
Minimality gives $2^{p-1}<128dn\le2^p<256dn$.
Set the grid spacing $\delta=2^{-p}$, so $0<\delta\le1/(128dn)$.

For each $i\in[n]$ independently, let $q_i$ be the largest integer in $\{0,\ldots,2^p\}$ with $s_i q_i^2\le 2^{2p}$, and put $\widehat a_i=q_i\delta$.
At $i=n$ we have $s_n=1$, so $q_n=2^p$ and $\widehat a_n=1$.
For $i<n$ we have $2\le s_i\le n$.
Then $q=1$ passes because $s_i\le n<128dn\le 2^p<2^{2p}$, whereas $q=2^p$ fails because $s_i 2^{2p}\ge 2\cdot 2^{2p}>2^{2p}$.
Since $s_i q^2$ increases strictly with $q\ge0$, the passing integers form a prefix of $\{0,\ldots,2^p\}$, so $1\le q_i<2^p$ and $q_i+1\le 2^p$ fails.
Multiplying $s_i q_i^2\le 2^{2p}$ by $\delta^2=2^{-2p}>0$ gives $s_i\widehat a_i^2\le 1$, so $0<\widehat a_i\le 1$ for every $i\in[n]$.
For $i<n$, failure of $q_i+1$ gives $s_i(\widehat a_i+\delta)^2>1$.
Taking positive square roots gives $\sqrt{s_i}(\widehat a_i+\delta)>1$, so
\[
\sqrt{s_i}\widehat a_i>1-\sqrt{s_i}\delta\ge 1-n\delta\ge 1-\frac1{128d}>0
\]
since $\sqrt{s_i}\le s_i\le n$ and $\delta\le 1/(128dn)$.
Squaring these positive bounds gives
\[
s_i\widehat a_i^2>\left(1-\frac1{128d}\right)^2=1-\frac1{64d}+\frac1{(128d)^2}>1-\frac1{64d}.
\]
At $i=n$ we have $s_n\widehat a_n^2=1$.
Hence $0\le 1-s_i\widehat a_i^2<\frac1{64d}$ for every $i\in[n]$.

Define the knots $x_0=0$ and $x_i=x_{i-1}+2\widehat a_i$ for $i\in[n]$, with midpoints $\widehat\mu_i=x_i-\widehat a_i=x_{i-1}+\widehat a_i\in(x_{i-1},x_i)$.
Because each $\widehat a_i\in(0,1]$, we have $0=x_0<x_1<\cdots<x_n=2\sum_{r=1}^n\widehat a_r\le 2n$, and $|x_{i-1}-\widehat\mu_i|=|x_i-\widehat\mu_i|=\widehat a_i$.
Define positive targets (each an integer multiple of $\delta=2^{-p}$) by $\widehat Y_n=1$ and $\widehat Y_i=s_i\widehat a_i+s_{i+1}\widehat a_{i+1}$ for $1\le i<n$.
For $i<n$, the inequality $(u+v)^2\le 2u^2+2v^2$ (since $(u-v)^2\ge0$) and $s_r\widehat a_r^2\le 1$ give
\[
\widehat Y_i^2\le 2(s_i\widehat a_i)^2+2(s_{i+1}\widehat a_{i+1})^2
=2s_i(s_i\widehat a_i^2)+2s_{i+1}(s_{i+1}\widehat a_{i+1}^2)
\le 2(s_i+s_{i+1})=2(2s_i-1)<4n .
\]
At $i=n$, $\widehat Y_n^2=1<4n$.
Since $n\ge2$ gives $n<n^2$ and hence $\sqrt n<n$, taking square roots gives $0<\widehat Y_i<2\sqrt n<2n$ for every $i\in[n]$.

Consider the scalar loss on $v\in\R$ given by $\widehat\phi(v)=\sum_{i=1}^n((x_i-v)_+-\widehat Y_i)^2$, where $t_+=\relu{t}$.
Put $\widehat C=\sum_{j<n}\widehat Y_j^2$, and set $\widehat C_i=\widehat C+1-s_i\widehat a_i^2$ for $i\in[n]$.
For each $i\in[n]$ define the quadratic polynomial
\[
\widehat Q_i(v)=\sum_{j<i}\widehat Y_j^2+\sum_{j=i}^n(v-(x_j-\widehat Y_j))^2 .
\]
On $[x_{i-1},x_i]$ this equals $\widehat\phi(v)$: for $j<i$ we have $x_j\le x_{i-1}\le v$ so $(x_j-v)_+=0$, while for $j\ge i$ we have $x_j\ge x_i\ge v$ so $((x_j-v)-\widehat Y_j)^2=(v-(x_j-\widehat Y_j))^2$.

We prove $\widehat Q_i(v)=\widehat C_i+s_i(v-\widehat\mu_i)^2$ for all real $v$ by descending induction on $i=n,\ldots,1$.
At $i=n$, $s_n=\widehat a_n=\widehat Y_n=1$, $\widehat C_n=\widehat C$, and $x_n-\widehat Y_n=x_n-1=\widehat\mu_n$, so $\widehat Q_n(v)=\widehat C+(v-\widehat\mu_n)^2=\widehat C_n+s_n(v-\widehat\mu_n)^2$.
For $i<n$, only the term at $i$ changes between $\widehat Q_{i+1}$ and $\widehat Q_i$, so $\widehat Q_i(v)=\widehat Q_{i+1}(v)-\widehat Y_i^2+(v-(x_i-\widehat Y_i))^2$.
Put $z=v-x_i$.
Since $x_{i+1}=x_i+2\widehat a_{i+1}$, we have $\widehat\mu_{i+1}=x_i+\widehat a_{i+1}$, so $v-\widehat\mu_{i+1}=z-\widehat a_{i+1}$, while $v-(x_i-\widehat Y_i)=z+\widehat Y_i$.
Using the induction hypothesis, expanding $(z-\widehat a_{i+1})^2=z^2-2\widehat a_{i+1}z+\widehat a_{i+1}^2$ and $(z+\widehat Y_i)^2=z^2+2\widehat Y_i z+\widehat Y_i^2$, cancelling $-\widehat Y_i^2+\widehat Y_i^2$ and $-s_{i+1}\widehat a_{i+1}^2+s_{i+1}\widehat a_{i+1}^2$, substituting $s_{i+1}+1=s_i$ and $\widehat Y_i-s_{i+1}\widehat a_{i+1}=s_i\widehat a_i$, and adding and subtracting $s_i\widehat a_i^2$ gives
\[
\begin{aligned}
\widehat Q_i(v)
&=(\widehat C+1-s_{i+1}\widehat a_{i+1}^2)+s_{i+1}(z^2-2\widehat a_{i+1}z+\widehat a_{i+1}^2)-\widehat Y_i^2+(z^2+2\widehat Y_i z+\widehat Y_i^2)\\
&=\widehat C+1+s_i z^2+2(\widehat Y_i-s_{i+1}\widehat a_{i+1})z\\
&=\widehat C+1+s_i z^2+2s_i\widehat a_i z+s_i\widehat a_i^2-s_i\widehat a_i^2\\
&=(\widehat C+1-s_i\widehat a_i^2)+s_i(z+\widehat a_i)^2
=\widehat C_i+s_i(v-\widehat\mu_i)^2 ,
\end{aligned}
\]
since $z+\widehat a_i=v-x_i+\widehat a_i=v-\widehat\mu_i$.

Because $0\le 1-s_i\widehat a_i^2<\frac1{64d}$, we have $\widehat C\le\widehat C_i<\widehat C+\frac1{64d}$ for every $i\in[n]$.
Consequently, $\widehat\phi(v)\ge\widehat C_i\ge\widehat C$ on $[0,x_n]$, and at each midpoint $\widehat\mu_i\in(x_{i-1},x_i)$ we have $\widehat\phi(\widehat\mu_i)=\widehat C_i<\widehat C+\frac1{64d}$.
At either endpoint $v\in\{x_{i-1},x_i\}$ of $[x_{i-1},x_i]$, $|v-\widehat\mu_i|=\widehat a_i$, so
\[
\widehat\phi(v)=\widehat C_i+s_i\widehat a_i^2=\widehat C+1 .
\]
For $v\le 0=x_0$, every $x_j-v>0$ and $|v-\widehat\mu_1|=\widehat a_1-v\ge\widehat a_1$, so $\widehat\phi(v)=\widehat Q_1(v)\ge\widehat C_1+s_1\widehat a_1^2=\widehat C+1$.
For $v\ge x_n$, every $(x_j-v)_+=0$, so $\widehat\phi(v)=\sum_{j=1}^n\widehat Y_j^2=\widehat C+\widehat Y_n^2=\widehat C+1$.
Thus $\widehat\phi\ge\widehat C$ everywhere on $\R$, and $\widehat\phi(v)\ge\widehat C+1$ at every knot $x_0,\ldots,x_n$ and outside $(0,x_n)$.

\emph{Placing the rows on the axes.}
Set
\[
X=2dn^2,\qquad \varepsilon=\frac1{10^6 X^4},
\qquad t_i=\frac1{1+x_i\varepsilon}\quad (i\in[n]).
\]
Since $d\ge1$ and $n\ge2$, we have $X=2dn^2\ge 8$, so $0<\varepsilon<1$, $2n\le X$, and $dn\le X$.
Use the axis rows $t_i e_j$ with positive labels $\varepsilon\widehat Y_i$ for $j\in[d]$ and $i\in[n]$.
Since $0<x_1<\cdots<x_n$ and $\varepsilon>0$, the denominators $1+x_i\varepsilon$ are positive and strictly increasing, so the $t_i$ are positive and strictly decreasing.
Hence the $dn$ axis inputs are distinct and nonzero.
Add the origin with label one, giving $dn+1$ rows.

Set
\[
T=d\widehat C+\frac12=d\sum_{i<n}\widehat Y_i^2+\frac12,\qquad \gamma=\varepsilon^2 T .
\]
Since $d\ge 1$ and squares are nonnegative, $T\ge 1/2$ and $\gamma>0$.
Because $\widehat Y_i^2<4n$, we have
\[
d\widehat C<d(n-1)(4n)<4dn^2=2X .
\]
Since $X\ge 8\ge 1$, this gives $T<2X+1/2<3X\le 3X^2<9X^2$, so $\sqrt T<3X$.

\emph{Computing the labels and bit lengths.}
From $2^p<256dn$, taking logarithms gives $p<\log 256+\log(dn)=O(\log(dn))$ since $dn\ge 2$ implies $\log(dn)\ge 1$.
Write $x_i=Z_i/2^p$ and $\widehat Y_i=U_i/2^p$, where $Z_0=0$, $Z_i=Z_{i-1}+2q_i$ for $i\in[n]$, $U_n=2^p$, and $U_i=s_i q_i+s_{i+1}q_{i+1}$ for $i<n$.
Because $0<x_i\le 2n$ and $0<\widehat Y_i<2n$ for $i\in[n]$, we have $0<Z_i\le 2n\cdot 2^p<512dn^2$ and $0<U_i<2n\cdot 2^p<512dn^2$ for $i\in[n]$.
Each $\widehat Y_i^2=U_i^2/2^{2p}$ has denominator dividing $2^{2p}$, so $T$ has denominator dividing $2\cdot 2^{2p}$ with integer numerator (using $T<9X^2$, $2^p<256dn$, and $X^2=(2dn^2)^2=4d^2n^4$, with $2\cdot 9\cdot 4=72$)
\[
2\cdot 2^{2p}T=2d\sum_{i<n}U_i^2+2^{2p}<2\cdot 9X^2\cdot(256dn)^2=2\cdot 9\cdot 4d^2n^4\cdot 256^2 d^2n^2=72\cdot 256^2 d^4 n^6 .
\]
Because every summand $2dU_i^2\ge0$ and $2^{2p}>0$, at this denominator every partial numerator is nonnegative and at most the final one.
Since $X=2dn^2\le 2(dn)^2$, multiplying numerator and denominator of $t_i=1/(1+(Z_i/2^p)\varepsilon)$ by $10^6 X^4\cdot 2^p$ gives
\[
t_i=\frac{10^6 X^4\cdot 2^p}{10^6 X^4\cdot 2^p+Z_i},\qquad
\varepsilon\widehat Y_i=\frac{U_i}{10^6 X^4\cdot 2^p},\qquad
\varepsilon^2 T=\frac{2\cdot 2^{2p}T}{(10^6 X^4)^2\cdot 2\cdot 2^{2p}} .
\]
Here $10^6 X^4\cdot 2^p<10^6\cdot 16(dn)^8\cdot 256dn=16\cdot 256\cdot 10^6(dn)^9$, adding $Z_i<512dn^2\le 512(dn)^2$ keeps the denominator of $t_i$ polynomially bounded in $dn$, and using $X^8=(2dn^2)^8=256d^8n^{16}\le 256(dn)^{16}$ (as $d\ge1$) gives $(10^6 X^4)^2\cdot 2\cdot 2^{2p}<2\cdot 10^{12}\cdot 256(dn)^{16}\cdot 256^2(dn)^2$, which is also polynomial in $dn$; reducing fractions cannot increase magnitudes.
For the search comparisons, $s_i q^2\le n 2^{2p}<256^2 d^2 n^3$ and $2^{2p}<256^2 d^2 n^2$.
Hence all entry numerators, denominators and comparison integers are polynomially bounded in $dn$, so each fits in $O(\log(dn))$ bits by the binary length bound of \Cref{sec:preliminaries}.

Form the threshold $128dn$ in a constant number of multiplications and double from one $p$ times until meeting or exceeding it.
Start with $s_1=n$ and step down by $s_{i+1}=s_i-1$ for $i=1,\ldots,n-1$ ($n-1$ subtractions).

For each $i\in[n-1]$, compute $q_i$ by binary search over $\{0,\ldots,2^p\}$ for the largest integer satisfying $s_i q^2\le 2^{2p}$ (calling a candidate $q$ \emph{passing} if $s_i q^2\le 2^{2p}$ and \emph{failing} otherwise), starting with the passing endpoint $0$ (since $0\le 2^{2p}$) and the failing endpoint $2^p$ (since $s_i\ge 2$ implies $s_i 2^{2p}>2^{2p}$).
While their gap exceeds one, test the midpoint and replace the endpoint with the same test outcome.
Initially the gap is $2^p$.
Suppose that after $j$ tests, $0\le j<p$, the endpoints are integers with gap $2^{p-j}$.
Since $p-j\ge1$, half the gap is the integer $2^{p-j-1}$.

Write $a<c$ for the endpoints and $h=(c-a)/2=2^{p-j-1}$ for this half-gap.
The midpoint is
\[
\frac{a+c}{2}=\frac{2a+(c-a)}2=a+\frac{c-a}2=a+h
\]
by collecting terms and dividing each summand by two.
It is an integer since $a$ and $h$ are integers.
Its distances to the endpoints are $(a+h)-a=h$ and $c-(a+h)=(c-a)-h=2h-h=h$, by cancellation and $c-a=2h$.
Thus either replacement leaves gap $2^{p-(j+1)}$, proving the claim by induction.
After $p$ tests the gap is $2^{p-p}=2^0=1$ by cancellation, so the failing endpoint is the next integer after the passing endpoint.
Since $s_i q^2$ increases strictly with $q\ge0$, all larger integers fail too.
Thus the lower endpoint is the last passing integer.

Compute each midpoint as $a+h$.
Initially $0\le a<c\le2^p$, and each replacement preserves these bounds since both distances to the midpoint equal $h>0$.
Since $a<c$ and $a\ge0$, subtracting $a$ gives $0<c-a\le c\le2^p$.
Halving this positive even gap gives $0<h\le c-a$ since $0<1/2\le1$.
Adding $a$ yields $0\le a<a+h\le a+(c-a)=c$.
Thus all operands of the subtraction, halving and addition lie between zero and $2^p$, including the divisor $2\le2^p$ since $p\ge1$.
Since $2^p<2^{p+1}$, the binary length bound in \Cref{sec:preliminaries} gives at most $p+1$ magnitude bits.
With a sign bit the bound is $(p+1)+1=p+2=O(\log(dn))$ bits since $p=O(\log(dn))$ and $\log(dn)\ge1$.

The searches use $(n-1)p$ tests, each with a fixed number of integer operations by the squared comparison.
The $n-1$ subtractions for the $s_i$ cost $O(n)$ operations and fit in $O(p+n)$ since $n\le p+n$.
The $p$ doublings and forming the numerators and summing the squares take $O(p+n)$ more operations.
The fractions above for $t_i$ and $\varepsilon\widehat Y_i$ take a fixed number of operations per $i$ once $X,2^p,Z_i,U_i$ are available.

We execute these steps in a single forward pass over $i=1,\ldots,n$.
Before the pass, compute $q_1$ by binary search (and initialize $s_1=n$, $Z_0=0$, and the running numerator of $T$ over denominator $2\cdot 2^{2p}$ to $2^{2p}$, so that it reaches $2\cdot 2^{2p}T$ after the pass).
In iteration $i$, update $Z_i=Z_{i-1}+2q_i$, compute $q_{i+1}$ by binary search when $i<n-1$ (setting $q_n=2^p$ at $i=n-1$), form $U_i=s_i q_i+s_{i+1}q_{i+1}$ for $i<n$ and $U_n=2^p$, form $t_i$ and $\varepsilon\widehat Y_i$, add $2dU_i^2$ to the running numerator of $T$ for $i<n$, write the $d$ axis rows for index $i$ before moving on, and reuse $q_{i+1}$ as the next iteration's $q_i$.

There are $dn+1$ rows of dimension $d$ to write.
Including one label per row gives $(dn+1)(d+1)\le(dn+1)^2$ fields since $n\ge1$ gives $d\le dn$.
For each $i$ in the pass above, keep $t_i$ and its label $\varepsilon\widehat Y_i$ on work tapes while writing the $d$ rows for this index.
For axis $j$, scan positions $1$ through $d$, copying $t_i$ at position $j$ and writing zero elsewhere, then copy the label.
The origin row uses only zeros and its label one.
The axis and coordinate indices are at most $d\le dn$, and $i\le n\le dn$ since $d\ge1$.
Write the origin last, so the $dn$ axis rows occupy positions one through $dn$ and the origin has index $dn+1$.

The indices never exceed $dn+1\le dn+dn=2dn$ since $dn\ge2$.
Taking logarithms gives $\log(dn+1)\le\log(2dn)=1+\log(dn)\le2\log(dn)$ by the product rule and $\log(dn)\ge1$.
For a positive index the binary length formula therefore gives at most $1+\log(dn+1)\le1+2\log(dn)$ magnitude bits.
Zero needs one bit, and even with a sign the bound is $2+2\log(dn)\le4\log(dn)$ since $\log(dn)\ge1$.
Each field needs only a constant number of counter comparisons, updates, copies and rewinds.
To increment a counter, use the index update in the proof of \Cref{thm:affordable}.
Change the trailing ones to zeros and the next zero to one, using a leading zero if necessary.
The carry stops at this first zero, so one pass and a rewind suffice.
Each takes a constant number of scans of $O(\log(dn))$ bits, so the cost per field is $O(\log(dn))$.
At $O(\log(dn))$ bits per field, writing these rows takes $O((dn+1)^2\log(dn))$ bit steps.

For the arithmetic operations counted above, all operands have $O(\log(dn))$ bits by the bounds above, so \Cref{thm:rational} gives polynomial bit time per operation.
The operation count is $O(np+n+p)=O(np)$ because $n,p\ge1$ implies $n,p\le np$.
Using $n\le dn$ and $p=O(\log(dn))$ gives $O(dn\log(dn))$ operations.
The induction for the row count in \Cref{sec:preliminaries} gives $dn<2^{dn}$ for the integer $dn\ge2$, so $\log(dn)<dn$ by monotonicity.
Thus the operation count and the polynomial cost per operation are both polynomial in $dn$.
Their product plus the writing cost $O((dn+1)^2\log(dn))$ is still polynomial in $dn$.

\emph{Comparing the actual and scalar losses.}
The origin cost is at most the total loss since every other row contributes a nonnegative square.
At a feasible point the total is at most the cutoff, so
\[
(\relu{b}-1)^2\le\gamma=\varepsilon^2T .
\]
Taking square roots preserves the inequality since both sides are nonnegative.
The left root is $|\relu{b}-1|$ since $\sqrt{x^2}=|x|$.
The right root is $\sqrt{\varepsilon^2T}=|\varepsilon|\sqrt T=\varepsilon\sqrt T$ since $T\ge0$ and $\varepsilon>0$.
Using $\sqrt T\le3X$ and multiplying by $\varepsilon>0$ now gives
\[
|\relu{b}-1|\le\varepsilon\sqrt T\le3\varepsilon X
=\frac3{10^6X^3}<1 ,
\]
since $X\ge1$.
If $b\le0$ the left side would equal one.
Thus $b>0$ and $|b-1|\le3\varepsilon X$.

For $j\in[d]$ define $v_j=(-w_j/b-1)/\varepsilon$.
Both divisors are positive.
Multiplying by $\varepsilon$ and adding one gives $1+\varepsilon v_j=-w_j/b$.
Next multiply by $-b$ to obtain $-b(1+\varepsilon v_j)=(-b)(-w_j/b)=w_j$ by cancellation since $b>0$.
Since $t_i(1+x_i\varepsilon)=1$, the preactivation at $t_i e_j$ is
\[
\begin{aligned}
w_jt_i+b
&=-bt_i(1+\varepsilon v_j)+bt_i(1+x_i\varepsilon)\\
&=bt_i\left(1+x_i\varepsilon-(1+\varepsilon v_j)\right)
=\varepsilon bt_i(x_i-v_j).
\end{aligned}
\]
In the last equality the ones cancel and $x_i\varepsilon-\varepsilon v_j=\varepsilon(x_i-v_j)$ by distributivity.
The multiplier $\varepsilon bt_i$ is positive, so taking the maximum with zero gives prediction $\varepsilon bt_i(x_i-v_j)_+$.
Indeed, if $x_i-v_j\le0$ both positive parts vanish, and if $x_i-v_j>0$ the positive multiplier preserves the sign and both maxima keep their arguments.
For $i\in[n]$ and $j\in[d]$ put
\[
r_{ij}=bt_i(x_i-v_j)_+-\widehat Y_i,\qquad
r_{0,ij}=(x_i-v_j)_+-\widehat Y_i .
\]
Subtracting the label and factoring out $\varepsilon$ gives the actual residual
\[
\varepsilon bt_i(x_i-v_j)_+-\varepsilon\widehat Y_i
=\varepsilon\left(bt_i(x_i-v_j)_+-\widehat Y_i\right)=\varepsilon r_{ij}.
\]
Squaring the product and factoring the common square out of the sum gives
\[
\sum_{j,i}(\varepsilon r_{ij})^2=\sum_{j,i}\varepsilon^2r_{ij}^2
=\varepsilon^2\sum_{j,i}r_{ij}^2 .
\]
Dropping the nonnegative origin cost yields
$\varepsilon^2\sum_{j,i}r_{ij}^2\le\gamma=\varepsilon^2T$.
Dividing by $\varepsilon^2>0$ gives $\sum_{j,i}r_{ij}^2\le T$.
Each square is at most this sum since the other squares are nonnegative.
Taking square roots gives $|r_{ij}|\le\sqrt T\le3X$.

The next comparison needs only $b>0$, $|b-1|\le3\varepsilon X$ and $|r_{ij}|\le3X$ for all axis rows.
Fix one such row and abbreviate its scaled residuals by $r,r_0$.
Substituting $t_i=1/(1+x_i\varepsilon)$ and writing one over the same denominator gives
$bt_i-1=b/(1+x_i\varepsilon)-1=(b-1-x_i\varepsilon)/(1+x_i\varepsilon)$.
Since $0<x_i\le 2n\le X$, the triangle inequality and $1+x_i\varepsilon\ge1$ give
\[
\begin{aligned}
|bt_i-1|&=\frac{|b-1-x_i\varepsilon|}{1+x_i\varepsilon}
\le |b-1-x_i\varepsilon|\le |b-1|+x_i\varepsilon\\
&\le3\varepsilon X+2n\varepsilon\le4\varepsilon X
=\frac4{10^6X^3}<\frac12 .
\end{aligned}
\]
Here $\varepsilon X=1/(10^6 X^3)$, and $2\cdot4=8<10^6\le10^6X^3$ by $X\ge1$ gives the last inequality.
Thus $bt_i-1\ge-|bt_i-1|>-1/2$, and adding one gives $bt_i>1-1/2=1/2$.
Since $2n\le X$, we have $\widehat Y_i<2n\le X\le 3X$.
Since $r\le |r|$ and $bt_i>1/2$, adding $\widehat Y_i$ and dividing by $bt_i>0$ gives
\[
\frac{r+\widehat Y_i}{bt_i}\le\frac{|r|+\widehat Y_i}{bt_i}.
\]
Taking reciprocals in $bt_i>1/2>0$ reverses the strict inequality, giving $1/(bt_i)<1/(1/2)=2$.
The new numerator is positive since $\widehat Y_i>0$, so multiplying $1/(bt_i)<2$ by it gives an upper bound.
In the definition of $r$, adding $\widehat Y_i$ gives $r+\widehat Y_i=bt_i(x_i-v_j)_+$.
Dividing by $bt_i>0$ and using the estimates above gives
\[
(x_i-v_j)_+=\frac{r+\widehat Y_i}{bt_i}
\le2(|r|+\widehat Y_i)\le2(3X+3X)=12X .
\]

Subtracting the two scaled residuals cancels $\widehat Y_i$, leaving
\[
r-r_0=(bt_i-1)(x_i-v_j)_+ .
\]
Since $(x_i-v_j)_+\ge0$, we have
\[
|r-r_0|=|bt_i-1|(x_i-v_j)_+
\le4\varepsilon X\cdot12X
=48\varepsilon X^2<X .
\]
Here $4\cdot12=48$ and $48\varepsilon X^2=48/(10^6 X^2)<1\le X$.
Write $r_0=r+(r_0-r)$, so $|r_0|\le|r|+|r-r_0|$ and hence $|r|+|r_0|\le2|r|+|r-r_0|\le6X+X=7X$.

For each $j$, the definition of the scalar loss gives $\sum_i r_{0,ij}^2=\widehat\phi(v_j)$.
The origin is separate.
There are $dn\le 2dn^2=X$ axis rows and on each one
$|r^2-r_0^2|=|r-r_0||r+r_0|\le|r-r_0|(|r|+|r_0|)$.
The triangle inequality for the sum of the square differences and then the individual error bounds give
\[
\begin{aligned}
\left|\sum_{j,i}r_{ij}^2-\sum_j\widehat\phi(v_j)\right|
&=\left|\sum_{j,i}(r_{ij}^2-r_{0,ij}^2)\right|\\
&\le\sum_{j,i}|r_{ij}^2-r_{0,ij}^2|\\
&\le X\cdot48\varepsilon X^2\cdot7X
=336\varepsilon X^4=\frac{336}{10^6}<\frac1{64}.
\end{aligned}
\]
Here $48\cdot7=336$ and $336\cdot64=21504<10^6$.
Writing the absolute bound as two inequalities and adding $\sum_j\widehat\phi(v_j)$ gives
\[
\sum_j\widehat\phi(v_j)-1/64<\sum_{j,i}r_{ij}^2<\sum_j\widehat\phi(v_j)+1/64 .
\]

\emph{One feasible part per tuple.}
For each tuple $(i_1,\ldots,i_d)\in[n]^d$ choose $b=1$ and $w_j=-(1+\varepsilon\widehat\mu_{i_j})$.
Then $v_j=(-w_j/b-1)/\varepsilon=\widehat\mu_{i_j}\in(x_{i_j-1},x_{i_j})$, so $0<v_j<x_n\le 2n$.
Since $x_i>0$ and $\varepsilon>0$ give $1+x_i\varepsilon>1$, we have $0<t_i=1/(1+x_i\varepsilon)<1$; moreover $v_j>0$ gives $x_i-v_j<x_i\le x_n$, so $0\le(x_i-v_j)_+\le x_n$, and multiplying with $b=1$ and $0<t_i<1$ yields $0\le bt_i(x_i-v_j)_+\le x_n\le 2n\le 3X$.
Since $0<\widehat Y_i<2n\le 3X$, both terms lie in $[0,3X]$ and hence $|r_{ij}|\le 3X$.
Also $b>0$ and $|b-1|=0$, so the comparison applies without assuming feasibility.

The origin costs $(1-1)^2=0$.
Each chosen center gives $\widehat\phi(\widehat\mu_{i_j})<\widehat C+\frac1{64d}$, so summing over $j\in[d]$ gives $\sum_j\widehat\phi(v_j)<d\widehat C+1/64$.
Substitution in the upper comparison gives $\sum_{j,i}r_{ij}^2<d\widehat C+1/32$.
Multiplication by $\varepsilon^2>0$ yields
\[
\varepsilon^2\sum_{j,i}r_{ij}^2
<\varepsilon^2\left(d\widehat C+\frac1{32}\right)
<\varepsilon^2\left(d\widehat C+\frac12\right)
=\varepsilon^2 T=\gamma .
\]
Every tuple therefore has a feasible witness.

Conversely, suppose a feasible point has a coordinate $v_j$ equal to a knot $x_i$ ($0\le i\le n$) or outside $(0,x_n)$.
The endpoint and exterior estimates give $\widehat\phi(v_j)\ge\widehat C+1$.
By the scalar bound $\widehat\phi\ge\widehat C$ on the whole line, each of the other $d-1$ coordinates contributes at least $\widehat C$, so $\sum_j\widehat\phi(v_j)\ge d\widehat C+1$.
The comparison therefore gives
\[
\sum_{j,i}r_{ij}^2>d\widehat C+1-\frac1{64}
=d\widehat C+\frac{63}{64}>d\widehat C+\frac12=T ,
\]
contradicting $\sum_{j,i}r_{ij}^2\le T$.

Thus $0<v_j<x_n$ and $v_j$ is not a knot $x_i$.
Let $i_j\in[n]$ be the least index with $x_{i_j}>v_j$.
Minimality gives $x_{i_j-1}\le v_j$, with equality excluded, so $v_j\in(x_{i_j-1},x_{i_j})$.
Because the intervals $(x_{i-1},x_i)$ are pairwise disjoint, this index $i_j$ is unique.

For $b>0$, the formula $w_j=-b(1+\varepsilon v_j)=-b-\varepsilon b v_j$ gives $\varepsilon b v_j=-w_j-b$ by rearrangement.
Multiply the interval inequalities by $\varepsilon b>0$ and substitute to get
\[
\varepsilon b x_{i_j-1}<-w_j-b<\varepsilon b x_{i_j} .
\]
Adding $b$ throughout and factoring $b$ at the endpoints gives
$b(1+\varepsilon x_{i_j-1})<-w_j<b(1+\varepsilon x_{i_j})$.
Negating reverses the inequalities, giving
\[
-b(1+\varepsilon x_{i_j})<w_j<-b(1+\varepsilon x_{i_j-1}),\qquad j\in[d].
\]
All these operations are reversible.
Indeed, negate the weight bounds to recover the bounds on $-w_j$ in reverse order.
Subtracting $b$ gives the displayed bounds on $-w_j-b=\varepsilon b v_j$.
Dividing throughout by $\varepsilon b>0$ recovers $x_{i_j-1}<v_j<x_{i_j}$.
We call the set defined by these inequalities and $b>0$ the region of the tuple.

To see convexity, write each of these conditions as $f>0$ for a linear form $f$ by moving terms to one side.
Besides $b>0$, the two conditions for each $j\in[d]$ become
\[
w_j+b(1+\varepsilon x_{i_j})>0,\qquad -w_j-b(1+\varepsilon x_{i_j-1})>0,
\]
by subtracting the smaller side from the larger in each inequality.
For two parameter vectors $\beta,\beta'$ in the region and $0\le t\le1$, the affine identity at the start of this subsection gives
\[
f((1-t)\beta+t\beta')=(1-t)f(\beta)+tf(\beta')>0
\]
since $f(\beta)$ and $f(\beta')$ are positive and the weights are nonnegative with sum one.
Indeed at least one weight is positive, since two zero weights would sum to zero.
Thus at least one summand is positive and the other is nonnegative.
Thus the segment lies in the region.

Each form $f$ is continuous as a sum of constant multiples of coordinates, as in \Cref{sec:preliminaries}.
At a point $\beta$ in the region use the tolerance $f(\beta)>0$.
On the resulting ball, $|f(y)-f(\beta)|<f(\beta)$ gives $f(y)-f(\beta)>-f(\beta)$.
Adding $f(\beta)$ gives $f(y)>f(\beta)-f(\beta)=0$.
Take the smallest of the finitely many positive radii.
Any distance below it is below every radius, so every form is positive throughout the smaller ball.
Thus the region is open.
Every feasible point determines exactly one interval in each coordinate, hence exactly one tuple.
The reversible inequalities therefore place it in exactly one region.
Intersecting the open regions with the feasible set gives a disjoint cover by relatively open parts.
The complement of each part in the feasible set is the union of the other relatively open parts.
By \Cref{thm:compact-facts} it is relatively open, so the part is relatively closed.

In a region the origin row is active since $b>0$.
The axis preactivation $\varepsilon bt_i(x_i-v_j)$ has the sign of $x_i-v_j$.
For $i\ge i_j$ we have $x_i\ge x_{i_j}>v_j$, whereas for $i<i_j$ we have $x_i\le x_{i_j-1}<v_j$.
Taking $i=n$ gives $x_n\ge x_{i_j}>v_j$ for every $j\in[d]$ since $i_j\in[n]$.
Thus all $d$ rows $t_n e_j$ are active.

Let $A_*$ have the augmented origin row $(0^\top,1)$ and the $d$ augmented rows $(t_n e_j^\top,1)$.
Suppose $A_*(c^\top,c_0)^\top=0$ for $c\in\R^d$ and $c_0\in\R$.
The origin row gives $0=0^\top c+1\cdot c_0=0+c_0=c_0$ since every entry of the origin is zero.
Since $e_j$ selects coordinate $j$, row $j$ of the axis list gives $0=t_n e_j^\top c+c_0=t_n c_j+0=t_n c_j$.
Dividing by $t_n>0$ gives $c_j=0$ for every $j\in[d]$.
Thus the kernel contains only zero.
Any relation among the full augmented columns restricts to a relation with the same coefficients on these rows.
The column of coefficients therefore lies in the kernel of $A_*$ and must vanish.
The $d+1$ full columns are independent and span the column space, so they form a basis and the augmented rank is $d+1$.

Suppose two parameter columns $\beta,\beta'$ in the same region give equal residuals on all these active rows.
On a row with input $x$ and label $y$, both predictions equal their preactivations.
Subtracting cancels $y$ and gives
\[
0=((x^\top,1)\beta-y)-((x^\top,1)\beta'-y)=(x^\top,1)(\beta-\beta').
\]
Thus $A_*(\beta-\beta')=0$, so the kernel calculation gives $\beta-\beta'=0$ and $\beta=\beta'$.
Thus two distinct vectors have different residuals $u,u'$ on at least one active row.

The segment stays in the region by convexity, so each active row still predicts its preactivation.
For the differing row with input $x$ and label $y$, put $f(z)=(x^\top,1)z-y$ for parameter columns $z$.
The affine identity at the start of this subsection and the endpoint values $f(\beta)=u$, $f(\beta')=u'$ give
\[
f((1-t)\beta+t\beta')=(1-t)f(\beta)+tf(\beta')=(1-t)u+tu'\qquad(0\le t\le1).
\]

At any interior fraction $0<t<1$, the identity $(1-t)u^2+t(u')^2-((1-t)u+tu')^2=t(1-t)(u-u')^2$ (from the proof of \Cref{lem:component-upper}) saves $t(1-t)(u-u')^2>0$ on that row.
Both $t$ and $1-t$ are positive, and $u\ne u'$ gives $(u-u')^2>0$, so all three factors are positive.
All other active squares satisfy the weak inequality.
For $i<i_j$ the negative preactivation gives prediction zero throughout the region, so the residual $0-\varepsilon\widehat Y_i$ and its square are constant.

Now let $i$ range over all rows, including the origin, and write $g_i$ for the weighted average of the two endpoint losses on row $i$ minus the loss there at the intermediate point.
The active rows have $g_i\ge0$ and the constant rows have $g_i=0$.
For a constant row of loss $c$, distribution and cancellation give $g_i=(1-t)c+tc-c=c-tc+tc-c=0$.
Distributing the finite sum over the three losses in each $g_i$ gives
\[
\sum_i g_i=(1-t)\mathcal L(\beta)+t\mathcal L(\beta')-\mathcal L((1-t)\beta+t\beta')
\]
by the definition of the total loss.
Thus $\sum_i g_i\ge t(1-t)(u-u')^2>0$ by keeping only the differing row.
Adding the intermediate loss to both sides of $0<\sum_i g_i$ gives
\[
\mathcal L((1-t)\beta+t\beta')<(1-t)\mathcal L(\beta)+t\mathcal L(\beta') ,
\]
which is strict convexity on the region.

Now suppose both endpoints are feasible.
For $t=0,1$ the combination gives $\beta,\beta'$ respectively, and if $\beta'=\beta$ it gives $(1-t+t)\beta=\beta$.
Otherwise $0<t<1$ and the endpoints are distinct, so the strict inequality applies.
Since both weights are nonnegative, the endpoint average is at most $(1-t)\gamma+t\gamma=\gamma$ by collecting terms.
Thus the whole segment stays feasible.
Each feasible part is therefore convex and hence connected by \Cref{sec:preliminaries}.

If a connected subset met a part and its complement, intersecting it with the two sets would give a disjoint cover by two nonempty sets.
Both intersections are relatively open in the subset, since a ball witnessing relative openness in the feasible set still works upon restriction.
This contradicts connectedness.
A connected subset properly containing the part would meet both sets, since the part is nonempty and the larger set contains a point outside it.
Thus each part is maximal connected in the feasible set.
There are $n$ choices in each of $d$ positions and every tuple has a witness, giving exactly $n^d$ components.

\emph{Compactness and strict local minima.}
The loss is continuous by \Cref{sec:preliminaries}, since it is obtained from coordinate functions and constants by sums, products and the ReLU.
At a point of loss $L>\gamma$, continuity with tolerance $(L-\gamma)/2>0$ gives a ball on which each loss $L'$ satisfies $|L'-L|<(L-\gamma)/2$.
The lower inequality $L'-L>-(L-\gamma)/2$ gives $L'>L-(L-\gamma)/2=(L+\gamma)/2>\gamma$ after adding $L$ and collecting terms.
Indeed, subtracting the cutoff gives $(L+\gamma)/2-\gamma=(L-\gamma)/2>0$ since $L>\gamma$.
Thus the complement is open and the feasible set is closed.

At every feasible point the origin bound gives $b>0$ and $b-1\le |b-1|\le3\varepsilon X<1$.
Adding one gives $0<b\le1+3\varepsilon X<2$.
Since $0<v_j<x_n\le 2n$ and $\varepsilon>0$, multiplication and addition give $1<1+\varepsilon v_j<1+2n\varepsilon$.
Thus $w_j=-b(1+\varepsilon v_j)<0$ since $b>0$.
Negating this weight and using $b<2$ in the product of positive factors gives
$|w_j|=b(1+\varepsilon v_j)<2(1+2n\varepsilon)$.
Also $|b|=b<2<2(1+2n\varepsilon)$ since $2n\varepsilon>0$.
Thus the same bound holds for all $d+1$ parameter magnitudes.
Adding their squared bounds gives
\[
\|w\|_2^2+b^2<(d+1)\left(2(1+2n\varepsilon)\right)^2.
\]
By the sum of coordinate squares, $\|(w,b)\|_2^2=\|w\|_2^2+b^2$.
Taking increasing square roots of the nonnegative quantities gives
\[
\|(w,b)\|_2<\sqrt{d+1}\sqrt{(2(1+2n\varepsilon))^2}=2\sqrt{d+1}(1+2n\varepsilon),
\]
using the product rule and $1+2n\varepsilon>0$.
Thus the feasible set lies in the ball about zero of this radius.
It is closed and bounded, hence compact.

Write $E$ for the feasible set and $A$ for one part.
Since $A$ is relatively closed in $E$, we have $E\setminus A=E\cap U$ for some open $U$ in parameter space.
Since $A\subseteq E$, a point outside $A$ lies outside $E$ or in $E\setminus A$.
Thus
\[
\R^{d+1}\setminus A
=(\R^{d+1}\setminus E)\cup(E\cap U)
=(\R^{d+1}\setminus E)\cup U .
\]
The last equality holds because every point of $U$ outside $E$ is already in the first set.
Since $E$ is closed, its complement is open, and $U$ is open as well.
Their union is open by \Cref{thm:compact-facts} applied in $\R^{d+1}$.
Thus $A$ is closed and lies in the same ball, so it too is compact.
It is nonempty by the tuple witness.
By \Cref{thm:compact-facts} the continuous loss attains a minimum on $A$.
If two distinct points attained the minimum $M$, their midpoint would lie in $A$ by convexity.
Strict convexity at $t=1/2$ would give loss below $M/2+M/2=M$, contradicting minimality.
Thus the minimizer is unique.

The minimizer lies in the open region of its tuple, so some ball around it stays in the region.
Every other feasible point of that ball belongs to $A$ and has higher loss by uniqueness.
The minimum on $A$ is at most the loss of its tuple witness, which is at most $\gamma$ by feasibility.
Every infeasible point of the ball has loss above $\gamma$, hence above the minimum.
This proves strict local minimality in the full parameter space.

\emph{Dependence on the budget.}
For $k\le K$ the convex cover of \Cref{lem:component-upper} bounds the number of components by
$(588(k+1))^d$.
Adding one to $0\le k\le K$ gives $1\le k+1\le K+1=1+K$.
Raising these positive bases to the positive integer power $d$ preserves order, giving $(k+1)^d\le(1+K)^d$.
The product rule and multiplication by $588^d>0$ therefore give
$(588(k+1))^d=588^d(k+1)^d\le588^d(1+K)^d$.

For $K\ge2d+1$, subtract one to get $K-1\ge2d$ and divide by $d>0$ to get $x=(K-1)/d\ge2$.
Set $n=\lfloor x\rfloor$, which is at least two since two is an integer at most $x$.
The affordable count is at most the number of rows and $n\le x$, so
$k\le dn+1\le dx+1=K-1+1=K$.
By definition $x<n+1$, so $n>x-1$.
Dividing $x\ge2$ by two gives $x/2\ge1$.
Since $x/2\ge1$, we have $x-1\ge x-x/2=x/2$.
Substituting for $x$ gives
\[
n\ge x/2=\frac{K-1}{2d}\ge\frac{K+1}{4d},
\]
where the last difference is $(2(K-1)-(K+1))/(4d)=(K-3)/(4d)\ge0$ since $K\ge2d+1\ge3$.
Raising to the positive integer power $d$ gives at least $((K+1)/(4d))^d$ components.
The quotient rule gives $((K+1)/(4d))^d=(K+1)^d/(4d)^d=(4d)^{-d}(1+K)^d$ since $4d>0$.

For $0\le K\le2d$, adding one gives $K+1\le2d+1$.
Since $d\ge1$ gives $1\le2d$, we have $2d+1\le2d+2d=4d$.
Dividing by $4d>0$ and raising to the positive power $d$ gives $((K+1)/(4d))^d\le1^d=1$.
Use a single example at the origin with label one and cutoff zero.
There is no nonpositive charge and the one miss costs $1>0$, so $k=0$.
Feasibility gives $0\le(\relu{b}-1)^2\le0$ by nonnegativity and the cutoff.
Only zero squares to zero, so $\relu{b}-1=0$, or $\relu{b}=1$.
A nonpositive $b$ would give output zero, so $b>0$ and hence $b=\relu{b}=1$.
Conversely $b=1$ gives $\relu{1}=1$ for every weight vector since the input is zero.
The hyperplane contains $(w,b)=(0,1)$.
For any two points $(w,1),(w',1)$ on it and $0\le t\le1$, the point at parameter $t$ on their segment has weight $(1-t)w+tw'$ and bias $(1-t)\cdot1+t\cdot1=1-t+t=1$.
Every such weight is allowed, so the hyperplane is convex.
It is therefore connected by the same convexity criterion used for the projections above, giving one component.

The one-row example has $k=0\le K$ for every $K\ge0$, so one is always a possible count.
By the cover bound all possible counts are integers from $0$ to $588^d(1+K)^d$.
The largest count in this finite list that occurs is the maximum.
The lower bound $(4d)^{-d}(1+K)^d$ and upper bound $588^d(1+K)^d$ give the claimed order for fixed $d$.
\end{proof}

Because every convex subset of the feasible parameter set is connected, the component lower bound of \Cref{prop:relu-loss-components} immediately lower-bounds any convex cover.

\begin{corollary}[Lower bound for convex covers]
\leavevmode\phantomsection\label{cor:convex-cover-lower}%
Any representation of the feasible parameter set of a single biased ReLU as a union of convex subsets (including projections of higher-dimensional convex sets) requires at least one set per connected component; in particular, for fixed $d\ge1$ and integers $K\ge0$, the worst-case minimum cover size over rational samples with $B\ge0$ and $k\le K$ is $\Theta_d((1+K)^d)$.
\end{corollary}

\begin{proof}
Each nonempty convex subset in the cover is connected by \Cref{thm:compact-facts}.
For each connected component choose a point in it and a set of the cover containing that point.
As in the projection argument of \Cref{lem:component-upper}, the whole chosen set lies in that component by connectedness.
Since distinct components are disjoint, they require different sets.
This includes projections of higher-dimensional convex sets because projection preserves line segments and hence convexity.
Combining this lower bound with \Cref{lem:component-upper} and \Cref{prop:relu-loss-components} gives $\Theta_d((1+K)^d)$.
\end{proof}

The component count alone gives no running-time lower bound for deciding nonemptiness, since a decision algorithm need not produce such a cover.

\subsection{Parameterized Complexity in the Budget}
\label{subsec:weighted}

To obtain a running-time lower bound for single-ReLU decision (addressing whether the $(C(d+1))^k\tau^{O(1)}$ bound of \Cref{thm:affordable} can be made fixed-parameter tractable in the budget when $d$ varies), we now restrict to binary labels, let the dimension $d$ vary, and take the parameter $k$ to be the nonnegative integer cutoff itself.
With binary labels, the nonpositive rows all have label zero, so their baseline is zero and $B=k$.
Each positive label is one, so missing $t$ positive rows costs $t\cdot1^2=t$.
Among $q$ positive rows we can take any integer $t$ from zero to $q$ by choosing the first $t$ rows, and affordability requires exactly $t\le k$.
The integer $\min\{k,q\}$ satisfies both bounds, while any larger integer exceeds at least one of $k,q$.
Thus the largest affordable $t$ in \Cref{sec:preliminaries} is $\min\{k,q\}$.

A Boolean circuit is a directed acyclic graph of input bits and gates with one designated output.
For input bits $a,b$, AND gives $a\land b=\min\{a,b\}$, OR gives $a\lor b=\max\{a,b\}$ and NOT gives $1-a$.
More generally, for a nonempty input list take its minimum or maximum, respectively.
A wire carries an input or gate value to any gates that read it.
Its depth is the largest number of gates on a path from an input to that wire, zero at an input.

Weighted circuit satisfiability takes a Boolean circuit $C:\{0,1\}^L\to\{0,1\}$ and an integer $k\ge0$ and asks whether there is an assignment $x\in\{0,1\}^L$ of weight $\sum_{i=1}^L x_i=k$ with $C(x)=1$.
A parameterized reduction from a parameterized decision problem $(L_1,\kappa_1)$ to $(L_2,\kappa_2)$ is a computable map $(x,k)\mapsto(x',k')$ running in time at most $f(k)(|x|+1)^{c_0}$ (for a fixed constant $c_0\ge0$ and computable $f$) such that $k'\le g(k)$ for a computable function $g$ and $x\in L_1\Leftrightarrow x'\in L_2$ for every instance $(x,k)$ (with $k=\kappa_1(x)$ and $k'=\kappa_2(x')$).
A problem belongs to $\mathsf{W[P]}$ if and only if it has a parameterized reduction to weighted circuit satisfiability~\cite[author version, pp.~7--8]{AbrahamsonDF95}.
A problem is hard for this class if every problem in it reduces to that problem, and complete if it is also in the class.

\begin{theorem}[Parameterized reductions]
\leavevmode\phantomsection\label{thm:weighted-monotone}%
The composition of two parameterized reductions is a parameterized reduction~\cite[p.~41]{ChenM08}.
Weighted circuit satisfiability remains $\mathsf{W[P]}$-complete for monotone circuits, which use only AND and OR gates~\cite[author version, Corollary~3.6]{AbrahamsonDF95}.
\end{theorem}

For membership we will reduce training to weighted circuit satisfiability.
For hardness it suffices to reduce the monotone problem to training.
Indeed, by \Cref{thm:weighted-monotone} every problem in the class reduces to the monotone problem and the two reductions compose.
To build the circuit for the membership reduction from our deterministic polynomial-time miss-set test, we use the following standard simulation of Turing machines by Boolean circuits.

\begin{theorem}[Uniform circuits]
\leavevmode\phantomsection\label{thm:uniform}%
Fix a language $A\subseteq\{0,1\}^*$ decidable in deterministic polynomial bit time.
On input $1^L$ (a string of $L\ge1$ ones), one can construct in deterministic time $\operatorname{poly}(L)$ a Boolean circuit $C_L\colon\{0,1\}^L\to\{0,1\}$ of size $\operatorname{poly}(L)$ such that $C_L(x)=1$ if and only if $x\in A$ for all $x\in\{0,1\}^L$.
Each circuit $C_L$ has $L$ input bits and one output and uses binary AND and OR gates and unary NOT gates~\cite[Definitions~6.1 and~6.12, Theorem~6.13]{AroraB09}.
\end{theorem}
We use a circuit to test a proposed set of misses and, in the other direction, a training sample to encode a monotone circuit with a unit loss gap.
\begin{theorem}[Parameterized complexity in the budget, formal statement of \Cref{ithm:circuit}]
\leavevmode\phantomsection\label{thm:relu-budget-circuit}%
Given a single freely trainable biased ReLU with varying input dimension $d\ge1$, a rational sample with binary labels, and a nonnegative integer cutoff \(k\), the decision whether its summed squared loss is at most \(k\) takes deterministic bit time \((m+1)^k\tau^{O(1)}\) with an absolute bit exponent.
With parameter \(k\) this decision problem is \(\mathsf{W[P]}\)-complete.
Hardness holds on distinct binary inputs with at most three ones in each row and equally many positive and zero labels.
The reduction gives loss at most the output cutoff \(k\) on yes-instances and loss at least \(k+1\) for every parameter vector on no-instances.
\end{theorem}

\begin{proof}
We first test a proposed set of missed positive examples.
Enumerating the sets gives the time bound, and letting circuit inputs choose the set gives membership in $\mathsf{W[P]}$.
For hardness we reverse the direction and encode a circuit by training examples.
The main difficulty there is to recover a Boolean assignment even from a fit with nonzero loss.

\emph{Testing a choice of misses.}
Write $t(x)=b+w^\top x$ for the preactivation and let $m_+$ be the number of positive examples.
With $w=0$ and $b=0$ every product in the dot product vanishes, so $t(x)=0+0=0$ and $\relu{t(x)}=\max\{0,0\}=0$.
The loss is $m_+(0-1)^2+(m-m_+)(0-0)^2=m_+$, so accept if $k\ge m_+$.
Assume henceforth that $0\le k<m_+\le m$.

For the choice of exceptions we use the empty-prefix case of the search in Dey, Wang, and Xie~\cite[preprint, Section~5.4, p.~20]{DeyWX20}.
Their search permits an initial segment of the sorted positive labels and additional exceptions.
Here every positive label is one, so any order is sorted.
In their notation $i_1=0$ gives an empty segment and $j=p+1$ allows $p$ exceptions.
For $0\le p\le k$, adding one gives $1\le j\le k+1$.
For any subset $S$ of at most $k$ positive examples take $p=|S|$, so $j=|S|+1\le k+1$.
Thus the search parameter $k+1$ covers every such $S$.

First clear all input-coordinate, label, and cutoff denominators upfront in deterministic polynomial bit time by \Cref{lem:clear-denominators}, obtaining the equivalent scaled integer instance with $|\tilde x_{ij}|,|\tilde y_i|<2^{2\tau}$ and $|\tilde\gamma|<2^{3\tau}$ (where $\tilde y_i\in\{0,D\}$ and $\tilde\gamma=D^2 k$).
For each candidate subset $S$ of at most $k$ positive examples, run the convex quadratic test of \Cref{lem:sign-pattern-qp} on the scaled integer instance in deterministic polynomial bit time in $\tau$ (with an absolute exponent).
Any feasible ReLU has at most $k$ zero predictions on positive examples, since each costs one and all costs are nonnegative; after mapping by \Cref{lem:clear-denominators}, taking $S$ to be their indices makes the test pass by item~1 of \Cref{lem:sign-pattern-qp}.
Conversely, if the test passes for some $S$, item~1 of \Cref{lem:sign-pattern-qp} (and \Cref{lem:clear-denominators}) yields a feasible ReLU.

\emph{Enumerating the choices.}
Use all strings of length $k$ over $0,1,\ldots,m$.
For each string let $S$ consist of the positive-label row indices occurring in it.
Ignore zeros, repeated occurrences and indices of zero-label rows.
Each position contributes at most one new index, so $|S|\le k$.
Conversely, listing the elements of any eligible $S$ in increasing order and appending $k-|S|$ zeros gives a string of length $|S|+k-|S|=k$ that selects exactly $S$.
It suffices that some test passes, so testing a set more than once cannot change the answer.
The $k$ positions have $m+1$ choices each, giving $(m+1)^k$ strings.
For $k=0$ the only string is empty and selects the empty set.

Starting with all digits zero, advance by resetting trailing digits equal to $m$ to zero and increasing the first smaller digit from the right by one.
This gives the next string in lexicographic order since the suffix was maximal and becomes minimal after the rightmost possible increase.
If there is no smaller digit, the string was last, including when $k=0$.
A carry therefore visits at most $k$ digits, each of at most $\tau$ bits since its value is at most $m<2^m\le2^\tau$.
Scan the rows in order, counting from one.
For each positive label set the selection bit to one if any of the $k$ digits equals the counter, and to zero otherwise.
This takes at most $m$ increments and $mk$ comparisons, each on at most $\tau$ bits since the counter also stays at most $m$.

For a positive row compare each digit with the counter during one scan, then rewind the digit list once.
If $k=0$ there are no digits to compare and the selection bit is zero.
For $k\ge1$ each of the $k$ comparisons takes $O(\tau)$ bit steps, including rewinding the counter, and the list rewind crosses at most $k\tau$ digit bits.
Thus for $k\ge1$ one row takes $O(k\tau)$ bit steps for the comparisons and rewind, and at most $m$ rows take $O(mk\tau)$.
For $k<m\le\tau$ we have $mk\tau\le\tau\cdot\tau\cdot\tau=\tau^3$.
The carry and the counter increments together cost $O(k\tau+m\tau)$ since each digit update or increment takes one pass and a rewind.
Here $k\tau+m\tau\le\tau^2+\tau^2=2\tau^2$ by the same bounds.
Thus both the comparisons and the updates take polynomial bit time.
With the polynomial test per string, the total cost is at most $(m+1)^k\tau^{O(1)}$ bit operations.
This includes the initial budget check since $(m+1)^k\ge1$.

\emph{Letting circuit inputs choose the misses.}
For membership in $\mathsf{W[P]}$, first handle $k\ge m_+$ by a circuit whose single input is its output, with required weight one.
Its unique weight-one assignment makes the output true, as required by the zero predictor.

Otherwise give the circuit one bit per positive example and $k$ padding bits.
The bits set to one among the first $m_+$ select the set $S$.
The circuit ignores the padding and runs the test for $S$.
In any assignment of weight $k$, the number of selected examples is at most $k$ since the padding contributes a nonnegative number of ones.
Conversely, if $|S|\le k$, set exactly its selection bits to one among the first $m_+$ bits.
Since $0\le k-|S|\le k$, we can set the first $k-|S|$ padding bits to one and the rest to zero.
The total weight is then $|S|+(k-|S|)=k$.
This also works with no padding when $k=0$.
Thus a weight-$k$ assignment accepts exactly when its selection passes, and every passing selection of size at most $k$ occurs.

To construct this circuit in polynomial time via \Cref{thm:uniform}, we first define a single deterministic polynomial-time language on binary strings of length $L\ge1$ encoding an instance together with one selection bit per positive row (accepting valid encodings with at most $k$ selected rows that pass the miss test, and rejecting malformed strings); we will then hard-wire our fixed instance bits into the resulting circuit.
For example, prefix the $\tau$ instance bits by $\tau$ ones and a zero, then append the $m_+$ selection bits.
Counting the initial ones gives $\tau$, so the last instance bit is at position $\tau+1+\tau=2\tau+1$, including the separating zero.
First obtain the binary encoding of $L$ by scanning the input string once and incrementing a binary counter from $0$ (each counter value is at most $L<2^L$, hence fits in $L$ bits by items~1 and~3 of \Cref{lem:binary-bounds}, taking $O(L^2)$ bit steps across $L$ increments).
Next parse the prefix up to the first zero and check the indicated length before reading the instance, rejecting malformed strings.
Each row needs at least one label bit and the first row needs at least one bit for each of its $d$ coordinates.
Thus $m$ and $d$ cannot exceed the string length $L$ on valid data.
Compare the binary encodings of $m$ and $d$ with $L$ and reject larger values before looping over rows or coordinates.
For string length $L$ the surviving dimensions satisfy $m,d\le L$, so the rows require $md+m\le L^2+L$ fields.
Indeed $md\le Ld\le L^2$ by nonnegativity, and we add $m\le L$.

Use the fixed field delimiters of \Cref{sec:preliminaries} to find each field within the $\tau$ instance bits.
For an alphabet of $q\ge2$ symbols, including digits, signs and separators, use distinct binary codes of length $b_q=\lceil\log q\rceil$ as in the preliminaries.
Reading $b_q$ bits at a time identifies a unique symbol or rejects an unused code or incomplete block.
The cost per symbol is constant since $q$ is fixed, and $\tau$ already counts these bits.
Reject missing fields and invalid delimiters, and check the dimensions, positive denominators and binary labels.
For a label $a/b$ with $b>0$, multiplying by $b$ gives $a/b=0$ exactly when $a=0$ and $a/b=1$ exactly when $a=b$.
Dividing each integer equality by $b>0$ recovers the corresponding fraction equality, even for unreduced fractions.
Count $m_+$ and verify that exactly $m_+$ bits remain.

Copy a field to a work tape while reading it.
To compare two binary integers, check their signs, treating zero as nonnegative.
If the signs differ, the negative integer is smaller.
For equal signs scan their magnitudes from the right, using zero for missing higher bits.
At each difference record which magnitude has the one, replacing any previous record.
The last recorded magnitude is larger, so reverse this order for negatives and report equality if there was no difference.
This works because the highest differing bit outweighs all lower bits together by the binary calculation in \Cref{sec:preliminaries}.
Copying, checking for zero, comparing and rewinding each take at most a constant number of scans of at most $L$ bits per tape.
A bounded number of these operations therefore costs $O(L)$ bit operations per field.
Multiplying by the bound of $L^2+L$ fields gives a total of $O((L^2+L)L)=O(L^3+L^2)$ bit operations, polynomial in $L$.

Here $k$ is an integer input, so its field uses the binary integer encoding of \Cref{sec:preliminaries}.
Reject a malformed field or a negative value, using the sign and zero checks above.

Count the ones among the selection bits and compare this count and $m_+$ with $k$ in binary.
The verified suffix has $m_+\le L$ bits, each contributing at most one, so its number of ones is at most $m_+\cdot1=m_+$.
Each count uses at most $L$ increments, one per positive label or selected bit, and never exceeds $L$.
The bound $L<2^L$ from the preliminaries gives at most $L$ bits per counter for $L\ge1$.
An increment propagates a carry through at most $L$ bits, so including rewinds both counts take $O(L\cdot L)=O(L^2)$ bit operations.
The comparisons take $O(L)$ more since $k$ also occupies at most $L$ bits.

Reject a selection larger than $k$ and otherwise accept immediately if $k\ge m_+$.
Indeed, when $k\ge m_+$ the zero predictor above works for every such selection.
Its preactivation zero satisfies $0\le0$ on $S$ and $0\ge0$ on the remaining positive rows.
As above, either sign costs $(0-1)^2=1$, and $u_i=0$ is feasible on each zero-label row with charge $0^2=0$.
Summing over these three groups and canceling $|S|$ gives $|S|+(m_+-|S|)\cdot1+(m-m_+)\cdot0=m_+\le k$.
In the remaining case $k<m_+\le L$, apply the test above once to the rows selected by the suffix.
Its running time is polynomial in $L$ since the instance occupies $\tau\le L$ bits.
This defines a deterministic polynomial-time decision problem on binary strings.

For our instance $L=2\tau+1+m_+\le3\tau+1$ since $m_+\le m\le\tau$.
While counting the positive rows for the initial budget check, record one mark per such row on a separate tape.
To write $L$ ones, scan the instance bits, writing two ones per bit, then write one more and one per mark.
This writes $2\tau+1+m_+=L$ ones.
Each bit and mark takes constant work, and rewinding each tape crosses at most $L$ positions, so this takes $O(L)$ time.
Thus \Cref{thm:uniform} gives the test circuit in polynomial time in $\tau$ since $1\le L\le3\tau+1$.

We now specialize this test circuit to our fixed instance to obtain the output weighted-circuit-satisfiability circuit (since \Cref{thm:uniform} provides only AND, OR, and NOT gates, we synthesize constant bits from a free input).
Leave the test circuit's $m_+$ selection inputs free, fix the first $2\tau+1$ inputs to the unary length prefix ($1^\tau 0$) and the $\tau$ encoded instance bits, and append $k$ unused padding inputs (with no outgoing wires, so the circuit ignores them) after the selection inputs to form the $m_++k$ free inputs.
Since $m_+>k\ge0$, there is a first selection bit $x$, and we compute the fixed bits using $x\land(1-x)=0$ and $x\lor(1-x)=1$ (as one of $x,1-x$ is zero and the other is one).
After the free inputs put the negation of $x$, then the two gates for the fixed bits, then the original gates in topological order.

To order the original gates, repeatedly scan for an unplaced gate whose predecessors are all placed, counting all original inputs as placed.
If gates remain but none qualifies, each remaining gate has a remaining predecessor.
Following such predecessors must repeat a gate since the list is finite, giving a directed cycle, which the circuit forbids.
Each pass therefore places one gate after its predecessors, and checking each predecessor against the placed list takes at most one further list scan per reference.
With $g$ gates and $r$ predecessor references in the description, at most $g$ passes each use one scan of the gates and at most $r$ scans of the placed list.

Give each of the $L$ inputs and each gate a record in the circuit list, numbered consecutively from one.
Write $D_0$ for the bit length of this explicit list, including the predecessor references.
Each input, gate and predecessor reference uses at least one bit, so $L+g\le D_0$ and $r\le D_0$.
Every original wire index is at most $L+g\le D_0<2^{D_0}$ by the binary bound in \Cref{sec:preliminaries}, so it fits in $D_0$ bits.

To bound $D_0$ from above, use $r\le 2g$ since each original gate has at most two predecessors.
Use the same binary bound with $L+g\ge1$ to get $L+g<2^{L+g}$, so we can store each index in $L+g$ bits.
Count one index per record, at most $2g$ predecessor indices and one output index.
Their number is at most $L+g+2g+1\le4(L+g)$ since $g\le L+g$ and $1\le L+g$.
Multiplying gives at most $4(L+g)^2$ index bits.
Gate types and delimiters come from fixed finite sets, so they take a constant number of bits per record and reference, hence $O(L+g)$ bits altogether.
Thus $D_0=O((L+g)^2)$ since $L+g\le(L+g)^2$.
This is polynomial in $L$ because the uniform circuit theorem bounds $g$ by a polynomial in $L$.

Keep a placed flag in each gate record and the placed indices on a separate tape with an end marker.
Pause the gate scan at each reference while searching the other tape, then resume at the next reference.
Comparing a reference with one index and rewinding the reference costs $O(D_0)$ bit operations by a bitwise scan.
There are at most $L+g\le D_0$ placed indices, so a scan costs $O(D_0\cdot D_0)=O(D_0^2)$ including the rewind.
A scan of the original list alone costs $O(D_0)$ since it reads each bit once.
Return to the end marker after each search, so setting the flag and appending the chosen index take only $O(D_0)$ further steps.
Thus at most $g(1+r)$ scans suffice, taking polynomial time since $g,r$ and the cost per scan are polynomial in the circuit description length.

When placing a gate, append its original record to a separate tape.
This gives the records in the chosen order and copies at most $D_0$ bits since each gate is placed only once.

Number the inputs and gates by position in this order.
Use the new number of each selection input and original gate for all references to it, and the number of the corresponding constant gate for every reference to a fixed input.
Replacing each fixed input by its gate now uses only earlier wires.

For any selection, the original input wires now carry the same bits as in the test.
In topological order each original gate therefore receives the same bits and produces the same value, preserving the output by induction.
Only inputs count toward the weight.
The new gates use the existing input $x$ and compute the negation and both constants, so they add no weighted inputs.

Scan the circuit and replace each wire index, including the output index, once per occurrence.
For $g$ gates there are at most $2g$ incoming wire references since each gate has at most two inputs.
Adding the output reference gives at most $2g+1$ occurrences, polynomial in the string length since the circuit has polynomial size.
One negation, one AND and one OR add $1+1+1=3$ gates shared by all replacements.

Let $V$ count the inputs and gates after replacement.
Of the $L$ original inputs, fixing $L-m_+$ leaves $L-(L-m_+)=m_+$ selection inputs free by cancellation.
Adding the $k$ padding inputs, the $g$ original gates and the three shared gates gives
$V=m_+ + k+g+3\le L+k+g+3$ since $m_+\le L$.
Both $L$ and $g$ are bounded by the polynomial size of the original circuit.
Since $k<m_+\le L$, the bound on $V$ is also polynomial in $L$.
Each index is at most $V<2^V$ by the induction in \Cref{sec:preliminaries}, so it needs at most $V$ bits.
With at most $V$ gates, the same two-input bound gives at most $2V+1$ references including the output.
Their indices take at most $(2V+1)V=2V^2+V$ bits by distribution, and allowing a fixed number of bits per gate type and delimiter adds only $O(V)$ bits.
As in the original list, allow one index per record, adding at most $V\cdot V=V^2$ bits for the $V$ inputs and gates.
Together the indices therefore use at most $(2V^2+V)+V^2=3V^2+V$ bits by collecting squares.
Thus the new list still has polynomial length.

During numbering, record each original input or gate index beside its replacement on a lookup tape.
There are $L+g$ pairs, each with at most $D_0+V$ index bits by the old and new width bounds.
Including a constant number of delimiters per pair gives $O((L+g)(D_0+V))$ bits by multiplication, polynomial in $L$.

Read the ordered gate records and then the original output index.
At each reference pause to scan the lookup tape for its old index, copy the new index and rewind the lookup tape.
Comparing the old indices bitwise and rewinding the reference take $O(D_0)$ steps per pair as in the placement scan.
Reading or copying a replacement takes $O(V)$ steps by its width.
Summing over $L+g$ pairs gives $O((L+g)(D_0+V))$ steps per lookup, including a rewind of the table by its length bound.
The forward scan and rewind give at most $2(2g+1)$ lookup traversals, two per occurrence.
Multiplying the lookup cost by at most $2g+1$ gives $O((2g+1)(L+g)(D_0+V))$ steps, polynomial since each factor is polynomial in $L$.

Append the converted records and output index to a fresh tape, so a change in index length never shifts earlier output.
These sequential reads and writes take polynomial time since both lists have polynomial length.

We now verify the weight and running-time bounds required for a parameterized reduction.
The padding bits (appended after the selection inputs above) have no outgoing wires and are never the output, so they affect only the weight.
The padding adds only $k<m$ bits.
The resulting required weight is $k$ here and one in the initial acceptance case, hence at most $k+1$ in both cases.
Since the construction runs in deterministic polynomial time at most $C(\tau+1)^{c_0}$ for fixed integer constants $C\ge1$ and $c_0\ge0$, the construction and the weight bound meet the parameterized reduction definition with the constant computable function $f(k)=C$ and $g(k)=k+1$, proving membership.

\emph{Preparing the monotone circuit.}
We now reduce weighted monotone circuit satisfiability, which is hard by \Cref{thm:weighted-monotone}.
Let $N$ be the number of input bits and $k$ the required weight.
If $k=0$, evaluate on the all-zero assignment, the only one of that weight.
This takes one evaluation per gate in topological order.
If $k>N$, no assignment has enough ones, so reject.
We give fixed circuits for these decided cases below.
Suppose $1\le k\le N$.

We need only binary AND and OR gates.
The following simplifications also allow constants in the starting circuit.
Propagate constants in topological order.
An AND takes the minimum, so a zero forces zero and ones may be dropped, with an all-one list giving one.
An OR takes the maximum, so a one forces one and zeros may be dropped, with an all-zero list giving zero.
Bypass any unary gate since the minimum or maximum of one bit equals that bit.
For a longer list of remaining length $a\ge 2$, start with the first bit and combine each subsequent bit by the same binary operation.
After each step the result is the minimum or maximum of the prefix, since it compares the previous extremum with the new bit.
Positions $2$ through $a$ each need one gate, for a total of $a-2+1=a-1$ binary gates.

We can propagate and bypass by recording the resulting constant or wire once per gate and looking it up at each use.
Before expanding the lists into binary gates, each lookup can scan all records, whose number is at most the original gate count and whose entries are constants or original wire indices.
Each use occupies a wire reference in the explicit input, so the number of lookups is at most the input length.
The scan length is polynomial since each listed gate contributes at most one original index or constant.
Multiplying by the lookup count still gives polynomial time.

For each list expanded into binary gates, its remaining length $a$ gives $a-1\le a$ new gates.
Summing these inequalities bounds the gate count by the sum of the remaining lengths, at most the original sum since propagation only deletes entries.
A constant or bypassed gate needs no expansion.

Process the lists in topological order, numbering the inputs first and then the new gates consecutively from one.
For each expanded list record the index of its last gate as the replacement for the original output of that list.
Use the preceding lookup procedure for references to earlier lists and for any nonconstant output, using the preceding binary gate for the running extremum after the first pair in a list.
If the explicit input has $s$ bits, there are at most $s$ inputs and at most $s$ new gates since each original input and each listed argument occupies at least one bit.
Thus every new index is at most $s+s=2s<2^{2s}$ by the same integer bound as above, so $2s$ bits suffice.
At most $s$ original records with at most $s$ old and $2s$ new index bits each give $O(s(s+2s))=O(s^2)$ steps per scan including comparisons and rewinds.
There are at most $2s+1$ references including the output since each new gate has two inputs.
Even a scan for every reference therefore costs $O((2s+1)s^2)=O(s^3)$ since $2s+1\le3s$ for $s\ge1$.
Thus the transformation takes polynomial time in the explicitly listed circuit.
Retain all $N$ inputs, even unused ones, so the same assignments with the same weights remain available.
If just an input supplies the output, then setting that input and any $k-1$ of the remaining $N-1$ inputs to one gives an accepting assignment of weight $k$ (possible since $1\le k\le N$), so the instance is a decided yes-instance.

If the output is constant, set the first $k$ inputs to one and the rest to zero, possible since $k\le N$.
Thus there is a weight-$k$ assignment and the answer is yes exactly for constant one.
For any decided case use two inputs with required weight one.
Exactly one bit is then one and the other zero, so their OR always accepts and their AND always rejects.
Use the OR for a yes-instance and the AND for a no-instance.
In every resulting circuit, the output wire $o$ is therefore a gate (AND or OR), never an input.
For original weight $k\ge0$, the unchanged weight satisfies $k\le k+1$ and the replacement satisfies $1\le k+1$ by nonnegativity.

From now on let $k$ be the resulting weight and $N$ the resulting input count.
We have $N\ge k$ both for the retained inputs and for the replacement with two inputs and weight one.
Turning on more inputs cannot lower the minimum or maximum of two bits.
A minimum of one requires both ones, which stay one, and a maximum of one requires at least one such bit.
A value of zero cannot decrease because both operations return bits.
Induction in topological order gives this property for the output.

An accepting assignment of weight $s\le k$ sets $N-s$ inputs to zero.
Subtracting $s$ from $N\ge k$ gives $N-s\ge k-s$.
Turn $k-s$ of them to one.
The output stays one and the weight becomes $s+(k-s)=k$.
Conversely every accepting assignment of weight $k$ already has weight at most $k$.
Thus we may seek weight at most $k$ in the monotone circuit.
When we retain the original inputs, this weight-$k$ assignment has the same output in the starting circuit because the gate simplifications preserve every assignment's output.

\emph{Encoding the circuit by examples.}
For this reduction the sample will have budget $k$.
We want each true input to cost one, with no further cost for an accepting computation.
Conversely, any total loss below $k+1$ must force acceptance.
We repeat the gate tests so that one copy has small errors on all its rows at once.
We charge for the inputs just once, outside the copies.

We adapt the gate inequalities and induction on false wires of Manurangsi and Reichman~\cite[Theorem~4 and Proposition~5]{ManurangsiR18} and Goel, Klivans, Manurangsi, and Reichman~\cite[full version, Theorem~11 and Proposition~12]{GoelKMR21}.
The three calibration constraints of Manurangsi and Reichman~\cite[Appendix~A.3]{ManurangsiR18} use a label of two.
We calibrate the bias near one using three binary examples per group.

Represent each input and each gate by a wire carrying its value.
Use $R=4096(k+1)$ groups.
For each circuit input $i$, allocate a single coordinate vector $e_i^-$ with weight $u_i$, shared across all groups.
In each group give every gate and every OR auxiliary wire $j$ two distinct private coordinate vectors $e_j^+,e_j^-$ with weights $v_j,u_j$, respectively.
The signs distinguish positions, and all these vectors are unit vectors with a single one.
We call a coordinate private if it belongs to just one group.
In describing a group we omit its index.

Introduce two private coordinate vectors \(e_r,e_t\) and use the three positive rows \(e_r,e_t,e_r+e_t\).
Use a positive row \(e_j^++e_j^-\) for each gate and each auxiliary wire \(j\).
For an AND gate \(g=a\land d\), use the zero-label rows \(e_g^++e_a^-\) and \(e_g^++e_d^-\), including the row once if the predecessors agree.
For an OR gate \(g=a\lor d\), allocate a private auxiliary wire \(p\) and use the zero-label rows \(e_p^++e_a^-\) and \(e_g^++e_p^-+e_d^-\).
For the output gate \(o\), use the zero-label singleton \(e_o^-\).

Outside the groups include one positive row \(e_i^-\) for each circuit input \(i\).
If there are $P$ positive rows and $Z$ zero-label rows so far, add $|P-Z|$ rows of the minority label.
Use one new coordinate per added row, setting just that coordinate to one.
For $P>Z$ this gives $Z+(P-Z)=P$ zero-label rows.
For $Z>P$ it gives $P+(Z-P)=Z$ positive rows.
A tie needs no extra rows.

\emph{Checking the input restrictions.}
The calibration rows use three distinct sets of nonzero coordinates, $\{r\}$, $\{t\}$ and $\{r,t\}$, all private.
Because the output wire $o$ is a gate (not an input), the singleton $e_o^-$ is private as well and never appears among the outside input singletons.
Every other group row has exactly one plus coordinate, always private.
Thus no group row recurs in another group or among the outside input singletons.

Within one group the calibration coordinates occur nowhere else and $e_o^-$ is the only remaining singleton.
Among the rows with a plus coordinate, only those with the same plus position can coincide.
For each gate or auxiliary wire the positive pair uses its own minus position.
A zero-label gate-test or auxiliary-test row uses other wires' minus positions because a gate cannot be its own predecessor in an acyclic circuit and each auxiliary is new.
For the plus position of an AND gate the two tests use different predecessor positions if $a\ne d$, and we keep only one test if $a=d$.
For OR the pair uses the auxiliary's plus position and the triple uses the gate's.
The triple has two different minus positions even for $a=d$ since $p$ is new and $d$ is an original wire.
Finally the outside singletons use different input positions and each balancing row has its own new coordinate.
This proves distinctness.
No sum within a row repeats a coordinate, so all inputs are binary, with at most three ones by the row list.

Let $s$ be the total number of inputs and gates, so $s\ge N\ge1$.
A group has at most $s$ auxiliary wires since there is one per OR and at most $s$ gates.
With the $s$ original wires this gives at most $s+s=2s$ wires.
Counting at most two coordinates per wire and two for calibration gives at most $2(2s)+2=4s+2\le 8s$ coordinates per group (since $s\ge1$), counting shared ones again each time.

Each AND uses one test per distinct predecessor, hence at most two.
Each OR uses two tests, the pair and the triple.
With at most $s$ gates this gives at most $2\cdot s=2s$ test rows.
There are three calibration rows, at most $2s$ positive pairs, at most $2s$ gate tests and one output singleton.
This gives at most $3+2s+2s+1=4s+4\le 4s+6s=10s$ rows per group since $s\ge1$.
Including the $N$ outside singletons gives
\[
P+Z\le10Rs+N\le11Rs
\]
since $N\le s\le Rs$ by $R\ge1$ and $s>0$.

By the triangle inequality, $|P-Z|\le|P|+|-Z|=P+Z$ since both counts are nonnegative.
Thus balancing adds at most $P+Z$ rows.
Adding the original rows gives at most $(P+Z)+(P+Z)=2(P+Z)\le2\cdot11Rs=22Rs$ rows.
The $N$ outside singletons use the shared input coordinates $e_i^-$ already counted in the groups, so they add no coordinates.
Thus the final row count is at most $22Rs$ and the dimension is at most $8Rs+11Rs=19Rs$, adding one coordinate per balancing row.
Substituting $R=4096(k+1)$ gives $22Rs=22\cdot4096(k+1)s$ and $19Rs=19\cdot4096(k+1)s$.
Both bounds are therefore $O((k+1)s)$.
The resulting weight satisfies $k\le N\le s$ since the $N$ inputs are counted in $s$.
Adding one gives $k+1\le s+1$, and $1\le s$ gives $s+1\le s+s=2s$.
Since $k+1\le s+1\le2s$ and $s>0$, we have $(k+1)s\le2s^2$, so each bound is $O(s^2)$.

Even the dense array has only $O(s^2\cdot s^2)=O(s^4)$ binary entries.
As we enumerate the groups and wires, number each new coordinate consecutively, reusing the stored index for a shared coordinate.
For each row record the indices of its at most three indicated unit vectors.
Even finding each index by scanning the entire coordinate list takes polynomial time since the dimension and the bit lengths below are polynomially bounded.
For each row write a one at a column exactly when its index matches one of the at most three listed coordinates, and zero otherwise.
Thus at most three comparisons of indices bounded by the dimension suffice per entry, giving polynomial time.

The simplified circuit explicitly lists its $s$ inputs and gates, so $s$ is at most its encoding length, polynomial in the original circuit length by the simplification bound.
The indices therefore have polynomial bit length by the binary length bound in \Cref{sec:preliminaries}, and comparisons scan at most this many bits.
With at most $Cs^4$ entries for a constant $C$ and at most $b_*$ bits per index, the comparisons therefore cost at most $Cs^4\cdot3\cdot O(b_*)=O(s^4b_*)$ bit steps, polynomial by the bounds on $s$ and $b_*$.

\emph{Decoding from loss below $k+1$.}
For any vector of weights and bias write $t(x)=b+w^\top x$.
Suppose the total loss is below $k+1$.
The sum of losses on the $R$ groups is at most the total since the outside rows have nonnegative costs.
Dividing by $R>0$ bounds the average group loss strictly below
\[
\frac{k+1}{R}=\frac{k+1}{4096(k+1)}=\frac1{4096},
\]
where $k+1>0$.
Some group has loss below $1/4096$, since otherwise summing would give at least $R/4096=k+1$.

Fix this group and set $\delta=1/64$.
Dropping all but one term from the group loss cannot increase it, since each dropped term is a square.
Each squared residual is at most the group loss, hence less than $1/4096=(1/64)^2=\delta^2$.
Taking square roots bounds its absolute residual strictly below $\delta$.
On a positive row with preactivation $t(x)$ we have $-\delta<\relu{t(x)}-1$ by the absolute residual bound.
Adding one gives $\relu{t(x)}>1-\delta=63/64>0$, so the prediction equals the preactivation.
On a zero-label row $t(x)\le\relu{t(x)}<\delta$ since the prediction is the absolute residual there.

Let $w_r,w_t$ be the weights at the calibration coordinates.
In each calibration input the indicated coordinates are one and the others are zero, so
$w\cdot e_r=w_r$, $w\cdot e_t=w_t$ and $w\cdot(e_r+e_t)=w_r+w_t$.
The three positive rows isolate the bias since
\[
\begin{aligned}
&(t(e_r)-1)+(t(e_t)-1)-(t(e_r+e_t)-1)\\
&\quad=(b+w_r-1)+(b+w_t-1)-(b+w_r+w_t-1)=b-1 .
\end{aligned}
\]
The private weights cancel, leaving two copies of $b-1$ minus one.
Write $E_r=t(e_r)-1$, $E_t=t(e_t)-1$ and $E_{rt}=t(e_r+e_t)-1$ for these residuals.
Applying the triangle inequality twice gives
\[
|b-1|=|(E_r+E_t)+(-E_{rt})|\le |E_r+E_t|+|-E_{rt}|\le |E_r|+|E_t|+|E_{rt}|,
\]
since negation preserves absolute value.
Each positive row here has residual of magnitude below $\delta$, so
$|b-1|\le\delta+\delta+\delta=3\delta$.
Since $1-b\le|1-b|=|b-1|\le3\delta$, we have $b=1-(1-b)\ge1-3\delta$.
Using $1=64\delta$ gives
$b\ge 1-3\delta=(64-3)\delta=61\delta$.

A row whose ones occupy distinct positions contributes the sum of their weights to the dot product, since all other entries are zero.
Thus each positive wire pair $e_j^++e_j^-$ (for a gate or auxiliary wire $j$) has preactivation $b+v_j+u_j$, and the zero-label output singleton $e_o^-$ has preactivation $b+u_o$.
For each gate or auxiliary wire $j$, the added terms $b-1$ and $1-b$ cancel, so
$v_j+u_j=(b+v_j+u_j-1)+(1-b)$.
The triangle inequality gives
\[
|v_j+u_j|\le |b+v_j+u_j-1|+|1-b|
\le\delta+3\delta=4\delta .
\]
The first error comes from the positive pair and the second from calibration.
In particular $v_j+u_j\ge-4\delta$, so subtracting $u_j$ and adding $4\delta$ gives
\[
-u_j\le v_j+4\delta .
\]

Set input $i$ true exactly when $b+u_i\le0$.
The outside row $e_i^-$ uses the same weight $u_i$ as the chosen group.
For a true input its prediction is therefore zero, costing $(0-1)^2=1$.
These rows are distinct and all other costs are nonnegative.
Thus the number of true inputs is at most the total loss, hence strictly below $k+1$.
Being an integer it is at most $k$.

\emph{Bounding false wires.}
We show in topological order over all circuit wires $j$ that if $j$ is false, then $-u_j\le b$, and if $j$ is a false gate, then $v_j\le 6\delta$ and $-u_j\le 10\delta<61\delta\le b$.
For a false input $i$ we have $b+u_i>0$, so $-u_i<b$, hence $-u_i\le b$.

For any zero-label pair $e_j^++e_a^-$ with $j$ a gate or auxiliary wire and $a$ a false circuit wire, we have $b+v_j+u_a\le\delta$ and $-u_a\le b$.
Subtracting $b+u_a$ from both sides gives
\[
v_j\le\delta-b-u_a\le\delta-b+b=\delta .
\]

At a false AND gate $g$ at least one predecessor is false since the minimum is zero.
Call that predecessor $a$.
Its test $e_g^++e_a^-$ is present even when the predecessors agree, so the pair bound above gives $v_g\le\delta\le 6\delta$.

At a false OR gate $g$ both predecessors $a,d$ are false since the maximum is zero, so $-u_a\le b$ and $-u_d\le b$ by induction.
Applying the pair bound above to the auxiliary row $e_p^++e_a^-$ gives $v_p\le\delta$, and the wire-pair bound for $p$ then gives $-u_p\le v_p+4\delta\le 5\delta$.
The triple $e_g^++e_p^-+e_d^-$ gives $b+v_g+u_p+u_d\le\delta$.
Subtracting $b+u_p+u_d$ from both sides and using $-u_p\le 5\delta$ and $-u_d\le b$ yields
\[
v_g\le\delta-b-u_p-u_d\le\delta-b+5\delta+b=6\delta .
\]
For any false gate $g$ (AND or OR), the wire-pair bound for $g$ then gives
\[
-u_g\le v_g+4\delta\le 6\delta+4\delta=10\delta<61\delta\le b,
\]
completing the induction.

Finally, the zero-label output singleton $e_o^-$ gives $b+u_o\le\delta$, so
\[
-u_o\ge b-\delta\ge(61-1)\delta=60\delta>10\delta .
\]
Because the output wire $o$ is a gate, a false output would satisfy $-u_o\le 10\delta$, a contradiction.
We have decoded an accepting assignment with at most $k$ true inputs.
By monotone extension this gives acceptance at weight $k$, hence a yes-instance of the starting problem.
If a no-instance admitted a vector of loss below $k+1$, this decoding would make it a yes-instance, a contradiction.
Hence on a no-instance every parameter vector has loss at least $k+1$.

\emph{Realizing an accepting assignment.}
Conversely take a satisfying assignment with at most $k$ true inputs.
Let $z_j\in\{0,1\}$ be the value of circuit wire $j$ on this assignment.
We choose offsets $E_j$ so that the gate tests reduce to inequalities between these bits.
Set $E_i=0$ on each input.
In topological order give every gate $g$ with predecessors $a,d$ the offset
\[
E_g=E_a+E_d+2 .
\]
This uses only earlier offsets and counts both occurrences even if $a=d$.
All offsets are nonnegative by induction since the inputs start at zero and each sum adds two.
For the output wire $o$ take $H=E_o+3$, so $H\ge3$.

Set $b=1$ and give both calibration coordinates weight zero.
For each circuit wire $j$ (input or gate) set $u_j=E_j-Hz_j$, so $u_i=-Hz_i$ on inputs since $E_i=0$.
For each gate $g$ set $v_g=-u_g=Hz_g-E_g$.
At each OR gate set $v_p=-u_a-1$ and $u_p=-v_p=u_a+1$ for its auxiliary wire.
Use the same values in every group, so the shared input weights agree.

The two calibration singletons have preactivation $1+0=1$ and their sum has preactivation $1+0+0=1$.
Every positive pair $e_j^++e_j^-$ (for a gate or auxiliary wire $j$) has preactivation $1+v_j+u_j=1$.
Thus these predictions are one and each costs $(1-1)^2=0$.

At an AND gate let $j$ be either predecessor and $j'$ the other, counting positions.
Since $z_g=\min(z_j,z_{j'})\le z_j$ and $H>0$, the test has preactivation
\[
\begin{aligned}
1+v_g+u_j
&=1+Hz_g-(E_j+E_{j'}+2)+(E_j-Hz_j)\\
&=H(z_g-z_j)-E_{j'}-1\le0 .
\end{aligned}
\]
Indeed the $E_j$ terms cancel, $1-2=-1$ and $E_{j'}\ge0$.

At an OR gate the pair has preactivation $1+v_p+u_a=1+(-u_a-1)+u_a=0$.
The triple has preactivation
\[
\begin{aligned}
1+v_g+u_p+u_d
&=1+v_g+(u_a+1)+u_d=2+v_g+u_a+u_d\\
&=2+Hz_g-(E_a+E_d+2)+(E_a-Hz_a)+(E_d-Hz_d)\\
&=H(z_g-z_a-z_d)\le0 .
\end{aligned}
\]
Both offsets and the two copies of $2$ cancel.
Since the two bits are nonnegative, their sum is at least each of them, hence at least their maximum $z_g$.
Thus $z_g-z_a-z_d\le0$ and multiplying by $H>0$ preserves the inequality.

The output is true, so $z_o=1$ and $u_o=E_o-H=E_o-(E_o+3)=-3$.
Thus the output singleton $e_o^-$ has preactivation $1+u_o=1-3=-2\le0$.
Thus every zero-label row inside the group has nonpositive preactivation, giving prediction zero and cost zero.

For a false input the outside singleton has preactivation $1-0=1$ and cost $(1-1)^2=0$.
For a true input it has preactivation $1-H\le1-3<0$ and cost $(0-1)^2=1$.
For a balancing row of label $y$ give its private coordinate weight $y-1$.
The preactivation is $1+(y-1)=y\ge0$, so the prediction is $y$ and the cost is zero.
No other row uses this coordinate.
Thus the total loss equals the number of true inputs and is at most $k$.

The reduction writes only the sample and budget, so it need not compute any of the witness weights.
The preliminary transformation and the construction both take polynomial time as shown above.
The output budget equals the transformed weight, at most the original parameter plus one.
We have proved the gap in both directions on distinct binary inputs with at most three ones and balanced labels.
This proves hardness and, together with membership, completeness.
\end{proof}

The same reduction also yields an exact realization of the minimum accepting weight of a monotone Boolean circuit as the minimum squared training loss of a single biased ReLU.

\begin{corollary}[Minimum accepting weight]
\leavevmode\phantomsection\label{cor:min-accepting-weight}%
The sample construction of \Cref{thm:relu-budget-circuit} realizes the minimum accepting weight of any satisfiable monotone Boolean circuit without constants as the minimum squared training loss of a single freely trainable biased ReLU, using binary labels and distinct binary inputs with at most three ones per row.
\end{corollary}

\begin{proof}
As in the proof of \Cref{thm:relu-budget-circuit}, bypass unary gates and split larger gates into binary trees, retaining every input and preserving each assignment's output; if the output wire is an input $o$, append one binary gate $o'=o\land o$ and designate $o'$ as the output so that the output wire is a gate.
Let $n$ be the input count.
Following predecessors from the output must reach an input, since each gate has a predecessor and the circuit is finite and acyclic.
Thus $n\ge1$.
The accepting weights form a nonempty subset of $\{0,\ldots,n\}$ by satisfiability, so they have an attained minimum $a\le n$.

Use $k=n$ in the sample construction of \Cref{thm:relu-budget-circuit}, so $R=4096(n+1)$.
The witness for an accepting assignment of weight $a$ gives loss exactly $a$ by the row evaluations in that proof.
Any smaller loss $L$ would satisfy $L<a\le n<n+1$.
Thus the decoding argument applies to this same sample.
It gives an accepting assignment of weight at most $L$ since each true input costs one on a separate outside row.
This weight would be less than $a$, contradicting minimality.
Hence the minimum training loss is exactly $a$.
\end{proof}

For comparison with \Cref{cor:min-accepting-weight}, we record that rescaling the free-bias circuit reduction of Manurangsi and Reichman~\cite{ManurangsiR18} (whose bias-free core is also presented by Goel, Klivans, Manurangsi, and Reichman~\cite{GoelKMR21}) already realizes the minimum accepting weight with signed inputs and large labels.

\begin{proposition}[Rescaled Manurangsi--Reichman construction with a free bias]
\leavevmode\phantomsection\label{prop:mr-rescaled}%
Consider any monotone Boolean circuit of depth $\ell>0$ with $s$ wires (including $n$ input wires) in which every AND or OR gate has nonempty fan-in.
Scaling all labels in the free-bias single-ReLU reduction of Manurangsi and Reichman~\cite[Theorem~4, Proposition~5 and Appendix~A.3]{ManurangsiR18} by $c=(10s)^{\ell+1}$ produces, in polynomial bit time, a rational sample with signed inputs in $\{-1,0,1,2\}^{s+2}$ and nonnegative integer labels in $\{0,1,c,2c\}$.
Its minimum squared training loss equals the minimum accepting weight of the circuit, and for every integer cutoff $0\le r\le n$ it has affordable miss count $k=r$ (in the sense of \Cref{def:miss-budget}).
\end{proposition}

\begin{proof}
Since each AND or OR gate reads a nonempty set of wires, setting every input to true makes every gate evaluate to true and hence makes the circuit accept, so the minimum accepting weight $a$ is well defined and satisfies $a\le n\le s$.
Because the circuit is a directed acyclic graph on $s$ wires, any directed path visits distinct wires and therefore traverses at most $s-1<s$ gates, giving $1\le\ell\le s$.
Put $c=(10s)^{\ell+1}=10s\cdot(10s)^\ell$; since $1\le\ell\le s$, we have $\log c=(\ell+1)\log(10s)\le(s+1)\log(10s)=O(s\log(2s))$, so $c$ fits in $O(s\log(2s))$ bits even when the depth varies and is computed by $\ell\le s$ multiplications of $O(s\log(2s))$-bit integers in polynomial bit time by \Cref{thm:rational}.

We recall the bias-free construction of Manurangsi and Reichman~\cite[Theorem~4]{ManurangsiR18} (also presented by Goel, Klivans, Manurangsi, and Reichman~\cite[full version, (6)--(10) in the proof of Theorem~11]{GoelKMR21}).
Its parameter coordinates are $(w_1,\ldots,w_s,q)\in\R^{s+1}$, with one weight $w_g$ per wire $g$ and one auxiliary coordinate $q$.
The bias-free sample consists of five groups of rows:
(i) one auxiliary row with preactivation $q$ and label $1/c$;
(ii) for each input wire $i\in[n]$, one input row with preactivation $q-w_i$ and label $1/c$;
(iii) for each OR gate $g$ with incoming wires $P(g)$, one zero-label row with preactivation $w_g-\sum_{p\in P(g)}w_p$;
(iv) for each AND gate $g$ and each incoming wire $p\in P(g)$, one zero-label row with preactivation $w_g-w_p$; and
(v) one output row with preactivation $w_o$ (for the output wire $o$) and label $1$.

By~\cite[Theorem~4]{ManurangsiR18}, the minimum bias-free squared loss is $a/c^2$, attained for any minimum-weight accepting assignment by setting $q=1/c$, $w_g=1$ on true wires, and $w_g=0$ on false wires.
Indeed, on (i) we get $\relu{q}-1/c=1/c-1/c=0$.
On (ii), a false input $i$ gives $\relu{1/c-0}-1/c=0$, while a true input $i$ has $1/c-1<0$ (as $c>1$), giving $\relu{1/c-1}=0$ and squared residual $(0-1/c)^2=1/c^2$.
On (iii), a false OR gate $g$ has $w_g-\sum_{p\in P(g)}w_p=0$; a true OR gate has $w_g=1$, at least one true predecessor $p\in P(g)$ with $w_p=1$, and $w_{p'}\ge0$ for all $p'\in P(g)$, so $\sum_{p\in P(g)}w_p\ge1$ and $w_g-\sum_{p\in P(g)}w_p\le 1-1=0$, giving $\relu{\cdot}=0$.
On (iv), every AND gate $g$ and predecessor $p\in P(g)$ satisfy $w_g\le w_p$, so $w_g-w_p\le 0$ and $\relu{w_g-w_p}=0$.
Finally, on (v), the output $o$ is true so $\relu{w_o}-1=1-1=0$, giving total loss $a/c^2$.

Scaling every label by $c>0$ leaves every input vector unchanged (entries in $\{-1,0,1\}$) and changes labels to $1$ on the $n+1$ rows of (i)--(ii), $c$ on the output row (v), and $0$ on all gate rows (iii)--(iv).
Under the map $(w,q)\mapsto(cw,cq)$ (which is a bijection on $\R^{s+1}$ with inverse $(w',q')\mapsto(w'/c,q'/c)$ since $c>0$), positive homogeneity $\relu{cz}=c\relu{z}$ gives $(\relu{cz}-cy)^2=(c\relu{z}-cy)^2=c^2(\relu{z}-y)^2$ on every row, so every squared residual scales by $c^2$ and the minimum bias-free squared loss becomes $c^2(a/c^2)=a$.
Since $\ell\ge1$ and $s\ge1$, we have $c=(10s)^{\ell+1}\ge(10s)^2=100s^2\ge100s\ge100>1$, so the $n+1$ smallest positive labels are all equal to $1$, and for every integer cutoff $0\le r\le n$ the longest affordable prefix has length $k=r$.

In the free-bias extension~\cite[Appendix~A.3]{ManurangsiR18}, add one coordinate with weight $v\in\R$ and three rows with preactivations $b$, $v+b$, and $2v+b$ and scaled labels $0$, $c$, and $2c$ (and put $0$ in the new coordinate on all earlier rows).
All rows have entries in $\{-1,0,1,2\}$ and labels in $\{0,1,c,2c\}$ of $O(s\log(2s))$ bits, and the dimension is $s+1+1=s+2$ (wire weights, $q$, and $v$).
Writing $\mathrm{OR}$ and $\mathrm{AND}$ for the sets of OR and AND gates, the total wire count $s$ gives $n\le s$, $|\mathrm{OR}|\le s$, $|\mathrm{AND}|\le s$, and $|P(g)|\le s$ for every $g\in\mathrm{AND}$.
Hence the total number of rows is $1+n+|\mathrm{OR}|+\sum_{g\in\mathrm{AND}}|P(g)|+1+3\le 1+s+s+s^2+1+3=s^2+2s+5=O(s^2)$, so constructing the entire sample takes polynomial bit time in the circuit size.
Setting $b=0$ and $v=c$ gives predictions $\relu{0}=0$, $\relu{c}=c$, and $\relu{2c}=2c$ (cost $0$ on the three added rows) while leaving every earlier preactivation unchanged, attaining the bias-free optimum $a$.

For the reverse bound, suppose some free-bias vector $(w,q,v,b)$ has total squared loss strictly below $a\le s$.
Write $u=\sqrt{s}\ge1$.
Since every squared residual is nonnegative and their sum is strictly less than $s=u^2$, every individual residual $e$ satisfies $|e|<u$.
Because $s\ge1$ gives $s\ge\sqrt{s}=u$, we have $c=(10s)^{\ell+1}\ge 100s\ge 100u>u$, so the residuals on the two rows labeled $c$ and $2c$ satisfy $\relu{v+b}>c-u>0$ and $\relu{2v+b}>2c-u>0$, meaning both ReLUs are active and their errors are $e_1=v+b-c$ and $e_2=2v+b-2c$ with $|e_1|,|e_2|<u$.
Since $2e_1-e_2=2(v+b-c)-(2v+b-2c)=b$, the triangle inequality gives $|b|=|2e_1-e_2|\le 2|e_1|+|e_2|<3u$.
On the auxiliary row labeled $1$, the residual bound gives $|\relu{q+b}-1|<u$, so $q+b\le\relu{q+b}<1+u$.

Define an input assignment by setting input $i\in[n]$ to true if and only if $w_i\ge q+b$.
For every true input $i$, we have $q-w_i+b\le 0$, so input row $i$ predicts $\relu{q-w_i+b}=0$ and contributes $(0-1)^2=1$ to the total loss.
For every false input $i$, we have $w_i<q+b<1+u\le 2u\le 4u$ (using $u\ge1$).
At a false OR gate $g$, all predecessors $p\in P(g)$ are false, and the zero-label row (iii) gives $w_g-\sum_{p\in P(g)}w_p+b\le\relu{w_g-\sum_{p\in P(g)}w_p+b}<u$, hence $w_g<\sum_{p\in P(g)}w_p+u-b\le\sum_{p\in P(g)}w_p+u+|b|$.
At a false AND gate $g$, some predecessor $p\in P(g)$ is false, and the zero-label row (iv) for $(g,p)$ gives $w_g-w_p+b\le\relu{w_g-w_p+b}<u$, hence $w_g<w_p+u-b\le w_p+u+|b|$.

We prove by strong induction on depth $j\ge0$ that every false wire at depth $j$ has weight strictly less than $4u(2s)^j$.
For the base case $j=0$, we already showed $w_i<4u=4u(2s)^0$ for every false input $i$.
For the inductive step, let $g$ be a false gate at depth $j\ge1$; extending any path to a predecessor $p\in P(g)$ by $g$ adds one gate, so $\operatorname{depth}(p)\le j-1$.
Since $2s\ge2>1$, the induction hypothesis gives $w_p<4u(2s)^{\operatorname{depth}(p)}\le 4u(2s)^{j-1}$ for every false predecessor $p\in P(g)$.
Summing over the $1\le |P(g)|\le s$ false predecessors for an OR gate (or taking one false predecessor for an AND gate, using $4u(2s)^{j-1}>0$) and combining with $u+|b|<u+3u=4u$, $(2s)^{j-1}\ge1$, and $s+1\le 2s$ gives
\[
w_g<s\cdot 4u(2s)^{j-1}+4u\le s\cdot 4u(2s)^{j-1}+4u(2s)^{j-1}=4u(s+1)(2s)^{j-1}\le 4u(2s)^j.
\]

If the output wire $o$ (at depth $\operatorname{depth}(o)\le\ell$) were false, then $w_o<4u(2s)^{\operatorname{depth}(o)}\le 4u(2s)^\ell$ (since $2s\ge1$) and $b\le|b|<3u$ give $w_o+b<4u(2s)^\ell+3u$.
Since $u=\sqrt{s}\le s$ and $2s<10s$, we have $c=10s(10s)^\ell\ge 10u(2s)^\ell$.
Because $s\ge1$ and $\ell\ge1$ give $(2s)^\ell\ge 2^1=2\ge 1$, multiplying $2\le(2s)^\ell$ by $2u>0$ yields $4u\le 2u(2s)^\ell$, and multiplying $1\le(2s)^\ell$ by $u>0$ yields $u\le u(2s)^\ell$.
Hence $9u(2s)^\ell+u\le 9u(2s)^\ell+u(2s)^\ell=10u(2s)^\ell\le c$, so subtracting $u$ gives $9u(2s)^\ell\le c-u$, and therefore
\[
4u(2s)^\ell+3u<4u(2s)^\ell+4u\le 6u(2s)^\ell<9u(2s)^\ell\le c-u,
\]
whence $\relu{w_o+b}<c-u$, contradicting $|\relu{w_o+b}-c|<u$ on the output row.
Thus the induced assignment accepts the circuit.
Since each true input contributes $1$ to the total squared loss and all other squared residuals are nonnegative, the weight of this accepting assignment is at most the total loss, which is strictly less than $a$, contradicting the minimality of $a$.
Finally, the three added rows have labels $0,c,2c$ with $c,2c>1$, so the $n+1$ smallest positive labels remain $1$, leaving $k=r$ unchanged for every integer $0\le r\le n$.
\end{proof}

\section{A Network with One ReLU Output}
\label{sec:algorithm}

This section extends our upper bound from a single ReLU to arbitrary fixed acyclic directed network architectures with one biased ReLU output: we state the main result and outline the two-stage search (\Cref{subsec:mixed}), develop fixed-dimension sign-cell enumeration (\Cref{subsec:sign-cells}) and deterministic parameter-space subdivision (\Cref{subsec:partition}), and assemble the full proof (\Cref{subsec:searches}).

\subsection{Separating Hidden and Output Parameters}
\label{subsec:mixed}

We return to $k$ as the number of affordable misses.
With a hidden layer, even $k=1$ can require a list of all $m$ rows to cover the possible misses.
Use the inputs $(j,j^2)$ for $j\in[m]$, with all labels one and cutoff one.
The nonpositive baseline is zero and missing $s$ rows costs $s\cdot1^2=s$ on those rows.
Affordability therefore means $s\le1$, and we can take a singleton since $m\ge1$.
Thus $k=1$.

Fix any $i\in[m]$.
Give a hidden ReLU weights $2i,-1$ and bias $1-i^2$.
The weighted sum on $(j,j^2)$ is $(2i)j+(-1)j^2=2ij-j^2$ by associativity and multiplication by $-1$.
On row $j$ its preactivation is
\[
1-i^2+2ij-j^2=1-(j^2-2ij+i^2)=1-(j-i)^2 .
\]
Expanding $(j-i)(j-i)$ gives $j^2-ji-ij+i^2$, with $ji+ij=2ij$ by commutativity.
For $j=i$ the square is zero and the hidden value is one.
Otherwise the nonzero integer $j-i$ has absolute value at least one.
Its square is at least one, so the preactivation is nonpositive and the hidden value is zero.
Give the output ReLU bias one and weight $-1$ on the hidden value.
It returns $\relu{1-1}=0$ at $i$ and $\relu{1-0}=1$ elsewhere.
The loss is $(0-1)^2+(m-1)(1-1)^2=1$.
Varying $i$ changes only the parameters, so a list covering every miss of every feasible predictor on this sample must contain every index.
We will instead localize misses separately in different regions of the hidden parameter space.

To state the resulting bound for an arbitrary fixed ReLU and identity architecture $G$ with one biased ReLU output (\Cref{def:networks}), first delete all vertices of $G$ with no directed path to the output.
Keep the original input vectors, ignoring coordinates whose input vertices were deleted.
For the remaining graph let $t$ be the fan-in of the output, and define
\[
h=\sum_{v\text{ hidden ReLU}}d_v+
\sum_{v\text{ hidden identity}}(d_v-1).
\]
The proof of \Cref{thm:mixed} in \Cref{subsec:searches} shows why the deletion preserves the prediction and how to describe the hidden computations with at most $h$ coordinates by adjusting outgoing weights and child biases.
\begin{theorem}[A separate exponent for the output, formal statement of \Cref{ithm:mixed}]
\leavevmode\phantomsection\label{thm:mixed}%
Consider a fixed freely trainable ReLU and identity architecture $G$ (\Cref{def:networks}) with a single output, a biased ReLU.
Delete all vertices of $G$ with no directed path to the output (keeping the original input vectors and ignoring coordinates of deleted input vertices); on the remaining subgraph, let $t$ be the output fan-in and define
\[
h=\sum_{v\text{ hidden ReLU}}d_v+
\sum_{v\text{ hidden identity}}(d_v-1).
\]
On rational instances of $m\ge1$ rows and total bit length $\tau$ (\Cref{def:training,def:bit-cost}), after rejecting a negative remaining budget $B<0$ upfront in deterministic polynomial bit time with an absolute exponent, let $k$ be the affordable miss count (\Cref{def:miss-budget}) and $m_{\le 0}$ the number of nonpositive labels.
For a constant $K_G>0$ depending only on $G$, exact weak squared-loss decision takes deterministic bit time
\[
K_G m^h\min\{m,1+k+m_{\le 0}\}^t\tau^{O(1)}
\]
with an absolute bit exponent.
In particular, for positive labels and $k\le m^\alpha$ ($0\le\alpha\le1$), one can use sample exponent $h+\alpha t$.
\end{theorem}

The bit exponent in \Cref{thm:mixed} must work for every graph.
To see why a graph-dependent polynomial bound alone would be insufficient, fix the graph and the sample count and allow arbitrarily long rational entries.
For instance, a label $1/2^j$ with integer $j\ge1$ has the binary denominator $2^j$ with $j+1$ digits, a one followed by $j$ zeros.
Since $\min\{m,1+k+m_{\le 0}\}\le m$ and $t\ge1$, raising to $t$ and multiplying by $m^h>0$ gives
$m^h\min\{m,1+k+m_{\le 0}\}^t\le m^h m^t=m^{h+t}$, a constant here.
If a subroutine bound uses an exponent $a_G$ larger than a proposed absolute exponent $a$, then $\tau^{a_G}/\tau^a=\tau^{a_G-a}$ grows without bound since $a_G-a>0$.
Indeed, for any $M>0$ choose an integer $j>M^{1/(a_G-a)}$.
The denominator alone gives $\tau\ge j+1>M^{1/(a_G-a)}$, so raising to the positive power $a_G-a$ gives $\tau^{a_G-a}>M$.
No fixed multiplier can absorb that ratio.
We therefore track the bit cost of the partition construction.

The two searches in \Cref{subsec:searches} account for the two exponents in \Cref{thm:mixed}.
First we normalize the hidden vertices.
At a hidden ReLU we scale the weights and bias so that one nonzero entry has magnitude one, leaving $d_v$ free coordinates.
At a hidden identity we transfer the bias to the children and set one nonzero incoming weight to one, leaving $d_v-1$ free coordinates.
If all entries to be normalized are zero, we need no coordinates for that vertex.
This gives the bound $h$.

Put $s=\min\{m,1+k+m_{\le 0}\}$.
The first search divides the hidden parameter space into regions until at most $s$ hidden tests per region remain conflicting (so at most $s$ rows still have uncertain hidden activations).
On every other row the hidden outputs have fixed polynomial formulas, so we can list the possible misses among those rows with positive labels.
The second search adds the $t$ output weights and the bias.
It treats only $O_G(s)$ rows individually, namely the listed rows, the unresolved rows and the nonpositive rows.

Here is how the two tree sizes give the sample bound.
Steps~3 and~4 of the proof in \Cref{subsec:searches} bound the first tree by $O_G((m/s)^{h+1})$ nodes and the second by $O_G(s^{h+t+2})$ nodes per first-tree leaf.
Multiplying the sample factors gives
\[
(m/s)^{h+1}s^{h+t+2}
=m^{h+1}s^{h+t+2-(h+1)}
=m^{h+1}s^{t+1}=m^h s^t\cdot ms .
\]
We used $s>0$ to subtract the exponents of $s$, giving $h+t+2-(h+1)=t+1$.
The last equality separates one factor each of $m$ and $s$.
Since $s\le m\le\tau$, the extra factor $ms$ costs at most $\tau^2$.
Indeed, multiplying $m\le\tau$ by $s\ge0$ and $s\le\tau$ by $\tau\ge0$ gives $ms\le\tau s\le\tau^2$.

Both searches need to cut down the number of polynomial tests whose signs can still change.
\Cref{subsec:sign-cells} supplies the sign patterns and sample points.
\Cref{loc:subdivision} (page~\pageref{loc:subdivision}) uses them to cover the space by closed sets.
On each set only a small fraction of the tests can take both positive and negative values.
The number of sets controls the branching in both trees.

\subsection{Polynomial Signs and Sample Points}
\label{subsec:sign-cells}

We describe possible activation patterns by the signs of polynomials.
A polynomial is a finite sum of monomials with coefficients, each monomial a product of nonnegative integer powers of the variables.
After combining equal monomials, the total degree is the largest sum of exponents among terms with nonzero coefficient.
A univariate polynomial uses one variable.
We assign degree $-\infty$ to the zero polynomial, below every integer.
A linear polynomial has degree one and may have a nonzero constant term.
Specialization substitutes values for some variables.
Unless indicated otherwise, we use real coefficients and variables.
A sign is $-1$, $0$ or $1$ according as a value is negative, zero or positive.
A sign vector lists these signs in the order of the polynomials tested.

A semialgebraic set is defined by a finite Boolean combination of polynomial comparisons, using conjunction, disjunction and negation.
A quantifier asserts existence or universality over a variable.
The other variables, whose values are supplied as arguments, are free.
We will remove quantifiers while treating the input coefficients as free variables.
For exact bit computations we want the resulting comparisons to use integer coefficients; we write $\Z[x_1,\ldots,x_l]$ for the set of polynomials with integer coefficients in the variables $x_1,\ldots,x_l$ (and analogously $\Z[x,y]$ or $\Z[z]$ for other variable lists), and write $\land,\lor,\neg$ for conjunction (AND), disjunction (OR), and negation (NOT).

\begin{theorem}[Real quantifier elimination]
\leavevmode\phantomsection\label{thm:integer-qe}%
Let $y=(y_1,\ldots,y_n)$ be a tuple of free real variables ($n\ge0$), let $x$ be a real variable, and let $\Phi(x,y)$ be a Boolean combination (using $\land,\lor,\neg$) of polynomial comparisons $p(x,y)\mathbin{\mathrm{op}}0$ with $p\in\Z[x,y]$ and $\mathrm{op}\in\{<,\le,=,\ne,>,\ge\}$.
One can compute quantifier-free Boolean combinations $\Psi(y)$ and $\Theta(y)$ of the same kind in $y$ alone such that, for every $y\in\R^n$, $\Psi(y)$ holds if and only if $\Phi(x,y)$ holds for some $x\in\R$, and $\Theta(y)$ holds if and only if $\Phi(x,y)$ holds for every $x\in\R$~\cite[Sections~2--3, algorithm \textsc{Elim}]{Collins75}.
\end{theorem}

We package fixed-shape quantifier elimination and the quadratic bit-time evaluation of signed-integer formulas into a single lemma used throughout \Cref{sec:algorithm}.

\begin{lemma}[Fixed-shape quantifier elimination and bit-time formula evaluation]
\leavevmode\phantomsection\label{lem:fixed-qe-eval}%
Consider a fixed formula shape $\Phi(u,y)$ built from integer polynomial comparisons $p(u,y,z)\mathbin{\mathrm{op}}0$, Boolean operations ($\land,\lor,\neg$), and real quantifiers over bound variables $z$, with designated free real data-slot variables $u=(u_1,\ldots,u_r)$ and remaining free real variables $y=(y_1,\ldots,y_n)$ ($r,n\ge0$).
\begin{enumerate}
\item Applying \Cref{thm:integer-qe} once per shape produces a quantifier-free Boolean combination $\Psi(u,y)$ of integer polynomial comparisons equivalent to $\Phi(u,y)$ for all $(u,y)\in\R^r\times\R^n$, whose number of comparisons, degrees, and fixed integer coefficient lengths depend only on the shape.
\item Substituting any integer data tuple $u=a\in\Z^r$ of at most $B_0\ge0$ signed bits per slot yields integer polynomials in $y$ (defining $\Psi(a,y)$) of shape-bounded degree and signed coefficient length $O_{\text{shape}}(B_0+1)$, computable on a deterministic multi-tape Turing machine in $O_{\text{shape}}((B_0+1)^2)$ bit operations (including the one-time elimination cost in the shape constant).
\item When all free variables $(u,y)$ are supplied as integers $(a,b)\in\Z^{r+n}$ of at most $B_0\ge0$ signed bits each, evaluating $\Psi(a,b)$ on a deterministic multi-tape Turing machine takes $O_{\text{shape}}((B_0+1)^2)$ bit operations (including the one-time elimination cost in the shape constant).
\end{enumerate}
\end{lemma}

\begin{proof}
A formula shape fixes the integer polynomials and logical operations, with slots for the data among the free variables.
For each fixed shape we compute a quantifier-free formula once.
At an innermost quantifier the formula in its scope has no quantifiers, so it is a Boolean combination of integer polynomial comparisons and we can apply \Cref{thm:integer-qe} there.
Treat all other variables in that formula as free.
The replacement agrees for every choice of their values, so it also agrees under any surrounding Boolean operations and quantifiers.
An existential quantifier has the same witnesses before and after replacement, and a universal quantifier has the same counterexamples.
Each replacement removes one quantifier and introduces none.
Thus after as many steps as there were quantifiers the formula has no quantifiers.

Treat each data slot as a free real variable.
Use the same variable at every occurrence of a given slot, so a single assignment gives all those occurrences the same value.
For example, a coefficient slot $u$ multiplying $X^j$ contributes the monomial $uX^j$ with integer coefficient one.
The comparisons thus use integer polynomials in the enlarged variable list, combined by Boolean operations and real quantifiers as required.
The output is equivalent for every assignment of the free variables, so we can substitute integer data afterward.
Since no data values entered the elimination, the output polynomials, their degrees and their integer coefficient lengths depend only on the shape.

If some variables remain symbolic, substitute into each monomial and add the coefficients of equal remaining monomials.
For a substituted integer $x$ and integer exponent $j\ge0$, start at one and multiply by $x$ exactly $j$ times to obtain $x^j$, leaving one for $j=0$.
The number of terms and their exponents are fixed, so this takes a fixed number of integer additions and multiplications.

If two integers each use at most $L\ge2$ signed bits (one sign bit and at most $L-1\ge1$ magnitude bits), their magnitudes are strictly below $2^{L-1}$ by item~3 of \Cref{lem:binary-bounds}.
Their product satisfies $|ab|=|a|\cdot|b|<2^{L-1}2^{L-1}=2^{2L-2}<2^{2L-1}$, their sum satisfies
$|a+b|\le|a|+|b|<2\cdot2^{L-1}=2^L\le2^{2L-1}$
since $L\ge2$ implies $L\le2L-1$, and their difference satisfies $|a-b|=|a+(-b)|\le|a|+|-b|=|a|+|b|<2^{2L-1}$.
All three results therefore need at most $2L-1$ magnitude bits, and adding one sign bit gives at most $(2L-1)+1=2L$ signed bits.

For integer data of at most $B_0$ signed bits let $c\ge2$ bound the signed lengths of the fixed constants, including one (which uses $2$ signed bits), and let $J\ge0$ count the arithmetic operations for this shape.
Set $L_0=\max\{2,B_0,c\}\ge2$, and if $L_j$ bounds all signed lengths after $j$ operations, take $L_{j+1}=2L_j$.
This also bounds every retained operand since $L_j\le2L_j$.
By induction on $j$, we have $L_j=2^j L_0$: at $j=0$ this holds since $2^0=1$, and if $L_j=2^j L_0$ then $L_{j+1}=2\cdot2^j L_0=2^{j+1}L_0$.
Since $L_0\le B_0+c+1$ and $(c+1)(B_0+1)-(B_0+c+1)=cB_0\ge0$ for $c,B_0\ge0$, for every $0\le j\le J$ we have
\[
L_j\le2^J(B_0+c+1)\le2^J(c+1)(B_0+1).
\]
Thus the signed lengths are $O(B_0+1)$ with a shape-dependent constant.

Take $L$ to bound all intermediate signed lengths, with $L\le C(B_0+1)$ for a shape-dependent constant $C>0$ as above.
By \Cref{lem:signed-tm-arith}, each comparison, addition, or subtraction takes $O(L)$ bit operations and each multiplication takes $O(L^2)$ bit operations, where $L^2\le C^2(B_0+1)^2$.
For item~2, substituting $u=a$ performs a shape-bounded number of integer additions and multiplications on at-most-$L$-bit integers (and writes the resulting $O_{\text{shape}}(1)$ coefficients of length $O(L)$), costing $O(L^2)=O((B_0+1)^2)$ bit operations.
When all variables are supplied (item~3), each evaluated value is an integer whose three-way sign in $\{-1,0,1\}$ is read from its sign bit together with a linear scan of its magnitude bits for zero; there are only a fixed number of operations and Boolean tests, each costing $O(L^2)$ or less, so the total cost per shape is again $O((B_0+1)^2)$.
The one-time elimination cost depends only on the shape and can also be included in the constant.
\end{proof}

We next describe how real roots determine a partition of the line.
For a nonzero univariate polynomial $f(X)$ the coefficient of the highest power present is its leading coefficient.
A real root of $f$ is a real number $z$ with $f(z)=0$.
For $f(X)=c\ne0$ every value $f(z)=c$ is nonzero, so a nonzero constant has no roots.

\begin{theorem}[Number of real roots]
\leavevmode\phantomsection\label{thm:real-root-count}%
A real univariate polynomial of degree $r\ge1$ has at most $r$ distinct real roots~\cite[4.8, with the real field]{Axler24}.
\end{theorem}

Differentiate a polynomial term by term, sending a constant to zero and $aX^j$ to $jaX^{j-1}$ for $j\ge1$.
An antiderivative reverses this operation, for example by replacing each $aX^j$ by $aX^{j+1}/(j+1)$.
Write $p^{(j)}$ for the result of differentiating $p$ a total of $j$ times, starting with $p^{(0)}=p$.
To distinguish intervals between roots we will retain derivative signs.
We use the following form of Thom's lemma.
\begin{lemma}[Derivative signs]
\leavevmode\phantomsection\label{lem:thom-signs}%
Let $p$ be a real univariate polynomial of degree $r\ge1$.
Prescribing a sign from $\{-1,0,1\}$ for each derivative $p^{(j)}$ with $1\le j<r$ defines an interval on the real line, possibly empty or a point
\cite[Proposition~1.2(a)]{CosteR88}.
\end{lemma}

When $r=1$ in the lemma, no integer $j$ satisfies $1\le j<1$.
The empty list of sign conditions therefore allows the whole real line.
We also need the sign of the polynomial itself.
For a real polynomial $f$ of degree $r\ge1$, form an antiderivative $p$ by the termwise rule above.
For each exponent $j\ge0$, differentiating $aX^{j+1}/(j+1)$ gives
$(j+1)aX^j/(j+1)=aX^j$ since $j+1>0$.
The leading coefficient stays nonzero upon division by $r+1$, so $p$ has degree $r+1$.
As $p'=f$, another $j-1$ differentiations give $p^{(j)}=f^{(j-1)}$ for $1\le j\le r$.
For integer $j$, the upper bound $j<r+1$ in the lemma is exactly $j\le r$.
Thus \Cref{lem:thom-signs} for $p$ covers exactly $f,f',\ldots,f^{(r-1)}$ and gives an interval.

Each differentiation of a nonconstant polynomial lowers its degree by one, since its leading coefficient is multiplied by its positive degree.
For a leading term $aX^j$ with $a\ne0$ and $j\ge1$, the new coefficient $ja$ at exponent $j-1$ is nonzero.
A constant term vanishes, and every other exponent $0<i<j$ gives $i-1<j-1$ by subtraction, so no other term contributes at $j-1$.
Initially $f^{(0)}=f$ has degree $r$.
If $0\le i<r$ and $f^{(i)}$ has degree $r-i$, then $r-i\ge1$ by integrality.
The degree drop just proved gives $f^{(i+1)}$ degree $(r-i)-1=r-(i+1)$ by regrouping.
Induction up to $i=r$ gives degree $r-r=0$.
Differentiating a constant gives zero, which remains zero under differentiation.
Thus $f^{(r)}$ is constant, and all higher derivatives vanish.
If all their prescribed signs match, the interval is unchanged.
A mismatch empties it.
For constant $f$, including zero, all signs are constant from the start, giving the whole line if they match and the empty set otherwise.

We build cells one coordinate at a time.
A cell in dimension one is a point or an open interval, possibly unbounded.
Over a cell in the preceding coordinates, called the base, the fiber at a base point consists of the possible last coordinates there.
A section is the graph of a continuous real function on the base.
A sector consists of the open intervals between consecutive ordered sections, allowing the two outer rays or the whole line if there are no sections.
These sections and sectors are the next cylindrical cells.
A sample is one point of the cell, which we can specify by a formula having that point as its unique solution.

For a polynomial in the last variable $X$, a truncation keeps the terms up to a chosen power of $X$, including that power if present.
Given a finite list of polynomials in the last variable $X$, we build a projected list of polynomials in the preceding variables as follows.
Include all coefficients in $X$ of each polynomial in the list.
Also include the principal subresultant determinants defined next for every pair of positive-degree truncations $(f,g)$ (even when both truncations come from the same polynomial in the list) and for every truncation of degree at least two paired with its derivative in $X$.

Write $p,q$ for the degrees of $f,g$ in $X$.
Form the square Sylvester matrix with rows the coefficients of
\[
X^{q-1}f,\ldots,f,\quad X^{p-1}g,\ldots,g
\]
in descending powers from $p+q-1$ to zero, padding with zeros.
The shifts $q-1,\ldots,0$ give $(q-1)-0+1=q$ rows, and the shifts $p-1,\ldots,0$ give $(p-1)-0+1=p$ more.
The highest degrees in the two blocks are $(q-1)+p=(p-1)+q=p+q-1$, so there are $(p+q-1)-0+1=p+q$ columns for these $q+p$ rows.
For each $0\le i<\min\{p,q\}$ delete the last $i$ rows of each block and the last $2i$ columns.
This deletes $i+i=2i$ rows, as many as the deleted columns.
The remaining matrix is square of size $p+q-2i$.
Include its determinant, the $i$th principal subresultant coefficient~\cite[pp.~141--143]{Collins75}.

For a polynomial $f\in\Z[x_1,\ldots,x_l]$, write $\deg_{x_l}(f)$ for its degree in $x_l$ (viewing $f$ as a polynomial in $x_l$ with coefficients in $\Z[x_1,\ldots,x_{l-1}]$), and write $\partial_{x_l}f$ for its derivative with respect to $x_l$, differentiating term by term while treating $x_1,\ldots,x_{l-1}$ as constants.
Also write $\operatorname{sgn}(z)\in\{-1,0,1\}$ for the sign of a real number $z$.

\begin{theorem}[Projection of real roots]
\leavevmode\phantomsection\label{thm:real-projection}%
Let $l\ge2$ and $r\ge1$ be integers, and let $f_1,\ldots,f_r\in\Z[x_1,\ldots,x_l]$ be polynomials each of positive degree in the last variable $x_l$.
Form the projection family in $\Z[x_1,\ldots,x_{l-1}]$ consisting of all coefficients in $x_l$ of each $f_i$, together with all $i$th principal subresultant coefficients (for $0\le i<\min\{\deg_{x_l}(f),\deg_{x_l}(g)\}$) of every pair of positive-degree truncations $(f,g)$ of $f_1,\ldots,f_r$ (including pairs from the same $f_j$) and of every truncation of degree at least two paired with its derivative $\partial_{x_l}f$.
On a nonempty connected base $B\subseteq\R^{l-1}$ suppose all polynomials in this projection family have constant signs on $B$ and each $f_i(x,x_l)$ retains positive degree in $x_l$ for every $x\in B$.
Then there exist an integer $R\ge0$ and continuous functions $a_1<\cdots<a_R\colon B\to\R$ such that for every $x\in B$,
\[
\{t\in\R:f_i(x,t)=0\text{ for some }i\in[r]\}=\{a_1(x),\ldots,a_R(x)\}.
\]
Setting $a_0=-\infty$ and $a_{R+1}=+\infty$, every $f_i$ has constant sign $\operatorname{sgn}(f_i(x,t))$ on each section $\{(x,a_j(x)):x\in B\}$ ($j\in[R]$) and on each sector $\{(x,t):x\in B,\ a_{j-1}(x)<t<a_j(x)\}$ ($j\in[R+1]$) by~\cite[Theorems~4--5 and pp.~143--144]{Collins75} and~\cite[Definition~2.22 and Theorem~2.4]{Wilson14}.
\end{theorem}

We now use these tests to distinguish cells while keeping the exponent of the coefficient length independent of dimension.
\begin{lemma}[Sign cells in fixed dimension]
\leavevmode\phantomsection\label{lem:sign-cells}%
Fix an integer dimension $l\ge1$, and let $n,D\ge0$ and $B\ge1$ be integers.
Given $n$ integer polynomials $g_1,\ldots,g_n\in\Z[x_1,\ldots,x_l]$ of total degree at most $D$ and signed coefficient bit length at most $B$, one can enlarge the list to integer polynomials $f_1,\ldots,f_M\in\Z[x_1,\ldots,x_l]$ whose sign-vector map $x\mapsto(\operatorname{sgn}(f_1(x)),\ldots,\operatorname{sgn}(f_M(x)))\in\{-1,0,1\}^M$ partitions $\R^l$ into connected cylindrical cells.
The polynomial count $M$, the number of cells, and the degrees of all $f_j$ are at most $\operatorname{poly}_l(n,D)$ (independent of $B$), and the signed coefficient bit lengths of all $f_j$ are at most $\operatorname{poly}_l(n,D,B)$.
For fixed $D$, one can compute all realized sign vectors and, for each cell $C$, a defining formula $\varphi_C(x)$ specifying a unique sample point $x_C\in C$ (so $\varphi_C(x)$ holds for $x\in\R^l$ if and only if $x=x_C$).
Each formula $\varphi_C(x)$ has syntactic size $O_{l,D}(1)$ apart from the bit lengths of its integer coefficients, and the computation runs in $O_{l,D}\left((n+1)^{O_{l,D}(1)}(B+1)^{O(1)}\right)$ deterministic bit time (with an absolute exponent on $B+1$).
Moreover, the signed coefficient bit lengths of all enlarged polynomials $f_j$ and of all integer coefficients appearing in each $\varphi_C(x)$ are at most $O_{l,D}(B+1)$ (independent of $n$).
\end{lemma}

\begin{proof}
We use the projection and lifting construction of Collins~\cite[pp.~151--154]{Collins75}.
The projection tests keep roots in order.
Adding derivatives before projection will let us distinguish the resulting cells by their signs.
Finally we specify samples by formulas to keep the bit exponent absolute.

\emph{Preparing a projection.}
Write $X$ for the last variable.
Group monomials by their power of $X$.
The remaining factors in each group sum to a coefficient polynomial in the preceding variables.
Keep each polynomial and include its derivatives in $X$ through its degree in $X$.
Keep a zero polynomial unchanged.
For a polynomial $f$ of degree $e\ge0$ in $X$, the list contains $f^{(i)}$ for $0\le i\le e$.
Differentiating this entry $j$ more times for $0\le j\le e-i$ gives $(f^{(i)})^{(j)}=f^{(i+j)}$ by counting differentiations.
This entry is already present since $i+j\le i+(e-i)=e$.

For dimension greater than one project this enlarged list to the preceding variables.
Use the coefficient and determinant tests of \Cref{thm:real-projection}, keeping the coefficient tests also for polynomials constant in $X$.
Process that list in one fewer dimension, stopping at dimension one.
On returning, append the enlarged lower-dimensional list by letting those polynomials ignore the later coordinates.
This retains all lower-level signs without projecting again.

For a fixed entry, every truncation of positive degree $p$ contains all terms through $X^p$, including its nonzero leading term, and no nonzero term of higher degree.
Raising the cutoff across missing powers adds no terms, so there is at most one distinct truncation of that degree.
Test all ordered pairs of entries, allowing equal entries, and all pairs of their positive-degree truncations.
Call each such choice a trial.

This includes every required derivative pair.
For a truncation of degree $p\ge2$, let $c$ be its nonzero leading coefficient in $X$.
The original entry has degree at least $p\ge2$ in $X$ because truncation only removes terms, so its next derivative is on the list.
Indeed, for an initial polynomial of degree $e$ in $X$, the derivative of order $e$ is constant in $X$.
An entry of positive degree therefore has order $i<e$ in this list, counting the polynomial itself as order zero, and $i+1\le e$.

The coefficient $c$ depends only on the preceding variables, so it is constant when we differentiate with respect to $X$.
The term $cX^p$ differentiates to $pcX^{p-1}$ with $pc\ne0$ since $p>0$.
Lower powers contribute only smaller powers or zero, and terms above $p$ in the original polynomial differentiate to powers at least $p$.
Indeed, an integer exponent $k>p$ satisfies $k\ge p+1$, so subtracting one gives $k-1\ge p>p-1$.
Thus the derivative of the truncation is exactly the degree-$(p-1)$ truncation of the next derivative on the list.
For $p=1$ the derivative is constant and no determinant is required.
All projected polynomials have integer coefficients because differentiation multiplies coefficients by integers and determinants use only sums and signed products.

\emph{Size of the projection.}
Consider one projection from dimension $l>1$, starting with $N$ polynomials of degrees at most $E\ge1$ and integer coefficients of magnitude below $2^B$, where $B\ge1$.
Even for a list of constants we can use $E=1$.
Each original contributes itself and at most $E$ derivatives, giving at most $N(E+1)$ polynomials.

Differentiating a fixed number of times subtracts that number from the exponent of $X$ in every surviving monomial.
Unequal exponents of $X$ remain unequal after the same subtraction, and the other exponents do not change.
Thus distinct exponent lists stay distinct and no coefficients have to be added.
Each differentiation multiplies a surviving coefficient by the current exponent of $X$.
The original exponent is at most the sum of all exponents, which is at most $E$ by the degree bound.
Each differentiation lowers the exponent by one, so there are at most $E$ such factors before the term becomes constant in $X$.
At order $r$ their product is at most $E^r\le E^E$ since $0\le r\le E$ and $E\ge1$.
The original magnitude is below $2^B$ by the bit bound.
With multiplier one at order zero, every resulting coefficient has magnitude at most $H=2^B E^E$.

Each polynomial has at most $E+1$ coefficient positions, indexed from zero through $E$.
There are at most $(N(E+1))^2$ ordered pairs.
For each entry a trial chooses a degree in $\{1,\ldots,E\}$, with at most one truncation per degree as shown above.
Each of at most $E$ choices for the first entry admits at most $E$ choices for the second, giving at most $E\cdot E=E^2$ trials per pair.
A trial needs at most $\min\{p,q\}\le E$ determinants.
Indeed the indices run from zero through $\min\{p,q\}-1$, inclusive.
Multiplying the number of polynomials by the positions per polynomial bounds the coefficient count by
$N(E+1)\cdot(E+1)=N(E+1)^2$.
Multiplying the ordered pair count by the trials per pair and determinants per trial gives at most
$(N(E+1))^2 E^2\cdot E=N^2(E+1)^2 E^3$ determinants.
Adding these two bounds gives a projected count of at most
\[
N(E+1)^2+N^2(E+1)^2 E^3 .
\]

Consider one of the determinants of size $j=p+q-2i$.
Since $0\le i<\min\{p,q\}$ and $i,p,q$ are integers, $p-i\ge1$ and $q-i\ge1$.
Adding gives $j=(p-i)+(q-i)\ge1+1=2$.
Also $j\le p+q\le E+E=2E$ since $i\ge0$ and $p,q\le E$.

Each entry is zero or a coefficient polynomial of a truncation.
In a monomial containing $X^t$ as its full power of $X$, removing this factor subtracts $t$ from the exponent sum.
The remaining degree is therefore at most $E-t\le E$ since $t\ge0$.
Each of the $l-1$ preceding variables can have exponent $0,\ldots,E$, giving $E+1$ choices.
Multiplying these counts gives $(E+1)^{l-1}$ exponent vectors before restricting their sum to at most $E$.
This restriction can only remove vectors, so the coefficient polynomial has at most $W=(E+1)^{l-1}$ monomials.
A permutation product uses $j$ entries and hence has degree at most $jE$ by addition of exponents.
Summation only combines coefficients of existing monomials, so it cannot raise the degree.
Multiplication of $j\le2E$ by $E>0$ gives $jE\le2E^2$.
For coefficient tests the degree is at most $E\le E^2\le2E^2$ since $E\ge1$.
Here multiplying $1\le E$ by $E>0$ gives $E\le E^2$, and multiplying $1\le2$ by $E^2>0$ gives $E^2\le2E^2$.

The determinant count in \Cref{sec:preliminaries} gives $j!$ permutations for size $j$.
Each product has at most $W$ choices per entry, hence at most $W^j$ choices of terms.
Each resulting numerical product has magnitude at most $H^j$.
Count a term once for each permutation and choice of one monomial per entry.
Different choices can give the same monomial, in which case their contributions are added in its coefficient.
Each coefficient or partial sum uses a subset of these $j!W^j$ possible terms, and the permutation signs have magnitude one.
By the triangle inequality its magnitude is at most
\[
M_0=j!\cdot W^j H^j .
\]
For a product of $r\le j$ entries the same expansion gives at most $W^r$ terms per coefficient, each of magnitude at most $H^r$.
Thus its coefficients have magnitude at most $W^r H^r\le W^j H^j\le j!W^j H^j$, since $W,H,j!\ge1$.

For $1\le i\le j$ the factors are positive, so multiplying $i\le j$ over these indices gives
$j!=\prod_{i=1}^j i\le\prod_{i=1}^j j=j^j$.
Taking increasing logarithms of these positive quantities and using the power rule gives $\log(j!)\le\log(j^j)=j\log j$.
With $\log H=B+E\log E$, the logarithm rules give
\[
\log M_0=\log(j!)+j\log W+j\log H\le j(\log j+\log W+B+E\log E).
\]

The binary length including the sign is at most $\lfloor\log M_0\rfloor+2$ as in \Cref{sec:preliminaries}, also covering zero since $M_0\ge1$.
With $l$ fixed, the bound $W$ is polynomial in $E$.
For an integer $x\ge1$, a set of $x$ elements has $x$ singletons among its $2^x$ subsets by \Cref{lem:subsets}.
Thus $x\le2^x$, and taking increasing base-two logarithms gives $\log x\le\log(2^x)=x$.
Use $\log x\le x$ for $x=j,W,E$ in the logarithmic estimate.
Replacing $j$ by its upper bound $2E$ in the nonnegative factors gives
\[
\log M_0\le j(j+W+B+E^2)\le2E(2E+W+B+E^2).
\]
Since $W$ is polynomial in $E$, adding two to this bound gives a polynomial length bound in $E,B$.

There are only $l-1$ projections.
Each projection removes one variable, so after $j$ projections the dimension is $l-j$, which reaches one at $j=l-1$.
When we substitute polynomials of degree at most $u$ into a polynomial of degree at most $v$, each monomial becomes a product of at most $v$ factors times a constant.
Its degree is at most $uv$ by addition of exponents, and summing cannot raise this bound.
At each projection substitute the preceding bounds on count, degree and coefficient length into the three new bounds.
The number of substitutions is fixed by $l$, so the product of the degrees of the bounding polynomials is fixed as well.
This controls their degrees as polynomials in the original parameters, while the degree of an individual test can still grow with the initial degree bound.
The retained lists have only $l$ levels, including the original one.
Their polynomial size bounds sum to a polynomial, since addition cannot increase the largest degree.
The last derivative enlargement in dimension one uses the same derivative estimates.

If the initial degree is fixed, each successive degree stays bounded independently of $N,B$ since the degree bound uses only the previous degree.
Now $j,W$ and the number of monomials per entry are bounded in terms of initial degree and dimension.
Each determinant has at most $j!W^j$ expanded terms as above, each requiring at most $j$ multiplications and one addition or subtraction to accumulate it.
Start with the first coefficient and multiply once for each of the remaining $j-1$ factors, with no such multiplication when $j=1$.
Forming a product of $j$ coefficients takes $j-1$ multiplications, leaving one for its sign.
Add the exponent vectors of the factors coordinate by coordinate and accumulate the signed product at the matching vector.
Even a scan of every position takes bounded work per term since the dimension, exponent bounds and number of positions are fixed.
There are at most $E$ determinants per trial.
Thus even direct expansion uses a bounded number of integer operations per trial.

Distributing $2E$ gives the length bound $2E(2E+W+B+E^2)+2=2EB+2E(2E+W+E^2)+2$.
This is $O(B+1)$ since the coefficient of $B$ and the remaining terms are bounded independently of $B$ and $N$ at fixed degree and dimension.

Choose a constant $C\ge1$ large enough for all $l-1$ projections, so a length bound $B$ gives a next bound $B'\le C(B+1)$.
Then $B'+1\le C(B+1)+1\le(C+1)(B+1)$ since $B+1\ge1$.
Each projection therefore multiplies the bound on length plus one by at most $C+1$.
After $l-1$ projections the bound is at most $(C+1)^{l-1}(B+1)=O(B+1)$ for the initial $B$, since $l$ and $C$ are fixed.

In a trial, each determinant has order $j\le2E$, so it has at most $(2E)^2$ entries of at most $W$ coefficients each.
Thus at most $E(2E)^2W$ coefficient fields are needed per trial since there are at most $E$ determinants.
This count is bounded for fixed initial degree and dimension, so reading the fields once located takes $O(B+1)$ bit time.
This is covered by $O((B+1)^2)$ since $B+1\ge1$.
The bounded number of operations costs $O(1)\cdot O((B+1)^2)=O((B+1)^2)$ bit steps by \Cref{lem:signed-tm-arith}.
Including the reads therefore still costs $O((B+1)^2)$ bit steps per trial.

At each projection we have at most $(N(E+1))^2$ ordered pairs and at most $E^2$ trials per pair, giving at most $(N(E+1))^2E^2$ trials.
Here $E$ stays bounded, and $N$ is polynomial in the initial list length by the projection bounds above.
Summing over the fixed number of projections therefore gives a polynomial trial count.
We use this time estimate only for fixed initial degree.

\emph{Starting the cells on the line.}
In dimension one include the successive derivatives as above.
Take the distinct real roots of all nonconstant polynomials on this list as point cells.
Each root gives just one point even if repeated.
The other cells are the open intervals between consecutive roots and the two outer rays.
With no roots take the whole line, also for an empty list.

Points cannot be separated, and the intervals and rays are connected by \Cref{sec:preliminaries}.
Each polynomial is continuous by the rules for finite sums and products of coordinates and constants in \Cref{thm:compact-facts}.
On an interval cell its image is connected by the same theorem and is therefore an interval in $\R$.
For a nonconstant polynomial this image omits zero because we used every real root as a point cell.
An interval containing a negative and a positive value would contain zero between them.
Thus the sign is constant throughout the cell.
Signs on points and signs of constant polynomials are fixed directly.

\emph{Lifting over a base.}
Now take one nonempty connected base cell on which all projected signs are fixed.
The cylinder over this base is its product with $\R$, allowing every real value of $X$ at each base point.
For every polynomial on the list before projection, the projected signs include every coefficient sign in $X$.
If these signs are all zero, then at each base point every term in the last variable has the form $0\cdot X^j=0$.
Thus the specialization vanishes throughout the cylinder over this base.
Otherwise its degree is fixed by the highest nonzero coefficient.
In degree zero the constant coefficient sign alone determines its sign throughout the cylinder.

Keep the entries of positive specialized degree.
One copy of each identical polynomial suffices since all copies have the same roots and signs throughout the base.
If this sublist is empty, no retained polynomial has a root.
The discarded zero and constant specializations already have fixed signs, so we take the whole line in each fiber.
Otherwise, if any retained entry has leading coefficients in $X$ that vanish on the base, truncate it at the highest surviving power.
Every deleted term specializes to $0\cdot X^i=0$ for its exponent $i$, so this leaves the specialization unchanged on every fiber of the base.
Each resulting (possibly truncated) entry is an integer polynomial in at least two variables whose degree in $X$ equals its positive specialized degree throughout the base, so it neither drops degree nor vanishes identically in any fiber of this base.
We included all positive-degree truncations in the pair tests, including pairs from the same entry.
For each such truncation of degree at least two we also included the pair with its derivative, since its derivative is the corresponding truncation of the next derivative.
In degree one the derivative is constant and there is no determinant to test.
Every test for this truncated sublist is therefore among our projected tests, because each uses just one entry or a pair, and all those tests have constant signs on the base.

Applying \Cref{thm:real-projection} to this sublist therefore gives continuous ordered real roots and constant signs on the sections and sectors.
If there are no real roots there are no sections.
Otherwise each such function $a$ gives a section by the map $x\mapsto(x,a(x))$.
Its first coordinates are those of the identity on the base, continuous by \Cref{sec:preliminaries}, and the last is the continuous root $a$.
All coordinates are continuous, so the map is continuous by \Cref{sec:preliminaries}.
The section is its image of the connected base and hence connected by the connected-image property there.

\emph{Connecting the sectors.}
Inside a sector choose a height above each base point.
For finite endpoints $a<b$ take $(a+b)/2$.
Writing both differences over denominator two gives
\[
(a+b)/2-a=(a+b-2a)/2=(b-a)/2=(2b-a-b)/2=b-(a+b)/2>0
\]
since $b>a$.
Take $a+1$ on $(a,\infty)$ and $b-1$ on $(-\infty,b)$, one unit inside the ray.
On the whole line take zero.
These choices are continuous by \Cref{sec:preliminaries} since they use sums and constant multiples of continuous endpoints or are constant.
Their graph is connected by the same continuous-image argument as for a section.

At a fixed base point $x$, the map $t\mapsto(x,t)$ has only constant coordinates and the identity coordinate.
It is continuous by \Cref{thm:compact-facts}, so its image of the connected interval of heights is connected.
This vertical interval meets the graph at the chosen height.
The union of each such interval with the graph is connected by \Cref{thm:compact-facts} since they meet.
All these unions contain the graph, which is nonempty since the base is nonempty.
The graph lies in the sector.
The vertical intervals cover the sector since each point belongs to the interval over its base point.
Their union with the graph is therefore the sector, so the same theorem gives connectedness.

Over each base point the ordered roots and intervening intervals partition the line, and the bases themselves are disjoint and cover the preceding coordinates by induction.
Thus the lifted cells also form a partition.
The projection theorem gives the signs for the sublist of positive specialized degree, and the coefficient signs cover every omitted entry.
The retained lower-level polynomials have constant signs on the base and ignore the new coordinate.
Thus every enlarged sign is constant on each lifted cell.

\emph{Cell count.}
Treat dimension one as a lift from the single empty tuple.
At any lift using $N'$ polynomials of degrees at most $E'$, fixing the earlier coordinates at real values gives real univariate polynomials.
Each nonconstant specialization has degree at least one and at most $E'$, since evaluating coefficients cannot introduce a higher power of the last variable.
By \Cref{thm:real-root-count} it has at most as many distinct real roots as its degree, hence at most $E'$.
Skip zero and constant specializations.
Summing over the list counts every root in the union at least once, so the union has size $R\le N'E'$.
The count stays fixed on the base.
Indeed the ordered root functions above give one value each at every base point, with no coincidences or other roots.
In dimension one the base has just one point.

When $R\ge1$, number the roots in increasing order.
Each bounded sector lies between roots $i$ and $i+1$ for exactly one $1\le i\le R-1$, with no such index for $R=1$.
For $R\ge1$ there are $R$ sections, $R-1$ bounded sectors and two rays, giving
$R+(R-1)+2=2R+1$ cells over that base.
For $R=0$ the whole line gives one sector, again $2R+1$ cells.

Let $N_i,E_i$ bound the list length and degree on axis $i$ of a construction in $l$ dimensions.
Each base has at most $2N_iE_i+1$ children at that lift.
Multiplying from the one starting cell gives at most
$\prod_{i=1}^l(2N_iE_i+1)$ cells.
This is polynomial by the projection bounds since $l$ is fixed.

\emph{Distinguishing cells by signs.}
Fix a fiber.
Specializing the earlier variables commutes with differentiation in $X$.
Indeed a term $cX^j$ with $j\ge1$ and specialized coefficient $c_*$ gives $jc_*X^{j-1}$ in either order, and a constant in $X$ gives zero.
Applying this term by term at each order gives all derivatives of the specialized polynomial on the list.
A degree drop only shortens the required list, since every higher power then has coefficient zero.
Each nonconstant specialization is real and univariate, so \Cref{lem:thom-signs} applied to its antiderivative as above makes the joint sign condition for this polynomial and its derivatives an interval.
Constant specializations, including all retained lower-level polynomials, give the whole line or the empty set for a prescribed sign.

The common sign condition is the intersection of these intervals.
If two points belong to it, every point between them belongs to every interval and thus to the intersection.
With no tests the entire line satisfies the condition.
Hence any sign vector shared by two points also holds everywhere between them.

Take points $a<b$ in different cells of a fiber.
The closed interval $[a,b]$ contains a root of a nonconstant specialization.
Indeed, if either cell is a point, that endpoint is a root.
Otherwise the two open intervals are separated by at least one root.
If the points had the same sign vector, that vector would hold on $[a,b]$, including at the root.
The sign of its polynomial would therefore be zero throughout $[a,b]$.
For integers $j\ge2$ we have $0<(b-a)/j<b-a$ since $b-a>0$.
Adding $a$ gives $a<a+(b-a)/j<a+(b-a)=b$.
The offsets strictly decrease as $j$ increases because their positive numerator is fixed.
Indeed $0<j<j+1$ gives $1/(j+1)<1/j$ by taking reciprocals, and multiplication by $b-a>0$ gives $(b-a)/(j+1)<(b-a)/j$.
Thus $a+(b-a)/j$ gives infinitely many distinct roots in $(a,b)$, contradicting the finite root count.

This argument distinguishes the cells in dimension one.
At each later lift, cells over different bases are distinguished by the retained base signs by induction.
Over a common base choose any base point.
Every section supplies a root there and every sector contains the height chosen above, so every lifted cell meets that fiber.
The signs distinguish the cells on this fiber and are constant throughout each cell.
This proves the distinction in every dimension.

\emph{Describing samples.}
Now fix the input degree bound $D$.
By the projection bounds choose an integer $E_*\ge1$ bounding all degrees at every level, depending only on $D$ and the dimension.
At each lift name a finite endpoint by one polynomial that vanishes there and its index among that polynomial's distinct real roots, starting with index one.
Use only polynomials that are nonconstant on the fiber.

For a specialized polynomial $f$, specify a list of $j\ge1$ distinct real roots by the first-order logic condition (built from polynomial comparisons, Boolean connectives, and real quantifiers)
\[
\begin{gathered}
r_1<\cdots<r_j,\qquad f(r_i)=0\text{ for every }1\le i\le j,\\
\text{for every real }x,\text{ if }f(x)=0\text{ then }x=r_i\text{ for some }i\in[j].
\end{gathered}
\]
For $j=1$ there are no order inequalities.
The implication says that either $f(x)\ne0$ or $x$ equals a listed value.
A zero specialization has every real number as a root.
For $j\ge1$, adding one to the largest listed root gives another root $r_j+1>r_j$, outside the list.
A nonzero constant has no root, so it cannot supply an endpoint either.

By the root count, the index $i$ is at most $E_*$.
For this index try all list lengths $j$ with $i\le j\le E_*$.
The equations and strict order list distinct roots and the universal condition includes all roots.
Thus the length must equal the number of distinct real roots.
Increasing order fixes every entry since each must be the least root not yet listed.
In particular $r_i$ is determined by the earlier coordinates whenever the test succeeds.

Use $x=r_i$ for a section and $2x=r_i+r'_{i'}$ for the midpoint between consecutive roots from two lists, allowing the same polynomial in both lists.
Dividing the latter equation by $2\ne0$ forces $x=(r_i+r'_{i'})/2$.
For a ray use $x=r_i+1$ above a lower endpoint or $x=r_i-1$ below an upper endpoint.
For the full line use $x=0$.
These equations have integer coefficients and each determines one value of $x$ once its named roots are known.

\emph{Finding the samples.}
Checking that two endpoints are consecutive might involve the whole list.
Instead try every pair of named endpoints for a midpoint, each endpoint with either unit offset, every endpoint itself and zero.
Start at the empty tuple and enumerate these choices one coordinate at a time.
If a base cell already has a sample, these choices above it include the specified point in every section and sector, since we try the actual root indices and list lengths.
By induction every cell receives a point.
Any extra successful choice gives a point in some existing cell since the cells partition the space.
Each successful sequence determines only one point.
Indeed the empty prefix is unique, and once the preceding coordinates are fixed, each named root and hence the next coordinate is unique.

For lift $i$ there are at most $A_i=N_i E_*^2$ endpoint choices, allowing $N_i$ polynomials, at most $E_*$ indices and at most $E_*$ list lengths per index.
The choices for that coordinate number at most
\[
A_i^2+2A_i+A_i+1=A_i^2+3A_i+1 ,
\]
counting pairs, offsets, single endpoints and zero.
The $N_i$ are polynomial in $n+1$ for fixed dimension and degree by the projection counts.
Hence the product of these bounds over the fixed $l$ coordinates is $(n+1)^{O(1)}$.
An empty list still allows zero at each coordinate.

For each sequence form the conjunction of its list conditions and coordinate equations.
Use fresh variables for each root list and quantify the auxiliary roots existentially, leaving the point coordinates free.
This is the formula we retain for a sample.
To test existence, quantify the point coordinates existentially too.
For a successful sequence test the sign of one enlarged polynomial at a time by adding its comparison with zero before quantifying the point coordinates.
Since the point is unique, these separate tests describe the same point.

A midpoint uses two endpoint lists, even if both come from the same polynomial.
A single endpoint or its unit offset uses one list, and the choice of zero alone uses none.
Thus each coordinate uses at most two lists of length at most $E_*$.
A list of length $j\ge1$ uses $j\le E_*$ root equations, $j-1\le E_*-1$ adjacent order inequalities and one universal test with $j\le E_*$ alternatives.
With at most two lists per coordinate, $l$ coordinates use at most $2l$ lists.
Each uses at most $E_*$ root variables and one universal variable, so together they need at most $2l(E_*+1)$ variables in addition to the $l$ coordinates.
Keep the earlier coordinates as variables and rename the last variable in each polynomial test for roots.
The new variable has the old exponent in every monomial, so the sum of exponents and hence the degree are unchanged.
The coordinate equations are linear and the extra sign test also has degree at most $E_*$.
Thus each formula has bounded size apart from coefficient lengths.
Indeed, with $q$ variables and degree at most $E_*$ the projection count above gives at most $(E_*+1)^q$ monomial positions, choosing each exponent from zero through $E_*$.
Both $q$ and $E_*$ are bounded independently of the input list length.
We insert the actual polynomials at these positions, so no index into the original list is needed in the formula.

Name the variables in order of introduction, using separate names for distinct variables.
The bound on their number fixes a finite list of names.
With coefficients replaced by slots, each formula now uses a bounded number of symbols from a fixed finite alphabet.
For each allowed length there are finitely many strings since each position has finitely many choices.
Thus only finitely many shapes occur, all using integer polynomial comparisons, Boolean operations and real quantifiers.

Eliminate the quantifiers once per shape by \Cref{lem:fixed-qe-eval}.
Recall from \emph{Size of the projection} that at a level with degree bound $E$ and coefficient bit length at most $B$, the derivative-coefficient bound $H$ satisfies $\log H=B+E\log E$, adding only a bounded term for bounded $E$; enlarge the per-projection constant $C$ from that step (where $B'\le C(B+1)$) to cover the derivative lists at every level, including dimension one.
Applying the factor $C+1$ for the $l-1$ projections and once more for the final derivatives bounds each length plus one by $(C+1)^l(B+1)$, whose square is $(C+1)^{2l}(B+1)^2$ by the power rules.
The fixed-shape calculation therefore gives $O((B+1)^2)$ bit operations per test, with the absolute exponent two.

Let $Q$ be the number of sequences and $M$ the enlarged list length.
There are at most $Q(1+3M)$ tests, allowing one existence test and three possible signs per polynomial.
Both $Q$ and $M$ are polynomial in $n+1$.
Group equal sign vectors by pairwise comparison, keeping one defining formula per vector.
At most $Q^2$ pairs each need at most $M$ sign comparisons.
Before accounting for list access, these tests and comparisons thus cost
\[
O\left(Q(1+3M)(B+1)^2+Q^2M\right)
\]
bit operations, since each sign comparison takes constant time.

Each index is at most its list length, hence at most $C(n+1)^b$ for fixed $C\ge1$ and $b\ge0$.
For a positive index, the binary length formula of \Cref{sec:preliminaries} gives at most
$\log(C(n+1)^b)+1=\log C+b\log(n+1)+1$
magnitude bits.
Zero needs one, so the bound is $O(1+\log(n+1))$ even for $n=0$.

Each formula test reads a bounded number of records, since its fixed shape has boundedly many coefficient slots.
Perform its arithmetic on local copies, and read two signs per sign comparison.
Thus the $Q(1+3M)$ test bound and $Q^2M$ comparison bound give $O(Q(1+3M)+2Q^2M)$ record requests for these operations.

Include the requests used to build the enlarged lists as well.
Let $T_0$ count all projection trials.
At fixed degree and dimension each trial reads a bounded number of coefficient fields and produces only a bounded number of determinants of bounded degree.
Thus reading the fields and storing the results take $O(1)$ requests per trial, or $O(T_0)$ in all.
The coefficient and derivative lists also require only a bounded number of requests per polynomial, since the number of coefficients and derivative orders is bounded.
Writing $M_*$ for the total number of polynomials across the fixed number of levels, these requests total $O(M_*)$.
Computing each derivative multiplies boundedly many $O(B+1)$-bit coefficients by integer exponents at most $E=O(1)$, costing $O((B+1)^2)$ bit operations per polynomial by \Cref{lem:signed-tm-arith} and hence $O(M_*(B+1)^2)$ bit operations across all $M_*=(n+1)^{O(1)}$ polynomials (absorbed into $(n+1)^{O(1)}(B+1)^2$).
Adding the three bounds gives $O(T_0+M_*+Q(1+3M)+2Q^2M)$ requests, polynomial in $n+1$ by the trial, list and test bounds.

Store one sign per record in a sign vector and one polynomial per record in a projected list.
To retrieve an indexed record, scan the list to that position and rewind.
Count the forward and return crossings of each record together as one visit.
For $a$ list accesses and at most $s$ records per scan there are at most $as$ visits, one per record per scan.
Both factors are polynomial in $n+1$ by the test, comparison and list bounds, so their product is too.
Each sign has constant length, and each stored polynomial or sample formula has boundedly many coefficients of length $O(B+1)$.
The row-count bound $m<2^m$ from the preliminaries with $m=n+1\ge1$ gives $\log(n+1)<n+1$ by taking logarithms.
Thus scanning an index costs polynomial time in $n+1$.

Copying a sign, polynomial or sample formula costs $O(B+1)$ per visit.
If $P(n+1)$ bounds the index cost and $C(B+1)$ bounds copying, then each visit costs at most
$P(n+1)+C(B+1)\le(P(n+1)+C)(B+1)$ since $P(n+1)\ge0$ and $B+1\ge1$.
Multiplying by the visit count gives $(n+1)^{O(1)}(B+1)$ up to a constant, absorbed by $(n+1)^{O(1)}(B+1)^2$ since $B+1\ge1$.
Thus the total time, including reading and writing, is $(n+1)^{O(1)}(B+1)^2$ up to a constant depending on dimension and degree.
Each cell received a point and has one constant sign vector, distinct from every other cell's vector.
Keeping one formula per vector therefore leaves exactly one sample per cell.
\end{proof}

\subsection{Subdividing Parameter Space}
\label{subsec:partition}

A polynomial test conflicts on a set if it takes both a strictly positive and a strictly negative value there.
We will cover parameter space by closed sets with few conflicts, counting repeated tests separately.
On a connected set the image of a continuous real test is a connected subset of $\R$, hence an interval by \Cref{thm:compact-facts}.
If the test takes both strict signs, this interval contains zero, so the test vanishes somewhere.
We use this observation to count tests that change sign on a component left after removing a polynomial zero set.
To count those sign-changing tests using the hypersurface case of the partitioning theorem below, we work with irreducible factors over the complex numbers and their real zero sets.
A complex number $z=a+b\mathrm i$ has real part $a\in\R$ and imaginary part $b\in\R$, with $\mathrm i^2=-1$; write $\mathbb C$ for the set of complex numbers.
Write $Z(F)$ for the set of real zeros of a polynomial $F$, even when its coefficients are complex.
An irreducible polynomial over $\mathbb C$ is a nonconstant polynomial with no factorization into two nonconstant complex polynomials.
The zero set of such a polynomial in complex coordinates is called a hypersurface.
This hypersurface is the complex variety we use below.
For a polynomial in $n$ variables, the next theorem gives that this complex hypersurface has dimension $n-1$.
We need no dimension for the set of real zeros.

\begin{theorem}[Partitioning hypersurfaces]
\leavevmode\phantomsection\label{thm:partition-import}%
Fix positive integers $n$ and $b$.
Every nonconstant polynomial in $n$ variables over $\mathbb C$ is a nonzero constant times a product of irreducible polynomials.
A product of two nonzero polynomials is nonzero and its total degree is the sum of their total degrees~\cite[p.~18 and Theorem~1.14]{Milne12}.
The complex hypersurface of an irreducible polynomial has dimension $n-1$~\cite[Example~2.20 and Proposition~2.25]{Milne12}.

Let $\Gamma$ be a finite set of nonempty sets $Z(F)$ in $\R^n$ with $F$ irreducible over $\mathbb C$ of degree at most $b$.
There are positive constants $C_{n,b}$ and $C_n$ depending only on their subscripts with the following properties.
For each integer $D\ge1$ there is a nonzero real polynomial $Q$ of degree at most $D$ such that every connected component of $\R^n\setminus Z(Q)$ meets at most $C_{n,b}|\Gamma|/D$ members of $\Gamma$.
This is the hypersurface case of Guth~\cite[Theorem~0.3]{Guth15}.
For every integer $D\ge1$ and every nonzero real polynomial $Q$ of degree at most $D$, the number of components is at most $C_nD^n$.
Solymosi and Tao~\cite[Appendix~A, Theorem~A.1]{SolymosiT12} prove this form of the classical Oleinik--Petrovsky--Milnor--Thom bound.
For any nonzero real polynomial $Q$ in $n$ variables, $\R^n\setminus Z(Q)$ is open and dense~\cite[Theorem~3.7]{ODunlaing03}.
\end{theorem}

For each distinct set in $\Gamma$ choose one of its defining irreducible polynomials $F$.
If two chosen complex hypersurfaces were equal, intersecting each with $\R^n$ would give the same real set.
Thus distinct members of $\Gamma$ give distinct complex hypersurfaces.
In the convention of Solymosi and Tao~\cite[Section~4, Definition~4.1 and p.~12]{SolymosiT12}, the real points of this complex hypersurface are associated with a variety of complex dimension $r=n-1$.

Write $F=U+\mathrm i V$ by taking real and imaginary parts of every coefficient.
For coefficients $a_j+\mathrm i b_j$ and corresponding monomials $M_j$, distribution over the terms of $F$ gives
\[
F(x)=\sum_j(a_j+\mathrm i b_j)M_j(x)=\sum_j a_j M_j(x)+\mathrm i\sum_j b_j M_j(x)=U(x)+\mathrm i V(x).
\]
For real $x$, both $U(x)$ and $V(x)$ are real.
Since the real and imaginary parts of zero are both zero and together determine the number, $F(x)=0$ holds exactly when $U(x)=V(x)=0$.
Taking coefficient parts introduces no new monomials.
Thus every member of the finite family of nonempty sets has at most two real equations of degree at most $b$.
These two equations test membership on real inputs only.
The associated complex variety remains the hypersurface defined by the single equation $F=0$, as in the convention cited above.

With $n,b$ fixed and the equation count bounded by two, the constant in Guth's theorem can depend just on $n,b$.
For integer $D\ge1$, the dimension factor in its intersection bound is
\[
D^{r-n}=D^{(n-1)-n}=D^{-1}=\frac1D ,
\]
since the two copies of $n$ cancel and $D>0$.
This uses the associated complex dimension even if the real zero set has smaller dimension.

To find the partition deterministically we will approximate conflict frequencies over finite probability spaces (\Cref{def:finite-probability} in \Cref{subsec:tools}).

The two searches use different dimensions.
In the next lemma and its proof, $h$ denotes the dimension for a single subdivision.
We use the lemma for the hidden parameters when their dimension is positive (page~\pageref{loc:hidden-search}) and for the joint search (page~\pageref{loc:full-search}).

\begin{lemma}[One subdivision]
\leavevmode\phantomsection\label{loc:subdivision}%
Fix a graph $G$ and positive integers $h,b$ depending only on $G$.
Let $R\ge2$ be a sufficiently large integer fixed in terms of $G$.
Let $m$ and $\tau$ be the sample size and input bit length, with $1\le m\le\tau$.
Consider a list of $u\ge1$ integer polynomial tests $f_1,\ldots,f_u\in\Z[x_1,\ldots,x_h]$ of total degree at most $b$, counting every occurrence separately.
Assume $u=O_G(m)$ and coefficient lengths of $O_G(\tau)$ bits.
There is a deterministic algorithm that covers $\R^h$ by closed semialgebraic sets $S_1,\ldots,S_M\subseteq\R^h$ with $M\le R^{h+1}$ and $\bigcup_{r=1}^M S_r=\R^h$ such that for each $r\in[M]$, the conflict subset
\[
I_r=\{i\in[u]:\text{there exist }x^+,x^-\in S_r\text{ with }f_i(x^+)>0\text{ and }f_i(x^-)<0\}
\]
satisfies $|I_r|\le u/R$.
It describes each $S_r$ by a Boolean combination of integer polynomial comparisons whose number and degrees are bounded in terms of $G$ alone and whose coefficients have $O_G(\tau)$ bits.
For each $r\in[M]$ the algorithm lists $I_r$ and outputs, for every $i\in[u]\setminus I_r$, a sign $\sigma_{r,i}\in\{-1,1\}$ such that $\sigma_{r,i}f_i(x)\ge0$ for all $x\in S_r$.
It takes $O_G\left((\log(2m))^{O_G(1)}\tau^{O(1)}\right)$ bit operations with an absolute bit exponent.
\end{lemma}

\begin{proof}

The proof has three steps.
We show that a cover exists, give a procedure for enumerating conflict patterns and construct a short list that approximates the conflict fractions.
We can then choose the cover on this list and scan the original tests for conflicts and weak signs.

\emph{Step 1. Existence of a cover.}
We first prove existence with at most $u/(3R)$ conflicts per set.
This leaves room for an error of $1/(3R)$ in the conflict fraction during the construction, since
$1/(3R)+1/(3R)=2/(3R)\le3/(3R)=1/R$ by $2\le3$ and $R>0$.
Let $D\ge1$ be an integer to be chosen.
We will use \Cref{thm:partition-import} with $n=h$.
It counts distinct sets, although Agarwal, Aronov, Ezra, and Zahl~\cite[full version, remark~(i) after Proposition~2.5]{AgarwalAEZ21} also discuss multisets.
To count repetitions we use separate shifts and pass to a limit.

A constant test cannot take both strict signs on any subset.
Leave such occurrences unchanged and count them in $u$.

\emph{Separating the occurrences.}
Given $\varepsilon>0$, process the nonconstant occurrences in order.
For the current polynomial $f$ choose a shift as follows.
Each earlier occurrence has supplied finitely many nonempty real zero sets, at most $b$ as shown below.
From each such set take a representative point $y$ and exclude the value $f(y)$ when choosing the shift $\eta$.
Indeed, $f(y)-\eta=0$ would be equivalent to $\eta=f(y)$.

For integers $2\le j\le bu+2$ both endpoints count, giving $(bu+2)-2+1=bu+1$ choices of $j$.
Consider the corresponding $bu+1$ values $\varepsilon/j$.
They are distinct since the numerator is positive and increasing the denominator strictly decreases the quotient.
At most $bu$ values are excluded since there are at most $u$ earlier occurrences with at most $b$ sets each.
Subtracting the maximum number of exclusions leaves at least $(bu+1)-bu=1$ choice.
Choose any remaining value $\eta$.
Since $j\ge2$ and $\varepsilon>0$, the same decrease gives $0<\eta=\varepsilon/j\le\varepsilon/2<\varepsilon$.
Only the constant coefficient changes, so $f-\eta$ is still nonconstant of degree at most $b$.

Apply \Cref{thm:partition-import} to factor $f-\eta$ over $\mathbb C$ in the $h\ge1$ coordinates.
The nonzero constant has degree zero.
Adding the degree of each successive factor gives the total degree, since every partial product is nonzero by the same theorem.
Each irreducible factor is nonconstant and contributes at least one.
Thus the number of factors, counting repetitions, is at most $\deg(f-\eta)\le b$.
Retain their nonempty real zero sets, keeping one copy of each distinct set for this occurrence.
If a retained set equaled an earlier set, the earlier representative $y$ would lie on the new factor.
The factorization of $f-\eta$ would then contain a zero factor at $y$.
Its vanishing would give $f(y)-\eta=0$, contrary to the exclusion of $f(y)$.
This argument also separates different occurrences of the same original test.

\emph{Counting the shifted conflicts.}
The resulting family $\Gamma$ is a finite set of distinct nonempty real zero sets in $\R^h$.
Each is defined by a complex irreducible polynomial of degree at most $b$ since its degree is one term of the sum above.
There are at most $u$ processed occurrences with at most $b$ factors each, so $|\Gamma|\le bu$.
Thus \Cref{thm:partition-import} applies with positive integers $h,b$ and integer $D\ge1$.
It gives a nonzero real partition polynomial of degree at most $D$.
For an empty family use the constant one, which has degree zero and meets the required bound since every component meets zero members of the family.

Take any connected component of the complement of the partition zero set.
A shifted test conflicting there has a zero in that component by continuity and the sign argument above.
At such a zero $x$, write the factorization of the shifted test as $f-\eta=C\prod_{i=1}^q F_i$ with $C\ne0$ and $q\ge1$.
Substituting the coordinates of $x$ into each factor gives
\[
0=f(x)-\eta=C\prod_{i=1}^q F_i(x),
\]
since substitution in a product multiplies the substituted values.
Suppose every $F_i(x)$ is nonzero.
Start with $C\ne0$ and multiply successively by $F_1(x),\ldots,F_q(x)$.
Each step multiplies two nonzero constant polynomials, so the product remains nonzero by \Cref{thm:partition-import}.
This contradicts the displayed equality.
Thus at least one irreducible factor vanishes there.
Its real zero set is therefore nonempty and has a representative in $\Gamma$.
If several factors gave this set, the retained copy contains the same vanishing point and thus still meets the component.

For each conflicting occurrence choose just one such set meeting the component.
No two occurrences can receive the same set by the shift exclusions.
Thus the conflict count is bounded by the number of members meeting the component, at most
\[
C_{h,b}|\Gamma|/D\le C_{h,b}bu/D
\]
by \Cref{thm:partition-import} and $|\Gamma|\le bu$, since $C_{h,b}/D>0$.

\emph{Removing the shifts.}
Repeat the construction for $\varepsilon=1/j$ at each positive integer $j$.
Every shift has absolute value below $1/j$, including the zero shifts on ignored tests.
Use the same list of all monomials of degree at most $D$ for every partition polynomial, inserting zero coefficients where necessary.
The list has length $N$ with $1\le N\le(D+1)^h$ since it includes the constant monomial and each exponent lies between zero and $D$.

At each $j$ let $c$ be the coefficient vector.
If all coefficients vanished, the polynomial would be zero, so $c_i\ne0$ for some $i$.
The other squares are nonnegative, giving $\|c\|_2^2=\sum_t c_t^2\ge c_i^2>0$ and hence $\|c\|_2>0$.
Divide by this norm to obtain the normalized polynomial $Q_j$.
A value divided by a positive scalar vanishes exactly when the original value does.
Thus the zero set is unchanged, so its complement has the same components meeting the same members of $\Gamma$ for this $j$.
Each squared quotient is $c_i^2/\|c\|_2^2$ by the power rule.
Factoring the common reciprocal out of the sum gives the squared Euclidean norm of the new coefficient vector
\[
\sum_{i=1}^N(c_i/\|c\|_2)^2
=\frac{\sum_i c_i^2}{\|c\|_2^2}
=\frac{\|c\|_2^2}{\|c\|_2^2}=1 .
\]
Taking the nonnegative square root gives length $\sqrt{1}=1$, so the vector lies on the unit sphere.

Each point of the unit sphere in $\R^N$ has distance $1<2$ from zero, so the sphere lies in the ball of radius two about zero.
Squared length is continuous by \Cref{thm:compact-facts} since it is a sum of squares of coordinates.
For $x\ne1$ the ball of radius $|x-1|>0$ about $x$ excludes $1$, whose distance from $x$ equals the radius.
Thus the complement of $[1,1]=\{1\}$ is open.
Since length is nonnegative, $\|x\|_2^2=1$ exactly when $\|x\|_2=\sqrt1=1$.
Thus the sphere is the preimage of $[1,1]$ under squared length, so the same theorem makes it closed.
Being closed and bounded in this fixed finite-dimensional space, it is compact.

By \Cref{thm:compact-facts} a subsequence of normalized coefficient vectors converges to a vector on the sphere.
This vector defines a real polynomial $Q$ of degree at most $D$ in the common monomial list.
Its coefficient vector has squared length one by membership in the sphere, so at least one coefficient is nonzero.
Otherwise its squared length would be a sum of zeros and equal zero, contradicting one.
The listed monomials are distinct, so no other term can cancel that coefficient and $Q$ is nonzero.
Along the subsequence the first index is at least one and each successive index increases by at least one.
Thus the $t$-th index is at least $1+(t-1)=t$, so $j$ still tends to infinity.
For each $\varepsilon>0$, taking $t\ge\lfloor1/\varepsilon\rfloor+1$ gives $j\ge t\ge\lfloor1/\varepsilon\rfloor+1>1/\varepsilon$ by the floor inequality.
For any $\varepsilon>0$ we eventually have $j>1/\varepsilon$, so every shift has magnitude at most $1/j<\varepsilon$.
Thus all the shifts tend to zero.

\emph{Keeping witnesses together in the limit.}
Fix a component $C$ of $\R^h\setminus Z(Q)$ with at least one original conflict.
For each conflicting occurrence take two points of $C$ where its test has opposite strict signs.
These give at most $2u$ witnesses.
Indeed if $u_C$ of the $u$ occurrences conflict, counting both points of each pair gives $2u_C\le2u$ since $u_C\le u$, even before removing duplicates.
Choose one witness $x_0$ as a common starting point.
We need a compact connected subset of $C$ containing every witness.

The polynomial $Q$ is real and nonzero in $h\ge1$ variables.
Thus $\R^h\setminus Z(Q)$ is open by \Cref{thm:partition-import}, so its component $C$ is open by \Cref{thm:compact-facts}.

The open set $C$ is connected and contains $x_0$.
For each witness distinct from $x_0$, take an arc in $C$ containing it and $x_0$ by \Cref{thm:compact-facts}.
Include the singleton $\{x_0\}$, the constant image of $[0,1]$.
Each of these sets is a continuous image of a closed bounded interval.
By \Cref{thm:compact-facts} such an interval is compact and connected, so its image is compact and connected too.
Their union $K$ is connected because they share $x_0$.
Starting with the singleton, each union with the next arc preserves compactness by the two-set rule in that theorem.
There are at most $2u$ witnesses, so this gives a nonempty compact $K\subseteq C$ containing them all.

Polynomials and their absolute values are continuous by the rules of \Cref{sec:preliminaries}.
Hence $|Q|$ attains a minimum $\mu$ on the nonempty compact set $K$ by \Cref{thm:compact-facts}.
Since $K\subseteq C$ avoids $Z(Q)$, the value at the minimizing point is positive, so $\mu>0$.
Write $M_1,\ldots,M_N$ for the common list of monomials.
For $x\in K$, set $M(x)=(M_1(x),\ldots,M_N(x))$.
The squared length $\|M(x)\|_2^2$ is a polynomial since it is a sum of squares of monomials.
This polynomial is continuous, so it attains a maximum on the nonempty compact set $K$ by \Cref{thm:compact-facts}.
The constant monomial contributes one and all other squares are nonnegative, so this maximum is at least one.
Write $W$ for its positive square root.
Taking square roots gives $\|M(x)\|_2\le W$ throughout $K$.

In the common monomial order let $v_j$ and $v$ be the coefficient vectors of $Q_j$ and $Q$, respectively.
Subtracting and factoring each common monomial gives
\[
Q_j(x)-Q(x)=\sum_{i=1}^N((v_j)_i-(v)_i)M_i(x)=(v_j-v)\cdot M(x)
\]
by the definition of the dot product.

Along our subsequence, convergence gives $\|v_j-v\|_2<\mu/W$ for all sufficiently large $j$ since $\mu/W>0$.
For any such $j$, suppose $Q_j(x)=0$ at some $x\in K$.
The bounds on $K$ give
\[
\begin{aligned}
\mu &\le |Q(x)|=|Q_j(x)-Q(x)|=|(v_j-v)\cdot M(x)|\\
&\le \|v_j-v\|_2\|M(x)\|_2
\le \|v_j-v\|_2 W<(\mu/W)W=\mu .
\end{aligned}
\]
The first line uses the minimum, $|0-Q(x)|=|Q(x)|$ and subtraction of the two monomial expansions.
The second applies Cauchy--Schwarz from \Cref{thm:linear-facts} to real vectors of the same dimension $N\ge1$.
Since $\|v_j-v\|_2\ge0$, we can replace $\|M(x)\|_2$ by its upper bound $W$.
Multiplying the strict distance bound by $W>0$ preserves it and allows us to cancel $W$.
This contradiction rules out every zero of $Q_j$ on $K$.
Thus $K$ is a connected subset of $\R^h\setminus Z(Q_j)$ containing $x_0$.
By \Cref{thm:compact-facts} it lies in the component of $x_0$ there.
In particular all the witnesses lie in this same component.

Write $\nu_*$ for the smallest absolute value of the original tests at their respective witness pairs.
This is positive since the list is finite and nonempty and each chosen sign is strict.
Choose a subsequence index $j$ late enough for the estimate on $K$ and with $j>1/\nu_*$.
This is possible because the subsequence indices are unbounded, so one can exceed both $1/\nu_*$ and the threshold for the estimate on $K$.
Then every shift has absolute value below $1/j<\nu_*$.
For each witness pair $x_+,x_-$, with signs indicated by the subscripts, the minimum gives $|\eta|<\nu_*\le\min\{f(x_+),-f(x_-)\}$.
Subtracting $|\eta|$ from $|\eta|<f(x_+)$ gives $0<f(x_+)-|\eta|$.
Adding $f(x_-)$ to $|\eta|<-f(x_-)$ gives $f(x_-)+|\eta|<0$ by cancellation.
Using $-|\eta|\le-\eta\le|\eta|$ gives
$f(x_+)-\eta\ge f(x_+)-|\eta|>0$ and $f(x_-)-\eta\le f(x_-)+|\eta|<0$.

Thus every conflicting occurrence in $C$ yields a shifted conflict in that one component for $Q_j$.
The shifted bound gives at most $C_{h,b}bu/D$ such occurrences in $C$, counting repetitions.
The index $j$ may depend on $C$, but the bound does not.
It also holds when $C$ has no conflicts since the bound is nonnegative.

Choose an integer $A\ge\max\{1,3C_{h,b}b\}$ and set $D=AR$.
This is an integer at least two since $A\ge1$ and $R\ge2$.
Dividing $3C_{h,b}b\le A$ by the positive number three gives $C_{h,b}b\le A/3$.
Multiplying $C_{h,b}b\le A/3$ by $u\ge0$ and dividing by $AR>0$ gives
\[
\frac{C_{h,b}bu}{D}=\frac{C_{h,b}bu}{AR}
\le\frac{Au}{3AR}=\frac{u}{3R}.
\]
The limiting polynomial $Q$ is real and nonzero with degree at most $D$, even if the degree dropped in the limit.
The second bound of \Cref{thm:partition-import} in dimension $h\ge1$ therefore bounds the number of complementary components by
\[
C_hD^h=C_h(AR)^h=(C_h A^h)R^h\le R\cdot R^h=R^{h+1}
\]
provided $R\ge C_h A^h$.
Here $(AR)^h=A^hR^h$ by the power rule, and multiplying $C_h A^h\le R$ by $R^h>0$ gives the inequality.
The last equality adds the exponents $1$ and $h$.
These lower bounds on $R$ depend only on the fixed dimension and degree bound.
The shifts, factorizations and limit serve only to prove existence.

\emph{Covering the zero set.}
By \Cref{thm:partition-import}, the complement of $Z(Q)$ is dense since $Q$ is a nonzero real polynomial in $h\ge1$ variables.
Take the closure of each component of this complement.
Their union is closed by \Cref{thm:compact-facts}, since there are at most $R^{h+1}$ components and each closure is closed.
Every point of the complement belongs to a component and hence lies in this union.
By the same theorem the union therefore contains the closure of the complement, which is all of $\R^h$ by density.

A nonconflicting test cannot take both strict signs on the component.
If it never takes a negative value it is nonnegative throughout.
Otherwise it takes a negative value somewhere on the component.
A positive value there would then give a conflict, so the test is nonpositive throughout.

In each case the corresponding half-line $[0,\infty)$ or $(-\infty,0]$ is closed.
Indeed, a point $x$ in its complement has $|x|>0$.
If $|y-x|<|x|$, the absolute value bound gives $-|x|<y-x<|x|$.
Adding $x$ throughout gives $x-|x|<y<x+|x|$.
For $x>0$ we have $y>x-|x|=x-x=0$, and for $x<0$ we have $y<x+|x|=x-x=0$ by the two cases of absolute value.
Thus the complement contains a ball about each of its points.
By \Cref{thm:compact-facts}, the continuous test has a closed preimage of this half-line.
This preimage contains the component, so it contains its closure by the same theorem.
No new conflicts arise, so the bound $u/(3R)$ still holds there, including repetitions.
We next obtain bounded semialgebraic descriptions by grouping cells and taking closures.

\leavevmode\phantomsection\label{loc:patterns}\emph{Step 2. Enumerating simultaneous conflict patterns.}
We will list which tests can conflict on each set of a cover.
For each pattern we need one choice of coefficients that realizes the conflicts on all the sets at once.
Agarwal, Aronov, Ezra and Zahl~\cite[full version, Theorem~3.3 and Lemma~3.4]{AgarwalAEZ21} combine sampling with quantifier elimination for polynomial partitioning.
For fixed $R$ we implement this strategy deterministically.
Using the same $N$ monomials as above, give each its own real coefficient variable.
Write $c=(c_1,\ldots,c_N)$ and
\[
P(c,x)=\sum_{i=1}^N c_i M_i(x),\qquad x\in\R^h .
\]
Each $c_i M_i(x)$ is a monomial with coefficient one in the combined variables.
The exponent one of $c_i$ adds to the exponent sum of $M_i$, giving total degree $1+\deg M_i\le1+D$.
The variables number $N+h\le(D+1)^h+h$, a bound fixed by $G$.
Apply \Cref{lem:sign-cells} to the single integer polynomial $P$, ordering all coefficient variables before the spatial variables.
Since the degree, dimension, list length and original coefficient lengths are bounded in terms of $G$, the enlarged list and its realized cell signs have size bounded in terms of $G$ alone.
They are independent of the data.

The enlarged list includes $P$.
Keep the sign vectors with a nonzero entry for $P$.
Before fixing the coefficients, enumerate every assignment of these vectors to $R^{h+1}$ labeled groups.
If there are $w$ such vectors, there are $(R^{h+1})^w$ assignments, since each vector has that many group choices independently of the others.
This count depends only on $G$.
A group need not receive any vectors.
Now fix $c\ne0$.
The polynomial $P(c,\cdot)$ is nonzero since a nonzero $c_i$ multiplies a monomial distinct from all the others.
For each assigned sign vector take its fiber at $c$, the set of all $x$ for which $(c,x)$ has that sign vector.
If no such $x$ exists at this $c$, the fiber is empty even if the vector occurs at another parameter.
A group at $c$ is the union of the fibers assigned to it.
These groups partition the complement of the zero set of $P(c,\cdot)$ after empty groups are discarded.
Indeed every point of the complement realizes exactly one listed vector with nonzero partition sign, and every such vector has exactly one group.

Each nonempty fiber of a single cell is connected.
Indeed, let $C_0\subseteq\R^N$ be the cell's projection onto the coefficient variables, and for each $j\in[h]$ let $C_j\subseteq\R^{N+j}$ be the intermediate lifted cell produced by \Cref{lem:sign-cells} as a single section or sector over $C_{j-1}$ in the $j$th spatial coordinate $x_j$ (so $C_h$ is the full cell).
Because the fiber at $c$ is nonempty, taking a point $(c,x)\in C_h$ and projecting onto the first $N$ coordinates places $c\in C_0$.
For each $j\in\{0,\ldots,h\}$, define the restricted set $F_j=\{(c,x_1,\ldots,x_j)\in C_j\}$.
Start with the connected singleton $F_0=\{c\}\subseteq C_0$.
For each $j\in[h]$, a tuple $(c,x_1,\ldots,x_{j-1},x_j)$ belongs to $F_j$ if and only if $(c,x_1,\ldots,x_{j-1})\in F_{j-1}$ and $x_j$ satisfies the section or sector condition defining $C_j$ over $C_{j-1}$, so $F_j$ is precisely that section or sector restricted to the base $F_{j-1}\subseteq C_{j-1}$.
Any continuous section function stays continuous on restriction to $F_{j-1}$ since its original continuity radii still work there.
For a sector the strict order of the endpoints at each base point is unchanged, so every interval remains nonempty, including the unbounded cases.
The section and sector argument of \Cref{lem:sign-cells} therefore shows by induction on $j$ that $F_j$ is connected for every $j\in\{0,\ldots,h\}$, in particular $F_h$.

Dropping the fixed prefix $c$ from $F_h$ retains just the spatial coordinates.
Each is continuous as a coordinate of the identity, so the projection is continuous by \Cref{thm:compact-facts}.
Its image, the spatial fiber, is therefore connected.
On this nonempty fiber $P(c,\cdot)$ never vanishes.
By \Cref{thm:compact-facts}, the component of any one of its points in the complement of the zero set contains every connected subset of that complement through the point, hence the entire fiber.

Take the coefficient vector of the polynomial $Q$ from the existence argument.
The polynomial $Q$ is nonzero (so its coefficient vector is nonzero), and $\R^h\setminus Z(Q)$ has at most $R^{h+1}$ connected components by the bound above.
Give each component a different group.
Assign each present sign vector to the group of the component containing its fiber.
Assign absent signs arbitrarily, which adds no points.
Every nonempty group is then exactly its component.
Indeed each assigned fiber lies in the component, and every point of that component belongs to a fiber assigned to its group.
This is a total assignment on the original list, so the enumeration includes it.

Take the spatial closures of the groups.
For the assignment just constructed, the nonempty closures are the component closures, which satisfy the stronger conflict bound.
For any assignment at any $c\ne0$, the closures still cover $\R^h$.
Indeed, $P(c,\cdot)$ is a nonzero real polynomial in $h\ge1$ variables, so its nonzero set is dense by \Cref{thm:partition-import}.
The finitely many groups cover this set.
As for the components above, the union of their closures is closed and hence contains the closure of this dense set.
This argument allows disconnected groups and empty groups.

\emph{Testing conflicts.}
For an assignment and one of its groups, let $U(c,y)$ assert membership of $y$ in that group.
Match one cell sign vector by taking the conjunction of the corresponding polynomial comparisons with zero, using $<$, $=$ or $>$ as prescribed.
Take the disjunction over vectors assigned to this group, with an empty disjunction false.

Write $V(c,x)$ for the first-order logic closure condition that for every real $r>0$, there exists $y\in\R^h$ such that
\[
U(c,y)\quad\text{and}\quad\sum_{i=1}^h(x_i-y_i)^2<r^2.
\]
Here $r$ is real and $y$ ranges over $\R^h$.
For $r>0$ the squared comparison is equivalent to $\|x-y\|_2<r$ since both sides before squaring are nonnegative.
Thus the condition requires every ball about $x$ to meet the group.
A group member can use $y=x$ since $\|x-x\|_2^2=0<r^2$ for every $r>0$.
An empty group has no witness even for $r=1$.
The coefficient vector $c$ stays fixed throughout, so this is closure only in the spatial variables.

We can test for a conflict on the closure using just the group.
A conflict on the group persists since the closure contains it.
Conversely, in the absence of a conflict the group lies in the closed preimage of a weak sign half-line, as proved for components above.
That argument uses only continuity and containment, so this preimage contains the group closure even for a disconnected or empty group.
Thus a conflict on the closure is equivalent to the first-order logic condition that there exist $x_+,x_-\in\R^h$ such that
\[
U(c,x_+),\qquad U(c,x_-),\qquad f(x_+)>0,\qquad\text{and}\qquad f(x_-)<0.
\]
For $f$ use a separate coefficient variable for each monomial of degree at most $b$, just as for $P$.
Each of the $h$ exponents has at most $b+1$ choices from zero through $b$, giving at most $(b+1)^h$ slots.
Discarding tuples whose exponents sum to more than $b$ can only decrease this count or leave it unchanged.

For a monomial $M$ with coefficient variable $a$, both $aM(x_+)$ and $aM(x_-)$ have integer coefficient one in the combined variables.
The exponent of $a$ is one, so the total degree is $1+\deg M\le1+b$.
The evaluations therefore use integer polynomials in the combined variables.
All cell lists, group counts, numbers of spatial variables and degree bounds here depend only on $G$.
Thus these formulas have bounded size.

Apply \Cref{lem:fixed-qe-eval} to the closure and conflict formulas.
The quantifiers are real, the comparisons are integer polynomial comparisons in the combined variables and the other operations are Boolean.
Leave the partition and test coefficients free, and also $x$ in the closure formula.
The fixed-shape argument gives boundedly many polynomial comparisons of bounded degree per formula.
In the closure formula, substituting the real partition coefficients from the existence proof leaves only $x$ free.
Replacing a variable by a constant removes its exponent from the total degree of each surviving monomial and cannot raise the degree.
Thus the resulting polynomial comparisons give bounded semialgebraic descriptions of the closures.

For a list of $v\ge1$ integer tests, substitute each test's coefficients separately in the conflict formulas.
Suppose their input lengths are bounded by $B_0$ bits per coefficient.
Let $N_1$ count the assignments and let $N_2$ bound the number of polynomial comparisons per conflict formula.
Each assignment has $R^{h+1}$ groups, with one formula for each test in each group.
Thus the list contains at most $N_1R^{h+1}vN_2=O_G(v)$ integer polynomials in $c$, since $N_1,R,h,N_2$ depend only on $G$.
Each has bounded degree and integer coefficient lengths $O_G(B_0+1)$ by the fixed-shape calculation.

Include the $N$ linear tests of the coefficients $c_i$ against zero.
When listing the realized sign vectors below, discard those for which all $N$ coefficient tests give zero.
By distinctness of the monomials this excludes precisely the zero polynomial.
Apply \Cref{lem:sign-cells} in the fixed dimension $N$ to this integer list of bounded degree.
Its length is $O_G(v)+N=O_G(v)$ since $N\le Nv$ for $v\ge1$ and $N$ depends only on $G$.
Thus we can list the realized sign vectors and a defining formula for one sample coefficient vector per cell in
$(v+1)^{O_G(1)}$ times an absolute polynomial in $B_0+1$.
The bounded number of assignments changes only the graph-dependent constant.

For each surviving vector evaluate the Boolean conflict formulas on its signs.
Each sign says whether the polynomial is negative, zero or positive, fixing every comparison with zero.
This fixes the inputs to each Boolean operation in turn and hence the answer to each formula.
For each group record the subset of the $v$ indices in conflict, counting repeated tests at separate positions.
For $c\ne0$ some $c_i$ is nonzero.
Its sign is fixed throughout the cell containing $c$, so that cell survives the filter.
Every $c\ne0$ lies in a listed cell whose signs give all these answers at once.
Conversely the sample of each surviving cell has a nonzero coefficient vector realizing all its recorded subsets simultaneously.

\emph{Using a selected sample.}
By the fixed-degree sample construction in \Cref{lem:sign-cells}, the selected coefficient vector is specified by a formula $S(c)$ with a unique solution.
That construction uses boundedly many root lists of bounded length and bounded-degree polynomials in fixed dimension $N$.
It inserts the actual polynomials in the formula.
Thus only finitely many shapes occur apart from coefficient values, even as $v$ varies.
The sample coordinates themselves need not be rational.

For membership of $x$ in the selected group closure, use the first-order logic condition that there exists $c\in\R^N$ such that $S(c)$ and $V(c,x)$ hold.
The unique solution of $S$ forces exactly the selected coefficients.
To test occurrence of a positive value of $f$ in the closure, also quantify $x$ and impose $f(x)>0$.
For a negative value impose $f(x)<0$ instead.
With integer data in free slots, these are bounded formulas using Boolean operations, real quantifiers and integer polynomial comparisons.

Because the $O_G(v)$ conflict-formula polynomials in $c$ have fixed degree $O_G(1)$ and signed coefficient bit lengths $O_G(B_0+1)$, the fixed-degree bit-length bound of \Cref{lem:sign-cells} guarantees that all integer coefficients appearing in $S(c)$ also have signed bit length $O_G(B_0+1)$ (independent of $v$).
Applying \Cref{lem:fixed-qe-eval} once per shape and substituting these $O_G(B_0+1)$-bit integer data slots (together with the at-most-$B_0$-bit coefficients of $f$ in sign queries) therefore gives bounded degrees and integer coefficient lengths $O_G(B_0+1)$, and takes $O_G((B_0+1)^2)$ bit operations per closure description (by item~2 of \Cref{lem:fixed-qe-eval}) and per sign query (by item~3 of \Cref{lem:fixed-qe-eval}).
For membership, elimination removes the quantified variables, including $c$ and the root variables in $S$.
Substituting the integer data fills the free data slots, so only the spatial coordinates $x$ remain free in the integer polynomial tests.
In a sign query the additional quantifier over $x$ leaves no free variable, so the answer is a truth value.
Thus at later levels we can use the resulting conditions without doing arithmetic on sample points from different levels together.

\emph{Step 3. Constructing a small sample.}
The enumeration in Step~2 costs a power of the list length whose exponent can depend on $G$.
Using all $u$ tests here would give no absolute exponent from this estimate, since $u$ can grow with $m$.
We will enumerate only on lists of length polynomial in $\log(2m)$, so the graph-dependent power falls on the logarithm.

We adapt the merge and reduction of Bagchi, Chaudhary, Eppstein, and Goodrich~\cite[author manuscript, Observations~3.1 and~3.2]{BagchiCEG07}.
We will approximate the fraction of conflicts on every possible group closure at once.
This lets us choose a partition using just the final sample.
Padding the test list conceptually to a power of two makes every merge a uniform average of two equal halves.
We then shorten each combined list by deterministic sampling from low-degree polynomials modulo a small prime whose evaluations at any $2q_0$ distinct points are jointly uniform (for a graph-dependent integer $q_0\ge2$ chosen below).

If $u=1$, keep the single test as the root sample ($s_*=1$).
Applying Step~1 directly with the same $A,D,R$ yields a cover with at most $1/(3R)<1$ conflicts per group closure; since the conflict count is a nonnegative integer, it is $0$ on every group closure.
Invoking Step~2 with $v=1$ enumerates all realized conflict subsets and selects an assignment and surviving coefficient cell with $0$ recorded conflicts on every group (guaranteed to exist by Step~1).
Running the two fixed-shape strict sign queries ($>0$ and $<0$) on each of the at most $R^{h+1}$ group closures then assigns a valid weak sign to the single test on every closure (at most one strict sign can succeed because there are $0$ conflicts).
Assume now that $u\ge 2$, and let $J=\lceil\log u\rceil\ge 1$, so $2^{J-1}<u\le 2^J<2u$.
Pad the $u$ original test occurrences conceptually to $2^J$ leaves by assigning each index $i\in\{u+1,\ldots,2^J\}$ the dummy constant test $1$ (degree $0\le b$, signed bit length $2$).
We never write out dummy polynomials: each leaf is represented only by its index $i\in[2^J]$, and a dummy index $i>u$ is treated as constant $1$, which never conflicts on any group closure.

Build the complete binary tree of height $J$ on the $2^J$ leaves, where each internal node splits its power-of-two block of leaf indices into two equal halves.
The tree has $2^J$ leaves, $2^J-1<2u$ internal nodes, and $2^{J+1}-1<4u$ nodes in total.
\par
\emph{Combining the child samples.}
Set
\[
L=c_0J^4,\qquad \xi=\frac1{6RJ},
\]
where $c_0$ is a positive integer depending only on $G$, chosen below.
Then $L$ is a positive integer and $\xi>0$ since $J\ge1$ and $R\ge2$.
At a leaf use its single occurrence as the sample (length $1$).
At each internal node, concatenate the two child samples to obtain $H_0$ positions ($H_0=2$ at height $1$, and $H_0=2L$ at height at least $2$), keeping positions distinct even if they contain the same test.
Replace the uniform distribution on these $H_0$ positions (probability $1/H_0$ each) by $L$ equally weighted draws, allowing repetitions.
Every internal sample therefore has length $L$.

We require the replacement to change the conflict fraction by at most $\xi$ simultaneously for every assignment of cells, every nonzero coefficient vector and every group.
Fix one such choice for the error calculation.
Whether a test conflicts on this closure depends only on the test and the choice, so we can use the same condition in both children and their parent.

Write $p_1,p_2$ for the original conflict fractions in the two equal-sized child leaf blocks, and $\widehat p_1,\widehat p_2$ for the conflict fractions in the two child samples.
Because both children have the same number of leaves and the same sample length ($1$ or $L$), the parent's original conflict fraction is $p_*=(p_1+p_2)/2$ and the uniform distribution on the $H_0$ concatenated positions has conflict probability $p=(\widehat p_1+\widehat p_2)/2$.
If $|\widehat p_1-p_1|\le a$ and $|\widehat p_2-p_2|\le a$, then the triangle inequality gives
\[
|p-p_*|=\left|\frac{\widehat p_1-p_1}{2}+\frac{\widehat p_2-p_2}{2}\right|
\le\frac12|\widehat p_1-p_1|+\frac12|\widehat p_2-p_2|\le a .
\]
For the replacement fraction $\widehat p$ we require $|\widehat p-p|\le\xi$.
The triangle inequality through $p$ then gives $|\widehat p-p_*|\le|\widehat p-p|+|p-p_*|\le\xi+a$.

A leaf has error zero since it keeps its sole occurrence.
By induction on height $j\in\{0,\ldots,J\}$, every node of height $j$ has error at most $j\xi$ for every choice simultaneously.
At the root (height $J$), the error is therefore at most $J\xi=J/(6RJ)=1/(6R)$.

\emph{Conflict subsets at one merge.}
Fix the two child samples.
Their concatenation has at most $2L$ positions since both lengths are at most $L$.
Apply the simultaneous conflict enumeration above to this nonempty list of integer tests of degree at most $b$ in the same $h$ variables.
For every cell assignment and every group it lists the possible subsets of positions in conflict as the nonzero partition coefficient vector varies.
Keep the positions of repeated tests separate.
We need the replacement to approximate the uniform probability $|S|/H_0$ (equivalently, the equal-weight average of the two child fractions) of every listed subset $S\subseteq[H_0]$.

\emph{Bounding the number of subsets and choosing $c_0$.}
The number of distinct conflict subsets is polynomial in $L$ independently of the coefficient bit lengths.
Indeed, at most $2L$ tests give $O_G(2L)=O_G(L)$ sign comparisons per assignment in the fixed coefficient dimension, with degrees bounded by $G$.
By \Cref{lem:sign-cells}, the upper bounds on the projected polynomial counts, cell counts, and degrees depend only on the input polynomial count, degree bound, and dimension, independently of the coefficient bit lengths.
With a fixed dimension and bounded degree, the cell count is therefore polynomial in $L$ independently of precision.
Each cell gives one subset per group for that assignment.
Multiplying by the bounded numbers of groups and assignments preserves the polynomial bound.
Deleting duplicate subsets changes no requirement.
To remove them, compare each subset with every earlier one, keeping only its first occurrence.
Two subsets agree exactly when their membership bits agree at all of the at most $2L$ positions.
The number of pairs is at most the square of the polynomial bound just proved, so these comparisons also take polynomial time in $L$.

Thus for all $L\ge1$ we can bound the number of listed subsets by $C(2L+1)^d$ with $C\ge1$ and integer $d\ge0$ depending only on $G$, by increasing $C$ for any finite set of small lengths.
For a polynomial bound of degree $d$, each power $L^i$ with $0\le i\le d$ is at most $(2L+1)^d$ since $1\le L\le2L+1$.
By the triangle inequality it suffices to take $C$ at least the sum of absolute coefficients.
Take $a=\max\{1,\lceil\log C\rceil\}$ and $\kappa=d+a$.
Since $2L+1\ge3\ge2$, we have $(2L+1)^a\ge2^a\ge C$.
For the last inequality, raising two to the powers $a\ge\lceil\log C\rceil\ge\log C$ gives $2^a\ge2^{\log C}=C$.
Multiplying by the positive factor $(2L+1)^d$ bounds the number of subsets by
\[
C(2L+1)^d\le(2L+1)^a(2L+1)^d=(2L+1)^{a+d}=(2L+1)^\kappa .
\]
The same integer $\kappa\ge1$ works at every merge and depends only on $G$.

Set $q_0=2\kappa\ge2$ and $C_*=3^\kappa(144R^2q_0^2)^{q_0}>1$, which depends only on $R,\kappa$ and hence only on $G$.
Fix any integer $c_0>C_*$.
Since $R\ge2$, $q_0\ge2$, and $\kappa\ge1$, we have $C_*\ge3(144\cdot4\cdot q_0^2)^2>2q_0$, so $L=c_0J^4\ge c_0>2q_0$ for every $J\ge1$.
The integers $A,R,c_0$ depend only on $G$, so the deterministic algorithm for this fixed graph can store them as constants.

\emph{Constructing a $2q_0$-wise independent sample space.}
Set $M_0=24RJL$.
Since $R\ge2$, $J\ge1$, and $H_0\in\{2,2L\}$ with $L>1$, we have $M_0>L\ge2q_0$ and $M_0\ge12RJH_0$.
By Bertrand's postulate~\cite[Chapter~2]{AignerZ18}, there exists a prime $p$ with $M_0<p\le2M_0=48Rc_0J^5$.
Find the least such prime $p$ by testing each integer $n_0\in\{M_0+1,\ldots,2M_0\}$ for divisibility by $2,\ldots,n_0-1$.

Work on the uniform finite probability space (\Cref{def:finite-probability}) $\Omega=\{0,\ldots,p-1\}^{2q_0}$, where each tuple $\mathbf{a}=(a_0,\ldots,a_{2q_0-1})\in\Omega$ has probability $p^{-2q_0}$.
For $\mathbf{a}\in\Omega$, define $f_{\mathbf{a}}(z)=\sum_{\nu=0}^{2q_0-1}a_\nu z^\nu\in\Z[z]$ and, for each $j\in[L]$, set
\[
\omega_j(\mathbf{a})=\left((f_{\mathbf{a}}(j)\bmod p)\bmod H_0\right)+1\in[H_0],
\]
where $x\bmod m$ denotes the unique remainder in $\{0,\ldots,m-1\}$ upon dividing integer $x$ by integer $m>0$.

We verify by induction on $s_1\ge1$ that if a polynomial $g(z)=\sum_{\nu=0}^{s_1-1}e_\nu z^\nu\in\Z[z]$ is divisible by $p$ at $s_1$ integers $r_1,\ldots,r_{s_1}$ that are pairwise incongruent modulo $p$, then $p\mid e_\nu$ for all $0\le\nu<s_1$.
For $s_1=1$, $g(z)=e_0$ and $p\mid g(r_1)=e_0$.
For $s_1\ge2$, write $g(z)-g(r_{s_1})=\sum_{\nu=1}^{s_1-1}e_\nu(z^\nu-r_{s_1}^\nu)=(z-r_{s_1})g_1(z)$ with $g_1(z)\in\Z[z]$ of degree less than $s_1-1$ (using $z^\nu-r_{s_1}^\nu=(z-r_{s_1})\sum_{\ell=0}^{\nu-1}z^\ell r_{s_1}^{\nu-1-\ell}$).
For each $\ell\in[s_1-1]$, $p$ divides $g(r_\ell)-g(r_{s_1})=(r_\ell-r_{s_1})g_1(r_\ell)$ and does not divide $r_\ell-r_{s_1}$, so by primality of $p$ (Euclid's lemma) $p\mid g_1(r_\ell)$.
By the induction hypothesis, $p$ divides every coefficient of $g_1$, hence every coefficient of $(z-r_{s_1})g_1(z)=g(z)-g(r_{s_1})$, and since $p\mid g(r_{s_1})$ it divides every coefficient of $g$.

For any $2q_0$ distinct indices $i_1,\ldots,i_{2q_0}\in[L]$, since $1\le i_\ell\le L<p$ they are pairwise incongruent modulo $p$.
Thus the map $\psi\colon\Omega\to\{0,\ldots,p-1\}^{2q_0}$ sending $\mathbf{a}$ to $(f_{\mathbf{a}}(i_1)\bmod p,\ldots,f_{\mathbf{a}}(i_{2q_0})\bmod p)$ is injective: if $\psi(\mathbf{a})=\psi(\mathbf{a}')$, then $f_{\mathbf{a}}-f_{\mathbf{a}'}$ is divisible by $p$ at $i_1,\ldots,i_{2q_0}$, so $p\mid(a_\nu-a'_\nu)$ for all $\nu$; since $a_\nu,a'_\nu\in\{0,\ldots,p-1\}$ implies $|a_\nu-a'_\nu|\le p-1<p$ and every nonzero multiple of $p$ has magnitude at least $p$, this forces $a_\nu-a'_\nu=0$, hence $a_\nu=a'_\nu$.
Because $\Omega$ and $\{0,\ldots,p-1\}^{2q_0}$ have the same finite size $p^{2q_0}$, $\psi$ is a bijection, so $(f_{\mathbf{a}}(i_1)\bmod p,\ldots,f_{\mathbf{a}}(i_{2q_0})\bmod p)$ is uniform on $\{0,\ldots,p-1\}^{2q_0}$ (this joint uniformity at any $2q_0$ distinct indices is what we mean by $2q_0$-wise independence).

\emph{Bounding the error by a $2q_0$-th central moment.}
Fix one listed subset $S\subseteq[H_0]$, let $P_0=|S|$ and $p_S=P_0/H_0\in[0,1]$, and set
\[
\widetilde p_S=\frac1p\left|\{y\in\{0,\ldots,p-1\}:(y\bmod H_0)+1\in S\}\right|\in[0,1].
\]
For $j\in[L]$, let $X_j(\mathbf{a})=1$ if $\omega_j(\mathbf{a})\in S$ and $X_j(\mathbf{a})=0$ otherwise, set $Y_j(\mathbf{a})=X_j(\mathbf{a})-\widetilde p_S$, and put $\bar X=L^{-1}\sum_{j=1}^L X_j$ and $W=\sum_{j=1}^L Y_j=L(\bar X-\widetilde p_S)$.

Since $f_{\mathbf{a}}(j)\bmod p$ is uniform on $\{0,\ldots,p-1\}$, we have $\mathbb{E}[Y_j]=\widetilde p_S(1-\widetilde p_S)-(1-\widetilde p_S)\widetilde p_S=0$.
Moreover $|Y_j(\mathbf{a})|\le1$ everywhere (since $1-\widetilde p_S\in[0,1]$ and $-\widetilde p_S\in[-1,0]$), so for every integer $\mu\ge2$ we have $|Y_j(\mathbf{a})|^\mu\le1$ and hence $|\mathbb{E}[Y_j^\mu]|\le\mathbb{E}[|Y_j|^\mu]\le1$.
Expanding $W^{2q_0}$ and using linearity of finite sums gives
\[
\mathbb{E}[W^{2q_0}]=\sum_{\mathbf{j}\in[L]^{2q_0}}\mathbb{E}\!\left[\prod_{r=1}^{2q_0}Y_{j_r}\right].
\]
For each $\mathbf{j}=(j_1,\ldots,j_{2q_0})\in[L]^{2q_0}$, let $\mu_i(\mathbf{j})=|\{r\in[2q_0]:j_r=i\}|$ and $T(\mathbf{j})=\{i\in[L]:\mu_i(\mathbf{j})\ge1\}$.
Since $|T(\mathbf{j})|\le2q_0\le L$, extend $T(\mathbf{j})$ to $2q_0$ distinct indices $i_1,\ldots,i_{2q_0}\in[L]$, and group equal indices in the product as $\prod_{r=1}^{2q_0}Y_{j_r}=\prod_{i\in T(\mathbf{j})}Y_i^{\mu_i(\mathbf{j})}$.
For each $i\in\{i_1,\ldots,i_{2q_0}\}$ and $y\in\{0,\ldots,p-1\}$, set $g_i(y)=1$ if $i\notin T(\mathbf{j})$, and if $i\in T(\mathbf{j})$ set
\[
g_i(y)=\begin{cases}
(1-\widetilde p_S)^{\mu_i(\mathbf{j})} & \text{if }(y\bmod H_0)+1\in S,\\
(-\widetilde p_S)^{\mu_i(\mathbf{j})} & \text{otherwise.}
\end{cases}
\]
Re-indexing $\Omega$ by the bijection $\psi$ for $(i_1,\ldots,i_{2q_0})$ maps $\mathbf{a}$ to $(y_1,\ldots,y_{2q_0})$ with $y_\ell=f_{\mathbf{a}}(i_\ell)\bmod p$, so $g_{i_\ell}(y_\ell)=Y_{i_\ell}(\mathbf{a})^{\mu_{i_\ell}(\mathbf{j})}$ when $i_\ell\in T(\mathbf{j})$ and $g_{i_\ell}(y_\ell)=1$ otherwise.
Factoring the resulting uniform finite sum over $\{0,\ldots,p-1\}^{2q_0}$ gives
\[
\mathbb{E}\!\left[\prod_{r=1}^{2q_0}Y_{j_r}\right]
=\prod_{\ell=1}^{2q_0}\left(\frac1p\sum_{y=0}^{p-1}g_{i_\ell}(y)\right)
=\prod_{i\in T(\mathbf{j})}\mathbb{E}[Y_i^{\mu_i(\mathbf{j})}].
\]

If $\mu_i(\mathbf{j})=1$ for some $i\in T(\mathbf{j})$, the product vanishes since $\mathbb{E}[Y_i]=0$.
Let $\mathcal{T}$ be the set of remaining tuples $\mathbf{j}\in[L]^{2q_0}$ with $\mu_i(\mathbf{j})\ge2$ for every $i\in T(\mathbf{j})$.
Each $\mathbf{j}\in\mathcal{T}$ satisfies $2q_0=\sum_{i\in T(\mathbf{j})}\mu_i(\mathbf{j})\ge2|T(\mathbf{j})|$, hence $1\le|T(\mathbf{j})|\le q_0$, and its product has magnitude at most $1$.
Define $\Phi\colon[L]^{q_0}\times[q_0]^{2q_0}\to[L]^{2q_0}$ by
\[
\Phi\left((i_1,\ldots,i_{q_0}),(f_1,\ldots,f_{2q_0})\right)=(i_{f_1},\ldots,i_{f_{2q_0}}).
\]
Every $\mathbf{j}\in\mathcal{T}$ lies in the image of $\Phi$: put $s_0=|T(\mathbf{j})|\in[q_0]$, list $T(\mathbf{j})=\{i_1,\ldots,i_{s_0}\}$, pad with $i_{s_0+1}=\cdots=i_{q_0}=1\in[L]$ if $s_0<q_0$, and for each $r\in[2q_0]$ pick $f_r\in[s_0]\subseteq[q_0]$ with $j_r=i_{f_r}$.
Therefore $|\mathcal{T}|\le L^{q_0}q_0^{2q_0}=(q_0^2L)^{q_0}$, and the triangle inequality gives $\mathbb{E}[W^{2q_0}]\le|\mathcal{T}|\le(q_0^2L)^{q_0}$.

Since $2q_0$ is even, $W(\mathbf{a})^{2q_0}\ge0$ for all $\mathbf{a}\in\Omega$, and $|\bar X(\mathbf{a})-\widetilde p_S|>\xi/2$ implies $|W(\mathbf{a})|>L\xi/2>0$ and hence $W(\mathbf{a})^{2q_0}>(L\xi/2)^{2q_0}$.
Multiplying by $p^{-2q_0}$, summing over $\Omega$, and dividing by $(L\xi/2)^{2q_0}=L^{2q_0}\xi^{2q_0}/4^{q_0}>0$ gives
\[
\Pr[|\bar X-\widetilde p_S|>\xi/2]
\le\frac{\mathbb{E}[W^{2q_0}]}{(L\xi/2)^{2q_0}}
\le\left(\frac{4q_0^2}{L\xi^2}\right)^{q_0}
=\left(\frac{144R^2q_0^2}{c_0J^2}\right)^{q_0},
\]
since $L\xi^2=c_0J^4/(36R^2J^2)=c_0J^2/(36R^2)$.

\emph{Bounding the expected number of violations and rounding bias.}
Let $Z(\mathbf{a})=\sum_S I_S(\mathbf{a})$, where $I_S(\mathbf{a})$ indicates $|\bar X(\mathbf{a})-\widetilde p_S|>\xi/2$ for the listed subset $S$.
Interchanging finite sums gives $\mathbb{E}[Z]=\sum_S\Pr[I_S=1]$.
If the subset list is empty, then $\mathbb{E}[Z]=0<1$.
Otherwise, using $2L+1\le3L=3c_0J^4$ and the probability bound for each of the at most $(2L+1)^\kappa\le 3^\kappa c_0^\kappa J^{4\kappa}$ listed subsets gives
\[
\mathbb{E}[Z]
\le 3^\kappa c_0^\kappa J^{4\kappa}\frac{(144R^2q_0^2)^{q_0}}{c_0^{q_0}J^{2q_0}}
=C_*c_0^{\kappa-q_0}J^{4\kappa-2q_0}
=C_*c_0^{-\kappa}\le\frac{C_*}{c_0}<1,
\]
since $4\kappa-2q_0=0$, $\kappa-q_0=-\kappa\le-1$, and $c_0>C_*>1$.
Since $Z$ takes nonnegative integer values, if $Z(\mathbf{a})\ge1$ held for every $\mathbf{a}\in\Omega$, then $\mathbb{E}[Z]\ge\sum_{\mathbf{a}\in\Omega}\Pr[\mathbf{a}]=1$, contradicting $\mathbb{E}[Z]<1$.
Hence there exists $\mathbf{a}^*\in\Omega$ with $Z(\mathbf{a}^*)=0$, meaning $|\bar X(\mathbf{a}^*)-\widetilde p_S|\le\xi/2$ for every listed subset $S$.

To compare $\widetilde p_S$ with $p_S=P_0/H_0$, write $p=q_pH_0+r_p$ with integers $q_p\ge0$ and $0\le r_p<H_0$, and let $t_S=|\{y\in\{0,\ldots,r_p-1\}:y+1\in S\}|\in[0,r_p]$.
Among $\{0,\ldots,p-1\}$, each residue modulo $H_0$ in $\{0,\ldots,r_p-1\}$ occurs $q_p+1$ times and each residue in $\{r_p,\ldots,H_0-1\}$ occurs $q_p$ times, so $\widetilde p_S=(q_pP_0+t_S)/p$.
Substituting $p=q_pH_0+r_p$ gives
\[
\widetilde p_S-p_S
=\frac{H_0(q_pP_0+t_S)-(q_pH_0+r_p)P_0}{pH_0}
=\frac{t_SH_0-r_pP_0}{pH_0}.
\]
Since $0\le t_S\le r_p$ and $0\le P_0\le H_0$, both $t_SH_0$ and $r_pP_0$ lie in $[0,r_pH_0]$, so $|t_SH_0-r_pP_0|\le r_pH_0$.
Thus $|\widetilde p_S-p_S|\le r_p/p<H_0/p\le2L/(24RJL)=1/(12RJ)=\xi/2$.
By the triangle inequality, $\mathbf{a}^*$ satisfies $|\bar X(\mathbf{a}^*)-p_S|\le\xi/2+\xi/2=\xi=1/(6RJ)$ for every listed subset $S$.

\emph{Choosing the draws deterministically.}
For any tuple $\mathbf{a}\in\Omega$ and listed subset $S$ with $P_0=|S|$ and hit count $a=|\{j\in[L]:\omega_j(\mathbf{a})\in S\}|$, clearing positive denominators gives
\[
\left|\frac{a}{L}-\frac{P_0}{H_0}\right|\le\frac1{6RJ}
\quad\Leftrightarrow\quad
6RJ\cdot|aH_0-LP_0|\le LH_0.
\]
Enumerate all $p^{2q_0}$ tuples $\mathbf{a}\in\Omega$ in lexicographic order.
For each $\mathbf{a}$ and $j\in[L]$, compute $f_{\mathbf{a}}(j)\bmod p$ by Horner's rule: set $h_0=a_{2q_0-1}$ and, for $t=1,\ldots,2q_0-1$, set $h_t=(h_{t-1}j+a_{2q_0-1-t})\bmod p$ ($2q_0-1$ multiply-add-remainder steps modulo $p$).
By induction on $t$ (using $((x\bmod p)j+c)\bmod p=(xj+c)\bmod p$), we have $h_t\equiv\sum_{\nu=2q_0-1-t}^{2q_0-1}a_\nu j^{\nu-(2q_0-1-t)}\pmod p$, so $h_{2q_0-1}=f_{\mathbf{a}}(j)\bmod p$; reducing $h_{2q_0-1}$ modulo $H_0$ and adding $1$ then gives $\omega_j(\mathbf{a})$.
Then scan each listed subset $S$, count its hits $a$ among $\omega_1(\mathbf{a}),\ldots,\omega_L(\mathbf{a})$, and test $6RJ\cdot|aH_0-LP_0|\le LH_0$.
Return the first tuple $\mathbf{a}$ that passes every listed subset; the existence of $\mathbf{a}^*$ guarantees success.
In Horner's rule for $j\in[L]$, since $0\le h_{t-1}\le p-1$, $1\le j\le L$, and $0\le a_{2q_0-1-t}\le p-1$ (and $0\le h_0\le p-1$), each intermediate value $h_{t-1}j+a_{2q_0-1-t}$ before reduction modulo $p$ is at most $(p-1)L+(p-1)<p(L+1)<p^2$ (since $L+1\le 2L<M_0<p$).
In the hit-count test, $0\le a\le L$ and $0\le P_0\le H_0$ imply $aH_0,LP_0\in[0,LH_0]$, so $|aH_0-LP_0|\le LH_0$; since $H_0\le 2L$ gives $LH_0\le 2L^2=2(c_0J^4)^2=2c_0^2J^8$, we have $6RJ\cdot LH_0\le 6RJ\cdot 2c_0^2J^8=12Rc_0^2J^9=O_G(J^9)$ and $p^2\le(48Rc_0)^2J^{10}=O_G(J^{10})$.
Thus this step uses only exact integer arithmetic on integers of magnitude at most $6RJ\cdot LH_0+p^2=O_G(J^{10})$ (hence $O_G(\log(2J))$ bits).

\emph{Choosing the cover from the root sample.}
Running this deterministic merge bottom-up at every internal node of the height-$J$ tree (starting from the length-$1$ leaf samples) produces, for $u\ge 2$, a root sample of $s_*=L$ occurrences whose conflict-fraction error is at most $J\xi=1/(6R)$ simultaneously for every cell assignment, nonzero coefficient vector, and group.
Apply the existence argument in dimension $h\ge1$ with the same degree bound $b$ and the same $R$.
The list is nonempty and repetitions are allowed since the shifts separated individual occurrences.
We obtain a partition and grouping with at most $s_*/(3R)$ conflicts on each group closure.
Dividing by $s_*>0$ gives a fraction at most $1/(3R)$.

Enumerate the simultaneous conflict subsets on this sample by Step~2 (page~\pageref{loc:patterns}).
For each assignment and surviving coefficient cell, count the conflicts in each group.
Select a choice for which every count $a$ satisfies $3Ra\le s_*$.
This is equivalent to $a/s_*\le1/(3R)$ by multiplying the fraction comparison by $3Rs_*>0$.
Such a choice occurs since the enumeration includes the existence assignment and the cell of its coefficient vector.
Use the defining formula $S(c)$ for the sample coefficient vector of the selected cell.
This sample coefficient vector realizes exactly the recorded conflict subsets for all the groups at once.

The root error bound holds for every assignment, coefficient vector and group in the construction, so it also holds for this choice made after sampling.
For each group closure write $p_*$ for the conflict fraction on the $2^J$ padded leaves and $\widehat p$ for the sample fraction as above.
Then $p_*-\widehat p\le|\widehat p-p_*|\le1/(6R)$, so $p_*\le\widehat p+1/(6R)\le1/(3R)+1/(6R)=1/(2R)$.
Since dummy leaves never conflict, the number of conflicting original tests equals $2^J p_*$, which satisfies
\[
2^J p_*\le \frac{2^J}{2R}<\frac{2u}{2R}=\frac{u}{R}
\]
because $2^J<2u$ and $R>0$.

For each original test use the two strict sign queries at the selected sample vector on each group closure.
If both strict signs occur, keep the test as a conflict.
If only the positive sign occurs then the test is nonnegative throughout, and if only the negative occurs it is nonpositive throughout.
With neither strict sign the test is zero throughout, so either weak sign works.
This also covers an empty group.

\emph{Cost of one subdivision.}
Let $B_0=O_G(\tau)$ bound the signed coefficient bit lengths of the $u$ input tests (taking $B_0\ge 2$ when $u\ge 2$ so that the dummy constant test $1$ of signed bit length $2$ is also covered).
If $u=1$, Step~2 runs on the single test ($v=1$) in $O_G((B_0+1)^{O(1)})$ bit operations (by the $(v+1)^{O_G(1)}$ times absolute-polynomial-in-$(B_0+1)$ bound of Step~2).
This is followed by at most $R^{h+1}$ fixed-shape closure-description substitutions (costing $R^{h+1}\cdot O_G((B_0+1)^2)=O_G((B_0+1)^2)$ bit operations by item~2 of \Cref{lem:fixed-qe-eval}), at most $2R^{h+1}$ fixed-shape strict sign queries (costing $O_G((B_0+1)^2)$ bit operations each by item~3), and writing the empty conflict lists and single weak signs ($O_G(1)$ bit operations).
Together these cost $O_G((B_0+1)^{O(1)})=O_G(\tau^{O(1)})\le O_G\left((\log(2m))^{O_G(1)}\tau^{O(1)}\right)$, since $m\ge1$ gives $\log(2m)\ge1$.

Assume now that $u\ge2$.
The simultaneous enumeration on at most $2L$ entries (each of coefficient length at most $B_0$) costs $(2L+1)^{O_G(1)}$ times an absolute polynomial in $B_0+1$.
At a merge, finding $p\in(M_0,2M_0]$ by trial division tests at most $M_0$ candidates $n_0\in\{M_0+1,\ldots,2M_0\}$ against at most $2M_0$ divisors $d_0\in\{2,\ldots,n_0-1\}$ (at most $2M_0^2=O_G(J^{10})$ remainder tests).
We execute each remainder by repeated subtraction on $O_G(\log(2J))$-bit integers: this uses at most $\lfloor n_0/d_0\rfloor\le 2M_0/2=M_0\le 2M_0=O_G(J^5)$ subtractions per trial-division test, at most $L<M_0<2M_0=O_G(J^5)$ subtractions per Horner $\bmod p$ step (since $0\le h_{t-1}j+a_{2q_0-1-t}<p(L+1)$), and at most $\lfloor h_{2q_0-1}/H_0\rfloor<p/H_0\le M_0=O_G(J^5)$ subtractions per $\bmod H_0$ step (since $h_{2q_0-1}<p\le 2M_0$ and $H_0\ge 2$).
By \Cref{lem:signed-tm-arith}, each of these remainders therefore takes $O_G(J^5\log(2J))$ bit operations; multiplying by the at most $2M_0^2=O_G(J^{10})$ trial-division remainder tests takes $O_G(J^{15}\log(2J))$ bit operations to find $p$.

We enumerate all $p^{2q_0}\le(48Rc_0J^5)^{4\kappa}=O_G(J^{20\kappa})$ tuples $\mathbf{a}\in\Omega$.
For each tuple, we compute $\omega_1(\mathbf{a}),\ldots,\omega_L(\mathbf{a})$ by Horner's rule: this takes $L(2q_0-1)=O_G(J^4)$ multiply-add-remainder steps modulo $p$ (each taking $O_G(J^5(\log(2J))^2)$ bit steps by \Cref{lem:signed-tm-arith}) plus $L=O_G(J^4)$ final $\bmod H_0$ reductions (costing $O_G(J^5\log(2J))$ bit steps each), totaling $O_G(J^9(\log(2J))^2)$ bit steps per tuple.
Next, we test at most $(2L+1)^\kappa=O_G(J^{4\kappa})$ subsets per tuple, storing each subset as at most $2L=O_G(J^4)$ membership bits.
Checking each of the $L$ draws against the $2L$-bit array by scanning with an $O_G(\log(2J))$-bit position counter takes $O_G(L\log(2J))=O_G(J^4\log(2J))$ bit steps per draw, or $O_G(J^8\log(2J))$ per subset; counting $P_0,a$ takes at most $2L+L=O_G(J^4)$ increments of $O_G(\log(2J))$-bit counters ($O_G(J^4\log(2J))$ bit steps), and testing $6RJ\cdot|aH_0-LP_0|\le LH_0$ takes a constant number of arithmetic and comparison operations on $O_G(\log(2J))$-bit integers ($O_G((\log(2J))^2)$ bit steps by \Cref{lem:signed-tm-arith}).
Multiplying the tuple count by the per-tuple cost gives
\[
O_G\left(J^{20\kappa}\cdot\left(J^9(\log(2J))^2+J^{4\kappa+8}\log(2J)\right)\right)
=O_G\left(J^{24\kappa+9}(\log(2J))^2\right)
\]
bit operations (using $\kappa\ge1$, so $20\kappa+9\le 24\kappa+9$ and $24\kappa+8<24\kappa+9$, and $1\le\log(2J)\le(\log(2J))^2$), independently of $B_0$.
By induction on $J\ge2$, we have $2J\le 2^J$ (base $J=2$: $4\le 4$; inductive step: $2(J+1)=2J+2\le 2^J+2^J=2^{J+1}$ since $2\le 2^J$), and at $J=1$ we have $\log(2\cdot 1)=1=J$.
Hence $\log(2J)\le J=\lceil\log u\rceil\le1+\log(2u)\le2\log(2u)$ (since $\log(2u)\ge1$), so this merge selection costs $(\log(2u))^{O_G(1)}$ bit operations with zero dependence on $B_0$.

At the root, the sample has size $s_*=L\le 2L$.
Step~2's simultaneous enumeration on this sample runs in $(2L+1)^{O_G(1)}$ times an absolute polynomial in $B_0+1$ (just as in the internal merges above), and the $3Ra\le s_*$ count comparisons do not depend on $B_0$.
Thus both the internal merges and the root selection preserve an absolute exponent on $B_0+1$.

The complete binary tree has $2^J-1<2u$ internal merges and $2^{J+1}-1<4u$ nodes in total.
The final strict sign checks scan $u$ original tests for each of at most $R^{h+1}$ groups, with two fixed-shape queries per test and group.
Even keeping every sample as a list of at most $L$ leaf indices per node uses at most $4uL$ positions.
Each index lies in $[2^J]$ and needs at most $1+J\le 2+\log u=1+\log(2u)\le 2\log(2u)$ magnitude bits (since $\log(2u)\ge 1$).
Thus the lists take at most $8uL\log(2u)$ bits for indices.

A test has at most $(b+1)^h$ monomial positions, since each exponent ranges from zero to $b$.
With at most $B_0$ bits per coefficient, the $u$ tests use $O_G(u(B_0+1))$ bits including separators, since $b,h$ are fixed by $G$.
A full scan per access therefore costs $O_G(uL\log(2u)+u(B_0+1))$ bit steps, counting a constant number of passes.
For the positive integer $u$, the row-count induction in \Cref{sec:preliminaries} gives $u<2^u$, so monotonicity gives $\log u<\log(2^u)=u$.
Thus $\log(2u)=1+\log u\le1+u$.
Multiplying by $uL\ge0$ gives $uL\log(2u)\le uL(1+u)$.
The cost per scan is therefore $O_G(uL(1+u)+u(B_0+1))$.

The at most $2u-1$ merges and one root enumeration give at most $2u$ computations on samples.
Emitting the $M\le R^{h+1}$ closure descriptions $S_r$ takes $M\cdot O_G((B_0+1)^2)=O_G((B_0+1)^2)$ bit operations by item~2 of \Cref{lem:fixed-qe-eval}, the final checks add at most $2R^{h+1}u$ fixed-shape queries (costing $O_G((B_0+1)^2)$ bit operations each by item~3), and writing the conflict lists $I_r$ (indices of $O(\log(2u))$ bits) and weak signs $\sigma_{r,i}\in\{-1,1\}$ across all $M\le R^{h+1}$ groups takes $O_G(R^{h+1}u\log(2u))=O_G(u\log(2u))$ bit operations.

Since $L\ge1$, we have $2L+1\le 2L+L=3L$.
Both $L$ and $\log(2u)$ are at least one, so each is at most their product.
For integers $i,j\ge0$, raising these bounds to powers $i,j$ respectively and multiplying gives
\[
L^i(\log(2u))^j\le (L\log(2u))^i(L\log(2u))^j=(L\log(2u))^{i+j}.
\]
Taking the largest such exponent bounds all terms of the fixed polynomials in $L$ and $\log(2u)$, with their absolute coefficients summed into the constant.
The sample computations and final checks together number at most $2u+2R^{h+1}u=(2+2R^{h+1})u$, with $R,h$ fixed by $G$.
Before charging for scans, the combined cost is
\[
O_G\left(u(L\log(2u))^{O_G(1)}(B_0+1)^{O(1)}\right),
\]
since $L,\log(2u)\ge1$ and only the powers of these two factors can depend on $G$.

Each access to a stored sample index or an original test takes at least one step in this count.
Since $u,L,B_0+1\ge1$, the scan bound satisfies
\[
uL(1+u)+u(B_0+1)\le 2u^2L(B_0+1)+u^2L(B_0+1)=3u^2L(B_0+1).
\]
Indeed $1+u\le2u$ gives $uL(1+u)\le2u^2L\le2u^2L(B_0+1)$ since $B_0+1\ge1$.
Multiplying $u(B_0+1)$ by $uL\ge1$ gives the second bound $u(B_0+1)\le u^2L(B_0+1)$.
Charging a scan per access multiplies the bound by at most a constant times $u^2L(B_0+1)$.
In the cost before scans, write $q$ for the exponent on $L\log(2u)$ and $e$ for the absolute exponent on $B_0+1$.
Adding exponents of like bases gives
\[
u(L\log(2u))^q(B_0+1)^e\cdot u^2L(B_0+1)
=u^3 L(L\log(2u))^q(B_0+1)^{e+1}.
\]

Here $u\le C_G m$ for a constant $C_G\ge1$.
Multiplying by two gives $0<2u\le 2C_Gm=(2m)C_G$ since $u\ge1$.
Taking logarithms preserves order, and the product rule gives $\log(2u)\le\log(2m)+\log C_G$.
Since $J=\lceil\log u\rceil\le\log u+1=\log(2u)\le\log(2u)+1$, we obtain
\[
J\le\log(2u)+1\le\log(2m)+\log C_G+1
\le(2+\log C_G)\log(2m),
\]
where $\log(2m)\ge1$ since $m\ge1$.
To verify the last inequality explicitly, subtract $\log(2m)+\log C_G+1$ from $(2+\log C_G)\log(2m)$, collect the coefficients of $\log(2m)$ (using $2-1=1$ and the common minus sign on the last two terms), and factor (using $C_G\ge1$ and $\log(2m)\ge1$):
\[
\begin{aligned}
(2+\log C_G-1)\log(2m)-\log C_G-1
&=(1+\log C_G)\log(2m)-(1+\log C_G)\\
&=(1+\log C_G)(\log(2m)-1)\ge0.
\end{aligned}
\]
Thus $J=O_G(\log(2m))$ and $L=c_0J^4=O_G((\log(2m))^4)$.

Since $\log(2u)=1+\log u\le 1+J\le 2J$ (as $J\ge1$), for fixed nonnegative integers $t_1,t_2$ depending only on $G$ we have
\[
L^{t_1}(\log(2u))^{t_2}\le (c_0J^4)^{t_1} (2J)^{t_2}=c_0^{t_1} 2^{t_2} J^{4t_1+t_2}=O_G((\log(2m))^{4t_1+t_2}).
\]
The graph-dependent powers of $L$ and $\log(2u)$ contribute only $(\log(2m))^{O_G(1)}$.
For the scan, we obtain $L(L\log(2u))^q=L^{q+1}(\log(2u))^q$ by distributing the power and collecting factors of $L$, so take $t_1=q+1$ and $t_2=q$.

We have $u\le C_G m\le C_G\tau$ and $B_0=O_G(\tau)$ by hypothesis.
Since $1\le\tau$, choose a constant $D_G\ge1$ with $B_0+1\le D_G\tau$.
For absolute nonnegative integer exponents $t_3,w$, multiplying the powered bounds gives
$u^{t_3}(B_0+1)^w\le(C_G\tau)^{t_3}(D_G\tau)^w=C_G^{t_3}D_G^w\tau^{t_3+w}$.
For the remaining factors $u^3(B_0+1)^{e+1}$ take $t_3=3$ and $w=e+1$, both absolute since $e$ is absolute.
The exponent of $\tau$ is then $3+(e+1)=e+(3+1)=e+4$ by commutativity and associativity.
This gives subdivision cost $O_G\left((\log(2m))^{O_G(1)}\tau^{O(1)}\right)$ with an absolute bit exponent.
\end{proof}

\subsection{The Two Searches}
\label{subsec:searches}

We now package repeated applications of \Cref{loc:subdivision} into one tree-search lemma and use it first to localize possible misses and then to test feasibility.

\begin{lemma}[Subdivision tree]
\leavevmode\phantomsection\label{lem:subdivision-tree}%
Fix positive integers $d',b$ depending only on the graph $G$, a graph constant $C_G\ge1$, and an integer $R\ge2$ large enough for \Cref{loc:subdivision} in dimension $d'$ with degree bound $b$.
Let $m,\tau$ be integers satisfying $1\le m\le\tau$, let $S_0\subseteq\R^{d'}$ be a starting region, let $\mathcal{L}$ be a list of $u\ge0$ integer polynomial tests of degree at most $b$ in $d'$ variables with $u\le C_Gm$ and coefficient lengths $O_G(\tau)$ (counting occurrences separately), and let $\sigma\ge1$ be an integer threshold.
Repeatedly apply \Cref{loc:subdivision} to every node holding at least $\sigma$ tests: for each closed set in the cover, form a child by intersecting the parent region with that set, record valid weak signs for discarded tests, and retain only tests conflicting on that closed cover set.
Then:
\begin{enumerate}
\item The leaf regions cover $S_0$ (empty intersections permitted), each leaf holds strictly fewer than $\sigma$ remaining tests, and every discarded test has a valid weak sign throughout the leaf.
\item If $u<\sigma$, the tree is a single leaf of depth $0$; if $u\ge\sigma$, every path stops at depth at most $j_*=1+\lfloor\log_R(u/\sigma)\rfloor\le1+\log_R(u/\sigma)\le1+\log u$.
\item In all cases, the total number of nodes is at most $2(R\max\{1,u/\sigma\})^{d'+1}$, and each subdivision step has bit cost $O_G\left((\log(2m))^{O_G(1)}\tau^{O(1)}\right)$ with an absolute exponent on $\tau$.
\end{enumerate}
\end{lemma}

\begin{proof}
Every subdivided node holds $v$ tests drawn from $\mathcal{L}$ with $1\le\sigma\le v\le u\le C_Gm$, so \Cref{loc:subdivision} applies with at most $R^{d'+1}$ children, at most $v/R$ remaining tests per child, and bit cost $O_G\left((\log(2m))^{O_G(1)}\tau^{O(1)}\right)$.
Because the group closures cover $\R^{d'}$, the children cover their parent, so induction shows that the leaves cover $S_0$.
Each discarded test has a valid weak sign on the child's group closure, hence on the subset child and all its descendants.
Any test conflicting on a child has witnesses in that child and therefore in its group closure, so it is retained.

By induction on depth $j$, every node at depth $j$ holds at most $u/R^j$ tests: at $j=0$ the count is $u=u/R^0$, and if a subdivided node at depth $j$ has $v\le u/R^j$ tests then each child has at most $v/R\le u/R^{j+1}$ tests.
If $u<\sigma$, the root is not subdivided, giving a single leaf of depth $0$ with $u<\sigma$ tests, no discarded tests, and $1\le2R^{d'+1}=2(R\max\{1,u/\sigma\})^{d'+1}$ since $R\ge2$ and $d'+1\ge2$.

Suppose now that $u\ge\sigma\ge1$.
Then $u/\sigma\ge1$ and $R\ge2$, so $\log_R(u/\sigma)\ge0$ and $j_*=1+\lfloor\log_R(u/\sigma)\rfloor\ge1$ satisfies $\log_R(u/\sigma)<j_*\le1+\log_R(u/\sigma)$.
Since $x\mapsto R^x$ is increasing, $R^{j_*}>u/\sigma$, whence $u/R^{j_*}<\sigma$ and no node at depth $j_*$ can be subdivided.
Moreover, since $\sigma\ge1$, $u\ge1$, and $R\ge2$ (so $\log R\ge1$ and $\log u\ge0$), the change-of-base identity $\log_R u=\log u/\log R$ gives
\[
j_*\le1+\log_R(u/\sigma)\le1+\log_R u=\frac{\log u}{\log R}+1\le1+\log u .
\]

Let $N_j$ count nodes at depth $j$.
Then $N_0=1=R^{(d'+1)0}$, and if $N_j\le R^{(d'+1)j}$ then $N_{j+1}\le R^{d'+1}N_j\le R^{(d'+1)(j+1)}$, proving $N_j\le R^{(d'+1)j}$ for all $j\ge0$.
Put $b_*=R^{d'+1}\ge2$ and write $i=j_*-j$ for $0\le j\le j_*$.
Since no node at depth $j_*$ is subdivided and $1/b_*\le1/2$, the total number of nodes satisfies
\[
\sum_{j=0}^{j_*}N_j
\le\sum_{j=0}^{j_*}b_*^j
=b_*^{j_*}\sum_{i=0}^{j_*}b_*^{-i}
\le b_*^{j_*}\sum_{i=0}^{j_*}2^{-i}
\le2b_*^{j_*},
\]
because $S_*=\sum_{i=0}^{j_*}2^{-i}$ satisfies $S_*/2=S_*-S_*/2=1-2^{-(j_*+1)}\le1$, and multiplying by $2$ gives $S_*\le2$.
Using $j_*\le1+\log_R(u/\sigma)$ gives $R^{j_*}\le R^{1+\log_R(u/\sigma)}=Ru/\sigma$, and hence $2b_*^{j_*}=2(R^{j_*})^{d'+1}\le2(Ru/\sigma)^{d'+1}=2(R\max\{1,u/\sigma\})^{d'+1}$.
\end{proof}

We now combine hidden-vertex normalization, \Cref{thm:affordable}, \Cref{lem:sign-cells}, and the subdivision tree of \Cref{lem:subdivision-tree} to prove \Cref{thm:mixed}.

\begin{proof}[Proof of \Cref{thm:mixed}]
The first search will subdivide the hidden parameter space until few rows still have uncertain activation patterns.
On the other positive rows we can then use the miss test of \Cref{thm:affordable}.
This leaves only a small set of rows that need the full network calculation in a second search, now including the output parameters.

First apply \Cref{lem:clear-denominators} in deterministic polynomial bit time (with an absolute exponent), with denominator product $D\in\Z_{>0}$, to clear all input, label, and cutoff denominators into an equivalent integer instance $(\tilde x_i,\tilde y_i,\tilde\gamma,\tilde B)$ with $|\tilde x_{ij}|,|\tilde y_i|<2^{2\tau}$, $|\tilde\gamma|<2^{3\tau}$, and $|\tilde B|<2^{5\tau}$, preserving feasibility, the signs of $y_i$ and $B$, the nonpositive count $m_{\le 0}$, and (when $B\ge0$) the affordable-positive count $k$.
We therefore replace $(x_i,y_i,\gamma,B)$ by $(\tilde x_i,\tilde y_i,\tilde\gamma,\tilde B)$ for the remainder of the proof, while keeping $\tau$ as the original input bit length (so $1\le m\le\tau$ still holds).

Reject if $B<0$ by \Cref{sec:preliminaries}.
If all positive squares are affordable, set all parameters to zero.
The output is $\relu{0}=0$ since its bias and every incoming weight vanish.
Thus the loss satisfies
\[
\sum_i y_i^2
=\sum_{i:y_i\le0}y_i^2+\sum_{i:y_i>0}y_i^2
\le\sum_{i:y_i\le0}y_i^2+B=\gamma
\]
by affordability and cancellation of the nonpositive baseline in $B=\gamma-\sum_{i:y_i\le0}y_i^2$.
Otherwise at least one positive row exists, since an empty set is affordable.
Also $k$ is strictly below the positive count, since a subset of full size would contain all those rows.
Put $s=\min\{m,1+k+m_{\le 0}\}$.
Both arguments are at least one since $m\ge1$ and $k,m_{\le 0}\ge0$, so $1\le s\le m$.

Next, we justify the preprocessing step in \Cref{thm:mixed}: delete all vertices of $G$ with no directed path to the output, keeping the original input vectors while ignoring coordinates of deleted input vertices.
The output itself is retained because the path of length zero from it to itself uses no edges.
Every parent of a retained neuron has a path to the output by following the edge to that neuron and then its path.
Thus deleting vertices with no such path preserves every retained fan-in.
The retained raw inputs are unchanged, so induction in topological order preserves all retained preactivations and values, including the output.
Conversely we can extend any fit on the smaller graph by assigning the deleted parameters arbitrarily, since none enters the retained computations.

\emph{Step 1. Normalizing the hidden vertices.}
We use positive rescaling~\cite[Section~2]{NeyshaburSS15} at each hidden ReLU.
Whereas the outgoing normalization of Brand, Ganian, and Rocton~\cite[Lemma~1]{BrandGR23} uses a single child, the incoming normalization below allows arbitrary fan-out.
Process hidden vertices in topological order.
At a hidden ReLU collect the $d_v$ incoming weights and the bias into a vector $u$.
If $u=0$ the preactivation and value are identically zero and need no coordinates.
Otherwise choose a nonzero entry $u_j$, possibly the bias, as a pivot.
Set $a=|u_j|>0$ and replace $u$ by $u/a$.
If $u_j>0$ the pivot becomes $u_j/u_j=1$, and if $u_j<0$ it becomes $u_j/(-u_j)=-1$.
Thus we have $d_v+1-1=d_v$ remaining entries, while the zero case needs none, within this bound since $d_v\ge1$.

For incoming weights $w_i$, parent values $x_i$ and bias $b$, put $x=b+\sum_i w_i x_i$.
Factoring $1/a$ out of the sum gives the new preactivation
\[
b/a+\sum_i(w_i/a)x_i=(b+\sum_i w_i x_i)/a=x/a .
\]
If $x\ge0$ then $x/a\ge0$ and $\relu{x/a}=x/a=\relu{x}/a$.
If $x<0$ then $x/a<0$ and both sides vanish.
Multiply each outgoing weight $z$ by $a$.
Since $(az)/a=z$ for $a>0$, the contribution to its child becomes $(az)\relu{x/a}=(az)\relu{x}/a=z\relu{x}$.
Each such edge has its own free weight, so these changes preserve every child preactivation at once.

For a hidden identity vertex we use the normalization and bias transfer of Abrahamsen, Kleist, and Miltzow~\cite[Observation~4 and Section~3.2.3]{AbrahamsenKM21}.
Let $x$ be its incoming weighted sum, $b$ its bias and $z$ a weight to a child with bias $b'$.
The contribution through this edge is $z(x+b)=zx+zb$.
Remove the identity bias and add $zb$ to this child bias.
Then
\[
(b'+zb)+zx=b'+z(x+b),
\]
so the child preactivation stays fixed since all its other terms are unchanged.
Repeat the compensation at every child, adding to the current bias to preserve earlier transfers.

If some incoming weight $a$ is nonzero, divide all incoming weights by $a$.
Writing $x=\sum_i w_i x_i$ for weights $w_i$ and parent values $x_i$, distribution gives
\[
\sum_i(w_i/a)x_i=\frac1a\sum_i w_i x_i=x/a .
\]
Multiply each outgoing weight $z$ by $a$.
The contribution after the bias transfer stays $(az)(x/a)=zx$, also for $a<0$ since the vertex applies the identity.
The pivot is now $a/a=1$ and the bias is zero, leaving $d_v+1-2=d_v-1$ free coordinates.
If all incoming weights are zero the vertex returns zero after bias transfer and needs no coordinates.
This fits the same bound since $d_v\ge1$, including $d_v=1$.

All altered weights and biases are free by \Cref{sec:preliminaries}.
Only incoming entries of the current vertex and its children are modified, and every child comes later in topological order.
Thus no later step changes any earlier normalized entry.
After compensation at all children, each normalization preserves every child's preactivation on every input.
The later values and the output are therefore unchanged by induction.

A hidden ReLU has at most $2(d_v+1)+1$ choices, two signs for each of $d_v+1$ pivots and one zero case.
A hidden identity has at most $d_v+1$ choices, one per incoming weight and one zero case.
A joint choice defines a parameterization called a chart.
Multiplying these finite counts over the hidden vertices gives a bound depending only on $G$, with the empty product equal to one.
Every original parameter vector gives a chart representation with the same prediction on every input and hence the same loss.
Conversely, the prescribed entries in a chart are allowed values and all other entries are free, so every choice of the remaining coordinates gives a valid network.
In particular we never normalize the output, leaving its $t$ weights and one bias as $t+1$ free coordinates.

Summing the hidden bounds $d_v$ for ReLUs and $d_v-1$ for identities gives at most $h$ coordinates as defined before \Cref{thm:mixed}.
In any shorter chart add unused coordinates to reach $h$.
They can be set to zero or discarded without affecting any prediction.
With no hidden vertices $h=0$ and no padding is needed.

\emph{Describing hidden computations by polynomials.}
For each row and hidden vertex list its preactivation for every choice of a piece at each earlier hidden ReLU.
Such a choice, called a mask, replaces each of those ReLUs by zero or by the identity.
Hidden identity vertices always keep their affine preactivations.

For a fixed row the raw inputs are constants.
In a chart each weight and bias is constant or an individual variable, of degree at most one.
Let $H$ count the hidden vertices and number them in topological order with indices $j=1,\ldots,H$.
Suppose that before vertex $j$ all computed masked values have degree at most $j-1$, which holds initially for the raw inputs.
Multiplication by an edge weight gives degree at most $(j-1)+1=j$ since monomial exponents add in products.
A zero product also satisfies this bound.
Adding the incoming contributions and the bias cannot raise the degree above $j$, since the bias has degree at most one and sums introduce no higher powers.
Returning this polynomial or zero gives degree at most $j$ for the new value.
The earlier values still have degree at most $j-1\le j$, so the bound holds for all values after vertex $j$.

Let $H_+$ count the hidden ReLUs.
There are two choices per earlier ReLU, hence at most $2^{H_+}$ masks per vertex.
The list therefore has at most $mH2^{H_+}=O_G(m)$ tests of degree at most $H$, since both counts depend only on $G$.
This includes separate occurrences of repeated polynomials and even masks that no parameters realize.
With $H=0$ the list is empty.

Suppose each test on a row has a fixed weak sign on a set of parameters.
The raw row is the same throughout that set.
Inductively suppose we have chosen earlier pieces giving the actual values everywhere on the set.
The list then contains the preactivation for those particular choices at the next vertex.
An identity returns it unchanged.
For a ReLU take the identity if this test is nonnegative throughout the set and zero if it is nonpositive throughout.
If both are possible the test vanishes throughout, so choose either piece once for the whole set.
In all cases the chosen polynomial agrees with the actual value everywhere on the set.
Thus one consistent sequence of pieces suffices per row.

In forming the masked polynomials we use only chart variables and the prescribed constants zero and $\pm1$ for parameters.
The rescaling by real pivot values proved that the charts suffice; it is never performed on the input data.
Let $d_{\max}=\max_v d_v$ over all retained neurons (so $d_{\max}\ge t\ge1$ and $d_{\max}+1\ge2$), and index the retained vertices in topological order with raw inputs at index $0$, retained hidden neurons at indices $1,\ldots,H$, and the output neuron at index $H+1$.
We show by strong induction on $j\in\{0,\ldots,H+1\}$ that every masked preactivation or value at a vertex of index $j$ is a polynomial with integer coefficients of magnitude strictly below $(d_{\max}+1)^j 2^{2\tau}$.
For $j=0$, each raw input is a cleared integer $x_{iu}$ with $|x_{iu}|<2^{2\tau}=(d_{\max}+1)^0 2^{2\tau}$.
For $j\ge1$, each incoming masked value is either $0$ or an earlier masked polynomial from index $j'<j$, hence with integer coefficients strictly below $(d_{\max}+1)^{j'}2^{2\tau}\le(d_{\max}+1)^{j-1}2^{2\tau}$.
Multiplying a polynomial by $0$ yields the zero polynomial (preserving integrality with all coefficients zero), while multiplying by $\pm1$ or a single chart variable maps distinct monomials to distinct monomials, preserving integrality and never increasing coefficient magnitudes.
The bias term is $0$, $\pm1$, or a single chart variable (coefficient $1<2^{2\tau}\le(d_{\max}+1)^{j-1}2^{2\tau}$).
Summing at most $d_v+1\le d_{\max}+1$ such polynomials preserves integrality and, by the triangle inequality, bounds every coefficient magnitude strictly below $(d_{\max}+1)^j 2^{2\tau}$.
Hence every masked polynomial has integer coefficients of magnitude below $(d_{\max}+1)^{H+1}2^{2\tau}$, using at most $2\tau+\lceil(H+1)\log(d_{\max}+1)\rceil+1=O_G(\tau)$ signed bits since $\tau\ge1$.

\emph{Step 2. Setting up the subdivisions.}
Suppose $h>0$.
When subdividing a nonempty list of remaining hidden tests, use \Cref{loc:subdivision} (page~\pageref{loc:subdivision}).
The dimension is fixed by $G$, and we can use the positive degree bound $H+1$.
There are $O_G(m)$ original tests and each has integer coefficients of $O_G(\tau)$ bits, as verified at the end of Step~1.
The weak signs also suffice on the boundaries since either ReLU piece is valid at zero.
When $h=0$, no hidden subdivision is needed and Step~3 uses a single leaf.

\leavevmode\phantomsection\label{loc:hidden-search}\emph{Step 3.
Searching the hidden parameters.}
Recall that the first search uses $h$ hidden coordinates with threshold $s=\min\{m,1+k+m_{\le 0}\}$, while the joint search in Step~4 will use $a=h+t+1$ coordinates (the $h$ hidden coordinates together with the $t$ output weights and one output bias).
Choose $R\ge2$ at the outset at least the larger of the thresholds required by \Cref{loc:subdivision} for dimension $a=h+t+1$ and (when $h>0$) dimension $h$, both with degree bound $H+1$.
Step~1 produces $u_0\le mH2^{H_+}$ hidden tests.
Set $C_{G,0}=\max\{1,H2^{H_+}\}$, so $u_0\le C_{G,0}m$.
Start with the $u_0$ hidden tests.

If $h=0$, use one leaf regardless of $u_0$.
Indeed each remaining hidden vertex has $d_v\ge1$, so its contribution to $h$ is positive for a ReLU and nonnegative for an identity.
The sum defining $h$ can vanish only if every summand is zero, leaving only identities with $d_v-1=0$, that is, $d_v=1$.
Even if hidden vertices remain, there are no hidden variables, so the hidden tests are constant and none can conflict.
Evaluate each directly and record its weak sign on this leaf, choosing either sign for zero.
This leaves no unresolved hidden test, depth $0$, and $1=O_G((m/s)^{h+1})$ nodes since $s\le m$ gives $m/s\ge1$.

If $h>0$, apply \Cref{lem:subdivision-tree} with $d'=h$, $b=H+1$, $S_0=\R^h$, the $u_0\le C_{G,0}m$ hidden tests, and threshold $\sigma=s+1\ge2$.
Each leaf holds strictly fewer than $s+1$ (hence at most $s$) remaining tests, every discarded test has a valid weak sign on the leaf, and the leaf regions cover $\R^h$.
Since $u_0/(s+1)\le u_0/s\le C_{G,0}m/s$ and $1\le C_{G,0}m/s$, the total number of nodes is at most
\[
2\left(R\max\{1,u_0/(s+1)\}\right)^{h+1}\le2(RC_{G,0})^{h+1}(m/s)^{h+1}=O_G((m/s)^{h+1}).
\]

\emph{Resolving the output on a leaf.}
Retain the exact network loss on every nonpositive row and every row with a test still on the leaf list.
A test kept because it conflicts on a group closure may have a fixed sign on the smaller intersection.
Call a row unresolved if it still has a test on the list.
Each such row accounts for at least one remaining test, and occurrences on different rows are separate.
For $h>0$ the leaf has at most $s$ tests since a larger list would have been subdivided.
For $h=0$ it has no remaining test by direct evaluation, and $0\le s$.
Thus the number of unresolved rows is at most $s$.
Since $m_{\le 0}\le m$ and $m_{\le 0}\le1+k+m_{\le 0}$, we have $m_{\le 0}\le s$.
Adding the two list sizes counts every row in their union at least once, even when a nonpositive row is unresolved.
Thus their union has at most $m_{\le 0}+s\le s+s=2s$ rows.

Every other row has a positive label and fixed weak signs for all hidden tests.
By the mask induction its hidden values are polynomials of degree at most $H$ throughout the leaf.
The output has $t$ incoming weights and one bias in addition to the $h$ hidden coordinates.
Its preactivation $z_i$ on each such row is a polynomial in $h+t+1$ variables of degree at most $H+1$ since each weight contributes at most one degree and a direct raw input has degree zero.

For these resolved positive rows list all monomials of degree at most $H+1$, including the constant.
Write $N$ for their number here.
Each exponent has at most $H+2$ choices, so $N\le(H+2)^{h+t+1}$ depends only on $G$.

\emph{Finding the possible misses on this leaf.}
If there are no resolved positive rows, use the empty candidate set.
Otherwise turn just these rows into a sample for a single biased ReLU in dimension $N$.
The new input $u_i$ lists the coefficients of $z_i$ in the monomial order, with zeros for absent terms.
Keep the label $y_i$ and use cutoff $B$.
Since all labels in the new sample are positive, their nonpositive baseline is zero and the adjusted budget is $B-0=B\ge0$.
Write $k'$ for the new affordable count.
Every subset affordable here has the same label squares in the full sample and their sum is at most the original $B$.
In particular a subset attaining $k'$ is affordable in the full sample, so its size satisfies $k'\le k$ by maximality of $k$, even if the entire new sample is affordable.

If the leaf is empty, there is no feasible point whose misses the list must contain.
Otherwise fix any hidden parameter point on the leaf and any output weights and bias.
Let $v$ be the vector of monomial values at this full parameter point, including the value one for the constant monomial.
By polynomial evaluation,
\[
u_i\cdot v+0=\sum_{j=1}^N (u_i)_j v_j=z_i .
\]
Thus weights $v$ and bias zero give exactly the original prediction $\relu{z_i}$ on every row of the new sample.
In the augmented row the bias coordinate contributes $1\cdot0=0$.
Thus the affine residual is
\[
(u_i,1,-y_i)\cdot(v,0,1)=(u_i,-y_i)\cdot(v,1)=u_i\cdot v+(-y_i)\cdot1=z_i-y_i.
\]

If the original point is feasible, the nonpositive rows cost at least their baseline and all other omitted losses are nonnegative.
Thus the total loss on the rows of the new sample is at most $\gamma-\sum_{i:y_i\le0}y_i^2=B$ by subtraction.
Hence these weights and bias are feasible for the new sample.
Each of its rows has the same positive label and the same prediction as before, so it is a miss exactly when it was one originally.
We need only this direction, since the list may contain extra rows.

The new sample is nonempty and $N\ge1$ since the constant is included.
Its coordinates, labels $y_i$ and cutoff $B$ are all integers, since the masked polynomials use only sums and products of the cleared integer data and chart constants $0,\pm1$.
Apply the list construction of \Cref{thm:affordable} to this sample.
Its list contains every miss of every feasible biased ReLU on the new sample, so the same list works for all feasible points on the leaf.
The size is $O((N+1)k')=O_G(k)$ since $N$ depends only on $G$ and $k'\le k$.
For $k=0$ we have $k'=0$ and the list is empty.

Each new coefficient uses $O_G(\tau)$ bits as verified at the end of Step~1.
There are at most $m\le\tau$ rows of $N$ integer coefficients and one integer label $y_i$ (at most $2\tau+1$ signed bits, hence $O(\tau)$ encoded bits) each, together with the integer cutoff $B$ (at most $5\tau+1$ signed bits, hence $O(\tau)$ encoded bits).
The coefficient fields thus take $O_G(mN\tau)=O_G(\tau^2)$ bits, the copied labels take $O(m\tau)=O(\tau^2)$ bits, the row count has unsigned magnitude fitting in $\tau$ digits since $m\le\tau<2^\tau$ (hence $O(\tau)$ encoded bits under \Cref{def:bit-cost}), and $N$ takes $O_G(1)$ bits since the monomial list depends only on $G$.
Together with the cutoff this gives total length $O_G(\tau^2)$, polynomial with an absolute exponent.

Write $u'$ for this length and take $u'\le C'_G\tau^{e_1}$ with a graph-dependent constant $C'_G\ge1$ and an absolute exponent $e_1\ge1$.
For the list computation alone, \Cref{thm:affordable} gives a deterministic bit time bound $C'(u')^{e_2}$ with absolute constants $C',e_2\ge1$.
Raising the length bound to the positive power $e_2$ gives
\[
C'(u')^{e_2}\le C'(C'_G\tau^{e_1})^{e_2}=C'(C'_G)^{e_2}\tau^{e_1e_2}.
\]
Only the multiplier in this bound depends on the graph, since the two absolute exponents multiply.

\emph{Combining the other losses.}
Retain the exact loss on every candidate.
Following the positive-label preactivation bound of Dey, Wang, and Xie~\cite[preprint, Section~5.3]{DeyWX20}, for each resolved positive row outside the candidate set use $(z_i-y_i)^2$ and sum these squares into one polynomial, zero for an empty list.
At $z_i\ge0$ this is the true loss since $\relu{z_i}=z_i$, including the charge $y_i^2$ at zero.
At $z_i<0$ the true prediction is zero.
Distributing and using $y_i z_i=z_i y_i$ gives $(z_i-y_i)^2=z_i^2-z_i y_i-y_i z_i+y_i^2=z_i^2-2z_i y_i+y_i^2$.
Thus the excess of the replacement is
\[
(z_i-y_i)^2-y_i^2
=z_i^2-2z_i y_i+y_i^2-y_i^2=z_i^2-2z_i y_i>0
\]
because $z_i^2>0$ and $-2z_i y_i>0$ for $z_i<0<y_i$.

Summing the row comparisons, with equality on every retained row, shows that the modified total is at least the original total at every point of the leaf.
Any point passing the modified cutoff is therefore feasible.
Conversely, at a feasible point no replaced row can be missed by the candidate guarantee.
Each has positive preactivation, so the replacement leaves every cost unchanged and the point still passes.
This proves both directions without additional sign constraints.

\leavevmode\phantomsection\label{loc:full-search}\emph{Step 4. Searching the hidden and output parameters.}
Since $k\le m$ and $k\le1+k+m_{\le 0}$, we have $k\le s$.
By \Cref{thm:affordable} applied to the lifted sample of dimension $N\le(H+2)^{h+t+1}$ (with $B\ge0$ and affordable miss count $k'\le k$), there is a graph constant $C_1\ge1$ such that the candidate count is at most $C_1k$.
With at most $2s$ rows already retained, the number needing exact network evaluation is at most
$2s+C_1 k\le(2+C_1)s=O_G(s)$, including the case $k=0$.
We also have one aggregate polynomial and the closure conditions of the hidden path.

For each retained row list every preactivation for every mask as before, now including the output.
The same induction with one additional vertex gives degree at most $H+1$ in $a=h+t+1$ variables.
There are at most $(H+1)2^{H_+}$ tests per row, since every vertex has at most $H_+$ earlier ReLUs.
Multiplying the row and test bounds gives test count
$u_1\le (2+C_1)s(H+1)2^{H_+}=O_G(s)$ since $C_1,H,H_+$ depend only on $G$.
Set $C_{G,1}=\max\{1,(2+C_1)(H+1)2^{H_+}\}$, so $u_1\le C_{G,1}s\le C_{G,1}m$ (since $s\le m$).
By the bit-length induction at the end of Step~1, the $u_1$ masked preactivation tests are integer polynomials with $O_G(\tau)$-bit coefficients formed directly from the cleared integer row and the chart.
The hidden path conditions use only the first $h$ variables, so we impose them in the larger space by ignoring the last $t+1$ coordinates, and they do not enter the coefficients of the new polynomials.

Use \Cref{loc:subdivision} (page~\pageref{loc:subdivision}) in the full space whenever tests remain.
Lift the hidden-leaf region to $S_0\subseteq\R^a$ (leaving the last $t+1$ coordinates unconstrained) and apply \Cref{lem:subdivision-tree} with $d'=a=h+t+1\ge1$, $b=H+1$, the $u_1\le C_{G,1}s\le C_{G,1}m$ tests, and threshold $\sigma=1$.
Each leaf holds strictly fewer than $1$ (hence zero) remaining tests, every discarded test has a valid weak sign on the leaf, and the leaf regions cover $S_0$.
Since $\max\{1,u_1\}\le C_{G,1}s$ (as $C_{G,1}\ge1$ and $s\ge1$), the total number of nodes is at most
\[
2(R\max\{1,u_1\})^{a+1}\le2(RC_{G,1})^{a+1}s^{a+1}=O_G(s^{a+1}).
\]

\emph{Testing a full path.}
We need a single parameter point satisfying all the closure conditions along both paths.
Their intersection may be empty even if each condition separately has a witness.
For every test that ceased to conflict use a valid weak sign on the closure where this occurred.
It remains valid on the intersection since that intersection is a subset of the closure.
The signs therefore apply simultaneously.
If either piece can be used at a tie, both return zero.
Even choices made at different stages then give the same value.
The mask induction now gives the exact output on each retained row throughout the intersection.

Write $A$ for the aggregate and $I$ for the retained row indices.
For each $i\in I$, let $z_{i,\mathrm{out}}$ be the masked output preactivation polynomial selected by the full-search (Step~4) leaf's consistent hidden-ReLU weak signs.
Define the masked output polynomial $p_i$ by setting $p_i=z_{i,\mathrm{out}}$ if that leaf assigns weak sign $+1$ ($z_{i,\mathrm{out}}\ge0$) to the corresponding output test occurrence and $p_i=0$ if it assigns weak sign $-1$ ($z_{i,\mathrm{out}}\le0$); if $z_{i,\mathrm{out}}$ vanishes identically on the intersection, both choices evaluate to $0$ pointwise on the intersection (preserving the exact output there).

Conjoin the path conditions with the single comparison
\[
A+\sum_{i\in I}(p_i-y_i)^2-\gamma\le0 .
\]
The sum is zero when $I$ is empty.
Every residual $p_i-y_i$ has degree at most $H+1$ (since $p_i$ is either a masked output preactivation of degree at most $H+1$ or the zero polynomial of degree $-\infty$, in which case $p_i-y_i=-y_i$ has degree $0$, or $-\infty$ when $y_i=0$).
In its square each product of two monomials has degree at most $(H+1)+(H+1)=2(H+1)$ since their exponents add.
The aggregate $A$ sums the squares $(z_i-y_i)^2$ on the replaced rows, with the same degree bound since each $z_i$ is a masked output preactivation.
Adding polynomials can only combine or cancel existing monomials, so their sum still has degree at most $2(H+1)$.
This also holds for an empty sum, and subtracting the constant $\gamma$ adds at most a degree-zero term.

Set $C_G=\max\{C_{G,0},C_{G,1}\}$.
By \Cref{lem:subdivision-tree}, each tree has depth $0$ when not subdivided and otherwise depth at most $1+\log(C_Gm)=1+\log C_G+\log m\le1+\log C_G+\log(2m)$ (since $m\ge1$).
Counting both roots therefore gives at most $2(2+\log C_G+\log(2m))=O_G(1+\log(2m))$ levels along a path through both trees.
Each selected closure has a bounded number of bounded-degree comparisons by the construction.
Adding the one loss comparison therefore leaves a Boolean combination of $O_G(1+\log(2m))$ bounded-degree sign tests.

For the final loss polynomial $A+\sum_{i\in I}(p_i-y_i)^2-\gamma$, each $p_i-y_i$ (or $z_i-y_i$ in $A$) has integer coefficients of magnitude strictly below $((d_{\max}+1)^{H+1}+1)2^{2\tau}\le 2(d_{\max}+1)^{H+1}2^{2\tau}$ and at most $M_*$ monomials, where $M_*\ge1$ depends only on $G$ (since degree and variable count $a$ depend only on $G$; this includes the $p_i=0$ branch, where $p_i-y_i=-y_i$ is a constant polynomial with at most one monomial and coefficient magnitude $|y_i|<2^{2\tau}$).
Squaring expands to at most $M_*^2$ term products, so every coefficient of $(p_i-y_i)^2$ (or $(z_i-y_i)^2$) is an integer of magnitude strictly below $K_1 2^{4\tau}$, where $K_1=4M_*^2(d_{\max}+1)^{2(H+1)}$ depends only on $G$.
The aggregate $A$ uses only resolved positive rows outside the candidate set, so none of its rows belongs to $I$.
Thus $A$ and $\sum_{i\in I}(p_i-y_i)^2$ together contribute at most $m$ squared-residual polynomials, and subtracting $\gamma$ ($|\gamma|<2^{3\tau}<K_1 2^{4\tau}$) adds at most one more integer contribution to the constant term.
Hence every coefficient of the loss polynomial (and every intermediate partial sum during accumulation) is an integer of magnitude strictly below
\[
(m+1)K_1 2^{4\tau}\le K_1 2^{5\tau},
\]
since $m+1\le 2^m\le 2^\tau$ (counting the empty set and the $m$ singletons among all subsets of $[m]$, and using $m\le\tau$).
Thus every coefficient of the loss polynomial uses at most $5\tau+\lceil\log K_1\rceil+1=O_G(\tau)$ signed bits.
Forming all masked polynomials and the loss polynomial uses $O_G(m)=O_G(\tau)$ integer additions and multiplications (with no divisions) on $O_G(\tau)$-bit integers; treating each integer as a fraction with denominator $1$, \Cref{thm:rational} gives polynomial bit time with an absolute exponent on $\tau$.

Each closure predicate is computed in a single subdivision from original integer row tests at that stage.
Their coefficient lengths are $O_G(\tau)$, so the fixed-shape calculations give integer predicates with coefficient lengths $O_G(\tau)$ as well.
We conjoin the resulting predicates without applying elimination to any nested path conditions.

All closure predicates and the loss polynomial therefore have integer coefficients of $O_G(\tau)$ bits.
Apply \Cref{lem:sign-cells} in fixed dimension $a$ at this graph-dependent fixed degree bound.
On each realized sign vector read the signs of the original tests and evaluate their Boolean combination.
For example the loss comparison allows signs $-1$ and zero.
Since each comparison is determined by its sign, so is the result of every Boolean operation.
Every point has a listed vector and every listed vector comes from a point.
Thus even a solution lying only on a boundary is detected and no empty intersection can pass.

Any accepting point has original loss at most the modified loss, hence at most $\gamma$.
Dropping unused chart coordinates, retaining the chart's prescribed entries ($0,\pm1$), assigning arbitrary values to the deleted parameters, and dividing every bias by $D>0$ (by item~2 of \Cref{lem:clear-denominators}) gives a feasible vector on the original graph and unscaled sample.
Conversely a feasible vector has a chart representation with the same predictions.
At each subdivision some child contains this point since the children cover the parent.
The aggregate is exact at this feasible point and the retained rows give the true costs.
Thus the corresponding path passes.

For the $O_G(1+\log(2m))$ integer polynomials tested on each full path, \Cref{lem:sign-cells} at the fixed degree and dimension $a$ takes
\[
O_G\left((1+\log(2m))^{O_G(1)}\tau^{O(1)}\right)
\]
bit time, with absolute exponent on $\tau$.
There are at most polynomially many realized vectors in the list length for this fixed degree and dimension.
Indeed every realized sign vector occurs on a cell, and signs are constant there, so the number of vectors is at most the number of cells.
In the bound $\prod_{i=1}^a(2N_iE_i+1)$ on the cell count, the projected counts $N_i$ and degrees $E_i$ are polynomial in the list length independently of the coefficient lengths.
The product is still polynomial in the list length because the number $a$ of factors is fixed by $G$.
Scanning the Boolean formula for each vector adds only polynomial work in that length, with the same form of bound.

\emph{Step 5. Total time for the two searches.}
Visit both trees in depth-first order, keeping just the current path and temporary space for one subdivision or leaf test.
At each level retain at most $O_G(m)$ original tests, their weak signs when assigned, a bounded number of selected closure conditions and the next child index.
The child count is bounded in terms of $G$ alone.
Each test or condition has boundedly many coefficients of $O_G(\tau)$ bits, and even a row index needs only $O(1+\log m)=O(\tau)$ bits.
Indeed $\log m\le\log(m+1)\le m\le\tau$ by the subset bound $m+1\le 2^m$ from the loss-polynomial bit-length check above, and $1+\tau\le2\tau$ since $\tau\ge1$.
For each test we can use one bit to record whether a sign is assigned and one bit for the sign.
The child index has bounded length for fixed $G$.
Thus a level uses $O_G(m)\cdot O_G(\tau)+O_G(\tau)=O_G(m\tau)$ bits, including the bounded number of closure conditions, since $m\ge1$.
Multiplying by the depth bound including the root gives
$O_G(m\tau)\cdot O_G(1+\log(2m))=O_G(m\tau(1+\log(2m)))$ bits for the path.
Copying or scanning it on tapes costs at most a constant times this length per scan.

Temporary space can be reused on return.
Let $T$ be the number of steps of a local computation.
Then each tape head moves at most $T$ positions from its starting cell since it moves at most one position per step.
Including cells visited only for reading, this gives at most $T+1+T=2T+1$ positions per tape.
Thus even counting the starting cells, a fixed number of tapes uses $O(T+1)$ temporary space beyond the retained data.
For $T\ge1$ we have $T+1\le2T$, and a zero-step computation needs no new cells.

Since $m\le\tau$, we have $m\tau\le\tau^2$, so one scan costs $O_G(\tau^2(1+\log(2m)))$ bit steps.
For a term with local cost factor $(1+\log(2m))^u\tau^v$, multiplying by $\tau^2(1+\log(2m))$ adds exponents on equal bases, giving $(1+\log(2m))^{u+1}\tau^{v+2}$.
If $u$ depends only on $G$ and $v$ is absolute, the same holds for $u+1$ and $v+2$, respectively.
Even one path scan per local step therefore preserves a bound of the form
$O_G\left((1+\log(2m))^{O_G(1)}\tau^{O(1)}\right)$
per visit since $m\le\tau$.
Here the absolute powers from subdivision, screening, path testing and scanning can be added to bound products of costs, independently of the graph.
For sums, take nonnegative exponents, increasing any negative exponent to zero since both bases are at least one.
Then the sum of the exponents on either base dominates each individual exponent on that base, and adding the constant multipliers bounds the total.

In a tree of $N$ nodes each nonroot node is entered once from its parent, giving $N-1$ descents.
There is one return per descent, so including the initial visit gives $1+2(N-1)=2N-1\le2N$ visits.

The first tree has $O_G((m/s)^{h+1})$ nodes and hence at most that many leaves.
Each such leaf starts a tree with $O_G(s^{a+1})$ nodes.
Let $N$ be the first tree's node count and choose $K_G\ge1$ so each second tree has at most $K_Gs^{a+1}$ nodes.
With at most $N$ leaves the total node count is bounded by
\[
N+NK_Gs^{a+1}=N(1+K_Gs^{a+1})\le NK_G(1+s^{a+1}),
\]
by factoring out $N$ and using $1\le K_G$ in the first term.
Substituting the first tree bound gives $O_G((m/s)^{h+1}(1+s^{a+1}))$ nodes in total.
Since $s^{a+1}\ge1$, we have $1+s^{a+1}\le s^{a+1}+s^{a+1}=2s^{a+1}$.
The total node count is therefore $O_G((m/s)^{h+1}s^{a+1})$.

Index all these trees by $j$ and let $N_j$ count the nodes of tree $j$.
Summing the visit bounds gives $\sum_j(2N_j-1)\le\sum_j2N_j=2\sum_jN_j$ by dropping the subtractions and factoring out two.
Starting and finishing a second search use at most two more moves per first-tree leaf, one to the second root and one back.
There are at most $N$ such leaves and $N\le\sum_j N_j$ since the first tree is included.
Thus the visits and these moves total at most $2\sum_jN_j+2N\le2\sum_jN_j+2\sum_jN_j=4\sum_jN_j$.
The constant in the time bound can absorb this factor of four.
Multiplying by the cost per visit and including the graph-dependent number of charts gives a time bound
\[
K'_G(m/s)^{h+1}s^{h+t+2}
(1+\log(2m))^{O_G(1)}\tau^{O(1)},
\]
where $a+1=(h+t+1)+1=h+t+2$ by the choice of $a$ and $K'_G$ depends only on $G$.
Since $s>0$, the sample powers simplify to
\[
(m/s)^{h+1}s^{h+t+2}
=m^{h+1}s^{h+t+2-(h+1)}
=m^{h+1}s^{t+1}=m^h s^t\cdot ms .
\]

Choose a fixed integer $l\ge1$ at least as large as the graph-dependent exponent on $1+\log(2m)$.
Raising the exponent can only increase the bound since the base is at least one.
By \Cref{lem:log-power}, $(1+\log(2m))^l\le C_l m$ with $C_l=2(2l)^l 2^l\ge1$.

The extra factors now cost $ms\cdot m\le\tau\cdot\tau\cdot\tau=\tau^3$ since $1\le s\le m\le\tau$.
This adds only three to the absolute bit exponent.
The initial budget computation also fits the bound since $m^h s^t\ge1$ and the budget uses an absolute polynomial in $\tau$.
Absorbing the graph-dependent constants into $K_G$ gives the claimed running time.

For positive labels $m_{\le 0}=0$.
If $k\le m^\alpha$ with $0\le\alpha\le1$, then $m^\alpha\ge1$ since $m\ge1$ and $\alpha\ge0$.
Hence
\[
s\le1+k\le1+m^\alpha\le m^\alpha+m^\alpha=2m^\alpha .
\]
Raising to the positive integer power $t$ and multiplying by $m^h$ gives
\[
m^h s^t\le m^h(2m^\alpha)^t
=2^t m^h m^{\alpha t}=2^t m^{h+\alpha t}.
\]
The equalities use $(m^\alpha)^t=m^{\alpha t}$ and $m^hm^{\alpha t}=m^{h+\alpha t}$ by the power rules.
Here $2^t$ depends only on $G$.
At $\alpha=0$ the exponent is $h+0\cdot t=h$, and at $\alpha=1$ it is $h+1\cdot t=h+t$.
\end{proof}

\section{Conditional Lower Bounds for One ReLU}
\label{sec:lower-bounds-one}

We first reduce affine degeneracy to training a single biased ReLU and then obtain a second lower bound by reducing partitioned $k$-SUM to affine degeneracy.
Padding the sample then tunes the affordable miss budget across the full range $0\le\alpha\le 1$, and a separate scalar list encoding extends the single-ReLU lower bound to strictly positive integer data.
In the reductions below $k$ inside $k$-SUM denotes the number of lists, independently of the affordable miss count.
A reduction between decision problems maps each instance to one instance of the target problem (or decides the source instance directly, where stated), preserving yes answers (completeness) and no answers (soundness).
Throughout this section $c'$ denotes the common bit exponent $a$ from \Cref{def:coefficient}.

\subsection{Affine Degeneracy and the Sample Exponent}
\label{subsec:affine-degeneracy}

For an integer $d\ge 1$, a sequence of $N\ge d+1$ points $x_1,\dots,x_N\in\R^d$ is \emph{affinely degenerate} if there exist $d+1$ distinct indices $i_1<\dots<i_{d+1}$ in $[N]$ whose points are \emph{affinely dependent}, meaning that they lie on a common affine hyperplane $\{x\in\R^d : n\cdot x+b_0=0\}$ for some nonzero $n\in\R^d$ and $b_0\in\R$ (equivalently, the $(d+1)\times(d+1)$ matrix with augmented rows $(x_{i_r}^\top,1)$ is singular).

To see the equivalence, let $D$ be this augmented matrix.
It is real and square of size $d+1\ge2$, so the column criterion in \Cref{thm:linear-facts} applies.
The same theorem gives $\det(D^\top)=\det D$.
For coefficients $a_1,\ldots,a_{d+1}$, entry $j$ in the combination of rows is $\sum_{r=1}^{d+1}a_rD_{rj}$.
For the corresponding combination of columns of $D^\top$, entry $j$ is
\[
\sum_{r=1}^{d+1}(D^\top)_{jr}a_r=\sum_{r=1}^{d+1}D_{rj}a_r=\sum_{r=1}^{d+1}a_rD_{rj}
\]
by the definition of transpose and commutativity, respectively.
A vector is zero exactly when every entry vanishes, so the same coefficient choices give zero in the two combinations.
In particular a choice with some $a_r\ne0$ witnesses dependence in one combination exactly when it does in the other.
Since the columns of $D^\top$ are the rows of $D$, these rows are independent exactly when $\det(D^\top)\ne0$, hence exactly when $D$ is nonsingular.

We check the hyperplane condition using the columns of $D$.
The $r$th entry of the product of $D$ with the column $(n,b_0)$ is
\[
\sum_{j=1}^d x_{i_r,j}n_j+1\cdot b_0=n\cdot x_{i_r}+b_0 .
\]
As in the augmented row calculation in \Cref{sec:preliminaries}, $x_{i_r,j}n_j=n_jx_{i_r,j}$ by commutativity and $1\cdot b_0=b_0$.
For a hyperplane containing the points these entries all vanish.
The column $(n,b_0)$ is nonzero since $n\ne0$.
Its entries thus give coefficients, not all zero, of a linear combination of the columns of $D$ equal to zero.
The columns are dependent, so $D$ is singular.

Conversely, if $D$ is singular, its columns are dependent by the same criterion.
The coefficients of a dependence give a nonzero kernel vector $(n,b_0)$.
The product formula gives $n\cdot x_{i_r}+b_0=0$ for every $r\in[d+1]$.
If $n=0$, even the first equation gives $0+b_0=0$, so $b_0=0$ and $(n,b_0)=(0,0)$, contradicting the choice of the vector.
Thus $n\ne0$ and the equations give a common hyperplane.
A sequence with no such dependent tuple is in affine general position.
The \emph{affine degeneracy} problem in dimension $d$ asks whether a given sequence $x_1,\dots,x_N\in\Z^d$ ($N\ge d+1$) is affinely degenerate.

In the sidedness-query decision-tree model (where each query tests the sign of the $(d+1)\times(d+1)$ augmented determinant of $d+1$ input points), Erickson and Seidel~\cite{EricksonS95} initiated and Erickson~\cite{Erickson99} proved an unconditional $\Omega(N^d)$ lower bound for affine degeneracy (after a 1997 erratum to~\cite{EricksonS95} invalidated its general perturbation proof).
Motivated by this bound, Erickson, Har-Peled, and Mount~\cite[Conjecture~1.1 and Theorem~5.3]{EricksonHM06} formulate an affine-degeneracy conjecture (with integer-grid instances in Theorem~5.3), and Munteanu, Omlor, and Phillips~\cite[Conjecture~2]{MunteanuOP26} formulate a conjecture on affine degeneracy on a real RAM.
In the real RAM model a register can hold a real number and an operation such as exact addition takes one step.
We use a separate hypothesis for bounded integers on a deterministic word RAM and require hardness only in arbitrarily large dimensions.

\begin{hypothesis}[Bounded-integer affine-degeneracy hypothesis]
\leavevmode\phantomsection\label{hyp:affine-degeneracy}%
For every $d_0\ge 1$, there exist an integer $d\ge d_0$ and a constant $C_d>0$ such that, for every $\varepsilon>0$, no deterministic word-RAM algorithm with $O_d(\log(N+1))$-bit words decides affine degeneracy of $N\ge d+1$ integer points $x_1,\dots,x_N\in[-N^{C_d},N^{C_d}]^d$ in time $O(N^{d-\varepsilon})$.
\end{hypothesis}

We first explain how a reduction transfers a lower bound on the running time to the leading sample coefficient.
In our first application the source parameter $j$ is the dimension $d$, and the size variable $n$ is the point count $N$.
Later $j$ can instead count lists.

\begin{lemma}[Transferring a sample exponent]
\leavevmode\phantomsection\label{loc:transfer}%
Consider a decision problem with positive integer parameter $j$ and positive integer size variable $n$.
Fix $\beta>0$.
Suppose there are arbitrarily large $j$ for which the following holds.
For every $\varepsilon>0$, no deterministic word-RAM algorithm with $O_j(\log(n+1))$-bit words decides the problem in time $O(n^{\beta j-\varepsilon})$.
Other constants in the source promise, such as $C_d$ in \Cref{hyp:affine-degeneracy}, may be fixed with $j$.

Fix a target family as in \Cref{def:coefficient}.
For each sufficiently large such $j$ fix one graph in this family with $P_j$ parameters, where $P_j/j\to\lambda_0>0$ along these parameters.
Suppose a deterministic procedure either answers the source instance directly or reduces it to a training instance on this graph with the same answer.
Assume the following bounds for a fixed $s\ge1$, independent of $j$.
Assume that reading and writing the source data---including preparing the binary input for the construction from the source words on the word RAM, one bit per simulated tape cell---takes $\widetilde O_j(n)$ word operations.
The deterministic construction, including direct answers, takes $\widetilde O_j(n^s)$ bit operations.
On the branch using training, the reduction respects its promises and gives $m=O_j(n^s)$ and $\tau=O_j(n^s\log(n+1))$.
Then every admissible coefficient $c$ for the target family satisfies
\[
c\ge\frac{\beta}{s\lambda_0}.
\]
\end{lemma}

\begin{proof}
We argue by contradiction: assuming $c<\beta/(s\lambda_0)$, we simulate the input scan, the reduction, and the assumed bit-tape solver on a word RAM via \Cref{lem:tm-to-word-ram}, bound the resulting word-RAM exponent by $A_j+o_n(1)$, show that $A_j/j\to s\max\{0,c\}\lambda_0<\beta$ (contradicting the source lower bound at a sufficiently large hard $j$), and conclude with an auxiliary copying bound showing that sources of $O_j(n)$ integer fields of $O_j(\log(n+1))$ bits each satisfy the $\widetilde O_j(n)$ input-preparation hypothesis in later applications.
We first isolate the subpolynomial bound $(\log(N+1))^b=N^{o(1)}$ for integers $N\ge1$ and every fixed $b\ge0$.
For any $\varepsilon>0$ take $l=\lceil\max\{1,b/\varepsilon\}\rceil$, so $l\varepsilon\ge b$.
Indeed $l\ge b/\varepsilon$, and multiplication by $\varepsilon>0$ preserves the inequality.
\Cref{lem:log-power} applies with $m=N\ge1$ and this fixed positive integer $l$.
It gives $(1+\log(2N))^l\le C_l N$ for a constant $C_l\ge1$.
Adding one and adding $N$ to $1\le N$ give $2\le N+1\le N+N=2N$.
Thus monotonicity of the binary logarithm gives $1=\log 2\le\log(N+1)\le\log(2N)$.
Increasing the upper bound by one gives $\log(N+1)\le\log(2N)\le1+\log(2N)$.
Increase the exponent on a base at least one and then increase the base.
For the next bound use $(1+\log(2N))^{l\varepsilon}=((1+\log(2N))^l)^\varepsilon$ and raise the estimate above to the positive power $\varepsilon$.
Distributing that power over the product gives the last equality in
\[
1\le(\log(N+1))^b\le(1+\log(2N))^{l\varepsilon}
\le(C_l N)^\varepsilon=C_l^\varepsilon N^\varepsilon .
\]

For $N>1$ set $u=(\log(N+1))^b>0$ and $q_N=\log u/\log N$.
Multiplying by $\log N$ gives $q_N\log N=(\log u/\log N)\log N=\log u$ because $\log N>0$.
Since $\log N>0$, the power rule and cancellation give
\[
N^{q_N}=(2^{\log N})^{q_N}=2^{q_N\log N}=2^{\log u}=u
\]
by inversion of the binary logarithm.
Also $\log(C_l^\varepsilon N^\varepsilon)=\varepsilon\log C_l+\varepsilon\log N$ by the product and power rules.
Since $\log(N+1)\ge1$ and $b\ge0$, we have $(\log(N+1))^b\ge1$ and its logarithm is nonnegative.
Taking logarithms in the upper bound and dividing by $\log N>0$ gives
\[
0\le q_N=\frac{\log u}{\log N}
\le\frac{\varepsilon\log C_l+\varepsilon\log N}{\log N}
=\varepsilon+\frac{\varepsilon\log C_l}{\log N}.
\]
The last step splits the fraction and cancels the nonzero factor $\log N$ in the second term of the numerator.
For $N\ge C_l$ with $C_l$ fixed by $\varepsilon$ and $b$, monotonicity gives $\log C_l\le\log N$.
Multiplying by $\varepsilon/\log N>0$ gives $\varepsilon\log C_l/\log N\le\varepsilon$, so $q_N\le\varepsilon+\varepsilon=2\varepsilon$.
For any tolerance $t>0$ choose $0<\varepsilon<t/2$ to get $0\le q_N<t$ eventually, proving $q_N\to0$.

Fix the common $h(P)=o(P)$ and the absolute bit exponent of \Cref{def:coefficient} before choosing $j$.
Write $c'\ge0$ for that exponent, denoted by $a$ in the definition.
Admissibility supplies an algorithm for every graph in the family, so a contradiction for even one of these graphs rules out the proposed coefficient.
Put $c_+=\max\{0,c\}$ and $b_j=c_+P_j+|h(P_j)|$.
We want to replace $m$ by an upper bound.
For $e<0$ and $m>0$, we have $m^e=1/m^{-e}$.
Increasing $m$ increases $m^{-e}$ since $-e>0$, so taking the reciprocal strictly decreases $m^e$.
Since $c_+\ge0$ and $P_j>0$, the product $c_+P_j$ is nonnegative, as is $|h(P_j)|$ by definition.
Multiplying $c\le c_+$ by $P_j>0$ gives $cP_j\le c_+P_j$.
Adding $h(P_j)\le|h(P_j)|$ gives $cP_j+h(P_j)\le c_+P_j+|h(P_j)|=b_j$.
Thus $m^{cP_j+h(P_j)}\le m^{b_j}$ since $m\ge1$.

At fixed $j$, take $F_j$ to be the maximum of one and the two constants in the bounds on $m$ and $\tau$.
Take $n$ at least the larger of their two thresholds, so both bounds hold at once.
Replacing either constant by $F_j$ preserves its upper bound since $n^s$ and $n^s\log(n+1)$ are positive.
Raising them to the nonnegative powers $b_j,c'$ and multiplying gives
\[
\begin{aligned}
m^{b_j}\tau^{c'}
&\le (F_j n^s)^{b_j}(F_j n^s\log(n+1))^{c'}\\
&=F_j^{b_j} F_j^{c'} n^{sb_j} n^{sc'}(\log(n+1))^{c'}\\
&=F_j^{b_j+c'}n^{s(b_j+c')}(\log(n+1))^{c'} .
\end{aligned}
\]
The first equality distributes the powers over products, and the second adds exponents with the same base, using $sb_j+sc'=s(b_j+c')$.
The graph constant and $F_j^{b_j+c'}$ are fixed at this $j$.

Counting the empty set and the $n$ singletons gives $2^n\ge n+1$, hence $\log(n+1)\le n$.
Thus any fixed nonnegative power of this logarithm is bounded by the same power of $n$.
For training this gives
\[
n^{s(b_j+c')}(\log(n+1))^{c'}\le n^{s(b_j+c')+c'}\le n^{\lceil s(b_j+c')+c'\rceil}
\]
by adding exponents and increasing the exponent on $n\ge1$.
For the construction, let $a\ge0$ be the fixed logarithmic exponent hidden in $\widetilde O_j(n^s)$.
Then $n^s(\log(n+1))^a\le n^{s+a}\le n^{\lceil s+a\rceil}$ by the same logarithm bound and $n\ge1$.
For the training input length, taking $a=1$ gives $n^s\log(n+1)\le n^s n=n^{s+1}$.
Thus at fixed $j$ the training length and both time bounds are polynomial in $n$.
The source reading and writing assumption pays for initializing the construction's input tape in $\widetilde O_j(n)$ word operations.
The input uses one simulated tape cell per bit, as required by the source assumption.
Suppose initialization takes $t_0$ operations and each writes at most $c_0$ cells for a fixed constant $c_0$.
Summing this bound over the operations gives at most $c_0t_0$ cell writes.
Thus the input length is at most $c_0t_0=\widetilde O_j(n)$ bits since each bit requires a write, hence polynomial by the logarithm bound above.

The deterministic tape simulation of \Cref{lem:tm-to-word-ram} therefore applies with $O_j(\log(n+1))$-bit words for polynomial addresses.
The constant in the word length bound may depend on $j$ because we fixed $j$ before bounding the polynomial degrees and coefficients.
The simulation uses constant work per step.
We first copy the source input in $\widetilde O_j(n)$ word operations by hypothesis (shown in the auxiliary paragraph at the end of this proof to hold whenever the source has $O_j(n)$ integer fields of $O_j(\log(n+1))$ bits each).
Once the construction has produced the training instance, we can start the training algorithm by copying its $\tau$ input bits to a fresh tape.
At constant work per bit this costs $O(\tau)$, even if we copy the entire instance again.
Since $n\ge1$ and $s\ge1$, we have $n^{s-1}\ge1$ and hence $n\le n\cdot n^{s-1}=n^s$.
For any fixed exponent $a\ge0$, multiplying by the nonnegative factor $(\log(n+1))^a$ gives $n(\log(n+1))^a\le n^s(\log(n+1))^a$.
Thus the $\widetilde O_j(n)$ cost of reading or writing the source data fits in $\widetilde O_j(n^s)$, keeping the same logarithmic factor.

Set $A_j=s(1+b_j+c')=s+s(b_j+c')$.
Both terms are nonnegative, so $A_j$ bounds the exponents of construction and training separately.
For training, $A_j-s(b_j+c')=s\ge0$, hence $n^{s(b_j+c')}\le n^{A_j}$ since $n\ge1$.
In particular $A_j\ge s$, so $n^s\le n^{A_j}$ since $n\ge1$.
By the input length bound, writing the training input takes $O(\tau)=O_j(n^s\log(n+1))$ work.
Multiplying the power comparison by $\log(n+1)>0$ gives $n^s\log(n+1)\le n^{A_j}\log(n+1)$.

Take the largest of one, $c'$ and the fixed powers of logarithms in the construction and source scans.
Since $n$ and $\log(n+1)$ are at least one, each cost is bounded by a constant times $n^{A_j}$ times this common logarithmic power.
Write $b$ for this largest power and $C_j$ for the sum of the cost constants.
In symbols, if $u\le A_j$ and $v\le b$, increasing the two exponents gives
$n^u(\log(n+1))^v\le n^{A_j}(\log(n+1))^b$.
For the finitely many costs with constants $C_{j,i}$, distributivity gives
$\sum_i C_{j,i}n^{A_j}(\log(n+1))^b=(\sum_i C_{j,i})n^{A_j}(\log(n+1))^b$,
with $\sum_i C_{j,i}=C_j$ fixed once $j$ is fixed.
For $n>1$ the total time is at most
\[
C_j n^{A_j}(\log(n+1))^b=C_j n^{A_j}n^{q_n}=C_j n^{A_j+q_n}
\]
by the definition of $q_N$ with $N=n$ and addition of exponents.
Since $b$ is fixed for this $j$, we have $q_n\to0$, giving time $O_j(n^{A_j+o_n(1)})$.

Taking tolerance $\lambda_0/2>0$ in the limit of $P_j/j$ gives $|P_j/j-\lambda_0|<\lambda_0/2$ eventually.
Thus $P_j/j>\lambda_0-\lambda_0/2=\lambda_0/2$ and hence $P_j>j\lambda_0/2\to\infty$.
Indeed, for any $T>0$, taking $j>2T/\lambda_0$ in this range gives $j\lambda_0/2>T$ since $\lambda_0>0$.
The definition of $h(P)=o(P)$ now gives $h(P_j)/P_j\to0$.
The distance to zero is unchanged by absolute value since $\left||u|-0\right|=|u-0|$ for real $u$.
Thus the product rule for limits gives
\[
\frac{|h(P_j)|}{j}=\frac{|h(P_j)|}{P_j}\frac{P_j}{j}
\rightarrow 0\cdot\lambda_0=0 .
\]
Indeed, with tolerance one we eventually have $P_j/j<\lambda_0+1$.
For any $\varepsilon>0$ we also eventually have $|h(P_j)|/P_j<\varepsilon/(\lambda_0+1)$ since $\lambda_0+1>0$.
Multiplying these bounds on the nonnegative factors gives $0\le |h(P_j)|/j<\varepsilon$.

In $A_j=s(1+b_j+c')$, substitution and regrouping give
$1+b_j+c'=(1+c')+c_+P_j+|h(P_j)|$.
For $j>0$, multiplying each summand by $1/j$ and keeping $s$ outside gives
\[
\frac{A_j}{j}
=s\left(\frac{1+c'}{j}+c_+\frac{P_j}{j}+\frac{|h(P_j)|}{j}\right)
\rightarrow s c_+\lambda_0
\]
since $(1+c')/j\to0$ for fixed $c'$ by the limit calculation for a fixed numerator in \Cref{sec:preliminaries}, $P_j/j\to\lambda_0$ by hypothesis and the last term tends to zero as just proved.
Distributing the subtraction and factoring out $s$ and then $c_+$ in the middle term gives
\[
\frac{A_j}{j}-s c_+\lambda_0=s\left(\frac{1+c'}j+c_+\left(\frac{P_j}j-\lambda_0\right)+\frac{|h(P_j)|}j\right).
\]
Applying the triangle inequality with $s>0$ and $c_+\ge0$ gives
\[
\left|\frac{A_j}{j}-s c_+\lambda_0\right|
\le s\left(\frac{1+c'}j+c_+\left|\frac{P_j}j-\lambda_0\right|+\frac{|h(P_j)|}j\right).
\]
For $\varepsilon>0$ the first and last terms in parentheses are eventually each below $\varepsilon/(3s)$ since $s>0$.
If $c_+=0$ the middle term vanishes, and otherwise we take tolerance $\varepsilon/(3sc_+)$ in the ratio limit to bound that term by $\varepsilon/(3s)$ as well.
Indeed, when $c_+>0$, multiplication by $c_+$ preserves the strict bound and gives
$c_+|P_j/j-\lambda_0|<c_+\varepsilon/(3sc_+)=\varepsilon/(3s)$ by cancellation.
Taking $j$ beyond all three thresholds gives an error below $s\cdot3\varepsilon/(3s)=\varepsilon$.

Suppose $c<\beta/(s\lambda_0)$.
For $c\le0$ we have $c_+=0<\beta/(s\lambda_0)$ since $\beta,s,\lambda_0>0$.
For $c>0$ we have $c_+=c<\beta/(s\lambda_0)$ by assumption.
Multiplying by $s\lambda_0>0$ gives $s c_+\lambda_0<\beta$.
Eventually $|A_j/j-s c_+\lambda_0|<\beta-s c_+\lambda_0$ by the limit.
Since a number is at most its absolute value, adding $s c_+\lambda_0$ to both sides of
$A_j/j-s c_+\lambda_0\le |A_j/j-s c_+\lambda_0|$ gives
$A_j/j\le s c_+\lambda_0+|A_j/j-s c_+\lambda_0|<s c_+\lambda_0+\beta-s c_+\lambda_0=\beta$.

Since hard indices are arbitrarily large, choose one such $j$ beyond this threshold and fix the program for its graph.
Since $j>0$ gives $A_j<\beta j$, put $\varepsilon=(\beta j-A_j)/2>0$.
Multiplying by two gives $2\varepsilon=\beta j-A_j$, so adding $A_j-2\varepsilon$ to both sides gives $A_j=\beta j-2\varepsilon$.
At this fixed $j$ the $o_n(1)$ term is below $\varepsilon$ for all sufficiently large $n$.
The resulting exponent is below $A_j+\varepsilon=(\beta j-2\varepsilon)+\varepsilon=\beta j-\varepsilon$.
Thus $n^{A_j+q_n}\le n^{\beta j-\varepsilon}$ for all sufficiently large $n$, since $n>1$ and $q_n$ is the vanishing term above.
The upper bound $\beta j-\varepsilon=A_j+\varepsilon$ is positive since $A_j\ge s\ge1$.

At this fixed $j$ the construction and the chosen graph algorithm together form one deterministic program.
If the construction returns an answer, the program stops there.
Otherwise it runs the graph algorithm on the constructed instance.
The sum of the two time bounds covers both branches because the omitted cost in the first branch is nonnegative.
Its time is $O(n^{\beta j-\varepsilon})$ since an asymptotic upper bound need only hold for all sufficiently large $n$.
This contradicts the choice of $j$ and proves the coefficient bound.

\emph{Copying word-RAM integer fields.}
As an auxiliary bound showing that the reductions below satisfy the $\widetilde O_j(n)$ input-preparation hypothesis of this lemma, suppose the source has $O_j(n)$ integer fields of $O_j(\log(n+1))$ bits each.
Increasing the word length constant lets us read each field in one word.
To copy a field to a bit tape, write its sign and handle zero with a single magnitude bit.
For a positive magnitude, store successive powers of two by doubling from one until the next power exceeds the magnitude.
Visit the stored powers in decreasing order.
Write one and subtract the power if it fits in the remaining magnitude, and write zero otherwise.
Before testing a power the remainder is less than twice that power, initially by the stopping rule.
For a tested power $t$ and remainder $r<2t$, writing one leaves $0\le r-t<2t-t=t$ since $r\ge t$.
Writing zero leaves $r<t$ unchanged.
If $t>1$, the next power is $t/2$, so the new remainder is less than $t=2(t/2)$ in both cases.
Throughout, the original magnitude equals the remainder plus the sum of the powers at which we wrote one.
Initially the sum is zero and the remainder is the original magnitude.
Writing zero changes neither term, while writing one subtracts the same power from the remainder that it adds to the sum.
After the last test, both cases give $0\le r'<1$ for the new integer remainder $r'$ since $t=1$.
It must therefore be zero, so the written bits represent the magnitude.

For a positive magnitude of $b_*$ bits without leading zeros the leading one has position $b_*-1$, counting from zero.
The magnitude is therefore at least $2^{b_*-1}$ and less than $2^{b_*}$.
The stored powers have positions zero through $b_*-1$, giving $b_*$ powers.
Indeed, for $0\le i\le b_*-1$ we have $2^i\le2^{b_*-1}$ by monotonicity, so none of these powers exceeds the magnitude.
Doubling the last gives $2\cdot2^{b_*-1}=2^{b_*}$, the first excessive power.
Its leading one has position $b_*$, so it needs $b_*+1$ bits.

Choose $K_j>0$ with $b_*\le K_j\log(n+1)$ by the source field bound.
Using $1\le\log(n+1)$ and factoring gives $b_*+1\le K_j\log(n+1)+\log(n+1)=(K_j+1)\log(n+1)$.
Since $\log(n+1)\ge1$, adding this bit preserves the $O_j(\log(n+1))$ bound and the power fits in one word after increasing the word constant.
Even the count $b_*$ fits in that word since $b_*<2^{b_*}$ by the positive integer bound in the preliminaries, and every position is smaller.
With constant work per power, each field takes $O_j(\log(n+1))$ operations, including constant work for a zero field.
Multiplying by the $O_j(n)$ fields gives $O_j(n\log(n+1))$ word operations in total.
\end{proof}

\subsection{Training One ReLU from Affine Degeneracy}
\label{subsec:affine-training}

Our reduction adapts the shifted copies and integer determinant estimates in the halfspace discrepancy constructions of Munteanu, Omlor, and Phillips~\cite[proofs of Theorems~6 and~8]{MunteanuOP26}.
In dimension at least two a shift along the first coordinate, as in their proof of Theorem~8, can be parallel to a witness hyperplane.
For example, let $e_1,e_2$ be the first two coordinate unit vectors.
The hyperplane $x_2=0$ has nonzero normal $e_2$.
For every point $x$ on it and every $t>0$, the shifts $x+t e_1$ and $x-t e_1$ have first coordinates $x_1+t$ and $x_1-t$ since $(e_1)_1=1$.
Their difference is $(x_1+t)-(x_1-t)=t+t=2t>0$, so the points are distinct.
Both remain on the hyperplane since $(x\pm t e_1)_2=x_2\pm t\cdot0=0$.
Thus the affine function $x\mapsto e_2\cdot x=x_2$ gives zero at both shifted points as well as at $x$.
In \Cref{thm:affine-degeneracy} we choose one direction for the whole input.
For each dependent tuple we find a hyperplane through it whose normal has nonzero inner product with this direction.

We use the following cofactor identity to bound the integer coefficients of a hyperplane through a dependent tuple, to rule out near-vanishing on an affinely independent tuple, and again later to bound sign changes along a moment curve.

\begin{lemma}[Cofactor kernel vector]
\leavevmode\phantomsection\label{lem:minor-kernel}%
Let $r\ge 1$ be an integer and let $A$ be a real $(r+1)\times r$ matrix.
For each $i\in[r+1]$, write $A_{-i}$ for the $r\times r$ matrix obtained by deleting row $i$ of $A$, and put $\lambda_i=(-1)^{i+1}\det A_{-i}$.
Then $\sum_{i=1}^{r+1}\lambda_i A_i=0$, where $A_i$ is row $i$ of $A$ (equivalently $A^\top\lambda=0$).
Moreover, if $A$ has integer entries of magnitude at most an integer $U\ge 1$, then $\lambda\in\Z^{r+1}$ and $\|\lambda\|_\infty\le r!U^r$.
\end{lemma}

\begin{proof}
Fix any column index $j\in[r]$.
Prepend a copy of column $j$ of $A$ as a new first column to form a real $(r+1)\times(r+1)$ matrix $M$.
Columns $1$ and $j+1$ of $M$ are identical, so $\det M=0$ by the repeated-column rule in \Cref{thm:linear-facts}.
Expand $\det M$ down its first column by the cofactor formula in \Cref{thm:linear-facts}.
Deleting row $i$ and column $1$ of $M$ leaves $A_{-i}$, so
\[
0=\det M=\sum_{i=1}^{r+1} M_{i1}(-1)^{i+1}\det A_{-i}=\sum_{i=1}^{r+1}\lambda_i A_{ij}.
\]
The final sum is coordinate $j$ of $\sum_{i=1}^{r+1}\lambda_i A_i$ and entry $j$ of $A^\top\lambda$.
Since this holds for every $j\in[r]$, both vectors are zero.

Now suppose that every entry of $A$ is an integer of magnitude at most $U\ge 1$.
For each $i\in[r+1]$, the determinant count in \Cref{sec:preliminaries} expresses $\det A_{-i}$ as a sum of $r!$ signed products of $r$ entries of $A_{-i}$.
Each signed product is an integer of magnitude at most $U^r$, so $\det A_{-i}$ and $\lambda_i=(-1)^{i+1}\det A_{-i}$ are integers, and the triangle inequality gives $|\lambda_i|=|\det A_{-i}|\le r!U^r$.
Since this holds for every $i\in[r+1]$, we have $\|\lambda\|_\infty\le r!U^r$.
\end{proof}

We also record the triple-ReLU second-difference identity used in our affine-degeneracy, chain, and two-block reductions.

\begin{lemma}[Triple-ReLU second-difference identity]
\leavevmode\phantomsection\label{lem:triple-relu}%
For all real numbers $z,\eta$ and $\rho\ge0$,
\[
\relu{z+\rho\eta}-2\relu{z}+\relu{z-\rho\eta}=\relu{\rho|\eta|-|z|}.
\]
\end{lemma}

\begin{proof}
Put $u_+=\relu{z+\rho\eta}$, $u_0=\relu{z}$, and $u_-=\relu{z-\rho\eta}$.
Replacing $\eta$ by $-\eta$ exchanges $u_+$ and $u_-$ and preserves $|\eta|$.
The exchanged terms both have coefficient one and $u_0$ is unchanged, so both sides stay the same.
We may therefore take $\eta\ge0$.
Put $a_0=\rho|\eta|\ge0$.
Adding $z$ to $-a_0\le0\le a_0$ gives $z-a_0\le z\le z+a_0$.
The breakpoints $-a_0\le0\le a_0$ give four intervals covering the real line.
Whenever $|z|\ge a_0$, subtracting $|z|$ gives $\rho|\eta|-|z|=a_0-|z|\le0$, so the maximum with zero is zero.
\begin{itemize}
\item If $z\le-a_0$, even the largest preactivation $z+a_0$ is nonpositive.
All three predictions are therefore zero, giving $0-2\cdot0+0=0$ on the left.
Also $|z|\ge a_0$, so the right side is zero.
\item If $-a_0\le z\le0$, then $z+a_0\ge0$ and $z-a_0\le z\le0$.
Thus $u_+=z+a_0$ and $u_0=u_-=0$, so the left side is $(z+a_0)-2\cdot0+0=z+a_0$.
Since $|z|=-z$, the right side is $\relu{a_0+z}=a_0+z$.
\item If $0\le z\le a_0$, then $z+a_0\ge z\ge0$ and $z-a_0\le0$.
Thus $u_+=z+a_0$, $u_0=z$ and $u_-=0$ by the maximum formula.
The left side is $(z+a_0)-2z+0=a_0-z$.
The right side is $\relu{a_0-z}=a_0-z$ since $|z|=z\le a_0$.
\item If $z\ge a_0$, even $z-a_0$ is nonnegative.
Collecting the $z$ terms on the left gives $(z+a_0)-2z+(z-a_0)=(1-2+1)z+a_0-a_0=0$, since $1-2+1=0$ and the offsets cancel.
Also $|z|\ge a_0$, so the right side is zero.
\end{itemize}
At each tie both pieces of the ReLU give zero on the tied argument.
When $\eta=0$ we have $a_0=\rho|0|=0$, so the two middle intervals are both $[0,0]$ and all four cases give zero there.
\end{proof}

The cofactor identity and bound of \Cref{lem:minor-kernel} let us choose one universal shift direction for all tuples and bound the number of near-vanishing points on any nondegenerate set.
We isolate both geometric lemmas before stating \Cref{thm:affine-degeneracy}, since they are also reused in \Cref{subsec:stable-chain}.

\begin{lemma}[Universal shift direction and bounded normalized hyperplane]
\leavevmode\phantomsection\label{lem:shift-direction}%
Let $d\ge1$ and $U\ge1$ be integers, and put $H=d!U^d$, $J=2H+1$, and $v=(1,J,\dots,J^{d-1})\in\Z^d$.
Then $\|v\|_1\ge1$, and for any $N\ge d+1$ integer points $x_1,\dots,x_N\in[-U,U]^d$:
\begin{enumerate}
\item For every nonzero integer vector $n\in\Z^d$ with $\|n\|_\infty\le H$, the dot product $n\cdot v$ is a nonzero integer (hence $|n\cdot v|\ge1$).
\item Whenever $x_1,\dots,x_N$ contain an affinely dependent $(d+1)$-tuple $x_{i_1},\dots,x_{i_{d+1}}$, there exists $(w^*,b^*)\in\mathbb{Q}^d\times\mathbb{Q}$ such that $w^*\cdot x_{i_s}+b^*=0$ for all $s\in[d+1]$, $w^*\cdot v=1$, $\|w^*\|_\infty\le H$, and $|b^*|\le H\le dUH$.
\end{enumerate}
\end{lemma}

\begin{proof}
Since $d,U$ are positive integers, $H=d!U^d\ge1$ and $J=2H+1>1$ are integers, so $v\in\Z^d$ and $\|v\|_1\ge |v_1|=1$.

For item~1, let $n\in\Z^d\setminus\{0\}$ satisfy $\|n\|_\infty\le H$, and let $k_0\in[d]$ be the smallest index with $n_{k_0}\ne0$.
Using $v_j=J^{j-1}$ and omitting earlier zero terms, split off the term at $k_0$ and factor out $J^{k_0-1}$ to obtain
\[
n\cdot v=\sum_{j=k_0}^d n_jJ^{j-1}=J^{k_0-1}(n_{k_0}+JT),\qquad
T=\sum_{j=k_0+1}^d n_jJ^{j-k_0-1}.
\]
Each $n_j$ is an integer and each power of $J$ has nonnegative integer exponent, so $T\in\Z$ (with $T=0$ if $k_0=d$).
If $T=0$, then $n_{k_0}+JT=n_{k_0}\ne0$.
Otherwise $|T|\ge1$, so $|JT|\ge J=2H+1>H\ge|n_{k_0}|$, preventing $n_{k_0}+JT=0$.
Since $J^{k_0-1}\ge1$ is a positive integer, $n\cdot v$ is a nonzero integer, hence $|n\cdot v|\ge1$.

For item~2, let $D$ be the $(d+1)\times(d+1)$ augmented matrix of the affinely dependent tuple $x_{i_1},\dots,x_{i_{d+1}}$.
Then $D$ is singular by the criterion in \Cref{subsec:affine-degeneracy}.
Let $r$ be the dimension of its row span.
Each row ends in $1$, so one row alone is independent and $r\ge1$; singularity gives $\operatorname{nullity}(D)\ge1$, so by rank plus nullity and equality of row and column ranks in \Cref{thm:linear-facts}, $r=d+1-\operatorname{nullity}(D)\le d$.
Select $r$ linearly independent rows of $D$ to form an $r\times(d+1)$ integer matrix $D_1$ with all entries of magnitude at most $U$ (since $U\ge1$).
Because $D_1$ has row rank $r$, equality of row and column ranks and basis extraction in \Cref{thm:linear-facts} yield $r$ linearly independent columns of $D_1$ indexed by $S\subset[d+1]$; since $|S|=r\le d<d+1$, the complement $[d+1]\setminus S$ is nonempty, so we may pick $j_*\in[d+1]\setminus S$.
List $S\cup\{j_*\}$ in increasing order as $c_1<\dots<c_{r+1}$ with $c_q=j_*$, and form the $(r+1)\times r$ integer matrix $A$ whose row $i$ is the transpose of column $c_i$ of $D_1$.
Apply \Cref{lem:minor-kernel} to $A$ to obtain $\lambda\in\Z^{r+1}$ with $A^\top\lambda=0$ and $\|\lambda\|_\infty\le r!U^r\le d!U^d=H$.

Deleting row $q$ of $A$ leaves $A_{-q}$, whose transpose $A_{-q}^\top$ consists of the $r$ independent columns of $D_1$ indexed by $S$, so $\det A_{-q}=\det A_{-q}^\top\ne0$ by \Cref{thm:linear-facts} and hence $\lambda_q=(-1)^{q+1}\det A_{-q}\ne0$.
Define $z_*=(n,b_0)\in\Z^{d+1}$ by placing $\lambda_i$ at coordinate $c_i$ ($i\in[r+1]$) and $0$ outside $S\cup\{j_*\}$.
Then $z_*\ne0$ (its $j_*$th coordinate is $\lambda_q\ne0$), $\|(n,b_0)\|_\infty=\|\lambda\|_\infty\le H$, and $D_1 z_*=A^\top\lambda=0$.
Every row of $D$ is a linear combination of the rows of $D_1$, so $Dz_*=0$, giving $n\cdot x_{i_s}+b_0=0$ for all $s\in[d+1]$.
If $n=0$, then $b_0=0$, contradicting $z_*\ne0$; thus $n\ne0$.
By item~1, $|n\cdot v|\ge1$.
Setting $w^*=n/(n\cdot v)$ and $b^*=b_0/(n\cdot v)$ gives $w^*\cdot x_{i_s}+b^*=(n\cdot x_{i_s}+b_0)/(n\cdot v)=0$ for all $s\in[d+1]$, $w^*\cdot v=1$, $|w^*_j|=|n_j|/|n\cdot v|\le H$, and $|b^*|=|b_0|/|n\cdot v|\le H\le dUH$ (since $d,U\ge1$).
\end{proof}

Next, on a nondegenerate integer point set, no affine function with positive slope along $v$ can evaluate close to zero at more than $d$ points.

\begin{lemma}[Near-vanishing bound on nondegenerate integer points]
\leavevmode\phantomsection\label{lem:near-vanishing}%
Let $d\ge1$, $U\ge1$, $N\ge d+1$, let $x_1,\dots,x_N\in[-U,U]^d$ be integer points, let $v\in\Z^d\setminus\{0\}$, and set $\rho=1/(2\|v\|_1(d+1)d!U^d)$.
Suppose $(w,b)\in\R^d\times\R$ satisfies $\eta:=w\cdot v>0$ and $|w\cdot x_i+b|<\rho\eta$ for at least $d+1$ distinct indices $i\in[N]$.
Then those $d+1$ indexed points are affinely dependent.
\end{lemma}

\begin{proof}
Let $i_1<\dots<i_{d+1}$ be $d+1$ indices in $[N]$ with $|z_{i_s}|<\rho\eta$, where $z_i=w\cdot x_i+b$, and let $D$ be the $(d+1)\times(d+1)$ integer matrix with augmented rows $(x_{i_s}^\top,1)$ for $s\in[d+1]$.
Suppose for contradiction that the rows of $D$ are linearly independent.
By \Cref{thm:linear-facts}, $D$ is invertible and $\det D\ne0$; since $D$ is integral, $\det D\in\Z\setminus\{0\}$ and hence $|\det D|\ge1$.
Form the $(d+2)\times(d+1)$ matrix $\widetilde{A}$ by appending row $(v^\top,0)$ as row $d+2$ below the $d+1$ rows of $D$.
Apply \Cref{lem:minor-kernel} with $r=d+1$ to $\widetilde{A}$ to obtain $\lambda\in\R^{d+2}$ satisfying $\sum_{s=1}^{d+2}\lambda_s\widetilde{A}_s=0$, where $\lambda_s=(-1)^{s+1}\det\widetilde{A}_{-s}$ and $\widetilde{A}_s$ is row $s$ of $\widetilde{A}$.
Deleting row $d+2$ of $\widetilde{A}$ leaves $D$, so $|\lambda_{d+2}|=|\det D|\ge1$.
For each $s\in[d+1]$, expanding $\det\widetilde{A}_{-s}$ along its last row $(v_1,\dots,v_d,0)$ by the cofactor formula in \Cref{thm:linear-facts} gives
\[
\det\widetilde{A}_{-s}=\sum_{j=1}^d v_j(-1)^{d+1+j}\det(\widetilde{A}_{-s})_{-(d+1),-j}.
\]
Each $d\times d$ submatrix $(\widetilde{A}_{-s})_{-(d+1),-j}$ consists of entries of $D$ of magnitude at most $U$ (since $1\le U$), so each $d\times d$ minor has magnitude at most $d!U^d$ and therefore
\[
|\lambda_s|=|\det\widetilde{A}_{-s}|\le\sum_{j=1}^d |v_j|d!U^d=\|v\|_1 d!U^d .
\]
Multiplying $\sum_{s=1}^{d+2}\lambda_s\widetilde{A}_s=0$ on the right by $\beta=(w_1,\dots,w_d,b)^\top$ gives $\sum_{s=1}^{d+1}\lambda_s z_{i_s}+\lambda_{d+2}\eta=0$, so $\lambda_{d+2}\eta=-\sum_{s=1}^{d+1}\lambda_s z_{i_s}$.
Since $\eta>0$, $|\lambda_{d+2}|\ge1$, and $|z_{i_s}|<\rho\eta$ for each $s\in[d+1]$, the triangle inequality gives
\[
\eta\le|\lambda_{d+2}|\eta
=\left|\sum_{s=1}^{d+1}\lambda_s z_{i_s}\right|
\le\sum_{s=1}^{d+1}|\lambda_s||z_{i_s}|
\le(d+1)\|v\|_1 d!U^d\cdot\rho\eta
=\frac{\eta}{2},
\]
contradicting $\eta>0$.
Thus the rows of $D$ are dependent, $D$ is singular, and $x_{i_1},\dots,x_{i_{d+1}}$ are affinely dependent by the matrix criterion in \Cref{subsec:affine-degeneracy}.
\end{proof}

We also isolate the elementary bit-tape length, scanning, and arithmetic bounds reused across the affine-degeneracy reductions in this section and \Cref{sec:lower-bounds-networks}.

\begin{lemma}[Bit-tape magnitude bounds, max-scan, and signed arithmetic]
\leavevmode\phantomsection\label{lem:bit-tape-ops}%
Fix an integer $d\ge1$, and let $x_1,\dots,x_N\in\Z^d$ ($N\ge1$) be given on a bit tape in standard unpadded signed binary with $U=\max(\{1\}\cup\{|x_{ij}|:i\in[N],j\in[d]\})$ and $W=(N+1)(U+1)\ge2$.
\begin{enumerate}
\item For any fixed finite collection of $d$-dependent integer constants and any fixed $d$-dependent bound $K_d\ge0$ on the number of operations, there exists a constant $j_d\ge0$ (depending only on $d$, those constants, and $K_d$) such that every integer obtained from $N$, $U$, the coordinates $x_{ij}$, and those constants by at most $K_d$ additions, subtractions, multiplications, and pairwise maxima has magnitude at most $W^{j_d}$, and hence signed binary length $O_d(\log(N+1)+\log(U+1))$ (with implicit constant depending only on $d$, those constants, and $K_d$).
\item A deterministic multi-tape Turing machine scans the $Nd$ coordinates once to compute $U$ in linear bit time in the input length $I$ (with $I=O_d(N(1+\log(U+1))+\log(N+1))=O_d(N(1+\log(N+1)+\log(U+1)))$ for unpadded inputs).
\item Each comparison, addition, subtraction, or multiplication of two signed integers of at most $L\ge1$ bits takes $O(L^2)$ bit steps (by \Cref{lem:signed-tm-arith}).
\end{enumerate}
\end{lemma}

\begin{proof}
For item~1, for any fixed constant $C\ge1$ taking $j=\lceil\log C\rceil\ge0$ gives $W^j\ge2^j\ge C$ since $W\ge2$, and $N,U\le W$; start $j$ at the maximum of $0$, $1$, and the initial constant exponents.
If two magnitudes are at most $W^j$, their sum or difference has magnitude at most $2W^j\le W^{j+1}$ (since $W\ge2$), their product at most $W^{2j}$, and their maximum at most $W^j$.
Replacing $j$ by $\max\{j+1,2j\}$ after each of the $O_d(1)$ operations gives a $d$-dependent exponent $j_d$; by item~3 of \Cref{lem:binary-bounds} (taking $\lfloor\log|z|\rfloor+1\le\log(W^{j_d})+1$ for $z\ne0$ and $1$ bit for $z=0$, plus one sign bit), the signed binary length is at most $j_d(\log(N+1)+\log(U+1))+2=O_d(\log(N+1)+\log(U+1))$.

For item~2, scan the $Nd$ coordinates once keeping a running maximum initialized at $1$ without leading zeros.
Copy each magnitude to a work tape without leading zeros (one zero bit for zero) and compare the two strings from the left until at least one string ends.
If the strings have different lengths, the longer string represents the strictly larger magnitude.
Indeed, let the longer unpadded magnitude have $\ell'$ bits and the shorter have $\ell$ bits, with $\ell'>\ell\ge1$.
Then $\ell'\ge\ell+1\ge2$, so the longer magnitude is nonzero and has highest occupied bit $\ell'-1$; hence it is at least $2^{\ell'-1}\ge2^\ell>2^\ell-1$, whereas by item~3 of \Cref{lem:binary-bounds} every $\ell$-bit unpadded magnitude is at most $2^\ell-1$ (including $0$ when $\ell=1$).
If the two strings have equal lengths, they are decided at the first differing bit.
Stopping at the first end scans at most the current field length $b_2$, and overwriting only when the new magnitude is strictly larger takes $O(b_2)$ bit steps; summing over all fields and rewinding takes $O(I)$ bit steps.
By \Cref{lem:binary-bounds}, each unpadded coordinate uses $O(1+\log(U+1))$ bits, so $I=O_d(N(1+\log(U+1))+\log(N+1))=O_d(N(1+\log(N+1)+\log(U+1)))$.
Item~3 follows from \Cref{lem:signed-tm-arith}: each multiplication takes $O(L^2)$ bit steps, and since $L\ge1$ implies $L\le L^2$, the $O(L)$ comparison, addition, and subtraction bounds of \Cref{lem:signed-tm-arith} are also $O(L^2)$.
\end{proof}

We now assemble the reduction from affine degeneracy to exact weak squared-loss training of a single biased ReLU, using three rows per source point and two more for calibration; the statement also records the explicit scaled parameters needed later for budget padding in \Cref{cor:affordable}.
\begin{theorem}[Affine degeneracy to one ReLU, formal statement of part of \Cref{ithm:jump}]
\leavevmode\phantomsection\label{thm:affine-degeneracy}%
For every fixed integer $d\ge 1$, affine degeneracy of $N\ge d+1$ integer points $x_1,\dots,x_N\in\Z^d$ reduces to one instance of exact weak squared-loss training of a single biased ReLU ($\ERM_{C^+_d}$) with $P=d+1$ and $m=3N+2$.
If the input coordinates satisfy $\|x_i\|_\infty\le U$ for an integer $U\ge 1$, the features, labels and threshold can all be integers of bit length $O_d(\log(U+1)+\log(N+1))$, computable on a deterministic Turing machine in time $N\cdot\operatorname{poly}_d(\log(U+1)+\log(N+1))$ from the input points in standard unpadded signed binary.
Moreover, the scaled integer instance has $3N$ triple rows (with labels $A,-2A,A$ per point) and two calibration rows at $D_\rho Mv$ (row $3N+1$, label $M$) and $2D_\rho Mv$ (row $3N+2$, label $2M$), for positive integers $D_\rho=1/\rho,M,A,Q,R$ and $v\in\Z^d$ satisfying $0<\rho\le1$, $Q\ge1$, and $A=2Q/\rho$.
It has threshold $\gamma=6NA^2-(4d+3)Q$, nonpositive baseline $4NA^2$, and adjusted budget $B=2NA^2-(4d+3)Q>0$.
On any yes-instance, it admits a feasible witness $(\rho w^*,b^*)\in\R^d\times\R$ satisfying $w^*\cdot v=1$ and $|b^*|\le R<M$ (in particular, $(\rho w^*)\cdot(-D_\rho Mv)+b^*<0$).
Under \Cref{hyp:affine-degeneracy}, the infimum $c^*$ in \Cref{def:coefficient} for the family of all single biased ReLUs as $d$ varies is $1$.
\end{theorem}

\begin{proof}
We first fix the universal shift direction and normalized hyperplane via \Cref{lem:shift-direction}.
We then construct the triple-point and calibration dataset, verify completeness via \Cref{lem:triple-relu}, establish soundness via calibration and \Cref{lem:near-vanishing}, scale the input vectors by $D_\rho=1/\rho$ to obtain integer features and bound their bit lengths, and finally combine \Cref{loc:transfer} (under \Cref{hyp:affine-degeneracy}) with the upper bound of \Cref{thm:affordable} to deduce $c^*=1$.

\emph{Step 1: Bounded normalized hyperplane.}
Let $x_1,\dots,x_N\in\Z^d$ ($N\ge d+1$) be the given points, and take $U$ to be the maximum of $1$ and the absolute input coordinates.
Put $H=d!U^d$, $J=2H+1$, and $v=(1,J,\dots,J^{d-1})\in\Z^d$ as in \Cref{lem:shift-direction}, so $\|v\|_1\ge1$.
Whenever $x_1,\dots,x_N$ contain an affinely dependent $(d+1)$-tuple $x_{i_1},\dots,x_{i_{d+1}}$, \Cref{lem:shift-direction} provides a normalized witness $(w^*,b^*)\in\mathbb{Q}^d\times\mathbb{Q}$ with $w^*\cdot x_{i_s}+b^*=0$ for all $s\in[d+1]$, $w^*\cdot v=1$, $|w^*_j|\le H$ for all $j\in[d]$, and $|b^*|\le H\le dUH$.
The tuple can affect $w^*,b^*$, but the direction $v$ depends only on $d,U$, so the construction can use it without knowing any dependent tuple.

\emph{Step 2: Construction and parameter roles.}
To detect a hyperplane passing near $d+1$ source points, we place three shifted copies around each $x_i$.
Two large calibration points along $v$ will force the inner product of the weight vector with $v$ close to one.
Write $R=dUH\ge1$ since $d,U,H$ are positive integers, and choose
\[
\begin{split}
\rho&=\frac{1}{2\|v\|_1(d+1)d!U^d},\qquad
Q=3N(2R+1)^2+2R^2,\qquad A=\frac{2Q}{\rho},\\
B_0&=6NA^2,\qquad M=32(d+1)(B_0+R+1),\qquad
\gamma=B_0-4Q(d+1)+Q .
\end{split}
\]
Since $d\ge1$, every factor of $d!$ is at least one and $U^d\ge1$ since $U\ge1$.
Together with $\|v\|_1\ge1$ and $d+1\ge1$, this gives $2\|v\|_1(d+1)d!U^d\ge2$.
Taking reciprocals reverses this positive comparison, so $0<\rho\le1/2\le1$.
Since $R\ge1$, doubling and adding one gives $2R+1\ge3$.
Squaring this positive bound and using $N\ge1$ gives $3N(2R+1)^2\ge3\cdot1\cdot3^2=27$, and $2R^2\ge0$.
Hence $Q\ge1$ and $A=2Q/\rho>0$.
Now $A^2=A\cdot A>0$ since $A>0$, so $B_0=6NA^2>0$ since $N\ge1$.
Hence $B_0+R+1>0$ and $32(d+1)>0$, giving $M>0$.

For each source point $x_i$ ($i\in[N]$), place training points at $x_i+\rho v,x_i,x_i-\rho v$ with labels $A,-2A,A$.
Add two calibration points $Mv,2Mv$ with labels $M,2M$, and use the threshold $\gamma$.
Each of the $N$ indices contributes three rows, and calibration adds two, giving $m=3N+2$.
Repeated inputs still count separately since the loss sums over row indices.

\emph{Step 3: Triple-ReLU identity and completeness.}
For arbitrary ReLU parameters $(w,b)\in\R^d\times\R$, put $\eta=w\cdot v$ and $z_i=w\cdot x_i+b$ ($i\in[N]$).
Writing $x_{i,j}$ for coordinate $j$ of $x_i$, distribute and factor out the common $\rho$ to get
\[
\sum_{j=1}^d w_j(x_{i,j}\pm\rho v_j)=\sum_{j=1}^d w_jx_{i,j}\pm\rho\sum_{j=1}^d w_jv_j .
\]
Adding the bias once gives
\[
w\cdot(x_i\pm\rho v)+b=(w\cdot x_i+b)\pm\rho(w\cdot v)=z_i\pm\rho\eta .
\]
Thus for a fixed $i$ the predictions on the triple are
$u_+=\relu{z_i+\rho\eta}$, $u_0=\relu{z_i}$ and $u_-=\relu{z_i-\rho\eta}$.
Expanding $(u+a)^2=u^2+2au+a^2$ with $a=-A,2A,-A$, respectively, gives the three squared residuals
\[
\begin{aligned}
(u_+-A)^2&=u_+^2-2Au_++A^2,\\
(u_0+2A)^2&=u_0^2+4Au_0+4A^2,\\
(u_--A)^2&=u_-^2-2Au_-+A^2.
\end{aligned}
\]
Write $S_i=u_+^2+u_0^2+u_-^2$.
The constant terms sum to $(1+4+1)A^2=6A^2$.
Collecting the cross terms and factoring out $-2A$ gives
\[
-2Au_++4Au_0-2Au_-=-2A(u_+-2u_0+u_-).
\]
By \Cref{lem:triple-relu},
\[
u_+-2u_0+u_-=\relu{\rho|\eta|-|z_i|}.
\]

Call $G_i=2A\relu{\rho|\eta|-|z_i|}$ the gain at center $i$.
Since $A>0$ and the ReLU is nonnegative, $G_i\ge0$.
Adding the three expanded squares and using the identity for the cross terms gives the loss of this triple as
\[
6A^2+S_i-2A(u_+-2u_0+u_-)=6A^2+S_i-G_i .
\]
Let $L_{\mathrm{cal}}$ be the sum of the two squared calibration residuals.
The total loss $L$ is
\[
L=\sum_{i=1}^N(6A^2+S_i-G_i)+L_{\mathrm{cal}}
=B_0+\sum_{i=1}^N S_i+L_{\mathrm{cal}}-\sum_{i=1}^N G_i ,
\]
since $N\cdot6A^2=B_0$.
Here we sum the constant once per center and use $\sum_i(-G_i)=-\sum_iG_i$ by distributivity, moving the calibration term before the gains by commutativity.

If the source instance is degenerate, choose a dependent tuple of $d+1$ indices.
Step~1 applies to their integer points with the common bound $U$.
Use its $(w,b)=(w^*,b^*)$, so $\eta=w^*\cdot v=1$.
For each of these indices the hyperplane equation gives $z_i=0$.
Since $\rho>0$, the gain there is
\[
G_i=2A\relu{\rho-0}=2A\rho=2(2Q/\rho)\rho=4Q.
\]
In the last equality the two factors of $\rho$ cancel since $\rho>0$, leaving $2\cdot2Q=4Q$.
Writing the distinct chosen indices as $i_1,\ldots,i_{d+1}$, we get
$\sum_{s=1}^{d+1}G_{i_s}=\sum_{s=1}^{d+1}4Q=4Q(d+1)$
by substitution and counting $d+1$ terms, even when some points coincide.
Thus $\sum_i G_i\ge4Q(d+1)$ since the other gains are nonnegative.

For every $i\in[N]$, Step~1 gives $|w_j^*|\le H$ and the input bound gives $|x_{i,j}|\le U$ for every $j\in[d]$.
By the triangle inequality,
\[
|z_i|\le\sum_{j=1}^d|w_j^*||x_{i,j}|+|b^*|
\le\sum_{j=1}^d HU+R=dHU+R=2R .
\]
Here $dHU=dUH=R$ by commutativity and the definition of $R$.
For either sign, $|\pm\rho\eta|=\rho|\eta|$ since changing sign preserves magnitude and $\rho>0$.
The triangle inequality with $\eta=1$ now gives
$|z_i\pm\rho\eta|\le |z_i|+|\pm\rho\eta|=|z_i|+\rho\le2R+\rho\le2R+1$.
At the center we have $|z_i|\le2R\le2R+1$.
For any real $z$, $0\le\relu{z}\le |z|$ since the output is zero for $z\le0$ and $z$ for $z\ge0$.
Squaring preserves order for nonnegative numbers, so each squared prediction is at most $(2R+1)^2$.
Each $S_i$ sums three of these squares, so $S_i\le3(2R+1)^2$.
Summing over the $N$ indices gives $\sum_i S_i\le N\cdot3(2R+1)^2=3N(2R+1)^2$.

For all $w\in\R^d$ and $t=1,2$, factoring out $tM$ gives
\[
w\cdot(tMv)=\sum_{j=1}^d w_j(tMv_j)=tM\sum_{j=1}^d w_jv_j=tM\eta
\]
by the definition $\eta=w\cdot v$.
For $w=w^*$ we have $\eta=1$, so the input $tMv$ has preactivation
$w^*\cdot(tMv)+b^*=tM\eta+b^*=tM+b^*$.
By construction $M\ge B_0+R+1>R$ since $32(d+1)\ge1$ and $B_0>0$.
Here $t\ge1$ and $M>0$ give $tM\ge M$, and $b^*\ge-|b^*|$ by the absolute value bound.
Hence $tM+b^*\ge M-|b^*|\ge M-R>0$.
The prediction equals the preactivation, so the residual is $(tM+b^*)-tM=b^*$.
Summing over $t=1,2$ gives $L_{\mathrm{cal}}=(b^*)^2+(b^*)^2=2(b^*)^2$.
Since $|b^*|\le R$, squaring and multiplying by two gives $L_{\mathrm{cal}}\le2R^2$.
Together the charges satisfy
\[
\sum_i S_i+L_{\mathrm{cal}}\le3N(2R+1)^2+2R^2=Q .
\]
Negating the gain bound reverses its direction, giving $-\sum_i G_i\le-4Q(d+1)$.
Adding this to the charge bound and then adding $B_0$ gives
$L\le B_0+Q-4Q(d+1)=B_0-4Q(d+1)+Q=\gamma$ by commutativity and the definition of the cutoff.

\emph{Step 4: Soundness via calibration and the cofactor bound.}
Conversely, suppose some $(w,b)\in\R^d\times\R$ achieves loss at most $\gamma$.
The denominator of $\rho$ is at least two because the factor $2$ multiplies factors each at least one.
Thus $0<\rho<1$.
Using $Q\ge1$ and $N\ge d+1$ gives
\[
B_0=6N(2Q/\rho)^2=\frac{24NQ^2}{\rho^2}
>24NQ^2\ge24(d+1)Q>4Q(d+1) .
\]
Here $6\cdot2^2=6\cdot4=24$, $1/\rho^2>1$, $Q^2\ge Q$ and $24>4$.
Subtracting $4Q(d+1)$ gives $B_0-4Q(d+1)>0$.
Adding $Q>0$ therefore gives $\gamma=B_0-4Q(d+1)+Q>0$.
Factoring out $Q$ gives $-4Q(d+1)+Q=(-4(d+1)+1)Q$.
The coefficient of $Q$ is $-4(d+1)+1=-4d-4+1=-(4d+3)$ by distribution.
Also $\gamma=B_0-(4d+3)Q<B_0$ since $d\ge1$ and $Q>0$.

Expanding the square gives $0\le(\sqrt{B_0}-1)^2=B_0-2\sqrt{B_0}+1$.
Adding $2\sqrt{B_0}$ to both sides gives $2\sqrt{B_0}\le B_0+1$.
Since $R>0$, $32(d+1)\ge1$ and $\sqrt{B_0}>0$,
\[
M\ge B_0+R+1>B_0+1\ge2\sqrt{B_0}>\sqrt{B_0}.
\]
For $t=1,2$ let $\delta_t$ be the prediction at $tMv$ minus its label $tM$.
Each square is a term of a sum of nonnegative squares, so
$\delta_t^2\le L\le\gamma<B_0$.
Taking square roots gives $|\delta_t|<\sqrt{B_0}$.
By definition the prediction is $tM+\delta_t$.
Since $\delta_t\ge-|\delta_t|$ and $t\ge1$, we have
\[
tM+\delta_t\ge tM-|\delta_t|>M-\sqrt{B_0}>0 .
\]
A ReLU with positive output returns its preactivation, here $w\cdot(tMv)+b=tM\eta+b$.
Subtracting the two residuals cancels the bias,
\[
\delta_2-\delta_1=(2M\eta+b-2M)-(M\eta+b-M)=M\eta-M=M(\eta-1).
\]
Distributing the minus sign leaves $(2M\eta-M\eta)+(b-b)+(-2M+M)=M\eta-M$.

Since $M>0$, the triangle inequality gives
\[
M|\eta-1|=|\delta_2-\delta_1|
\le|\delta_2|+|\delta_1|\le2\sqrt{B_0}.
\]
Now $2\sqrt{B_0}\le B_0+1<B_0+R+1<4(B_0+R+1)$ by positivity of $R$ and $B_0+R+1$.
Dividing by $M$ and canceling $B_0+R+1$ gives
\[
|\eta-1|\le\frac{2\sqrt{B_0}}{M}
<\frac{4(B_0+R+1)}{32(d+1)(B_0+R+1)}=\frac{1}{8(d+1)} .
\]
Both $\eta-1$ and $1-\eta$ are at most $|\eta-1|$.
Adding one to $\eta-1<1/(8(d+1))$ gives $\eta<1+1/(8(d+1))$.
Adding $\eta-1/(8(d+1))$ to $1-\eta<1/(8(d+1))$ gives $1-1/(8(d+1))<\eta$.
Thus
\[
0<1-\frac1{8(d+1)}<\eta<1+\frac1{8(d+1)},
\]
where $8(d+1)>1$ since $d\ge1$.
Taking reciprocals gives $1/(8(d+1))<1$, so subtracting $1/(8(d+1))$ from both sides gives $0<1-1/(8(d+1))$.

Since $\eta>0$ and $2A>0$, $G_i$ is positive exactly when $\rho\eta-|z_i|>0$.
At equality the ReLU argument is zero, giving no gain.
For a positive gain we have
\[
G_i=2A(\rho\eta-|z_i|)\le2A\rho\eta=4Q\eta
\]
since $|z_i|\ge0$ and $2A\rho=4Q$ by Step~3.

If at most $d$ indices had positive gain, all others would contribute zero.
We may count $d$ copies of the upper bound $4Q\eta$ since $Q,\eta>0$.
Summing and multiplying the strict upper bound on $\eta$ by $4Qd>0$ gives
\[
\sum_i G_i\le4Qd\eta
<4Qd\left(1+\frac1{8(d+1)}\right)
=4Qd+\frac{4Qd}{8(d+1)}
=4Qd+\frac Q2\frac d{d+1}<4Qd+\frac Q2 ,
\]
where the equalities use distributivity and $4/8=1/2$, respectively, and the last inequality uses $d/(d+1)<1$ and $Q/2>0$.

Subtracting $Q$ from $\gamma=B_0-4Q(d+1)+Q$ gives $B_0-4Q(d+1)=\gamma-Q$.
Also $4-1/2=(8-1)/2=7/2$.
Adding and subtracting $4Q$ gives $-4Qd=-4Qd-4Q+4Q=-4Q(d+1)+4Q$.
Negating the strict gain bound reverses the inequality, giving $-\sum_i G_i>-4Qd-Q/2$.
Dropping the nonnegative squared charges from the loss in Step~3 and substituting gives
\[
\begin{aligned}
L&\ge B_0-\sum_i G_i>B_0-4Qd-Q/2\\
&=B_0-4Q(d+1)+(4-1/2)Q\\
&=\gamma+(7/2-1)Q=\gamma+5Q/2>\gamma ,
\end{aligned}
\]
contrary to feasibility.
Here $7/2-1=7/2-2/2=(7-2)/2=5/2$ by using a common denominator.
Thus the number of positive gains exceeds $d$.
This count is an integer, so at least $d+1$ distinct indices $i_1<\cdots<i_{d+1}$ in $[N]$ satisfy $|z_i|<\rho\eta$ by the gain criterion above.
Since $\eta>0$ and $\rho=1/(2\|v\|_1(d+1)d!U^d)$, \Cref{lem:near-vanishing} implies that $x_{i_1},\dots,x_{i_{d+1}}$ are affinely dependent.
The source instance is therefore degenerate.

\emph{Step 5. Integer scaling and bit length.}
The graph has $d$ weights and one bias ($P=d+1$).
The reciprocal $D_\rho=1/\rho=2\|v\|_1(d+1)d!U^d$ is a positive integer since $\|v\|_1$ sums absolute integer coordinates and is at least one.
Also $R=dUH$ and $Q=3N(2R+1)^2+2R^2$ are integers.
It follows in order that $A=2QD_\rho$, $B_0=6NA^2$, $M=32(d+1)(B_0+R+1)$ and $\gamma=B_0-4Q(d+1)+Q$ are integers.
This accounts for all four label values $A,-2A,M,2M$ and the cutoff.

Multiply every input vector $x$ by $D_\rho$.
For the triples we get $D_\rho x_i$ and
$D_\rho(x_i\pm\rho v)=D_\rho x_i\pm(D_\rho\rho)v=D_\rho x_i\pm v$ by distributivity and $D_\rho\rho=1$.
For calibration we get $D_\rho Mv$ and $2D_\rho Mv$.
All these vectors have integer coordinates by the integer sums and products just described.
Use weights $\rho w$ and keep $b$ unchanged.
In each term $(\rho w_j)(D_\rho x_j)=(\rho D_\rho)(w_jx_j)$ by regrouping.
Factoring out the common multiplier and using $\rho D_\rho=1$ gives
\[
(\rho w)\cdot(D_\rho x)+b=(\rho D_\rho)(w\cdot x)+b=w\cdot x+b .
\]
Conversely, given weights $\widehat w$ on the scaled inputs, take $w=\widehat w/\rho$ and keep $b$ fixed.
Since $\rho>0$, we have $\rho(\widehat w/\rho)=\widehat w$ and $(\rho w)/\rho=w$.
Thus the weight change is bijective, and the displayed equality applies to every choice of scaled weights.
Thus the predictions and the total loss are preserved in both directions.
In particular, on any yes-instance the scaled witness $(\rho w^*,b^*)$ is feasible with $w^*\cdot v=1$ and $|b^*|\le R<M$; using $\rho D_\rho=1$, $w^*\cdot v=1$, and $b^*\le|b^*|\le R<M$ gives
\[
(\rho w^*)\cdot(-D_\rho Mv)+b^*=-(\rho D_\rho)M(w^*\cdot v)+b^*=-M+b^*<0.
\]
Moreover, the nonpositive baseline is $N(-2A)^2=4NA^2$, and since $A=2Q/\rho$ with $0<\rho\le1$, $Q\ge1$, and $N\ge d+1$ gives $2NA^2=2N(2Q/\rho)^2=8NQ^2/\rho^2\ge 8NQ^2\ge 8NQ\ge 8(d+1)Q$, the adjusted budget satisfies
\[
B=\gamma-4NA^2=2NA^2-(4d+3)Q\ge(8(d+1)-(4d+3))Q=(4d+5)Q>0.
\]

By \Cref{lem:bit-tape-ops}, scanning the $Nd$ input coordinates to compute $U$ takes $O(I)=O_d(N(1+\log(N+1)+\log(U+1)))$ bit steps (where $I$ is the input bit length), and every shared quantity $H,J,v,R,D_\rho,Q,A,B_0,M,\gamma$ and every scaled row coordinate is produced by a $d$-bounded number of integer operations from $N,U,x_i$, hence has signed binary length $O_d(\log(N+1)+\log(U+1))$ (which only increases if a larger coordinate bound $U$ was supplied).
Computing the $O_d(1)$ shared quantities on a work tape and emitting the $3N+2$ scaled rows and $\gamma$ in a second scan takes $O_d(N)$ operations on $O_d(\log(N+1)+\log(U+1))$-bit integers, hence $N\cdot\operatorname{poly}_d(\log(N+1)+\log(U+1))$ bit operations by \Cref{lem:bit-tape-ops} (with an extra $O(I)$ reading cost if input fields are padded).

Consider any dimension $d$ and constant $C_d$ supplied by \Cref{hyp:affine-degeneracy} and inputs in its box.
Then $U\le N^{C_d}$ since every magnitude is at most $N^{C_d}$ and $N^{C_d}\ge1$.
Hence $U+1\le2N^{C_d}$ and
$\log(U+1)\le1+C_d\log N=O_d(\log(N+1))$.
Here $\log(2N^{C_d})=\log 2+C_d\log N=1+C_d\log N$ by the product and power rules.
Since $N\ge1$, monotonicity gives $1=\log 2\le\log(N+1)$ and $\log N\le\log(N+1)$.
Multiplying the second inequality by $C_d\ge0$ and adding gives $1+C_d\log N\le(1+C_d)\log(N+1)$.
There are $(3N+2)(d+1)$ row fields of this bit order, one cutoff and the binary row count.
The count satisfies $3N+2\le5N$ since $2\le2N$.
By the binary length bound, its magnitude uses at most
\[
1+\log(3N+2)\le1+\log(5N)=1+\log 5+\log N
\]
bits, using monotonicity and the product rule.
This is $O(\log(N+1))$ since $\log N\le\log(N+1)$ and $\log(N+1)\ge1$.
Including the cutoff and row count gives at most $5N(d+1)+2\le(5(d+1)+2)N$ fields since $N\ge1$.
Indeed $2\le2N$ by doubling $1\le N$, and factoring $N$ gives $5N(d+1)+2N=(5(d+1)+2)N$.
With graph fixed and denominator one for each integer, multiplying by the length bound per field gives
$\tau=O_d(N)\cdot O_d(\log(N+1))=O_d(N\log(N+1))$.

\emph{Step 6. The leading sample coefficient.}
We apply \Cref{loc:transfer} (page~\pageref{loc:transfer}) to the reduction just proved.
For \Cref{hyp:affine-degeneracy} take $j=d$, $n=N$, $\beta=1$ and $s=1$.
At fixed $d$ the boxed source has $dN$ coordinates of $O_d(\log(N+1))$ bits, so its scan takes $\widetilde O_d(N)$ time.
Indeed, reading each coordinate once costs $dN\cdot O_d(\log(N+1))=O_d(N\log(N+1))$ since $d$ is fixed.
The single logarithmic factor is allowed in $\widetilde O_d(N)$.
Since $\log(U+1)=O_d(\log(N+1))$, the arithmetic and output cost is $N$ times a polynomial in $\log(N+1)$ for fixed $d$, also $\widetilde O_d(N)$.
The construction above has this bit cost, $m=3N+2\le5N$ and $\tau=O_d(N\log(N+1))$.
It uses one biased ReLU with $P_d=d+1$, so $P_d/d=1+1/d\to1$ by the fixed numerator estimate in the preliminaries.
Thus $\lambda_0=1$ and the calculation gives $c\ge1/(1\cdot1)=1$.

Conversely, consider arbitrary rational training instances of one biased ReLU with $d\ge1$.
The preliminary budget test rejects $B<0$ in polynomial bit time with an absolute exponent.
For $B\ge0$ the definition of $k$ gives $k\le m$, so $k+1\le m+1\le2m$ since $m\ge1$.
Using the first bound in the minimum of \Cref{thm:affordable} for weak squared loss, the sample factor satisfies
\[
(C(k+1))^d\le (2Cm)^d=(2C)^d m^d\le(2C)^d m^P
\]
since $d<P=d+1$ and $m\ge1$.
Absorb $(2C)^d$ in the graph constant.
Let $a$ be the maximum of the absolute bit exponents $a_0$ of the preliminary test and $a_1$ of the decision algorithm.
Since $\tau\ge1$ and $m^P\ge1$, increasing the bit exponents and allowing the sample factor also for the test gives
\[
\tau^{a_0}\le\tau^a\le m^P\tau^a,\qquad m^P\tau^{a_1}\le m^P\tau^a.
\]
For graph constants $K_0,K_1$ in these bounds, factoring out the common term gives
\[
K_0m^P\tau^a+K_1m^P\tau^a=(K_0+K_1)m^P\tau^a.
\]
This gives \Cref{def:coefficient} with $c=1$ and common remainder $h(P)=0$.
Indeed $h(P)/P=0/P=0$ for every $P\ge1$, so the required limit is zero.
One is admissible and every smaller coefficient has been ruled out, so $c^*=1$.
\end{proof}

\subsection{Partitioned \texorpdfstring{$k$-SUM}{k-SUM} and Dual-Source Transfer}
\label{subsec:ksum-transfer}

To obtain a second conditional lower bound from a non-geometric assumption (and to package a dual-source transfer lemma for the reductions below and in \Cref{sec:lower-bounds-networks}), we now reduce partitioned $k$-SUM to affine degeneracy; here, as noted at the start of the section, $k$ counts the lists rather than affordable misses.
For an integer $k\ge 3$, an instance of \emph{partitioned $k$-SUM} consists of $k$ lists $A_0,\dots,A_{k-1}$ of integers (at most $n\ge 1$ integers per list); the question is whether there exist $a_0\in A_0,\dots,a_{k-1}\in A_{k-1}$ with $\sum_{i=0}^{k-1} a_i=0$.
K\"unnemann and Nusser~\cite[Hypothesis~2.1]{KunnemannN22} conjectured no $O(n^{\lceil k/2\rceil-\varepsilon})$ algorithm for any $k\ge 3$ and any $\varepsilon>0$ (already formulated for $k$ sets of $n$ integers in $\{-n^k,\dots,n^k\}$).
In our deterministic even-arity variant below (\Cref{hyp:partitioned-ksum}), we target the exponent $k/2$ (which equals $\lceil k/2\rceil$ for even $k$) and assume hardness against deterministic word-RAM algorithms for arbitrarily large even $k$.

The parity matters.
Alman and Vassilevska Williams~\cite[Theorems~2, 5, and~22 and Corollary~26]{AlmanVW26} solve $3$-SUM on polynomially bounded integers deterministically in $O(n^{1.99923})$ word-RAM time with $O(\log n)$-bit words via Theorem~5; this is improved to $O(n^{1.9992})$ via Corollary~26 in Theorem~22 and summarized as $O(n^{1.9992})$ in Theorem~2.
For every fixed integer $j\ge1$, Chan, Itakura, Ma, and Yu~\cite[Corollary~3.6]{ChanIMY26} give a Monte Carlo randomized algorithm for $(2j+1)$-SUM on polynomially bounded integers with exponent $j+1-\varepsilon_j$ for some $\varepsilon_j>0$.
Here Monte Carlo means that the algorithm uses random choices and is allowed a bounded probability of error.
For fixed odd $k\ge3$, the integer $k-1$ is even and at least two.
Thus $j=(k-1)/2$ is a fixed integer at least one and $k=2j+1$.
Then $k/2=j+1/2$ lies strictly between the consecutive integers $j$ and $j+1$, so $\lceil k/2\rceil=j+1$.
Thus $j+1-\varepsilon_j<j+1=\lceil k/2\rceil$ since $\varepsilon_j>0$.
The target $k/2$ is smaller by $(j+1)-(j+1/2)=1-1/2=1/2$ after canceling $j$.
For $j+1-\varepsilon_j<j+1/2$, subtracting $j$ gives $1-\varepsilon_j<1/2$.

Add $\varepsilon_j-1/2$ to both sides to obtain
\[
1-\varepsilon_j+\varepsilon_j-1/2<1/2+\varepsilon_j-1/2 .
\]
Canceling the two $\varepsilon_j$ terms on the left and the halves on the right gives $1-1/2<\varepsilon_j$, so one would need $\varepsilon_j>1/2$.
No even $k$ has the form $2j+1$, and the guarantee is randomized.
Thus this result gives no deterministic exponent below $k/2$ for even $k$.

\begin{hypothesis}[Deterministic even-$k$ partitioned $k$-SUM hypothesis]
\leavevmode\phantomsection\label{hyp:partitioned-ksum}%
For every $k_0\ge 4$, there exists an even integer $k\ge k_0$ such that, for every $\varepsilon>0$, no deterministic word-RAM algorithm with $O_k(\log(n+1))$-bit words decides partitioned $k$-SUM on $k$ lists of at most $n\ge 1$ integers in $[-n^k,n^k]$ in time $O(n^{k/2-\varepsilon})$.
\end{hypothesis}

The reductions below use $n$ only to bound sizes and running times, and begin with the following linear-time input scan.

\begin{lemma}[Scanning a partitioned $k$-SUM input]
\leavevmode\phantomsection\label{lem:ksum-scan}%
For fixed $k\ge3$ and $n\ge1$, given $k$ lists of at most $n$ integers in $[-n^k,n^k]$ on a bit tape, a deterministic Turing machine detects whether any list is empty and computes the maximum list length $n_*\le n$ in $\widetilde O_k(n)$ bit operations.
\end{lemma}

\begin{proof}
There are at most $kn$ entries since each list has at most $n$ entries, and one length per list with $k\le kn$ since $n\ge1$.
Because $n\ge1$ and $k\ge3\ge1$ give $n^{k-1}\ge1$ and hence $n\le n^k$, all lengths and entry magnitudes are at most $n^k\le(n+1)^k$, so \Cref{lem:poly-power} gives $O_k(\log(n+1))$ bits per field.
Maintain an empty-list flag (initially false) and a running maximum $n_*$ (initially $0$).
For each of the $k$ lists, read its length $s_i$, test whether $s_i=0$ (setting the flag if so), compare $s_i$ with $n_*$ (copying $s_i$ into $n_*$ if larger), and skip the $s_i$ entries of that list.
Each comparison or copy on $O_k(\log(n+1))$-bit integers takes $O_k(\log(n+1))$ bit steps by \Cref{lem:signed-tm-arith}, and reading all $k+kn\le2kn$ fields takes $O_k(kn\log(n+1))=\widetilde O_k(n)$ bit operations since $k$ is fixed.
\end{proof}

We will encode the list counts as digits of an integer and map the tagged values to a curve.

\begin{lemma}[Digits and the skipped moment curve]
\leavevmode\phantomsection\label{lem:sum-encodings}%
For an integer base $b\ge2$, every positive integer has a unique expression
$\sum_{i=0}^q a_i b^i$ with integers $q\ge0$, $0\le a_i<b$ and $a_q>0$~\cite[Definition~25.1 and Theorem~25.1]{Clark03}.

For an integer $d\ge2$ and real numbers $u_1<\dots<u_{d+1}$, the $d+1$ points
\[
\left((u_i^j)_{1\le j\le d-1},u_i^{d+1}\right)\in\R^d,\qquad i\in[d+1],
\]
are affinely dependent exactly when $\sum_{i=1}^{d+1}u_i=0$~\cite[author version, Lemma~2.1]{Erickson99}.
\end{lemma}

We first package the reduction from partitioned $k$-SUM to affine degeneracy (reused by \Cref{lem:ad-transfer}): it encodes each list entry together with its list index into an integer tag using base $k+1$, and then applies the skipped moment curve of \Cref{lem:sum-encodings} with $d=k-1$ to map each tag to a point in $\R^{k-1}$.

\begin{lemma}[From partitioned $k$-SUM to affine degeneracy]
\leavevmode\phantomsection\label{lem:ksum-to-ad}%
Fix an integer $k\ge3$ and set $d=k-1$.
There is a constant $F_k\ge1$ depending only on $k$ such that, given $k$ lists $A_0,\dots,A_{k-1}$ of at most $n\ge1$ integers, the tagged skipped-moment-curve construction produces $N\le kn$ distinct integer points in $\Z^d$ with the following properties:
\begin{enumerate}
\item Whenever $N\ge k$ (in particular, whenever every list is nonempty, which guarantees $k\le N\le kn$), the point list is affinely degenerate if and only if $(A_0,\dots,A_{k-1})$ is a positive partitioned $k$-SUM instance.
\item If every input integer lies in $[-n^k,n^k]$, then a deterministic Turing machine constructs the point list in standard unpadded signed binary in $\widetilde O_k(n)$ bit operations, and the maximum $U\ge1$ of $1$ and the absolute coordinates of the output points is an integer satisfying $U\le F_k^k n^{k^2}$ and $\log(U+1)+\log(N+1)=O_k(\log(n+1))$.
\end{enumerate}
\end{lemma}

\begin{proof}
Put $d=k-1$.
We encode list indices into base-$(k+1)$ tags to obtain an equivalent distinct-element $k$-SUM instance and lift those integers via Erickson's skipped moment curve (\Cref{lem:sum-encodings}) to affine degeneracy in $\Z^{k-1}$.

\emph{Step 1: Base-$B_0$ tagging.}
Sort each source list $A_i$ separately and keep one copy of each value there.
A solution uses just one value from each list, so any chosen copy can be replaced by the surviving copy in its own list.
Conversely every surviving value was available originally.
Equal entries in different lists remain separate.

As in the encoding described by Randolph~\cite[Appendix~A.1]{Randolph24}, reserve one digit for each list.
Let $M\ge1$ be an integer bounding all absolute input entries and set
\[
B_0=k+1,\qquad S=\sum_{i=0}^{k-1}B_0^i,\qquad H=(k+2)M+1 .
\]
The radix $B_0$ exceeds $k$, so even $k$ choices from one list fit in one digit.
Distributing and canceling $kM$ gives $H-kM=(k+2)M+1-kM=kM+2M+1-kM=2M+1>0$.
For $a\in A_i$ form the tag
\[
t_i(a)=ka+H(kB_0^i-S).
\]
All factors and summands are integers.
The offsets sum to zero for one choice from each list since
\[
\sum_{i=0}^{k-1}H(kB_0^i-S)
=H\left(k\sum_{i=0}^{k-1}B_0^i-kS\right)=H(kS-kS)=0 .
\]
The sum contains $k$ copies of $S$, one for each index from zero through $k-1$, so $\sum_{i=0}^{k-1}S=kS$.

All surviving entries have distinct tags.
Within a list the offset cancels, giving $t_i(a)-t_i(a')=k(a-a')\ne0$ for $a\ne a'$ since $k>0$.
Suppose $t_i(a)=t_j(a')$ with $i\ne j$.
Substitution and distribution of $H$ give
\[
ka+HkB_0^i-HS=ka'+HkB_0^j-HS .
\]
Canceling $-HS$ and moving $ka'$ and $HkB_0^i$ to opposite sides gives $k(a-a')=Hk(B_0^j-B_0^i)$.
Dividing by $k>0$ gives
\[
a-a'=H(B_0^j-B_0^i).
\]
The powers of the integer $B_0>1$ increase strictly, so their difference is a nonzero integer.
A nonzero integer is at least one or at most $-1$, so $|B_0^j-B_0^i|\ge1$.
Thus $|a-a'|=H|B_0^j-B_0^i|\ge H$.
The gap satisfies $H-2M=(k+2)M+1-2M=kM+1>0$ since $k,M>0$.
But $|a-a'|\le|a|+|a'|\le2M<H$ since $H=(k+2)M+1$ and $k,M>0$.
This contradiction separates tags from different lists.

Now take any $k$ distinct tags $t_{i_r}(a^{(r)})$ for $r\in[k]$.
For $0\le i<k$ let $e_i$ count choices from list $i$.
These counts partition the $k$ positions by list, so $\sum_i e_i=k$ and $0\le e_i\le k<B_0$.
Put $\Sigma_a=\sum_{r=1}^k a^{(r)}$.
Grouping equal powers by list gives $\sum_r B_0^{i_r}=\sum_i e_iB_0^i$, and the offset $-HS$ occurs $k$ times.
Substituting and then factoring out $k$ from all three terms and $H$ from the two offset terms gives
\[
\begin{aligned}
\sum_{r=1}^k t_{i_r}(a^{(r)})
&=k\Sigma_a+Hk\sum_{i=0}^{k-1}e_iB_0^i-kHS\\
&=k\left(\Sigma_a+H\left(\sum_{i=0}^{k-1}e_iB_0^i-S\right)\right).
\end{aligned}
\]
Suppose this sum is zero.
Dividing by $k>0$ and subtracting $\Sigma_a$ gives
\[
H\left(\sum_{i=0}^{k-1}e_iB_0^i-S\right)=-\Sigma_a .
\]
Taking absolute values gives $H|\sum_{i=0}^{k-1}e_iB_0^i-S|=|\Sigma_a|$ since $H>0$ and $|-\Sigma_a|=|\Sigma_a|$.
The triangle inequality gives $|\Sigma_a|\le\sum_r|a^{(r)}|\le\sum_{r=1}^k M=kM$ since each entry has magnitude at most $M$.
Since $kM<H$, division by $H>0$ gives
\[
\left|\sum_{i=0}^{k-1}e_iB_0^i-S\right|=\frac{|\Sigma_a|}{H}<1 .
\]
The expression inside the absolute value is an integer.
It must be zero since every nonzero integer has magnitude at least one.
Substitution gives $-\Sigma_a=H\cdot0=0$, hence $\Sigma_a=0$.

We have shown $\sum_{i=0}^{k-1}e_i B_0^i=S$.
The integer $S$ is positive since its defining sum includes $B_0^0=1$ and all terms are positive.
In base $B_0=k+1\ge2$ its definition gives $k$ digits all equal to one.
The counts $e_i$ are also digits since $0\le e_i<B_0$.
Discard any leading zero counts, which contribute nothing.
At least one digit remains since $S>0$.
By uniqueness in \Cref{lem:sum-encodings}, the remaining expansion must have all $k$ digits of the first expansion in the same positions.
Thus no digit was discarded and every $e_i=1$, giving one choice per list with sum $\Sigma_a=0$.
Conversely any such choice gives $k$ distinct tags by the separation above.
Their sum is zero since the offsets cancel and $k\Sigma_a=k\cdot0=0$.

\emph{Step 2: Skipped moment curve to affine degeneracy.}
For each surviving tagged integer $u$ omit the power $k-1$ and use the map
\[
u\mapsto \left((u^j)_{1\le j\le k-2},u^k\right)\in\Z^{k-1}.
\]
The first $k-2$ powers and the final power give $(k-2)+1=k-1$ coordinates.
Each is an integer since $u$ is integral and the exponents are positive integers.
Since $k\ge3$ we have $k-2\ge1$, so the first coordinate is $u$ itself.
Thus distinct tags give distinct points.
Take any $k$ distinct tags and write them in increasing order $u_1<\dots<u_k$.
The sum is unchanged by commutativity and associativity of addition.
Reordering also preserves the set of images, so a hyperplane contains them all in one order exactly when it does in the other.
The tags $u_1<\dots<u_k$ are real numbers and $d=k-1\ge2$, so there are $d+1=k$ of them.
Since $d-1=k-2$ and $d+1=k$, the displayed map is exactly the one in \Cref{lem:sum-encodings}.
Thus these images are affinely dependent if and only if $\sum_{i=1}^k u_i=0$.

\emph{Step 3: Coordinate bounds and bit-time construction.}
Let $N$ be the number of surviving tags.
Each list contributes at most its original length of at most $n$, so $N\le kn$.
If every list is nonempty, picking one surviving tag per list gives $k$ distinct tags by Step~1, so $k\le N\le kn$.
Whenever $N\ge k=d+1$, choosing $k$ distinct indices among the $N$ integer points from Step~2 is equivalent to selecting $k$ distinct tags, since there is one point per tag and the first coordinate recovers it.
By Step~2 a dependent tuple exists exactly when some $k$ tags sum to zero.
By Step~1 this holds exactly when the partitioned instance has a solution.
Even if some list is empty while $N\ge k$, Step~1 rules out a zero sum since it would require a choice from that list.

For arbitrary inputs take $M$ to be the maximum of one and the absolute entries, giving one when all lists are empty.
For the size analysis on inputs in $[-n^k,n^k]$, every magnitude is at most $n^k$ and $1\le n^k$ since $n\ge1$.
Thus $M\le n^k$.
Write $T_k=(k+1)^{k-1}$.
Since $0\le i\le k-1$, $B_0^i\le T_k$ and summing gives $S\le kT_k$.
Also $H=(k+2)M+1\le(k+2)n^k+1\le(k+3)n^k$ since $n\ge1$.
Both $kB_0^i$ and $S$ are at most $kT_k$, so $|kB_0^i-S|\le kB_0^i+S\le2kT_k$.
For $u=t_i(a)$ the triangle inequality gives
\[
|u|\le k|a|+H(kB_0^i+S)
\le k n^k+(k+3)n^k(2kT_k)=F_k n^k ,
\]
where factoring out $n^k$ gives $F_k=k+2k(k+3)T_k\ge1$.

The two summands in the bound cover $ka$ and $H(kB_0^i-S)$ separately in magnitude.
The powers and partial sums in $S$ are at most $S$ by positivity, and $kB_0^i$ and the difference are at most $2kT_k$ in magnitude.
Dropping the positive summand $k$ gives $F_k\ge2k(k+3)T_k$.
Since $k\ge3$ and $T_k\ge1$, both factors $2kT_k$ and $k+3$ are at least one, so their product is at least as large as each factor.
Thus $H\le(k+3)n^k\le F_k n^k$ and $2kT_k\le F_k n^k$ since $n^k\ge1$.
For $1\le j\le k$, take absolute values of the $j$ factors and raise $0\le |u|\le F_k n^k$ to the positive power $j$.
Since $F_k n^k\ge1$, increasing the exponent from $j$ to $k$ cannot decrease the power, so
\[
|u^j|=|u|^j\le(F_k n^k)^j\le(F_k n^k)^k=F_k^k n^{k^2}.
\]
The last equality distributes the power over the product and uses $(n^k)^k=n^{k\cdot k}=n^{k^2}$.

Take $U\ge1$ to be the maximum of one and the absolute lifted coordinates (giving $U=1$ when $N=0$).
Since every lifted coordinate is an integer, $U\ge1$ is an integer.
The fallback value also satisfies $1\le(F_k n^k)^k=F_k^k n^{k^2}$ since $F_k n^k\ge1$.
Thus $U\le F_k^k n^{k^2}$ since every entry of the maximum satisfies this bound.
For the extra one use $1\le n^{k^2}$ since $n\ge1$, giving
$U+1\le F_k^k n^{k^2}+n^{k^2}=(F_k^k+1)n^{k^2}$.
Since $1\le n$, we have $N+1\le kn+1\le kn+n=(k+1)n$ by factoring out $n$.
Taking increasing logarithms and using the product and power rules gives
\[
\log(U+1)\le\log(F_k^k+1)+k^2\log n,\qquad \log(N+1)\le\log(k+1)+\log n.
\]
Adding the bounds and collecting the two multiples of $\log n$ gives
\[
\log(U+1)+\log(N+1)
\le \log(F_k^k+1)+\log(k+1)+(k^2+1)\log n
=O_k(\log(n+1)),
\]
using $\log(n+1)\ge1$ to absorb fixed terms and $\log n\le\log(n+1)$ since $n\le n+1$.

Sort each list $A_i$ ($0\le s\le n$ signed integers of magnitude at most $n^k$, hence $b=O_k(\log(n+1))$ magnitude bits, taking $b=1$ if $s=0$ and counting one bit for zero) using \Cref{lem:signed-sort} in $O(1+s(b+1)\log(s+2)+s\operatorname{poly}(b))=O_k(n\operatorname{poly}_k(\log(n+1)))=\widetilde O_k(n)$ bit steps.
The factor $k$ for all lists is fixed, so the sorting cost is $\widetilde O_k(n)$.

Scan each sorted list, keeping the first entry if present and each later entry that differs from its predecessor.
Between two copies of a value $v$, every entry $w$ satisfies $v\le w\le v$ by sorted order, so $w=v$.
Thus each value forms one consecutive run.
Only its first entry lacks an equal predecessor, so exactly one copy survives.
For the remaining scans let $b$ be the maximum of one and the magnitude lengths of all entries, including singletons.
This gives $b=1$ if all lists are empty.
Every entry satisfies the same input length bound, and $1\le\log(n+1)$, so this maximum is still $O_k(\log(n+1))$.
Comparing the current entry with the previous one takes $O(b+1)$ bit steps since each has at most $b$ magnitude bits and a sign bit.
After each comparison replace the saved predecessor by the current entry, saving the first entry at the start.
A copy and rewind of these at most $b+1$ bits also take $O(b+1)$ steps.
With at most $kn$ entries and one pass, these comparisons and copies cost $O(kn(b+1))$ bit steps, using the largest width over all lists for $b$.

We carry out the rest of the reduction directly in bit time.
Scan the deduplicated entries once (maintaining the largest absolute value seen, initialized at $1$) to compute $M$ in $O(kn(b+1))$ bit steps, then compute $B_0,S,H$ and scan the surviving entries in order, tracking the current list power $B_0^i$ on a work tape as $i$ runs from $0$ to $k-1$.
For each surviving entry $a$ in list $i$, form the tag $u=t_i(a)=ka+H(kB_0^i-S)$ and its powers $(u,\dots,u^{k-2},u^k)$ by starting at $u$ and multiplying successively by $u$ through $u^k$ ($k-1$ multiplications, keeping $u^{k-1}$ only for the last multiplication and omitting it from the point).
By the tag and power bounds above, every intermediate integer here has $O_k(\log(n+1))$ bits.
Each addition, subtraction or multiplication of two signed integers of at most $b_*$ bits takes $O(b_*^2)$ bit steps by \Cref{lem:signed-tm-arith}.
There are at most $kn$ surviving entries and a fixed number of operations per entry at fixed $k$, so computing and writing all lifted points (stripping any leading zeros to emit standard unpadded signed binary, with a single zero bit for zero) takes $O_k(n(\log(n+1))^2)=\widetilde O_k(n)$ bit operations.
\end{proof}

Combining \Cref{lem:ksum-to-ad} with \Cref{thm:affine-degeneracy} gives a single biased ReLU with $(k-1)+1=k$ parameters.

\begin{corollary}[Partitioned $k$-SUM to one ReLU, formal statement of part of \Cref{ithm:positive-sum}]
\leavevmode\phantomsection\label{cor:root-ksum-degeneracy}%
For every fixed integer $k\ge3$, partitioned $k$-SUM on $k$ lists of at most $n\ge1$ integers reduces to exact weak squared-loss training of one biased ReLU ($\ERM_{C^+_{k-1}}$) with $P=k$ and at most $3kn+2$ rows.
If the input integers lie in $[-n^k,n^k]$, the bit length of the result is $O_k(n\log(n+1))$.
Under \Cref{hyp:partitioned-ksum}, the infimum $c^*$ in \Cref{def:coefficient} for all single biased ReLUs as the dimension varies is at least $1/2$.
\end{corollary}

\begin{proof}
Put $d=k-1$ and apply \Cref{lem:ksum-to-ad} to obtain $N\le kn$ distinct integer points in $\Z^d$.
If $N<k$, then some list is empty (since otherwise \Cref{lem:ksum-to-ad} gives $N\ge k$), so the partitioned $k$-SUM answer is no.
In this case output the infeasible two-row instance with two copies of $0\in\Z^{k-1}$, labels $1$ and $3$, and cutoff $0$.
Indeed, a sum of two nonnegative squared residuals at most $0$ forces both residuals to vanish, requiring the same input $0$ to have predictions $1$ and $3$, which is impossible; the biased ReLU has $P=k$ parameters and $m=2\le 3kn+2$ rows, and writing this fixed instance takes constant bit time for fixed $k$.

Otherwise $N\ge k=d+1$.
By \Cref{lem:ksum-to-ad}, the $N$ points are affinely degenerate if and only if the partitioned $k$-SUM instance is positive.
Applying \Cref{thm:affine-degeneracy} gives an equivalent training instance for one biased ReLU with $P=d+1=k$ parameters and $m=3N+2\le 3kn+2$ rows.

When all input integers lie in $[-n^k,n^k]$, \Cref{lem:ksum-to-ad} produces the $N$ points in $\widetilde O_k(n)$ bit operations with coordinate bound $U\le F_k^k n^{k^2}$ and $\log(U+1)+\log(N+1)=O_k(\log(n+1))$.
In the $N\ge k$ branch, \Cref{thm:affine-degeneracy} bounds every output field by $O_d(\log(U+1)+\log(N+1))=O_k(\log(n+1))$ and runs in $N\cdot\operatorname{poly}_d(\log(U+1)+\log(N+1))=\widetilde O_k(n)$ bit operations (since $N\le kn$).
In the $N<k$ branch, the two rows and cutoff use only $0$, $1$, and $3$, which have constant bit length $O_k(\log(n+1))$ since $\log(n+1)\ge1$.
In both branches there are $k$ fields per row, $m\le 3kn+2\le (3k+2)n$ rows (since $2\le 2n$), one cutoff field, and a row-count header whose unsigned binary magnitude uses at most $1+\log m\le 1+\log(3k+2)+\log n\le (2+\log(3k+2))\log(n+1)$ digits, hence $b_q(1+\log m)+O(1)=O_k(\log(n+1))$ encoded bits (accounting for the sign/delimiter and $b_q$-bit symbol codes of \Cref{def:bit-cost}).
Hence there are at most $(3k+2)nk+2\le ((3k+2)k+2)n=O_k(n)$ fields, each of $O_k(\log(n+1))$ bits, so with the graph fixed the total bit length is $\tau=O_k(n\log(n+1))$.

Apply \Cref{loc:transfer} (page~\pageref{loc:transfer}) with $j=k$, $s=1$ and $\beta=1/2$.
Indeed \Cref{hyp:partitioned-ksum} supplies arbitrarily large hard even $k\ge4$ in the stated word model.
On all its inputs, including empty lists, the word-RAM source consists of $k$ list lengths and at most $kn$ integer entries in $[-n^k,n^k]$, hence at most $2kn=O_k(n)$ fields of $O_k(\log(n+1))$ bits each by \Cref{lem:poly-power}; preparing the simulated bit tape therefore takes $O_k(n\log(n+1))=\widetilde O_k(n)$ word operations (as in the proof of \Cref{loc:transfer}), and the scan of \Cref{lem:ksum-scan} and the bit construction above take $\widetilde O_k(n)$ bit operations.
Both branches give one biased ReLU with $P_k=k$, $m\le 3kn+2\le (3k+2)n$ and $\tau=O_k(n\log(n+1))$.
Here $P_k/k=1$, so $\lambda_0=1$ and every admissible coefficient is at least $(1/2)/(1\cdot1)=1/2$.
Thus the infimum is at least $1/2$.
\end{proof}

We now package the dual transfer from \Cref{hyp:affine-degeneracy} and \Cref{hyp:partitioned-ksum} into a single lemma used by the remaining affine-degeneracy reductions.

\begin{lemma}[Dual-source transfer from affine degeneracy]
\leavevmode\phantomsection\label{lem:ad-transfer}%
Fix constants $s\ge1$, $\lambda_0>0$, and an integer $d_1\ge1$.
Consider a family of training problem instances with a promise class $\mathcal{P}$ and, for each integer $d\ge d_1$, a fixed graph $G_d$ in the family with $P_d$ parameters such that $P_d/d\to\lambda_0$ as $d\to\infty$.
Suppose that for every fixed $d\ge d_1$ there exist constants $C_{d,1},C_{d,2},C_{d,3},e_d\ge1$ such that, given any integer point list $(x_1,\ldots,x_N)$ with $x_i\in[-U,U]^d$, $N\ge d+1$, and integer $U\ge1$ on a bit tape (in standard unpadded signed binary), a deterministic Turing machine runs in at most $C_{d,3}N^s(\log(N+1)+\log(U+1))^{e_d}$ bit operations and either decides the affine degeneracy of $(x_1,\ldots,x_N)$ directly or outputs an equivalent instance of training $G_d$ in $\mathcal{P}$ with
\[
m\le C_{d,1}N^s,\qquad \tau\le C_{d,2}N^s(\log(N+1)+\log(U+1)).
\]
Then, in the sense of \Cref{def:coefficient} for this family and promise class $\mathcal{P}$, every admissible sample coefficient $c$ satisfies $c\ge 1/(s\lambda_0)$ under \Cref{hyp:affine-degeneracy} and $c\ge 1/(2s\lambda_0)$ under \Cref{hyp:partitioned-ksum}.
\end{lemma}

\begin{proof}
Consider first \Cref{hyp:affine-degeneracy}, which supplies arbitrarily large hard dimensions $d\ge d_1$ with box parameter $C_d>0$, $N\ge d+1$, and $U\le N^{C_d}$.
The word-RAM source consists of $N$ and $dN$ integer coordinates in $[-N^{C_d},N^{C_d}]$, hence $1+dN=O_d(N)$ fields of $O_d(\log(N+1))$ bits each, so preparing the simulated bit tape takes $O_d(N\log(N+1))=\widetilde O_d(N)$ word operations (as in the proof of \Cref{loc:transfer}).
Scanning the boxed input takes $\widetilde O_d(N)$ bit operations by \Cref{lem:bit-tape-ops}, which fits in $\widetilde O_d(N^s)$ since $s\ge1$ and $N\ge1$.
Since $U\le N^{C_d}$ gives $\log(U+1)\le 1+C_d\log N\le(1+C_d)\log(N+1)=O_d(\log(N+1))$, we have $\log(N+1)+\log(U+1)=O_d(\log(N+1))$.
Running the assumed reduction therefore takes $O_d(N^s(\log(N+1))^{e_d})=\widetilde O_d(N^s)$ bit operations and, on the output branch, yields an equivalent training instance on $G_d$ in $\mathcal{P}$ with $m\le C_{d,1}N^s=O_d(N^s)$ and $\tau=O_d(N^s\log(N+1))$.
Applying \Cref{loc:transfer} (page~\pageref{loc:transfer}) with $j=d$, $n=N$, $\beta=1$, $s$, and $\lambda_0=\lim_{d\to\infty}P_d/d>0$ gives $c\ge 1/(s\lambda_0)$.

Consider next \Cref{hyp:partitioned-ksum}, which supplies arbitrarily large hard even list counts $\ell\ge\max\{4,d_1+1\}$ with at most $n\ge1$ integers per list in $[-n^\ell,n^\ell]$.
Set $d=\ell-1\ge d_1$.
The word-RAM source consists of $\ell$ list lengths and at most $\ell n$ integer entries in $[-n^\ell,n^\ell]$, hence at most $2\ell n=O_\ell(n)$ fields of $O_\ell(\log(n+1))$ bits each by \Cref{lem:poly-power}, so preparing the simulated bit tape takes $O_\ell(n\log(n+1))=\widetilde O_\ell(n)$ word operations (as in the proof of \Cref{loc:transfer}).
The initial scan checks whether any list is empty (rejecting directly if so) in $\widetilde O_\ell(n)$ bit operations by \Cref{lem:ksum-scan}.
Otherwise, \Cref{lem:ksum-to-ad} (with $k=\ell$) produces in $\widetilde O_\ell(n)$ bit operations a list of $N$ distinct integer points in dimension $d=\ell-1$ with $d+1=\ell\le N\le\ell n$ and $U\le F_\ell^\ell n^{\ell^2}$ that is affinely degenerate if and only if the partitioned $\ell$-SUM instance is positive.
Since $N+1\le(\ell+1)n$ and $U\le F_\ell^\ell n^{\ell^2}$, both $\log(N+1)$ and $\log(U+1)$ are $O_\ell(\log(n+1))$, so $\log(N+1)+\log(U+1)=O_\ell(\log(n+1))$.
Running the assumed reduction on these $N\le\ell n$ points in dimension $d=\ell-1$ therefore takes $O_\ell((\ell n)^s(\log(n+1))^{e_d})=\widetilde O_\ell(n^s)$ bit operations (covering the $\widetilde O_\ell(n)$ preprocessing since $s\ge1$ and $n\ge1$) and, on the output branch, yields an equivalent training instance on $G_{\ell-1}$ in $\mathcal{P}$ with $m\le C_{d,1}(\ell n)^s=O_\ell(n^s)$ and $\tau=O_\ell(n^s\log(n+1))$.
For the parameter ratio,
\[
\left|\frac{P_{\ell-1}}{\ell}-\lambda_0\right|
=\left|\left(\frac{P_{\ell-1}}{\ell-1}-\lambda_0\right)\left(1-\frac1\ell\right)-\frac{\lambda_0}{\ell}\right|
\le\left|\frac{P_{\ell-1}}{\ell-1}-\lambda_0\right|+\frac{\lambda_0}{\ell},
\]
since $0<1-1/\ell<1$ for $\ell\ge2$.
As $\ell\to\infty$, both terms on the right tend to zero (since $P_d/d\to\lambda_0$ and $\lambda_0/\ell\to0$), so $P_{\ell-1}/\ell\to\lambda_0>0$.
Applying \Cref{loc:transfer} with $j=\ell$, $n$, $\beta=1/2$, $s$, and $\lambda_0>0$ gives $c\ge(1/2)/(s\lambda_0)=1/(2s\lambda_0)$.
\end{proof}

\subsection{Budget-Dependent Sample Exponents}
\label{subsec:budget-tuning}

Here $k$ again denotes the number of affordable misses.
Combining the upper bound of \Cref{thm:affordable} with zero-label row padding of the scaled instance from \Cref{thm:affine-degeneracy} and dual-source transfer via \Cref{lem:ad-transfer} tunes the leading sample coefficient continuously across $0\le\alpha\le1$.
\begin{corollary}[A continuous range of exponents, formal statement of part of \Cref{ithm:jump,ithm:positive-sum}]
\leavevmode\phantomsection\label{cor:affordable}%
Fix $0\le\alpha\le1$.
For single biased ReLUs restricted to $B\ge0$ and affordable miss count $k\le m^\alpha$, the infimum in the sense of \Cref{def:coefficient} is at most $\alpha$ unconditionally, equals $0$ unconditionally at $\alpha=0$, equals $\alpha$ under \Cref{hyp:affine-degeneracy}, and is at least $\alpha/2$ under \Cref{hyp:partitioned-ksum}.
\end{corollary}

\begin{proof}
We first derive the unconditional upper bound $\alpha$ from \Cref{thm:affordable} and note why $c^*\ge0$ unconditionally (settling $\alpha=0$).
For $\alpha>0$, we then pad the scaled instance of \Cref{thm:affine-degeneracy} with repeated zero-label rows to size $m\approx m_0^{1/r}$ for any rational $0<r\le\alpha$, apply \Cref{lem:ad-transfer}, and finally let $r_j\uparrow\alpha$.

Fix one biased ReLU in dimension $d\ge1$ with $P=d+1$.
For the promised weak squared-loss instances $B\ge0$, so $k$ is defined.
Use the first term of the minimum in \Cref{thm:affordable} with its absolute bit exponent.
Since $m\ge1$ and $\alpha\ge0$, we have $m^\alpha\ge1$, including $\alpha=0$.
Thus $k+1\le m^\alpha+1\le2m^\alpha$.
Multiplying by $C>0$ and raising to $d$ gives
\[
(C(k+1))^d\le(2Cm^\alpha)^d=(2C)^d m^{\alpha d}\le(2C)^d m^{\alpha P},
\]
since multiplying $d<P$ by $\alpha\ge0$ gives $\alpha d\le\alpha P$ and $m\ge1$.
Absorb $(2C)^d$ in the graph constant.
With common remainder zero and the same absolute bit exponent, $\alpha$ is admissible by \Cref{def:coefficient}.

To establish the unconditional lower bound $c^*\ge0$, we next rule out all negative coefficients without a hardness assumption.
If $c<0$ were admissible, fix its common remainder $h$ and bit exponent $c'\ge0$.
Then
\[
\frac{cP+h(P)+c'}P=c+\frac{h(P)}P+\frac{c'}P\rightarrow c<0
\]
since $h(P)=o(P)$ and $c'$ is fixed.
Indeed, for any $\delta>0$ we eventually have $|h(P)|/P<\delta/2$ by the definition of $o(P)$ and $c'/P<\delta/2$ by the fixed numerator estimate in \Cref{sec:preliminaries}.
The triangle inequality then bounds the error by
\[
\left|\frac{h(P)}P+\frac{c'}P\right|\le\frac{|h(P)|}P+\frac{c'}P<\delta/2+\delta/2=\delta ,
\]
using $P>0$ and $c'\ge0$.
Take $\delta=-c/2>0$.
For all sufficiently large $P$, the quotient above differs from $c$ by $h(P)/P+c'/P\le |h(P)/P+c'/P|<-c/2$.
Adding $c$ bounds the quotient strictly below $c+(-c/2)=c/2<0$.
Multiplying by $P>0$ preserves this sign.
As $P=d+1$ can be arbitrarily large, fix one graph with $cP+h(P)+c'<0$.

For each $m\ge1$ take $m$ copies of the zero input with label zero and cutoff zero.
With zero weights and bias each input gives $\relu{0\cdot0+0}=\max\{0,0\}=0$, so the $m$ identical rows give total loss $m(0-0)^2=0$.
The baseline is $m\cdot0^2=0$, so $B=0-0=0$.
There are no positive rows, hence only the empty set is affordable and $k=0\le m^\alpha$.
All fields and the cutoff have bounded bit lengths at this fixed graph.
Thus $\tau\le D_d m$ for a graph constant $D_d$ by the encoding calculation after \Cref{def:coefficient}.
Since $c'\ge0$, the permitted time is at most
\[
K_{C_d^+}m^{cP+h(P)}(D_d m)^{c'}
=K_{C_d^+}D_d^{c'}m^{cP+h(P)+c'}.
\]
Indeed $\tau^{c'}\le(D_d m)^{c'}=D_d^{c'}m^{c'}$ by monotonicity and the product rule.
The powers of $m$ then combine as $m^{cP+h(P)}m^{c'}=m^{cP+h(P)+c'}$.

Since $cP+h(P)+c'<0$ on this fixed graph,
$m^{cP+h(P)+c'}=1/m^{-(cP+h(P)+c')}$ has a denominator tending to infinity.
The bound therefore tends to zero since $K_{C_d^+}D_d^{c'}$ is fixed.
Indeed put $\lambda=-(cP+h(P)+c')>0$.
For any $T>0$, choosing $m>T^{1/\lambda}$ gives $m^\lambda>T$ by monotonicity.
For any $\delta>0$ take $T=K_{C_d^+}D_d^{c'}/\delta>0$.
Then $m^\lambda>T$ gives $K_{C_d^+}D_d^{c'}/m^\lambda<K_{C_d^+}D_d^{c'}/T=\delta$ by taking reciprocals and cancelling the positive numerator.
Taking $T=K_{C_d^+}D_d^{c'}$ makes the time bound $T/m^\lambda<1$.
For example, $m=\lfloor T^{1/\lambda}\rfloor+1$ works since every real number is strictly less than its floor plus one.

Yet on this graph two copies of the zero input with labels one and three and cutoff zero give a promised no-instance.
The baseline is zero, so $B=0$ and neither positive label square is affordable since $\min\{1^2,3^2\}=1>B$.
Thus $k=0\le2^\alpha$.
Both squared residuals are nonnegative, so if their sum were at most zero, each would be zero.
Each zero square forces its residual to vanish, since a nonzero real has positive square.
Thus the common prediction $a$ would satisfy $a-1=a-3=0$, giving $a=1$ and $a=3$ by adding back the labels.

For this graph the assumed time bound in \Cref{def:coefficient} uses one deterministic program for all sample sizes, so its starting state is the same on both inputs.
If that state were halting, the program would answer before reading any input symbol and would give the same answer on both instances.
It must therefore take at least one step even on each of the yes-instances above, contradicting the bound tending to zero.
Hence $c^*\ge0$.
For $\alpha=0$ this matches the upper bound and gives the second lower bound $\alpha/2=0$ as well.

Now let $\alpha>0$ and fix any rational $0<r\le\alpha$.
For example, take an integer $j\ge1/\alpha$ and set $r=1/j$.
Then $j\alpha\ge1$ by multiplication by $\alpha>0$, so division by $j>0$ gives $\alpha\ge1/j>0$.
Start with any $N\ge d+1$ integer points in fixed dimension $d\ge1$.
Apply \Cref{thm:affine-degeneracy} with its scaled integer instance parameters $v,M,A,\rho,Q,\gamma$ and $D_\rho=1/\rho$.
There are $m_0=3N+2$ rows.

Write $r=a/b$ with fixed positive integers $a,b$.
Since $r\le\alpha\le1$, multiplying by $b>0$ gives $a=br\le b$.
Starting at one, double until the first power of two $m$ with $m^a\ge m_0^b$.
Here $1/r=1/(a/b)=b/a$ since $a,b>0$.
By the power rule, $(m_0^b)^{1/a}=m_0^{b(1/a)}=m_0^{b/a}=m_0^{1/r}$, using this reciprocal identity.
For a positive integer $z$, taking the increasing positive $a$th root gives
\[
z^a\ge m_0^b\quad\Leftrightarrow\quad z\ge m_0^{b/a}=m_0^{1/r}.
\]

For instance, with the positive integer $u=m_0^b$, the induction in \Cref{sec:preliminaries} gives $2^u>u$.
Since $a\ge1$, the trial $2^u$ would pass by $(2^u)^a\ge2^u>m_0^b$, so the test eventually succeeds.
Since $m_0=3N+2>1$, the initial one fails.
Indeed $1^a=1<m_0\le m_0^b$ since $b\ge1$ and $m_0>1$.
Thus $m$ was reached by doubling $m/2$, which failed because $m$ was the first success.
Thus $(m/2)^a<m_0^b\le m^a$.
Taking the increasing positive $a$th root gives $m/2<m_0^{b/a}=m_0^{1/r}\le m$.
Since $m_0>1$ and $1/r\ge1$, monotonicity in the exponent gives $m_0=m_0^1\le m_0^{1/r}$.
Combining this with the root bounds and doubling the strict inequality gives
\[
m_0\le m_0^{1/r}\le m<2m_0^{1/r}.
\]
Add $m-m_0$ copies of the negative of the first calibration input, namely $-D_\rho Mv$, with label zero.
This vector is integral since the calibration input is integral.
Keep $\gamma$ unchanged.

For a yes-instance, \Cref{thm:affine-degeneracy} provides a feasible witness $(\rho w^*,b^*)$ on the original $m_0$ integer rows satisfying $(\rho w^*)\cdot(-D_\rho Mv)+b^*<0$.
Thus the prediction on each added copy of $-D_\rho Mv$ is zero and the extra loss per copy is $(0-0)^2=0$.
Conversely, deleting nonnegative costs with the cutoff unchanged leaves any feasible padded vector feasible on the original rows.
By \Cref{thm:affine-degeneracy} the source points are then affinely degenerate.

In the triples there are $N$ labels $-2A$ and the remaining labels are $A>0$.
The calibration labels $M,2M$ are positive.
Thus the nonpositive baseline is
\[
N(-2A)^2+(m-m_0)0^2=N\cdot4A^2+0=4NA^2
\]
since $(-2A)^2=(-2)^2A^2=4A^2$ and $0^2=0$.
The cutoff is $\gamma=6NA^2-4Q(d+1)+Q=6NA^2-(4d+3)Q$ since $4(d+1)-1=4d+3$.
Subtracting gives
\[
B=6NA^2-(4d+3)Q-4NA^2=2NA^2-(4d+3)Q .
\]
Here we collected $6NA^2-4NA^2=(6-4)NA^2=2NA^2$ by distributivity.
Now $A=2Q/\rho$, $0<\rho\le1$, $Q\ge1$ and $N\ge d+1$ by the construction.
Thus
\[
2NA^2=2N(2Q/\rho)^2=8NQ^2/\rho^2
\ge8NQ^2\ge8NQ\ge8(d+1)Q .
\]
Here $1/\rho^2\ge1$ and $Q^2\ge Q$.
Subtracting $(4d+3)Q$ from both sides preserves order and gives
$B=2NA^2-(4d+3)Q\ge8(d+1)Q-(4d+3)Q$.
Factor out $Q$ on the right to obtain $(8(d+1)-(4d+3))Q$.
Consequently $B\ge(8(d+1)-(4d+3))Q=(4d+5)Q>0$,
since $8d+8-4d-3=4d+5$ and $Q>0$.
Only the original $m_0$ rows can have positive labels.
Every set in the maximum defining $k$ contains only positive rows, so its size is at most $m_0$.
Taking the maximum gives $k\le m_0$.
Raising $m\ge m_0^{1/r}$ to $r>0$ gives $m^r\ge(m_0^{1/r})^r=m_0$.
Since $m\ge1$ and $r\le\alpha$, we get $k\le m_0\le m^r\le m^\alpha$.

We now apply \Cref{lem:ad-transfer} with $s=1/r\ge1$, $d_1=1$, and $G_d$ the single biased ReLU in dimension $d$ ($P_d=d+1$, so $P_d/d=1+1/d\to1=\lambda_0$).

Given any integer point list $x_1,\ldots,x_N\in[-U,U]^d$ with $N\ge d+1$ and $U\ge1$, write $b_*=\log(N+1)+\log(U+1)\ge1$.
The doubling bound gives $m_0^{1/r}\le m<2m_0^{1/r}$.
Since $N\le m_0=3N+2\le5N$ and $1/r>0$, we obtain
\[
N^{1/r}\le m_0^{1/r}\le m\le2m_0^{1/r}\le2\cdot5^{1/r}N^{1/r}=O_{d,r}(N^{1/r}).
\]
\Cref{thm:affine-degeneracy} produces the $m_0$-row instance before row padding with $O_d(b_*)$ bits per field and for $\gamma$ in $O_d(N\operatorname{poly}_d(b_*))$ bit operations.
Each added scaled input is the negative of the first scaled calibration input, preserving coordinate magnitudes and using the same $O_d(b_*)$ bit bound (also covering the zero label).
Taking base-two logarithms of the row bound gives
\[
1+\log m\le 2+\frac{\log 5+\log N}{r}\le\left(2+\frac{\log 5+1}{r}\right)\log(N+1)=O_r(b_*),
\]
which bounds the unpadded unsigned binary magnitude of the row count by \Cref{lem:binary-bounds}, so the encoded row-count header (accounting for the sign/delimiter and $b_q$-bit symbol codes of \Cref{def:bit-cost}) uses $O(1+\log m)=O_r(b_*)$ bits.
There are $(d+1)m+2\le(d+3)m$ fields in total, so $\tau=O_{d,r}(mb_*)=O_{d,r}(N^{1/r}b_*)$.

To bound the bit time of the doubling search that found $m$, note that starting at one gives $2^i$ after $i$ doublings, so the number of doublings is $\log m$.
Indeed at that trial $2^i=m$, so taking binary logarithms gives $i=\log(2^i)=\log m$.
Taking logarithms of $m<2m_0^{1/r}$ gives $\log m<\log 2+(1/r)\log m_0=1+(1/r)\log m_0$ by the product and power rules.
For each trial $z\le m$ compute $z^a$ and $m_0^b$ by multiplying from one, using $a+b$ multiplications.
The factors are at least one, so intermediate products are at most the respective final powers.
Since $a/r=a/(a/b)=ab/a=b$ by $a>0$, we have $z^a\le m^a<(2m_0^{1/r})^a=2^a m_0^b$.
The stopping test also gives $m_0^b\le m^a$.
Taking logarithms gives an upper bound $a+b\log m_0$ on the logarithms of both powers.

By the binary length bound in \Cref{sec:preliminaries}, each magnitude needs at most
\[
1+\log(2^a m_0^b)=1+a+b\log m_0\le(1+a+b)\log(m_0+1)
\]
bits by the logarithm rules, since $\log(m_0+1)$ dominates both one and $\log m_0$.
The bit length is therefore $O_r(\log(m_0+1))$ since $a,b$ are fixed for $r$ and a sign takes at most one extra bit.

Counting the initial trial and one per doubling gives $1+\log m<2+(1/r)\log m_0$ trials.
Since $\log(m_0+1)\ge1$ and $\log m_0\le\log(m_0+1)$, the trial bound is at most $(2+1/r)\log(m_0+1)$.

For the bit time, $m_0+1=3N+3\le6N$, so the binary doubling search tests $O_r(\log(m_0+1))=O_r(\log(N+1))$ powers of two.
Each trial forms $z^a$ and $m_0^b$ via $a+b=O_r(1)$ multiplications (each costing $O_r((\log(N+1))^2)$ bit steps by \Cref{lem:signed-tm-arith}) and one linear comparison ($O_r(\log(N+1))$ bit steps by \Cref{lem:signed-tm-arith}) on $O_r(\log(N+1))$-bit integers; multiplying $O_r(\log(N+1))$ trials by $O_r((\log(N+1))^2)$ steps per trial takes $O_r((\log(N+1))^3)$ bit operations in total.
Scanning the output of \Cref{thm:affine-degeneracy} once to copy and negate row $3N+1$ with label zero takes $O_d(N b_*)$ bit steps, computing $m-m_0$ takes $O_r(\log(N+1))$ bit steps, and writing the header $m$, the $m_0$ rows, the $m-m_0$ copies of the padding row, and $\gamma$ takes $O_{d,r}(N^{1/r}b_*)$ bit operations.
Since $1\le N\le N^{1/r}$, the total bit time is $O_{d,r}(N^{1/r}b_*^{e_{d,r}})$ for a constant $e_{d,r}\ge1$ depending only on $d,r$.

By \Cref{lem:ad-transfer}, every admissible $c$ satisfies $c\ge 1/((1/r)\cdot 1)=r$ under \Cref{hyp:affine-degeneracy} and $c\ge 1/(2(1/r)\cdot 1)=r/2$ under \Cref{hyp:partitioned-ksum}.

Since $r$ was an arbitrary rational in $(0,\alpha]$, under the respective hypotheses $r$ or $r/2$ is a lower bound on the whole set of admissible coefficients.
Since $c^*$ is the greatest lower bound, it satisfies $c^*\ge r$ or $c^*\ge r/2$, respectively.
For integers $j\ge1/\alpha$, multiplication by $\alpha>0$ gives $j\alpha\ge(1/\alpha)\alpha=1$.
Since one is an integer at most $j\alpha$, the greatest such integer satisfies $\lfloor j\alpha\rfloor\ge1$.
Thus $r_j=\lfloor j\alpha\rfloor/j$ is a positive rational since both numerator and denominator are positive integers.
Divide $j\alpha-1<\lfloor j\alpha\rfloor\le j\alpha$ by $j>0$ for the first comparison and then by $2>0$ for the second, giving
\[
\alpha-1/j<r_j\le\alpha,\qquad
\alpha/2-1/(2j)<r_j/2\le\alpha/2 .
\]
Here distribution over subtraction gives $(j\alpha-1)/j=j\alpha/j-1/j=\alpha-1/j$ since $j>0$, and
$(\alpha-1/j)/2=\alpha/2-(1/j)/2=\alpha/2-1/(2j)$.

Under \Cref{hyp:affine-degeneracy} we have $c^*\ge r_j$ for every such $j$.
If $c^*<\alpha$, choose an integer $j$ larger than both $1/\alpha$ and $1/(\alpha-c^*)$, for example one plus the ceiling of their maximum.
Since $\alpha-c^*>0$, taking reciprocals in $j>1/(\alpha-c^*)>0$ gives $1/j<\alpha-c^*$.
Adding $c^*-1/j$ gives $c^*<\alpha-1/j<r_j$, a contradiction.
Thus $c^*\ge\alpha$, matching the upper bound.
Under \Cref{hyp:partitioned-ksum} we have $c^*\ge r_j/2$.
If $c^*<\alpha/2$, choose $j$ one above the ceiling of $\max\{1/\alpha,1/(\alpha-2c^*)\}$.
Here $\alpha-2c^*>0$ by assumption, so taking reciprocals in $j>1/(\alpha-2c^*)>0$ gives $1/j<\alpha-2c^*$.
Dividing by two gives $1/(2j)<\alpha/2-c^*$.
Adding $c^*-1/(2j)$ to both sides gives $c^*<\alpha/2-1/(2j)$.
But $r_j/2>\alpha/2-1/(2j)$, again contradicting $c^*\ge r_j/2$.
Thus $c^*\ge\alpha/2$.
The integer search uses just the fixed numerator and denominator of each rational $r$.
Only the comparison of bounds uses the limit, so no program needs to compute $\alpha$.
\end{proof}

\subsection{Positive Labels and Discrete Choices}
\label{subsec:positive-labels}

The preceding affine-degeneracy reductions use negative labels (and \Cref{cor:affordable} also pads with label~$0$).
To obtain a single-ReLU lower bound with strictly positive integer inputs and labels, we return to partitioned $k$-SUM (\Cref{hyp:partitioned-ksum}, where $k$ again denotes the number of lists) and encode its lists directly by constructing a scalar loss for each list that attains its minimum precisely at the entries of that list.
We use the bias as one of the list coordinates and will reuse this scalar one-list loss (\Cref{loc:one-list}) in \Cref{subsec:both-layers}.
Our perturbation estimates here (and in \Cref{subsec:stable-chain,subsec:both-layers}) draw on the elementary ReLU bounds of \Cref{lem:relu-lipschitz} from \Cref{subsec:tools}.

For intuition, at zero bias the two signed terms in Dey, Wang, and Xie~\cite[preprint, Section~5.2, Fig.~4]{DeyWX20} give
\[
(\relu{x}-1)^2+(\relu{-x}-1)^2=(|x|-1)^2+1 .
\]
For $x\ge0$ the two predictions are $x,0$, and for $x\le0$ they are $0,-x$.
In both cases the predictions are $|x|$ and zero in some order, so the squared residuals sum to
$(|x|-1)^2+(0-1)^2=(|x|-1)^2+1$ since $(-1)^2=1$.
The square on the right is nonnegative and vanishes exactly at $|x|=1$, so the minima occur at $-1$ and $1$.
\Cref{loc:one-list} generalizes this two-minima construction to place the minima at the entries of any finite sorted list of multiples of $g_0$, and \Cref{thm:positive-sum} then enforces the zero-sum constraint across the $k$ lists by a linear identity.

\begin{lemma}[A scalar loss for one list]
\leavevmode\phantomsection\label{loc:one-list}%
Let $g_0$ be a positive integer divisible by $16$, let $H\ge1$ be an integer, and let $a_1<\cdots<a_s$ ($s\ge1$) be strictly increasing integer multiples of $g_0$.
Form the $2s-1$ integer knot-label pairs $(h,y)$ starting with $(a_1-H,H)$ and, for each gap $\Delta=a_{j+1}-a_j$ ($1\le j<s$, with $c=2j-1$), adding $(a_j+3\Delta/8,(c/2-7/16)\Delta)$ and $(a_j+5\Delta/8,(c/2+23/16)\Delta)$.
Then every knot $h$ is an integer, the knots occur in strictly increasing order with the last knot strictly below $a_s$, every label $y$ is a strictly positive integer, and with the integer baseline $\Lambda=\sum_{(h,y)\text{ after the first}} y^2\ge0$ (independent of $H$), the loss $F(x)=\sum_{(h,y)}(\relu{x-h}-y)^2$ satisfies:
\begin{enumerate}
\item $F(a_p)=\Lambda$ for every $p\in[s]$;
\item for every $x\in\R$, either $F(x)-\Lambda\ge\min\{H^2,g_0^2/8\}$ or $F(x)-\Lambda\ge(x-a_p)^2$ for some $p\in[s]$;
\item for every $x$ at least the last knot ($a_1-H$ if $s=1$, or $a_{s-1}+5(a_s-a_{s-1})/8$ if $s\ge2$), $F(x)-\Lambda=(2s-1)(x-a_s)^2$.
\end{enumerate}
In particular, the minimum of $F$ on $\R$ is $\Lambda$, attained precisely at $\{a_1,\ldots,a_s\}$.
\end{lemma}

\begin{proof}
Let $(h,y)$ range over the pairs constructed above, each consisting of an integer knot $h$ (where the ReLU changes piece) and a positive integer label $y$.
For $x\in\R$ define the loss for this list
\[
F(x)=\sum_{(h,y)}(\relu{x-h}-y)^2.
\]
The argument $x-h$ vanishes exactly at $x=h$, by adding $h$ to both sides of $x-h=0$.

Start with $(h,y)=(a_1-H,H)$ for the given positive integer $H$.
For each gap from $a=a_j$ to $a_{j+1}=a+\Delta$, the difference $\Delta$ is a positive multiple of $g_0$ (hence $\Delta\ge g_0$ and $\Delta=16\bar\Delta$ for an integer $\bar\Delta\ge1$).
There are already $c=1+2(j-1)=1+2j-2=2j-1$ rows, one initial row and two for each of the $j-1$ earlier gaps.
Add the two pairs
\[
\left(a+\frac{3\Delta}{8},\left(\frac c2-\frac7{16}\right)\Delta\right),
\qquad
\left(a+\frac{5\Delta}{8},\left(\frac c2+\frac{23}{16}\right)\Delta\right).
\]
Substituting $\Delta=16\bar\Delta$ writes the knots as $a+6\bar\Delta,a+10\bar\Delta\in\Z$ and the labels as $(8c-7)\bar\Delta,(8c+23)\bar\Delta\in\Z$.
Since $c\ge1$ and $\bar\Delta\ge1$, we have $8c-7\ge1$ and $8c+23>8c-7\ge1$, so both labels are positive integers, as is the initial label $H$.

Write $\Lambda\in\Z_{\ge0}$ for the sum of the squared labels of all but the first row (empty sum $0$ when $s=1$; this depends only on the gaps and not on $H$).
After reaching entry $a_j$, write $E_j(x)$ for the loss of the rows built so far minus the sum of their squared labels excluding the first.
Equivalently, the first row contributes its squared residual and each later row contributes its squared residual minus $y^2$.
At $j=s$ this gives $E_s(x)=F(x)-\Lambda$.
We prove three properties together.
\begin{enumerate}
\item $E_j$ vanishes at $a_1,\ldots,a_j$.
\item For every real $x$, either $E_j(x)\ge\min\{H^2,g_0^2/8\}$ or $E_j(x)\ge(x-a_p)^2$ for some $p\in[j]$.
\item The knots occur in strictly increasing order with the last one below $a_j$.
At and to the right of that knot, $E_j(x)=(2j-1)(x-a_j)^2$.
\end{enumerate}

For $j=1$ there are no labels to subtract.
The only knot is $a_1-H<a_1$ since $H>0$.
Below it, $x-(a_1-H)<0$ and the excess is $(0-H)^2=H^2\ge\min\{H^2,g_0^2/8\}$.
At and above the knot, $x-(a_1-H)\ge0$, so the excess is
\[
\left(x-(a_1-H)-H\right)^2=(x-a_1+H-H)^2=(x-a_1)^2.
\]
This gives the third property with $2\cdot1-1=1$, the distance bound in this range and zero at $x=a_1$.
This proves all three properties, completing the proof for a singleton list.

Suppose the properties hold through $a=a_j$ with $j<s$.
By the third property the previous last knot is below $a$.
Since $0<3/8<5/8<1$ and $\Delta>0$,
\[
a<a+3\Delta/8<a+5\Delta/8<a+\Delta=a_{j+1}.
\]
Thus the two new knots extend the order and the last lies below the new entry.
The inequalities follow by multiplying the fraction bounds by $\Delta>0$ and then adding $a$ throughout.
For $x\le a+3\Delta/8$, subtracting the first knot gives $x-(a+3\Delta/8)\le0$.
The second knot is larger, so $x-(a+5\Delta/8)<0$.
Each new row then contributes $(0-y)^2-y^2=0$ to the excess, so $E_{j+1}=E_j$ there.
All earlier entries are at most $a$, so the earlier zeros are preserved.
For $p\in[j]$ we have $a_p\le a<a+3\Delta/8$ since $\Delta>0$, hence $E_{j+1}(a_p)=E_j(a_p)=0$ by the induction hypothesis.
The bound $E_j(x)\ge\min\{H^2,g_0^2/8\}$ carries over unchanged whenever it holds in this range.
For the other alternative, a witnessing index $p\in[j]$ still belongs to $[j+1]$.

Put $t=(x-a)/\Delta$ and divide the excess by $\Delta^2$.
Both divisors are positive.
Subtracting $a$ and dividing by $\Delta>0$ gives $x\le a+3\Delta/8$ exactly when $t\le3/8$.
For $t\ge3/8$, multiplication by $\Delta>0$ gives $\Delta t\ge3\Delta/8>0$.
Adding $a$ gives $x=a+\Delta t>a$, beyond the previous last knot.
Use the third property with $c=2j-1$, substitute $x-a=\Delta t$, square both factors and cancel $\Delta^2>0$ to get
\[
\frac{E_j(x)}{\Delta^2}
=\frac{c(x-a)^2}{\Delta^2}
=\frac{c(\Delta t)^2}{\Delta^2}=\frac{c\Delta^2 t^2}{\Delta^2}=ct^2 .
\]
For a new knot $h=a+\Delta u$, subtracting cancels $a$ and gives
$x-h=(a+\Delta t)-(a+\Delta u)=\Delta t-\Delta u=\Delta(t-u)$.
This is nonnegative exactly when $t\ge u$.
In that range, expand the square of the difference and use $(\Delta(t-u))^2=\Delta^2(t-u)^2$ to obtain the normalized increment
\[
\begin{aligned}
\frac{(\Delta(t-u)-y)^2-y^2}{\Delta^2}
&=\frac{\Delta^2(t-u)^2-2\Delta(t-u)y+y^2-y^2}{\Delta^2}\\
&=(t-u)^2-2(y/\Delta)(t-u).
\end{aligned}
\]
The two copies of $y^2$ cancel, and $\Delta>0$ lets us cancel $\Delta^2$ in the first term and use $\Delta/\Delta^2=1/\Delta$ in the mixed term.
For $t<u$ the increment is zero by the inactive calculation above.
At $t=u$ the difference $t-u$ is zero, so the displayed formula gives $0^2-2(y/\Delta)\cdot0=0$.

It remains to check $3/8\le t\le5/8$ and $t\ge5/8$.
In the middle interval the first new row uses the displayed formula and the second contributes zero, even at $5/8$.

For the first row, $u=3/8$ and
$2y/\Delta=2(c/2-7/16)\Delta/\Delta=2(c/2-7/16)=c-7/8$ by substitution, cancellation of $\Delta>0$ and distribution.
For both new labels we use $2(v/16)=v/8$ since $16=2\cdot8$, with $v=7$ here and $v=23$ below.
Hence
\[
\begin{aligned}
\frac{E_{j+1}(x)}{\Delta^2}
&=ct^2+(t-3/8)^2-(c-7/8)(t-3/8)\\
&=c(t^2-t+3/8)+(t-3/8)^2+(7/8)(t-3/8)\\
&=c\left((t-1/2)^2+1/8\right)+(t-3/8)^2+(7/8)(t-3/8).
\end{aligned}
\]
Distributing the last product gives $-(c-7/8)(t-3/8)=-ct+3c/8+(7/8)(t-3/8)$.
We collected the terms in $c$ and used
$t^2-t+3/8=(t^2-t+1/4)+(3/8-2/8)=(t-1/2)^2+1/8$.
Indeed $(t-1/2)^2=t^2-2t(1/2)+(1/2)^2=t^2-t+1/4$ and $1/4=(1\cdot2)/(4\cdot2)=2/8$.
Both squares are nonnegative, and multiplication by $c\ge1$ preserves the first sign.
Also $(7/8)(t-3/8)\ge0$ since $7/8>0$ and $t\ge3/8$.
Dropping these nonnegative terms leaves $c\cdot(1/8)=c/8$ as a lower bound on the normalized excess.
Multiplying by $\Delta^2>0$ gives $E_{j+1}(x)\ge c\Delta^2/8\ge g_0^2/8\ge\min\{H^2,g_0^2/8\}$ since $c=2j-1\ge1$ and $\Delta\ge g_0$.

For $t\ge5/8$ use the increment formula for both rows.
The second has $u=5/8$ and $2y/\Delta=2(c/2+23/16)\Delta/\Delta=2(c/2+23/16)=c+23/8$ by cancelling $\Delta>0$ and distributing the factor two.
The first row still contributes its increment since $t\ge5/8>3/8$.
Adding both increments to the old term $ct^2$ gives
\[
\begin{aligned}
\frac{E_{j+1}(x)}{\Delta^2}
&=ct^2+(t-3/8)^2-(c-7/8)(t-3/8)\\
&\quad +(t-5/8)^2-(c+23/8)(t-5/8).
\end{aligned}
\]

To collect coefficients, for $q=2y/\Delta$ write each increment as
\[
(t-u)^2-q(t-u)=t^2-2ut+u^2-qt+qu=t^2-(2u+q)t+u^2+qu .
\]
The first equality expands the square and distributes $-q$, and the second collects the terms linear in $t$.
With the old term $ct^2$, the quadratic coefficient is $c+1+1=c+2$.
The linear coefficient is
\[
\begin{aligned}
-2(3/8+5/8)-(c-7/8)-(c+23/8)
&=-2-2c+(7-23)/8\\
&=-2-2c-2=-2(c+2).
\end{aligned}
\]
Here $3/8+5/8=8/8=1$, the two terms $-c$ sum to $-2c$, and $(7-23)/8=-16/8=-2$.
Combining the constants and factoring out $-2$ gives $-2-2c-2=-2c-4=-2(c+2)$.

The constant term is
\[
\begin{aligned}
&(3/8)^2+(5/8)^2+(3/8)(c-7/8)+(5/8)(c+23/8)\\
&\quad=\frac9{64}+\frac{25}{64}+\frac{3c}8-\frac{21}{64}
+\frac{5c}8+\frac{115}{64}\\
&\quad=\frac{8c}8+\frac{34-21+115}{64}=c+\frac{128}{64}=c+2 .
\end{aligned}
\]
Multiplying numerators and denominators gives $(3/8)(-7/8)=-21/64$ and $(5/8)(23/8)=115/64$.
We used $3c+5c=8c$ in the eighths and $9+25=34$ in the sixty-fourths.
For the remaining constants, $34-21+115=13+115=128$ and $128=2\cdot64$.

Thus the quotient is $(c+2)t^2-2(c+2)t+(c+2)$ by the three coefficients above.
Taking out $c+2$ and using the square of a difference gives
\[
\frac{E_{j+1}(x)}{\Delta^2}
=(c+2)(t^2-2t+1)=(c+2)(t-1)^2 .
\]
Since $\Delta t=x-a$ and $a+\Delta=a_{j+1}$, distributing and regrouping gives $\Delta(t-1)=\Delta t-\Delta=x-(a+\Delta)=x-a_{j+1}$.
By the product rule and this identity, $\Delta^2(t-1)^2=(\Delta(t-1))^2=(x-a_{j+1})^2$.
Multiplying the normalized excess by $\Delta^2$ therefore yields
\[
E_{j+1}(x)=(c+2)(x-a_{j+1})^2\ge(x-a_{j+1})^2 ,
\]
using $c+2\ge1$ and nonnegativity of the square.
This gives the distance alternative with $p=j+1$.
At $x=a_{j+1}$ we have $t=(a_{j+1}-a_j)/\Delta=\Delta/\Delta=1\ge5/8$ by the definition and positivity of the gap.
The square there is $(a_{j+1}-a_{j+1})^2=0$, giving zero excess.
This final range begins at the last new knot and $c+2=2j-1+2=2(j+1)-1$.
Together the three ranges cover the line, preserve the old zeros, add the new one and establish both the lower bound and the last formula.
This proves the induction.

At $j=s$ the second property gives $F(x)-\Lambda=E_s(x)\ge0$, since both $\min\{H^2,g_0^2/8\}>0$ and every square are nonnegative.
If $E_s(x)=0$, then $0<\min\{H^2,g_0^2/8\}$ rules out the first alternative.
The other gives $0\le(x-a_p)^2\le0$ for some $p\in[s]$.
A nonzero real number has positive square, so $x-a_p=0$ and $x=a_p$.
Conversely, the first property gives zero excess at every entry.
Thus the minimum is $\Lambda$ and the entries are exactly the minimizers.
\end{proof}

Combining \Cref{loc:one-list} and \Cref{lem:relu-lipschitz} (from \Cref{subsec:tools}) with a positive-coordinate embedding now gives the conditional lower bound for a single biased ReLU with strictly positive labels.

\begin{theorem}[Positive labels for one ReLU, formal statement of the single-ReLU positive-label part of \Cref{ithm:positive-sum}]
\leavevmode\phantomsection\label{thm:positive-sum}%
For fixed even $k\ge4$, partitioned $k$-SUM on $k$ lists of at most $n\ge1$ integers in $[-n^k,n^k]$ reduces in $\widetilde O_k(n)$ bit operations to weak squared-loss training of one biased ReLU with $P=k$ parameters.
The instance has at most $2kn-k+1$ distinct inputs with strictly positive integer coordinates, each used once, strictly positive integer labels, and a nonnegative integer threshold $\gamma$ (so $B=\gamma\ge0$).
All entries have $O_k(\log(n+1))$ bits.
Under \Cref{hyp:partitioned-ksum}, the infimum in \Cref{def:coefficient} restricted to single biased ReLUs with distinct inputs having strictly positive integer coordinates, strictly positive integer labels, and a nonnegative threshold $\gamma$ (so $B=\gamma\ge0$, with unrestricted affordable miss count; already for integer $\gamma\ge0$) is at least $1/2$.
\end{theorem}

\begin{proof}
We reduce partitioned $k$-SUM to one biased ReLU in four stages: preparing the $k$ signed lists, joining their scalar losses from \Cref{loc:one-list} on the zero-sum hyperplane, calibrating the last coordinate weight and translating all inputs into the strictly positive orthant, and verifying the encoding size and $\widetilde O_k(n)$ bit time before applying \Cref{loc:transfer}.

\emph{Preparing the lists.}
If any list is empty, a choice from every list is impossible.
Replace this instance by $k$ singleton lists each containing one.
These obey the length and magnitude bounds since $1\le n$ and $1\le n^k$.
Their only possible sum is $k>0$, so they also give a no-instance.
Every list now has between one and $n$ entries.

Index the lists by $1,\ldots,k$.
Since $k$ is even, take $k/2$ signs $\sigma_i$ equal to $1$ and $k/2$ equal to $-1$, giving $\sum_i\sigma_i=k/2-k/2=0$.
Multiply list $i$ by $16k\sigma_i$, sort the resulting values and keep one copy of each.
Every retained entry is an integer multiple of $16k$ of magnitude at most $16kn^k$.
Dividing a retained entry $v$ by $16k\sigma_i$ recovers the original value $\sigma_i v/(16k)$ since $\sigma_i^2=1$.
This gives a bijection between the distinct original values and the retained values.
Removing copies preserves every possible choice of value since we choose just one entry per list.
A transformed choice $v_i$ represents the original value $\sigma_i v_i/(16k)$, so the desired sum is $\sum_i\sigma_i v_i=0$.

\emph{Joining the lists.}
Use a bias $b$, ordinary weights $w_2,\ldots,w_{k-1}$ and one more weight $\eta$.
Counting indices from $2$ through $k-1$ inclusive gives $(k-1)-2+1=k-2$ ordinary weights.
This gives $1+(k-2)+1=k$ parameters.
Define
\[
x_1=b,\qquad x_i=b+w_i\quad(2\le i<k),\qquad
x_k=b-\sum_{i=2}^{k-1}\sigma_i\sigma_k w_i .
\]
Each $x_i$ contains $b$ once.
Each $w_i$ occurs only in $x_i$ with coefficient one and in $x_k$ with coefficient $-\sigma_i\sigma_k$.
In the signed sum the last coordinate therefore contributes coefficient $\sigma_k(-\sigma_i\sigma_k)=-\sigma_i\sigma_k^2$ by commutativity.
Distributing $\sigma_k$ thus gives $\sigma_k x_k=\sigma_k b-\sum_{i=2}^{k-1}\sigma_i\sigma_k^2w_i$.
Thus
\[
\sum_{i=1}^k\sigma_i x_i
=b\sum_{i=1}^k\sigma_i+\sum_{i=2}^{k-1}(\sigma_i-\sigma_i\sigma_k^2)w_i
=0
\]
since the signs sum to zero and $\sigma_i-\sigma_i\sigma_k^2=\sigma_i(1-1)=0$ by factoring and using $\sigma_k^2=1$.

Conversely, given any real tuple $x$ with $\sum_i\sigma_i x_i=0$, take $b=x_1$ and $w_i=x_i-x_1$ for $2\le i<k$.
The first coordinate is $b=x_1$ and the other prescribed coordinates before the last are $b+w_i=x_1+(x_i-x_1)=x_i$.
Call the resulting last coordinate $x'_k$.
Subtracting the prescribed signed equation from the one just proved cancels all earlier terms and gives $\sigma_k(x'_k-x_k)=0$.
Multiplying by $\sigma_k$ gives $\sigma_k^2(x'_k-x_k)=0$.
Since $\sigma_k^2=1$, adding $x_k$ to both sides now gives $x'_k=x_k$.
The weight $\eta$ remains free because the formulas for the $x_i$ involve only $b$ and the ordinary weights.

Apply \Cref{loc:one-list} to each transformed list $i\in[k]$ with $g_0=16k$ and a common positive integer $H\ge16k$ (chosen below after $\Lambda$), obtaining knot-label pairs $(h,y)$ for list $i$, scalar loss $F_i(x_i)=\sum_{(h,y)}(\relu{x_i-h}-y)^2$, and baseline $\Lambda_i\ge0$ (independent of $H$).
For each pair $(h,y)$ of list $i$ use one row with label $y$.
For the ordinary weights choose the input block as follows.
In list one use the zero vector, giving dot product zero.
For $2\le i<k$ use the unit vector $e_i$ at $w_i$ in this block indexed from $2$ to $k-1$.
Its dot product is $\sum_{j=2}^{k-1}w_j(e_i)_j=w_i\cdot1=w_i$ since only entry $i$ is nonzero.
In the last list use the block with entries $-\sigma_j\sigma_k$ for $2\le j<k$.
Reordering each product and factoring out $-1$ gives the dot product $\sum_{j=2}^{k-1}w_j(-\sigma_j\sigma_k)=-\sum_{j=2}^{k-1}\sigma_j\sigma_k w_j$.
Adding the same bias $b$ gives $x_i$ in every case.
Append $-h$ as the input coordinate of $\eta$.
This adds $(-h)\eta=-h\eta$, giving preactivation $x_i-h\eta$.

The loss over these rows for $x=(x_1,\ldots,x_k)$ is therefore
\[
\sum_{i=1}^k \sum_{(h,y)\text{ in list }i}(\relu{x_i-h\eta}-y)^2 .
\]
At $\eta=1$ the preactivation becomes $x_i-h$, so the inner sum is $F_i(x_i)$.
Write $F_*(x)=\sum_i F_i(x_i)$ and $\Lambda=\sum_i\Lambda_i$.
Each $\Lambda_i$ omits the first label $H$, and all later labels depend only on gap lengths and row counts.
Thus $\Lambda$ is independent of $H$.
Substituting both sums and distributing the subtraction over the common index set gives
\[
F_*(x)-\Lambda=\sum_{i=1}^k F_i(x_i)-\sum_{i=1}^k\Lambda_i=\sum_{i=1}^k (F_i(x_i)-\Lambda_i).
\]
Since $H\ge16k$ and $k\ge4$, we have $\min\{H^2,g_0^2/8\}=g_0^2/8=32k^2\ge128k$.
Every summand of $F_*(x)-\Lambda$ is nonnegative by item~2 of \Cref{loc:one-list}, since it is at least $32k^2$ or at least a square.

If a choice of entries in the source instance sums to zero, the scaled sign changes give transformed choices $v_i$ with $\sum_i\sigma_i v_i=0$.
We can realize $x_i=v_i$ by the converse above.
Each excess then vanishes by the first scalar property for the completed list, giving $F_*(x)=\Lambda$.

Now suppose the instance has no solution.
If any individual excess is at least $32k^2$, summing with the other nonnegative terms gives
$F_*(x)-\Lambda\ge32k^2\ge128k$ since $k\ge4$.
Otherwise every excess is below $32k^2=\min\{H^2,g_0^2/8\}$.
The second scalar property applied at $x_i$ in each completed list forces the distance alternative.
Choose a transformed entry $v_i$ in each list satisfying
\[
(v_i-x_i)^2=(x_i-v_i)^2\le F_i(x_i)-\Lambda_i .
\]
The equality uses $v_i-x_i=-(x_i-v_i)$ and $(-1)^2=1$.
The values $\sigma_i v_i/(16k)$ belong to the integer lists used just before the scaled sign changes, meaning the replacement lists if any input list was empty.
Their sum cannot vanish since the instance is negative, also in the singleton replacement case.
Thus $\sum_i\sigma_i v_i$ is a nonzero integer multiple of $16k$, so $|\sum_i\sigma_i v_i|\ge16k$.
Using the signed identity for $x$ we get
\[
\sum_i\sigma_i v_i=\sum_i\sigma_i v_i-\sum_i\sigma_i x_i
=\sum_i\sigma_i(v_i-x_i).
\]
Taking absolute values in this identity gives $16k\le|\sum_i\sigma_i v_i|=|\sum_i\sigma_i(v_i-x_i)|$.

Apply Cauchy--Schwarz from \Cref{thm:linear-facts} to the two real vectors $(\sigma_i)_i$ and $(v_i-x_i)_i$ of the same dimension $k\ge4$.
Squaring the nonnegative magnitude bounds gives
\[
\begin{aligned}
(16k)^2&\le\left|\sum_i\sigma_i(v_i-x_i)\right|^2
\le\left(\sum_i\sigma_i^2\right)\left(\sum_i(v_i-x_i)^2\right)\\
&=k\sum_i(v_i-x_i)^2\le k(F_*(x)-\Lambda).
\end{aligned}
\]
Dividing by $k>0$ gives $F_*(x)-\Lambda\ge256k>128k$.
Thus in both cases $F_*(x)\ge\Lambda+128k$.

\emph{Calibrating the last weight.}
Let $L$ count the list rows.
Each nonempty list contributes at least its first row, so $L\ge k\ge4$.
We can compute $L$ and the integer $\Lambda\ge0$ before choosing $H$ since neither the number of gaps nor their labels depend on $H$.
Let $A$ be the largest of one and the absolute values of all retained entries, so $1\le A\le 16kn^k$.
Set
\[
R=64k+1+\Lambda,\qquad H=2R,\qquad D=A+H .
\]
These are positive integers with $R\ge64k+1\ge257$ and $H=2R>16k$, confirming $\min\{H^2,g_0^2/8\}=32k^2$ above.
This fixes the first row of every list.

Use one further row with $k-2$ ordinary coordinates zero, last coordinate $M$ and label $M$, where
\[
M=4LD^2R .
\]
This is a positive integer and $M=D(4LDR)\ge4D>2D$ since $LDR\ge1$.
Use the integer cutoff $\gamma=\Lambda+64k$.
Then $\gamma=R-1<R$, and $\gamma$ sits halfway between $\Lambda$ and $\Lambda+128k$:
\[
\gamma-\Lambda=\Lambda+128k-\gamma=64k .
\]

Given a zero sum, realize $x_i=v_i$ as above with $b=v_1$.
Keeping $b$ and all ordinary weights fixed, set $\eta=1-b/M$.
The calibration preactivation is
$b+M\eta=b+M(1-b/M)=b+M-b=M>0$,
so this row costs $(M-M)^2=0$.
Since $v_1$ is a retained entry, $|v_1|\le A$ and hence, for $M>0$,
\[
|\eta-1|=|-b/M|=|v_1|/M\le A/M .
\]

Conversely, suppose the actual loss is at most $\gamma$.
Every squared residual is bounded by the total since all other terms are nonnegative.
For any such residual $r$ we therefore have $r^2\le\gamma<R$.
Taking nonnegative square roots gives $|r|=\sqrt{r^2}\le\sqrt\gamma<\sqrt R$.
Since $R\ge1$, multiplying by $R>0$ gives $R^2\ge R$, so taking nonnegative square roots gives $R=\sqrt{R^2}\ge\sqrt R$.
Since $D=A+H$ and $A>0$, we have $2D=D+D>D>H$.
The first label of list one and the calibration label satisfy
$M>2D>H=2R>R\ge\sqrt R$.
An inactive row with either label $y$ would predict zero, giving absolute residual $|0-y|=y>\sqrt R$, a contradiction.
Thus both rows have positive preactivation and their predictions equal these preactivations.

Let $a$ be the smallest transformed entry of list one.
The two rows have zero ordinary coordinates.
The calibration preactivation is $b+M\eta$ and the first list preactivation is $b-(a-H)\eta$ since the knot is $a-H$.
Since $-(a-H)\eta=(H-a)\eta$ by distributivity, subtracting the respective labels (and using $\eta=(\eta-1)+1$ and distributing $H-a$ on the last line) gives
\[
\begin{aligned}
r_M&=b+M\eta-M=b+M(\eta-1),\\
r_1&=b+(H-a)\eta-H\\
&=b+(H-a)(\eta-1)+(H-a)-H=b-a+(H-a)(\eta-1).
\end{aligned}
\]

Subtracting cancels $b$ and gives $M(\eta-1)+a-(H-a)(\eta-1)$ since $-(-a)=a$; collecting terms in $\eta-1$ yields the first identity, and subtracting $a$ with $M-(H-a)=M-H+a$ yields the second:
\[
r_M-r_1=a+(M-(H-a))(\eta-1),\qquad
(M-H+a)(\eta-1)=r_M-r_1-a .
\]
Dividing $M>2D$ by two gives $D<M/2$.
Since $|a|\le A$ gives $a\ge-|a|\ge-A$, the multiplier satisfies
\[
M-H+a\ge M-H-A=M-D>M-M/2=M/2>0 .
\]
The triangle inequality and the two residual bounds give
\[
|r_M-r_1-a|\le |r_M|+|r_1|+|a|
\le 2\sqrt R+A\le 2R+A=H+A=D .
\]
Taking reciprocals of the positive multiplier bound gives $1/(M-H+a)<2/M$.
Taking absolute values in the residual identity gives
$(M-H+a)|\eta-1|=|r_M-r_1-a|$ since $M-H+a>0$.
Divide by this positive multiplier and bound the two nonnegative factors by $D$ and $2/M$, respectively, to get
\[
|\eta-1|=\frac{|r_M-r_1-a|}{M-H+a}\le\frac{2D}{M}.
\]
In the zero-sum construction $|\eta-1|\le A/M$ as shown above.
Since $0<A\le D$ and $M>0$, dividing $A\le D\le D+D$ by $M$ gives $A/M\le D/M\le2D/M$.

Every knot satisfies $|h|\le D$.
Indeed the first in a list has $|a_1-H|\le|a_1|+H\le A+H=D$.
Each later knot $h$ lies strictly between consecutive entries, so $-A\le a_j<h<a_{j+1}\le A$ by the choice of $A$.
Thus $|h|\le A\le D$.

Compare the actual value of $\eta$ with one, keeping the ordinary weights and bias fixed so that $x$ is unchanged.
For a list row the same label cancels upon subtraction.
Applying \Cref{lem:relu-lipschitz} to its two real scores gives
\[
\begin{aligned}
|(\relu{x_i-h\eta}-y)-(\relu{x_i-h}-y)|
&\le |(x_i-h\eta)-(x_i-h)|\\
&=|-h(\eta-1)|=|h|\cdot |\eta-1|
\le D\frac{2D}{M}=\frac{2D^2}{M}.
\end{aligned}
\]
In the equality the two copies of $x_i$ cancel, leaving $-h\eta+h=-h(\eta-1)$ by factoring.
Reversing the subtraction negates the difference and leaves its absolute value unchanged.

We use the single-row square bound from \Cref{lem:relu-lipschitz}.
For a zero sum, start with the ideal list residuals at $\eta=1$ and change to the actual ones.
At the selected entries the ideal list loss is $F_*(x)=\Lambda<R$.
For the converse, start with the actual list residuals and change to the ideal ones.
The starting list loss is then at most $\gamma<R$ since omitting the nonnegative calibration cost cannot increase the loss.
In either direction each starting square is at most $R$ by nonnegativity of the others.
Thus each starting magnitude is at most $\sqrt R\le R$.

The change in each residual has magnitude at most
\[
\frac{2D^2}{M}=\frac{2D^2}{4LD^2R}=\frac{1}{2LR}\le1\le R .
\]
Apply the row comparison with $T_*=R$ and add over the $L$ rows.
The change in list loss is the sum of the changes in the squares, so the increase is at most
\[
L\cdot 3R\cdot\frac{1}{2LR}=\frac{3}{2}<64k,
\]
since $L,R>0$ cancel and $k\ge4$.

For a zero sum, the actual loss including the zero calibration cost is thus at most $\Lambda+3/2<\Lambda+64k=\gamma$.
Conversely, let $L_{\mathrm{act}}$ denote the actual loss on the list rows alone.
Changing from actual to ideal residuals increases this loss by at most $3/2$, and $L_{\mathrm{act}}\le\gamma$ by nonnegativity of the calibration cost.
Thus
\[
F_*(x)\le L_{\mathrm{act}}+\frac{3}{2}\le\gamma+\frac{3}{2}<\gamma+64k=\Lambda+128k .
\]
The coordinates $x_i$ still satisfy $\sum_i\sigma_i x_i=0$ since they depend only on the unchanged bias and ordinary weights.
On a no-instance the ideal lower bound would give $F_*(x)\ge\Lambda+128k$ for this tuple, contradicting the strict upper bound.

\emph{Encoding and time.}
All inputs, labels and the cutoff $\gamma=\Lambda+64k$ are already integers, and all labels are positive.
The ordinary coordinate blocks distinguish the lists.
The first is zero, the intermediate ones are distinct unit vectors, and the last has $k-2\ge2$ nonzero entries since each $-\sigma_j\sigma_k$ has magnitude one and $k\ge4$.
Within a list the knots increase strictly by the scalar induction.
Their negatives in the last coordinate are distinct since multiplying equal negatives by $-1$ would give equal knots.
Even for list one, which shares the zero ordinary block with calibration, the last coordinate satisfies $-h\le|h|\le D<M$.
Thus calibration is separate from every list row.

Let $T$ be the largest absolute coordinate among these integer inputs.
This exists and is integral since the collection is finite, nonempty and integral.
Take $z$ to be the integer vector with every coordinate $T+1$.
Translate each input $X$ to $X+z$.
Every new coordinate is at least $-T+(T+1)=1$.
Inputs remain distinct because $(X+z)-(X'+z)=X-X'$ for any two inputs $X,X'$.
The positive integer labels stay unchanged.
For fixed weights $u$ and current bias $b$, replace the bias by $b-u\cdot z$.
For each coordinate $j$, distributing gives $u_j(X_j+z_j)=u_j X_j+u_j z_j$.
Summing over the coordinates and cancelling the opposite translation terms gives
\[
u\cdot(X+z)+(b-u\cdot z)=u\cdot X+u\cdot z+b-u\cdot z=u\cdot X+b .
\]
Adding $u\cdot z$ back reverses the change.
Thus translation preserves every prediction and both decision directions.

For a list of size $s\ge1$ there are $s-1$ adjacent gaps indexed by $1,\ldots,s-1$, none for $s=1$.
The initial row and two per gap give $1+2(s-1)=2s-1\le2n-1$ rows.
Summing over $k$ lists and adding calibration gives
\[
m=L+1\le k(2n-1)+1=2kn-k+1 .
\]
The final equality distributes $k$ over the difference, giving $k(2n-1)=k\cdot2n-k\cdot1=2kn-k$.

For a list of distinct sorted entries $a_1<\cdots<a_s$ ($s\le n$, each a multiple of $16k$ and hence of $16$) and its $j$th gap ($1\le j<s$), in the notation of \Cref{loc:one-list} and its proof we have $\Delta=a_{j+1}-a_j=16\bar\Delta$ for an integer $\bar\Delta\ge1$ satisfying $\Delta\le|a_{j+1}|+|a_j|\le32kn^k$, so $\bar\Delta\le2kn^k$.
Since $j<s\le n$ gives $c=2j-1\le2n-1$, the larger gap label satisfies
\[
\left(\frac{c}{2}+\frac{23}{16}\right)\Delta=(8c+23)\bar\Delta\le(16n+15)\cdot2kn^k\le32k(n+1)n^k .
\]
Subtracting one from $L+1\le2kn-k+1$ gives $L\le2kn-k\le2kn$ since $k>0$.
Thus the number of gap labels is at most $L\le2kn$, and summing their squares gives
\[
0\le\Lambda\le2kn\left(32k(n+1)n^k\right)^2=2048k^3 n^{2k+1}(n+1)^2,
\]
a polynomial in $n$ for fixed $k$.
Hence $R=64k+1+\Lambda$, $\gamma=\Lambda+64k$, $H=2R$, $D=A+H\le16kn^k+H$ and $M=4LD^2R$ are all polynomially bounded in $n$ for fixed $k$.

Before translation, the knot magnitudes are at most $D$, each ordinary coordinate has magnitude at most $1$, and the calibration coordinate is $M$, so $T\le\max\{1,D,M\}\le1+D+M$.
The translated coordinates are at most $T+(T+1)=2T+1$, and every label is at most $\max\{H,32k(n+1)n^k,M\}\le H+32k(n+1)n^k+M$.

Applying \Cref{lem:poly-power} to these fixed-degree polynomials in $n$ bounds every integer field and intermediate magnitude by $(n+1)^{b_k}$ for a constant $b_k$ depending only on $k$, giving $O_k(\log(n+1))$ bits per integer.

For the bit cost, scan the $k$ lists of at most $kn$ total entries, detecting an empty list and making the replacement if needed, and multiply each entry in list $i$ by $16k\sigma_i$.
Each list has at most $n$ entries of magnitude at most $16kn^k$, so \Cref{lem:signed-sort} sorts each list with $b=O_k(\log(n+1))$ bits per magnitude in $\widetilde O_k(n)$ bit steps over the fixed $k$ lists.

Scan the sorted lists to remove consecutive duplicates, count rows and compute the integer gap labels and $\Lambda$.
Start $\Lambda=0$, $L=0$, and $A=1$, and process the lists in order.
At the first entry $a_1$ of a list, set $j=1$, increment $L$ by $1$, and update $A=\max\{A,|a_1|\}$.
At each subsequent distinct entry $a_{j+1}$, both $a_j$ and $a_{j+1}$ are multiples of $16k$ (hence of $16=2^4$), so their positive difference $a_{j+1}-a_j$ is a multiple of $2^4$ whose binary expansion has zeros in bit positions $0,1,2,3$.
Dropping those four low zero bits divides every remaining place value by $2^4=16$, giving the exact integer $\bar\Delta=(a_{j+1}-a_j)/16$.
Then set $c=2j-1$, add $((8c-7)\bar\Delta)^2+((8c+23)\bar\Delta)^2$ to $\Lambda$, increment $L$ by $2$, update $A=\max\{A,|a_{j+1}|\}$, and increment $j$.
Then compute the remaining integer constants $R=64k+1+\Lambda$, $H=2R$, $D=A+H$, $M=4LD^2R$, and $\gamma=\Lambda+64k$.
A further scan generates the integer rows and finds $T$ by comparisons, and one final scan adds the translation $z$ and writes the output.

Each comparison, counter update or arithmetic operation takes polynomial bit time in $\log(n+1)$ at fixed $k$ by the length bounds above, and there are a bounded number of operations per entry per pass for fixed $k$ since each row has $k$ fields and each gap gives two rows.
The remaining scans therefore cost $O_k(n\operatorname{poly}_k(\log(n+1)))$ bit operations, so including sorting gives $\widetilde O_k(n)$ bit operations overall.

We now collect the remaining parameters and size bounds needed to apply \Cref{loc:transfer}.
The $k-2$ ordinary weights, $\eta$ and the bias give $P=(k-2)+1+1=k$.
For every source size this is the same graph at fixed $k$.
All rows meet the positive integer and distinctness restrictions, and the cutoff is integral.
The row bound gives $m\le2kn$ since $1-k\le0$.
Counting $k$ fields per row, one cutoff and a binary row count gives $mk+2\le 2k^2n+2\le(2k^2+2)n$ fields since $k>0$ and $n\ge1$.
For the count, monotonicity and the product rule for logarithms give
\[
1+\log m\le1+\log(2k)+\log n\le (2+\log(2k))\log(n+1),
\]
since $1\le\log(n+1)$ and $\log n\le\log(n+1)$.
Each takes $O_k(\log(n+1))$ bits, giving $\tau=O_k(n\log(n+1))$ by multiplication.

Apply \Cref{loc:transfer} (page~\pageref{loc:transfer}) with $j=k$, $s=1$ and $\beta=1/2$.
The arbitrarily large hard even arities of \Cref{hyp:partitioned-ksum} are covered by the construction above, including the empty-list case.
The word-RAM source has $k$ list lengths and at most $kn$ integer entries in $[-n^k,n^k]$, hence at most $2kn=O_k(n)$ fields of $O_k(\log(n+1))$ bits each by \Cref{lem:poly-power}, so preparing the simulated bit tape takes $O_k(n\log(n+1))=\widetilde O_k(n)$ word operations (as in the proof of \Cref{loc:transfer}).
The initial scan takes $\widetilde O_k(n)$ time by \Cref{lem:ksum-scan}, within the construction bound.
Since $P_k/k=k/k=1$ for these promised graphs, $\lambda_0=1$.
Thus every admissible coefficient is at least $(1/2)/(1\cdot1)=1/2$, and so is the infimum.
\end{proof}

\section{Conditional Lower Bounds for Multi-Neuron Networks}
\label{sec:lower-bounds-networks}

Having established conditional sample-exponent lower bounds for a single biased ReLU in \Cref{sec:lower-bounds-one}, we now turn to multi-neuron architectures.
Our arguments combine the reduction and exponent-transfer machinery of \Cref{sec:lower-bounds-one} with the upper bound of \Cref{thm:mixed} from \Cref{sec:algorithm}.
We first show that adding a single hidden ReLU in series drives the leading sample coefficient to one even with positive labels and no affordable output misses (\Cref{subsec:stable-chain}).
Next, we establish the two-input-block trade-off between hidden and output parameter fractions (\Cref{subsec:both-layers}), and we close by recording the positive-label extension of the Froese--Hertrich zero-error separation reduction (\Cref{subsec:zero-error-comparison}).
As in \Cref{sec:lower-bounds-one}, every reduction preserves yes answers (completeness) and no answers (soundness), and the list arity $\ell$ in partitioned $\ell$-SUM is kept distinct from the affordable miss count $k$.

\subsection{ReLU Chains with Inputs in Affine General Position}
\label{subsec:stable-chain}

For one biased ReLU, \Cref{cor:affordable} at $\alpha=0$ gives an admissible coefficient zero under the promise $B\ge0$ and $k\le m^0=1$.
In particular, when $B\ge0$ and no miss is affordable we have $k=0\le1$, so this upper bound applies.
Here $k$ denotes the affordable count.
In the shifted-label case of \Cref{thm:stable-chain} below we again have $B\ge0$ and $k=0$.
Yet under \Cref{hyp:affine-degeneracy}, already the chain of length two has leading coefficient one in the same sense of \Cref{def:coefficient}.

The first ReLU can still switch pieces even when the output is positive everywhere.
For example, take a first score $x_1-2$ and second score $1+\relu{x_1-2}$.
Substituting $x_1=1$ and $x_1=3$ gives first scores $1-2=-1$ and $3-2=1$, respectively.
Since $-1<0<1$, the hidden values are $\max\{0,-1\}=0$ and $\max\{0,1\}=1$.
Adding one gives second scores $1$ and $2$, both positive.
In fact the second score is always at least one by nonnegativity of the hidden value, so the output ReLU returns it unchanged.
The construction below also has distinct input vectors for every $d$, and for $d\ge2$ no three are collinear, meaning that no line contains three of them.
We derive these facts from affine general position in the proof.

We first isolate two general lemmas used in the proof of \Cref{thm:stable-chain}: a finite moment-curve perturbation placing rational rows in stable affine general position, and a clipping and crossing bound for ReLU chains on blocks with periodic binary labels.

\begin{lemma}[Stable general-position perturbation of rational rows]
\leavevmode\phantomsection\label{lem:chain-perturbation}%
Let $d\ge1$, $m\ge d+1$, $D\in\Z_{>0}$, $\delta\in(0,1)$, and let $z_1,\dots,z_m\in\mathbb{Q}^d$ satisfy $Dz_i\in\Z^d$ for every $i\in[m]$.
Set
\[
T=1+m^{d(d+1)}+\left\lceil (m^d+1)/\delta\right\rceil,\qquad
b_i=TDz_i+(i,i^2,\dots,i^d),\qquad
W=\max_{i\in[m]}\|b_i\|_\infty,
\]
and $S=1+2d(d+1)!(W+1)^d$, and define the integer vectors $X_i=S(b_i+(W+2)\mathbf1)\in\Z^d$ ($i\in[m]$).
Then for all real displacements $e'_1,\dots,e'_m\in\R^d$ with $\|e'_i\|_\infty\le1$:
\begin{enumerate}
\item Every coordinate of $X_i+e'_i$ is at least $1$, and every $d+1$ distinct indices $i_1,\dots,i_{d+1}\in[m]$ yield affinely independent perturbed rows $X_{i_1}+e'_{i_1},\dots,X_{i_{d+1}}+e'_{i_{d+1}}$ (in particular, all $m$ rows are distinct, and for $d\ge2$ no three are collinear).
\item Writing $\widehat z_i=(X_i+e'_i)/(STD)-(W+2)\mathbf1/(TD)$, we have $\|\widehat z_i-z_i\|_\infty<\delta$ for every $i\in[m]$, and on any subset of rows sharing a common ideal point $z_i=z_0$, every $(d+1)\times(d+1)$ determinant with leading-one augmented rows $(1,\widehat z_{i_r}^\top)$ in increasing index order $i_1<\dots<i_{d+1}$ is strictly positive.
\item For any depth-$L$ freely biased ReLU chain ($L\ge1$), the bijective affine change of first-layer parameters $\beta\mapsto\beta'$ replacing $(w,b)$ by $(w/c,b-(w/c)\cdot z)$ with $c=1/(STD)>0$ and $z=-(W+2)\mathbf1/(TD)$ (leaving later layers unchanged) preserves every prediction identically: $f_{\beta'}(\widehat z_i)=f_\beta(X_i+e'_i)$ for every $i\in[m]$.
\end{enumerate}
\end{lemma}

\begin{proof}
We prove the three items in order: we first find a small integer shift along the Emiris--Canny moment directions that makes all required augmented determinants nonzero modulo $T$, then scale by $S$ and translate so that those signs survive arbitrary unit $\ell_\infty$ perturbations, and finally verify the $\delta$ approximation, affine general position, and bijective first-layer parameter change.

To guarantee the $\delta$-approximation of item~2 and the constant positive determinant sign on every subset of rows sharing a common ideal point $z_i=z_0$ (used for the calibration blocks in \Cref{thm:stable-chain}), we use the directions of Emiris and Canny~\cite[author version, Section~4, (1)]{EmirisC95}.
For a symbolic step $\lambda$ their rule adds $\lambda i^j$ to coordinate $j$ of row $i$.
In a determinant with a leading column of ones and $d$ coordinate columns, each of the latter is an original column plus $\lambda$ times a direction column.
Apply column linearity from \Cref{thm:linear-facts} to one coordinate column at a time, holding the others fixed.
After all $d$ expansions each term uses one summand from each coordinate column.

A term choosing $j$ direction columns has the factor $\lambda^j$, one $\lambda$ from each such column and none from the original columns.
Omitting even one of the $d$ direction columns leaves $j\le d-1$.
Thus only the choice of all $d$ direction columns contributes to $\lambda^d$.
Its coefficient is the determinant with rows $(1,i,\ldots,i^d)$.
For $d+1>1$ distinct real indices this is nonzero by the Vandermonde formula in \Cref{thm:linear-facts}, since the differences of distinct indices are nonzero.
Here we choose a rational step and use integer congruences to certify nonvanishing.

By hypothesis, $Dz_i\in\Z^d$ for every $i\in[m]$.

Put
\[
T=1+m^{d(d+1)}+\left\lceil (m^d+1)/\delta\right\rceil,\qquad
b_i=TDz_i+(i,i^2,\ldots,i^d).
\]
Both terms after the one in $T$ are positive integers since $m,d\ge1$ and $\delta>0$.
Thus $T$ is an integer with $T>m^{d(d+1)}$ and $T>(m^d+1)/\delta$ by the ceiling bound.
Each $b_i$ has integer coordinates by integrality of $Dz_i$ and the index powers.

For any $d+1$ increasing indices $i_1<\dots<i_{d+1}$ let $B_*$ be the matrix with rows $(1,b_{i_r}^\top)$.
Start with the augmented rows $(b_{i_r}^\top,1)$ used in the affine independence criterion.
Each adjacent swap to the left reduces the position of the ones column by one, so moving it from last to first takes $(d+1)-1=d$ swaps.
Each reverses sign by the swap rule in \Cref{thm:linear-facts}, so the common multiplier is $(-1)^d\ne0$.

Modulo $T$, each coordinate $(b_i)_j$ reduces to $i^j$ since $T(Dz_i)_j$ is a multiple of $T$.
The leading ones stay unchanged.
Thus row $r$ modulo $T$ has $1=i_r^0$ in its first column and $i_r^j$ in column $j+1$ for $1\le j\le d$.

In any product of entries, replacing one factor by another that differs by a multiple of $T$ changes the product by that multiple times the other integer factors.
Indeed, for an entry $a$, an integer $\nu$ and the product $P$ of the remaining entries, distribution and cancellation give $(a+\nu T)P-aP=\nu TP$.
The total change is the sum of these individual changes, hence a multiple of $T$ by factoring out $T$.
Replacing the entries one at a time therefore preserves the product modulo $T$.
The signed sum in the determinant is preserved modulo $T$ as well, since sums and differences of multiples of $T$ are multiples of $T$.

Applying the Vandermonde formula in \Cref{thm:linear-facts} to $d+1>1$ distinct real indices with powers zero through $d$ gives
\[
\det B_*\equiv\prod_{1\le r<s\le d+1}(i_s-i_r)\pmod T .
\]

There are $d+1$ choices for the first position and $d$ remaining choices for the second, giving $(d+1)d$ ordered pairs.
Each unordered pair occurs twice, once in each order.
Thus there are $d(d+1)/2$ factors.
For $r<s$, integrality and $1\le i_r<i_s\le m$ give $1\le i_s-i_r\le m-1\le m$.
Multiplication bounds the product below by one and above by
$m^{d(d+1)/2}\le m^{d(d+1)}<T$ since $m\ge1$.
If $\det B_*=0$, the product would be congruent to zero modulo $T$, so its difference from zero would be a multiple $\nu T$ of $T$.
Since the product and $T$ are positive, the integer $\nu$ would satisfy $\nu\ge1$, giving $\nu T\ge T$ against the strict upper bound.

On any subset of rows where all ideal inputs $z_i$ equal a common vector $z_0$,
multiplying $z_0$ by $TD$ gives the same vector $v_0$ in every row of the subset.
For each $j\in[d]$ subtract $(v_0)_j$ times the leading ones column from coordinate column $j$.
This leaves coordinate $j$ equal to $(v_0)_j+i^j-(v_0)_j=i^j$ in row $i$.
Each subtraction preserves the determinant by \Cref{thm:linear-facts} on this real square matrix of size $d+1$.
Indeed, linearity subtracts $(v_0)_j$ times a determinant with the ones column repeated, which is zero.
The rows are now exactly $(1,i,\ldots,i^d)$.
Thus the same Vandermonde formula for the increasing indices gives $\det B_*$ equal to the positive product itself, without reduction modulo $T$.

Put $W=\max_i\|b_i\|_\infty$ and $S=1+2d(d+1)!(W+1)^d$.
Since $W$ is a maximum over a finite nonempty collection of absolute integer values, it is a nonnegative integer.
Thus $S$ is a positive integer strictly greater than $2d(d+1)!(W+1)^d$.
Output the rows
\[
X_i=S\left(b_i+(W+2)\mathbf1\right),
\]
where $\mathbf1$ has all $d$ entries one.
For $j\in[d]$, the definition of $W$ gives $|(b_i)_j|\le\|b_i\|_\infty\le W$, so $(b_i)_j\ge-W$.
Each coordinate is an integer at least $S(-W+W+2)=2S$.
Even after a unit displacement it is at least $2S-1\ge2\cdot1-1=1$ since $S\ge1$.

For any real errors $e'_i$ with $\|e'_i\|_\infty\le1$, divide the perturbed rows by $S$ and undo the translation.
Substitution and division by $S>0$ give
\[
\frac{X_i+e'_i}{S}=\frac{S(b_i+(W+2)\mathbf1)+e'_i}{S}
=b_i+(W+2)\mathbf1+\frac{e'_i}{S}.
\]
Subtracting $(W+2)\mathbf1$ cancels the translation, leaving
\[
(X_i+e'_i)/S-(W+2)\mathbf1=b_i+e'_i/S .
\]
Each coordinate has changed from $b_i$ by at most $1/S$.
Both old and new magnitudes are at most $W+1$ since the triangle inequality gives $W+1/S\le W+1$.

In a permutation product for $\det B_*$ each column contributes one entry.
The leading factor is one, leaving $d$ variable factors.
Replace them by their perturbed values one at a time.
Let $P_j$ be the product after $j$ replacements, starting with $P_0$.
At step $j$, write $Q_j$ for the product of the other $d-1$ variable factors and $u_j,u'_j$ for the old and new entries.
We have $P_j=Q_ju'_j$ and $P_{j-1}=Q_ju_j$ since only factor $j$ changes.
Each of the $d-1$ factors held fixed at step $j$, whether original or already perturbed, has magnitude at most $W+1$.
Multiplying gives $|Q_j|\le(W+1)^{d-1}$.
Factoring out $Q_j$ in the difference gives
\[
|P_j-P_{j-1}|=|Q_j(u'_j-u_j)|\le (W+1)^{d-1}/S ,
\]
by multiplying the bounds on the other factors and the displacement.
For $d=1$ the empty product equals $1=(W+1)^0$.
Since $P_d-P_0=\sum_{j=1}^d(P_j-P_{j-1})$ by cancellation, the triangle inequality and the $d$ individual bounds give
\[
|P_d-P_0|\le\sum_{j=1}^d|P_j-P_{j-1}|\le d(W+1)^{d-1}/S .
\]

By the determinant count in \Cref{sec:preliminaries} there are $(d+1)!$ permutations for size $d+1$, each with sign of magnitude one.
Let $B_*'$ be the perturbed matrix after undoing the scaling and translation, and write $P_j(\pi)$ for the products above for permutation $\pi$.
Subtracting the determinant expansions term by term and factoring out the sign gives
\[
\det B_*'-\det B_*=\sum_\pi(-1)^{s(\pi)}\left(P_d(\pi)-P_0(\pi)\right),
\]
where $s(\pi)$ counts inversions as in \Cref{sec:preliminaries}.
Since the sign has magnitude one, the triangle inequality gives
$\left|\det B_*'-\det B_*\right|\le\sum_\pi |P_d(\pi)-P_0(\pi)|$.
Using the same bound on all $(d+1)!$ terms bounds this sum by
\[
\frac{d(d+1)!(W+1)^{d-1}}{S}
<\frac{d(d+1)!(W+1)^{d-1}}{2d(d+1)!(W+1)^d}
=\frac1{2(W+1)}\le\frac12 .
\]
We used the strict lower bound on $S$, canceled positive factors and used $W+1\ge1$.
The unperturbed determinant is a nonzero integer.
If it was at least one, an error of magnitude below $1/2$ leaves the determinant above $1-1/2=1/2$.
If it was at most $-1$, the same error bound leaves it below $-1+1/2=-1/2$.
Thus its sign persists.

Divide further by $TD>0$ to get
$\widehat z_i=(b_i+e'_i/S)/(TD)$.
By linearity each of the $d$ coordinate columns contributes a factor $1/(TD)$ to the determinant, and the leading column stays fixed.
Multiplying these $d$ factors gives $(1/(TD))^d=1/(TD)^d=(TD)^{-d}>0$ since $TD>0$.
In coordinate $j\in[d]$, substitute $b_i$ and cancel $TD(z_i)_j$ in the common numerator to get
\[
(\widehat z_i)_j-(z_i)_j=\frac{TD(z_i)_j+i^j+(e'_i)_j/S}{TD}-(z_i)_j
=\frac{i^j+(e'_i)_j/S}{TD}.
\]
Taking absolute values gives
\[
\left|(\widehat z_i)_j-(z_i)_j\right|
=\left|\frac{i^j+(e'_i)_j/S}{TD}\right|
\le\frac{m^d+1/S}{TD}
\le\frac{m^d+1}{T}<\delta .
\]
Here the triangle inequality uses $i^j\le m^j\le m^d$ and $|(e'_i)_j|\le1$.
The next bound uses $S,D\ge1$, and the last multiplies $T>(m^d+1)/\delta$ by $\delta/T>0$.
Taking the maximum over the finitely many coordinates gives $\|\widehat z_i-z_i\|_\infty<\delta$.

Translation adds multiples of the ones column and positive scaling multiplies the other columns by positive factors.
Undoing a translation adds the opposite multiples of the ones column.
Undoing a scaling multiplies by the reciprocal of each positive factor, again positive.
Thus the column calculations above preserve determinant signs in both directions.
The bounds hold for every choice of $d+1$ increasing indices and all allowed errors, including zero.
Thus on the output rows, perturbed or unperturbed, every such augmented determinant is nonzero.
For any other order, place each desired row in turn by swapping it into position if needed.
This leaves earlier positions fixed.
Each swap negates the determinant by \Cref{thm:linear-facts} for this real square matrix, so its magnitude stays positive.
Moving the ones column back and applying the augmented matrix criterion at the start of \Cref{subsec:affine-degeneracy} yields affine independence.
Indeed the $d$ column swaps multiply the determinant by $(-1)^d$, whose magnitude is one.
On any subset of rows sharing a common ideal point $z_0$, the leading-one determinants in increasing order all have the same positive sign.

Two coincident points would give identical augmented rows, so subtracting one from the other gives zero with coefficients $1,-1$.
For $d\ge2$, suppose three distinct points $X,Y,Z$ are collinear.
The line through $X$ and $Y$ consists of $X+t(Y-X)$ for real $t$, with nonzero direction $Y-X$ since $X\ne Y$.
Thus for some such $t$, distributing $t$ and collecting the terms in $X$ gives $Z=X+t(Y-X)=X+tY-tX=(1-t)X+tY$.
The same relation holds for the augmented rows since $(1-t)\cdot1+t\cdot1=1$.

Moving the row of $Z$ to the left gives a zero combination with coefficients $1-t,t,-1$, the last of which is nonzero.
The first relation uses two rows, with $2\le d+1$ since $d\ge1$.
The second uses three rows, with $3\le d+1$ since it arises only for $d\ge2$.
If the relation uses $s$ rows, subtracting $s$ from $m\ge d+1$ leaves $m-s\ge d+1-s$ unused indices.
Add $d+1-s$ of these indices to reach $s+(d+1-s)=d+1$ rows and give the new rows coefficient zero.
The new terms contribute zero and an original nonzero coefficient remains, so the enlarged rows are dependent, a contradiction.

Finally, to establish item~3, note that the positive scaling and translation applied above preserve the class of predictions of any depth-$L$ freely biased ReLU chain.
For $x'=cx+z$ with $c>0$, take $w'=w/c$ and $b'=b-w'\cdot z$ in the first neuron.
Distributivity and $c/c=1$ give $(w/c)\cdot(cx+z)=w\cdot x+(w/c)\cdot z$.
The last term cancels the bias correction, giving
\[
w'\cdot x'+b'=(w/c)\cdot(cx+z)+b-(w/c)\cdot z=w\cdot x+b.
\]
The reverse formulas are $w=cw'$ and $b=b'+w'\cdot z$ since the positive scales cancel and the two bias adjustments cancel.
Indeed $c(w/c)=w$ since $c>0$, and $(b-w'\cdot z)+w'\cdot z=b$ by addition of opposites.

The equal scores give equal first ReLU values.
Keep all later parameters unchanged.
If the preceding values $u,u'$ agree, then the next weight $v$ and bias $b_0$ give $vu+b_0=vu'+b_0$ by substitution.
Applying the same ReLU preserves equality, so induction gives equal predictions.
For a perturbed row $x=X_i+e'_i$, divide by $S$, subtract $(W+2)\mathbf1$ and divide by $TD$.
Distributing the last division gives
\[
\widehat z_i=\frac{x/S-(W+2)\mathbf1}{TD}
=\frac{x}{STD}-\frac{(W+2)\mathbf1}{TD}.
\]
Thus $c=1/(STD)>0$ and $z=-(W+2)\mathbf1/(TD)$.
Thus every prediction is preserved identically in both coordinate systems.
\end{proof}

Next, we record the two-ReLU representation of a clipped ReLU chain and the resulting block-mean lower bound on periodic binary labels.

\begin{lemma}[Clipping a ReLU chain and periodic-block loss bound]
\leavevmode\phantomsection\label{lem:clipped-chain}%
Let $d\ge1$, $L\ge2$, $J\ge0$, and let $f_\beta\colon\R^d\to\R$ be computed by a chain of $L$ freely biased ReLUs.
Set $F(x)=\min\{1,\max\{0,f_\beta(x)-J\}\}$.
Then:
\begin{enumerate}
\item At every row $(x_i,J+y_i)$ with $y_i\in\{0,1\}$, we have $(F(x_i)-y_i)^2\le(f_\beta(x_i)-(J+y_i))^2$.
\item Either $F$ is constant on $\R^d$, or there exist $w\in\R^d$, $b\in\R$, and $0\le l<u\le1$ such that
\[
F(x)=l+\relu{w\cdot x+b}-\relu{w\cdot x+b-(u-l)}\qquad\text{for all }x\in\R^d.
\]
\item On any ordered block of $K\ge d+1$ rows $\widehat z_1,\dots,\widehat z_K\in\R^d$ whose $(d+1)\times(d+1)$ leading-one augmented determinants in increasing index order are all strictly positive, with binary labels $y_1,\dots,y_K\in\{0,1\}$ repeating a fixed period-$16$ pattern of mean $p\in(0,1)$ (with $16p\in\Z$ and $16\mid K$), writing $F_i=F(\widehat z_i)$ we have
\[
\sum_{i=1}^K(F_i-y_i)^2\ge\sum_{i=1}^K(F_i-p)^2+Kp(1-p)-32(d+1).
\]
\end{enumerate}
\end{lemma}

\begin{proof}
We establish the three items in sequence: first the unit-interval clipping inequality, next a backward induction giving the constant-or-ramp representation on $\R^d$, and finally the Schoenberg--Whitney and Gantmakher--Krein crossing bound combined with period-$16$ summation.

Center the prediction and clip it to the unit interval by setting
\[
t=f_\beta(x)-J,\qquad F(x)=\min\{1,\max\{0,t\}\}.
\]
At a row with centered label $y\in\{0,1\}$ we have
\[
\begin{array}{ll}
t<0 & |F(x)-y|=y<y-t=|t-y|,\\
0\le t\le1 & |F(x)-y|=|t-y|,\\
t>1 & |F(x)-y|=1-y<t-y=|t-y|.
\end{array}
\]
Here the three values of $F(x)$ are $0,t,1$ respectively, and $0\le y\le1$.
For $t<0$, adding $-t>0$ to $y$ gives $y-t>y$.
For $t>1$, subtracting $y$ from both sides gives $t-y>1-y$.
Squaring preserves these comparisons between nonnegative quantities.
Since $t-y=f_\beta(x)-(J+y)$, this proves item~1.

We claim that $F$ is constant or has the form
\[
F(x)=l+\relu{w\cdot x+b}-\relu{w\cdot x+b-(u-l)},\qquad 0\le l<u\le1 ,
\]
for some $w\in\R^d$, $b\in\R$ and plateau values $l,u$.

For $0\le l\le u\le1$ write $C_{l,u}(t)=\min\{u,\max\{l,t\}\}$.
This function returns $l$ for $t\le l$, $t$ for $l\le t\le u$ and $u$ for $t\ge u$.
These rules agree at the endpoints, even when $l=u$.
It is nondecreasing since increasing $t$ cannot decrease either the maximum with $l$ or the subsequent minimum with $u$.

Work backwards through the chain.
As a function of the last neuron's output $y$, the remaining computation is $C_{0,1}(y-J)$ by definition of $F$.
This gives the starting values $l=0$, $u=1$, $A=1$ and $B=-J$ since $y-J=1\cdot y+(-J)$.
Suppose that from some neuron's output $y$ onwards it is $C_{l,u}(Ay+B)$ for real $A,B$.
Write $y=\relu{z}$ for that neuron's score $z$ and put $v_*=C_{l,u}(B)$.
In particular $l\le v_*\le u$.
We have
\[
C_{l,u}(A\relu{z}+B)=
\begin{cases}
C_{v_*,u}(Az+B)& A\ge0,\\
C_{l,v_*}(Az+B)& A<0 .
\end{cases}
\]

For any real $x$, raising the lower endpoint to $v_*$ gives $C_{v_*,u}(x)=\max\{v_*,C_{l,u}(x)\}$.
If $x<v_*$, both $l$ and $x$ are at most $v_*$, so $\max\{l,x\}\le v_*$.
Taking a minimum cannot increase this value, hence $C_{l,u}(x)\le\max\{l,x\}\le v_*$.
The new value is $C_{v_*,u}(x)=\min\{u,v_*\}=v_*$ since $\max\{v_*,x\}=v_*\le u$.
If $x\ge v_*$, then $l\le v_*\le x$ gives $\max\{l,x\}=\max\{v_*,x\}=x$.
Thus $C_{l,u}(x)=C_{v_*,u}(x)=\min\{u,x\}$.

Lowering the upper endpoint to $v_*$ gives $C_{l,v_*}(x)=\min\{v_*,C_{l,u}(x)\}$.
For $x>v_*$ we have $\max\{l,x\}\ge x>v_*$.
Since $u\ge v_*$ as well, the old value $C_{l,u}(x)=\min\{u,\max\{l,x\}\}$ is at least $v_*$.
The new value is $C_{l,v_*}(x)=\min\{v_*,\max\{l,x\}\}=v_*$ because the second argument exceeds the first.
For $x\le v_*$, both $l$ and $x$ are at most $v_*$, so $\max\{l,x\}\le v_*\le u$.
Taking the minimum with either upper endpoint therefore leaves $\max\{l,x\}$ unchanged.

For $z\le0$ we have $\relu{z}=0$, so the left side is $C_{l,u}(A\cdot0+B)=v_*$.
Multiplying $z\le0$ by $A$ gives $Az\le0$ for $A\ge0$ and $Az\ge0$ for $A<0$ because a negative multiplier reverses order.
If $A\ge0$, then $Az+B\le B$, so $C_{l,u}(Az+B)\le v_*$ by monotonicity.
Taking the maximum with $v_*$ gives $v_*$.
If $A<0$, then $Az+B\ge B$, so $C_{l,u}(Az+B)\ge v_*$ and taking the minimum with $v_*$ again gives $v_*$.

For $z\ge0$ we have $\relu{z}=z$, so the left side is $C_{l,u}(Az+B)$.
Multiplying $z\ge0$ by $A$ gives $Az\ge0$ for $A\ge0$ and $Az\le0$ for $A<0$ by the same sign rule.
If $A\ge0$, then $Az+B\ge B$, so this value is at least $v_*$ and taking the maximum with $v_*$ leaves it unchanged.
If $A<0$, then $Az+B\le B$, so the value is at most $v_*$ and taking the minimum with $v_*$ leaves it unchanged.
This proves the two clipping identities, including $A=0$ and $z=0$.

After the first neuron each score has the form $z=\lambda y'+\mu$ for the preceding output $y'$.
Substitution gives $Az+B=A(\lambda y'+\mu)+B=(A\lambda)y'+(A\mu+B)$.
Since $0\le l\le v_*\le u\le1$, the pair $(v_*,u)$ for $A\ge0$ and the pair $(l,v_*)$ for $A<0$ both satisfy the endpoint conditions, even at equality.
Thus we recover the induction form with real coefficients and endpoints still ordered in $[0,1]$.

At the first neuron substitute $z=w_0\cdot x+b_0$ instead.
Write $w_{0,j}$ for coordinate $j$ of $w_0$.
Distributivity and associativity give
\[
A(w_0\cdot x)=A\sum_{j=1}^d w_{0,j}x_j
=\sum_{j=1}^d(Aw_{0,j})x_j=(Aw_0)\cdot x ,
\]
where the first and last expressions use the dot product formula and $(Aw_0)_j=Aw_{0,j}$.
Thus $Az+B=A(w_0\cdot x+b_0)+B=A(w_0\cdot x)+(Ab_0+B)$ by substitution and distributivity.
Then $Az+B=(Aw_0)\cdot x+(Ab_0+B)$, so with $w=Aw_0$, $b'=Ab_0+B$ and the final endpoints we have $F(x)=C_{l,u}(w\cdot x+b')$.
If $l=u$ this is constant, and if $w=0$ its argument is $0\cdot x+b'=b'$ since all products vanish.
Otherwise $l<u$ and $w\ne0$.
Both endpoints occur since we can realize any argument $t\in\R$.
Choose $j$ with $w_j\ne0$, set $x_j=(t-b')/w_j$ and set the other coordinates to zero.
Only coordinate $j$ can contribute, so canceling $w_j$ gives $w\cdot x+b'=w_j((t-b')/w_j)+b'=t-b'+b'=t$.
Taking $t=l$ and $t=u$ gives $C_{l,u}(l)=l$ and $C_{l,u}(u)=u$ by the clipping formula.

Set $b=b'-l$ and now write $z=w\cdot x+b$, so $w\cdot x+b'=l+z$.
Subtracting $l$ from the two clipping thresholds gives $0$ and $u-l$.
Since $u-l>0$, for $z\le u-l$ the second argument $z-(u-l)$ is nonpositive, and for $z\ge u-l$ both arguments are nonnegative.
Splitting the first range at zero gives
\[
\relu{z}-\relu{z-(u-l)}
=\begin{cases}
0-0=0 & z\le0,\\
z-0=z & 0\le z\le u-l,\\
z-(z-(u-l))=u-l & z\ge u-l .
\end{cases}
\]
Both neighboring formulas agree at zero and at $u-l$.
Adding $l$ gives $l+0=l$ and $l+(u-l)=u$ on the two plateaus.
In the middle range it gives $l+z=w\cdot x+b'$, the unchanged argument of the clip.
This proves the stated representation.

\emph{Counting crossings.}
For item~3, write $F_i=F(\widehat z_i)$ and $y_i\in\{0,1\}$ for $i\in[K]$.
An index interval consists of consecutive indices.
We show that for each real $t$, the set $\{i\in[K]:F_i>t\}$ is a union of at most $d+1$ disjoint index intervals.

For constant $F$ the set is the whole block if the constant exceeds $t$ and is empty otherwise.
For nonconstant $F$ its range lies in $[l,u]$ by the formula just proved.
Thus $t<l$ gives the whole block and $t\ge u$ gives the empty set.
For $l\le t<u$ we have $0\le t-l<u-l$.
Clipping $w\cdot x+b$ below at zero and above at $u-l$ preserves the strict comparison with $t-l$.
Indeed a value at most zero still fails the test, one at least $u-l$ still passes, and intermediate values are unchanged.
In particular equality fails even for $t=l$.
Subtract $l$ from both sides of $F(x)>t$ to compare the clipped value with $t-l$.
By the cases above this is equivalent to $w\cdot x+b>t-l$, so subtracting $t-l$ gives
\[
F(x)>t\quad\Leftrightarrow\quad w\cdot x+b-(t-l)>0 .
\]

The polygonal crossing bound of Schoenberg and Whitney~\cite[corollary to Theorem~1]{SchoenbergW51} concerns this ordered configuration.
Here $K\ge d+1$, and each determinant of $d+1$ augmented rows in increasing order is positive in the leading-one convention.
Restrict any linear relation among the $d+1$ columns of the augmented matrix to the first $d+1$ rows.
The resulting square matrix has positive determinant, so its columns are independent by \Cref{thm:linear-facts}.
The coefficients of the relation must therefore all vanish.
Thus the original columns form a basis of their span, giving rank $d+1$.

The positive determinant on the first $d+1$ rows exhibits a nonzero minor of order $d+1$.
A larger square minor would require more than the available $d+1$ columns.
A maximal minor therefore uses all $d+1$ columns and $d+1$ rows.
Taking the rows in increasing order gives precisely the positive determinants above, so this is the full-dimensional case of their corollary.
To include points on the cutting hyperplane as nonmembers, we give the alternating minors argument of Gantmakher and Krein~\cite[proof of Lemma~1, pp.~465--466]{GantmakherK37} for this strict test.

Suppose membership changes more than $d$ times.
Take the first row and the row immediately after each of the first $d+1$ changes.
From each selected row up to the row just before the next selected row there is no change, by the choice of consecutive changes.
The step to the next selected row is therefore the only flip between them.
This gives $1+(d+1)=d+2$ rows with alternating membership since each change flips the answer.

In their original order write their augmented rows as $A_i=(1,X_i^\top)$ for $1\le i\le d+2$, using $X_i$ here for the selected normalized inputs.
Let $A$ be the $(d+2)\times(d+1)$ matrix of these rows.
Applying \Cref{lem:minor-kernel} with $r=d+1\ge 2$ gives $\lambda_i=(-1)^{i+1}\det A_{-i}$ satisfying $\sum_{i=1}^{d+2}\lambda_i A_i=0$.
Each deletion leaves $d+1$ rows in increasing order, so all the determinants $\det A_{-i}$ are positive.
Increasing $i$ by one multiplies the sign by $-1$ since $(-1)^{i+2}=(-1)^{i+1}(-1)$ by the exponent sum rule.
Since each determinant is positive, the coefficients $\lambda_i$ are nonzero and alternate in sign.

The first two selected rows have different membership, so exactly one belongs to the set.
If its coefficient is negative, reverse all signs.
The weighted sum stays zero since this multiplies it by $-1$.
From here on $\lambda_i$ denotes the coefficient after this choice of signs.
The member of this pair now has a positive coefficient and the nonmember has a negative one since the signs alternate.
Both membership and coefficient sign switch at each subsequent step, so every member has a positive coefficient and every nonmember a negative one.

The cutting function has coefficient column $v_*=(b-(t-l),w)$ in the leading-one convention.
Row multiplication gives $A_i v_*=1\cdot(b-(t-l))+X_i^\top w=w\cdot X_i+b-(t-l)$ by the dot product formula.
Thus
\[
\sum_i\lambda_i\left(w\cdot X_i+b-(t-l)\right)
=\sum_i\lambda_i A_i v_*=\left(\sum_i\lambda_i A_i\right)v_*=0
\]
by distributivity.
Yet each member contributes a product of two strictly positive numbers.
For a nonmember the coefficient is negative and the function value is nonpositive, so the product is nonnegative, including zero at a tie.
Exactly one of the first two rows is a member, so at least one term is strictly positive.
The sum must therefore be strictly positive, a contradiction.

Hence there are at most $d$ changes.
Starting with one run and beginning one more at each change gives at most $d+1$ runs.
Discarding the nonmember runs cannot increase this count.
Each remaining run consists of consecutive indices, giving the required disjoint intervals, with none for the empty set.

\emph{Summing over periods and levels.}
For each index interval $I$, write its length as $16q_0+r_0$ with $0\le r_0<16$ by integer division.
Starting at its first position, take $q_0$ consecutive groups of sixteen, leaving $r_0$ positions.
Two distinct positions in a full group have absolute difference at least one and at most fifteen, so their difference cannot be a multiple of sixteen.
Two positions $16i+r$ and $16j+r$ with the same remainder $r$ would differ by $16i+r-(16j+r)=16(i-j)$ by cancellation.
The sixteen positions therefore give sixteen distinct residues, exhausting all residues modulo sixteen.
The label depends only on this residue within the block, since the same sixteen labels repeat in order.
Thus even a group starting inside a period contains exactly $16p$ ones.
Counting the ones and zeros gives centered sum
\[
16p(1-p)+(16-16p)(-p)=16p-16p^2-16p+16p^2=16p-16p=0
\]
by distribution and cancellation of the quadratic terms.

Since $y_i,p\in[0,1]$, we have $-1=0-1\le y_i-p\le1-0=1$ and hence $|y_i-p|\le1$.
Let $I_0$ contain just the $r_0$ remaining positions.
The complete groups contribute zero, so the triangle inequality gives
\[
\left|\sum_{i\in I}(y_i-p)\right|=\left|\sum_{i\in I_0}(y_i-p)\right|
\le\sum_{i\in I_0}|y_i-p|\le r_0\cdot1=r_0\le16 ,
\]
including zero when there is no remainder.

List the distinct positive values of $F_i$ in order $t_1<\cdots<t_s$ and put $t_0=0$.
For $j\in[s]$ the condition $F_i\ge t_j$ implies $F_i>t_{j-1}$.
Conversely, no value lies strictly between successive levels.
This also holds for $j=1$ since $t_1$ is the least positive value, whether or not zero occurs.
Thus $\{i:F_i\ge t_j\}=\{i:F_i>t_{j-1}\}$.
Apply the strict crossing bound above at $t=t_{j-1}$ to the set on the right.
Write $\mathcal I_j$ for the family of at most $d+1$ disjoint index intervals forming this set.
Splitting the sum over these intervals and applying the triangle inequality gives
\[
\left|\sum_{i:F_i\ge t_j}(y_i-p)\right|\le\sum_{I\in\mathcal I_j}\left|\sum_{i\in I}(y_i-p)\right|
\le16|\mathcal I_j|\le16(d+1)
\]
since each interval contributes at most $16$ in absolute value.

For $F_i=t_h>0$, summing the level increments through $h$ gives
$\sum_{j=1}^h(t_j-t_{j-1})=t_h-t_0=F_i$ by cancellation.
The levels are strictly increasing, so $j\le h$ exactly when $t_j\le t_h=F_i$.
Equivalently we sum over $j$ with $F_i\ge t_j$, giving an empty sum for $F_i=0$.
If $s>0$, substituting this representation and interchanging the finite sums yields
\[
\begin{aligned}
\left|\sum_i(y_i-p)F_i\right|
&=\left|\sum_i(y_i-p)\sum_{j\in[s]:F_i\ge t_j}(t_j-t_{j-1})\right|\\
&=\left|\sum_{j=1}^s(t_j-t_{j-1})\sum_{i:F_i\ge t_j}(y_i-p)\right|\\
&\le\sum_{j=1}^s(t_j-t_{j-1})
\left|\sum_{i:F_i\ge t_j}(y_i-p)\right|\\
&\le16(d+1)\sum_{j=1}^s(t_j-t_{j-1})
=16(d+1)(t_s-t_0)\le16(d+1).
\end{aligned}
\]
The triangle inequality uses $t_j-t_{j-1}>0$ by the ordering.
We then used the interval estimate and canceled intermediate levels, with $t_0=0$ and $t_s\le1$ by clipping.
For $s=0$ all $F_i$ are zero since they are nonnegative, so the bound holds as well.

The exact label count gives $\sum_i(y_i-p)=Kp-Kp=0$.
Since $16\mid K$ and each period of $16$ contains $16p$ ones and $16(1-p)$ zeros, there are $Kp$ ones and $K(1-p)$ zeros in the block, so
\[
\sum_i(y_i-p)^2=Kp(1-p)^2+K(1-p)p^2=Kp(1-p)\left((1-p)+p\right)=Kp(1-p).
\]
For the actual clipped values,
\[
\sum_i(F_i-p)(y_i-p)
=\sum_i F_i(y_i-p)-p\sum_i(y_i-p)=\sum_i F_i(y_i-p).
\]
Here we distributed the product and used $p\sum_i(y_i-p)=p\cdot0=0$ since the mean is $p$.
Also $(F_i-p)-(y_i-p)=F_i-p-y_i+p=F_i-y_i$ by cancellation.
Apply $(x-y)^2=x^2+y^2-2xy$ with $x=F_i-p$ and $y=y_i-p$ to get
\[
\begin{aligned}
\sum_i(F_i-y_i)^2
&=\sum_i\left((F_i-p)-(y_i-p)\right)^2\\
&=\sum_i(F_i-p)^2+\sum_i(y_i-p)^2-2\sum_i(F_i-p)(y_i-p)\\
&=\sum_i(F_i-p)^2+Kp(1-p)-2\sum_i F_i(y_i-p)\\
&\ge\sum_i(F_i-p)^2+Kp(1-p)-32(d+1).
\end{aligned}
\]
Indeed the mixed sum is at most its absolute value, so the estimate above gives
\[
\sum_i F_i(y_i-p)\le\left|\sum_i F_i(y_i-p)\right|\le16(d+1).
\]
Multiplying by $-2$ reverses the comparison and gives the last term $-2\cdot16(d+1)=-32(d+1)$.
\end{proof}

We now assemble the stable general-position chain reduction from \Cref{lem:shift-direction,lem:near-vanishing,lem:chain-perturbation,lem:clipped-chain}.

\begin{theorem}[Stable binary and shifted-label chains, formal statement of part of \Cref{ithm:jump,ithm:positive-sum}]
\leavevmode\phantomsection\label{thm:stable-chain}%
Fix an integer $L\ge2$.
For each positive integer $d$, consider a chain of $L$ freely biased ReLUs, the first reading the $d$ raw coordinates and each subsequent one reading just its predecessor.
For this family the leading coefficient of \Cref{def:coefficient} is one under \Cref{hyp:affine-degeneracy} and at least one half under \Cref{hyp:partitioned-ksum}, even with binary labels, strictly positive integer inputs in affine general position, and a positive rational threshold below $m^2$ (so $B=\gamma>0$ and $k$ is unrestricted; and likewise on all binary-label instances after upfront $B<0$ rejection).

The reduction from affine degeneracy of $N$ integer points in fixed dimension $d$ uses $m=O_d(N)$ examples.
Every $d+1$ input rows remain affinely independent and the existence of feasible parameters remains unchanged under arbitrary real perturbations of magnitude at most one in each input coordinate.
This stability assertion concerns mathematical feasibility.
The time bounds concern the rational training instances constructed before perturbation.
The same conclusions hold with labels in $\{m,m+1\}$ and a positive threshold below $m^2$, so $k=0$ and no feasible output on the sample rows can be zero.
\end{theorem}

\begin{proof}
The reduction uses blocks of rows to control the slope of a chain.
Two orders matter in the proof.
Within each block, \Cref{lem:chain-perturbation} orders the rows with positive leading-one determinants, and \Cref{lem:clipped-chain} bounds how much a clipped chain can gain by varying on a periodic binary label pattern.

Across blocks, we use four increasing means.
A good fit must have a prediction near each mean.
The two middle predictions lie strictly between the outer ones, so they fall on the affine part of the clipped chain.
The difference of their values constrains the slope along one direction, and additional blocks bound its individual coordinates.

Start with $N\ge d+1$ integer points $x_i$ in fixed dimension $d\ge1$, and let $U\ge1$ be the maximum of $1$ and the absolute input coordinates.
Let $H=d!U^d$, $R=dUH$, and $v\in\Z^d$ be the universal shift direction of \Cref{lem:shift-direction}, and set $1/\rho=2\|v\|_1(d+1)d!U^d\in\Z_{>0}$ (so $0<\rho\le1$).
In a yes-instance, \Cref{lem:shift-direction} provides a witness $(w^*,b^*)$ with $w^*\cdot v=1$, $\|w^*\|_\infty\le H$, $|b^*|\le R$, and $w^*\cdot x_i+b^*=0$ on the $d+1$ dependent indices.
In a no-instance, for any $(w,b)$ with $\eta=w\cdot v>0$, \Cref{lem:near-vanishing} gives $|\{i\in[N]:|w\cdot x_i+b|<\rho\eta\}|\le d$.
We first specify ideal rows, then separate them while keeping two properties needed in the loss calculation.

\emph{Rows and calibration.}
Write $D=1/\rho\in\Z_{>0}$, $g=d+4$ and put
\[\begin{gathered}
q=\frac1{1024d},\qquad K=q^{-2}(N+32(d+1)g+1),\qquad m=4N+gK,\\
M=m(2R+1)^2 D,\qquad a=\frac1{16M},\qquad
\delta=\frac{a\rho}{128dm}.
\end{gathered}\]
Here $g=d+4\ge5$.
Since $d\ge1$, $q>0$ and $q^{-2}=(1024d)^2=16(256d)^2$ by $1024=4\cdot256$ and $4^2=16$.
Substitution gives $K=16(256d)^2(N+32(d+1)g+1)$ with all factors integral.
Thus $K$ is a positive integer divisible by sixteen, with $K\ge N\ge d+1$ since $q^{-2}\ge1$ and the other factor is at least $N$.
Also $m=4N+gK\ge4N\ge N\ge d+1$ since $gK>0$ and $N\ge d+1$.
The factors $m,(2R+1)^2,D$ are positive integers, so $M\ge1$ is integral.
Thus $0<a=1/(16M)\le1/16$, and $\delta>0$ since $a\rho$ and $128dm$ are positive.

At each $x_i$ place two rows labeled zero and at $x_i\pm\rho v$ one row each labeled one.
These contribute $2+1+1=4$ rows per index.
Counting the two rows at each center separately, the $N$ indices therefore contribute $\sum_{i=1}^N 4=4N$ rows.
Add four calibration blocks with centers $jMv$ for $j=1,2,3,4$ and respective label means $p_j=1/2+j/16$.
Also add $d$ blocks centered at $2Mv+e_t$ for the coordinate unit vectors $e_t$, $t\in[d]$, all with mean $p_2$.
There are $4+d=g$ blocks.
In each block put $K$ consecutive rows with ideal input equal to the center.
This adds $gK$ rows, giving $4N+gK=m$ in total.

For a block of mean $p=p_j$, distributing gives $16p=16(1/2+j/16)=8+j$ since $16/2=8$ and $16/16=1$.
This lies between nine and twelve, so $0<p<1$.
For $j=1,2,3,4$ the counts $8+j$ are $9,10,11,12$, respectively.
Repeat a fixed string of $16p$ ones followed by $16-16p=8-j\ge4$ zeros.
Substituting $16p=8+j$ and distributing the minus gives $16-(8+j)=(16-8)-j=8-j$.
Since $j\le4$, negating and adding eight yields $8-j\ge8-4=4$.
Adding the two counts gives $16p+(16-16p)=16$ by cancellation.
Since $K$ is divisible by sixteen, $K/16$ repetitions give $(K/16)16=K$ labels with $(K/16)16p=Kp$ ones.
Counting the other $K-Kp$ labels as zeros and dividing by $K>0$ gives the mean
\[
\frac{Kp\cdot1+(K-Kp)\cdot0}{K}=\frac{Kp}{K}=p
\]
by cancellation of $K$.

For fixed $d$ the numbers $q$ and $g$ are fixed.
Since $N\ge1$, we have $32(d+1)g\le32(d+1)gN$ and $1\le N$.
Thus $K\le q^{-2}(N+32(d+1)gN+N)$ since $q^{-2}>0$.
Factoring out $N$ and using $m=4N+gK$ with $g>0$ gives
\[
K\le q^{-2}(2+32(d+1)g)N,\qquad
m\le\left(4+gq^{-2}(2+32(d+1)g)\right)N .
\]
Thus $K,m=O_d(N)$.
Put
\[
V=\sum_{\text{blocks}} Kp(1-p),\qquad
\gamma=N+V-(d+1/2)a\rho.
\]
Use either these binary labels or all labels raised by $m$.
Write $J=0$ in the first case and $J=m$ in the second.
For a prediction $f$ and label $J+y$ with $y\in\{0,1\}$, the residual is $f-(J+y)=(f-J)-y$.
Thus we can compare the centered prediction $f-J$ with $y$ when computing loss, without changing any parameters.

Since $0<p<1$, both $p$ and $1-p$ are positive.
Also
\[
p(1-p)=p-p^2=1/4-(p^2-p+1/4)=1/4-(p-1/2)^2\le1/4
\]
by distributing, adding and subtracting $1/4$, using $(p-1/2)^2=p^2-p+1/4$ and dropping the nonpositive term.
Multiplying by $K>0$ and adding over $g$ blocks gives $0\le V\le gK/4$.
Since $0<a\le1/16$ and $0<\rho\le1$, we have $0<a\rho\le1/16<1$.
Using $N\ge d+1$, we get
\[
\gamma\ge N-(d+1/2)a\rho>N-(d+1/2)\ge1/2
\]
by dropping $V\ge0$ and increasing the subtracted term.
For the last comparison subtract $d+1/2$ from $N\ge d+1$ to get
$N-(d+1/2)\ge(d+1)-(d+1/2)=1-1/2=1/2$.
Dropping the strictly positive deduction instead gives
\[
\gamma<N+V\le N+gK/4=(4N+gK)/4=m/4<m^2,
\]
where $(m/4)/m^2=1/(4m)\le1/4<1$ since $m\ge1$.

For $J=m$ each label is $J+y=m+y\ge m>0$ since $y\in\{0,1\}$.
Squaring preserves this order, so $(J+y)^2\ge m^2>\gamma$.
The nonpositive baseline in \Cref{sec:preliminaries} is zero, giving $B=\gamma>0$.
No nonempty subset is affordable since even one label square exceeds $B$.
Thus the affordable count is zero.
A zero prediction would cost at least $m^2$ on its row, which rules it out at the cutoff.
Since a ReLU output is nonnegative, every feasible prediction on a sample row must be positive.

\emph{Separating the rows.}
Let $z_1,\dots,z_m\in\mathbb{Q}^d$ be the ideal rows constructed above, indexing all occurrences separately from $1$ to $m$.
Then $Dz_i\in\Z^d$ for every $i\in[m]$: for each source index $s$ we have $Dx_s\in\Z^d$ and $D(x_s\pm\rho v)=Dx_s\pm v$ since $D\rho=1$, and every scaled calibration center is $DjMv$ or $2DMv+De_t\in\Z^d$.
Apply \Cref{lem:chain-perturbation} to $z_1,\dots,z_m$ with common denominator $D\ge1$ and tolerance $\delta\in(0,1)$ to obtain $T=1+m^{d(d+1)}+\lceil(m^d+1)/\delta\rceil$, $b_i=TDz_i+(i,i^2,\dots,i^d)$, $W=\max_i\|b_i\|_\infty$, $S=1+2d(d+1)!(W+1)^d$, and the output integer rows $X_i=S(b_i+(W+2)\mathbf1)$.
By \Cref{lem:chain-perturbation}, every perturbed row $X_i+e^\prime_i$ ($\|e^\prime_i\|_\infty\le1$) has strictly positive coordinates, every $d+1$ rows are affinely independent (hence distinct, and for $d\ge2$ no three are collinear), the rescaled rows $\widehat z_i=(X_i+e^\prime_i)/(STD)-(W+2)\mathbf1/(TD)$ satisfy $\|\widehat z_i-z_i\|_\infty<\delta$, within each calibration block every leading-one augmented determinant in increasing index order is strictly positive, and feasibility of an $L$-layer ReLU chain is preserved identically between $(X_i+e^\prime_i)$ and $(\widehat z_i)$.
We work with $\widehat z_i$ below.

\emph{Completeness.}
For a yes-instance use $w^*,b^*$ in the first neuron.
Use weight $a$ and bias $J+1/2$ in the second.
Its preactivation
\[
J+1/2+a\relu{w^*\cdot x+b^*}
\]
is at least $1/2$ since $J\ge0$, $a>0$ and the first output is nonnegative.
Thus the second ReLU returns this expression.
For $L=2$ this is the prediction.
For $L>2$ use weight one and bias zero thereafter.
Each subsequent ReLU copies its nonnegative input $u$ since $\relu{1\cdot u+0}=u$, so the prediction stays the same.

For an ideal center $jMv+\Delta$ of type $j$, linearity gives $w^*\cdot(jMv+\Delta)=jM(w^*\cdot v)+w^*\cdot\Delta$.
Writing $\zeta=w^*\cdot\Delta$ and using $w^*\cdot v=1$, the first score is
\[
jM(w^*\cdot v)+b^*+\zeta=jM+b^*+\zeta ,
\]
where $\zeta=0$ for center $jMv$ and $\zeta=w^*\cdot e_t=w_t^*$ for center $2Mv+e_t$ with $j=2$.
Indeed, in $\sum_{s=1}^d w_s^*(e_t)_s$ the term at $s=t$ is $w_t^*\cdot1=w_t^*$ and every other term is $w_s^*\cdot0=0$.
We have $H\le R=dUH$ since $dU\ge1$.
Since $m,D,2R+1\ge1$, their product $mD(2R+1)$ is at least one.
Thus $M=m(2R+1)^2D=(2R+1)\cdot mD(2R+1)\ge 2R+1$.
From $j\ge1$, $|b^*|\le R$ and $|\zeta|\le H$ we get $jM\ge M$, $b^*\ge-R$ and $\zeta\ge-H$.
Adding gives $jM+b^*+\zeta\ge M-R-H\ge M-2R>0$ since $H\le R$ and $M\ge2R+1$.
The first ReLU therefore returns this score and the second is active as shown above.
Subtracting $J$ from the prediction gives $(J+1/2+a(jM+b^*+\zeta))-J=1/2+a(jM+b^*+\zeta)$ by cancellation.
Substituting $a=1/(16M)$ and canceling $M>0$ gives $ajM=jM/(16M)=j/16$.
Thus the centered prediction minus the prescribed mean is
\[
1/2+a(jM+b^*+\zeta)-(1/2+j/16)=a(b^*+\zeta).
\]

Since $a>0$, multiplicativity of absolute value and the triangle inequality give
\[
|a(b^*+\zeta)|=a|b^*+\zeta|\le a(|b^*|+|\zeta|)\le a(R+H)\le a(2R+1).
\]
For the last two bounds use $|b^*|\le R$, $|\zeta|\le H$ and $R+H\le R+R=2R\le2R+1$ since $H\le R$.

At ideal source center $x_i$ write $s_i=w^*\cdot x_i+b^*$.
The triangle inequality gives
\[
|s_i|\le\sum_{t=1}^d |w_t^*||x_{i,t}|+|b^*|\le dHU+R=2R .
\]
At the two shifts, linearity of the dot product gives
\[
w^*\cdot(x_i\pm\rho v)+b^*=(w^*\cdot x_i+b^*)\pm\rho(w^*\cdot v)=s_i\pm\rho
\]
by the definition of $s_i$ and $w^*\cdot v=1$.
Their magnitudes are at most $|s_i|+\rho\le2R+1$ since $\rho\le1$.
For any of these scores $s$ the centered prediction differs from $1/2$ by $a\relu{s}$.
Both $0$ and $s$ are at most $|s|$, so their maximum is too.
Multiplying by $a>0$ gives $0\le a\relu{s}\le a|s|\le a(2R+1)$.

At source index $i$ write
\[
r_+=a\relu{s_i+\rho},\qquad r_0=a\relu{s_i},\qquad r_-=a\relu{s_i-\rho}.
\]
The two shifted rows have centered label one, giving residuals $1/2+r_\pm-1=r_\pm-1/2$.
Both center copies have centered label zero, giving residual $1/2+r_0$.
Their four squared losses therefore sum to
\[
\begin{aligned}
&(r_+-1/2)^2+2(r_0+1/2)^2+(r_--1/2)^2\\
&=r_+^2-r_++1/4+2(r_0^2+r_0+1/4)+r_-^2-r_-+1/4\\
&=1+r_+^2+2r_0^2+r_-^2-(r_+-2r_0+r_-).
\end{aligned}
\]
The first equality expands each square by $(r\pm1/2)^2=r^2\pm r+1/4$.
The constants sum to $(1+2+1)/4=1$, and factoring out $-1$ gives $-r_++2r_0-r_-=-(r_+-2r_0+r_-)$.
Factor out $a$ and use \Cref{lem:triple-relu} at center score $s_i$, displacement $\rho>0$ and $w^*\cdot v=1$.
This gives
\[
r_+-2r_0+r_-
=a\left(\relu{s_i+\rho}-2\relu{s_i}+\relu{s_i-\rho}\right)
=a\relu{\rho-|s_i|}.
\]
The subtracted amount is nonnegative since $a>0$.
At each of the $d+1$ selected centers, $s_i=0$ gives $a\relu{\rho}=a\rho$.
Thus the total gain over all centers is at least $(d+1)a\rho$.

In an ideal block of mean $p$, write $p+r$ for the common centered prediction.
There are $Kp$ centered labels one and $K-Kp=K(1-p)$ centered labels zero.
Their total loss is
\[
\begin{aligned}
&Kp(p+r-1)^2+K(1-p)(p+r)^2\\
&=Kp\left((1-p)^2-2(1-p)r+r^2\right)
+K(1-p)(p^2+2pr+r^2)\\
&=Kp(1-p)\left((1-p)+p\right)+K\left(p+(1-p)\right)r^2\\
&=Kp(1-p)+Kr^2 .
\end{aligned}
\]
In the first square $p+r-1=r-(1-p)$, so the mixed term is $-2(1-p)r$ before multiplication by $Kp$.
The two linear terms cancel since they are $-2Kp(1-p)r$ and $2Kp(1-p)r$.
The constant terms are $Kp(1-p)^2+K(1-p)p^2$ and the quadratic terms are $Kpr^2+K(1-p)r^2$.
Factoring out $Kp(1-p)$ and $Kr^2$, respectively, leaves $(1-p)+p=p+(1-p)=1$.

Index the three deviations at source $i$ by $r_{i,+},r_{i,0},r_{i,-}$ and write $r_{\ell}$ for the deviation in block $\ell\in[g]$.
Each source contributes the constant one, and the block constants sum to $V$ by definition.
Adding the two loss formulas therefore gives ideal loss
\[
N+V
+\sum_{i=1}^N(r_{i,+}^2+2r_{i,0}^2+r_{i,-}^2)
+\sum_{\ell=1}^gKr_{\ell}^2
-\sum_{i=1}^N a\relu{\rho-|s_i|}.
\]
The total gain is at least $(d+1)a\rho$.
The remaining squared deviations count one per row, including both copies at a center and all $K$ copies in each block.
Each magnitude relative to $1/2$ or its block mean is at most $a(2R+1)$.
Squaring and summing over $4N+gK=m$ rows gives a charge at most
\[
ma^2(2R+1)^2=a \frac{m(2R+1)^2}{16M}
=a \frac{m(2R+1)^2}{16m(2R+1)^2D}
=\frac{a}{16D}=\frac{a\rho}{16}.
\]
We substituted $a=1/(16M)$ for one factor, inserted $M$, canceled the positive factor $m(2R+1)^2$ and used $1/D=\rho$.
The ideal loss is therefore at most $N+V-(d+1)a\rho+a\rho/16$.

Each normalized input differs from its ideal row by a vector $\xi$ with $\|\xi\|_\infty\le\delta$.
At a row $x$, distribute $w^*$ over $x+\xi$ and cancel $w^*\cdot x$ and $b^*$ to obtain
\[
(w^*\cdot(x+\xi)+b^*)-(w^*\cdot x+b^*)=w^*\cdot\xi .
\]
Its magnitude is at most $\sum_{t=1}^d|w_t^*||\xi_t|\le dH\delta$ by the triangle inequality and the coordinate bounds.
For these two real scores in either order use $|\relu{u}-\relu{v'}|\le|u-v'|$ from \Cref{lem:relu-lipschitz}.
For first scores $u,v'$ the two copies of $1/2$ cancel, giving
$(1/2+a\relu{u})-(1/2+a\relu{v'})=a\relu{u}-a\relu{v'}$.
Since $a>0$, its magnitude is
$|a\relu{u}-a\relu{v'}|=a|\relu{u}-\relu{v'}|\le a|u-v'|\le adH\delta$.
Since $H\le R<M$, we have $aH=H/(16M)<1/16<2$.
Multiplying by $d\delta>0$ gives $adH\delta=(aH)d\delta\le2d\delta$.

Every centered prediction is at least $1/2$ by nonnegativity of the first activation.
The reference values are $1/2$ and the $p_j$, at most $p_4=12/16=3/4$.
Indeed $j\le4$ gives $p_j=1/2+j/16\le1/2+4/16=p_4$ by division by sixteen and addition of $1/2$.
The ideal deviation is at most $a(2R+1)=(2R+1)/(16M)\le1/16$ since $M\ge2R+1$.
The displacement contributes at most
\[
2d\delta=\frac{2d a\rho}{128dm}=\frac{a\rho}{64m}<\frac1{64}
\]
since $a\rho<1\le m$.
In the equality we canceled $d>0$ and used $2/128=1/64$ by dividing both integers by two.
Each difference is at most its absolute value, so the ideal centered prediction is at most $3/4+1/16$ and the displaced one is less than the ideal one plus $1/64$.
The ideal upper bound satisfies $3/4+1/16<3/4+1/16+1/64$ since $1/64>0$.
Writing $u$ for the ideal prediction and $v'$ for the displaced one, we get $v'<u+1/64\le(3/4+1/16)+1/64$ by adding $1/64$ to the bound on $u$.
Thus both are below
$3/4+1/16+1/64=(48+4+1)/64=53/64<1$.

For these two predictions $u,v'\in[0,1]$ and centered label $y\in\{0,1\}$, factor the difference of squares to get
\[
|(u-y)^2-(v'-y)^2|
=|(u-y)-(v'-y)|\cdot |(u-y)+(v'-y)|
=|u-v'|\cdot |u+v'-2y| .
\]
Adding the bounds on $u,v'$ gives $0\le u+v'\le2$.
The second factor is at most two since $u+v'-2y$ lies in $[0,2]$ for $y=0$ and $[-2,0]$ for $y=1$.
Hence the loss changes by at most $2|u-v'|\le4d\delta$ on each row, also for shifted labels by the residual identity.
Over $m$ rows the increase is at most
\[
4dm\delta=\frac{4dm a\rho}{128dm}=\frac{a\rho}{32}.
\]
The last equality cancels $dm>0$ and uses $4/128=1/32$ by dividing both integers by four.
The two charges total at most $a\rho(1/16+1/32)=a\rho(2+1)/32=3a\rho/32<a\rho/2$ since $3<16$ and $a\rho>0$.
Adding to $N+V-(d+1)a\rho$ gives loss strictly below
$N+V-(d+1-1/2)a\rho=\gamma$.
Here $d+1-1/2=d+1/2$ since $1-1/2=1/2$.
This proves feasibility for every allowed displacement.

\emph{Clipping the chain.}
Suppose $f_\beta$ is feasible on the normalized rows $\widehat z_i$.
Apply \Cref{lem:clipped-chain} with label offset $J$ to obtain the clipped function $F(x)=\min\{1,\max\{0,f_\beta(x)-J\}\}$, whose squared loss on the unshifted binary labels $y_i\in\{0,1\}$ is at most $\gamma$ and which is either constant or of the form $F(x)=l+\relu{w\cdot x+b}-\relu{w\cdot x+b-(u-l)}$ with $0\le l<u\le1$.
Since every calibration block has $K\ge d+1$ rows with strictly positive leading-one determinants in increasing index order and period-$16$ binary labels of mean $p\in(0,1)$ ($16p\in\Z$, $16\mid K$), item~3 of \Cref{lem:clipped-chain} gives $\sum_i(F_i-y_i)^2\ge\sum_i(F_i-p)^2+Kp(1-p)-32(d+1)$ on each block.

\emph{Recovering the slope from the block means.}
Let $E$ be the total of $\sum_i(F_i-p)^2$ over the $g$ blocks, each with its own mean.
Summing the lower bounds gives $E+V-32(d+1)g$ since the block constants sum to $V$.
The other rows contribute nonnegative loss.
As clipping left total loss at most $\gamma$, we have $E+V-32(d+1)g\le\gamma$.
Subtracting $V$ and adding $32(d+1)g$ gives
\[
\begin{aligned}
E&\le\gamma-V+32(d+1)g\\
&=N-(d+1/2)a\rho+32(d+1)g\le N+32(d+1)g\\
&=Kq^2-1<Kq^2 .
\end{aligned}
\]
Here $a\rho>0$, and $Kq^2=N+32(d+1)g+1$ since $q^{-2}q^2=1$.
The constants $K,q$ are positive and were fixed before choosing the fit.

In each block choose a representative row with $|F_i-p|<q$.
Otherwise in some block every magnitude would be at least $q$, so the $K$ squares there would sum to at least $Kq^2$.
All other terms in $E$ are nonnegative, contradicting $E<Kq^2$.

Successive types have
$p_{j+1}-p_j=((j+1)-j)/16=1/16>2q$ since $2q=1/(512d)\le1/512<1/16$ by $d\ge1$ and $512>16$.
Adding $p_j-q$ to $2q<p_{j+1}-p_j$ gives $p_j+q<p_{j+1}-q$.
For any representative values $f_j,f_{j+1}$ of these two types,
\[
f_j<p_j+q<p_{j+1}-q<f_{j+1}.
\]
The outer inequalities use $f_j-p_j<q$ and $f_{j+1}-p_{j+1}>-q$ from the representative bounds.
Choose any representative of each type, including the ordinary and offset blocks among the choices for type two.
Applying the comparison for $j=1,2,3$ gives
\[
f_1<f_2<f_3<f_4.
\]

Thus $F$ is nonconstant, so its range lies in $[l,u]$, putting both middle values strictly inside since $l\le f_1$ and $f_4\le u$.
At such an input $x$ neither $w\cdot x+b\le0$ nor $w\cdot x+b\ge u-l$ is possible, as these give the plateau values.
In the formula for $F$, the first positive part is $w\cdot x+b$ and the second is zero, giving $F(x)=l+w\cdot x+b$.
Keeping the representatives of types one, three and four fixed, we can use any type-two representative in $f_1<f_2<f_3$.
Thus the affine formula holds at the chosen representative of the ordinary type-two block and at the chosen representative of each offset block.

Write $\eta=w\cdot v$ for this affine part.
For each $t\in[d]$ take the representatives at normalized inputs $\widehat x_t$ near $2Mv+e_t$ and $\widehat x_0$ near $2Mv$.
Both are of type two, so both use the affine formula.
Write $F(\widehat x_t)-F(\widehat x_0)=(F(\widehat x_t)-p_2)-(F(\widehat x_0)-p_2)$ by cancellation.
By the triangle inequality,
\[
|F(\widehat x_t)-F(\widehat x_0)|
\le|F(\widehat x_t)-p_2|+|F(\widehat x_0)-p_2|<2q .
\]
Write $\widehat x_t=2Mv+e_t+\xi_t$ and $\widehat x_0=2Mv+\xi_0$.
Then $\widehat x_t-\widehat x_0=e_t+z$ with $z=\xi_t-\xi_0$.
For each coordinate $j$, the triangle inequality and the two displacement bounds give
$|z_j|=|(\xi_t)_j-(\xi_0)_j|\le|(\xi_t)_j|+|(\xi_0)_j|\le\delta+\delta=2\delta$.
Subtracting the affine values cancels $l+b$ and leaves
\[
w\cdot\widehat x_t-w\cdot\widehat x_0
=\sum_{j=1}^d w_j\left((\widehat x_t)_j-(\widehat x_0)_j\right)
=w\cdot(\widehat x_t-\widehat x_0)
\]
by collecting corresponding terms and using the definition of the dot product.
Substituting $\widehat x_t-\widehat x_0=e_t+z$ gives
\[
F(\widehat x_t)-F(\widehat x_0)=w\cdot(e_t+z)=w_t+w\cdot z .
\]
The last equality distributes the dot product and uses $w\cdot e_t=w_t$ since only coordinate $t$ of $e_t$ is nonzero and equals one.
Subtracting $w\cdot z$ gives $w_t=F(\widehat x_t)-F(\widehat x_0)-w\cdot z$.

Multiplying $|z_j|\le2\delta$ by $|w_j|\ge0$ and summing gives
\[
\sum_{j=1}^d |w_j||z_j|\le\sum_{j=1}^d |w_j|\cdot 2\delta
=2\delta\sum_{j=1}^d |w_j|=2\delta\|w\|_1
\]
by distributivity and the definition of $\|w\|_1$.
Applying the triangle inequality gives
\[
\begin{aligned}
|w_t|
&\le |F(\widehat x_t)-F(\widehat x_0)|+\sum_{j=1}^d |w_j||z_j|\\
&\le 2q+2\delta\sum_{j=1}^d|w_j|=2q+2\delta\|w\|_1 .
\end{aligned}
\]
Summing over $t$ counts the same upper bound $d$ times, giving
\[
\|w\|_1\le d(2q+2\delta\|w\|_1)=2dq+2d\delta\|w\|_1
\]
by distributivity.
Subtracting the last term gives $(1-2d\delta)\|w\|_1\le2dq$.
As in completeness, $2d\delta=a\rho/(64m)<1/64<1/2$, so $1-2d\delta>1/2$.
Taking reciprocals reverses this positive comparison, giving $1/(1-2d\delta)<2$.
Multiplying this comparison by $2dq>0$ gives $2dq/(1-2d\delta)<2\cdot2dq=4dq$.
Dividing the bound on $(1-2d\delta)\|w\|_1$ by $1-2d\delta>0$ and using the resulting weak upper bound gives
\[
\|w\|_1\le\frac{2dq}{1-2d\delta}\le 4dq\le 2d,
\]
where $q=1/(1024d)\le1/1024<1/2$ since $d\ge1$.
Multiplying $q\le1/2$ by $4d>0$ gives the last inequality.

Next use the ordinary representatives $Y_3$ and $Y_2$ near $3Mv$ and $2Mv$.
Thus $Y_2=\widehat x_0$, the representative of the block centered at $2Mv$.
For the two block types $\nu=2,3$, write $Y_\nu=\nu Mv+\xi'_\nu$.
Subtracting gives $Y_3-Y_2=Mv+z'$ with $z'=\xi'_3-\xi'_2$ since $3M-2M=M$.
For each $j\in[d]$, the triangle inequality and the two displacement bounds give
\[
|z'_j|\le |(\xi'_3)_j|+|(\xi'_2)_j|\le\delta+\delta=2\delta .
\]
Taking the maximum over $j$ gives $\|z'\|_\infty\le2\delta$.
Negating $p_3-p_2=1/16$ gives $-1/16=-p_3+p_2$, so regrouping and applying the triangle inequality gives
\[
\left|F(Y_3)-F(Y_2)-1/16\right|
=\left|(F(Y_3)-p_3)-(F(Y_2)-p_2)\right|
\le |F(Y_3)-p_3|+|F(Y_2)-p_2|<2q .
\]
These two representatives are also on the affine part, so
$F(Y_3)-F(Y_2)=w\cdot(Mv+z')=M(w\cdot v)+w\cdot z'=M\eta+w\cdot z'$
by linearity and the definition of $\eta$.
Subtracting $w\cdot z'$ and $1/16$ gives
$M\eta-1/16=(F(Y_3)-F(Y_2)-1/16)-w\cdot z'$.
By the triangle inequality,
\[
|M\eta-1/16|\le |F(Y_3)-F(Y_2)-1/16|+\sum_{j=1}^d |w_j||z'_j|.
\]
The first term is below $2q$.
For the second, $|z'_j|\le2\delta$ bounds the sum by $2\delta\sum_{j=1}^d|w_j|=2\delta\|w\|_1$.
Thus $|M\eta-1/16|\le2q+2\delta\|w\|_1\le2q+4d\delta$ by $\|w\|_1\le2d$.

The definition $M=m(2R+1)^2D$ gives $M\ge m$ since both additional factors are at least one.
Also $m\ge4N\ge4(d+1)$, so $m^2\ge m\ge4(d+1)>2d$.
Substituting $\delta$ and $a$ gives
\[
4d\delta=\frac{4da\rho}{128dm}
=\frac{a\rho}{32m}=\frac{\rho}{512Mm}
\le\frac1{512m^2}\le\frac1{1024d}=q
\]
since $\rho\le1$ and $M\ge m$.
The second equality cancels $d>0$ and uses $4/128=1/32$ by dividing both integers by four.
The third substitutes $a=1/(16M)$ and uses $32\cdot16=512$.
Multiplying $M\ge m$ by $m>0$ gives $Mm\ge m^2>0$, so $\rho/(512Mm)\le1/(512Mm)\le1/(512m^2)$ by $\rho\le1$ and reciprocal order.
For the last inequality, multiplying $m^2>2d$ by $512$ gives $512m^2>1024d>0$, so taking reciprocals reverses the order.
Consequently
\[
|M\eta-1/16|\le2q+q=3q=\frac3{1024d}<\frac8{1024d}=\frac1{128d}.
\]
Here $3<8$ and $1024d>0$ give the strict inequality, and $1024=8\cdot128$ lets us cancel eight.
Divide by $M>0$ and use $a=1/(16M)$ to obtain
\[
|\eta-a|=\left|\eta-\frac1{16M}\right|
=\frac{|M\eta-1/16|}{M}<\frac1{128dM}=\frac{a}{8d}.
\]
Indeed $a/(8d)=1/(16M\cdot8d)=1/(128dM)$ since $16\cdot8=128$.
For the absolute value equality, $M(\eta-a)=M\eta-1/16$ by the definition of $a$, and $|M(\eta-a)|=M|\eta-a|$ since $M>0$.
The absolute value bound means $-a/(8d)<\eta-a<a/(8d)$.
Adding $a$ throughout gives $a-a/(8d)<\eta<a+a/(8d)$.
The lower endpoint is $a(1-1/(8d))$ by factoring out $a$.
Since $1/(8d)\le1/8<1$ and $a>0$, this gives $0<\eta\le a(1+1/(8d))$.

\emph{Excluding a no-instance.}
The scalar map $C(z)=\min\{u-l,\max\{0,z\}\}$ is $1$-Lipschitz, meaning $|C(z)-C(z')|\le|z-z'|$ for all real $z,z'$.
Indeed the lower clip is a ReLU, so it satisfies the absolute difference bound of \Cref{lem:relu-lipschitz}.
For the upper clip put $c=u-l$.
We have $\min\{c,z\}=c-\relu{c-z}$ since this is $c-(c-z)=z$ for $z\le c$ and $c-0=c$ for $z\ge c$.
Canceling $c$ leaves the negative of the difference of the positive parts.
For the arguments themselves, distributing and canceling gives $(c-z)-(c-z')=c-z-c+z'=-(z-z')$.
Since $|-x|=|x|$, applying the ReLU bound to $c-z$ and $c-z'$ gives
\[
|\min\{c,z\}-\min\{c,z'\}|
=|\relu{c-z}-\relu{c-z'}|
\le|(c-z)-(c-z')|=|z-z'|.
\]
Substitute $\relu{z}$ and $\relu{z'}$ in the upper clip bound, then apply the lower clip bound to obtain
\[
|C(z)-C(z')|
=|\min\{c,\relu{z}\}-\min\{c,\relu{z'}\}|
\le|\relu{z}-\relu{z'}|\le|z-z'|.
\]

In the nonconstant representation of \Cref{lem:clipped-chain} (applied in \emph{Clipping the chain}), write $z=w\cdot x+b$ (with $u-l>0$).
Evaluating $\relu{z}-\relu{z-(u-l)}$ gives $0$ for $z\le 0$, $z$ for $0\le z\le u-l$, and $u-l$ for $z\ge u-l$, matching $C(z)=\min\{u-l,\max\{0,z\}\}$ on every range; thus $F(x)=l+C(w\cdot x+b)$.
For $\|\xi\|_\infty\le\delta$, cancel $l$ and apply the Lipschitz inequality for $C$ to get
\[
\begin{aligned}
|F(x+\xi)-F(x)|&=|C(w\cdot(x+\xi)+b)-C(w\cdot x+b)|\\
&\le|(w\cdot x+w\cdot\xi+b)-(w\cdot x+b)|=|w\cdot\xi|
\end{aligned}
\]
by distributing the dot product and canceling the common terms.
Thus
\[
|F(x+\xi)-F(x)|\le|w\cdot\xi|
\le\sum_{j=1}^d |w_j||\xi_j|\le\delta\|w\|_1\le2d\delta .
\]
We used the triangle inequality, then $|\xi_j|\le\|\xi\|_\infty\le\delta$ in every term, and finally $\|w\|_1\le2d$ from the representative comparison.
Both values lie in $[0,1]$ and the unshifted label is binary.
Thus the squared-error estimate in completeness bounds the absolute loss change by $2(2d\delta)=4d\delta$ per row.
Summing gives at most $4dm\delta=a\rho/32$ as before.
The displaced loss minus the ideal loss is at least the negative of its absolute value, hence at least $-a\rho/32$.
Adding the ideal loss shows that the displaced loss is at least the ideal loss minus $a\rho/32$.

Suppose now that the source is a no-instance.
On every ideal block $F$ takes a single value since all inputs there coincide.
Writing this value as $p+r$ for the block mean $p$, the identity from completeness gives cost $Kp(1-p)+Kr^2\ge Kp(1-p)$.
Summing gives total ideal block cost at least $V$.

For each ideal source group set $r_\pm=F(x_i\pm\rho v)-1/2$ and $r_0=F(x_i)-1/2$.
For either $J$, after centering there are two labels one at the shifts and two labels zero at the center.
The four-square expansion from completeness applies to all real deviations because it uses only distribution and collection of terms.
It gives group loss
\[
1+r_+^2+2r_0^2+r_-^2-(r_+-2r_0+r_-)\ge1-(r_+-2r_0+r_-)
\]
by dropping nonnegative squares.
The subtracted difference equals
\[
F(x_i+\rho v)-2F(x_i)+F(x_i-\rho v)
\]
since $-1/2+2(1/2)-1/2=0$.
Substituting the two ReLUs representing $F$ also cancels $l-2l+l=0$.
Write $U_+,U_0,U_-$ for the three values of the first ReLU in this order and $V_+,V_0,V_-$ for those of the second.
Distributing the factors $1,-2,1$ and collecting terms gives
\[
(U_+-V_+)-2(U_0-V_0)+(U_--V_-)
=(U_+-2U_0+U_-)-(V_+-2V_0+V_-).
\]
Their center scores are $s_i=w\cdot x_i+b$ and $s_i-(u-l)$.
Indeed $s_i-(u-l)=w\cdot x_i+(b-(u-l))$ by associativity, so only the bias changes.
For both, shifting $x_i$ by $\pm\rho v$ changes the score by $\pm\rho(w\cdot v)=\pm\rho\eta$.
Thus \Cref{lem:triple-relu} applies to each score with $\rho>0$ and $|\eta|=\eta>0$.
Subtracting their second differences gives
\[
r_+-2r_0+r_-=
\relu{\rho\eta-|s_i|}-\relu{\rho\eta-|s_i-(u-l)|}
\le\relu{\rho\eta-|s_i|}
\]
since the second term is nonnegative.

The remaining upper bound is positive exactly when $|w\cdot x_i+b|<\rho\eta$, and is zero at equality.
Since $\eta=w\cdot v>0$, the count bound at the start of this proof applies in a no-instance.
It allows at most $d$ positive terms.
Each is at most $\rho\eta$ since $|s_i|\ge0$ and $\rho\eta>0$.
Write $\Delta_i=r_+-2r_0+r_-$ for the subtracted difference in group $i$.
Adding the individual bounds and counting the positive upper bounds gives
\[
\sum_{i=1}^N\Delta_i\le\sum_{i=1}^N\relu{\rho\eta-|s_i|}\le d\rho\eta .
\]
This estimate allows negative $\Delta_i$ since only the upper bounds are counted.
We obtain
\[
d\rho\eta\le d\rho a\left(1+\frac1{8d}\right)=(d+1/8)a\rho ,
\]
using the slope bound and $d\rho>0$.
The equality uses $d(1+1/(8d))=d+d/(8d)=d+1/8$ since $d>0$.

Summing $1-\Delta_i$ over the $N$ source groups and using the preceding estimate gives total ideal cost on these groups at least
\[
\sum_{i=1}^N(1-\Delta_i)=N-\sum_{i=1}^N\Delta_i\ge N-(d+1/8)a\rho .
\]
Add the block lower bound $V$ and subtract the maximum displacement cost $a\rho/32$.
This bounds the clipped loss on the actual normalized rows below by
\[
\begin{aligned}
&N+V-(d+1/8+1/32)a\rho\\
&=\gamma+\left((d+1/2)-(d+1/8+1/32)\right)a\rho\\
&=\gamma+(1/2-1/8-1/32)a\rho\\
&=\gamma+\left(\frac{16-4-1}{32}\right)a\rho
=\gamma+\frac{11}{32}a\rho>\gamma ,
\end{aligned}
\]
since $\gamma=N+V-(d+1/2)a\rho$ and $a\rho>0$.
We used $1/2=16/32$ and $1/8=4/32$ to combine the fractions.
This contradicts the necessary bound of at most $\gamma$ from clipping.
The argument holds for every allowed displacement.
Together with completeness and the reversible first-layer parameter change, it proves the claimed stability of feasibility.

\emph{Encoding and running time.}
We now count the bits of the unperturbed instance.
At fixed $d$ and $N\ge d+1$ integer source points of magnitude at most $U$ per coordinate, \Cref{lem:bit-tape-ops} bounds $U,H,R,D$ and the coordinates of $v$ by polynomials in $N,U$.
Here $D=1/\rho$ and $\rho$ has numerator one.
The numbers $g$ and $1/q$ depend only on $d$, and $K,m=O_d(N)$.
Thus $M=m(2R+1)^2D$ and $1/a=16M$ are polynomially bounded integers.
Since $a,\rho>0$, the reciprocal of their product is $1/(a\rho)=(1/a)(1/\rho)$.
Substituting $1/a=16M$ and $1/\rho=D$ in the reciprocal of $\delta$ gives
\[
1/\delta=128dm/(a\rho)=128dm\cdot16M\cdot D .
\]
This positive integer is polynomially bounded, so $(m^d+1)/\delta$ is already an integer and its ceiling is itself.
The other power $m^{d(d+1)}$ in $T$ has fixed exponent, so $T$ is polynomially bounded too.

In $Dz_i$ the source coordinates have magnitude at most $DU+\|v\|_\infty$ by the formulas $Dx_s$ and $Dx_s\pm v$.
A block center is $jMv+e$ with $1\le j\le4$ and $e$ zero or a coordinate unit vector.
For $h\in[d]$ the triangle inequality, $|e_h|\le1$ and $|v_h|\le\|v\|_\infty$ give
\[
|DjMv_h+De_h|\le DjM|v_h|+D|e_h|\le4DM\|v\|_\infty+D .
\]
Let $B_1$ be the larger bound.
For $1\le i\le m$ and $1\le j\le d$, $i^j\le m^j\le m^d$.
Hence $|(b_i)_j|\le TB_1+m^d$ by the triangle inequality, and $W$ obeys the same polynomial bound.
The fixed power $(W+1)^d$ and the constant $2d(d+1)!$ keep $S$ polynomially bounded.
By the definition of $W$, we have $(b_i)_j\le |(b_i)_j|\le W$.
Adding $W+2$ and multiplying by $S>0$ gives
\[
(X_i)_j=S((b_i)_j+W+2)\le S(W+W+2)=S(2W+2),
\]
where the last equality collects the two copies of $W$.

The label magnitudes are at most $m+1$ in both cases.
Each $p$ has denominator dividing sixteen, so write $p=z_p/16$ with integer $z_p$.
Then $1-p=16/16-z_p/16=(16-z_p)/16$.
Multiplying gives $Kp(1-p)=Kz_p(16-z_p)/(16\cdot16)=Kz_p(16-z_p)/256$.
Thus the numerator of $V$ over this common denominator is $256V\le256gK/4$ by multiplying the earlier bound by $256>0$.

Using $a=1/(16M)$ and $\rho=1/D$, the cutoff correction is
\[
(d+1/2)a\rho=\frac{2d+1}{2}\cdot\frac1{16M}\cdot\frac1D
=\frac{2d+1}{32MD}.
\]
Scale the numerator and denominator of $V$ by $32MD$ and those of the correction by $256$.
Both denominators are then $256\cdot32MD$.
Use $N(256\cdot32MD)$ as the numerator of $N$ over this denominator.
Adding the block numerators over $256$ gives $v_0=\sum_{\text{blocks}}Kz_p(16-z_p)=256V$.
Thus
\[
\gamma=\frac{N(256\cdot32MD)+v_0(32MD)-256(2d+1)}{256\cdot32MD}.
\]
Thus the numerator of $\gamma$ is a sum and difference of a fixed number of products of polynomially bounded integers, hence polynomially bounded as well.

By \Cref{lem:bit-tape-ops}, all the integer magnitudes just bounded fit a fixed nonnegative power of $(N+1)(U+1)$ and have signed binary length $O_d(\log(N+1)+\log(U+1))$ per entry, including rational numerators and denominators.

Read the point count $N$ and scan the $Nd$ coordinates for $U$ using \Cref{lem:bit-tape-ops}.
Since $g=d+4$ and $K=16(256d)^2(N+32(d+1)g+1)$ use only $d,N$, we can form $m=4N+gK$ before computing the shared scales through $T$.
Generate the $b_i$ in order, writing the prescribed labels by cycling through each block period, and keep the maximum magnitude $W$.
Start the row index at one and add one between consecutive rows.
Starting with $i^1=i$, form $i^j=i^{j-1}i$ for $j=2,\ldots,d$.
This takes $d-1$ multiplications per row, each with result at most $m^d$ by the bound above.
Once $W$ is known compute $S$ and scan the stored rows to translate and scale them.
The means and cutoff require only the block counts and scales.
There are $O_d(N)$ rows and a fixed number of arithmetic operations per row for fixed $d$.
Thus these scans take linear time in $N$ up to polynomial factors in the per-entry bit length by \Cref{lem:bit-tape-ops}.

We now count the parameters and verify the transfer hypotheses for \Cref{lem:ad-transfer}.
The first neuron uses $d$ weights and a bias.
Each of the remaining $L-1$ neurons uses one weight and one bias.
Thus
\[
P=d+1+2(L-1)=d+1+2L-2=d+2L-1 ,
\]
so for $L=2$ we have $P=d+2\cdot2-1=d+3$.
Fix $L$ and either label restriction throughout the coefficient argument.
For $J=0$ the labels are binary.
For $J=m$ they belong to $\{m,m+1\}$ and $\gamma<m^2$ as proved above.
For both choices the unperturbed inputs are strictly positive integers in affine general position, and the reduction preserves both answers.
We apply \Cref{lem:ad-transfer} with $s=1$, $d_1=1$, and $G_d$ the length-$L$ chain in dimension $d$.
Since $P_d=d+2L-1$ and $L\ge2$ is fixed, $P_d/d=1+(2L-1)/d\to1=\lambda_0$ by the fixed numerator estimate in \Cref{sec:preliminaries}.
From $m=4N+gK=O_d(N)$, choose a constant $C_m\ge1$ depending only on $d$ such that $1\le m\le C_m N$ for all $N\ge d+1$.
For any integer point list $(x_1,\ldots,x_N)$ with $x_i\in[-U,U]^d$, $N\ge d+1$, and $U\ge1$, the construction above runs in $O_d(N\operatorname{poly}_d(\log(N+1)+\log(U+1)))$ bit operations and produces $m\le C_m N$ rows with $(d+1)m+2=O_d(N)$ fields of $O_d(\log(N+1)+\log(U+1))$ bits each.
The unpadded unsigned binary magnitude of $m$ uses at most $1+\log m\le 1+\log C_m+\log N$ digits, giving $O_d(\log(N+1))$ encoded bits for the row-count header under \Cref{def:bit-cost}; hence $\tau=O_d(N(\log(N+1)+\log(U+1)))$.
By \Cref{lem:ad-transfer}, every admissible coefficient satisfies $c\ge1$ under \Cref{hyp:affine-degeneracy} and $c\ge1/2$ under \Cref{hyp:partitioned-ksum}.

Finally each fixed chain is freely biased, contains only ReLUs and has one output of fan-in $t=1$.
Every neuron lies on the path to the output.
The first hidden neuron reads $d$ inputs and the other $L-2$ hidden neurons have fan-in one, with none of these others for $L=2$.
Thus the hidden count in \Cref{thm:mixed} is $h=d+(L-2)\cdot1=d+L-2$.
Adding $t=1$ gives $h+t=(d+L-2)+1=d+L-1$.

After the preliminary polynomial-time rejection for a negative adjusted budget, that theorem applies to weak squared loss.
Since $\min\{m,1+k+m_{\le 0}\}\le m$, the sample factor is at most
\[
m^h m^t=m^{h+t}=m^{d+L-1}\le m^P
\]
since $P-(d+L-1)=d+2L-1-d-L+1=L\ge2$ and $m\ge1$.
Take the larger of the two absolute bit exponents for the preliminary test and the search.
Since $\tau\ge1$, this can only increase both bounds, and the test can use the same sample factor since $m^P\ge1$.
Both costs now have the same upper bound up to their graph constants, so their sum is bounded using the sum of those constants.
With this graph constant and common remainder zero, one is admissible under either label restriction.
Under \Cref{hyp:affine-degeneracy} every smaller coefficient was excluded, so the infimum is one.
Under \Cref{hyp:partitioned-ksum} the exclusion of every coefficient below $1/2$ gives infimum at least $1/2$.
\end{proof}

\subsection{Lower Bounds for Two Input Blocks}
\label{subsec:both-layers}

For positive labels and $k\le m^\alpha$ with $0\le\alpha\le1$, \Cref{thm:mixed} gives the exponent $h+\alpha t$.
It counts the hidden dimension $h$ in full and multiplies the output fan-in $t$ by $\alpha$.
Throughout this subsection, fix $0<\theta<1$; for each positive integer $L$, let $d=\lfloor\theta L\rfloor$ and $r=L-d$, and let $G_L$ be the network in which one freely biased hidden ReLU reads $d+1$ raw inputs and one freely biased output ReLU reads this hidden neuron together with $r+1$ other raw inputs (so $P=L+5$, $h=d+1$, and $t=r+2$).
We first establish the endpoint $\alpha=0$ by padding the two-layer chain of \Cref{thm:stable-chain}, then construct a fixed-ratio partitioned $\ell$-SUM reduction for $\alpha>0$, and finally assemble both pieces in \Cref{thm:both-layers}.

\begin{lemma}[The endpoint $\alpha=0$ for two input blocks]
\leavevmode\phantomsection\label{lem:both-layers-alpha0}%
Fix $0<\theta<1$.
For each integer $L\ge1$, let $d=\lfloor\theta L\rfloor$ and $r=L-d$, and let $G_L$ be the two-input-block network in which one freely biased hidden ReLU reads $d+1$ raw inputs and one freely biased output ReLU reads this hidden neuron together with $r+1$ other raw inputs ($P=L+5$, $h=d+1$, $t=r+2$).
For positive labels with $B\ge0$ and affordable miss count $k$ under either promise $k=0$ or $k\le1$, every admissible coefficient $c$ in the sense of \Cref{def:coefficient} satisfies $c\ge\theta$ under \Cref{hyp:affine-degeneracy} and $c\ge\theta/2$ under \Cref{hyp:partitioned-ksum}.
\end{lemma}

\begin{proof}
Use \Cref{thm:stable-chain} with chain length two, input dimension $d+1\ge1$ and shifted labels.
Here $L$ indexes the graph $G_L$ in the two-input-block family.
The chain has labels in $\{m,m+1\}$ and cutoff $\gamma<m^2$.
If $\gamma<0$, the loss is a sum of nonnegative squares and hence at least $0>\gamma$, so reject immediately.
Otherwise the positive labels give $B=\gamma\ge0$.
Each label square is at least $m^2>B$, so no nonempty set is affordable and $k=0$.

Append $r+1$ zeros to each input, leaving the labels and cutoff unchanged.
The two-input-block family allows zero columns and requires no general position.
For any values of the new weights the additional contribution to the output score is a sum of $r+1$ products with zero, hence zero.
Thus every chain assignment extends, for example by zero weights.
Conversely deleting the new weights in any assignment preserves all predictions.
In both directions the same $m$ squared residuals are summed against the same cutoff, so feasibility is equivalent.
The padded instance still has $k=0\le1=m^0$.

Let $\tau_0$ denote the chain input length.
Append $(r+1)m$ rational zeros, each using a fixed number $b_0$ of bits.
Allow $b_1$ additional bits for the fixed graph description.
Since $1\le m\le\tau_0$, the new length is at most
\[
\tau_0+b_0(r+1)m+b_1\le (1+b_0(r+1)+b_1)\tau_0=C_L\tau_0 ,
\]
where $C_L=1+b_0(r+1)+b_1$ is fixed for this graph.
Here $b_0(r+1)m\le b_0(r+1)\tau_0$ and $b_1\le b_1\tau_0$ by nonnegativity of the bit counts, so we can factor out $\tau_0$.
The sign test takes one input scan, and copying with the extra zeros reads the input once more and writes at most $C_L\tau_0$ bits.
While copying a row, insert the $r+1$ zero coordinates immediately after its original coordinates and copy the label unchanged.
The input head never has to return to an earlier field.
This takes $O_L(2\tau_0+C_L\tau_0)=O_L(\tau_0)$ bit time since $C_L$ is fixed.

For any positive integer chain dimension $d_*$ take $d=d_*-1\ge0$, so $d+1=d_*$.
For each integer $d\ge0$ choose $L=\lfloor d/\theta\rfloor+1$.
Since $\theta>0$, we have $d/\theta\ge0$, so its floor is nonnegative and $L$ is a positive integer.
The floor inequalities give $L-1\le d/\theta<L$.
Adding one to the left inequality gives $L\le d/\theta+1$.
Thus $d/\theta<L\le d/\theta+1$.
Multiplying by $\theta>0$ and using $\theta<1$ gives
\[
d<\theta L\le d+\theta<d+1 .
\]
Since $d$ is an integer, $\lfloor\theta L\rfloor=d$.
We can fix this choice separately for each chain graph under \Cref{def:coefficient}.
Its algorithm need not compute $\theta$.

Since $P=L+5$, adding five to the bounds on $L$ gives
\[
d/\theta+5<P\le d/\theta+6 .
\]

Apply \Cref{lem:ad-transfer} with $s=1$ and $d_1=1$ to the chain construction of \Cref{thm:stable-chain} (length two, shifted labels) followed by this padding: for each affine-degeneracy dimension $d_*\ge1$, take $d=d_*-1\ge0$, $L=\lfloor d/\theta\rfloor+1$, and $G_{d_*}$ the padded graph $G_L$ with $P_{d_*}=L+5$ parameters.
On any integer point list $x_1,\ldots,x_N\in[-U,U]^{d_*}$ with $N\ge d_*+1$ and $U\ge1$, the chain construction produces $m=O_{d_*}(N)$ and $\tau_0=O_{d_*}(N(\log(N+1)+\log(U+1)))$ in $O_{d_*}(N\operatorname{poly}_{d_*}(\log(N+1)+\log(U+1)))$ bit operations, and the padding adds $O_L(\tau_0)$ bit time and scales the length to at most $C_L\tau_0=O_{d_*}(N(\log(N+1)+\log(U+1)))$ (since $L$ is fixed with $d_*$), preserving the answer and giving $k=0\le1$.
Substituting $d=d_*-1$ into $d/\theta+5<P_{d_*}\le d/\theta+6$ and dividing by $d_*>0$ gives
\[
\frac1\theta+\frac{5-1/\theta}{d_*}<\frac{P_{d_*}}{d_*}\le\frac1\theta+\frac{6-1/\theta}{d_*}.
\]
Both fixed-numerator remainder terms have absolute values $|5-1/\theta|/d_*$ and $|6-1/\theta|/d_*$ tending to zero as $d_*\to\infty$ by \Cref{sec:preliminaries}, so $P_{d_*}/d_*\to1/\theta=\lambda_0>0$.
By \Cref{lem:ad-transfer}, for either promise ($k=0$ or $k\le1$) every admissible coefficient $c$ satisfies $c\ge1/(1/\theta)=\theta$ under \Cref{hyp:affine-degeneracy} and $c\ge1/(2/\theta)=\theta/2$ under \Cref{hyp:partitioned-ksum}.
\end{proof}

For $\alpha>0$ we next encode two collections of grouped $\ell$-SUM lists---one in the hidden weights and one in the direct output weights---for any rational ratio $q/p<\alpha$.

\begin{lemma}[Fixed-ratio partitioned $\ell$-SUM reduction for two input blocks]
\leavevmode\phantomsection\label{lem:both-layers-reduction}%
Fix $0<\theta<1$, $0<\alpha\le1$, and positive integers $p,q$ with $q/p<\alpha$, and set $B_1=p\theta+q(1-\theta)$.
For each integer $L\ge1$, let $G_L$ be the two-input-block network of \Cref{lem:both-layers-alpha0} ($d=\lfloor\theta L\rfloor$, $r=L-d$, $P=L+5$).
For each sufficiently large even integer $\ell\ge4$, there exists a graph $G_{L(\ell)}$ in this family such that its parameter count $P=L(\ell)+5$ satisfies $P/\ell\to1/B_1$ as $\ell\to\infty$, together with a deterministic Turing machine reduction for that $\ell$.
Given any partitioned $\ell$-SUM instance on $\ell$ lists of at most $n\ge1$ integers in $[-n^\ell,n^\ell]$, the reduction runs in $\widetilde O_{\ell,p,q,\alpha,\theta}(n^p)$ bit operations and either decides the instance directly or outputs an equivalent exact weak squared-loss training instance on $G_{L(\ell)}$.
In the output branch, the instance has strictly positive integer labels, $B\ge0$, $k\le m^\alpha$, $m=O_{\ell,p,q}(n^p)$ rows, and bit length $\tau=O_{\ell,p,q}(n^p\log(n+1))$.
\end{lemma}

\begin{proof}
We construct and analyze the reduction in seven stages: grouping the $\ell$ source lists into $D$ hidden and $R$ direct blocks, fixing the readout-sign normalization and sample rows, verifying completeness, proving soundness (via $\zeta$-calibration, readout-sign separation, $\eta$-calibration, list-entry recovery, and the sum identity), bounding the encoding size and $\widetilde O(n^p)$ bit time, checking the miss-budget promise $k\le m^\alpha$, and computing the asymptotic parameter ratio $P/\ell\to 1/B_1$.

\emph{Grouping the lists.}
Take an even $\ell\ge4$ and $\ell$ lists of at most $n\ge1$ integers each in $[-n^\ell,n^\ell]$ as in \Cref{hyp:partitioned-ksum}.

Each group for a hidden weight will combine up to $p$ lists.
Each group for a direct output weight will combine up to $q$ lists.
When all lists are nonempty, write $n_*$ for the longest original list length, counting repetitions.
On the branch that uses training we will have at least $n_*^p$ rows, with affordable misses confined to $O_{\ell,p,q}(n_*^q)$ of them.
Choosing $q<p\alpha$ lets us absorb the constant in the miss bound for large $n_*$ (page~\pageref{loc:promise}).

We choose $L$ to fit all $\ell$ lists even after rounding down the numbers of groups.
Before rounding, fractions $\theta$ and $1-\theta$ of $L$ give capacity $p\theta L+q(1-\theta)L=L(p\theta+q(1-\theta))$ by factoring out $L$.
Thus the denominator below is the capacity per unit of $L$.
In the main theorem below, we will combine the parameter ratio established at the end of this proof (page~\pageref{loc:ratio}) with \Cref{loc:transfer} to divide that capacity per unit by $2p$ and obtain the lower bound on the coefficient.
Choose
\[
L=\left\lceil\frac{\ell+2(p+q)}{p\theta+q(1-\theta)}\right\rceil.
\]
Both summands in the denominator are positive since $0<\theta<1$.
Thus $L$ is a positive integer fixed by $\ell,p,q,\theta$, independently of $n$ and the entries.

Round $d,r$ down to even integers $D,R$, respectively.
An even count stays unchanged.
For an odd count, subtracting one gives an even integer, the largest possible since no integer lies between consecutive integers.
Using $d>\theta L-1$ for the first bound and $d\le\theta L$ for the second gives
\[
D\ge d-1\ge\theta L-2,\qquad
R\ge r-1=L-d-1\ge(1-\theta)L-1.
\]
For the first comparison we used $d-1>\theta L-2$, which implies $d-1\ge\theta L-2$, and for the second we used $L-\theta L=(1-\theta)L$.
Multiply by $p,q>0$ respectively and add.
By the choice of $L$ this gives
\[
\begin{aligned}
pD+qR
&\ge p(\theta L-2)+q((1-\theta)L-1)\\
&=\left(p\theta+q(1-\theta)\right)L-2p-q\\
&\ge\ell+2(p+q)-2p-q=\ell+2p+2q-2p-q=\ell+q\ge\ell .
\end{aligned}
\]
For the first equality, distribute $p$ and $q$ to obtain $p\theta L-2p+q(1-\theta)L-q$, then collect the two multiples of $L$.
The second inequality multiplies the ceiling bound by its positive denominator.
The last line distributes the factor two, cancels $2p$ and uses $2q-q=q>0$.

The ceiling gives $L\ge\ell/(p\theta+q(1-\theta))$ since $2(p+q)>0$ and the denominator is positive.
For any $T>0$, taking $\ell>T(p\theta+q(1-\theta))$ therefore gives $L>T$.
Take $T=\max\{4/\theta,3/(1-\theta)\}$, which is finite and positive since $0<\theta<1$.
Once $L\ge\max\{4/\theta,3/(1-\theta)\}$, multiplying by $\theta>0$ and $1-\theta>0$, respectively, gives $\theta L\ge4$ and $(1-\theta)L\ge3$.
Hence $D\ge4-2=2$ and $R\ge3-1=2$ by the preceding bounds.
Taking $\ell$ sufficiently large guarantees $D,R\ge2$.

If a source list is empty, reject immediately since there is no tuple choosing from it.
Otherwise the maximum list length satisfies $1\le n_*\le n$.
Give each of the first $D$ groups $p$ slots and each of the next $R$ groups $q$ slots.
Fill the first $\ell$ slots in order with the $\ell$ lists and leave all remaining slots vacant.
The capacity bound ensures that every list occurs exactly once.
For a group containing $t$ lists $A_1,\ldots,A_t$, form all sums
\[
\sum_{s=1}^t a_s,\qquad a_s\in A_s\quad(s\in[t]).
\]
There is at least one tuple since all its lists are nonempty.
An empty group has one empty tuple and contributes just the sum zero.
The number of tuples is $\prod_{s=1}^t|A_s|\le n_*^t\le n^t$ since each factor is at most $n_*\le n$, with empty product $1=n_*^0$.
As $n_*\ge1$, $t\le p$ gives at most $n_*^p$ entries per first group and $t\le q$ gives at most $n_*^q$ per second group.

Every source choice gives one sum in each group.
Adding these sums counts each chosen entry once since the groups partition the source lists.
Conversely, for each chosen group sum take a tuple realizing it.
The groups are disjoint, so these tuples together give one choice in every source list with the same total.

Index the first groups by $i\in[D]$ and the second by $j\in[R]$.
Give the first $D/2$ groups of the first collection sign $\sigma_i=1$ and the rest sign $\sigma_i=-1$.
Use signs $\sigma'_j$ in the same way on the second collection, positive on its first $R/2$ groups and negative on the rest.
Evenness gives integer half counts, so
\[
\sum_i\sigma_i=D/2-D/2=0,\qquad
\sum_j\sigma'_j=R/2-R/2=0.
\]
Multiply each group list by $16$ times its sign and retain one copy of each distinct value.
Every list remains nonempty and consists of integer multiples of $16$, and every signed choice is still available.
For an original group sum $v$ the entry $a_i=16\sigma_i v$ gives $\sigma_i a_i=16v$ since $\sigma_i^2=1$, and likewise $a'_j=16\sigma'_j v$ gives $\sigma'_j a'_j=16v$.
Since multiplying an integer equation by $16>0$ preserves vanishing, a source solution is equivalent to entries of these scaled signed lists satisfying
\[
\sum_i\sigma_i a_i+\sum_j\sigma'_j a'_j=0.
\]
In this proof sums over $i$ and $j$ run over these respective ranges.
Let $U$ be the larger of one and the maximum absolute entry over both collections of scaled signed group lists.

\emph{The sample.}
Write $x=(x_0,\ldots,x_d)$ and $z=(z_0,\ldots,z_r)$ for the two raw blocks.
Call the hidden and output biases $b,c$, respectively.
The hidden weights on the raw inputs are $\eta,w_1,\ldots,w_d$ and the output weights on the other raw inputs are $\zeta,u_1,\ldots,u_r$.
All are real.
The grouped lists use coordinates $1,\ldots,D$ and $1,\ldots,R$ of their respective blocks.
We reserve $x_0,z_0$ for the terms with weights $\eta,\zeta$, respectively.
Since even rounding removes at most one coordinate per block, only $x_d$ if $d$ is odd and $z_r$ if $r$ is odd can be left over.
We set any such coordinate to zero in every row, making its weighted contribution zero.

We use the sign normalization of Arora, Basu, Mianjy, and Mukherjee~\cite[Appendix~C, (C.1)]{AroraBMM18} on the hidden contribution to the output score.
As in Boob, Dey, and Lan~\cite[preprint, Observation~1]{BoobDL22}, we absorb the magnitude into both the incoming weights and the bias.
The hidden ReLU has just one child, as required for the outgoing edge in Brand, Ganian, and Rocton~\cite[Lemma~1]{BrandGR23}.
Thus changing its parameters and that edge leaves every direct output term unchanged.

Indeed, let $v$ be the readout weight and $t$ the hidden preactivation.
For any $a>0$ we have $\relu{at}=a\relu{t}$ since both sides are zero for $t\le0$ and equal $at$ for $t>0$.
If $v\ne0$, then $|v|>0$ and $s=v/|v|$ is $1$ for positive $v$ and $-1$ for negative $v$.
Since $s|v|=(v/|v|)|v|=v$ by cancellation, positive scaling gives
\[
v\relu{t}=s|v|\relu{t}=s\relu{|v|t}.
\]
On our rows the sum through $D$ includes every nonzero hidden input term after $x_0$, since $x_d=0$ when $D=d-1$.
Multiplying $b,\eta$ and each $w_i$ by $|v|$ realizes this change on these rows since
\[
|v|t=|v|b+(|v|\eta)x_0+\sum_i(|v|w_i)x_i .
\]

If $v=0$, set all hidden weights and the hidden bias to zero and take $s=1$.
Then $s\relu{0}=0=v\relu{t}$ on every input.
Reusing the letters for the normalized parameters, the prediction on our rows is
\[
\relu{c+s\relu{b+\eta x_0+\sum_i w_i x_i}+\zeta z_0+\sum_j u_j z_j},
\qquad s\in\{-1,1\}.
\]
The output score is unchanged, so applying the outer ReLU gives the same prediction and squared residual on each row.
Conversely, set the original readout $v=s$ and copy all other normalized parameters unchanged.
The readout is free, so either sign is allowed and this substitution gives exactly the displayed prediction.
Thus both descriptions give the same attainable losses.

All unspecified input coordinates are zero, including any unused coordinates from rounding.
Let $N$ count the entries of the first $D$ lists.
Each has at least one entry, so $N\ge D\ge2$.
Set
\[
\rho=\frac1{100L},\qquad
\varepsilon=\frac1{1000L(N+1)(U+1)},\qquad A=\frac1{2\varepsilon\rho}.
\]
Since $L,U\ge1$ and $N\ge2$, the first two denominators are at least $100$ and $1000$, respectively.
Thus $0<\rho\le1/100$ and $0<\varepsilon\le1/1000$.
It follows that $0<2\varepsilon\rho\le2/(1000\cdot100)<1$.
Taking reciprocals in $2\varepsilon\rho<1$ reverses the inequality, so $A=1/(2\varepsilon\rho)>1$.

For each $j\in[R]$, sort the $j$th scaled signed list of the second collection in increasing order.
Use the pairs $(h,y)$ from \Cref{loc:one-list}, with $g_0=16$ and $H=1$, which takes a positive integer $H$ and a nonempty list of distinct integer multiples of $16$ and produces integer knots $h$, positive integer labels $y$, and an integer baseline $\Lambda_j\ge0$.
For a singleton $\{a_1\}$ the initial pair is $(a_1-1,1)$, and there are no gaps to process.

For each pair set $z_j=1$, $z_0=-h$ and use label $y$.
All hidden inputs are zero, so the hidden preactivation is $b+0=b$.
The only possible direct contributions sum to $\zeta(-h)+u_j\cdot1=u_j-\zeta h$ since the other direct inputs are zero.
Thus the prediction is
$\relu{c+s\relu{b}+u_j-\zeta h}$.
For comparison define the reference loss and baseline from \Cref{loc:one-list} by
\[
F_j(t)=\sum_{(h,y)}(\relu{t-h}-y)^2,\qquad
\Lambda_j=\sum_{(h,y)\text{ after the first}}y^2 ,
\]
where both sums use list $j$.
Indeed, at $\zeta=1$, putting $t=c+s\relu{b}+u_j$ gives
$\relu{c+s\relu{b}+u_j-\zeta h}=\relu{t-1\cdot h}=\relu{t-h}$,
so summing the squared residuals on these rows gives exactly $F_j(t)$.
Each $\Lambda_j$ is nonnegative, with empty sum zero for a singleton.
Let $n_2$ count all these rows over $j\in[R]$.
The initial pair of each list gives $n_2\ge R\ge2$.
Define
\[
\Lambda=6NA^2+\sum_j\Lambda_j,\qquad
\gamma=\Lambda-D+\rho^2,\qquad S=2+\Lambda,\qquad
J=10S,\qquad K=10S/\rho .
\]
For each $i\in[D]$ and every entry $a$ of its signed list, use a triple of rows with $x_i=1$.
In order, their $x_0$ coordinates and labels are
\[
\begin{array}{c|ccc}
x_0&\varepsilon(-a-\rho)&-\varepsilon a&\varepsilon(-a+\rho)\\
\text{label}&J+A&J-2A&J+A .
\end{array}
\]
This gives $3N$ rows before making any choice of entries.

The nonnegative baselines and $A\ge1$ give
\[
\Lambda\ge6NA^2\ge6N\ge6D>D .
\]
The last step uses $6D-D=5D>0$ since $D\ge2$.
Also $6NA\ge1$, so $6NA^2=(6NA)A\ge A$ and $\Lambda\ge A$.
Since $\Lambda-D>0$ and $0<\rho^2<1$,
\[
0<\gamma=\Lambda-D+\rho^2<\Lambda+1=S-1<S .
\]
Since $\Lambda>D\ge2$, we have $S=2+\Lambda>1$.
Multiplying $1<S$ by $S>0$ gives $S<S^2$.
Thus $\gamma<S<S^2$ and taking positive square roots gives $\sqrt\gamma<S$.
Both $J=10S$ and $K=10S/\rho$ are positive.
Each endpoint label exceeds the middle one since $(J+A)-(J-2A)=3A>0$ by $A>0$.
Using $A\le\Lambda<S$ and multiplying by $-2$ reverses the comparison, giving
\[
J-2A\ge10S-2S=8S>S
\]
since $S>0$.
Every such label $y$ therefore satisfies $y>S>0$.
Squaring preserves this strict order, so $y^2>S^2>\gamma$.
A zero prediction thus costs $(0-y)^2=(-y)^2=y^2>\gamma$ on that row alone, since squaring removes the sign.

Take $M$ to be the largest of the four numbers
\[
10KL(U+1)+10S+1,\qquad
\frac{20SL}{\rho^2},\qquad
\frac{20SU}{\rho},\qquad
\frac{20n_2(U+1)S^2}{\rho^2} .
\]
These are positive integers: since $1/\rho=100L$ is an even positive integer and $1/\varepsilon=1000L(N+1)(U+1)$ is a positive integer, $A=1/(2\varepsilon\rho)=(50L)\cdot 1000L(N+1)(U+1)$ is a positive integer, hence $\Lambda=6NA^2+\sum_j\Lambda_j$, $S=2+\Lambda$, and $K=10S(100L)$ are positive integers, and substituting $1/\rho=100L$ and $1/\rho^2=(100L)^2$ makes all four numbers positive integers.
The first number gives $M>10KL(U+1)+10S>10S$ since $K,L,U$ are positive.
For the other three numbers, let $v$ range over the positive fractions
\[
\frac{\rho^2}{10L},\qquad\frac{\rho}{10U},\qquad\frac{\rho^2}{10n_2(U+1)S}.
\]
Dividing $2S$ by each $v$ means multiplying by its reciprocal, giving
\[
\begin{aligned}
2S\cdot\frac{10L}{\rho^2}&=\frac{20SL}{\rho^2},\qquad
2S\cdot\frac{10U}{\rho}=\frac{20SU}{\rho},\\
2S\cdot\frac{10n_2(U+1)S}{\rho^2}&=\frac{20n_2(U+1)S^2}{\rho^2}.
\end{aligned}
\]
For each such fraction $v$ we have $M\ge2S/v$, so multiplication by $v/M>0$ gives $v\ge2S/M$.
Thus
\[
E=\frac{2S}M\le\min\left\{\frac{\rho^2}{10L},
\frac{\rho}{10U},\frac{\rho^2}{10n_2(U+1)S}\right\}.
\]
We use the following calibration and sum rows.
\begin{itemize}
\item At $x_0=0,M,2M$ use labels $J,J+M,J+2M$.
On a separate row set $z_0=M$ and all other inputs to zero, with label $J+M$.
\item Add one sum row with $x_0=2M$, label $J+2M$, $x_i=K\sigma_i/\varepsilon$ for $i\in[D]$, and $z_j=K\sigma'_j$ for $j\in[R]$.
\end{itemize}
Indeed the added terms in the hidden score and the direct output score on this sum row are respectively
\[
\sum_i w_i K\sigma_i/\varepsilon=K\sum_i\sigma_i w_i/\varepsilon,\qquad
\sum_j u_j K\sigma'_j=K\sum_j\sigma'_j u_j
\]
by factoring out $K$.
The three rows using only $x_0$ and the single row using only $z_0$ give four ordinary rows.
Their labels and the sum-row label are at least $J=10S>S$ since $M>0$.
For each such label $y$, squaring the positive bounds gives $y^2\ge J^2>S^2>\gamma$.

With the triples and second lists this gives $m_0=3N+n_2+4+1$ rows.
Append $\max\{0,n_*^p-m_0\}$ copies of the origin with label $J$.
This is the ordinary row with $x_0=0$ since all its other coordinates are zero and its label is $J$.
If $m_0<n_*^p$, the difference is positive, so $m=m_0+(n_*^p-m_0)=n_*^p$ by cancellation.
If $m_0\ge n_*^p$, the difference is nonpositive, so $m=m_0+0=m_0$.
Thus $m=\max\{m_0,n_*^p\}$.
The copies have the same label $J$, so their label squares also satisfy $J^2>S^2>\gamma$.

For a fit exact at the origin each copy has residual $J-J=0$ since its label and prediction are both $J$.
The copies therefore add $\max\{0,n_*^p-m_0\}\cdot 0^2=0$ to the loss.
For a lower bound we can drop the copies since their squared residuals are nonnegative.
The copies increase the sample size when needed without increasing the number of rows on which a miss can be affordable.
We will compare the count $n_2$ of second-list rows with $m^\alpha$ to check the miss promise.

\emph{Completeness.}
Take entries $a_i,a'_j$ satisfying the signed equation.
Set
\[
c=J,\qquad s=\eta=\zeta=1,\qquad b=0,\qquad
w_i=\varepsilon a_i,\qquad u_j=a'_j-J .
\]
Use zero weights on any unused coordinates.
These are allowed real parameters with readout sign one.

On the three ordinary rows with only $x_0$ specified, the hidden score is $0+1\cdot x_0=x_0$ and the direct output terms vanish.
The output score $J+\relu{x_0}$ is positive since $J>0$, so it is the prediction.
For $x_0=0,M,2M$ respectively, the hidden values are $0,M,2M$ since $M>0$.
Thus the predictions are the three labels $J,J+M,J+2M$, including $J$ on every copy of the origin.
At $z_0=M$ alone the hidden value is $\relu{0}=0$ and the only direct term is $\zeta M=M$.
The prediction is therefore $\relu{J+M}=J+M$ since both summands are positive.

On the sum row ($x_0=2M$) the hidden preactivation is
\[
0+2M+\sum_i(\varepsilon a_i)\frac{K\sigma_i}{\varepsilon}
=2M+K\sum_i\sigma_i a_i
\]
by cancellation of $\varepsilon>0$.
The signed sum has magnitude at most $\sum_i|a_i|$ by the triangle inequality and $|\sigma_i|=1$.
Each of the $D$ summands is at most $U$ by definition, so $\sum_i|a_i|\le DU$.
The signed sum is at least the negative of its magnitude, so $\sum_i\sigma_i a_i\ge-DU$.
Multiplication by $K>0$ gives $K\sum_i\sigma_i a_i\ge-KDU$.
Multiplying $D\le L$ by $-KU<0$ reverses the order and gives $-KDU\ge-KLU$.
Since $2M>M$, $K>0$ and $D\le d\le L$, the score satisfies
\[
2M+K\sum_i\sigma_i a_i>M-KDU\ge M-KLU>0 .
\]
Indeed $10(U+1)=10U+10>U$ since $U>0$.
Multiplying by $KL>0$ and adding $10S>0$ gives $M>10KL(U+1)+10S>KLU$ by the choice of $M$.
The hidden ReLU therefore returns this score.

For each $j$, distributivity and commutativity give
$(a'_j-J)K\sigma'_j=K\sigma'_j a'_j-KJ\sigma'_j$.
Summing and factoring out the constants $K$ and $KJ$ gives the direct contribution
\[
\sum_j(a'_j-J)K\sigma'_j
=K\sum_j\sigma'_j a'_j-KJ\sum_j\sigma'_j
=K\sum_j\sigma'_j a'_j
\]
because the second signs sum to zero.
Adding the bias and the hidden value with readout one gives
\[
J+2M+K\left(\sum_i\sigma_i a_i+\sum_j\sigma'_j a'_j\right)=J+2M
\]
by the signed equation.
This is positive, so the prediction equals its label $J+2M$.

At a second-list pair $(h,y)$ for $j$, the hidden value is $\relu{b}=\relu{0}=0$.
Using $\zeta=1$ and $u_j=a'_j-J$ gives prediction
\[
\relu{J+0-h+(a'_j-J)}=\relu{a'_j-h}.
\]
This expression also covers $a'_j\le h$.
The loss over list $j$ is exactly $F_j(a'_j)$.
Since $a'_j$ is an entry, \Cref{loc:one-list} with $g_0=16$ and $H=1$ gives $F_j(a'_j)=\Lambda_j$.
Summing gives total second-list cost $\sum_j\Lambda_j$.

Consider the first-list triple for entry $a$ of list $i$.
For $\nu=-1,0,1$ the hidden score is
\[
b+\eta x_0+w_i=0+\varepsilon(-a+\nu\rho)+\varepsilon a_i
=\varepsilon(a_i-a+\nu\rho).
\]
Its positive part is $h_\nu=\varepsilon\relu{a_i-a+\nu\rho}$ by the homogeneity proved above, since $\varepsilon>0$.
The output gives $J+h_\nu$ because $J>0$, $h_\nu\ge0$ and the direct inputs are zero.

Write $h_-,h_0,h_+$ in order.
Subtracting the labels $J+A,J-2A,J+A$ cancels $J$ in each residual.
Expanding the three squares gives
\[
\begin{aligned}
&(h_--A)^2+(h_0+2A)^2+(h_+-A)^2\\
&=h_-^2-2Ah_-+A^2+h_0^2+4Ah_0+4A^2+h_+^2-2Ah_++A^2\\
&=6A^2+\sum_{\nu=-1}^1 h_\nu^2-2A(h_--2h_0+h_+),
\end{aligned}
\]
where $1+4+1=6$ and the terms linear in the hidden values share the factor $-2A$.
Factoring out $\varepsilon$ in their second difference gives center $a_i-a$ and shifts $\pm\rho$ in the ReLUs.
We may interchange $h_-$ and $h_+$ in this difference by commutativity since each has coefficient one.
\Cref{lem:triple-relu} with step $\rho>0$ and multiplier one therefore gives
\[
2A(h_--2h_0+h_+)=2A\varepsilon\relu{\rho-|a_i-a|}.
\]
This is the amount subtracted.
For $a=a_i$ it is $2A\varepsilon\rho=2\varepsilon\rho/(2\varepsilon\rho)=1$.
For $a\ne a_i$ the entries are distinct integers, so $|a_i-a|\ge1>\rho$.
Hence $\rho-|a_i-a|<0$ by subtraction, giving $\relu{\rho-|a_i-a|}=0$.
The chosen entry occurs exactly once because duplicates were removed.
Thus one unit per first list saves $D\cdot1=D$ in total.

By the triangle inequality,
\[
|a_i-a+\nu\rho|\le |a_i|+|a|+|\nu|\rho\le2U+1
\]
since $|\nu|\le1$ and $\rho<1$.
For any real $z$, if $z\ge0$ then $\relu{z}=z=|z|$, and if $z<0$ then $\relu{z}=0<|z|$.
Taking the positive part and multiplying by $\varepsilon>0$ gives $0\le h_\nu\le\varepsilon(2U+1)$.
Summing the squared bound for all $3N$ hidden values gives at most
\[
\begin{aligned}
3N\varepsilon^2(2U+1)^2
&=\frac{3N(2U+1)^2}{10^6 L^2(N+1)^2(U+1)^2}\\
&\le\frac{3N\cdot4(U+1)^2}{10^6 L^2(N+1)^2(U+1)^2}
=\frac{12N}{10^6 L^2(N+1)^2}\\
&\le\frac{12}{10^6 L^2}<\frac1{10^4L^2}=\rho^2 .
\end{aligned}
\]
We substituted $\varepsilon$ and used $1000^2=10^6$.
Then we squared $0<2U+1\le2(U+1)$ and canceled $(U+1)^2>0$.
Expanding the square gives $(N+1)^2-N=N^2+2N+1-N=N^2+N+1$ since $2N-N=N$.
This is positive since $N\ge1$, so adding $N$ gives $(N+1)^2>N$ and division by $(N+1)^2>0$ yields $N/(N+1)^2<1$.
The last inequality and equality in the display use $12\cdot10^4<10^6$ and $100^2=10^4$, respectively.
Let $E_h$ be the sum of the $3N$ hidden squares just bounded.
Each of the $N$ triples contributes the constant $6A^2$, so these constants sum to $6NA^2$.
Subtracting the total saving $D$ and adding the second-list costs gives the exact loss
\[
6NA^2+E_h-D+\sum_j\Lambda_j ,
\]
since all remaining rows cost zero.
Using $E_h<\rho^2$ in this sum gives total loss strictly below
\[
6NA^2-D+\rho^2+\sum_j\Lambda_j=\Lambda-D+\rho^2=\gamma .
\]

\emph{Soundness.}
Suppose a normalized assignment has total loss at most $\gamma$.
At a row with prediction $f$ and label $y$ let $e=f-y$ be its residual.
Since the other costs are nonnegative, $e^2\le\gamma$ and $|e|\le\sqrt\gamma<S$.
We will use the following comparison for two rows, with subscripts distinguishing their data.
By regrouping, $e_2-e_1=f_2-y_2-f_1+y_1=(f_2-f_1)-(y_2-y_1)$, so subtraction and the triangle inequality give
\[
|(f_2-f_1)-(y_2-y_1)|=|e_2-e_1|\le|e_2|+|e_1|<2S .
\]

On the first-list triples the labels exceed $S$ by the bound on $J-2A$.
On the ordinary, sum and padding rows they are at least $J=10S>S$.
Thus on all these rows $f=y+e\ge y-|e|>S-S=0$, so the output ReLU returns its preactivation.
We make no such assumption on the second lists.

On the ordinary row with $z_0=M$ alone and at the origin ($x_0=0$) all hidden inputs are zero.
Thus the hidden value is $\relu{b}$ on both rows, even when $b\ne0$.
The difference of the two active outputs is
\[
(c+s\relu{b}+M\zeta)-(c+s\relu{b})=M\zeta .
\]
Their labels differ by $(J+M)-J=M$, so $|M\zeta-M|<2S$ by the two-row comparison.
Since $M>0$, $|M\zeta-M|=M|\zeta-1|$, and dividing by $M$ gives $|\zeta-1|<2S/M=E$, so in particular $|\zeta-1|\le E$.

To read the list choices, use the coordinates
\[
X_i=\frac{b+w_i}{\varepsilon},\qquad Z_j=c+s\relu{b}+u_j .
\]
Here $\varepsilon>0$.
The common shifts $b/\varepsilon$ and $c+s\relu{b}$ cancel separately because the signs in each collection sum to zero.
Indeed
\[
\begin{aligned}
\sum_i\sigma_i X_i
&=\sum_i\sigma_i w_i/\varepsilon+(b/\varepsilon)\sum_i\sigma_i
=\sum_i\sigma_i w_i/\varepsilon,\\
\sum_j\sigma'_j Z_j
&=\sum_j\sigma'_j u_j+(c+s\relu{b})\sum_j\sigma'_j
=\sum_j\sigma'_j u_j .
\end{aligned}
\]

\emph{Loss on the second lists.}
For a second-list row $(h,y)$ of list $j$ we have $x=0$, $z_j=1$ and $z_0=-h$.
All hidden input terms vanish since $x=0$, leaving the hidden value $\relu{b}$.
Since $z_{j'}=0$ for every other list $j'$, we have $\sum_{j'} u_{j'}z_{j'}=u_j\cdot1=u_j$.
The output score is therefore
$c+s\relu{b}+u_j-\zeta h=Z_j-\zeta h$.
Every knot has $|h|\le U+1$.
Indeed the first is the smallest entry minus one, of magnitude at most $U+1$ by the triangle inequality.
Each later knot lies strictly between two entries in $[-U,U]$, so $-U<h<U$ and $|h|\le U\le U+1$.

On the $n_2$ second-list rows alone compare the fitted value of $\zeta$ with one.
Keep all other parameters fixed and take the fitted residuals as the starting values.
The same label cancels, so \Cref{lem:relu-lipschitz} gives
\[
\begin{aligned}
|(\relu{Z_j-h}-y)-(\relu{Z_j-\zeta h}-y)|
&\le |(Z_j-h)-(Z_j-\zeta h)|\\
&=|\zeta h-h|=|(\zeta-1)h|\\
&=|\zeta-1|\cdot |h|\le E(U+1).
\end{aligned}
\]
That inequality applies to both real scores even if either prediction is zero.
The final bound follows by multiplying the calibration bound $|\zeta-1|\le E$ by the knot bound $|h|\le U+1$ since all factors are nonnegative.
By the third bound on $E$, multiplying by $U+1>0$ and canceling gives
\[
E(U+1)\le\frac{\rho^2}{10n_2 S}\le1<S .
\]
Indeed $\rho^2<1$ and $10n_2 S\ge1$ since $n_2\ge2$ and $S>1$.

Each starting residual has magnitude at most $\sqrt\gamma<S$ because its square is at most the total loss.
Thus the single-row square bound in \Cref{lem:relu-lipschitz} applies with $T_*=S$.
With $u$ the actual residual and $u'$ the residual at $\zeta=1$, adding $u^2$ to the comparison gives
$(u')^2\le u^2+3S|u'-u|\le u^2+3S\rho^2/(10n_2 S)$ by the change bound and $3S>0$.
Adding the changes in the squares bounds the increase in second-list cost by
\[
n_2\cdot 3S\cdot\frac{\rho^2}{10n_2 S}
=\frac{3\rho^2}{10}<\rho^2
\]
since $n_2,S>0$, $3<10$ and $\rho^2>0$.

At $\zeta=1$ the residual is $\relu{Z_j-h}-y$ on each such row of list $j$.
Grouping the squares by list and applying the definition of $F_j$ to each inner sum gives
\[
\sum_{j=1}^{R}\sum_{(h,y)\text{ in list }j}(\relu{Z_j-h}-y)^2=\sum_{j=1}^{R} F_j(Z_j).
\]
This is less than the actual second-list cost plus $\rho^2$.
Subtracting $\rho^2$, the actual second-list cost is greater than $\sum_j F_j(Z_j)-\rho^2$.

\emph{Loss on the first lists, readout sign and $\eta$-calibration.}
For a triple at entry $a$ of list $i$, substitute $x_i=1$ and $x_0=\varepsilon(-a+\nu\rho)$ for $\nu=-1,0,1$.
Distributing $\eta$ gives $\eta\varepsilon(-a+\nu\rho)=\varepsilon(-\eta a+\nu\rho\eta)$ by commutativity.
Factoring out $\varepsilon$ then gives the hidden preactivation
\[
b+w_i+\eta\varepsilon(-a+\nu\rho)
=\varepsilon(X_i-\eta a+\nu\rho\eta)
\]
since $\varepsilon X_i=b+w_i$.
By positive homogeneity with $\varepsilon>0$ and output activity, the prediction minus $J$ is
\[
d_\nu=c-J+s\varepsilon\relu{X_i-\eta a+\nu\rho\eta}.
\]
The direct inputs are zero here.
Write $d_-,d_0,d_+$ for these three values in order.
Subtracting $J$ from the labels gives $A,-2A,A$.
The residual is unchanged since $(f-J)-(y-J)=f-y$ by cancellation, with no sign restriction on $f-J$.
The triple expansion from completeness used only the square identity, so replacing the three hidden values there by these real $d_\nu$ gives loss
\[
\begin{aligned}
&(d_--A)^2+(d_0+2A)^2+(d_+-A)^2\\
&=6A^2+\sum_{\nu=-1}^1d_\nu^2-2A(d_--2d_0+d_+).
\end{aligned}
\]

The offset contributes $(1-2+1)(c-J)=0$ to the second difference.
The remaining ReLUs share the factor $s\varepsilon$, have center $X_i-\eta a$ and shifts $\pm\rho\eta$.
\Cref{lem:triple-relu} applies for all real $\eta$ and $\rho>0$ (negating $\eta$ swaps the two endpoints, and $\eta=0$ makes both sides zero).
Since $2A\varepsilon=2\varepsilon/(2\varepsilon\rho)=1/\rho$ by canceling $2\varepsilon>0$, it gives
\[
2A(d_--2d_0+d_+)=s\rho^{-1}\relu{\rho|\eta|-|X_i-\eta a|}.
\]
If $s=-1$, then $-2A(d_--2d_0+d_+)=\rho^{-1}\relu{\rho|\eta|-|X_i-\eta a|}\ge0$ on every triple, so each of the $N$ triples has loss at least $6A^2$ and the total first-list loss is at least $6NA^2$.
Since the first and second lists use disjoint row occurrences and $F_j(Z_j)\ge\Lambda_j$ for each $j\in[R]$ by \Cref{loc:one-list}, dropping all other nonnegative costs yields
\[
\Lambda-D+\rho^2=\gamma
\ge 6NA^2+\sum_{j=1}^R F_j(Z_j)-\rho^2
\ge 6NA^2+\sum_{j=1}^R\Lambda_j-\rho^2
=\Lambda-\rho^2.
\]
Subtracting $\Lambda-D-\rho^2$ gives $2\rho^2\ge D$, contradicting $D\ge2$ and $\rho=1/(100L)\le1/400$ (since $L=d+r\ge D+R\ge4$, so $2\rho^2<1<2\le D$).
Hence $s=1$.

Let $f_0(x_0)=c+\relu{b+\eta x_0}$ denote the prediction at $x_0\in\{0,M,2M\}$ with all other inputs zero, using output activity and $s=1$.
The labels at $M$ and zero differ by $(J+M)-J=M$.
For any pair with $y_2-y_1=M$, the lower side of the two-row absolute value bound gives $-2S<(f_2-f_1)-M$.
Adding $M$ gives $M-2S<f_2-f_1$.
Subtracting $2S$ from $M>10S$ gives $M-2S>10S-2S=8S>0$ since $S>0$.
At $M$ and zero we therefore have
\[
0<M-2S<f_0(M)-f_0(0)=\relu{b+M\eta}-\relu{b},
\]
using $M>10S$ and cancellation of $c$.
It follows that $\relu{b+M\eta}>\relu{b}\ge0$.
A positive ReLU value equals its argument, so $b+M\eta>0$ and $b+M\eta>\relu{b}=\max\{0,b\}\ge b$.
Subtracting $b$ gives $M\eta>0$, so division by $M>0$ gives $\eta>0$.
Also $b+2M\eta=(b+M\eta)+M\eta>0$.
We can therefore subtract the two affine predictions to get
\[
f_0(2M)-f_0(M)=(c+b+2M\eta)-(c+b+M\eta)=M\eta .
\]
The labels differ by $(J+2M)-(J+M)=M$, so $|M\eta-M|<2S$ by the two-row comparison.
Dividing by $M>0$ gives $|\eta-1|<2S/M=E$, so $|\eta-1|\le E$.

Since $s=1$ and $\eta>0$, each triple contributes $\rho^{-1}\relu{\rho\eta-|X_i-\eta a|}$, and summing these subtracted amounts for each $i$ gives the gain
\[
g_i=\rho^{-1}\sum_{a\text{ in list }i}\relu{\rho\eta-|X_i-\eta a|}.
\]
The $N$ triples each contribute $6A^2$ besides the gain and the nonnegative squares.
Dropping the squares gives total first-list loss at least $6NA^2-\sum_i g_i$.
A term is positive exactly when $|X_i-\eta a|<\rho\eta$.
At equality or farther away it vanishes.
For distinct integer entries $a,a'$ of the same list,
\[
|\eta a-\eta a'|=\eta|a-a'|\ge\eta
\]
since $\eta>0$ and $|a-a'|\ge1$.
If both terms were positive, the triangle inequality would give
\[
|\eta a-\eta a'|\le|\eta a-X_i|+|X_i-\eta a'|<2\rho\eta<\eta ,
\]
where multiplying $2\rho\le2/100<1$ by $\eta>0$ gives the last comparison.
This contradiction leaves at most one positive term.
It is at most $\rho\eta$ before division since the subtracted distance is nonnegative.
Even if there is no positive term, the sum before division lies in $[0,\rho\eta]$.
Dividing by $\rho>0$ gives $0\le g_i\le\eta$.

\emph{Recovering the entries.}
The first and second lists use disjoint row occurrences even if some inputs coincide.
The strict lower bound on the second-list cost also holds with $\ge$ in place of $>$.
Dropping all remaining nonnegative costs and inserting the two lower bounds into the feasibility inequality gives
\[
\Lambda-D+\rho^2=\gamma
\ge 6NA^2-\sum_i g_i+\sum_j F_j(Z_j)-\rho^2 .
\]
Substitute $\Lambda=6NA^2+\sum_j\Lambda_j$ and subtract $6NA^2$ from both sides.
Then
\[
\sum_j\Lambda_j-D+\rho^2\ge-\sum_i g_i+\sum_jF_j(Z_j)-\rho^2 .
\]

Since $g_i\le\eta$, we seek a bound on the sum of the nonnegative differences $\eta-g_i$.
Add $D\eta-\sum_j\Lambda_j+\rho^2$ to both sides to get
\[
\begin{aligned}
2\rho^2+D(\eta-1)
&\ge D\eta-\sum_i g_i+\sum_j(F_j(Z_j)-\Lambda_j)\\
&=\sum_i(\eta-g_i)+\sum_j(F_j(Z_j)-\Lambda_j).
\end{aligned}
\]
On the left the baseline sums cancel, the two copies of $\rho^2$ add and $D\eta-D=D(\eta-1)$.
On the right the two terms $-\rho^2+\rho^2$ cancel.
We grouped the second-list terms by $j$ and used $D\eta=\sum_i\eta$ since there are $D$ first lists.
Since $\eta-1\le|\eta-1|\le E$ and $0<D\le L$, multiplying by $D$ gives $D(\eta-1)\le DE$.
Using the first bound on $E$ gives
\[
\begin{aligned}
\sum_i(\eta-g_i)+\sum_j(F_j(Z_j)-\Lambda_j)
&\le2\rho^2+DE\\
&\le2\rho^2+L\frac{\rho^2}{10L}
=\frac{21}{10}\rho^2\le3\rho^2 .
\end{aligned}
\]
Here $D\le L$ and $E\ge0$ give $DE\le LE$.
Since $L\ge1$, we can cancel $L$ in $L\rho^2/(10L)=\rho^2/10$.
The coefficient is $2+1/10=(20+1)/10=21/10\le30/10=3$, and $\rho^2\ge0$ preserves this comparison.

For each first list the gain bound $g_i\le\eta$ gives $\eta-g_i\ge0$ by subtraction.
For each signed second list apply \Cref{loc:one-list} with $g_0=16$ and $H=1$ at the real argument $Z_j$.
Its excess is at least $\min\{1^2,16^2/8\}=1$ or at least a squared distance to an entry, so it too is nonnegative.
Dropping all but one of these nonnegative summands cannot increase their sum, so each is at most $3\rho^2$.

Since $L\ge1$, we have $0<\rho=1/(100L)\le1/100$.
Squaring gives $\rho^2\le1/10000$, and $10L\ge10$ gives $E\le\rho^2/(10L)\le1/(10000\cdot10)=1/100000$.
For comparison, $3/10000=30/100000$ and $99999>30$.
Negating $|\eta-1|\le E$ reverses the inequality, giving $-E\le-|\eta-1|\le\eta-1$ by the definition of absolute value.
Adding one and using the numerical comparisons above gives
\[
\eta\ge1-E\ge\frac{99999}{100000}>\frac{3}{10000}\ge3\rho^2 .
\]
For each $i$ we have $\eta-g_i\le3\rho^2$.
Adding $g_i$ and subtracting $3\rho^2$ gives $g_i\ge\eta-3\rho^2>0$.
The summands before division by $\rho>0$ are nonnegative positive parts.
If none were positive, all would be zero and $g_i=0$, a contradiction.
Thus some term is positive, and the disjointness proved above allows only one.
Choose its unique contributing entry $a_i$.
The contributing term has $\rho\eta-|X_i-\eta a_i|>0$ by the positive-part test above, so $|X_i-\eta a_i|<\rho\eta$.

From $E\le\rho/(10U)$ we get $UE\le\rho/10$ by multiplication by $U>0$, and $E\le\rho/10$ since $U\ge1$.
Also $\eta\le1+E$ since $\eta-1\le|\eta-1|\le E$.
Inserting and subtracting $\eta a_i$ gives
\[
\begin{aligned}
|X_i-a_i|
&=|(X_i-\eta a_i)+(\eta-1)a_i|\\
&\le |X_i-\eta a_i|+|\eta-1|\cdot |a_i|\\
&<\rho(1+E)+EU\\
&\le\rho(1+\rho/10)+\rho/10
=\rho(1+\rho/10+1/10)<2\rho .
\end{aligned}
\]
The first inequality is the triangle inequality.
For the next line use $|X_i-\eta a_i|<\rho\eta\le\rho(1+E)$ since $\rho>0$ and $\eta\le1+E$.
Also $|\eta-1|\cdot|a_i|\le EU$ by multiplying the two nonnegative magnitude bounds.
The last uses the two estimates on $E$ and $UE$, then $\rho/10<1/10$ since $\rho<1$.
Thus $1+\rho/10+1/10<1+2/10<2$.

For each $j$ the second-list excess is at most $3\rho^2\le3/10000<1=\min\{1^2,16^2/8\}$.
This rules out the first alternative of the one-list induction.
Thus for some entry $a'_j$ we have
\[
(Z_j-a'_j)^2\le F_j(Z_j)-\Lambda_j\le3\rho^2 .
\]
Taking nonnegative square roots gives $|Z_j-a'_j|\le\sqrt3 \rho<2\rho$ since $3<4$ and $\rho>0$.
Pick one such entry independently for each list.
No uniqueness is needed, since the estimate below uses only the distance bound for each chosen entry.

We now apply the sum row at $x_0=2M$.
Set
\[
W=K\sum_i\sigma_i w_i/\varepsilon=K\sum_i\sigma_i X_i,\qquad
V=K\sum_j\sigma'_j u_j=K\sum_j\sigma'_j Z_j
\]
by the sign-cancellation equalities above.
For each $i\in[D]$, we have $|a_i|\le U$ and $|X_i-a_i|<2\rho=2/(100L)\le 1/50<1$, so the triangle inequality gives $|X_i|\le|a_i|+|X_i-a_i|<U+1$.
Since $K>0$, $|\sigma_i|=1$, and $D\le d\le L$,
\[
|W|=K\left|\sum_i\sigma_i X_i\right|\le K\sum_i|X_i|<KD(U+1)\le KL(U+1).
\]
From calibration we have $b+M\eta>0$ and $\eta\ge 1-E>1/2$ (since $E\le\rho^2/(10L)<1/2$), so
\[
b+2M\eta=(b+M\eta)+M\eta>0+M/2=M/2 .
\]
By the choice of $M$ we have $M>10KL(U+1)$, so $M/2>5KL(U+1)>KL(U+1)>|W|$.
Hence $b+2M\eta+W\ge(b+2M\eta)-|W|>M/2-M/2=0$, so the hidden ReLU is strictly active on the sum row.
The hidden ReLU is also active on the ordinary row at $x_0=2M$, both outputs are active, and $s=1$, so their predictions are $c+b+2M\eta+W+V$ and $c+b+2M\eta$, respectively.
Both rows have label $J+2M$, so the two-row comparison with label difference zero gives $|W+V|<2S$.
Dividing by $K>0$ yields
\[
\left|\sum_i\sigma_i X_i+\sum_j\sigma'_j Z_j\right|=\frac{|W+V|}{K}\le\frac{2S}{K}.
\]

By distribution and cancellation,
\[
\sigma_i a_i=\sigma_i(a_i-X_i)+\sigma_i X_i,\qquad
\sigma'_j a'_j=\sigma'_j(a'_j-Z_j)+\sigma'_j Z_j .
\]
Summing and collecting the two coordinate sums gives
\[
\begin{aligned}
\sum_i\sigma_i a_i+\sum_j\sigma'_j a'_j
&=\sum_i\sigma_i(a_i-X_i)+\sum_j\sigma'_j(a'_j-Z_j)\\
&\quad+\sum_i\sigma_i X_i+\sum_j\sigma'_j Z_j .
\end{aligned}
\]
By the triangle inequality and the unit magnitudes of the signs,
\[
\begin{aligned}
\left|\sum_i\sigma_i a_i+\sum_j\sigma'_j a'_j\right|
&\le\sum_i|a_i-X_i|+\sum_j|a'_j-Z_j|
+\left|\sum_i\sigma_i X_i+\sum_j\sigma'_j Z_j\right|\\
&\le2(D+R)\rho+2S/K .
\end{aligned}
\]

Negation preserves absolute value, so
$|a_i-X_i|=|-(X_i-a_i)|=|X_i-a_i|$ and $|a'_j-Z_j|=|-(Z_j-a'_j)|=|Z_j-a'_j|$.
For the second line, replace each of the $D+R$ distances by its weak upper bound $2\rho$, giving $(D+R)2\rho=2(D+R)\rho$.
The remaining absolute value is at most $2S/K$ by the comparison of the two rows at $2M$.
Even rounding gives $D+R\le d+r=L$.
Also $2S/K=2S\rho/(10S)=\rho/5$ since $S>0$.
Multiplying $D+R\le L$ by $2\rho>0$ gives $2(D+R)\rho\le2L\rho$.
Adding $2S/K$ and substituting its value gives
\[
2(D+R)\rho+2S/K\le2L\rho+2S/K=2L\rho+\rho/5 .
\]
With $\rho=1/(100L)$ we have $2L\rho=2L/(100L)=1/50$ by $L>0$, and $\rho/5=1/(5\cdot100L)=1/(500L)$.
Multiplying the numerator and denominator of $1/50$ by ten gives $10/500$.
Since $500L\ge500>0$, taking reciprocals gives $1/(500L)\le1/500$, so
\[
2L\rho+\rho/5=\frac1{50}+\frac1{500L}
\le\frac{10}{500}+\frac1{500}=\frac{11}{500}<1 .
\]
All selected entries and signs are integral, so their signed sum is an integer.
Every nonzero integer has magnitude at least one, forcing this sum to be zero.
Multiplying each selected entry by its sign recovers $16$ times the corresponding original group total, so dividing by $16>0$ shows that the original group totals sum to zero.
Taking a realizing tuple for each disjoint group therefore gives a choice from every source list with total zero.

\emph{Encoding the construction.}
For fixed $\ell,p,q$ we bound all sizes as functions of $n$.
Write $B_1=p\theta+q(1-\theta)$.
Since $0<\theta<1$, multiplying $p\ge\min\{p,q\}$ and $q\ge\min\{p,q\}$ by $\theta>0$ and $1-\theta>0$ gives
\[
p\theta\ge\min\{p,q\}\theta,\qquad q(1-\theta)\ge\min\{p,q\}(1-\theta).
\]
Adding and factoring out the minimum gives
\[
B_1\ge\min\{p,q\}\left(\theta+(1-\theta)\right)=\min\{p,q\}\ge1.
\]
The ceiling defining $L$ adds less than one, so
\[
L<\frac{\ell+2(p+q)}{B_1}+1
\le\frac{\ell+2(p+q)}{\min\{p,q\}}+1 .
\]
For the second inequality, reciprocation gives $1/B_1\le1/\min\{p,q\}$ since both denominators are positive.
Multiplication by $\ell+2(p+q)>0$ and addition of one preserve the order.
Thus $L$ and the counts $D,R\le L$ are bounded in terms of $\ell,p,q$.

Each partial or complete group sum uses at most $\ell$ integers of magnitude at most $n^\ell$.
By the triangle inequality its magnitude is at most $\ell n^\ell$.
Multiplying by $16$ times the sign scales every magnitude by $16$, an empty sum is zero and $16\ell n^\ell\ge1$, so $U\le16\ell n^\ell$.
Summing the first-list counts gives $N\le Dn_*^p\le Dn^p$ since $n_*\le n$.
A nonempty second list with $s$ distinct entries gives one initial pair and two for each of the $s-1$ gaps by \Cref{loc:one-list}.
This is $1+2(s-1)=2s-1$ rows, one for a singleton.
Multiplying by $16$ times the sign preserves the count and removing duplicates cannot increase it, so $s\le n_*^q$.
For each second list, multiplying $s\le n_*^q$ by two and subtracting one gives $2s-1\le2n_*^q-1$.
Summing the common upper bound over the $R$ lists gives
\[
n_2\le R(2n_*^q-1)\le R(2n^q-1)
\]
by $n_*\le n$.

All second-list knots and labels are integers, with $|h|\le U+1$ as shown above.
For a gap $\Delta=16\bar\Delta$ after $t$ entries, $c_{\mathrm{gap}}=2t-1\le2n^q$ and $\Delta\le2U$ give $\bar\Delta\le U/8\le U$, so the larger gap label is $(8c_{\mathrm{gap}}+23)\bar\Delta\le(16n^q+23)U$.
Adding one also covers the initial label $1$, so every second-list label is a positive integer bounded by $1+(16n^q+23)U$.
Since $\sum_j\Lambda_j$ sums at most $n_2$ squared gap labels, it is a nonnegative integer bounded by $n_2(1+(16n^q+23)U)^2$.

The reciprocals $1/\rho=100L$ and $1/\varepsilon=1000L(N+1)(U+1)$ are polynomially bounded positive integers, so
\[
A=\frac{(100L)\cdot1000L(N+1)(U+1)}2
\]
is a polynomially bounded integer (since $100L$ is even), and hence $\Lambda=6NA^2+\sum_j\Lambda_j$, $S=2+\Lambda$, $J=10S$, and $K=10S(100L)$ are all polynomially bounded integers.
Using $\rho=1/(100L)$ gives the cutoff as the single rational
\[
\gamma=\frac{(\Lambda-D)(100L)^2+1}{(100L)^2}
\]
with polynomially bounded integer numerator and denominator.

Since $1/\rho=100L$, squaring gives $1/\rho^2=(100L)^2$.
Multiplying by these reciprocals in the last three candidates for $M$ gives
\[
\begin{aligned}
\frac{20SL}{\rho^2}&=20SL(100L)^2,\\
\frac{20SU}{\rho}&=20SU(100L),\\
\frac{20n_2(U+1)S^2}{\rho^2}&=20n_2(U+1)S^2(100L)^2.
\end{aligned}
\]
Like the first candidate $10KL(U+1)+10S+1$, each uses a fixed number of sums and products of polynomially bounded integers.
Their maximum is at most their sum since all four are positive, so $M$ is polynomially bounded as well.

For a triple with $\nu=-1,0,1$, substituting $\rho=1/(100L)$ gives
$-a+\nu\rho=(-(100L)a+\nu)/(100L)$ by using a common denominator.
Multiplying by $\varepsilon$ gives the input coordinate
\[
\varepsilon(-a+\nu\rho)
=\frac{-(100L)a+\nu}{(100L)\cdot1000L(N+1)(U+1)} .
\]
By the triangle inequality, $|a|\le U$ and $|\nu|\le1$ give
$|-(100L)a+\nu|\le100L|a|+|\nu|\le100LU+1$.
Since $|\sigma_i|=|\sigma'_j|=1$ and $K,\varepsilon>0$, multiplicativity gives $|K\sigma_i/\varepsilon|=K/\varepsilon$ and $|K\sigma'_j|=K$.
Substituting $K$ and $1/\varepsilon$ gives $K/\varepsilon=10S(100L)\cdot1000L(N+1)(U+1)$.
Both magnitudes are therefore products of a fixed number of polynomially bounded integers.
Apart from these offsets and the triple coordinates just bounded, the inputs use negated knots $-h$, zeros, ones and the integers $M,2M$.

The ordinary, sum and padding labels are among $J,J+M,J+2M$, in increasing order since $M>0$.
The first-list labels satisfy $|J+A|\le J+A$ and $|J-2A|\le J+2A$ by the triangle inequality.
Thus all these integer labels have magnitude at most $J+2M+2A$ since $M,A>0$.
Applying \Cref{lem:poly-power} to these finitely many fixed-degree polynomial bounds in $n$ (for fixed $\ell,p,q$) gives a common exponent $b_{\ell,p,q}$ bounding all field and cutoff magnitudes by $(n+1)^{b_{\ell,p,q}}$ and hence giving $O_{\ell,p,q}(\log(n+1))$ bits per field.
This includes fields of fixed length such as zero since $\log(n+1)\ge1$ for $n\ge1$.

\emph{Row count and construction time.}
There are $3N$ first-list rows, $n_2$ second-list rows, $3+1$ ordinary rows and one sum row.
Multiplying $q/p<\alpha\le1$ by $p>0$ gives $q<p\alpha\le p$.
Thus $n^q\le n^p$ since $n\ge1$, with equality for $n=1$ since $1^q=1^p=1$.
Therefore
\[
\begin{aligned}
m_0&=3N+n_2+5\le3D n^p+R(2n^q-1)+5
\le(3D+2R+5)n^p,\\
n_*^p&\le m=\max\{m_0,n_*^p\}\le(3D+2R+5)n^p .
\end{aligned}
\]
Here $R(2n^q-1)=2Rn^q-R\le2Rn^q\le2Rn^p$ since $R>0$.
Also $5\le5n^p$ and $n_*^p\le n^p\le(3D+2R+5)n^p$ since the coefficient is at least one.
Thus $m=O_{\ell,p,q}(n^p)$.

Read the at most $\ell n$ source entries, checking for empty lists and finding $n_*$ by \Cref{lem:ksum-scan}.
This takes $\widetilde O_\ell(n)$ bit operations, covered by $n\le n^p$ since $p\ge1$.
For each group start with the sole empty sum zero.
For every sum of the lists processed so far, scan the next list and add each entry to this sum.
This extends every previous tuple by every possible next choice, hence generates all partial sums by induction.
After $t$ lists the product bound gives at most $n^t\le n^p$ sums since $n\ge1$ and we have $t\le p$ in a first group or $t\le q<p$ in a second group.
For a group with no lists, the initial singleton $\{0\}$ remains unchanged.

Keep the previous sum while scanning and rewinding the next list.
Let $u$ count the previous sums with repetitions and let $v$ count the entries in the next list.
Each previous sum gives $v$ new sums, for a total of $uv$.
A forward scan visits all $v$ entries, and a rewind crosses at most the same $v$ entries in reverse order.
With one scan and at most one rewind per previous sum, this gives $uv$ forward visits and at most $uv$ visits on the rewinds.
Reading the previous sums takes $u\le uv$ reads since the next list is nonempty and hence $v\ge1$.
The visits total at most $uv+uv+u\le uv+uv+uv=3uv$.
Thus reading the previous sums and the scans take linear work in the number generated up to polynomial factors in the field length.

Keep the previous sums on one tape and append each new sum to a second tape.
The $uv$ sums take $uv$ writes and at most $uv$ more visits to rewind that tape.
Rewind the old tape in at most $u$ visits, clearing its entries on the way.
Exchange the roles of the tapes so the new sums can be read from the beginning at the next stage.
Including the earlier visits gives at most $3uv+uv+uv+u\le 3uv+uv+uv+uv=6uv$ visits since $u\le uv$.

Partial sums have magnitude at most $\ell n^\ell$, so each signed addition uses polynomial time in $\log(n+1)$ for fixed parameters by \Cref{lem:signed-tm-arith}.
There are at most $p$ stages per group and at most $L$ groups.
Indeed rounding down gives $D+R\le d+r=L$.
Thus at most $Lp$ stages each generate at most $n^p$ sums, for at most $Lp\cdot n^p$ in total.
Since $uv\le n^p$ at each stage, the visits total at most $Lp\cdot 6n^p=6Lpn^p$ by multiplication and regrouping.
Reading or writing a field and adding signed entries cost at most a fixed polynomial in $\log(n+1)$ by the same length and arithmetic bounds.
Multiplying by the visit count therefore gives at most $6Lpn^p$ times that polynomial.
There is also one initial write of zero per group, including groups with no lists.
These writes number at most $L\le Lpn^p$ since $p,n\ge1$.
Adding them gives at most $6Lpn^p+Lpn^p=7Lpn^p$ visits, each covered by the same polynomial since zero fits in one magnitude bit.
Since $L,p$ are fixed for the chosen parameters, the generation cost is $\widetilde O_{\ell,p,q}(n^p)$ bit operations.

Multiply each group sum by $16$ times its sign (appending four low zero bits to nonzero magnitudes and leaving zero unchanged) and sort each group using \Cref{lem:signed-sort}.
Each list has length $s\le n^p$ and the magnitude bound $16\ell n^\ell$ gives $O_\ell(\log(n+1))$ bits per entry.
For $s\ge2$ we have $s+2\le 2s$, so $\log(s+2)\le \log(2s)=1+\log s\le 2\log s\le 2p\log(n+1)$ (since $s\le n^p\le(n+1)^p$ and $\log s\ge1$), and shorter lists ($s\le 1$) are sorted in $O(1+s(b+1))$ bit steps.
With $b$ the maximum magnitude length in this list, $b+1=O_\ell(\log(n+1))$ since $\log(n+1)\ge1$.
For $s\ge2$, multiplying the nonnegative bounds gives
\[
s(b+1)\log(s+2)\le n^p(b+1)\cdot 2p\log(n+1)=O_{\ell,p}(n^p\log^2(n+1)).
\]
For the scan, padding and translations, bound the fixed polynomial in $b$ by $C(b+1)^e$ with $C>0$ and integer $e\ge0$.
Indeed, take $e$ at least its degree and $C$ larger than the sum of the absolute values of its coefficients, since $b^i\le(b+1)^e$ for $0\le i\le e$ and $b\ge0$.
Choose $C_\ell$ with $b+1\le C_\ell\log(n+1)$ by the length bound above.
Multiplying these nonnegative bounds gives
\[
sC(b+1)^e\le n^p C(C_\ell\log(n+1))^e
= C C_\ell^e n^p\log^e(n+1).
\]
The tilde absorbs the fixed power of the logarithm.
The scan, padding and translations cost $O(s\operatorname{poly}(b))=\widetilde O_{\ell,p,q}(n^p)$ by the same length bounds.
Thus the cost is $\widetilde O_{\ell,p,q}(n^p)$ bit operations since there are at most $L$ groups and $L$ is fixed for these parameters.

Scan each sorted list to remove consecutive duplicates (as in \Cref{lem:ksum-to-ad}), keeping one copy per value.
Start $N$ and $n_2$ at zero and $U$ at one.
For each retained value set $U$ to the larger of $U$ and its absolute value.
Count each retained value in the first collection once toward $N$.
In each list of the second collection add one to $n_2$ for the first retained value and two for each later one, since the first gives one row and each new gap gives two.
These comparisons and additions take polynomial time in $\log(n+1)$ per entry since the counts and magnitudes are polynomially bounded.
Scan the second lists in order (resetting $t=1$ at the first entry of each list) to compute the integer gap labels and accumulate the integer baseline $\sum_j\Lambda_j$.
At each gap $\Delta=a_{t+1}-a_t$, both $a_t$ and $a_{t+1}$ are multiples of $16=2^4$, so their positive difference $\Delta$ is a multiple of $2^4$; its binary expansion therefore has zeros in bit positions $0,1,2,3$, and dropping those four low zero bits divides every remaining place value by $2^4=16$, giving the exact integer $\bar\Delta=\Delta/16$.
Then set $c_{\mathrm{gap}}=2t-1$, add $((8c_{\mathrm{gap}}-7)\bar\Delta)^2+((8c_{\mathrm{gap}}+23)\bar\Delta)^2$ to the baseline, and increment $t$.
Partial sums are bounded by the full baseline since the squares are nonnegative.

First form $A$ by halving the even factor $100L$ with a one-bit right shift and multiplying by $1000L(N+1)(U+1)$.
Then form the integer $\Lambda=6NA^2+\sum_j\Lambda_j$, set $S=2+\Lambda$, $J=10S$, and $K=10S(100L)$ since $1/\rho=100L$.
Evaluate the four integers defining $M$ by using $100L$ for $1/\rho$ and keep the largest by three comparisons.
Start with the first value and retain the larger of the current value and the next at each of the three remaining positions.
After each comparison the retained value is the largest seen so far, since only the new value can exceed the previous maximum.
For $\gamma$, use the single fraction above with denominator $(100L)^2$ and integer numerator $(\Lambda-D)(100L)^2+1$.
The remaining shared constants thus take a fixed number of sums, differences, products and comparisons on integers of $O_{\ell,p,q}(\log(n+1))$ bits by the size bounds above, with polynomial cost in that length by \Cref{thm:rational}.

Compute $n_*^p$ by starting at one and multiplying by $n_*$ exactly $p$ times.
All intermediate powers are at most $n^p$ since $1\le n_*\le n$, so the same bit bound applies.
A further scan generates the $m_0$ rows, then copies of the origin until the row count reaches $m$.
The row counter never exceeds $m$, so the binary length estimate, monotonicity and the logarithm rules give
\[
1+\log m\le 1+\log(3D+2R+5)+p\log n=O_{\ell,p,q}(\log(n+1)).
\]
Here $D,R$ are fixed for the chosen graph and $\log(n+1)$ dominates both one and $\log n$.

For each triple use the numerator $-(100L)a+\nu$ and denominator $(100L)\cdot1000L(N+1)(U+1)$ computed in the size bound above.
The two input blocks give $(d+1)+(r+1)=d+r+2=L+2$ coordinates per row since $r=L-d$.
Writing these coordinates and one label takes a bounded number of operations per row at fixed graph.
Including the cutoff, this takes $\widetilde O_{\ell,p,q}(n^p)$ bit operations overall since there are $O_{\ell,p,q}(n^p)$ rows and the extra factors are polynomial in $\log(n+1)$.

\leavevmode\phantomsection\label{loc:promise}\emph{The miss promise.}
All labels are positive, so the subtracted baseline in the miss budget is zero and $B=\gamma>0$.
Recall the label bounds from \emph{The sample} above.
The first-list triples have minimum label $J-2A\ge8S>S$, and the ordinary, sum and padding labels are at least $J=10S>S$.
Thus every row outside the second lists has label above $S>\sqrt\gamma$.
Even one such square exceeds $B$, and the other squares are nonnegative.
Thus any affordable set is contained in the $n_2$ second-list rows, giving $k\le n_2$.

Since $q/p<\alpha$ gives $p\alpha-q>0$, put $T=(2R)^{1/(p\alpha-q)}$.
Fix $n_0=\lfloor T\rfloor+1$, an integer strictly greater than $T$ by the floor inequality.
For fixed $\alpha,\theta,p,q$ and arity $\ell$, the group count $R$ is fixed.
Thus $n_0$ is independent of the input lists.
The separate program for this graph allowed by \Cref{def:coefficient} can store $n_0$ for an integer comparison with $n_*$.
If $n_*\ge n_0$, raising both comparisons to the positive power $p\alpha-q$ gives $n_*^{p\alpha-q}\ge n_0^{p\alpha-q}>2R$.
Indeed, $(2R)^{1/(p\alpha-q)}$ raised to that power equals $(2R)^{(p\alpha-q)/(p\alpha-q)}=2R$ by the power rule and $p\alpha-q>0$.
Multiplying by $n_*^q>0$ gives $2Rn_*^q<n_*^{p\alpha-q}n_*^q=n_*^{p\alpha}=(n_*^p)^\alpha$ by the power rules.
In the product the exponents add to $(p\alpha-q)+q=p\alpha$ by cancellation.
Using $m\ge n_*^p$ and $\alpha>0$ now gives
\[
k\le n_2\le R(2n_*^q-1)\le2R n_*^q<n_*^{p\alpha}\le m^\alpha .
\]
Here $R(2n_*^q-1)=2Rn_*^q-R\le2Rn_*^q$ since $R\ge2$.
Thus the training instance satisfies the promise without evaluating a real power in the program.

If $n_*<n_0$, decide the source problem directly after the input scan.
There are at most $n_*^\ell\le n_0^\ell$ tuples since each of the $\ell$ lists has length at most $n_*$.
For each tuple add the chosen entries and test for zero, accepting exactly when some test succeeds.
Even scanning all lists for each tuple reads at most $\ell n_0$ entries per tuple.
Multiplying by the tuple count bounds the total number of entries read in these checks by $n_0^\ell\cdot\ell n_0=\ell n_0^{\ell+1}$.
Each partial sum has magnitude at most $\ell n^\ell$ as above.
Thus at fixed arity and fixed $p,q,\alpha,\theta$ the number of operations is bounded, each taking polynomial time in $\log(n+1)$ by the same arithmetic estimate.
Combining both branches (the empty-list scan is already included in the construction cost, and since $n^p\ge1$ the direct tuple checks take $\widetilde O_{\ell,p,q,\alpha,\theta}(n^p)$ time with dependence on $\alpha,\theta$ through $n_0$) establishes the stated $\widetilde O_{\ell,p,q,\alpha,\theta}(n^p)$ running-time bound.

\leavevmode\phantomsection\label{loc:ratio}\emph{Parameter ratio and total bit length.}
For each sufficiently large even $\ell$, fix the graph $G_L$ above; the integers $L,d,r,D,R$ are fixed for this arity because $\theta,p,q$ are fixed, and are stored in the reduction machine (which therefore needs no computation of $\theta$).
The $m$ rows each have $L+3$ fields including the label, and we also encode the row count and cutoff.
Since $m\ge1$ gives $2\le2m$, the field count satisfies $m(L+3)+2\le m(L+3)+2m=m(L+5)$ by distributivity.
Multiplying by the field length bound $O_{\ell,p,q}(\log(n+1))$ and using $m=O_{\ell,p,q}(n^p)$ gives $\tau=O_{\ell,p,q}(n^p\log(n+1))$.

Now vary even $\ell$, keeping $p,q$ fixed.
Since $2(p+q)>0$ and $B_1>0$, we have $L\ge(\ell+2(p+q))/B_1>\ell/B_1$ by the definition of $L$.
The ceiling bound and $B_1\ge\min\{p,q\}$ give
\[
0\le L-\frac{\ell}{B_1}
<\frac{2(p+q)}{B_1}+1
\le\frac{2(p+q)}{\min\{p,q\}}+1 .
\]
Since $P=L+5$, adding and subtracting $\ell/B_1$ and dividing by $\ell>0$ gives
\[
\frac P\ell=\frac1{B_1}+\frac{L-\ell/B_1+5}{\ell}.
\]
The last numerator lies between $5$ and $2(p+q)/\min\{p,q\}+6$ by adding five to the preceding bounds (and since $q<p$ and $B_1=p\theta+q(1-\theta)>p\theta$, it is also strictly below $2(2p)/(p\theta)+6=4/\theta+6$).
Dividing these nonnegative bounds by $\ell>0$ gives
\[
0\le\frac{L-\ell/B_1+5}{\ell}\le\frac{2(p+q)/\min\{p,q\}+6}{\ell}.
\]
For fixed $p,q$ the numerator $2(p+q)/\min\{p,q\}+6$ is constant.
Thus the last term is $O_{p,q}(1/\ell)$ and tends to zero by the fixed-numerator estimate in \Cref{sec:preliminaries}, so $P/\ell\to1/B_1>0$.
This completes the proof of the fixed-ratio reduction.
\end{proof}

Combining the upper bound of \Cref{thm:mixed} with \Cref{lem:both-layers-alpha0,lem:both-layers-reduction} now yields the two-input-block trade-off.

\begin{theorem}[Two list sizes, formal statement of part of \Cref{ithm:positive-sum}]
\leavevmode\phantomsection\label{thm:both-layers}%
Fix $0<\theta<1$ and $0\le\alpha\le1$.
For each positive integer $L$ let $d=\lfloor\theta L\rfloor$ and $r=L-d$.
A hidden ReLU reads $d+1$ raw inputs and the output ReLU reads this neuron and $r+1$ other raw inputs, with all weights and biases free.
For positive labels and $k\le m^\alpha$ as in \Cref{sec:preliminaries}, the leading sample coefficient $c^*$ for this family is at most
\[
\theta+\alpha(1-\theta)
\]
and at least half this value under \Cref{hyp:partitioned-ksum}.
For $\alpha=0$ we have $c^*=\theta$ under \Cref{hyp:affine-degeneracy}, even with $k=0$.
\end{theorem}

\begin{proof}
We first compute the upper bound.
Since $0<\theta L<L$, the floor satisfies $0\le d=\lfloor\theta L\rfloor\le\theta L<L$, so $r=L-d\ge1$.
The hidden neuron uses $d+1$ weights and one bias ($d+2$ parameters), and the output uses $r+1$ raw weights, one hidden readout, and one bias ($r+3$ parameters), giving $P=L+5$, $h=d+1$, and $t=r+2$ (including when $d=0$).
For each fixed graph the positive labels and $k\le m^\alpha$ ($0\le\alpha\le1$) give the positive-label case of \Cref{thm:mixed}.
Write $\lambda=\theta+\alpha(1-\theta)$.
Since $d=\lfloor\theta L\rfloor\le\theta L$ and $1-\alpha\ge0$, substituting $r=L-d$ gives
\[
\begin{aligned}
h+\alpha t
&=d+1+\alpha(L-d+2)
=\alpha L+(1-\alpha)d+1+2\alpha\\
&\le\alpha L+(1-\alpha)\theta L+1+2\alpha
=\lambda L+1+2\alpha\le\lambda P+3 ,
\end{aligned}
\]
using $\lambda\ge\theta>0$, $L=P-5\le P$, and $1+2\alpha\le3$.
Since $m\ge1$, we may raise the exponent to $\lambda P+3$; the common remainder $3$ satisfies $3/P\to0$, so \Cref{thm:mixed} makes $\lambda$ admissible in \Cref{def:coefficient} and hence $c^*\le\lambda$.

For $\alpha=0$, \Cref{lem:both-layers-alpha0} gives $c^*\ge\theta$ under \Cref{hyp:affine-degeneracy} and $c^*\ge\theta/2$ under \Cref{hyp:partitioned-ksum} (for either $k=0$ or $k\le1$).
The upper bound $\lambda=\theta$ for $k\le1$ also covers $k=0$ by restriction, giving equality $c^*=\theta$ under \Cref{hyp:affine-degeneracy}.

Now suppose $0<\alpha\le1$ and let $c_0$ be any admissible coefficient for the family under $k\le m^\alpha$.
For any fixed positive integers $p,q$ with $q/p<\alpha$, apply \Cref{loc:transfer} (page~\pageref{loc:transfer}) with $j=\ell$, $\beta=1/2$, $s=p\ge1$, and $\lambda_0=1/B_1$ (where $B_1=p\theta+q(1-\theta)$) to the reduction of \Cref{lem:both-layers-reduction}.
Indeed \Cref{hyp:partitioned-ksum} gives arbitrarily large hard even arities $\ell\ge4$ whose word-RAM inputs consist of $\ell$ list lengths and at most $\ell n$ integer entries in $[-n^\ell,n^\ell]$ (at most $2\ell n=O_\ell(n)$ fields of $O_\ell(\log(n+1))$ bits each by \Cref{lem:poly-power}, so preparing the simulated bit tape takes $O_\ell(n\log(n+1))=\widetilde O_\ell(n)$ word operations as in the proof of \Cref{loc:transfer}).
With $p,q,\alpha,\theta$ fixed, the bounds of \Cref{lem:both-layers-reduction} reduce to $m=O_\ell(n^p)$, $\tau=O_\ell(n^p\log(n+1))$, and $\widetilde O_\ell(n^p)$ bit operations for all sufficiently large even $\ell$, while preserving the positive-label and $k\le m^\alpha$ promise and satisfying $P/\ell\to1/B_1=\lambda_0>0$.
Thus
\[
c_0\ge\frac{1/2}{p(1/B_1)}=\frac{(1/2)(2B_1)}{p(1/B_1)(2B_1)}=\frac{B_1}{2p}
\]
by multiplying numerator and denominator by $2B_1$ and canceling common factors, since $p,B_1>0$.

This holds for every fixed pair of positive integers with $q/p<\alpha$.
To compare with $\lambda=\theta+\alpha(1-\theta)$, suppose $2c_0<\lambda$.
Let $\Delta=\lambda-2c_0>0$ and take an integer
\[
p>\max\{1/\alpha,(1-\theta)/\Delta\},\qquad
q=\lceil p\alpha\rceil-1.
\]
From $p\alpha\le\lceil p\alpha\rceil<p\alpha+1$ we get
$p\alpha-1\le q<p\alpha$.
Multiplying $p>1/\alpha$ by $\alpha>0$ gives $p\alpha>1$.
Subtracting one gives $q\ge p\alpha-1>0$, hence $q\ge1$ since $q$ is an integer.
Dividing by $p>0$ gives $\alpha-1/p\le q/p<\alpha$, also for $\alpha=1$ when $q=p-1$.
Here $\lceil p\rceil=p$ because $p$ is an integer.
Subtracting $q/p$ from the upper endpoint and using the lower bound gives $0<\alpha-q/p\le\alpha-(\alpha-1/p)=1/p$.
For every $\varepsilon>0$, taking $p>1/\varepsilon$ gives $1/p<\varepsilon$ by reciprocation.
In particular $q/p$ approaches $\alpha$ from below as $p$ grows.

The choice $p>(1-\theta)/\Delta$ gives $p\Delta>1-\theta$ by multiplication by $\Delta>0$.
Dividing by $p>0$ yields $(1-\theta)/p<\Delta$.
Distributing division by $p>0$ and canceling $p$ in the first term gives
\[
\frac{p\theta+q(1-\theta)}p
=\frac{p\theta}{p}+\frac{q(1-\theta)}p
=\theta+\frac qp(1-\theta).
\]
Using this identity in the definition of $B_1$ gives
\[
\frac{B_1}{p}=\frac{p\theta+q(1-\theta)}p
=\theta+\frac qp(1-\theta)
\ge\theta+\left(\alpha-\frac1p\right)(1-\theta)
=\lambda-\frac{1-\theta}{p}
>\lambda-\Delta=2c_0 .
\]
For the weak inequality we multiplied $q/p\ge\alpha-1/p$ by $1-\theta>0$ and added $\theta$.
Distributing the product gives the next equality by the definition of $\lambda$.
Subtracting $(1-\theta)/p$ leaves more than subtracting $\Delta$, and $\Delta=\lambda-2c_0$ gives the last equality.
But $c_0\ge B_1/(2p)$ for these fixed $p,q$ gives $2c_0\ge B_1/p$ by multiplication by two, a contradiction.

Hence every admissible $c_0$ satisfies $2c_0\ge\lambda$ for $\alpha>0$.
Dividing by $2>0$ gives $c_0\ge\lambda/2$.
Thus $\lambda/2$ is a lower bound on the admissible coefficients, so their greatest lower bound satisfies $c^*\ge\lambda/2$.
Together with the endpoint argument and the upper bound this proves the theorem.
\end{proof}

\subsection{Comparison with Zero-Error Separation}
\label{subsec:zero-error-comparison}

For comparison with the four-hidden-ReLU linear-readout hardness of Froese and Hertrich~\cite[Theorem~7]{FroeseH26} (whose $\Wone$-hardness and ETH lower-bound context is discussed in \Cref{subsec:related}), we close by recording that their exact-zero-error separation reduction also extends to strictly positive labels with a biased ReLU output.

\begin{proposition}[Positive-label extension of the Froese--Hertrich separation reduction]
\leavevmode\phantomsection\label{prop:froese-hertrich-positive}%
Consider a restricted two-hyperplane separation instance $(A,B)$ of Froese and Hertrich~\cite[Theorem~7]{FroeseH26}: two disjoint finite sets $A,B\subset\mathbb Q^d$ ($d\ge1$) with $|A|+|B|=M\ge1$, asking whether two hyperplanes $H_1,H_2\subset\R^d$ strictly separate $A$ and $B$ (no point of $A\cup B$ lies on $H_1\cup H_2$, and every open segment joining $p\in A$ to $q\in B$ intersects $H_1\cup H_2$).
Every yes-instance is promised to admit $H_i=\{x\in\R^d:u_i\cdot x+c_i=0\}$ ($i\in\{1,2\}$) satisfying conditions~(3)--(5) of~\cite[Theorem~7]{FroeseH26}: $u_1\cdot p+c_1>0>u_2\cdot p+c_2$ for all $p\in A$, $\operatorname{sgn}(u_1\cdot q+c_1)=\operatorname{sgn}(u_2\cdot q+c_2)$ for all $q\in B$, and $|u_i\cdot x+c_i|/\|u_i\|_2>M^{-3}$ for all $x\in A\cup B$ and $i\in\{1,2\}$; every no-instance admits no two strictly separating hyperplanes.
Given any such instance, one can construct in deterministic polynomial bit time an equivalent exact zero-error ($\gamma=0$) squared-loss training instance in the same dimension $d$ with strictly positive labels in $\{1,2\}$ for the network architecture with four hidden ReLUs and a biased ReLU output, $x\mapsto\relu{c_0+\sum_{r=1}^4 c_r\relu{w_r\cdot x+b_r}}$.
\end{proposition}

\begin{proof}
We recall the linear-readout construction of Froese and Hertrich~\cite[Theorem~7]{FroeseH26} for the promise problem above.
Normalizing $\|u_1\|_2=\|u_2\|_2=1$ on a yes-instance, every point $x\in A\cup B$ lies at Euclidean distance strictly greater than $M^{-3}$ from both $H_1$ and $H_2$.
Froese and Hertrich's fitting network $g:\R^d\to\R$ with four hidden ReLUs and a linear readout is the sum of an upward step of height $+1$ across $0\le u_1\cdot x+c_1\le M^{-3}/4$ and a downward step of height $-1$ across $0\le u_2\cdot x+c_2\le M^{-3}/4$, with each ramp transition confined to the closed $M^{-3}/4$-neighborhood of $H_1$ or $H_2$.
Consequently, $g(x)=1$ for all $x\in A$, $g(x)=0$ for all $x\in B$, and $g(x)\in\{-1,0,1\}$ at every point at Euclidean distance greater than $M^{-3}/4$ from both $H_1$ and $H_2$.

If $B=\emptyset$, then $(A,B)$ is vacuously a yes-instance satisfying conditions~(3)--(5): taking $u_1=u_2=e_1$, $H_1=\{x_1+(2-\min_{x\in A}x_1)=0\}$, and $H_2=\{x_1-(2+\max_{x\in A}x_1)=0\}$ gives $u_1\cdot p+c_1\ge 2>M^{-3}$ and $u_2\cdot p+c_2\le -2<-M^{-3}$ for all $p\in A$.
In this case we output the dataset $\{(p,2):p\in A\}$ with cutoff $\gamma=0$, where the constant prediction $2$ (output bias $2$, all hidden weights, hidden biases, and output weights zero) fits all rows with zero error.
Similarly, if $A=\emptyset$, then $(A,B)$ is vacuously a yes-instance satisfying conditions~(3)--(5): taking $u_1=u_2=e_1$, $H_1=\{x_1+(2-\min_{x\in B}x_1)=0\}$, and $H_2=\{x_1+(3-\min_{x\in B}x_1)=0\}$ gives $u_1\cdot q+c_1\ge 2>M^{-3}$ and $u_2\cdot q+c_2\ge 3>M^{-3}$ for all $q\in B$.
In this case we output the dataset $\{(q,1):q\in B\}$ with cutoff $\gamma=0$, where the constant prediction $1$ (output bias $1$, all hidden weights, hidden biases, and output weights zero) fits all rows with zero error.

Assume now that both $A$ and $B$ are nonempty (so $M\ge2$).
On each segment joining a rational pair $(p,q)\in A\times B$, Froese and Hertrich prescribe four collinear points with labels $1,1,0,0$ in order.
Set the rational parameter
\[
t=\frac{M^{-3}}{4(1+\|p-q\|_1)}\in\mathbb{Q},
\qquad
x_1=(1-t)p+tq,
\qquad
x_2=tp+(1-t)q.
\]
Since $M\ge2$ and $\|p-q\|_1\ge0$, we have $0<t\le\frac{1}{4M^3}\le\frac{1}{32}<\frac{1}{2}$, so $0<t<1-t<1$ and the four points $p,x_1,x_2,q$ lie in strict order along the segment $[p,q]$.
Because $(\sum_{j=1}^d |p_j-q_j|)^2=\sum_{j=1}^d(p_j-q_j)^2+2\sum_{1\le j<k\le d}|p_j-q_j||p_k-q_k|\ge\sum_{j=1}^d(p_j-q_j)^2$ (as every cross term is nonnegative), taking square roots gives $\|p-q\|_2\le\|p-q\|_1$, and therefore
\[
\|x_1-p\|_2=t\|q-p\|_2\le t\|p-q\|_1=\frac{M^{-3}}{4}\cdot\frac{\|p-q\|_1}{1+\|p-q\|_1}<\frac{M^{-3}}{4},
\]
and since $x_2-q=tp+(1-t)q-q=t(p-q)$, identically $\|x_2-q\|_2=t\|p-q\|_2<\frac{M^{-3}}{4}$.
For every point $y\in[p,x_1]$ (so $y=(1-s)p+sx_1$ with $s\in[0,1]$ and $\|y-p\|_2=s\|x_1-p\|_2\le\|x_1-p\|_2<M^{-3}/4$) and every $z\in H_1\cup H_2$, the triangle inequality in \Cref{thm:linear-facts} gives $\|p-z\|_2=\|(p-y)+(y-z)\|_2\le\|p-y\|_2+\|y-z\|_2=\|y-p\|_2+\|y-z\|_2$, so subtracting $\|y-p\|_2$ yields
\[
\|y-z\|_2\ge\|p-z\|_2-\|y-p\|_2>M^{-3}-M^{-3}/4=3M^{-3}/4>M^{-3}/4.
\]
Hence every point $y\in[p,x_1]$ lies outside both closed $M^{-3}/4$-neighborhoods, so $g(y)\in\{-1,0,1\}$ for all $y\in[p,x_1]$.
Since $g$ is continuous (built from affine maps and ReLUs by \Cref{thm:compact-facts}) and the segment $[p,x_1]$ is convex (hence connected by \Cref{thm:compact-facts}), the image $g([p,x_1])$ is a connected subset (interval) of $\{-1,0,1\}$ by \Cref{thm:compact-facts}, hence a singleton, forcing $g(x_1)=g(p)=1$.
For every $y\in[q,x_2]$ and every $z\in H_1\cup H_2$, $\|y-q\|_2\le\|x_2-q\|_2<M^{-3}/4$, so the same triangle inequality gives $\|y-z\|_2\ge\|q-z\|_2-\|y-q\|_2>M^{-3}-M^{-3}/4=3M^{-3}/4>M^{-3}/4$, whence $g([q,x_2])\subseteq\{-1,0,1\}$ is a connected subset (hence a singleton) and $g(x_2)=g(q)=0$.

Let $\tau$ be the total binary input length of $(A,B)$, so $d,M\le\tau$ and $M^3\le\tau^3$ has $O(\log(\tau+1))$ bits.
For each pair $(p,q)\in A\times B$, let $D<2^\tau$ be the product of the denominators of all coordinates of $p$ and $q$ (as in \Cref{lem:clear-denominators}); then $|Dp_j|,|Dq_j|<2^{2\tau}$ as in \Cref{lem:clear-denominators}, so the triangle inequality gives $|D(p_j-q_j)|\le|Dp_j|+|Dq_j|<2\cdot 2^{2\tau}=2^{2\tau+1}$.
Since $d\le\tau<2^\tau$ (\Cref{def:bit-cost} and item~1 of \Cref{lem:binary-bounds}), $\|p-q\|_1=(\sum_{j=1}^d|D(p_j-q_j)|)/D$ has numerator below $d\cdot 2^{2\tau+1}\le 2^{3\tau+1}$ and denominator $D<2^\tau$.
Substituting this into the definition of $t$ yields $t=M^{-3}/(4(1+(\sum_{j=1}^d|D(p_j-q_j)|)/D))=D/(4M^3(D+\sum_{j=1}^d|D(p_j-q_j)|))$, whose numerator is below $2^\tau$ and whose denominator is below $4\tau^3(2^\tau+2^{3\tau+1})$ (of $O(\tau)$ bits, since $\log\tau<\tau$ by item~1 of \Cref{lem:binary-bounds}).
Thus each coordinate of $x_1=(1-t)p+tq$ and $x_2=tp+(1-t)q$ is computed by a constant number of rational operations on $O(\tau)$-bit fractions; across all $|A|\cdot|B|\le M^2\le\tau^2$ pairs (four rows per pair), the entire shifted dataset (raising every label by $1$, from $\{0,1\}$ to $\{1,2\}$) is constructed in deterministic polynomial bit time by \Cref{thm:rational}.

For completeness, given a zero-error linear-readout network $g$ with $g(x)\in\{0,1\}$ on all sample rows, adding $1$ to the output bias and applying the output ReLU gives $\relu{g(x)+1}=g(x)+1\in\{1,2\}$ on every sample row (since $g(x)+1\ge1>0$), achieving zero squared loss on the shifted dataset.

Conversely, suppose a network with four hidden ReLUs and a biased ReLU output achieves zero squared loss on the shifted dataset.
Because every shifted label $y\in\{1,2\}$ is strictly positive, $z\le0$ would give $\relu{z}=0<y$, so $\relu{z}=y$ forces $z>0$ and hence $z=\relu{z}=y$; thus the output preactivation $h(x)=c_0+\sum_{r=1}^4 c_r\relu{w_r\cdot x+b_r}$ satisfies $h(p)=h(x_1)=2$ and $h(x_2)=h(q)=1$ for every $(p,q)\in A\times B$.
Parameterize the segment $[p,q]$ by $x(s)=(1-s)p+sq$ for $s\in[0,1]$, with $0=s_0<s_1=t<s_2=1-t<s_3=1$, and put $\psi(s)=h(x(s))$.
Because each of the four hidden preactivations $s\mapsto w_r\cdot x(s)+b_r$ is affine in $s$, each vanishes at most once on $(0,1)$ unless identically zero, so $\psi$ is continuous and piecewise affine on $[0,1]$ with at most four breakpoints in $(0,1)$; its three consecutive secant slopes on $[s_0,s_1]$, $[s_1,s_2]$, and $[s_2,s_3]$ are
\[
\frac{\psi(s_1)-\psi(s_0)}{s_1-s_0}=0,
\qquad
\frac{\psi(s_2)-\psi(s_1)}{s_2-s_1}=\frac{1-2}{s_2-s_1}=-\frac{1}{1-2t}<0,
\qquad
\frac{\psi(s_3)-\psi(s_2)}{s_3-s_2}=0.
\]
On any subinterval $[s_{k-1},s_k]$, writing the affine pieces on $(s_{k-1},s_k)$ with positive lengths $\ell_1,\ldots,\ell_r$ ($\sum_{i=1}^r\ell_i=s_k-s_{k-1}>0$) and slopes $\mu_1,\ldots,\mu_r$ gives $\psi(s_k)-\psi(s_{k-1})=\sum_{i=1}^r\ell_i\mu_i$; multiplying $\min_j\mu_j\le\mu_i\le\max_j\mu_j$ by $\ell_i>0$, summing over $i\in[r]$, and dividing by $\sum_{i=1}^r\ell_i>0$ yields
\[
\min_j\mu_j\le\frac{\sum_{i=1}^r\ell_i\mu_i}{\sum_{i=1}^r\ell_i}\le\max_j\mu_j.
\]
Hence some affine piece in $(s_0,s_1)$ has slope $m_1\ge0$, some piece in $(s_1,s_2)$ has slope $m_2\le -1/(1-2t)<0$, and some piece in $(s_2,s_3)$ has slope $m_3\ge0$.

Because $\psi$ has finitely many affine pieces on $[0,1]$, the difference $m_2-m_1<0$ equals the finite telescoping sum of the slope jumps at the breakpoints between the chosen piece of slope $m_1$ in $(s_0,s_1)$ and the chosen piece of slope $m_2$ in $(s_1,s_2)$; all intervening breakpoints lie in $(0,1)$ because both chosen pieces lie inside $(0,1)$.
If every intervening jump were nonnegative, this telescoping sum would be nonnegative, contradicting $m_2-m_1<0$, so at least one intervening breakpoint $s_-\in(0,1)$ has a strictly negative slope jump.
By the same telescoping sum between the chosen pieces of slopes $m_2$ and $m_3$ (in $(s_2,s_3)$), if every intervening jump were nonpositive, then $m_3-m_2$ would be nonpositive, contradicting $m_3-m_2>0$, so at least one intervening breakpoint $s_+\in(0,1)$ has a strictly positive slope jump.

For each hidden neuron $r$, write $a_r=w_r\cdot(q-p)$, so $w_r\cdot x(s)+b_r=a_rs+(w_r\cdot p+b_r)$.
At a root of this affine function: if $a_r>0$, the slope of $s\mapsto\relu{w_r\cdot x(s)+b_r}$ jumps from $0$ to $a_r$ (change $+|a_r|$); if $a_r<0$, it jumps from $a_r$ to $0$ (change $0-a_r=+|a_r|$); and if $a_r=0$, the slope does not change.
Multiplying by $c_r$ gives slope change $c_r|a_r|$ at that root (while $c_0$ has zero slope), so the total slope jump of $\psi$ at any breakpoint $s\in(0,1)$ is $\sum_{r:w_r\cdot x(s)+b_r=0}c_r|a_r|$.
Thus a strictly positive slope jump at $s_+$ forces at least one summand $c_r|a_r|>0$, meaning some hidden neuron $r$ with $c_r>0$ has $w_r\cdot x(s_+)+b_r=0$ and $a_r=w_r\cdot(q-p)\ne0$, while a strictly negative slope jump at $s_-$ forces at least one summand $c_{r'}|a_{r'}|<0$, meaning some hidden neuron $r'$ with $c_{r'}<0$ has $w_{r'}\cdot x(s_-)+b_{r'}=0$ and $a_{r'}=w_{r'}\cdot(q-p)\ne0$.

Set $S_+=\{r\in[4]:c_r>0\}$ and $S_-=\{r\in[4]:c_r<0\}$.
Because $A$ and $B$ are nonempty, fixing any pair $(p,q)\in A\times B$ shows (by the preceding paragraph) that both $S_+$ and $S_-$ are nonempty; since they are disjoint subsets of $[4]$, their sizes sum to at most $4$, so choosing a smaller class $S\in\{S_+,S_-\}$ (breaking a $2$--$2$ tie arbitrarily) gives $|S|\le 2$.
By the preceding paragraph, every pair $(p,q)\in A\times B$ admits a neuron $r\in S$ and an interior root $s_*\in(0,1)$ of $w_r\cdot x(s)+b_r=0$ with $a_r=w_r\cdot(q-p)\ne0$.
Since $a_rs_*+(w_r\cdot p+b_r)=w_r\cdot x(s_*)+b_r=0$ gives $w_r\cdot p+b_r=-a_rs_*$, we have $w_r\cdot x(s)+b_r=a_rs-a_rs_*=a_r(s-s_*)$, so the product of its endpoint values is $(w_r\cdot p+b_r)(w_r\cdot q+b_r)=(-a_r s_*)(a_r(1-s_*))=-a_r^2 s_*(1-s_*)<0$ (as $a_r\ne0$ and $0<s_*<1$), showing that $w_r\cdot p+b_r$ and $w_r\cdot q+b_r$ are both nonzero with strictly opposite signs.
Retain only the neurons in $S$ that separate at least one pair in $A\times B$.
Then for every pair $(p,q)\in A\times B$, at least one retained neuron $r$ gives $w_r\cdot p+b_r$ and $w_r\cdot q+b_r$ strictly opposite nonzero signs (before we perturb the biases below to move the hyperplanes off any other points of $A\cup B$).

For each retained neuron $r$, at least one separated pair $(p,q)\in A\times B$ satisfies $(w_r\cdot p+b_r)(w_r\cdot q+b_r)<0$ (so neither factor vanishes), whence the finite set $\{|w_r\cdot x+b_r|:x\in A\cup B,\ w_r\cdot x+b_r\ne0\}$ is nonempty and has a positive minimum $m_r>0$.
Choosing any nonzero $\delta_r$ with $0<|\delta_r|<m_r/2$ and shifting $b_r$ to $b_r+\delta_r$ ensures that for every $x\in A\cup B$, writing $v=w_r\cdot x+b_r$: if $v=0$, then $v+\delta_r=\delta_r\ne0$; if $v\ne0$, then $|v|\ge m_r$ gives $|\delta_r|<m_r/2\le|v|/2$, so $v>0$ yields $v+\delta_r>v-v/2=v/2>0$ and $v<0$ yields $v+\delta_r<v+|v|/2=v-v/2=v/2<0$.
Thus no point of $A\cup B$ lies on any perturbed hyperplane.
Moreover, for every pair $(p,q)\in A\times B$ separated by a retained neuron $r$ (noting $p,q\in A\cup B$, so the sign-preservation bound above applies to $v=w_r\cdot p+b_r$ and $v=w_r\cdot q+b_r$), the perturbed affine function $s\mapsto w_r\cdot x(s)+b_r+\delta_r$ still has strictly opposite signs at $s=0$ and $s=1$; by \Cref{thm:compact-facts} (the continuous image of $[0,1]$ is an interval), it vanishes at some point of $(0,1)$, so the segment $[p,q]$ still crosses the perturbed hyperplane.

Because $A$ and $B$ are nonempty, at least one pair $(p,q)\in A\times B$ is separated and hence at least one neuron $r$ is retained, with $w_r\ne0$ (since $w_r\cdot(q-p)\ne0$).
If two distinct hyperplanes remain after perturbation, they already strictly separate $A$ and $B$ without meeting $A\cup B$.
Otherwise, only one distinct hyperplane remains; taking a retained neuron $r$ (so $w_r\ne0$) and a pair $(p,q)\in A\times B$ it separates, set $b'=1+\max_{y\in A\cup B}(-w_r\cdot y)$ and define the parallel hyperplane $\{x\in\R^d:w_r\cdot x+b'=0\}$.
For every $x\in A\cup B$, we have $\max_{y\in A\cup B}(-w_r\cdot y)\ge-w_r\cdot x$ and hence $w_r\cdot x+b'\ge1>0$, so this second hyperplane is disjoint from $A\cup B$.
Moreover, the perturbed first hyperplane $\{x\in\R^d:w_r\cdot x+b_r+\delta_r=0\}$ has its defining affine function strictly negative on one of $p,q$, forcing $b'\ne b_r+\delta_r$; since parallel hyperplanes with the same nonzero normal $w_r$ and unequal biases are disjoint, this yields two distinct strictly separating hyperplanes disjoint from $A\cup B$.
\end{proof}

\phantomsection\addcontentsline{toc}{section}{References}
\begingroup
\makeatletter
\let\addcontentsline\@gobblethree
\makeatother
\newcommand{\etalchar}[1]{$^{#1}$}

\endgroup

\end{document}